%% file: main.tex
\pdfoutput=1
\def\finalbuild{}
\documentclass[11pt, article, oneside]{memoir}
\input{preamble}

\input{glossaries}

\input{macros}

\begin{document}

\makeatletter
\if@filesw\immediate\write\@auxout{\string\citation{IEEEcontrol}}\fi
\makeatother

\title{Co-Design Games: Strategic Interaction in Compositional, Multi-Objective, Multi-Stakeholder Design}

\author{Yujun Huang%
\and Meshal Alharbi%
\and Gioele Zardini%
\thanks{The authors are with the Laboratory for Information \& Decision Systems, Massachusetts Institute of Technology, Cambridge, MA 02139 USA, \texttt{\{yujun233,meshal,gzardini\}@mit.edu}.\newline%
The theory of co-design games was formalized in Lean 4, which we also used to verify the main numerical results of the case study.}%
}

\maketitle

\pdfbookmark[0]{Abstract}{abstract}
\begin{abstract}
Engineered systems such as mobility networks, power systems, ports and data centers are designed by several companies or teams, each choosing some components and pursuing its own goals.
Monotone co-design models such a system as an interconnection of design problems, with a single designer interested only in system-level performance.
We introduce co-design games, which add to a co-design diagram the players who design its components, the functionalities and resources that interest each player, and a requirement of the environment.
The players must meet the requirement together while their interests may conflict.
An auxiliary player fixes the values that the players leave open, such as the total cost of a contract, by an auxiliary strategy that is part of the game.
The resulting design game has outcomes in \glsentrylongpl{abk:poset}, and its Nash equilibria under a given auxiliary strategy are the designs on which the players can settle.
These equilibria differ in general from the best designs for the system.
Deciding whether an equilibrium exists is NP-hard, yet a co-design query returns equilibria when a single player sets each value of interest.
Co-design games compose in series, in parallel and in feedback.
We give sufficient conditions, each needed, under which their equilibria restrict to the components and compose from them.
On an \glsentrylong{abk:uav} for deliveries that four parties design for a customer, in $81$ games that differ in what the parties want, the cheapest design is an equilibrium in only $3$ when the auxiliary strategy pays each part at cost, and in $9$ when it passes the whole surplus of the customer to a supplier.
A design whose parts cost twice as much is an equilibrium in all $81$ under both auxiliary strategies.
The results indicate that the design that a system reaches depends on who designs each component, on what the parties want and on the auxiliary strategy.
\end{abstract}

{}

\clearpage
\pdfbookmark[0]{\contentsname}{contents}
{}
\begingroup
\hypersetup{linkcolor=.}
\tableofcontents*
\endgroup
{}
\clearpage

\input{sections/intro}
\input{sections/preliminaries}
\input{sections/games-from-diagrams}
\input{sections/equilibria}
\input{sections/computation}
\input{sections/co-design-games-composition}

\input{sections/case-study}
\input{sections/conclusion}
\input{sections/discussion}

\sectionWithoutNumber{Acknowledgments}
This material is based on research supported in part by the Defense Advanced Research Projects Agency (DARPA) under Award D25AC00373, in part by DARPA (COSMIC), and in part by the Air Force Office of Scientific Research (AFOSR) under Grant Agreement FA9550261B038 (the Center of Excellence on Compositional Optimization, Dynamical Systems and Control).

\clearpage
\bibliographystyle{IEEEtran}
\bibliography{refs}

\clearpage
\appendix
\input{sections/appendix-structural}
\input{sections/appendix-strategies}

\input{sections/appendix-computation-further}
\input{sections/appendix-proofs}

\end{document}

%% file: preamble.tex
\settrims{0pt}{0pt}
\setlrmarginsandblock{2.5cm}{2.5cm}{*}
\setulmarginsandblock{1in}{1in}{*}
\setheadfoot{\onelineskip}{2\onelineskip}
\setheaderspaces{*}{1.5\onelineskip}{*}
\checkandfixthelayout
\usepackage{enumitem}
\setlist{nosep,leftmargin=*}
\setlist[enumerate]{label=(\roman*)}

\usepackage[dvipsnames]{xcolor}

\usepackage{xspace}

\usepackage{etoolbox}

\usepackage{amsmath,amssymb,mathtools,nccmath, stmaryrd}
\usepackage{newpxtext}
\usepackage[varg,bigdelims]{newpxmath}
\allowdisplaybreaks
\usepackage[amsmath,thmmarks]{ntheorem}
\usepackage{bm}
\usepackage{bbold,dsfont,bbm}

\usepackage{graphicx}
\usepackage{tikz,tikz-cd,pgfplots}
\usepackage[export]{adjustbox}
\pgfplotsset{compat=1.17}

\usepackage{multirow}
\usepackage{booktabs}

\newif\ifshowchanges \showchangestrue   %
\ifdefined\finalbuild
  \showchangesfalse
\fi

\usepackage{units}
\usepackage[per-mode=symbol]{siunitx}[=v2]
\DeclareSIUnit{\eur}{\euro}
\DeclareSIUnit{\usd}{USD}
\DeclareSIUnit{\mph}{mph}
\DeclareSIUnit{\month}{month}
\DeclareSIUnit{\year}{year}
\DeclareSIUnit{\million}{Mil}
\DeclareSIUnit{\mile}{mile}
\DeclareSIUnit{\car}{car}
\DeclareSIUnit{\train}{train}
\DeclareSIUnit{\mmveh}{\text{$\mu$}MV}
\DeclareSIUnit{\nounit}{-}
\DeclareSIUnit{\watthour}{Wh}
\DeclareSIUnit{\dollar}{\$}
\DeclareSIUnit{\priceUnit}{\kilo\dollar}
\DeclareSIUnit[number-unit-product={}]{\percent}{\%}
\usepackage[font=footnotesize]{caption}
\usepackage{subcaption}

\usepackage{array}
\newcommand{\PreserveBackslash}[1]{\let\temp=\\#1\let\\=\temp}
\newcolumntype{C}[1]{>{\PreserveBackslash\centering}p{#1}}
\newcolumntype{R}[1]{>{\PreserveBackslash\raggedleft}p{#1}}
\newcolumntype{L}[1]{>{\PreserveBackslash\raggedright}p{#1}}

\usepackage[colorlinks=true, linktoc=all, linkcolor=crossReferenceColor, citecolor=citationColor, urlcolor=webAddressColor, pdfusetitle]{hyperref}
\usepackage[capitalise,noabbrev]{cleveref}
\usepackage{bookmark}
\bookmarksetup{numbered, depth=subsection, addtohook={\ifnum\bookmarkget{level}<1 \bookmarksetup{bold}\fi}}

\let\memoirChapter\chapter
\let\memoirSection\section
\let\memoirSubsection\subsection
\newif\ifspaceAboveHeadingSet
\let\memoirChapterheadstart\chapterheadstart
\renewcommand*{\chapterheadstart}{\ifspaceAboveHeadingSet\global\spaceAboveHeadingSetfalse\nobreak\else\memoirChapterheadstart\fi}
\renewcommand{\section}{\par\addvspace{\beforechapskip}\global\spaceAboveHeadingSettrue\memoirChapter}
\newcommand{\sectionWithoutNumber}[1]{\par\addvspace{\beforechapskip}\phantomsection\addcontentsline{toc}{chapter}{#1}\global\spaceAboveHeadingSettrue\memoirChapter*{#1}}
\renewcommand{\subsection}{\memoirSection}
\renewcommand{\subsubsection}{\memoirSubsection}
\setsecnumdepth{subsubsection}
\crefalias{chapter}{section}

\maxtocdepth{section}
\setpnumwidth{2em}
\setrmarg{3em}
\pretocmd{\cftchapterbreak}{\needspace{\dimexpr\cftbeforechapterskip+11\baselineskip\relax}}{}{\PackageWarning{preamble}{The rule that keeps a section of the table of contents on one page is lost}}

\usepackage{aliascnt}
\newcommand{\newStatementWithSharedCounter}[2]{%
  \newaliascnt{#1Number}{theorem}%
  \newtheorem{#1}[#1Number]{#2}%
  \crefalias{#1Number}{#1}}
\makeatletter
\newtheoremstyle{noteInTextWeight}%
  {\item[\hskip\labelsep \theorem@headerfont ##1\ ##2\theorem@separator]}%
  {\item[\hskip\labelsep \theorem@headerfont ##1\ ##2\ {\mdseries(##3)}\theorem@separator]}
\makeatother
\theoremstyle{noteInTextWeight}
\theoremheaderfont{\normalfont\bfseries}
\theorembodyfont{\normalfont}
\theoremseparator{.}
\newtheorem{theorem}{Theorem}[chapter]
\newStatementWithSharedCounter{assumption}{Assumption}
\newStatementWithSharedCounter{problem}{Problem}
\newStatementWithSharedCounter{lemma}{Lemma}
\newStatementWithSharedCounter{proposition}{Proposition}
\newStatementWithSharedCounter{corollary}{Corollary}
\newStatementWithSharedCounter{alg}{Algorithm}
\newStatementWithSharedCounter{counterexample}{Counterexample}
\theoremsymbol{\ensuremath{\triangle}}
\newStatementWithSharedCounter{definition}{Definition}
\theoremsymbol{}
\theoremheaderfont{\normalfont\itshape}
\newStatementWithSharedCounter{remark}{Remark}
\newStatementWithSharedCounter{example}{Example}
\theoremstyle{nonumberplain}
\theoremheaderfont{\normalfont\itshape}
\theoremsymbol{\ensuremath{\square}}
\newtheorem{proof}{Proof}

\newcommand{\prooflabel}[1]{\phantomsection\label{proof:#1}}
\crefname{page}{page}{pages}
\crefname{authornote}{Note}{Notes}
\newcommand{\proofpage}[1]{\cpageref{proof:#1}}
\newcommand{\seeproof}[1]{The proof is on \proofpage{#1}.}
\usepackage[acronym]{glossaries-extra}
\setabbreviationstyle[acronym]{long-short}
\glssetcategoryattribute{acronym}{nohyperfirst}{true}
\usepackage{cite}

\Crefname{figure}{Fig.}{Figures}
\crefname{equation}{Eq.}{Eqs.}
\makeatletter
    \if@cref@capitalise
        \crefname{subsection}{Section}{Sections}
        \crefname{subsubsection}{Section}{Sections}
        \crefname{assumption}{Assumption}{Assumptions}
        \crefname{problem}{Problem}{Problems}
    \else
        \crefname{subsection}{section}{sections}
        \crefname{subsubsection}{section}{sections}
        \crefname{assumption}{assumption}{assumptions}
        \crefname{problem}{problem}{problems}
    \fi
\makeatother

\AtBeginEnvironment{tikzpicture}{%
  \def\tiny{\fontsize{5}{6}\selectfont}%
  \def\scriptsize{\fontsize{7}{8}\selectfont}%
  \def\footnotesize{\fontsize{8}{9.5}\selectfont}%
  \def\small{\fontsize{9}{11}\selectfont}%
  \def\normalsize{\fontsize{10}{12}\selectfont}%
  \normalsize}
\usetikzlibrary{positioning,intersections, hobby, patterns, calc, decorations.pathmorphing, decorations.markings, shadows,shapes, cd,arrows.meta, fit,quotes, backgrounds}
\tikzset{
   tick/.style={postaction={
      decorate,
      decoration={markings, mark=at position 0.5 with {\draw[-] (0,.4ex) -- (0,-.4ex);}}}
   }
}
\tikzstyle{block} = [draw, rectangle, minimum height=2em, minimum width=3em,font=\bfseries,rounded corners,thick]
\tikzstyle{block1} = [draw, rectangle, minimum height=1.5em, minimum width=2.5em]
\tikzstyle{blockDyn} = [draw, rectangle, minimum height=2.5em, minimum width=3.5em, align=center, inner sep=10pt, thick, fill=white, copy shadow={draw=black,fill=black,opacity=1,shadow xshift=0.5ex,shadow yshift=-0.5ex}]
\tikzstyle{blockAlg} = [draw, rectangle, minimum height=1.5em, minimum width=2.5em, align=center, inner sep=10pt, thick]
\tikzstyle{sum} = [draw,circle]

\tikzstyle{blockfill} = [block,rounded corners=4,fill=white]

\tikzstyle{nodePre} = [circle, draw,inner sep=1pt,node contents={$\preceq$},thick]
\tikzstyle{nodePreEmpty} = [circle, draw,inner sep=1pt,thick]
\tikzstyle{nodePos} = [circle, draw,inner sep=1pt,node contents={$\posceq$},thick]
\tikzstyle{nodeProd} = [rectangle, draw,inner sep=4pt,node contents={$\times$},rounded corners,thick]
\tikzstyle{nodeSum} = [rectangle, draw,inner sep=4pt,node contents={$\mathbf{+}$},rounded corners,thick]

\definecolor{DPgreen}{rgb}{0.0, 0.5, 0.0}
\definecolor{red}{rgb}{0.75, 0.0, 0.0}
\definecolor{yujunNewTodoColor}{rgb}{0.6, 0.0, 0.7}
\definecolor{decisionTodoColor}{rgb}{0.80, 0.33, 0.0}
\definecolor{reportTodoColor}{rgb}{0.42, 0.42, 0.0}
\ifshowchanges
  \colorlet{crossReferenceColor}{black}
  \colorlet{citationColor}{DPgreen}
  \colorlet{webAddressColor}{cyan}
\else
  \colorlet{crossReferenceColor}{blue!50!black}
  \colorlet{citationColor}{orange!50!black}
  \colorlet{webAddressColor}{orange!50!black}
\fi

\newif\ifmargincomments %
\margincommentstrue

\newif\ifextendedversion %

\ifmargincomments

\else

\fi

\definecolor{lightblue}{rgb}{0.60784,0.76078,0.90196}
\definecolor{darkblue}{rgb}{0.26667,0.44706,0.76863}
\definecolor{lightgreen}{rgb}{0.66275,0.81569,0.55686}
\definecolor{darkgreen}{rgb}{0.43922,0.67843,0.27843}
\definecolor{orange}{rgb}{0.92941,0.49020,0.19216}
\definecolor{yellow}{rgb}{1.00000,0.75294,0.00000}
\definecolor{grey}{rgb}{0.64706,0.64706,0.64706}
\definecolor{purple}{rgb}{0.51373,0.23529,0.04706}

\input{figs/game-styles}

%% file: figs/game-styles.tex
\definecolor{cdPone}{HTML}{77AADD}%
\definecolor{cdPtwo}{HTML}{FFAABB}%
\definecolor{cdPthree}{HTML}{EEDD88}%
\definecolor{cdPfour}{HTML}{44BB99}%
\definecolor{cdPfive}{HTML}{99DDFF}%
\definecolor{cdPsix}{HTML}{BBCC33}%
\definecolor{cdPseven}{HTML}{AAAA00}%
\definecolor{cdPeight}{HTML}{DDDDDD}%
\definecolor{cdFactor}{HTML}{A05A08}%
\definecolor{cdNone}{HTML}{6A6A6A}%
\definecolor{cdMove}{HTML}{3C3C3C}%
\definecolor{cdComp}{HTML}{7A7A7A}%
\definecolor{cdNote}{HTML}{3C3C3C}%
\providecommand{\cdMax}{$\blacktriangle$}%
\providecommand{\cdMin}{$\blacktriangledown$}%
\providecommand{\cdBot}{$\bot$}%
\providecommand{\cdAssumed}{$^{\dagger}$}%
\tikzset{
  player marker/.style={draw=black, line width=0.5pt, inner sep=0pt, font=\scriptsize\bfseries, text=black},
  p1/.style={circle, minimum size=10pt, fill=cdPone},
  p2/.style={rectangle, minimum size=9pt, fill=cdPtwo},
  p3/.style={diamond, minimum size=11.5pt, fill=cdPthree},
  p4/.style={regular polygon, regular polygon sides=6, minimum size=11.5pt, fill=cdPfour},
  p5/.style={regular polygon, regular polygon sides=5, minimum size=12pt, fill=cdPfive},
  p6/.style={star, star points=6, star point ratio=1.55, minimum size=13pt, fill=cdPsix},
  p7/.style={regular polygon, regular polygon sides=5, shape border rotate=180, minimum size=12pt, fill=cdPseven},
  p8/.style={regular polygon, regular polygon sides=8, minimum size=11pt, fill=cdPeight},
  player name/.style={font=\scriptsize, inner sep=1pt, anchor=west},
  owner/.style={player marker},
  factor/.style={text=cdFactor, font=\scriptsize, inner sep=1pt, anchor=west, align=left},
  box name/.style={font=\small, inner sep=1pt, align=center},
  stripe rule/.style={draw=black!45, line width=0.4pt, dash pattern=on 2pt off 1.5pt},  %
  no owner/.style={text=cdNone, font=\scriptsize\itshape, inner sep=1pt},              %
  interest marker/.style={player marker},
  interest glyph/.style={font=\scriptsize, text=black, inner sep=0pt},
  interest none/.style={font=\scriptsize, text=cdNone, inner sep=0pt},
  F name/.style={F label, font=\scriptsize},
  R name/.style={R label, font=\scriptsize},
  req/.style={draw=black, line width=0.5pt, fill=white, rounded corners=1.5pt, inner sep=1.6pt, font=\scriptsize},
  req F/.style={req, text=cdF, anchor=east},
  req R/.style={req, text=cdR, anchor=west},
  move/.style={draw=cdMove, line width=0.6pt, rounded corners=3pt, fill=white, minimum height=0.62cm},
  move title/.style={text=cdMove, font=\scriptsize\bfseries, inner sep=1pt, anchor=west},
  sees/.style={text=cdMove, font=\scriptsize\itshape, inner sep=1pt, anchor=west},  %
  move arrow/.style={draw=cdMove, line width=0.9pt, -{Stealth[length=4pt, width=4pt]}},
  component/.style={draw=cdComp, line width=1.1pt, dash pattern=on 4pt off 2pt, rounded corners=9pt},
  component label/.style={text=cdComp, font=\scriptsize\itshape, fill=white, inner sep=1.5pt},
  note/.style={text=cdNote, font=\scriptsize, inner sep=1pt, align=left},
  box law/.style={font=\scriptsize, inner sep=1pt, align=center},
  req joint/.style={req F, align=center},
  agree rail/.style={draw=black, line width=0.7pt},
  agree dot/.style={circle, fill=black, draw=none, inner sep=0pt, minimum size=3.4pt},
  crossing gap/.style={draw=white, line width=3.4pt},  %
  sketch node/.style={circle, draw=cdMove, fill=white, line width=0.6pt, minimum size=11pt, inner sep=0pt, font=\scriptsize},
  sketch edge/.style={draw=cdMove, line width=0.8pt},
  sketch label/.style={font=\scriptsize, inner sep=1pt, fill=white},
  plot axis/.style={draw=black, line width=0.6pt, -{Stealth[length=4pt, width=4pt]}},
  plot label/.style={font=\scriptsize, inner sep=1pt},
  label leader/.style={draw=black!50, line width=0.4pt},                           %
  feasible set/.style={fill=black!12, draw=none},                                  %
  target line/.style={draw=black!70, line width=0.5pt},                            %
  best response/.style={draw=black, line width=1.5pt},                             %
  cap line/.style={draw=black!55, line width=0.6pt, dash pattern=on 3pt off 2pt},  %
  iterate/.style={circle, draw=black, fill=white, line width=0.5pt, inner sep=0pt, minimum size=4pt},
  iterate step/.style={draw=black!60, line width=0.5pt, -{Stealth[length=3pt, width=3pt]}},
  least point/.style={circle, fill=black, inner sep=0pt, minimum size=6pt},        %
  deviation/.style={draw=black, line width=0.8pt, -{Stealth[length=4.5pt, width=4.5pt]}},  %
}%

%% file: glossaries.tex
\newcommand{\newacronymwithcmds}[4]{%
  \newacronym{abk:#1}{#3}{#4}%
  \expandafter\newcommand\csname gls#2\endcsname{\gls{abk:#1}\xspace}
  \expandafter\newcommand\csname Gls#2\endcsname{\Gls{abk:#1}\xspace}
  \expandafter\newcommand\csname glspl#2\endcsname{\glspl{abk:#1}\xspace}
  \expandafter\newcommand\csname Glspl#2\endcsname{\Glspl{abk:#1}\xspace}
}

\newcommand{\glsdefhere}[2]{%
  \glsreset{abk:#2}%
  \hypertarget{glo:abk:#2}{}%
  #1{abk:#2}%
  \glsunset{abk:#2}%
}

\newacronymwithcmds{poset}{poset}{poset}{partially ordered set}

\newacronymwithcmds{dp}{dp}{DP}{design problem}

\newacronymwithcmds{cdp}{cdp}{CDP}{co-design problem}

\newacronymwithcmds{dpi}{dpi}{DPI}{design problem with implementation}
\newacronymwithcmds{mdpi}{mdpi}{MDPI}{monotone design problem with implementation}

\newacronymwithcmds{uav}{uav}{UAV}{unmanned aerial vehicle}

%% file: macros.tex
\newcommand{\Nats}{\mathbb{N}}
\newcommand{\Reals}{\mathbb{R}}
\newcommand{\RealsNonNeg}{\Reals_{\geq 0}}

\newcommand{\realelx}{r}

\newcommand{\prov}{\mathsf{prov}}

\newcommand{\req}{\mathsf{reqs}}

\newcommand{\realize}{\mathsf{realize}}

\newcommand{\NodesV}{\mathcal{V}}
\newcommand{\NodesW}{\mathcal{W}}
\newcommand{\EdgesE}{\mathcal{E}}

\newcommand{\nodev}{v}
\newcommand{\edgee}{e}

\newcommand{\PortsP}{\mathcal{P}}
\newcommand{\PortsPOf}[1]{\PortsP_{#1}}
\newcommand{\PortsPOfFun}{\PortsPOf{\funPosetF}}
\newcommand{\PortsPOfRes}{\PortsPOf{\resPosetR}}
\newcommand{\PortsAllSty}[1]{\overline{#1}}
\newcommand{\PortsPOfFunAll}{\PortsAllSty{\PortsP}_{\funPosetF}}
\newcommand{\PortsPOfResAll}{\PortsAllSty{\PortsP}_{\resPosetR}}
\newcommand{\PortsPOfFunOf}[1]{\PortsPOf{\funPosetFof{#1}}}
\newcommand{\PortsPOfResOf}[1]{\PortsPOf{\resPosetRof{#1}}}
\newcommand{\portp}{p}
\newcommand{\portq}{q}

\newcommand{\evalDual}{\mathsf{eval}}
\newcommand{\coevalDual}{\mathsf{coeval}}
\newcommand{\evalDualOf}[1]{\evalDual_{#1}}
\newcommand{\coevalDualOf}[1]{\coevalDual_{#1}}

\newcommand{\PlayersN}{\mathcal{N}}
\newcommand{\playerAlpha}{\alpha}
\newcommand{\playerBeta}{\beta}

\newcommand{\actionSpaceA}{\mathcal{A}}
\newcommand{\actionSpaceAOf}[1]{\actionSpaceA_{#1}}
\newcommand{\actionProfile}{a}
\newcommand{\actionProfileOf}[1]{\actionProfile_{#1}}
\newcommand{\portVal}[1]{x_{#1}}
\newcommand{\portVals}{x}
\newcommand{\portValSetOf}[1]{\mathcal{X}_{#1}}
\newcommand{\playerAux}{\alpha_{\mathsf{aux}}}
\newcommand{\auxStrategy}{\pi_{\mathsf{aux}}}
\newcommand{\auxStrategyShare}[1]{\auxStrategy^{#1}}
\newcommand{\interestPortsOf}[1]{C_{#1}}
\newcommand{\portPosetOf}[1]{X_{#1}}
\newcommand{\outcomeSpaceOf}[1]{O_{#1}}
\newcommand{\outcomeMapOf}[1]{u_{#1}}
\newcommand{\outcomeProfile}{o}
\newcommand{\outcomeProfileOf}[1]{\outcomeProfile_{#1}}

\newcommand{\interestFunc}{\mathsf{interest}}

\newcommand{\gameGamma}{\Gamma}
\newcommand{\designGameOf}[3]{\gameGamma_{#1}(#2, #3)}
\newcommand{\interconnectOf}[1]{\mathbin{\Join_{#1}}}

\definecolor{dpred}{rgb}{0.7, 0.0, 0.0}
\definecolor{dpgreen}{rgb}{0.0, 0.5, 0.0}
\definecolor{functorpurple}{rgb}{0.5, 0, 0.5}
\definecolor{imporange}{rgb}{1.0, 0.58, 0.063}
\definecolor{specificationcolor}{rgb}{0.258, 0.527, 0.957}

\newcommand{\imporangetext}[1]{\textcolor{imporange}{#1}}

\newcommand{\F}[1]{\textcolor{dpgreen}{#1}}
\newcommand{\FI}[1]{\F{\textit{#1}}}
\newcommand{\funPosetF}{{\F{F}}}
\newcommand{\funPosetFof}[1]{\funPosetF_{#1}}

\newcommand{\R}[1]{\textcolor{dpred}{#1}}
\newcommand{\RI}[1]{\R{\textit{#1}}}
\newcommand{\resPosetR}{{\R{R}}}
\newcommand{\setOfResources}[1]{\R{\mathcal{R}_{#1}}}
\newcommand{\resPosetRof}[1]{\resPosetR_{#1}}

\newcommand{\I}[1]{\imporangetext{#1}}

\newcommand{\impSetI}{\I{I}}
\newcommand{\impSetOf}[1]{\impSetI_{#1}}
\newcommand{\impi}{{\I{i}}}
\newcommand{\impOf}[1]{\textsf{\impi}_{#1}}

\newcommand{\fixfunminres}{\text{Fix\F{Fun}Min\R{Res}}\xspace}

\ifPDFTeX
\else
\fi

\usepackage{dsfont} %

\usepackage{stmaryrd} %

\usepackage[dvipsnames]{xcolor}
\definecolor{darkgreen}{RGB}{35, 89, 52}
\definecolor{paleorange}{RGB}{255, 236, 207}
\definecolor{paleyellow}{RGB}{255, 252, 217}
\definecolor{paleteal}{RGB}{223, 245, 243}
\definecolor{palered}{RGB}{255, 234, 232}
\definecolor{palepurple}{RGB}{238, 219, 255}
\definecolor{fungreen}{RGB}{0,137,40}
\definecolor{resred}{RGB}{198,42,8}

\newcommand{\setUnion}{\cup}
\newcommand{\setIntersection}{\cap}

\newcommand{\indexUntil}[1]{[#1]}

\newcommand{\Min}{\text{Min }}
\newcommand{\Max}{\text{Max }}

\newcommand{\nointerest}{\bot}


\newcommand{\defeq}{\mathrel{\raisebox{-0.3ex}{$\overset{\text{\tiny def}}{=}$}}}
\newcommand{\setWithArg}[2]{\{#1 \mid #2\}}
\newcommand{\setWithIndex}[2]{\{#1\}_{#2}}
\newcommand{\tupWithIndex}[2]{\tup{#1}_{#2}}

\newcommand{\singletonEl}{\mathord{\bullet}}
\newcommand{\singletonSet}{\mathord{\text{\usefont{U}{bbold}{m}{n}1}}}

\newcommand{\USet}{\mathtt{U}}
\newcommand{\USetOf}[1]{\USet(#1)}
\newcommand{\upperClosure}[1]{\mathord{\uparrow}#1}
\newcommand{\upperOf}[1]{\upperClosure{\set{#1}}}

\newcommand{\lowerClosure}[1]{\mathord{\downarrow}#1}
\newcommand{\lowerOf}[1]{\lowerClosure{\set{#1}}}

\newcommand{\DP}{\mathsf{DP}}
\newcommand{\dpOf}[2]{\DP\{#1, #2\}}

\newcommand{\dprb}{{\mathrm{dp}}}
\newcommand{\dprbOf}[1]{\dprb_{#1}}
\newcommand{\dprba}{\dprbOf{a}}
\newcommand{\dprbb}{\dprbOf{b}}

\newcommand{\setproduct}{\times}
\newcommand{\setproductIndex}[1]{\Pi_{#1}}
\newcommand{\posetproduct}{\times}
\newcommand{\posetproductIndex}[1]{\Pi_{#1}}

\newcommand{\setsum}{\oplus}
\newcommand{\setsumIndex}[1]{\oplus_{#1}}

\newcommand{\mapFollowing}{\mathbin{\circ}}

\newcommand{\mthen}{\fatsemi}
\newcommand{\stack}{\otimes}
\newcommand{\trace}{\text{Tr}}
\newcommand{\traceOf}[1]{\trace(#1)}

\newcommand{\union}{\vee}
\newcommand{\intersection}{\wedge}

\newcommand{\mapArr}{\to}

\newcommand{\op}{{\mathrm{op}}}
\newcommand{\eqlibrium}{{\mathrm{eq}}}

\newcommand{\subsetXP}{\subsetX_\posetP}

\newcommand{\emptySet}{\varnothing}

\newcommand{\SetA}{A}
\newcommand{\SetB}{B}
\newcommand{\SetC}{C}
\newcommand{\SetI}{I}
\newcommand{\SetM}{M}
\newcommand{\setela}{s}
\newcommand{\setelb}{t}
\newcommand{\setelc}{c}
\newcommand{\SetAOf}[1]{\SetA_{#1}}
\newcommand{\mapf}{f}
\newcommand{\mapg}{g}

\newcommand{\proj}{\text{proj}}
\newcommand{\projOf}[1]{\proj_{#1}}
\newcommand{\inj}{\text{inj}}
\newcommand{\injOf}[1]{\inj_{#1}}

\newcommand{\inffeas}{\dagger}

\newcommand{\alignedArrowDef}[7]{
\begin{alignedat}{2}
    #1 \colon #2 & #3 && #4 \\
    #5 & #6 && #7
\end{alignedat}
}
\newcommand{\defmap}[5]{\alignedArrowDef{#1}{#2}{\to}{#3}{#4}{\mapsto}{#5}}

\newcommand{\tup}[1]{\langle #1 \rangle}
\newcommand{\set}[1]{ \left\{ #1 \right\} }

\newcommand{\subsetX}{X}

\newcommand{\posetP}{P}
\newcommand{\posetQ}{Q}
\newcommand{\posetR}{R}

\newcommand{\posetleq}{\preceq}
\newcommand{\posetgeq}{\succeq}
\newcommand{\posetleqOf}[1]{\posetleq_{#1}}

\newcommand{\poselxF}{x_{\funPosetF}}
\newcommand{\poselxFof}[1]{x_{\funPosetF, #1}}
\newcommand{\poselxR}{x_{\resPosetR}}
\newcommand{\poselxRof}[1]{x_{\resPosetR, #1}}
\newcommand{\poselyR}{y_{\resPosetR}}
\newcommand{\poselxP}{x_{\posetP}}
\newcommand{\poselyP}{y_{\posetP}}
\newcommand{\poselxQ}{x_{\posetQ}}
\newcommand{\poselyQ}{y_{\posetQ}}
\newcommand{\poselxRnoRes}{x_{\posetR}}
\newcommand{\poselx}{x}
\newcommand{\posely}{y}

\newcommand{\poselxPtilde}{\tilde{x}_{\posetP}}

\newcommand{\subsetAfunF}{A_{\funPosetF}}
\newcommand{\subsetBresR}{B_{\resPosetR}}

\definecolor{baiocchi}{RGB}{193,221,245}

\newcommand{\diagramD}{\mathcal{D}}
\newcommand{\cdGame}{\mathcal{G}}
\newcommand{\cdGameOf}[1]{\cdGame_{#1}}
\newcommand{\auxStrategyLeast}{\pi_{\mathsf{least}}}
\newcommand{\auxStrategyGame}{\sigma_{\mathsf{aux}}}
\newcommand{\readMap}{\mathsf{read}}
\newcommand{\readOf}[1]{\readMap(#1)}
\newcommand{\mirrorPortOf}[1]{\tilde{#1}}
\newcommand{\optDesignsOf}[1]{\mathsf{Opt}_{#1}}
\newcommand{\posetlt}{\prec}
\newcommand{\designOption}[1]{\mathsf{#1}}

\newcommand{\bestResponsesOf}[1]{\mathsf{BR}_{#1}}
\newcommand{\cardOf}[1]{\lvert #1 \rvert}
\newcommand{\lineProfilesOf}[1]{\mathcal{L}_{#1}}
\newcommand{\potentialPhi}{\Phi}
\newcommand{\potentialPhiOf}[1]{\potentialPhi_{#1}}
\newcommand{\NodesVOf}[1]{\NodesV_{#1}}
\newcommand{\boundaryPortsOf}[1]{\partial #1}
\newcommand{\catalogValsOf}[1]{\portVals^{#1}}
\newcommand{\strategyClassSetOf}[1]{\mathcal{Z}_{#1}}
\newcommand{\localOptimaOf}[1]{\impSetOf{#1}^{\star}}
\newcommand{\poselz}{z}
\newcommand{\poselzR}{z_{\resPosetR}}

\newcommand{\auxStrategyGameOf}[1]{\sigma_{\mathsf{aux}, #1}}
\newcommand{\auxStrategyOf}[1]{\pi_{\mathsf{aux}, #1}}

\newcommand{\PortsPEdgeRes}{\PortsP_{\mathrm{s}}}
\newcommand{\PortsPEdgeFun}{\PortsP_{\mathrm{t}}}
\newcommand{\realizeInterconnect}{\realize_{\Join}}

\newcommand{\valuationLt}{\mathrel{\sqsubset}}
\newcommand{\valuationLeq}{\mathrel{\sqsubseteq}}
\newcommand{\paretoPicksOf}[1]{\portValSetOf{#1}^{\star}}

\newcommand{\otherInterestPortsOf}[1]{S_{#1}}

\newcommand{\playerMarker}[2]{\tikz[baseline=(playermarker.base)]\node[player marker, #1] (playermarker) {#2};}

\newcommand{\playerGamma}{\gamma}
\newcommand{\coalitionH}{H}
\newcommand{\criterionPorts}{T}
\newcommand{\criterionFunc}{\mathsf{dir}}
\newcommand{\sharedSetK}{\mathcal{K}}
\newcommand{\markupDelta}{\delta}
\newcommand{\ownedPortsOf}[1]{C^{\circ}_{#1}}
\newcommand{\potentialPsiOf}[1]{\Psi_{#1}}

\newcommand{\ownedFunPoset}{\funPosetF_{\circ}}
\newcommand{\ownedResPoset}{\resPosetR_{\circ}}
\newcommand{\ownedProv}{\prov_{\circ}}
\newcommand{\ownedReq}{\req_{\circ}}

\newcommand{\playerDist}{d}
\newcommand{\coordRadiusOf}[1]{\rho(#1)}
\newcommand{\dprbPareto}{\dprb^{\mathsf{par}}}

\newcommand{\historyH}{h}
\newcommand{\planProfile}{\zeta}
\newcommand{\planPathOf}[2]{\actionProfile^{#1}(#2)}
\newcommand{\playerLeader}{\lambda}

\newcommand{\SetK}{K}
\newcommand{\poselyF}{y_{\funPosetF}}
\newcommand{\poselzF}{z_{\funPosetF}}

\newcommand{\diagramWithRequirementOf}[1]{\diagramD^{#1}}
\newcommand{\requirementNodeOf}[1]{\nodev_{#1}}
\newcommand{\requirementPortOf}[1]{\hat{#1}}
\newcommand{\interestValuesOf}[1]{\mathcal{Y}_{#1}}

\newcommand{\rankRelOf}[1]{\vartriangleleft_{#1}}
\newcommand{\rankLeqOf}[1]{\trianglelefteq_{#1}}
\newcommand{\potentialThetaOf}[1]{\Theta_{#1}}
\newcommand{\stageOf}[1]{\coalitionH_{#1}}
\newcommand{\playerPartition}{\mathcal{H}}
\newcommand{\demandedOf}[1]{\Delta_{#1}}
\newcommand{\deviationBound}{\Lambda}

\newcommand{\fixopt}{\text{FixOpt}}
\newcommand{\PortsPExposed}{\PortsPOfFun \setsum \PortsPOfRes}
\newcommand{\PortsPFix}{\PortsP_{\mathrm{fix}}}
\newcommand{\PortsPOpt}{\PortsP_{\mathrm{opt}}}
\newcommand{\PortsPFree}{\PortsP_{\mathrm{free}}}
\newcommand{\posetOfPort}[1]{\posetP_{#1}}
\newcommand{\subsetA}{A}

%% file: sections/intro.tex
\section{Introduction}
\label{sec:intro}

Engineered systems such as mobility networks, power systems, ports and data centers are rarely designed by a single party.
The parties can be separate organizations, such as technology companies, government agencies, insurers, system integrators and infrastructure planners.
The parties can also be the teams of one company or the groups inside one team.
The parties can also be software agents that divide a task among them, such as the agents built on large language models.
In an \glsdefhere{\gls}{uav} for deliveries, an integrator chooses the platform, suppliers choose batteries and sensors, a software firm chooses the algorithms, and a customer or a regulator states what the system must achieve.
In a mobility system, a municipality sets taxes, the prices of public transport and the number of vehicle licenses, while mobility service providers set their prices and the sizes of their fleets~\cite{zardiniGameTheoryStudy2021}.
Each of these parties decides part of the system and is interested in some quantities of the system, such as the price of its own part, the payload of the vehicle or the total cost that the customer pays.
Monotone co-design models such systems as interconnections of \glspldp, which relate the functionalities that a component provides to the resources that it requires~\cite{censi2016math, censi2022, zardini2023codesign}.
Its queries return the designs that are optimal for the system as a whole, as one designer who chooses every component and is interested only in system-level performance would find them.
The framework has been applied to robots, autonomous vehicles, mobility systems, and the design of chips for neural networks~\cite{zardiniCoDesignAutonomousSystems2021a, zardiniCoDesignEmbodiedIntelligence2021, milojevic2025codei, zardiniCoDesignEnableUserFriendly2023,du2026uncertaintyawareendtoendcodesignneural}.
When several parties design the system, the design that they reach depends on what each of them wants, and it can differ from the designs that are optimal for the system as a whole.

Predicting the designs that several parties reach is difficult for at least three reasons.
First, each party is interested in several quantities of different kinds, such as mass, energy, operating conditions and money, and more of one quantity does not make up for less of another.
The outcome of a party is therefore an element of a \glsposet, and the party may be unable to compare two designs.
Second, the parties interact through feasibility.
The choice of one party changes which choices of the others give a system that can be built and that the environment accepts, as the battery of a \gls{abk:uav} must fit the bay of the airframe and power its electronics.
Third, some quantities of the system are decided by no party, such as a sum of prices that a contract fixes or the size of a battery pack that follows from the energy that the airframe draws.
The total cost of a contract, for instance, may lie anywhere between the sum of the quoted prices and the most that the customer accepts, and the parties may disagree on where it lies.

Game theory addresses the first two difficulties.
Games with vector payoffs and with incomplete preferences give the outcomes a partial order~\cite{shapley1959vector, badeNashEquilibriumGames2005a}, and generalized Nash equilibrium problems couple the actions of the players through shared constraints~\cite{debreu1952, facchinei2007}.
These models are written one game at a time, and the feasibility of an action profile is stated by hand for each game.
Monotone co-design, in turn, states the feasibility of a system compositionally, from the \glspldp of its components, and assumes a single designer.
This gap motivates a framework in which the players, their goals and the environment are added to a co-design diagram, so that the engineering model of the system yields the game.

We introduce co-design games, which add to a co-design diagram the players who design its components, the functionalities and resources that interest each player, and a requirement that the environment places on the system.

Intuitively, a co-design diagram already holds most of a game.
Implementations of nodes list the choices that exist, edges in the diagram say which choices fit together, and functionality/resource ports of every component carry the quantities that the parties are interested in.
To complete the diagram into a game, we define a) ownership: who chooses the implementation of each node, b) interests: what each party wants, and c) environment requirements: what the environment accepts from the design.
When the implementations of the nodes leave the values of some ports open, an auxiliary player chooses those values by an openly known auxiliary strategy after the parties have chosen their actions.
In the running example, the requirement of the customer bounds the total cost that the customer accepts, while the contract fixes the total cost that the customer pays.
Every total cost between the sum of the quoted prices and that bound meets the requirement, so the auxiliary strategy decides the total cost and, with it, the revenues of the suppliers.
Reading the prices from the catalogs of the parts and sizing the battery pack to the airframe are modeling choices of the same kind, because the same implementations also allow a higher price or a larger pack.
The auxiliary strategy is therefore part of the game, and whether the parties would agree on an auxiliary strategy depends on the situation.
The engineers of each part, the manager of a project, or a regulator can then predict the designs that the parties reach under an auxiliary strategy and compare them with the designs that a single designer would choose.
With the same diagram, we can also analyze how the ownership, the interests and the auxiliary strategy change equilibrium designs.
\Cref{thm:optimal-design-equilibrium} says when the parties settle on a design that a single designer would choose.
A design whose selected system-level resource is minimal among those that the feasible designs attain is an equilibrium when each player who can change its own action at the design and still meet the requirement minimizes that resource and gains nothing else at the same resource.

The model has six features, and each of them comes from a construct of the paper.
First, the decisions of the players depend on one another through the interconnections of the diagram.
An edge between two components that different players design lets the choice of one player change which choices of the other give a system that can be built, as the admitted port valuations of \cref{def:admitted-valuations} state.
Second, the players describe their parts of the system in one language, the language of \glspldp, whatever their domains.
An airframe, a battery, a perception system and a sum of prices that a contract fixes are nodes of one diagram.
\Cref{ownership-careness} records the actions and the interests of every player as parts of that diagram, so the decisions and the goals of all the players are explicit and can be analyzed together.
The environment states its requirement in the same language, as a \glsdp in \cref{def:environment-requirement}, and a player with an interest against the direction of the query states it through the mirrored port of \cref{def:mirrored-port}.
Third, a party of any domain can read and analyze the model through the quantities that it knows.
When each implementation has one operating point, we pick the auxiliary strategy that takes the single operating point of the implementation, which meets every requirement that the action profile can meet.
Whether an action profile satisfies the requirement then takes one test of the order per edge and one test of the requirement, by \cref{prop:enumeration} in the appendix.
An auxiliary strategy can also be computed one component at a time from the demands that the edges bring, as the pack sized to the airframe of the running example shows.
\Cref{sec:computation-strategies} gives the general construction.
The requirement that the rest of the system induces on a component is stated in the ports of that component alone.
The team of the component can therefore check its part of an equilibrium against this specification, under the conditions of \cref{sec:restriction-composition-equilibria}.
Fourth, a player can pursue several objectives at once.
A player can be interested in any set of ports, and its outcomes form the product of the \glsplposet of these ports, so the player compares two designs without weights on its objectives and may be unable to rank them.
Fifth, the players cooperate and compete at once.
An action profile whose system cannot be built or is rejected by the environment gives every player the least outcome, so all the players need a design that meets the environment requirement, while their interests may conflict.
In the running example, when the customer pays each part at cost, two suppliers compete for the part of the price that the requirement of the customer leaves above the cheapest \glsuav, and the requirement holds their prices down.
Finally, the model is modular and compositional.
A co-design game keeps the interface of a diagram and hides its internal ports, and co-design games compose in series, in parallel and in feedback.
The co-design game of a diagram is the interconnection of the co-design games of its nodes, so a system can be modeled one component at a time.

\subsection{Related work}
\label{sec:intro-related-work}

This work lies at the intersection of compositional system design, games with partially ordered outcomes and coupled constraints, compositional game theory, and game-theoretic models of the design process.
It also relates to systems of agents built on large language models, whose design processes it offers to model.

\subsubsection{Monotone co-design}

The systems on which society relies, such as mobility networks and power systems, consist of many components from different disciplines, and the best choice for one component depends on the choices for the others.
Such a system also serves several stakeholders, who judge it by quantities of different kinds, such as cost, quality of service and emissions.
Designing each component on its own, for a specification that is fixed in advance, misses these dependencies and hides the trade-offs between these quantities.
Monotone co-design addresses the design of such a system as a whole.
The theory describes a component by a \glsdp, an upper set of pairs of functionality and resource, and composes \glspldp in series, in parallel and in feedback~\cite{censi2016math, zardini2023codesign, censi2022}.
Its queries compute the Pareto front of the resources that provide given functionalities, and its implementations record the design choices by which a resource provides a functionality.
The framework has been extended to interval uncertainty~\cite{censi2017uncertainty}, to parametric uncertainty~\cite{huangComposableParametricUncertainty2025a}, and to distributional uncertainty with adaptive decisions~\cite{huangDistributionalUncertaintyAdaptive2026a}.
Recent work isolates linear design problems, a class that admits exact and scalable computation and whose queries reduce exactly to multi-objective linear programs~\cite{cai2026}.
Other recent work identifies the non-dominated trade-offs of a co-design problem online from few expensive evaluations~\cite{alharbi2026} and describes the first-order variations of a design problem around an operating point~\cite{bonomi2026}.
In all of these works, one designer chooses every implementation.
We keep the \glspldp, their compositions and their queries, and we let several players choose the implementations.

\subsubsection{Games with partially ordered outcomes and coupled constraints}
Games with vector payoffs and their Pareto equilibria go back to Shapley~\cite{shapley1959vector}, and multiobjective games have been studied for the existence and the computation of their equilibria~\cite{borm1988pareto, yu1998pareto, voorneveld2000ideal, feinstein2024nash}.
Preferences that are incomplete~\cite{aumann1962, shafer1975, badeNashEquilibriumGames2005a}, ordered~\cite{rozenGamesOrderedOutcomes2018} or prioritized~\cite{zanardi2022posetal, leeYouCantAlways2025} lead to the same notion of equilibrium in a partial order, which our outcomes in posets follow.
Posetal games order the metrics of each player by a partial order of priorities, and give conditions under which a posetal game with finite action sets has a pure Nash equilibrium, through a potential with values in a \glsposet~\cite{zanardi2022posetal}.
The preferences of the agents of a posetal game can be derived from legal guidelines~\cite{lercher2026auditable}.
The Nash equilibrium of the design game from a diagram is the weak Nash equilibrium of posetal games, read in a \glsposet of outcomes.
Strong equilibria~\cite{aumannAcceptablePointsGeneral1959} let groups of players deviate together, and the extension of the design game in \cref{sec:coalitions} characterizes them when they are infeasible or when the players share one interest.
The extension also gives conditions under which a feasible strong equilibrium exists.
Generalized Nash equilibrium problems let the action of a player restrict the actions of the others through shared constraints~\cite{debreu1952, rosen1965, harker1991, facchinei2007, facchinei2010vi, kulkarni2012variational}.
For a fixed environment requirement, the design game from a co-design diagram is a game of this kind, with outcomes in posets and with the edges and the requirement as shared constraints.
Conversely, every finite generalized Nash equilibrium problem with shared constraints gives a design game whose feasible Nash equilibria are its generalized Nash equilibria, by \cref{lem:universality}.
The game differs from a generalized Nash equilibrium problem in two respects.
First, an action profile that violates the constraints stays in the game and gives every player the least outcome, so an infeasible action profile that no single player can repair is an equilibrium.
Second, the constraints and the outcomes are not written for the game at hand, and they follow from the \glspldp of the components and from the interests of the players.
Potential games~\cite{monderer1996} and games with strategic complementarities~\cite{milgrom1990, vives1990, zhou1994} give results on the existence and the computation of equilibria.
We state when the outcomes of the players form a potential with values in a \glsposet, and give a potential from the ports that each player owns and a potential from the way each player ranks its own actions.
Kukushkin takes a potential to be an irreflexive and transitive relation on the action profiles that contains every deviation of one player to an action that the player strictly prefers~\cite{kukushkinPotentialGamesPurely1999}.
Park studies potential games in which the players may have incomplete preferences~\cite{parkPotentialGamesIncomplete2015}.
In a generalized best-response potential game, the Nash equilibria stay the same when the preference of each player is replaced by the smallest generalized best-response potential relation or by a completion of it~\cite[Theorem~2]{parkPotentialGamesIncomplete2015}.
Outcomes in a \glsposet give a player such an incomplete preference whenever two of its outcomes are incomparable.
For real-valued potentials, Voorneveld shows that an action profile at which no deviation of one player raises a generalized ordinal potential is a Nash equilibrium~\cite{voorneveldEquilibriaApproximateEquilibria1997}.
Voorneveld also gives conditions under which such potential games with infinite sets of strategies have equilibria or approximate equilibria.

\subsubsection{Compositional game theory}
Open games compose games in sequence and in parallel, and their interfaces pass outcomes backward~\cite{ghani2018, hedges2018lenses}, with applications to games on networks~\cite{dilavoreCompositionalModellingNetwork2021}.
Open games over directed-complete partial orders form a compact closed category, so their diagrams may contain loops, and the play of a loop is the least fixed point of the strategies around it~\cite{hedgesGameSemanticsGame2023}.
In open games with agency, the arena of a game is composed first, and the selection functions of the players are attached to it last~\cite{capucciTranslatingExtensiveForm2022}, as \cref{ownership-careness} attaches the players and their interests to a co-design diagram.
In open games, the wires of a diagram carry observations and moves forward, and utilities backward.
In a co-design game, the wires carry functionalities and resources, an edge imposes a feasibility constraint between two components, and the auxiliary player fixes the values that the actions of the players leave open.
The consistency principle of Peleg and Tijs~\cite{pelegConsistencyPrincipleGames1996} characterizes the Nash equilibrium by its behavior on reduced games, in which the actions of some players are fixed.
Our restriction and composition of equilibria are statements of this kind.
In a co-design game, the reduced game of a component is again a co-design game, which meets the rest of the system through a requirement on the ports of the component.
\Cref{rem:requirements-and-contexts} compares this requirement with the context in which a component of an open game is played.

\subsubsection{Games and contracts in the design process}
Game theory has modeled the interactions between the disciplines of a design team, in which each discipline controls some design variables and the equilibrium of their decisions differs from the joint optimum~\cite{lewis1997game, lewis1998collaborative, chanron2005stability}.
Principal-agent models describe a systems engineer who passes requirements and payments down to the engineers of the subsystems~\cite{safarkhaniTheorySystemsEngineering2020, vermillionInvestigationRequirementObjective2020}.
Collective systems design studies the choice between independent and federated designs of spacecraft as a game~\cite{groganStrategicRiskDominance2019}.
Multi-class Stackelberg games let leaders choose the design parameters of a networked system and followers choose its controls~\cite{barreiro-gomezMultiClassStackelbergGames2025}.

Earlier work of the authors' group models the strategic interactions among the stakeholders of mobility systems.
A municipality and mobility service providers play a Stackelberg game~\cite{zardiniGameTheoryStudy2021}, travelers compete for the resources of a multi-modal system~\cite{zardiniStrategicInteractionsMultimodal2023, zambrano2025userfriendly}, and a municipality, operators and travelers decide in a tri-level Stackelberg game~\cite{he2026hierarchical, he2026hierarchicalinteractions}.
The operators of subnetworks can cooperate through co-investment and payoff sharing~\cite{heCoinvestmentPayoffSharing, he2025coinvestmentgames} or through a mechanism of the Vickrey, Clarke and Groves type~\cite{he2025vcg}.
A municipality can pay the operators of mobility services so that a target operating point becomes the dominant choice of each operator~\cite{li2026implementation}.
The posetal games above come from the same line of work~\cite{zanardi2022posetal, lercher2026auditable}.

The works on the design process and on mobility systems build a model of the system for each study.
A co-design game obtains the feasibility of its action profiles from the \glspldp of the components.
The requirement that one part of the system induces on another then takes the place of the requirement that a systems engineer passes down.

\subsubsection{Agent swarms as multi-stakeholder design processes}
Systems of agents built on large language models give each agent a role and let the agents exchange messages to complete a task together, as when specialized agents design, code and test a piece of software~\cite{qian2024chatdev, guo2024multiagents}.
In recent reports, teams of $16$ to hundreds of such agents, which we call agent swarms, work in parallel on one code base, such as a C compiler~\cite{carlini2026compiler} or a web browser~\cite{lin2026scaling}.
In both reports, the agents coordinated poorly until the work was divided among them, in the first by giving each agent a different failing test, and in the second by letting planning agents assign tasks to worker agents.
Teams of such agents with distinct roles have also been applied to engineering design.
One team covered less than a fifth of the requirements of a water filtration system~\cite{massoudi2025agentic}, and another, guided by structured human feedback, designed a working prototype of an autonomous vessel~\cite{wang2025mechatronics}.
In the design of materials, a hierarchy of agents divides the substitution of a material into the analysis of the requirements, the generation of candidates and the assessment of their manufacturability~\cite{hage2026hierarchical}.
In another system, agents formalize published physical mechanisms of materials as category-theoretic models, propose changes of the models, and check the claims on their behavior in Lean before finite-element tests~\cite{marom2026formalgen}.
Category-theoretic models of this kind also carry the mechanisms of biological materials into engineered systems, where a new actuator arises from the composition of validated components~\cite{maromCategorytheoreticFrameworkBiological2026}.
When such agents have objectives of their own, they mostly fail or underperform in negotiations that mix cooperation and competition~\cite{abdelnabi2024negotiation}, play repeated games well when the games reward self-interest and poorly when the games require coordination~\cite{akata2025repeated}, and, except for the most capable ones, fail to sustain a common resource~\cite{piatti2024cooperate}.

A team of such agents that designs an engineered system shares the structure of a co-design game.
Each agent designs some components, the components must fit together, the system must meet the environment requirement, and each agent can be interested in quantities of its own.
A co-design game with one player per agent is therefore a candidate for a formal model of such a design process.
The equilibria of the game would describe the designs on which the agents can settle, and the composition of the game from the games of the components would follow the division of the system among the agents.

The same reading applies when the agents carry out a task that is not the design of an engineered system.
The task states what the joint work must deliver and what it may consume, such as a quality to reach within a budget of time, computation and money.
The task takes the place of the environment requirement.
Each subtask is a component that provides results to the other subtasks and requires inputs, tools and computation, and each agent chooses how to carry out the subtasks that it holds.
An infeasible equilibrium is then a joint failure that no single agent can repair, as when the results of the subtasks do not fit together and no agent can make them fit by changing how it carries out its own subtasks.
For co-design games, \cref{lem:tighter-requirement} states how the requirement itself changes these failures.
In \cref{sec:coalitions}, three facts on merged and divided parties state how the division of the decisions among the parties changes them, and \cref{thm:staged-moves} states how commitments in turn change them.
Whether these statements describe systems of such agents is a question for experiments, which the paper does not report.

\subsection{Statement of contributions}
\label{sec:intro-contributions}

The main idea of this paper is that a co-design diagram becomes a game once it states who designs each component, what each party wants, what the environment accepts and how the values that no party chooses are fixed, and that its equilibria can differ from the designs of a single designer.
Our contributions are sixfold.

First, in \cref{sec:games-from-diagrams}, we add to a co-design diagram the players and the nodes that they design, the ports that interest each player, and an auxiliary player whose auxiliary strategy fixes the values that the players leave open.
We show that the auxiliary strategy is part of the game.
Whether the players would agree on an auxiliary strategy depends on the situation, because at the same kind of node the players agree on the values for an emission and disagree on them for a price.
A player who wants more of a resource, as a supplier wants a higher price, states this interest through one additional port without changing the game.
The construction matters because the engineering model of the system then yields the game, so the parties need no separate model of their interaction.

Second, in \cref{sec:equilibria}, we define the design game under an environment requirement and a given auxiliary strategy.
We give conditions at one design under which a design that is best for a criterion, such as the least system-level resource, is or is not an equilibrium, and under which a feasible design that is not best is no equilibrium.
The conditions concern the interests of the players and the changes that one player can make at the design.
We also show which equilibria persist when the requirement changes.
These conditions tell when the methods of a single designer predict the design that several parties reach, and when they do not.

Third, in \cref{sec:computation}, we ask when co-design queries, whose solvers build the solution of a diagram from the solutions of its nodes, compute the best responses and the Nash equilibria of the game.
We give two answers, each with the auxiliary strategy under which it computes.
A player whose interests point the way that a query optimizes finds its best responses with one query.
When a single player sets each value of interest, the game has a potential, and one query over the actions of all the players returns Nash equilibria.
When some value of interest has no owner, a game can lack an equilibrium, also when the interests of every player point the way that a query optimizes.
Deciding whether a game has an equilibrium is NP-hard in general.
This matters because a query can compute under an auxiliary strategy that the parties would reject, such as the least total cost of a contract, so each answer states which game it solves.

Fourth, in \cref{sec:co-design-games-composition}, we define co-design games as the interfaces of diagrams, compose them in series, in parallel and in feedback, and give conditions under which equilibria restrict to the components and compose from them under a given auxiliary strategy.
This matters because the team of a component can then check its part of an equilibrium against a requirement on the ports of the component alone.

Fifth, in \cref{sec:case-study}, we compute the equilibria of a delivery \glsuav that four parties design for a customer, in $81$ games that differ in what the parties want.
We compare payment at cost with auxiliary strategies that pass the surplus of the customer to a supplier.
The \glsuav shows on a concrete system that the cheapest design is an equilibrium in few of these games and that the auxiliary strategy changes which designs are equilibria.

Finally, in \cref{sec:discussion}, we relax one at a time the four assumptions of the model of the earlier sections, which we call the baseline model.
We compare the equilibria under a given, some and every auxiliary strategy, let groups of players deviate together, let the players move in turn, and let the environment state several requirements.
Each extension keeps the game of the baseline model and changes one assumption, so its results show which conclusions depend on that assumption.
{}

\subsection{Organization of the paper}
\label{sec:intro-organization}

\Cref{sec:preliminaries} reviews orders, \glspldp and \glsplcdp, defines the environment requirement of a \glscdp, and describes stage 0 of the running example.
\Cref{sec:games-from-diagrams} adds players, interests, the auxiliary player with its auxiliary strategy, and the mirrored port to a co-design diagram.
\Cref{sec:equilibria} defines the design game from a diagram under an environment requirement and an auxiliary strategy, compares its equilibria with the best designs of a criterion, and studies the effect of the requirement.
\Cref{sec:computation} computes best responses and equilibria with co-design queries, each under the auxiliary strategy that it names.
\Cref{sec:co-design-games-composition} defines co-design games, relates them to diagrams, composes them, and states the restriction and the composition of equilibria.
\Cref{sec:case-study} computes the equilibria of the running example under payment at cost and compares them with those under other auxiliary strategies.
\Cref{sec:conclusion} concludes on the baseline model of these sections, and \cref{sec:discussion} treats its extensions and the open directions.
\Cref{sec:structural-design-problems} gives the structural design problems with the auxiliary strategy at their added ports, and \cref{sec:computation-strategies} gives the auxiliary strategies that the methods of computation pick.
\Cref{sec:computation-further} gives the results on computation that the two answers of \cref{sec:computation} do not need.
The theorems state the main results of the paper, and the lemmas and the corollaries state the results that support them or follow from them.
The proofs are in \cref{sec:proofs}, and each result points to the page of its proof.

%% file: sections/preliminaries.tex
\section{Mathematical preliminaries}
\label{sec:preliminaries}

This section fixes the notation for sets, orders and \glspldp that the later sections use.
We first recall sets, maps and their products, and then orders and the maps that preserve them.
We then recall the \glspldp of monotone co-design, their compositions, their implementations, their queries and the \glsplcdp that connect them in a diagram.
We end with the requirement that the environment of a system states, which the games of the later sections use.
From \cref{sec:intro-orders} on, stage 0 of the running example, a delivery \glsuav with a single designer, illustrates the definitions.

\subsection{Sets and maps}
\label{sec:sets-and-maps}

A set is a collection of distinct elements, and $\setela \in \SetA$ says that $\setela$ is an element of the set $\SetA$.
A map $\mapf \colon \SetA \mapArr \SetB$ assigns to each element $\setela$ of $\SetA$ one element $\mapf(\setela)$ of $\SetB$.
The set $\SetA$ is the domain of $\mapf$, and the set $\SetB$ is its codomain.
Given maps $\mapf \colon \SetA \mapArr \SetB$ and $\mapg \colon \SetB \mapArr \SetC$, their composite $\mapg \mapFollowing \mapf \colon \SetA \mapArr \SetC$ sends each element $\setela$ of $\SetA$ to $\mapg(\mapf(\setela))$.

\begin{definition}[Injective and surjective maps]
  \label{injective-surjective}
  A map $\mapf \colon \SetA \mapArr \SetB$ is
  \begin{itemize}[nosep]
    \item \emph{injective} if $\mapf(\setela) = \mapf(\setela')$ implies $\setela = \setela'$ for all elements $\setela$ and $\setela'$ of $\SetA$;
    \item \emph{surjective} if for every element $\setelb$ of $\SetB$ there exists an element $\setela$ of $\SetA$ with $\mapf(\setela) = \setelb$;
    \item \emph{bijective} if it is both injective and surjective.
  \end{itemize}
\end{definition}

For example, for a subset $\subsetX \subseteq \SetA$, the inclusion map $\subsetX \mapArr \SetA$ sends each element of $\subsetX$ to itself, and it is injective.
The inclusion map is surjective only when $\subsetX = \SetA$.

\subsection{Products and direct sums of sets}
\label{sec:products-direct-sums}

Let $\SetAOf{1}, \dots, \SetAOf{n}$ be sets, for some $n \in \Nats$.

\begin{definition}[Product of sets]
  \label{set-product}
  The \emph{product} of the sets $\SetAOf{1}, \dots, \SetAOf{n}$ is the set of their tuples
  \begin{equation*}
    \setproductIndex{k \in \indexUntil{n}} \SetAOf{k} = \SetAOf{1} \setproduct \cdots \setproduct \SetAOf{n} \defeq \setWithArg{\tup{\setela_1, \dots, \setela_n}}{\setela_k \in \SetAOf{k} \text{ for every } k \in \indexUntil{n}}.
  \end{equation*}
  For each $k \in \indexUntil{n}$, the \emph{projection map} onto $\SetAOf{k}$ is
  \begin{equation*}
    \defmap{\projOf{k}}{\setproductIndex{k' \in \indexUntil{n}} \SetAOf{k'}}{\SetAOf{k}}{\tup{\setela_1, \dots, \setela_n}}{\setela_k.}
  \end{equation*}
\end{definition}

Products are indexed by any finite set in the same way.
For a finite set $\SetI$ and a set $\SetAOf{i}$ for each $i \in \SetI$, the product $\setproductIndex{i \in \SetI} \SetAOf{i}$ is the set of tuples $\tupWithIndex{\setela_i}{i \in \SetI}$ with $\setela_i \in \SetAOf{i}$ for every $i \in \SetI$.
\Cref{set-product} is the case $\SetI = \indexUntil{n}$.
For $i \in \SetI$, the projection map $\projOf{i}$ sends a tuple $\tupWithIndex{\setela_{i'}}{i' \in \SetI}$ to its entry $\setela_i$.
For a subset $J \subseteq \SetI$, the projection map $\projOf{J}$ sends the same tuple to its subtuple $\tupWithIndex{\setela_i}{i \in J} \in \setproductIndex{i \in J} \SetAOf{i}$.

\begin{definition}[Direct sum of sets]
  \label{set-sum}
  The \emph{direct sum}, or \emph{disjoint union}, of the sets $\SetAOf{1}, \dots, \SetAOf{n}$ is the set of their tagged elements
  \begin{equation*}
    \setsumIndex{k \in \indexUntil{n}} \SetAOf{k}
    = \SetAOf{1} \setsum \cdots \setsum \SetAOf{n}
    \defeq \setWithArg{\tup{k, \setela}}{k \in \indexUntil{n},\ \setela \in \SetAOf{k}}.
  \end{equation*}
  For each $k \in \indexUntil{n}$, the \emph{injection map} of $\SetAOf{k}$ is
  \begin{equation*}
    \defmap{\injOf{k}}{\SetAOf{k}}{\setsumIndex{k' \in \indexUntil{n}} \SetAOf{k'}}{\setela}{\tup{k, \setela}.}
  \end{equation*}
\end{definition}

The tag $k$ of an element $\tup{k, \setela}$ records the set $\SetAOf{k}$ that $\setela$ comes from.
We use $\setela$ to denote the element $\tup{k, \setela}$ of the direct sum, when the tag $k$ is clear from the context.

Direct sums are indexed by any finite set $\SetI$ in the same way, $\setsumIndex{i \in \SetI} \SetAOf{i} \defeq \setWithArg{\tup{i, \setela}}{i \in \SetI,\ \setela \in \SetAOf{i}}$.

We identify nested products with unwrapped ones.
The sets $\SetA \setproduct (\SetB \setproduct \SetC)$, $(\SetA \setproduct \SetB) \setproduct \SetC$ and $\SetA \setproduct \SetB \setproduct \SetC$ are taken as the same set, and their elements $\tup{\setela, \tup{\setelb, \setelc}}$, $\tup{\tup{\setela, \setelb}, \setelc}$ and $\tup{\setela, \setelb, \setelc}$ as the same element.
In the same way, when a finite set $\SetI$ is the direct sum $\setsumIndex{j \in J} \SetI_j$ of finite sets, the product $\setproductIndex{j \in J} \setproductIndex{i \in \SetI_j} \SetAOf{\tup{j, i}}$ is taken as the product $\setproductIndex{i \in \SetI} \SetAOf{i}$.
This identification is necessary in \cref{def:cdp} for the products over the ports of several nodes.

\begin{definition}[Product and tuple of maps]
  \label{map-product-tuple}
  The \emph{product} of maps $\mapf \colon \SetA \mapArr \SetB$ and $\mapg \colon \SetA' \mapArr \SetB'$ is the map
  \begin{equation*}
    \defmap{\mapf \setproduct \mapg}{\SetA \setproduct \SetA'}{\SetB \setproduct \SetB'}{\tup{\setela, \setela'}}{\tup{\mapf(\setela), \mapg(\setela')}.}
  \end{equation*}
  The \emph{tuple} of maps $\mapf \colon \SetA \mapArr \SetB$ and $\mapg \colon \SetA \mapArr \SetC$ with the same domain is the map
  \begin{equation*}
    \defmap{\tup{\mapf, \mapg}}{\SetA}{\SetB \setproduct \SetC}{\setela}{\tup{\mapf(\setela), \mapg(\setela)}.}
  \end{equation*}
  Products and tuples of maps are indexed by a finite set $\SetI$ in the same way as products of sets.
  For maps $\mapf_i \colon \SetAOf{i} \mapArr \SetB_i$ with $i \in \SetI$, the product $\setproductIndex{i \in \SetI} \mapf_i$ sends $\tupWithIndex{\setela_i}{i \in \SetI}$ to $\tupWithIndex{\mapf_i(\setela_i)}{i \in \SetI}$.
  For maps $\mapf_i \colon \SetA \mapArr \SetB_i$ with $i \in \SetI$, the tuple $\tupWithIndex{\mapf_i}{i \in \SetI}$ sends $\setela$ to $\tupWithIndex{\mapf_i(\setela)}{i \in \SetI}$.
\end{definition}

\subsection{Orders}
\label{sec:intro-orders}

Orders on functionalities, resources and outcomes are the basic structure of co-design and of co-design games~\cite{davey2002}.

\begin{definition}[Posets and monotone maps]
  \label{poset}
  A \emph{\glsdefhere{\gls}{poset}} is a tuple $\tup{\posetP, \posetleqOf{\posetP}}$ of a set $\posetP$ and a \emph{partial order} $\posetleqOf{\posetP}$ on $\posetP$, which is a reflexive, transitive and antisymmetric relation.
  When the order is clear from the context, we write $\posetP$ for the \glsposet and $\posetleq$ for its order.
  A map $\mapf \colon \posetP \mapArr \posetQ$ between \glsplposet is \emph{monotone} if $\poselxP \posetleqOf{\posetP} \poselyP$ implies $\mapf(\poselxP) \posetleqOf{\posetQ} \mapf(\poselyP)$ for all elements $\poselxP$ and $\poselyP$ of $\posetP$.
\end{definition}

Intuitively, $\poselxP \posetleqOf{\posetP} \poselyP$ says that $\poselyP$ is at least as large as $\poselxP$ in the quality that $\posetP$ measures.
Unlike two real numbers, two elements of a \glsposet can be incomparable, when neither is at least as large as the other.
We write $\poselxP \posetlt \poselyP$ when $\poselxP \posetleq \poselyP$ and $\poselxP \neq \poselyP$.
A monotone map preserves the order, so a larger input gives an output that is at least as large as the output of the smaller input.

The opposite of a \glsposet $\posetP$ is the \glsposet $\posetP^\op$ with the same elements and the reversed order, in which $\poselxP \posetleqOf{\posetP^\op} \poselyP$ holds when $\poselyP \posetleqOf{\posetP} \poselxP$.
The product of \glsplposet $\posetP$ and $\posetQ$ is the \glsposet $\posetP \posetproduct \posetQ$ on the product of their sets, ordered componentwise:
\begin{equation*}
  \tup{\poselxP, \poselxQ} \posetleqOf{\posetP \posetproduct \posetQ} \tup{\poselyP, \poselyQ}
  \iff
  \poselxP \posetleqOf{\posetP} \poselyP \text{ and } \poselxQ \posetleqOf{\posetQ} \poselyQ.
\end{equation*}
In the same way, the product $\posetproductIndex{i \in \SetI} \posetP_i$ of \glsplposet $\posetP_i$ indexed by a finite set $\SetI$ has $\tupWithIndex{\poselx_i}{i \in \SetI} \posetleq \tupWithIndex{\posely_i}{i \in \SetI}$ when $\poselx_i \posetleqOf{\posetP_i} \posely_i$ for every $i \in \SetI$.
The product indexed by the empty set is the one-element \glsposet $\singletonSet \defeq \set{\singletonEl}$, whose element $\singletonEl$ is the empty tuple.
The identification of nested products in \cref{sec:products-direct-sums} preserves these orders, so nested products of \glsplposet are identified with unwrapped ones as well.

The quantities that describe the \glsuav have orders of two kinds.
Payloads, energies and prices are numbers, so any two payloads, for instance, can be compared.
The conditions in which the \glsuav can fly form its envelope, and envelopes are ordered by what they cover.
Every envelope covers flight by day, and an envelope for all conditions covers every other one.
The envelopes for flight at night and for flight in rain lie between these two, and neither covers the other, so they are incomparable.
When one \glsuav carries more and another flies in a condition that the first does not cover, the two are incomparable in payload and envelope together.
\Cref{ex:drone-codesign-orders} gives the orders and one such comparison.

\begin{example}[UAV, stage 0: orders on the ports]
  \label{ex:drone-codesign-orders}
  The \glsuav of the running example carries a payload, measured in \si{\kilogram}, and flies in an envelope of conditions.
  The payloads form the \glsposet of the nonnegative real numbers with their usual order, and so do the energies, the masses, the powers and the prices of the \glsuav.
  The envelopes form the \glsposet with $\designOption{day} \posetlt \designOption{night} \posetlt \designOption{all}$ and $\designOption{day} \posetlt \designOption{rain} \posetlt \designOption{all}$, in which $\designOption{night}$ and $\designOption{rain}$ are incomparable.
  The Hasse diagram below draws this order, with a line from each envelope up to each envelope directly above it.
  \begin{center}
    \input{figs/envelope-hasse.tikz}
  \end{center}
  In the product of the payloads and the envelopes, $\tup{1, \designOption{day}} \posetlt \tup{2, \designOption{rain}}$, while $\tup{1, \designOption{night}}$ and $\tup{2, \designOption{rain}}$ are incomparable, because the second carries more and the first flies in a condition that the second does not cover.
\end{example}

The wires of \cref{fig:drone-codesign} carry the quantities of the \glsuav with these orders.
\Cref{ex:drone-codesign-query} compares whole designs of the \glsuav by payload, envelope and total cost, in the product of their three orders with the order of the total cost reversed.

Compositions, products and tuples of monotone maps are monotone, and each case follows from the definitions in a few steps.

For the composite, let $\mapf \colon \posetP \mapArr \posetQ$ and $\mapg \colon \posetQ \mapArr \posetR$ be monotone, and let $\poselx \posetleqOf{\posetP} \posely$.
Since $\mapf$ is monotone, $\mapf(\poselx) \posetleqOf{\posetQ} \mapf(\posely)$.
Since $\mapg$ is monotone, applying it to these two elements of $\posetQ$ gives $\mapg(\mapf(\poselx)) \posetleqOf{\posetR} \mapg(\mapf(\posely))$, so $\mapg \mapFollowing \mapf$ is monotone.

For the product, let $\mapf \colon \posetP \mapArr \posetQ$ and $\mapg \colon \posetP' \mapArr \posetQ'$ be monotone, and let $\tup{\poselx, \poselx'} \posetleq \tup{\posely, \posely'}$ in $\posetP \posetproduct \posetP'$.
By the componentwise order, $\poselx \posetleqOf{\posetP} \posely$ and $\poselx' \posetleqOf{\posetP'} \posely'$.
Since $\mapf$ and $\mapg$ are monotone, $\mapf(\poselx) \posetleqOf{\posetQ} \mapf(\posely)$ and $\mapg(\poselx') \posetleqOf{\posetQ'} \mapg(\posely')$.
By the componentwise order of $\posetQ \posetproduct \posetQ'$, these two inequalities say that $\tup{\mapf(\poselx), \mapg(\poselx')} \posetleq \tup{\mapf(\posely), \mapg(\posely')}$, so $\mapf \setproduct \mapg$ is monotone.

For the tuple, let $\mapf \colon \posetP \mapArr \posetQ$ and $\mapg \colon \posetP \mapArr \posetQ'$ be monotone, and let $\poselx \posetleqOf{\posetP} \posely$.
Then $\mapf(\poselx) \posetleqOf{\posetQ} \mapf(\posely)$ and $\mapg(\poselx) \posetleqOf{\posetQ'} \mapg(\posely)$, which by the componentwise order is $\tup{\mapf(\poselx), \mapg(\poselx)} \posetleq \tup{\mapf(\posely), \mapg(\posely)}$, so $\tup{\mapf, \mapg}$ is monotone.
Products and tuples indexed by a finite set are monotone by the same steps, applied at every index.

\begin{definition}[Upper closures and upper sets]
  \label{upper-sets}
  The \emph{upper closure} of a subset $\subsetXP$ of a \glsposet $\posetP$ is the set of elements of $\posetP$ that lie above some element of $\subsetXP$,
  \begin{equation*}
    \upperClosure{\subsetXP} \defeq \setWithArg{\poselxP \in \posetP}{\poselyP \posetleqOf{\posetP} \poselxP \text{ for some } \poselyP \in \subsetXP}.
  \end{equation*}
  The subset $\subsetXP$ is an \emph{upper set} if $\upperClosure{\subsetXP} = \subsetXP$, and $\USetOf{\posetP}$ denotes the set of upper sets of $\posetP$.
  The upper closure of one element $\poselxP$ is written $\upperOf{\poselxP}$.
  \emph{Lower closures} $\lowerClosure{\subsetXP}$ and \emph{lower sets} are defined dually.
\end{definition}

Intuitively, an upper set that holds an element also holds every element above it.

\begin{definition}[Minimal elements and antichains]
  \label{antichains}
  An element $\poselxP$ of a subset $\subsetXP$ of a \glsposet $\posetP$ is \emph{minimal} in $\subsetXP$ if every element $\poselyP \in \subsetXP$ with $\poselyP \posetleq \poselxP$ equals $\poselxP$.
  The set of minimal elements of $\subsetXP$ is $\Min \subsetXP$, and \emph{maximal} elements and the set $\Max \subsetXP$ are defined dually.
  A subset of $\posetP$ is an \emph{antichain} if each two distinct elements of it are incomparable.
\end{definition}

The sets $\Min \subsetXP$ and $\Max \subsetXP$ are antichains.
The maximal elements of a set of outcomes in a product \glsposet are its Pareto-optimal elements.
An antichain thus lists trade-offs, none of which is better than another.
An upper bound of a subset of a \glsposet is an element that lies above each element of the subset.
A least upper bound is an upper bound that lies below every other upper bound.
A \glsposet is totally ordered when each two of its elements are comparable.
An upper set can lack minimal elements.
The upper set $\setWithArg{\realelx \in \Reals}{\realelx > 1}$ of the real numbers has none, so it differs from the upper closure of its minimal elements, which is empty.

\subsection{Co-design}
\label{sec:intro-co-design}

Co-design models and analyzes engineering systems whose components are heterogeneous and whose design choices are coupled~\cite{censi2016math, zardini2023codesign, censi2022}.
The basic objects of co-design are \F{functionalities} and \R{resources}, each an element of a \glsposet.
Functionality and resource are roles that a \glsposet plays at the interface of a component, which provides its \F{functionalities} and requires its \R{resources}.
A \F{functionality} provided by one component can be a \R{resource} required by another component or by the same component, as the series and trace operations of \cref{def:dp-interconnections} capture.
Components that do not interact stand side by side, as the parallel operation captures.
Two alternative designs of one component combine by union, a free choice between them.
Two sets of conditions on one component combine by intersection, which keeps what both allow.
The order reflects quality.
A larger \F{functionality} is harder to provide, and a larger \R{resource} is more useful to the component that requires it.
Functionalities and resources need not be quantities that a designer controls, such as money or computation.
A functionality or a resource can describe any aspect of performance, such as the weather in which a vehicle operates.
Because a \glsdp describes a component of any domain in the same way, a co-design diagram gives the players of \cref{sec:games-from-diagrams} one language for their parts of the system.

\begin{figure}[!t]
  \centering
  \adjustbox{max width=\linewidth}{\input{figs/drone-codesign.tikz}}
  \caption{Stage 0 of the delivery \glsuav, the \glscdp of \cref{ex:drone-codesign} with a single designer.
    An order node on a wire is an edge, and the boxes at the open ends of the wires hold the requirement of the customer of \cref{ex:drone-codesign-customer}.}
  \label{fig:drone-codesign}
\end{figure}
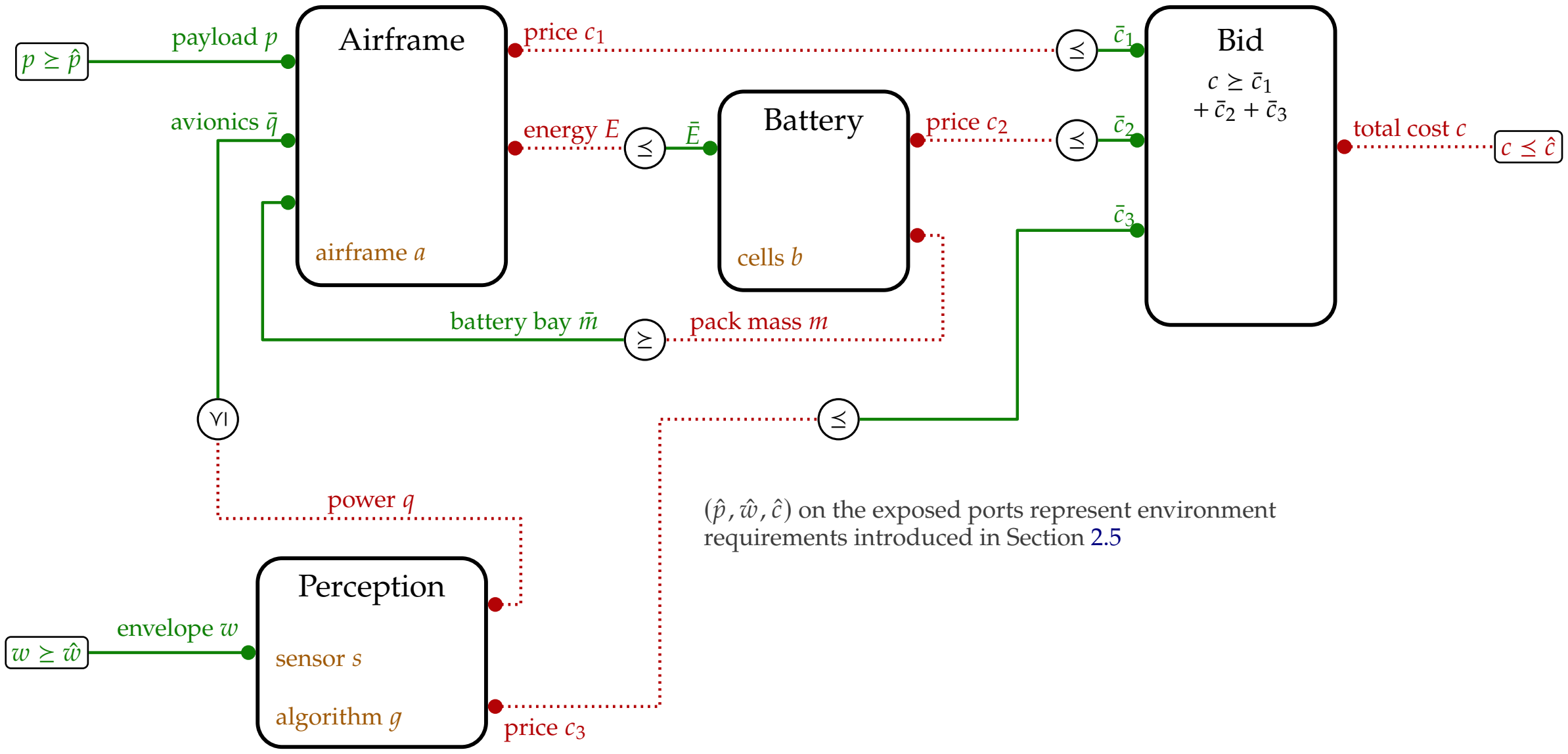

Stage 0 of the running example, in \cref{fig:drone-codesign}, describes a delivery \glsuav as a co-design diagram with a single designer.
A box is a component, a solid green wire carries a functionality that the box provides, and a dotted red wire carries a resource that the box requires.
The airframe provides the payload, the battery bay and the avionics power, and requires the energy that it consumes and its own price.
The battery provides the energy of its pack, and requires the mass and the price of the pack.
The perception node provides the envelope of conditions in which the \glsuav flies, and requires the power and the price of its kit.
The bid adds the three prices into the total cost that the customer pays.
The examples of this section introduce the \glsuav one definition at a time, and \cref{ex:drone-codesign} assembles it.

\begin{definition}[Design problems]
  \label{dp}
  Given \glsplposet $\funPosetF$ of \F{functionalities} and $\resPosetR$ of \R{resources}, a \emph{\glsdefhere{\gls}{dp}} is an upper set of $\funPosetF^\op \posetproduct \resPosetR$.
  The set of such \glspldp is $\dpOf{\funPosetF}{\resPosetR}$, ordered by inclusion, so that $\dprba \posetleq \dprbb$ when $\dprba \subseteq \dprbb$.
  A pair $\tup{\poselxF, \poselxR}$ of a functionality $\poselxF$ and a resource $\poselxR$ is \emph{feasible} for a \glsdp $\dprb$ if $\tup{\poselxF, \poselxR} \in \dprb$.
\end{definition}

The upper set condition records a design intuition.
If the resource $\poselxR$ suffices to provide the functionality $\poselxF$, then every better resource $\poselxR' \posetgeq \poselxR$ suffices to provide every worse functionality $\poselxF' \posetleq \poselxF$.
The opposite order on $\funPosetF$ and the plain order on $\resPosetR$ record that a component provides worse functionalities more easily with better resources.
A \glsdp therefore records feasibility rather than efficiency.
A design that delivers \SI{2}{\kilogram} of payload also appears as delivering \SI{1}{\kilogram} at the same cost.
The queries of \cref{mdpi-queries} recover the optimal designs.

One functionality and one resource together describe the whole \glsdp of an airframe.
The functionality is the most that the airframe provides, such as its largest payload, and the resource is the least that it requires, such as the energy that it consumes.
The airframe also carries every smaller payload, and every larger energy serves it as well.
Its \glsdp therefore holds every worse functionality together with every better resource, so it is the upper closure of a single element.
\Cref{ex:drone-codesign-airframe} gives the values for one airframe of the \glsuav.

\begin{example}[UAV, stage 0: the airframe as a design problem]
  \label{ex:drone-codesign-airframe}
  The small airframe of the \glsuav provides the payload $p = \SI{1}{\kilogram}$, the battery bay $\bar m = \SI{1.5}{\kilogram}$ and the avionics power $\bar q = \SI{20}{\watt}$, and it requires the energy $E = \SI{200}{\watthour}$ and its price $c_1 = \SI{2}{\priceUnit}$.
  Its functionalities are the triples of a payload, a bay and an avionics power, and its resources are the pairs of an energy and a price, both ordered componentwise as products of the nonnegative real numbers.
  Its \glsdp is the upper closure of $\tup{\tup{1, 1.5, 20}, \tup{200, 2}}$ in $\funPosetF^\op \posetproduct \resPosetR$.
  Functionalities and resources are thus feasible for the small airframe when the functionalities are at most the payload of \SI{1}{\kilogram}, the bay of \SI{1.5}{\kilogram} and the avionics power of \SI{20}{\watt}.
  The resources must also be at least the energy of \SI{200}{\watthour} and the price of \SI{2}{\priceUnit}.
\end{example}

The small airframe is one choice for the airframe of \cref{fig:drone-codesign}, and \cref{ex:drone-codesign-implementations} adds the large airframe as a second choice.
The following operations connect the \glsdp of a component such as the airframe with the \glspldp of other components.

\begin{definition}[Composition of design problems]
  \label{def:dp-interconnections}
  The following operations construct new \glspldp from existing ones.
  \begin{itemize}[nosep]
    \item Series: the \emph{series composition} of $\dprba \in \dpOf{\posetP}{\posetQ}$ and $\dprbb \in \dpOf{\posetQ}{\posetR}$ is
    \begin{equation*}
      \dprba \mthen \dprbb \defeq \setWithArg{\tup{\poselxP, \poselxRnoRes}}{\tup{\poselxP, \poselxQ} \in \dprba \text{ and } \tup{\poselxQ, \poselxRnoRes} \in \dprbb \text{ for some } \poselxQ \in \posetQ} \in \dpOf{\posetP}{\posetR}.
    \end{equation*}
    \item Parallel: the \emph{parallel composition} of $\dprba \in \dpOf{\posetP}{\posetQ}$ and $\dprbb \in \dpOf{\posetP'}{\posetQ'}$ is
    \begin{equation*}
      \dprba \stack \dprbb \defeq \setWithArg{\tup{\tup{\poselxP, \poselx_{\posetP'}}, \tup{\poselxQ, \poselx_{\posetQ'}}}}{\tup{\poselxP, \poselxQ} \in \dprba \text{ and } \tup{\poselx_{\posetP'}, \poselx_{\posetQ'}} \in \dprbb} \in \dpOf{\posetP \posetproduct \posetP'}{\posetQ \posetproduct \posetQ'}.
    \end{equation*}
    \item Trace: the \emph{trace}, or \emph{feedback}, of $\dprb \in \dpOf{\posetP \posetproduct \posetR}{\posetQ \posetproduct \posetR}$ is
    \begin{equation*}
      \traceOf{\dprb} \defeq \setWithArg{\tup{\poselxP, \poselxQ}}{\tup{\tup{\poselxP, \poselxRnoRes}, \tup{\poselxQ, \poselxRnoRes}} \in \dprb \text{ for some } \poselxRnoRes \in \posetR} \in \dpOf{\posetP}{\posetQ}.
    \end{equation*}
    \item Union and intersection: for $\dprba, \dprbb \in \dpOf{\posetP}{\posetQ}$, the \emph{union} of $\dprba$ and $\dprbb$ is $\dprba \union \dprbb \defeq \dprba \setUnion \dprbb$, and their \emph{intersection} $\dprba \intersection \dprbb \defeq \dprba \setIntersection \dprbb$ holds every $\tup{\poselxP, \poselxQ}$ feasible for both.
    Union and intersection extend to families of \glspldp, such as $\union \setWithIndex{\dprb_i}{i \in \SetI}$.
  \end{itemize}
\end{definition}

Each operation describes one way in which components meet, and each returns a \glsdp, so a whole system is described by the same kind of object as each of its components.

The series composition chains two components.
A pair of a functionality of $\dprba$ and a resource of $\dprbb$ is feasible when $\dprbb$, with that resource, provides some intermediate value $\poselxQ$ with which $\dprba$ provides that functionality.
In the \glsuav of \cref{fig:drone-codesign}, the energy that the airframe requires and the battery provides joins the two components in series, and so do the price of each part and the amount that the bid pays for it.

The parallel composition places two components side by side.
The functionalities and the resources of the two components are feasible together when each component makes its own functionality and resource feasible, so neither component constrains the other.
In the \glsuav, the airframe, the battery and the perception node stand side by side, and only the edges between their ports couple them.

The trace closes a loop from a resource of a component back to one of its own functionalities.
A functionality and a resource are feasible when some value of the looped wire is at once required and provided.
In the \glsuav, the airframe requires the energy of the pack, and the battery requires room for the pack in the bay of the airframe.
The airframe and the battery therefore form a loop, and whether a choice of one of them works depends on the choice of the other.

The union is a free choice between two designs of one component, and a functionality and a resource are feasible for it when one of the two designs makes them feasible together.
The two kinds of cells of the battery in \cref{ex:drone-codesign-implementations} form such a union.
A functionality and a resource are feasible for the intersection when the two together satisfy both sets of conditions.
\Cref{ex:drone-codesign-customer} writes each tier of the requirement of a customer as an intersection of bounds on one functionality and one resource, and the requirement as the union of its tiers.

Designers care about the feasible pairs of functionality and resource, and also about the design choices that realize them.
Co-design describes the design choices as \I{implementations}.

\begin{definition}[Implementations with realizations]
  \label{def:implementation-realization}
  For \glsplposet $\funPosetF$ and $\resPosetR$, a \emph{\glsdefhere{\gls}{mdpi}} is a tuple $\tup{\impSetI, \realize}$ of a set $\impSetI$ of implementations and a map $\realize \colon \impSetI \mapArr \dpOf{\funPosetF}{\resPosetR}$.
  The \emph{\glsdp induced} by $\tup{\impSetI, \realize}$ is
  \begin{equation*}
    \dprbOf{\tup{\impSetI, \realize}} \defeq \union \setWithIndex{\realize(\impi)}{\impi \in \impSetI} \in \dpOf{\funPosetF}{\resPosetR}.
  \end{equation*}
\end{definition}

The \glsdp $\realize(\impi)$ is the trade-off that the implementation $\impi$ provides.
The induced \glsdp is the free choice among the implementations.
A functionality $\poselxF$ and a resource $\poselxR$ are feasible for the induced \glsdp when $\tup{\poselxF, \poselxR} \in \realize(\impi)$ for some $\impi \in \impSetI$.
The word monotone comes from monotone co-design, since every \glsdp is monotone by definition.
For the perception node of the \glsuav, each pair of a sensor and a detection algorithm is an implementation, whose \glsdp trades the envelope against the power and the price of the kit, as \cref{ex:drone-codesign-implementations} details.

The original definition of~\cite{censi2016math} gives each implementation one functionality that it provides and one resource that it requires.

\begin{definition}[Provided and required values]
  \label{def:implementation-prov-req}
  For \glsplposet $\funPosetF$ and $\resPosetR$, a \emph{\glsdefhere{\gls}{dpi}} is a tuple $\tup{\impSetI, \prov, \req}$ of a set $\impSetI$ of implementations and maps $\prov \colon \impSetI \mapArr \funPosetF$ and $\req \colon \impSetI \mapArr \resPosetR$.
  The map $\prov$ sends each implementation to the functionality it provides, and the map $\req$ sends it to the resource it requires.
  Its \glsmdpi is $\tup{\impSetI, \realize}$ with
  \begin{equation*}
    \realize(\impi) \defeq \upperOf{\tup{\prov(\impi), \req(\impi)}} \in \dpOf{\funPosetF}{\resPosetR},
  \end{equation*}
  the upper closure in $\funPosetF^\op \posetproduct \resPosetR$ of $\tup{\prov(\impi), \req(\impi)}$.
\end{definition}

A functionality $\poselxF$ and a resource $\poselxR$ are thus feasible for an implementation $\impi$ of a \glsdpi when $\poselxF \posetleq \prov(\impi)$ and $\req(\impi) \posetleq \poselxR$.
The functionality $\prov(\impi)$ and the resource $\req(\impi)$ together form the \emph{operating point} $\tup{\prov(\impi), \req(\impi)}$ of $\impi$.
An implementation of an \glsmdpi has one operating point when its \glsdp is $\upperOf{\tup{\poselxF, \poselxR}}$ for one functionality $\poselxF$ and one resource $\poselxR$.
The two languages describe the same \glspldp.
Given an \glsmdpi $\tup{\impSetI, \realize}$, take the \glsdpi whose implementations are the triples $\tup{\impi, \poselxF, \poselxR}$ of an implementation, a functionality and a resource with $\tup{\poselxF, \poselxR} \in \realize(\impi)$, and whose maps $\prov$ and $\req$ send $\tup{\impi, \poselxF, \poselxR}$ to $\poselxF$ and to $\poselxR$.
The two induce the same \glsdp, because each $\realize(\impi)$ is the union of the upper closures of its elements.
A design choice whose \glsdp is the upper closure of several operating points, such as a battery chemistry that trades energy against weight, is one implementation of an \glsmdpi and needs one implementation per operating point in a \glsdpi.
An implementation of a \glsdpi fixes one value of every functionality and every resource, and \cref{sec:games-from-diagrams} reads the values of the ports of a diagram in this way.

\begin{table}[t]
  \centering
  \caption{The implementations of the nodes of the \glsuav of \cref{ex:drone-codesign}, with the operating point of each, in \si{\kilogram}, \si{\watthour}, \si{\watt} and \si{\priceUnit}.
    A pack of either kind of cells has one operating point for each energy $\bar E$, and the bid has one operating point for each triple of amounts.}
  \label{tab:drone-codesign}
  \footnotesize
  \begin{tabular}{@{}llll@{}}
    \toprule
    Node & Implementation & Provides & Requires \\
    \midrule
    Airframe & $\designOption{small}$ & $p = 1$, $\bar m = 1.5$, $\bar q = 20$ & $E = 200$, $c_1 = 2$ \\
    & $\designOption{large}$ & $p = 2$, $\bar m = 2.5$, $\bar q = 40$ & $E = 400$, $c_1 = 3$ \\
    Battery & $\designOption{standard}$ & $\bar E$ & $m = \bar E / 200$, $c_2 = \bar E / 200$ \\
    & $\designOption{dense}$ & $\bar E$ & $m = \bar E / 400$, $c_2 = \bar E / 100$ \\
    Perception & $\tup{\designOption{camera}, \designOption{lite}}$ & $w = \designOption{day}$ & $q = 10$, $c_3 = 1$ \\
    & $\tup{\designOption{camera}, \designOption{deep}}$ & $w = \designOption{rain}$ & $q = 30$, $c_3 = 1$ \\
    & $\tup{\designOption{lidar}, \designOption{lite}}$ & $w = \designOption{night}$ & $q = 20$, $c_3 = 3$ \\
    & $\tup{\designOption{lidar}, \designOption{deep}}$ & $w = \designOption{all}$ & $q = 40$, $c_3 = 3$ \\
    Bid & a single one & $\bar c_1$, $\bar c_2$, $\bar c_3$ & $c = \bar c_1 + \bar c_2 + \bar c_3$ \\
    \bottomrule
  \end{tabular}
\end{table}

The nodes of the \glsuav differ in how many operating points one implementation has.
An airframe has a single operating point, and so does each choice of a sensor and a detection algorithm, so the airframe and the perception node are \glspldpi.
A kind of battery cells, by contrast, comes in packs of every size, and a pack that stores more energy weighs more and costs more.
Each kind of cells is one implementation with one operating point per size, which an \glsmdpi allows and a \glsdpi does not, so the size of the pack is a value inside the \glsdp of the cells.
At the same energy, dense cells give a lighter pack and standard cells a cheaper one, so neither kind of cells is better than the other.
\Cref{ex:drone-codesign-implementations} gives the values.

\begin{example}[UAV, stage 0: implementations of the nodes]
  \label{ex:drone-codesign-implementations}
  \Cref{tab:drone-codesign} lists the implementations of the nodes of the \glsuav.
  The airframe has the implementations $\designOption{small}$ and $\designOption{large}$, and the perception node has the four pairs of a sensor in $\set{\designOption{camera}, \designOption{lidar}}$ and a detection algorithm in $\set{\designOption{lite}, \designOption{deep}}$.
  Each of these implementations has one operating point, so each of the two nodes, with its implementations and their operating points, is a \glsdpi.
  The battery has the implementations $\designOption{standard}$ and $\designOption{dense}$, the two kinds of cells.
  A pack of standard cells that stores the energy $\bar E$, in \si{\watthour}, weighs $\bar E / 200$\,\si{\kilogram} and costs $\bar E / 200$\,\si{\priceUnit}, and a pack of dense cells weighs $\bar E / 400$\,\si{\kilogram} and costs $\bar E / 100$\,\si{\priceUnit}.
  For each kind of cells, the mass and the price grow with $\bar E$, so the tuple of the two maps, which sends an energy to the mass and the price of its pack, is monotone.
  The \glsdp of each kind of cells is the upper closure of the operating points of its packs over all energies, so an implementation of the battery has one minimal operating point per energy.
  The battery is an \glsmdpi that would need one implementation per kind of cells and per energy as a \glsdpi.
  The induced \glsdp of the battery is the union of the \glspldp of the two kinds of cells, the free choice of the cells.
  At \SI{200}{\watthour}, its minimal resources are the mass and the price $\tup{1, 1}$ of the standard pack and $\tup{0.5, 2}$ of the dense pack, an antichain, since the dense pack is lighter and costs more.
\end{example}

\Cref{ex:drone-codesign} connects the four nodes as in \cref{fig:drone-codesign}, where the airframe sets the least energy that the pack must store.

\Glsplmdpi compose as \glspldp do, and an implementation of a composite is a tuple of implementations of its components.

\begin{definition}[Composition with implementations]
  \label{mdpi-compositions}
  For each binary operation $\diamond$ of \cref{def:dp-interconnections}, one of $\mthen$, $\stack$, $\union$ and $\intersection$, the \emph{composition with implementations} of two \glsplmdpi is
  \begin{equation*}
    \tup{\impSetOf{1}, \realize_1} \diamond \tup{\impSetOf{2}, \realize_2} \defeq \tup{\impSetOf{1} \setproduct \impSetOf{2},\ \tup{\impi_1, \impi_2} \mapsto \realize_1(\impi_1) \diamond \realize_2(\impi_2)}.
  \end{equation*}
  The trace lifts to $\traceOf{\tup{\impSetI, \realize}} \defeq \tup{\impSetI,\ \impi \mapsto \traceOf{\realize(\impi)}}$.
\end{definition}

Each result is again an \glsmdpi, because $\realize_1(\impi_1) \diamond \realize_2(\impi_2)$ and $\traceOf{\realize(\impi)}$ are \glspldp.
For series, parallel, trace and intersection, the \glsdp induced by a composite is the composite of the induced \glspldp, since these operations distribute over unions.
For $\union$, the same identity holds if $\impSetOf{1} \neq \emptySet$ and $\impSetOf{2} \neq \emptySet$, since each implementation in either set can then be paired with one in the other.
This product of the sets of implementations is necessary in \cref{sec:co-design-games-composition} for the composition of co-design games.

Queries formalize questions about optimal design choices.
A query fixes the values of some exposed ports, optimizes the values of others, and returns the values of the optimized ports together with the implementations that realize them with the fixed values.

\begin{definition}[Queries with implementations]
  \label{mdpi-queries}
  \label{mdpi-queries-fix-any-opt-any}
  Let $\tup{\impSetI, \realize}$ be an \glsmdpi whose \glsplposet are the products $\funPosetF = \posetproductIndex{\portp \in \PortsPOfFun} \funPosetFof{\portp}$ and $\resPosetR = \posetproductIndex{\portq \in \PortsPOfRes} \resPosetRof{\portq}$ over its exposed ports.
  The \glsposet $\posetOfPort{\portp}$ of a port $\portp \in \PortsPExposed$ is $\funPosetFof{\portp}$ for a functionality port and $\resPosetRof{\portp}$ for a resource port.
  For disjoint sets $\PortsPFix$ and $\PortsPOpt$ of exposed ports, the \emph{query} that fixes the ports $\PortsPFix$ and optimizes the ports $\PortsPOpt$ sends a set $\subsetA \subseteq \setproductIndex{\portp \in \PortsPFix} \posetOfPort{\portp}$ of required values to pairs of values of the ports $\PortsPOpt$ and implementations.
  Values of the ports $\PortsPOpt$ and an implementation lie in the result when the implementation realizes these values together with every required value.
  Formally, with the other exposed ports $\PortsPFree \defeq (\PortsPExposed) \setminus (\PortsPFix \setUnion \PortsPOpt)$,
  \begin{multline*}
    \fixopt^{\PortsPFix, \PortsPOpt}_{\tup{\impSetI, \realize}}(\subsetA) \defeq \Bigl\{ \tup{\posely, \impi} \in \setproductIndex{\portp \in \PortsPOpt} \posetOfPort{\portp} \setproduct \impSetI \Bigm| \text{some } \poselz \in \setproductIndex{\portp \in \PortsPFree} \posetOfPort{\portp} \\
    \text{has } \tup{\poselx, \posely, \poselz} \in \realize(\impi) \text{ for every } \poselx \in \subsetA \Bigr\},
  \end{multline*}
  where the tuple $\tup{\poselx, \posely, \poselz}$ of values of all the exposed ports is read as an element of $\funPosetF \setproduct \resPosetR$ by the identification of nested products of \cref{sec:products-direct-sums}.
\end{definition}
{}
An \glsmdpi whose \glsplposet are not given as products has one functionality port, with the \glsposet $\funPosetF$, and one resource port, with the \glsposet $\resPosetR$, so the definition applies to every \glsmdpi.
The query returns all the feasible values of the optimized ports with all the implementations that realize them, and its optima lie in the direction of feasibility.
The optima have the least values at the optimized resource ports, since a feasible value of a resource stays feasible when it grows.
The optima have the greatest values at the optimized functionality ports, since a feasible value of a functionality stays feasible when it shrinks.
The values of the other ports $\PortsPFree$ stay free and drop out of the result, and the same values of these ports serve every required value.
On the \glsuav, a query that optimizes the envelope maximizes it, as \cref{ex:drone-requirement-node} shows.

When $\PortsPFix = \PortsPOfFun$ and $\PortsPOpt = \PortsPOfRes$, the set $\PortsPFree$ is empty, and the query fixes the functionalities and minimizes the resources.
Co-design calls this query $\fixfunminres$~\cite{censi2016math}, and it sends a set $\subsetAfunF \subseteq \funPosetF$ of required functionalities to
\begin{align*}
  \fixfunminres_{\tup{\impSetI, \realize}}(\subsetAfunF) &\defeq \fixopt^{\PortsPOfFun, \PortsPOfRes}_{\tup{\impSetI, \realize}}(\subsetAfunF) \\
  &= \setWithArg{\tup{\poselxR, \impi} \in \resPosetR \setproduct \impSetI}{\tup{\poselxF, \poselxR} \in \realize(\impi) \text{ for every } \poselxF \in \subsetAfunF}.
\end{align*}
{}

Every query of \cref{mdpi-queries} is a query $\fixfunminres$ followed by a projection, once the fixed ports are read as functionalities and the other exposed ports as resources, as \cref{sec:query-reduction} shows.

Designers care about the optima of the query, which are the minimal returned values with the implementations that realize them.
Minimality is taken in the order that keeps the order of each optimized resource port and reverses the order of each optimized functionality port.
A set of feasible values can differ from the upper closure of its minimal elements, as the example after \cref{antichains} shows, so the query returns all the feasible values with their implementations, and the optima are read from them.

\begin{definition}[Co-design problems (CDPs)]
  \label{def:cdp}
  A \emph{\glsdefhere{\gls}{cdp}} is a tuple $\tup{\NodesV, \EdgesE, \funPosetF, \resPosetR}$ with:
  \begin{itemize}[nosep]
    \item $\NodesV$, a finite set of nodes.
    Distinct nodes may carry the same \glsdp.
    Each node $\nodev \in \NodesV$ carries a \glsdp with functionality \glsposet $\funPosetFof{\nodev,1} \posetproduct \cdots \posetproduct \funPosetFof{\nodev,n_\nodev}$ and resource \glsposet $\resPosetRof{\nodev,1} \posetproduct \cdots \posetproduct \resPosetRof{\nodev,m_\nodev}$.
    The pair $\tup{\nodev, k}$ with $k \in \indexUntil{n_\nodev}$ is the \emph{$k$-th functionality port} of $\nodev$, and the pair $\tup{\nodev, l}$ with $l \in \indexUntil{m_\nodev}$ is the \emph{$l$-th resource port} of $\nodev$.
    We treat the functionality and resource ports as disjoint copies of their node-index pairs and write
    \begin{align*}
      \PortsPOfFunAll &\defeq \setWithArg{\tup{\nodev, k}}{\nodev \in \NodesV, k \in \indexUntil{n_\nodev}} \quad \text{and} \\
      \PortsPOfResAll &\defeq \setWithArg{\tup{\nodev, l}}{\nodev \in \NodesV, l \in \indexUntil{m_\nodev}}.
    \end{align*}
    Each port carries the \glsposet associated with it, denoted by $\funPosetFof{\tup{\nodev, k}} \defeq \funPosetFof{\nodev, k}$ and $\resPosetRof{\tup{\nodev, l}} \defeq \resPosetRof{\nodev, l}$.
    \item $\EdgesE \subseteq \PortsPOfResAll \setproduct \PortsPOfFunAll$, a set of \emph{edges}.
    Each edge $\edgee = \tup{\portq, \portp} \in \EdgesE$ satisfies $\resPosetRof{\portq} = \funPosetFof{\portp}$ and connects the resource port $\portq$ to the functionality port $\portp$.
    For $\portq = \tup{\nodev_1, l}$ and $\portp = \tup{\nodev_2, k}$, the edge connects the $l$-th resource of node $\nodev_1$ to the $k$-th functionality of node $\nodev_2$, representing the constraint that the $l$-th resource of $\nodev_1$ cannot exceed the $k$-th functionality provided at $\nodev_2$.
    \item $\funPosetF \defeq \posetproductIndex{\portp \in \PortsPOfFun} \funPosetFof{\portp}$ for a subset $\PortsPOfFun \subseteq \PortsPOfFunAll$ of functionality ports, the \emph{system-level functionality \glsposet}.
    \item $\resPosetR \defeq \posetproductIndex{\portq \in \PortsPOfRes} \resPosetRof{\portq}$ for a subset $\PortsPOfRes \subseteq \PortsPOfResAll$ of resource ports, the \emph{system-level resource \glsposet}.
  \end{itemize}
\end{definition}

The ports of $\PortsPOfFun$ and of $\PortsPOfRes$ are the exposed ports of the \glscdp, through which the system meets its environment, and the other ports are internal.
By the identification of nested products of \cref{sec:products-direct-sums}, the product over the nodes $\nodev \in \NodesV$ of their functionalities $\setproductIndex{k \in \indexUntil{n_\nodev}} \funPosetFof{\nodev, k}$ is taken as the product $\setproductIndex{\portp \in \PortsPOfFunAll} \funPosetFof{\portp}$ over all the functionality ports, and the same holds for the resources.
In words, a \glscdp is a diagram of boxes and wires such as \cref{fig:drone-codesign}, in which each node is a box, each edge is a wire through an order node, and each exposed port is a wire with an open end.

\begin{figure}[!t]
  \centering
  \adjustbox{max width=\linewidth}{\input{figs/order-nodes.tikz}}
  \caption{An order node in place of the edges and of the exposure of a port, for a resource port $\portq$ at the top and a functionality port $\portp$ at the bottom, where every port has the \glsposet $\posetP$.
    A circle on a wire is an edge, as in \cref{fig:drone-codesign}.
    On the left, the port lies on two edges and is exposed.
    On the right, the tall box is the order node that takes the place of the two edges and of the exposure, and its port $\check{\portq}$ or $\check{\portp}$ is exposed in place of $\portq$ or $\portp$.
    Every port on the right then lies on at most one edge, and no exposed port lies on an edge.
    In each case, the values at the ports that respect the nodes and the edges of the diagram with the order node restrict to exactly those of the diagram without it.}
  \label{fig:order-nodes}
\end{figure}
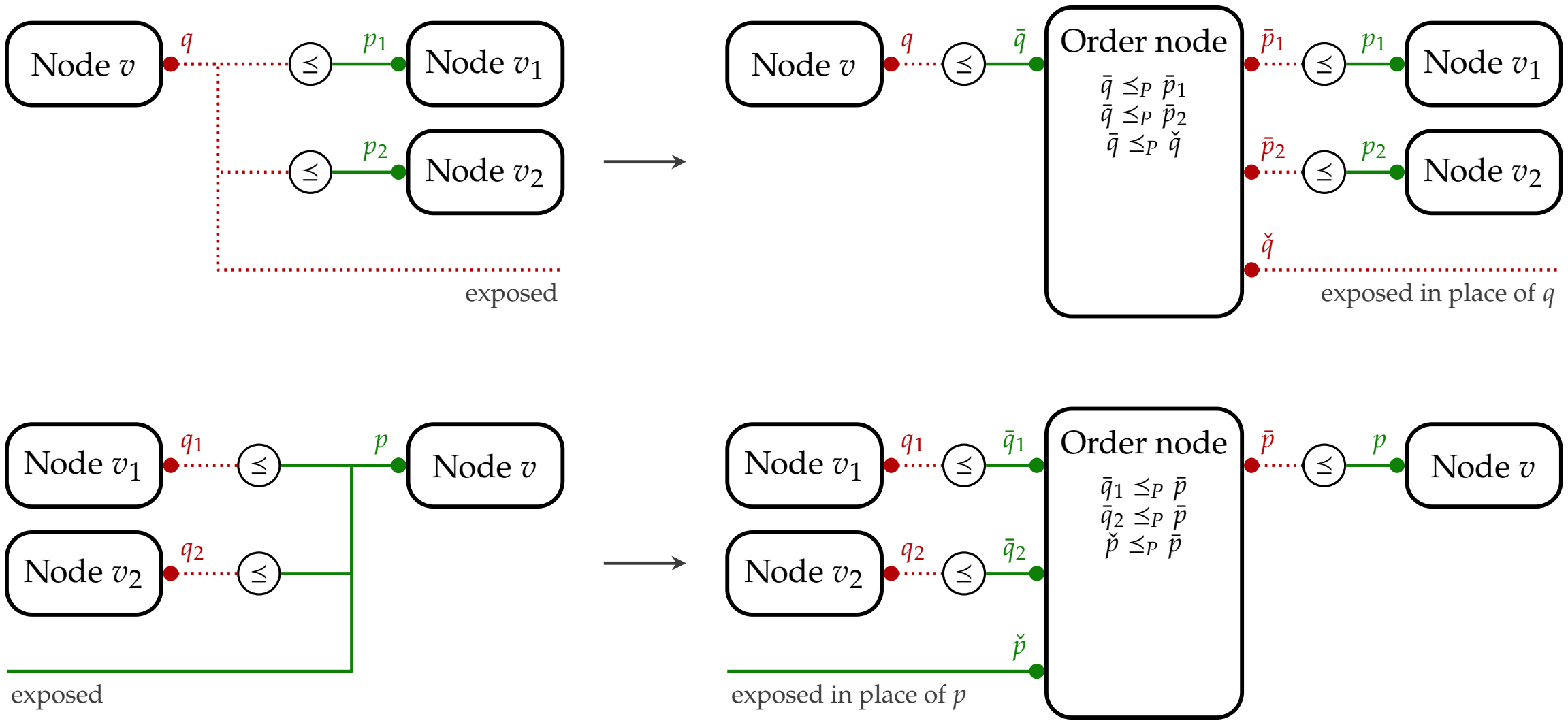

\begin{remark}\label{multiple-connections-exposure}
  One port, $\portq \in \PortsPOfResAll$ or $\portp \in \PortsPOfFunAll$, can be connected to multiple other ports or not connected to any other port.
  A port can also be both connected to other ports and exposed to the environment.
  A query can fix or optimize the value of such a port while its edges bound that value.
  An order node with a single implementation can take the place of the edges and of the exposure of such a port, as \cref{fig:order-nodes} shows, and the values that the other ports can take stay the same.
  \Cref{sec:structural-design-problems} gives the construction.
\end{remark}

A functionality with the \glsposet $\posetP$ of a \glsdp is a resource with the \glsposet $\posetP^\op$, and a resource with $\posetP$ is a functionality with $\posetP^\op$, since the opposite of a product of \glsplposet is the product of their opposites.
A port that lies on no edge can therefore change its role directly.
A port on an edge cannot change its role alone, and \cref{sec:structural-design-problems} gives two ways.
Either every port that a path of edges joins to it changes its role as well, or a node with a single implementation, added to the diagram, gives it a port with the other role and the opposite \glsposet.
\Cref{sec:structural-design-problems} also fixes the auxiliary strategy of \cref{sec:games-from-diagrams} at the ports of the order nodes and of the added nodes.

The components of the \glsuav limit one another through the edges between them.
The pack must store the energy that the airframe needs and fit the bay of the airframe, and the airframe must supply the power of the perception kit.
A design, which is a choice of an airframe, cells, a sensor and an algorithm, can be built when some values at the ports respect this choice and every edge.
Of the $16$ designs, $12$ can be built, and the other $4$ combine the small airframe with the deep algorithm, which draws more power than this airframe supplies.
The cheapest of the $12$ combines the small airframe, standard cells, the camera and the lite algorithm, with a pack that stores exactly the energy of the airframe.
\Cref{ex:drone-codesign} gives the edges and the values.

\begin{example}[UAV, stage 0: a co-design problem with one designer]
  \label{ex:drone-codesign}
  Stage 0 of the \glsuav, in \cref{fig:drone-codesign}, is a \glscdp with four nodes, the airframe, the battery, the perception node and the bid.
  The edges $E \posetleq \bar E$ and $m \posetleq \bar m$ form the loop of the airframe and the battery, since the airframe draws its energy from the pack and carries the pack in its bay.
  The edge $q \posetleq \bar q$ powers the kit of the perception node from the avionics of the airframe.
  The bid provides the amounts $\bar c_1$, $\bar c_2$ and $\bar c_3$ along the edges $c_i \posetleq \bar c_i$ for $i \in \set{1, 2, 3}$, and requires the total cost $c \posetgeq \bar c_1 + \bar c_2 + \bar c_3$.
  The bid has a single implementation, so it leaves no choice to the designer, and it makes the sum of the prices a port of the diagram.
  The exposed functionalities are the payload $p$ and the envelope $w$, and the exposed resource is the total cost $c$.
  A single designer chooses the implementations of all the nodes, so an implementation of the \glsuav, which we also call a design, is a tuple of an airframe, cells, a sensor and an algorithm, and the \glsuav has $16$ designs.
  At $4$ of them, no values at the ports respect both the implementations and the edges, because the deep algorithm draws $30$ or \SI{40}{\watt} and the small airframe supplies \SI{20}{\watt}.
  At each of the other $12$, the values with the least total cost take the pack that stores exactly the energy of the airframe, and set the total cost to the sum of the three prices.
  The cheapest \glsuav $\tup{\designOption{small}, \designOption{standard}, \designOption{camera}, \designOption{lite}}$ stores \SI{200}{\watthour} in a pack of \SI{1}{\kilogram}, which fits the bay of \SI{1.5}{\kilogram}, and costs $2 + 1 + 1 = \SI{4}{\priceUnit}$.
\end{example}

\Cref{ex:drone-codesign-query} asks which of the $12$ designs a single designer should choose.
In \cref{sec:games-from-diagrams}, several designers share the choices at the nodes.

A query on a \glscdp, in the sense of \cref{mdpi-queries}, chooses the implementations of all the nodes at once.
The query returns values at the optimized exposed ports alone, and leaves open the values at the free exposed ports and at the internal ports.
\Cref{def:admitted-valuations} calls a choice of a value at every port of a diagram a port valuation.
In the games of \cref{sec:games-from-diagrams}, an auxiliary strategy makes this choice.
For required values, the values of the optima form an antichain.
Finding these values is a multi-objective problem~\cite{censi2022, zardini2023codesign, alharbi2026, cai2026, bonomi2026, riess2026quantale} that is in general nonconvex, nondifferentiable and not defined on a continuous space~\cite{censi2016math}.
The solution of a \glsdp is the map that sends a functionality to the antichain of its minimal resources.
Censi shows that the solution of a \glscdp is built from the solutions of its nodes along the series, parallel and feedback compositions of \cref{def:dp-interconnections}~\cite{censi2016math}.
When \glsplposet are complete partial orders and the solutions of the nodes are Scott continuous, the solution of the feedback connection is the least fixed point of a monotone map on antichains and can be computed by Kleene's fixed point algorithm.
The number of iterations is bounded by the height of the \glsposet of antichains of the resources on the edges that a feedback arc set of the diagram cuts~\cite{censi2016math, censi2022, zardini2023codesign}.
The cost of the computation therefore depends on how strongly the nodes depend on one another.
\Cref{sec:computation} computes the best responses and the equilibria of games with co-design queries.
A player who wants the cheapest system finds its best responses by a query over its own actions.
When a single player sets each value in which some player is interested, one query over the actions of all the players returns Nash equilibria.
Under stronger conditions on the diagram, each player solves one query on the nodes that it designs.

For the \glsuav, a query answers how much a required payload and envelope cost at least.
A payload of \SI{2}{\kilogram} with flight at night costs twice as much as a payload of \SI{1}{\kilogram} with flight by day.
When the query instead requires nothing and optimizes the payload, the envelope and the total cost together, its optima are four designs.
None of the four is at least as good as another in all three, so the designer chooses among them by the requirement at hand.
All four have standard cells, since the standard pack fits the bay of each airframe, and dense cells cost more and improve neither the payload nor the envelope.
\Cref{ex:drone-codesign-query} gives the least total costs and the values of the four designs.

\begin{example}[UAV, stage 0: the query]
  \label{ex:drone-codesign-query}
  On the \glsuav, the query that fixes the payload and the envelope and optimizes the total cost asks for the least total cost at which the designer reaches a required payload and envelope.
  For a payload of \SI{1}{\kilogram} and the envelope $\designOption{day}$, the optima have the total cost \SI{4}{\priceUnit}, which the cheapest \glsuav alone reaches.
  For a payload of \SI{2}{\kilogram} and the envelope $\designOption{night}$, the least total cost is \SI{8}{\priceUnit}, which the large airframe with standard cells and the LiDAR reaches with either algorithm.
  Over the $12$ designs, $4$ are Pareto-optimal in a larger payload, a larger envelope and a smaller total cost, with the values $\tup{1, \designOption{day}, 4}$, $\tup{1, \designOption{night}, 6}$, $\tup{2, \designOption{rain}, 6}$ and $\tup{2, \designOption{all}, 8}$ of the three.
  The optima of the query that fixes no port and optimizes the payload, the envelope and the total cost are these four designs with their values.
  No two of these values can be ranked, so they form an antichain.
  None of the four designs has dense cells.
  Each design with dense cells has the same payload and envelope as the same design with standard cells, at a larger total cost.
\end{example}

On the \glsuav, the query that fixes the payload and the envelope is the query $\fixfunminres$, since these two are the exposed functionalities and the total cost is the only exposed resource.
In \cref{sec:environment-requirements}, a customer states which combinations of payload, envelope and total cost it accepts, and \cref{ex:drone-codesign-customer} gives the number of the same $12$ designs that it accepts in each tier.

\subsection{Environment requirements}
\label{sec:environment-requirements}

A \glsdp in $\dpOf{\funPosetF}{\resPosetR}$ is commonly read as a set of feasible pairs of functionality and resource.
The \glsdp contains $\tup{\poselxF, \poselxR}$ when the functionality $\poselxF$ can be provided with the resource $\poselxR$, and then every functionality below $\poselxF$ is feasible with every resource above $\poselxR$.
The environment of a system, such as a customer or a regulator, states what it accepts in the same language, read in the opposite direction.

\begin{definition}[Environment requirement]
  \label{def:environment-requirement}
  Let $\tup{\NodesV, \EdgesE, \funPosetF, \resPosetR}$ be a \glscdp with the system-level functionality \glsposet $\funPosetF$ and the system-level resource \glsposet $\resPosetR$.
  An \emph{environment requirement} of the \glscdp is a \glsdp $\dprb \in \dpOf{\resPosetR}{\funPosetF}$.
  The requirement $\dprb$ \emph{accepts} a pair $\tup{\poselxF, \poselxR} \in \funPosetF \setproduct \resPosetR$ of a system-level functionality and a system-level resource when $\tup{\poselxR, \poselxF} \in \dprb$.
\end{definition}

In words, the requirement lists the combinations of what the system provides and what it costs that the environment accepts.
Since $\dprb$ is an upper set of $\resPosetR^\op \posetproduct \funPosetF$, a requirement that accepts providing $\poselxF$ while requiring $\poselxR$ also accepts every functionality above $\poselxF$ together with every resource below $\poselxR$.
Formally, $\dprb$ is a \glsdp that provides $\resPosetR$ and requires $\funPosetF$, and only the reading differs.
The requirement can thus be drawn as one more node, whose functionality ports receive the exposed resources of the system along edges and whose resource ports feed the exposed functionalities of the system along edges.
Values at the ports that respect these edges and the node of the requirement ensure that the requirement accepts the exposed values of the system, because $\dprb$ is an upper set.
The environment is thus expressed in the language of \glspldp as well.
\Cref{def:requirement-node} draws the requirement of a game of \cref{sec:games-from-diagrams} as a node of its diagram, and the text after it treats a node that covers only some exposed ports.

An environment requirement states the query of \cref{mdpi-queries} that fixes the functionalities at one required value and minimizes the resources.
For $\poselxF \in \funPosetF$, the requirement $\resPosetR \setproduct \upperOf{\poselxF}$ accepts every resource together with every functionality above $\poselxF$.
For an \glsmdpi $\tup{\impSetI, \realize}$ on these \glsplposet, the requirement accepts the resource $\poselxR$ with some functionality that is feasible with $\poselxR$ for $\realize(\impi)$ exactly when $\tup{\poselxR, \impi} \in \fixopt^{\PortsPOfFun, \PortsPOfRes}_{\tup{\impSetI, \realize}}(\set{\poselxF})$, because $\realize(\impi)$ is an upper set.
A lower set $\subsetBresR$ of $\resPosetR$ is an upper set of $\resPosetR^\op$, so $\subsetBresR \setproduct \upperOf{\poselxF}$ is a requirement as well, and $\subsetBresR = \resPosetR$ gives the requirement above.
The requirement $\subsetBresR \setproduct \upperOf{\poselxF}$ accepts the resource $\poselxR$ with some functionality that is feasible with $\poselxR$ for $\realize(\impi)$ exactly when $\poselxR \in \subsetBresR$ and $\tup{\poselxR, \impi} \in \fixopt^{\PortsPOfFun, \PortsPOfRes}_{\tup{\impSetI, \realize}}(\set{\poselxF})$, so this requirement states the query for $\set{\poselxF}$ with the budget $\subsetBresR$.

A requirement can also bound the resources and accept combinations of functionality and resource that no single required functionality describes.
The customer of the \glsuav states such a requirement in two tiers.
The basic tier asks for a small payload at a small total cost, and the night tier asks for a larger payload and flight at night at a larger total cost.
A tier accepts a functionality and a resource when the two together satisfy every bound of the tier.
The requirement accepts a functionality and a resource when at least one of the two tiers accepts them together, so it allows the larger total cost only for a \glsuav that carries more and flies at night.
The customer accepts $7$ of the $12$ designs, and the cheapest \glsuav of all is one of them, because it meets the basic tier.
A single designer who minimizes the total cost therefore still chooses it.
\Cref{ex:drone-codesign-customer} gives the bounds and the number of feasible designs in each tier.

\begin{example}[UAV, stage 0: the customer]
  \label{ex:drone-codesign-customer}
  A customer accepts the \glsuav of \cref{ex:drone-codesign} in either of two tiers.
  The basic tier asks for a payload of at least \SI{1}{\kilogram} at a total cost of at most \SI{6}{\priceUnit}.
  The night tier asks for a payload of at least \SI{2}{\kilogram} and an envelope of at least $\designOption{night}$ at a total cost of at most \SI{8}{\priceUnit}.
  Each bound is a \glsdp in $\dpOf{\resPosetR}{\funPosetF}$.
  A tier accepts a functionality and a resource when the two together satisfy every bound of the tier, so the tier, as a set, is the intersection of its bounds.
  The requirement $\dprb$ of the customer is the union of the two tiers.
  Of the $12$ designs that admit values at the ports, the customer accepts $7$, of which $5$ meet the basic tier and $2$ the night tier, and rejects $5$.
  For instance, it rejects $\tup{\designOption{small}, \designOption{dense}, \designOption{lidar}, \designOption{lite}}$ at \SI{7}{\priceUnit}, above the limit of the basic tier and short of the payload of the night tier.
  The cheapest \glsuav at \SI{4}{\priceUnit} is the only feasible design at the least total cost, so a single designer who minimizes the total cost chooses it.
\end{example}

\Cref{fig:drone-codesign} draws the requirement of the customer: the three boxes at the open ends of the wires, which share one tier, together form the node of $\dprb$.
The two tiers form one requirement, and \cref{sec:discussion-several-requirements} treats several requirements, each of which a system may meet with a different functionality and resource.
For instance, the convertible \glsuav of \cref{ex:drone-several-requirements} satisfies each bound of the night tier with one of its operating points, and it does not meet the night tier, because no single operating point satisfies all the bounds.

A requirement that covers only some of the exposed ports is drawn as a node in the same way, and a query on the ports that stay exposed then ranks the designs that the requirement accepts.
On the \glsuav, the basic tier of the customer bounds the payload and the total cost, and leaves the envelope free.
The basic tier thus states a query with a budget on the total cost, and its node leaves the envelope exposed.
The query that maximizes the envelope on the new diagram returns the best envelopes among the designs of the basic tier, which are the two incomparable envelopes $\designOption{night}$ and $\designOption{rain}$.
When the total cost stays exposed and is minimized as well, the optima also include the cheapest \glsuav, which flies by day alone.
\Cref{ex:drone-requirement-node} gives the designs and their total costs.

\begin{example}[UAV, stage 0: a requirement as a node and a query with a budget]
  \label{ex:drone-requirement-node}
  The basic tier of \cref{ex:drone-codesign-customer} asks for a payload of at least \SI{1}{\kilogram} at a total cost of at most \SI{6}{\priceUnit}.
  The basic tier is the requirement $\subsetBresR \setproduct \upperOf{1}$ on the total cost and the payload alone, with the lower set $\subsetBresR$ of the total costs up to \SI{6}{\priceUnit}.
  Drawn as a node, it receives the total cost and feeds the payload, and the envelope stays exposed.
  On the new diagram, the query that fixes no port and optimizes the envelope maximizes it.
  Of the $12$ designs that admit values at the ports, the $5$ designs of the basic tier admit values that the requirement accepts, with the envelopes $\designOption{day}$, $\designOption{night}$ and $\designOption{rain}$.
  The values of the optima of the query are the two maximal envelopes, $\designOption{night}$, which $\tup{\designOption{small}, \designOption{standard}, \designOption{lidar}, \designOption{lite}}$ reaches, and $\designOption{rain}$, which $\tup{\designOption{large}, \designOption{standard}, \designOption{camera}, \designOption{deep}}$ reaches, both at the total cost \SI{6}{\priceUnit}.
  The two envelopes are incomparable, so the designer chooses between them.
  When the total cost stays exposed as well, the query can optimize the envelope and the total cost together.
  The values of the optima are then the three trade-offs $\tup{4, \designOption{day}}$, $\tup{6, \designOption{night}}$ and $\tup{6, \designOption{rain}}$ of the total cost and the envelope, and the cheapest \glsuav reaches the first.
\end{example}
{}

When the total cost stays exposed, its port also lies on an edge to the node of the requirement, as \cref{multiple-connections-exposure} allows.
\Cref{sec:computation} uses such a node for the queries of the players of a game.

%% file: figs/envelope-hasse.tikz
\providecommand{\designOption}[1]{\mathsf{#1}}%
\tikzset{envelope/.style={inner sep=2pt}}%
\begin{tikzpicture}
  \node[envelope] (day) at (0,0) {$\designOption{day}$};
  \node[envelope] (night) at (-0.9,0.8) {$\designOption{night}$};
  \node[envelope] (rain) at (0.9,0.8) {$\designOption{rain}$};
  \node[envelope] (all) at (0,1.6) {$\designOption{all}$};
  \draw (day) -- (night);
  \draw (day) -- (rain);
  \draw (night) -- (all);
  \draw (rain) -- (all);
\end{tikzpicture}

%% file: figs/drone-codesign.tikz
\definecolor{cdF}{HTML}{0E8005}%
\definecolor{cdR}{HTML}{B30306}%
\definecolor{cdI}{HTML}{D6780A}%
\definecolor{cdK}{HTML}{004D7F}%
\definecolor{cdD}{HTML}{800080}%
\providecommand{\cdImpl}[1]{\textcolor{cdI}{#1}}%
\providecommand{\cdDtext}[1]{\textcolor{cdD}{#1}}%
\providecommand{\cdFtext}[1]{\textcolor{cdF}{#1}}%
\providecommand{\cdRtext}[1]{\textcolor{cdR}{#1}}%
\providecommand{\cdKtext}[1]{\textcolor{cdK}{#1}}%

\tikzset{%
  cd/.style={font=\rmfamily, line cap=butt, line join=round, >=Stealth},%
  dp/.style={draw, line width=1.1pt, rounded corners=7pt, fill=white, align=center, inner xsep=5pt, inner ysep=4pt},%
  dp op/.style={dp, rounded corners=6pt, inner sep=2pt},%
  dp container/.style={draw, line width=1.9pt, rounded corners=11pt, inner sep=0pt},%
  cmp/.style={circle, draw, line width=0.6pt, fill=white, inner sep=0pt, minimum size=11.5pt, font=\scriptsize},%
  cmp v/.style={cmp, rotate=90},%
  F/.style={draw=cdF, line width=0.85pt},%
  R/.style={draw=cdR, line width=0.85pt, dash pattern=on 0.7pt off 1.3pt},%
  F dot/.style={-{Circle[length=4.2pt, width=4.2pt]}},%
  R dot/.style={{Circle[length=4.2pt, width=4.2pt]}-},%
  Fwire/.style={F, F dot},%
  Rwire/.style={R, R dot},%
  zoom/.style={draw, line width=0.8pt},%
  stem/.style={draw, line width=0.9pt},%
  choose/.style={draw, line width=1pt, fill=white, isosceles triangle, isosceles triangle apex angle=100,%
                 shape border rotate=-90, inner sep=0pt, align=center, text=cdI},%
  observe/.style={draw, line width=1pt, fill=white, rectangle, align=center, inner sep=3pt},%
  F label/.style={text=cdF, inner sep=1pt, font=\tiny},%
  R label/.style={text=cdR, inner sep=1pt, font=\tiny},%
  I label/.style={text=cdI, inner sep=1pt, font=\tiny},%
  K label/.style={text=cdK, inner sep=1pt, font=\tiny},%
  F big/.style={text=cdF, font=\small\bfseries, inner sep=1pt},%
  R big/.style={text=cdR, font=\small\bfseries, inner sep=1pt},%
  I big/.style={text=cdI, font=\small, inner sep=1pt},%
}%

\definecolor{cdPone}{HTML}{77AADD}%
\definecolor{cdPtwo}{HTML}{FFAABB}%
\definecolor{cdPthree}{HTML}{EEDD88}%
\definecolor{cdPfour}{HTML}{44BB99}%
\definecolor{cdPfive}{HTML}{99DDFF}%
\definecolor{cdPsix}{HTML}{BBCC33}%
\definecolor{cdPseven}{HTML}{AAAA00}%
\definecolor{cdPeight}{HTML}{DDDDDD}%
\definecolor{cdFactor}{HTML}{A05A08}%
\definecolor{cdNone}{HTML}{6A6A6A}%
\definecolor{cdMove}{HTML}{3C3C3C}%
\definecolor{cdComp}{HTML}{7A7A7A}%
\definecolor{cdNote}{HTML}{3C3C3C}%
\providecommand{\cdMax}{$\blacktriangle$}%
\providecommand{\cdMin}{$\blacktriangledown$}%
\providecommand{\cdBot}{$\bot$}%
\providecommand{\cdAssumed}{$^{\dagger}$}%
\tikzset{
  player marker/.style={draw=black, line width=0.5pt, inner sep=0pt, font=\scriptsize\bfseries, text=black},
  p1/.style={circle, minimum size=10pt, fill=cdPone},
  p2/.style={rectangle, minimum size=9pt, fill=cdPtwo},
  p3/.style={diamond, minimum size=11.5pt, fill=cdPthree},
  p4/.style={regular polygon, regular polygon sides=6, minimum size=11.5pt, fill=cdPfour},
  p5/.style={regular polygon, regular polygon sides=5, minimum size=12pt, fill=cdPfive},
  p6/.style={star, star points=6, star point ratio=1.55, minimum size=13pt, fill=cdPsix},
  p7/.style={regular polygon, regular polygon sides=5, shape border rotate=180, minimum size=12pt, fill=cdPseven},
  p8/.style={regular polygon, regular polygon sides=8, minimum size=11pt, fill=cdPeight},
  player name/.style={font=\scriptsize, inner sep=1pt, anchor=west},
  owner/.style={player marker},
  factor/.style={text=cdFactor, font=\scriptsize, inner sep=1pt, anchor=west, align=left},
  box name/.style={font=\small, inner sep=1pt, align=center},
  stripe rule/.style={draw=black!45, line width=0.4pt, dash pattern=on 2pt off 1.5pt},  %
  no owner/.style={text=cdNone, font=\scriptsize\itshape, inner sep=1pt},              %
  interest marker/.style={player marker},
  interest glyph/.style={font=\scriptsize, text=black, inner sep=0pt},
  interest none/.style={font=\scriptsize, text=cdNone, inner sep=0pt},
  F name/.style={F label, font=\scriptsize},
  R name/.style={R label, font=\scriptsize},
  req/.style={draw=black, line width=0.5pt, fill=white, rounded corners=1.5pt, inner sep=1.6pt, font=\scriptsize},
  req F/.style={req, text=cdF, anchor=east},
  req R/.style={req, text=cdR, anchor=west},
  move/.style={draw=cdMove, line width=0.6pt, rounded corners=3pt, fill=white, minimum height=0.62cm},
  move title/.style={text=cdMove, font=\scriptsize\bfseries, inner sep=1pt, anchor=west},
  sees/.style={text=cdMove, font=\scriptsize\itshape, inner sep=1pt, anchor=west},  %
  move arrow/.style={draw=cdMove, line width=0.9pt, -{Stealth[length=4pt, width=4pt]}},
  component/.style={draw=cdComp, line width=1.1pt, dash pattern=on 4pt off 2pt, rounded corners=9pt},
  component label/.style={text=cdComp, font=\scriptsize\itshape, fill=white, inner sep=1.5pt},
  note/.style={text=cdNote, font=\scriptsize, inner sep=1pt, align=left},
  box law/.style={font=\scriptsize, inner sep=1pt, align=center},
  req joint/.style={req F, align=center},
  agree rail/.style={draw=black, line width=0.7pt},
  agree dot/.style={circle, fill=black, draw=none, inner sep=0pt, minimum size=3.4pt},
  crossing gap/.style={draw=white, line width=3.4pt},  %
  sketch node/.style={circle, draw=cdMove, fill=white, line width=0.6pt, minimum size=11pt, inner sep=0pt, font=\scriptsize},
  sketch edge/.style={draw=cdMove, line width=0.8pt},
  sketch label/.style={font=\scriptsize, inner sep=1pt, fill=white},
  plot axis/.style={draw=black, line width=0.6pt, -{Stealth[length=4pt, width=4pt]}},
  plot label/.style={font=\scriptsize, inner sep=1pt},
  label leader/.style={draw=black!50, line width=0.4pt},                           %
  feasible set/.style={fill=black!12, draw=none},                                  %
  target line/.style={draw=black!70, line width=0.5pt},                            %
  best response/.style={draw=black, line width=1.5pt},                             %
  cap line/.style={draw=black!55, line width=0.6pt, dash pattern=on 3pt off 2pt},  %
  iterate/.style={circle, draw=black, fill=white, line width=0.5pt, inner sep=0pt, minimum size=4pt},
  iterate step/.style={draw=black!60, line width=0.5pt, -{Stealth[length=3pt, width=3pt]}},
  least point/.style={circle, fill=black, inner sep=0pt, minimum size=6pt},        %
  deviation/.style={draw=black, line width=0.8pt, -{Stealth[length=4.5pt, width=4.5pt]}},  %
}%

\begin{tikzpicture}[cd]
  \coordinate (rimL) at (-3.15,0);
  \coordinate (rimR) at (11.0,0);
  \coordinate (laneMR) at (5.45,0);     %
  \coordinate (laneMB) at (0,-1.95);    %
  \coordinate (laneML) at (-1.4,0);     %
  \coordinate (laneQ) at (-1.85,0);     %
  \coordinate (loopR) at (1.2,0);       %
  \coordinate (loopT) at (0,-3.75);     %
  \coordinate (laneCU) at (2.6,0);      %
  \coordinate (rowC) at (0,-2.75);      %
  \coordinate (laneCD) at (6.2,0);      %
  \coordinate (gap) at (0,-2.75);

  \node[dp, minimum width=2.1cm, minimum height=2.8cm] (A) at (0,0) {};
  \node[box name] at ([yshift=-3.4mm]A.north) {Airframe};
  \node[factor] at ([xshift=1.6mm, yshift=3.6mm]A.south west) {airframe $a$};

  \node[dp, minimum width=1.9cm, minimum height=2.0cm] (B) at (4.15,-0.45) {};
  \node[box name] at ([yshift=-3.4mm]B.north) {Battery};
  \node[factor] at ([xshift=1.6mm, yshift=3.6mm]B.south west) {cells $b$};

  \node[dp, minimum width=1.9cm, minimum height=3.2cm] (D) at (8.45,-0.2) {};
  \node[box name] (DN) at ([yshift=-3.4mm]D.north) {Bid};
  \node[box law, anchor=north] at ([yshift=-1.4mm]DN.south) {$c \succeq \bar c_1$\\$+\, \bar c_2 + \bar c_3$};

  \node[dp, minimum width=2.3cm, minimum height=1.9cm] (K) at (-0.3,-5.1) {};
  \node[box name] at ([yshift=-3.4mm]K.north) {Perception};
  \node[factor] at ([xshift=1.6mm, yshift=8.9mm]K.south west) {sensor $s$};
  \node[factor] at ([xshift=1.6mm, yshift=3.0mm]K.south west) {algorithm $g$};

  \coordinate (aP) at ($(A.north west)!0.2!(A.south west)$);
  \draw[Fwire] (aP -| rimL) -- (aP);
  \node[req F] at (aP -| rimL) {$p \succeq \hat p$};
  \node[F name, anchor=south east] at ([xshift=-1.2mm, yshift=0.6mm]aP) {payload $p$};

  \coordinate (kW) at ($(K.north west)!0.5!(K.south west)$);
  \draw[Fwire] (kW -| rimL) -- (kW);
  \node[req F] at (kW -| rimL) {$w \succeq \hat w$};
  \node[F name, anchor=south east] at ([xshift=-1.2mm, yshift=0.6mm]kW) {envelope $w$};

  \node[cmp] (nE) at (2.45,-0.02) {$\preceq$};
  \coordinate (aE) at (A.east |- nE);
  \coordinate (bE) at (B.west |- nE);
  \draw[Rwire] (aE) -- (nE.west);
  \draw[Fwire] (nE.east) -- (bE);
  \node[R name, anchor=south west] at ([xshift=1.2mm]aE) {energy $E$};
  \node[F name, anchor=south east] at ([xshift=-1.2mm]bE) {$\bar E$};

  \node[cmp] (nM) at (2.45,0 |- laneMB) {$\succeq$};
  \coordinate (bM) at ($(B.north east)!0.72!(B.south east)$);
  \coordinate (aM) at ($(A.north west)!0.7!(A.south west)$);
  \draw[Rwire] (bM) -- (bM -| laneMR) |- (nM.east);
  \draw[Fwire] (nM.west) -- (nM -| laneML) |- (aM);
  \node[R name, anchor=south west] at ([xshift=2mm]nM.east) {pack mass $m$};
  \node[F name, anchor=south east] at ([xshift=-2mm]nM.west) {battery bay $\bar m$};

  \node[cmp v] (nQ) at (laneQ |- gap) {$\preceq$};
  \coordinate (kQ) at ($(K.north east)!0.25!(K.south east)$);
  \coordinate (aQ) at ($(A.north west)!0.48!(A.south west)$);
  \draw[Rwire] (kQ) -- (kQ -| loopR) |- (loopT -| laneQ) -- (nQ.west);
  \draw[Fwire] (nQ.east) |- (aQ);
  \node[R name, anchor=south] at (-0.3,0 |- loopT) {power $q$};
  \node[F name, anchor=south east] at ([xshift=-1.2mm]aQ) {avionics $\bar q$};

  \coordinate (aC) at ($(A.north east)!0.16!(A.south east)$);
  \node[cmp] (nC1) at (6.8,0 |- aC) {$\preceq$};
  \coordinate (dA) at (D.west |- nC1);
  \draw[Rwire] (aC) -- (nC1.west);
  \draw[Fwire] (nC1.east) -- (dA);
  \node[R name, anchor=south west] at ([xshift=1.2mm]aC) {price $c_1$};
  \node[F name, anchor=south east] at ([xshift=-0.4mm]dA) {$\bar c_1$};

  \coordinate (bC) at ($(B.north east)!0.25!(B.south east)$);
  \node[cmp] (nC2) at (6.8,0 |- bC) {$\preceq$};
  \coordinate (dB) at (D.west |- nC2);
  \draw[Rwire] (bC) -- (nC2.west);
  \draw[Fwire] (nC2.east) -- (dB);
  \node[R name, anchor=south west] at ([xshift=1.2mm]bC) {price $c_2$};
  \node[F name, anchor=south east] at ([xshift=-0.4mm]dB) {$\bar c_2$};

  \coordinate (kC) at ($(K.north east)!0.78!(K.south east)$);
  \node[cmp] (nC3) at (4.4,0 |- rowC) {$\preceq$};
  \coordinate (dK) at ($(D.north west)!0.7!(D.south west)$);
  \draw[Rwire] (kC) -- (kC -| laneCU) |- (nC3.west);
  \draw[Fwire] (nC3.east) -- (nC3 -| laneCD) |- (dK);
  \node[R name, anchor=north west] at ([xshift=1.2mm, yshift=-0.8mm]kC) {price $c_3$};
  \node[F name, anchor=south east] at ([xshift=-0.4mm]dK) {$\bar c_3$};

  \coordinate (dC) at ($(D.north east)!0.44!(D.south east)$);
  \draw[Rwire] (dC) -- (dC -| rimR);
  \node[req R] at (dC -| rimR) {$c \preceq \hat c$};
  \node[R name, anchor=south west] at ([xshift=1.2mm, yshift=0.6mm]dC) {total cost $c$};

  \node[note, anchor=north west] at (3.0,-3.5) {%
    $(\hat p, \hat w, \hat c)$ on the exposed ports represent environment\\
    requirements introduced in \cref{sec:environment-requirements}
    };
\end{tikzpicture}

%% file: figs/order-nodes.tikz
\definecolor{cdF}{HTML}{0E8005}%
\definecolor{cdR}{HTML}{B30306}%
\definecolor{cdI}{HTML}{D6780A}%
\definecolor{cdK}{HTML}{004D7F}%
\definecolor{cdD}{HTML}{800080}%
\providecommand{\cdImpl}[1]{\textcolor{cdI}{#1}}%
\providecommand{\cdDtext}[1]{\textcolor{cdD}{#1}}%
\providecommand{\cdFtext}[1]{\textcolor{cdF}{#1}}%
\providecommand{\cdRtext}[1]{\textcolor{cdR}{#1}}%
\providecommand{\cdKtext}[1]{\textcolor{cdK}{#1}}%

\tikzset{%
  cd/.style={font=\rmfamily, line cap=butt, line join=round, >=Stealth},%
  dp/.style={draw, line width=1.1pt, rounded corners=7pt, fill=white, align=center, inner xsep=5pt, inner ysep=4pt},%
  dp op/.style={dp, rounded corners=6pt, inner sep=2pt},%
  dp container/.style={draw, line width=1.9pt, rounded corners=11pt, inner sep=0pt},%
  cmp/.style={circle, draw, line width=0.6pt, fill=white, inner sep=0pt, minimum size=11.5pt, font=\scriptsize},%
  cmp v/.style={cmp, rotate=90},%
  F/.style={draw=cdF, line width=0.85pt},%
  R/.style={draw=cdR, line width=0.85pt, dash pattern=on 0.7pt off 1.3pt},%
  F dot/.style={-{Circle[length=4.2pt, width=4.2pt]}},%
  R dot/.style={{Circle[length=4.2pt, width=4.2pt]}-},%
  Fwire/.style={F, F dot},%
  Rwire/.style={R, R dot},%
  zoom/.style={draw, line width=0.8pt},%
  stem/.style={draw, line width=0.9pt},%
  choose/.style={draw, line width=1pt, fill=white, isosceles triangle, isosceles triangle apex angle=100,%
                 shape border rotate=-90, inner sep=0pt, align=center, text=cdI},%
  observe/.style={draw, line width=1pt, fill=white, rectangle, align=center, inner sep=3pt},%
  F label/.style={text=cdF, inner sep=1pt, font=\tiny},%
  R label/.style={text=cdR, inner sep=1pt, font=\tiny},%
  I label/.style={text=cdI, inner sep=1pt, font=\tiny},%
  K label/.style={text=cdK, inner sep=1pt, font=\tiny},%
  F big/.style={text=cdF, font=\small\bfseries, inner sep=1pt},%
  R big/.style={text=cdR, font=\small\bfseries, inner sep=1pt},%
  I big/.style={text=cdI, font=\small, inner sep=1pt},%
}%

\definecolor{cdPone}{HTML}{77AADD}%
\definecolor{cdPtwo}{HTML}{FFAABB}%
\definecolor{cdPthree}{HTML}{EEDD88}%
\definecolor{cdPfour}{HTML}{44BB99}%
\definecolor{cdPfive}{HTML}{99DDFF}%
\definecolor{cdPsix}{HTML}{BBCC33}%
\definecolor{cdPseven}{HTML}{AAAA00}%
\definecolor{cdPeight}{HTML}{DDDDDD}%
\definecolor{cdFactor}{HTML}{A05A08}%
\definecolor{cdNone}{HTML}{6A6A6A}%
\definecolor{cdMove}{HTML}{3C3C3C}%
\definecolor{cdComp}{HTML}{7A7A7A}%
\definecolor{cdNote}{HTML}{3C3C3C}%
\providecommand{\cdMax}{$\blacktriangle$}%
\providecommand{\cdMin}{$\blacktriangledown$}%
\providecommand{\cdBot}{$\bot$}%
\providecommand{\cdAssumed}{$^{\dagger}$}%
\tikzset{
  player marker/.style={draw=black, line width=0.5pt, inner sep=0pt, font=\scriptsize\bfseries, text=black},
  p1/.style={circle, minimum size=10pt, fill=cdPone},
  p2/.style={rectangle, minimum size=9pt, fill=cdPtwo},
  p3/.style={diamond, minimum size=11.5pt, fill=cdPthree},
  p4/.style={regular polygon, regular polygon sides=6, minimum size=11.5pt, fill=cdPfour},
  p5/.style={regular polygon, regular polygon sides=5, minimum size=12pt, fill=cdPfive},
  p6/.style={star, star points=6, star point ratio=1.55, minimum size=13pt, fill=cdPsix},
  p7/.style={regular polygon, regular polygon sides=5, shape border rotate=180, minimum size=12pt, fill=cdPseven},
  p8/.style={regular polygon, regular polygon sides=8, minimum size=11pt, fill=cdPeight},
  player name/.style={font=\scriptsize, inner sep=1pt, anchor=west},
  owner/.style={player marker},
  factor/.style={text=cdFactor, font=\scriptsize, inner sep=1pt, anchor=west, align=left},
  box name/.style={font=\small, inner sep=1pt, align=center},
  stripe rule/.style={draw=black!45, line width=0.4pt, dash pattern=on 2pt off 1.5pt},  %
  no owner/.style={text=cdNone, font=\scriptsize\itshape, inner sep=1pt},              %
  interest marker/.style={player marker},
  interest glyph/.style={font=\scriptsize, text=black, inner sep=0pt},
  interest none/.style={font=\scriptsize, text=cdNone, inner sep=0pt},
  F name/.style={F label, font=\scriptsize},
  R name/.style={R label, font=\scriptsize},
  req/.style={draw=black, line width=0.5pt, fill=white, rounded corners=1.5pt, inner sep=1.6pt, font=\scriptsize},
  req F/.style={req, text=cdF, anchor=east},
  req R/.style={req, text=cdR, anchor=west},
  move/.style={draw=cdMove, line width=0.6pt, rounded corners=3pt, fill=white, minimum height=0.62cm},
  move title/.style={text=cdMove, font=\scriptsize\bfseries, inner sep=1pt, anchor=west},
  sees/.style={text=cdMove, font=\scriptsize\itshape, inner sep=1pt, anchor=west},  %
  move arrow/.style={draw=cdMove, line width=0.9pt, -{Stealth[length=4pt, width=4pt]}},
  component/.style={draw=cdComp, line width=1.1pt, dash pattern=on 4pt off 2pt, rounded corners=9pt},
  component label/.style={text=cdComp, font=\scriptsize\itshape, fill=white, inner sep=1.5pt},
  note/.style={text=cdNote, font=\scriptsize, inner sep=1pt, align=left},
  box law/.style={font=\scriptsize, inner sep=1pt, align=center},
  req joint/.style={req F, align=center},
  agree rail/.style={draw=black, line width=0.7pt},
  agree dot/.style={circle, fill=black, draw=none, inner sep=0pt, minimum size=3.4pt},
  crossing gap/.style={draw=white, line width=3.4pt},  %
  sketch node/.style={circle, draw=cdMove, fill=white, line width=0.6pt, minimum size=11pt, inner sep=0pt, font=\scriptsize},
  sketch edge/.style={draw=cdMove, line width=0.8pt},
  sketch label/.style={font=\scriptsize, inner sep=1pt, fill=white},
  plot axis/.style={draw=black, line width=0.6pt, -{Stealth[length=4pt, width=4pt]}},
  plot label/.style={font=\scriptsize, inner sep=1pt},
  label leader/.style={draw=black!50, line width=0.4pt},                           %
  feasible set/.style={fill=black!12, draw=none},                                  %
  target line/.style={draw=black!70, line width=0.5pt},                            %
  best response/.style={draw=black, line width=1.5pt},                             %
  cap line/.style={draw=black!55, line width=0.6pt, dash pattern=on 3pt off 2pt},  %
  iterate/.style={circle, draw=black, fill=white, line width=0.5pt, inner sep=0pt, minimum size=4pt},
  iterate step/.style={draw=black!60, line width=0.5pt, -{Stealth[length=3pt, width=3pt]}},
  least point/.style={circle, fill=black, inner sep=0pt, minimum size=6pt},        %
  deviation/.style={draw=black, line width=0.8pt, -{Stealth[length=4.5pt, width=4.5pt]}},  %
}%

\begin{tikzpicture}[cd]
  \node[dp, minimum width=1.5cm, minimum height=0.8cm] (Va) at (0,0) {};
  \node[box name] at (Va.center) {Node $v$};
  \node[dp, minimum width=1.5cm, minimum height=0.8cm] (Wa1) at (3.9,0) {};
  \node[box name] at (Wa1.center) {Node $v_1$};
  \node[dp, minimum width=1.5cm, minimum height=0.8cm] (Wa2) at (3.9,-1.05) {};
  \node[box name] at (Wa2.center) {Node $v_2$};
  \coordinate (laneA) at (1.3,0);
  \coordinate (cmpA) at (2.2,0);

  \coordinate (qA) at (Va.east);
  \node[cmp] (nA1) at (cmpA |- qA) {$\preceq$};
  \coordinate (pA1) at (Wa1.west |- nA1);
  \draw[Rwire] (qA) -- (nA1.west);
  \draw[Fwire] (nA1.east) -- (pA1);
  \node[R name, anchor=south west] at ([xshift=1.2mm, yshift=0.6mm]qA) {$q$};
  \node[F name, anchor=south east] at ([xshift=-1.2mm, yshift=0.6mm]pA1) {$p_1$};

  \coordinate (pA2) at (Wa2.west);
  \node[cmp] (nA2) at (cmpA |- pA2) {$\preceq$};
  \draw[Rwire] (qA) -- (laneA |- qA) |- (nA2.west);
  \draw[Fwire] (nA2.east) -- (pA2);
  \node[F name, anchor=south east] at ([xshift=-1.2mm, yshift=0.6mm]pA2) {$p_2$};

  \coordinate (openA) at (4.65,-2.0);
  \draw[Rwire] (qA) -- (laneA |- qA) |- (openA);
  \node[note, anchor=north east] at ([yshift=-0.8mm]openA) {exposed};

  \draw[draw=cdNote, line width=0.9pt, -{Stealth[length=4pt, width=4pt]}] (5.05,-0.95) -- (5.85,-0.95);

  \node[dp, minimum width=1.5cm, minimum height=0.8cm] (Vb) at (7.0,0) {};
  \node[box name] at (Vb.center) {Node $v$};
  \node[dp, minimum width=1.9cm, minimum height=3.0cm] (Ob) at (10.3,-0.95) {};
  \node[box name] (ObN) at ([yshift=-3.4mm]Ob.north) {Order node};
  \node[box law, anchor=north] at ([yshift=-1.4mm]ObN.south) {$\bar q \preceq_P \bar p_1$\\$\bar q \preceq_P \bar p_2$\\$\bar q \preceq_P \check q$};
  \node[dp, minimum width=1.5cm, minimum height=0.8cm] (Wb1) at (13.6,0) {};
  \node[box name] at (Wb1.center) {Node $v_1$};
  \node[dp, minimum width=1.5cm, minimum height=0.8cm] (Wb2) at (13.6,-1.05) {};
  \node[box name] at (Wb2.center) {Node $v_2$};
  \coordinate (cmpB) at (8.55,0);
  \coordinate (cmpBB) at (12.05,0);

  \coordinate (qB) at (Vb.east);
  \node[cmp] (nB) at (cmpB |- qB) {$\preceq$};
  \coordinate (qbarB) at (Ob.west |- nB);
  \draw[Rwire] (qB) -- (nB.west);
  \draw[Fwire] (nB.east) -- (qbarB);
  \node[R name, anchor=south west] at ([xshift=1.2mm, yshift=0.6mm]qB) {$q$};
  \node[F name, anchor=south east] at ([xshift=-1.2mm, yshift=0.6mm]qbarB) {$\bar q$};

  \coordinate (pB1) at (Wb1.west);
  \node[cmp] (nB1) at (cmpBB |- pB1) {$\preceq$};
  \coordinate (pbarB1) at (Ob.east |- nB1);
  \draw[Rwire] (pbarB1) -- (nB1.west);
  \draw[Fwire] (nB1.east) -- (pB1);
  \node[R name, anchor=south west] at ([xshift=1.2mm, yshift=0.6mm]pbarB1) {$\bar p_1$};
  \node[F name, anchor=south east] at ([xshift=-1.2mm, yshift=0.6mm]pB1) {$p_1$};

  \coordinate (pB2) at (Wb2.west);
  \node[cmp] (nB2) at (cmpBB |- pB2) {$\preceq$};
  \coordinate (pbarB2) at (Ob.east |- nB2);
  \draw[Rwire] (pbarB2) -- (nB2.west);
  \draw[Fwire] (nB2.east) -- (pB2);
  \node[R name, anchor=south west] at ([xshift=1.2mm, yshift=0.6mm]pbarB2) {$\bar p_2$};
  \node[F name, anchor=south east] at ([xshift=-1.2mm, yshift=0.6mm]pB2) {$p_2$};

  \coordinate (openB) at (14.35,-2.0);
  \coordinate (qcheckB) at (Ob.east |- openB);
  \draw[Rwire] (qcheckB) -- (openB);
  \node[R name, anchor=south west] at ([xshift=1.2mm, yshift=0.6mm]qcheckB) {$\check q$};
  \node[note, anchor=north east] at ([yshift=-0.8mm]openB) {exposed in place of $q$};

  \node[dp, minimum width=1.5cm, minimum height=0.8cm] (Wc1) at (0,-3.9) {};
  \node[box name] at (Wc1.center) {Node $v_1$};
  \node[dp, minimum width=1.5cm, minimum height=0.8cm] (Wc2) at (0,-4.95) {};
  \node[box name] at (Wc2.center) {Node $v_2$};
  \node[dp, minimum width=1.5cm, minimum height=0.8cm] (Vc) at (3.9,-3.9) {};
  \node[box name] at (Vc.center) {Node $v$};
  \coordinate (cmpC) at (1.7,0);
  \coordinate (laneC) at (2.6,0);

  \coordinate (qC1) at (Wc1.east);
  \node[cmp] (nC1) at (cmpC |- qC1) {$\preceq$};
  \coordinate (pC) at (Vc.west |- nC1);
  \draw[Rwire] (qC1) -- (nC1.west);
  \draw[Fwire] (nC1.east) -- (pC);
  \node[R name, anchor=south west] at ([xshift=1.2mm, yshift=0.6mm]qC1) {$q_1$};
  \node[F name, anchor=south east] at ([xshift=-1.2mm, yshift=0.6mm]pC) {$p$};

  \coordinate (qC2) at (Wc2.east);
  \node[cmp] (nC2) at (cmpC |- qC2) {$\preceq$};
  \draw[Rwire] (qC2) -- (nC2.west);
  \draw[Fwire] (nC2.east) -| (laneC |- pC) -- (pC);
  \node[R name, anchor=south west] at ([xshift=1.2mm, yshift=0.6mm]qC2) {$q_2$};

  \coordinate (openC) at (-0.75,-5.9);
  \draw[Fwire] (openC) -| (laneC |- pC) -- (pC);
  \node[note, anchor=north west] at ([yshift=-0.8mm]openC) {exposed};

  \draw[draw=cdNote, line width=0.9pt, -{Stealth[length=4pt, width=4pt]}] (5.05,-4.85) -- (5.85,-4.85);

  \node[dp, minimum width=1.5cm, minimum height=0.8cm] (Wd1) at (7.0,-3.9) {};
  \node[box name] at (Wd1.center) {Node $v_1$};
  \node[dp, minimum width=1.5cm, minimum height=0.8cm] (Wd2) at (7.0,-4.95) {};
  \node[box name] at (Wd2.center) {Node $v_2$};
  \node[dp, minimum width=1.9cm, minimum height=3.0cm] (Od) at (10.3,-4.85) {};
  \node[box name] (OdN) at ([yshift=-3.4mm]Od.north) {Order node};
  \node[box law, anchor=north] at ([yshift=-1.4mm]OdN.south) {$\bar q_1 \preceq_P \bar p$\\$\bar q_2 \preceq_P \bar p$\\$\check p \preceq_P \bar p$};
  \node[dp, minimum width=1.5cm, minimum height=0.8cm] (Vd) at (13.6,-3.9) {};
  \node[box name] at (Vd.center) {Node $v$};
  \coordinate (cmpD) at (8.55,0);
  \coordinate (cmpDD) at (12.05,0);

  \coordinate (qD1) at (Wd1.east);
  \node[cmp] (nD1) at (cmpD |- qD1) {$\preceq$};
  \coordinate (qbarD1) at (Od.west |- nD1);
  \draw[Rwire] (qD1) -- (nD1.west);
  \draw[Fwire] (nD1.east) -- (qbarD1);
  \node[R name, anchor=south west] at ([xshift=1.2mm, yshift=0.6mm]qD1) {$q_1$};
  \node[F name, anchor=south east] at ([xshift=-1.2mm, yshift=0.6mm]qbarD1) {$\bar q_1$};

  \coordinate (qD2) at (Wd2.east);
  \node[cmp] (nD2) at (cmpD |- qD2) {$\preceq$};
  \coordinate (qbarD2) at (Od.west |- nD2);
  \draw[Rwire] (qD2) -- (nD2.west);
  \draw[Fwire] (nD2.east) -- (qbarD2);
  \node[R name, anchor=south west] at ([xshift=1.2mm, yshift=0.6mm]qD2) {$q_2$};
  \node[F name, anchor=south east] at ([xshift=-1.2mm, yshift=0.6mm]qbarD2) {$\bar q_2$};

  \coordinate (openD) at (6.25,-5.9);
  \coordinate (pcheckD) at (Od.west |- openD);
  \draw[Fwire] (openD) -- (pcheckD);
  \node[F name, anchor=south east] at ([xshift=-1.2mm, yshift=0.6mm]pcheckD) {$\check p$};
  \node[note, anchor=north west] at ([yshift=-0.8mm]openD) {exposed in place of $p$};

  \coordinate (pD) at (Vd.west);
  \node[cmp] (nD) at (cmpDD |- pD) {$\preceq$};
  \coordinate (pbarD) at (Od.east |- nD);
  \draw[Rwire] (pbarD) -- (nD.west);
  \draw[Fwire] (nD.east) -- (pD);
  \node[R name, anchor=south west] at ([xshift=1.2mm, yshift=0.6mm]pbarD) {$\bar p$};
  \node[F name, anchor=south east] at ([xshift=-1.2mm, yshift=0.6mm]pD) {$p$};
\end{tikzpicture}

%% file: sections/games-from-diagrams.tex
\section{Games from co-design diagrams}
\label{sec:games-from-diagrams}

Monotone co-design describes a system by the \glspldp of its components, and its queries return the designs that a single designer should choose.
Stage 0 of the running example in \cref{sec:preliminaries} describes the \glsuav in this way, with a single designer who ranks the designs by the orders of the exposed ports alone.
Many engineered systems, however, are designed by several parties.
The parties may be separate organizations, the teams of one company or the groups inside one team.
Each party chooses some of the components and wants something of its own from the system, such as a high price for its part or a large payload of the product that it sells.
In practice, an integrator, a battery supplier, a sensor maker and a software firm may design the parts of the \glsuav, and each of them may rank the designs by other ports.
A battery supplier who wants a high price for its pack, for instance, prefers the dense cells that no Pareto-optimal design of stage 0 uses.
The design on which the parties settle can therefore differ from the design that a single designer would choose, as \cref{sec:equilibria} shows.
To predict that design, a model must state who decides what and who wants what.
In this section, we read such a model off the co-design diagram of the system, so that the diagram that describes what the system can do also describes the parties that design it.

The section builds the data of a game in three steps, and each new term is illustrated on the running example of a delivery \glsuav.
First, \cref{sec:diagram-players} adds players to the diagram.
An action of a player is a choice of implementations at the nodes that it designs.
The interest of a player says, for each port of the diagram, whether the player wants a larger value or a smaller value of the port, or is not interested in it.
Second, the actions of the players leave some values of the ports open, such as the total cost of a bid that adds the prices of the parts.
In \cref{sec:auxiliary-player}, an auxiliary player fixes these values.
The auxiliary player follows an auxiliary strategy, which is part of the game, and the outcomes and the equilibria of the players depend on it.
Finally, a party may want a larger value of a resource, as a supplier wants a higher price for its part, while the co-design query minimizes every resource.
\Cref{sec:mirrored-port} expresses such an interest against the query by one additional port of the diagram.
\Cref{sec:equilibria} then adds the environment requirement of \cref{def:environment-requirement} and defines the game and its equilibria.

\subsection{Players, actions and interests on a diagram}
\label{sec:diagram-players}

A \glscdp describes a system whose components are chosen by one designer.
When several parties, such as organizations, teams or agencies, design the components, each of them is interested in some quantities of the system.
The next definition adds these players to the diagram.

\begin{definition}[Co-design diagram with players and interests]
  \label{ownership-careness}
  A \emph{co-design diagram with players and interests} is a tuple
  \begin{equation*}
    \diagramD = \langle \tup{\NodesV, \EdgesE, \funPosetF, \resPosetR}, \PlayersN, \tupWithIndex{\impSetOf{\nodev, \playerAlpha}}{\nodev \in \NodesV, \playerAlpha \in \PlayersN}, \tupWithIndex{\realize_\nodev}{\nodev \in \NodesV}, \interestFunc \rangle
  \end{equation*}
  with the following parts:
  \begin{itemize}[nosep]
    \item a \glscdp $\tup{\NodesV, \EdgesE, \funPosetF, \resPosetR}$ as in \cref{def:cdp}, in which each node $\nodev$ has the functionality \glsposet $\funPosetFof{\nodev} \defeq \funPosetFof{\nodev,1} \posetproduct \cdots \posetproduct \funPosetFof{\nodev,n_\nodev}$ and the resource \glsposet $\resPosetRof{\nodev} \defeq \resPosetRof{\nodev,1} \posetproduct \cdots \posetproduct \resPosetRof{\nodev,m_\nodev}$;
    \item a finite set $\PlayersN$ of \emph{players};
    \item for each node $\nodev \in \NodesV$ and each player $\playerAlpha \in \PlayersN$, a nonempty set $\impSetOf{\nodev, \playerAlpha}$ of the \emph{actions} of $\playerAlpha$ at $\nodev$;
    \item for each node $\nodev \in \NodesV$, a realization map $\realize_\nodev \colon \impSetOf{\nodev} \mapArr \dpOf{\funPosetFof{\nodev}}{\resPosetRof{\nodev}}$ on the set $\impSetOf{\nodev} \defeq \setproductIndex{\playerAlpha \in \PlayersN} \impSetOf{\nodev, \playerAlpha}$ of \emph{implementations} of $\nodev$, such that $\tup{\impSetOf{\nodev}, \realize_\nodev}$ is an \glsmdpi{} that induces the \glsdp of node $\nodev$;
    \item an \emph{interest function} $\interestFunc \colon \PlayersN \mapArr \left(\PortsPOfFunAll \setsum \PortsPOfResAll \mapArr \set{\min, \max, \nointerest}\right)$.
  \end{itemize}
\end{definition}

The action set of a player $\playerAlpha \in \PlayersN$ is $\impSetOf{\playerAlpha} \defeq \setproductIndex{\nodev \in \NodesV} \impSetOf{\nodev, \playerAlpha}$.
An action profile $\actionProfile = \tupWithIndex{\impOf{\playerAlpha}}{\playerAlpha \in \PlayersN} \in \setproductIndex{\playerAlpha \in \PlayersN} \impSetOf{\playerAlpha}$ gives each node $\nodev$ the implementation $\impOf{\nodev} \defeq \tupWithIndex{\projOf{\nodev}(\impOf{\playerAlpha})}{\playerAlpha \in \PlayersN} \in \impSetOf{\nodev}$.
A player $\playerAlpha$ \emph{designs} a node $\nodev$ when $\impSetOf{\nodev, \playerAlpha}$ has at least two elements.
A player with a single action at $\nodev$ has no influence on $\nodev$, so the definition lets each player design any set of nodes.

The action sets per player and per node let several players design one node, and the implementation of such a node is the tuple of their actions.
Such a node models a component whose performance cannot be attributed to one of its designers.
For instance, the detection accuracy of a perception system is measured for the pair of a sensor and a detection algorithm, and the sensor and the algorithm may come from different parties.
A node that no player designs has a single implementation.
Such a node models a part of the system that no player decides, such as a sum of prices that a contract fixes, and the values of its ports are left to the auxiliary player of \cref{sec:auxiliary-player}.

The interest function records what each player wants.
The value $\interestFunc(\playerAlpha)(\portp) = \max$ means that $\playerAlpha$ wants a larger value of the port $\portp$, the value $\min$ means that $\playerAlpha$ wants a smaller one, and the value $\nointerest$ means that $\playerAlpha$ is not interested in $\portp$.
The ports in which $\playerAlpha$ is interested are its \emph{ports of interest}, and they form the set $\interestPortsOf{\playerAlpha} \defeq \setWithArg{\portp \in \PortsPOfFunAll \setsum \PortsPOfResAll}{\interestFunc(\playerAlpha)(\portp) \neq \nointerest}$.
For a port $\portp \in \interestPortsOf{\playerAlpha}$, the \glsposet $\portPosetOf{\playerAlpha, \portp}$ is the \glsposet of $\portp$ when $\interestFunc(\playerAlpha)(\portp) = \max$, and its opposite when $\interestFunc(\playerAlpha)(\portp) = \min$.
The outcomes of $\playerAlpha$ form the product \glsposet
\begin{equation*}
  \outcomeSpaceOf{\playerAlpha} \defeq \posetproductIndex{\portp \in \interestPortsOf{\playerAlpha}} \portPosetOf{\playerAlpha, \portp},
\end{equation*}
in which a larger outcome is better for $\playerAlpha$.
A player who is interested in no port has the one-point \glsposet of outcomes.
A player who is interested in several ports has several objectives, each in the \glsposet of its port, and compares two outcomes without weights on the objectives.
The action sets and the interests are parts of the diagram.
The diagram thus records in one language what every player decides and wants, and all of them are public knowledge to every player.

A player can be interested in a port of a node that it does not design, and several players can be interested in one port.
An integrator that sells a \glsuav is interested in the payload that the airframe provides and in the flight conditions that the perception system of another party allows.
The co-design query maximizes functionalities and minimizes resources.
A player has an interest with the query at a port when it maximizes a functionality or minimizes a resource, and an interest against the query otherwise.
A supplier that wants a high price for its part maximizes a resource, so its interest is against the query.
\Cref{sec:mirrored-port} uses an additional mirrored port to convert an interest against the query to an equivalent one that's with the query.

The running example of the paper is the delivery \glsuav of \cref{ex:drone-codesign}, which a single designer designs in stage 0.
From here on, several parties design the \glsuav, and it grows with the theory in six further stages.
The examples are simplified to illustrate the features of the framework one at a time.
The first stages therefore start from simpler versions of the \glsuav of stage 0, with fewer nodes and fewer choices, and stage 3 reaches the diagram of stage 0.
From stage 4 on, the customer states its requirement, and the parties cooperate to meet it while they compete for the price that the customer pays.
Stage 6 splits the \glsuav into components whose games compose.
The first two stages show the diagram, the players, their actions and their interests.

The figures of the stages draw each player as a \emph{player marker}, a numbered shape of its own, such as \playerMarker{p1}{1} for the integrator.
A player marker inside a box marks a player who designs the node, beside the part of the implementation that this player chooses.
A player marker beside a port is a \emph{player interest marker}, and the glyph \cdMax{} or \cdMin{} after it says that the player maximizes or minimizes the port.
A short table per stage lists the same players with their actions and their interests.

\begin{figure}[!t]
  \centering
  \input{figs/drone-platform.tikz}
  \caption{Stage 1 of the delivery \glsuav, the diagram of \cref{ex:drone-players} with two players.
    The airframe and the battery form a loop through the energy and the pack mass.
    The player marker inside each box marks its designer, and the player interest markers beside the ports mark the interests of \cref{tab:drone-players}.
    The legend under the diagram explains the two glyphs of the player interest markers.}
  \label{fig:drone-platform}
\end{figure}
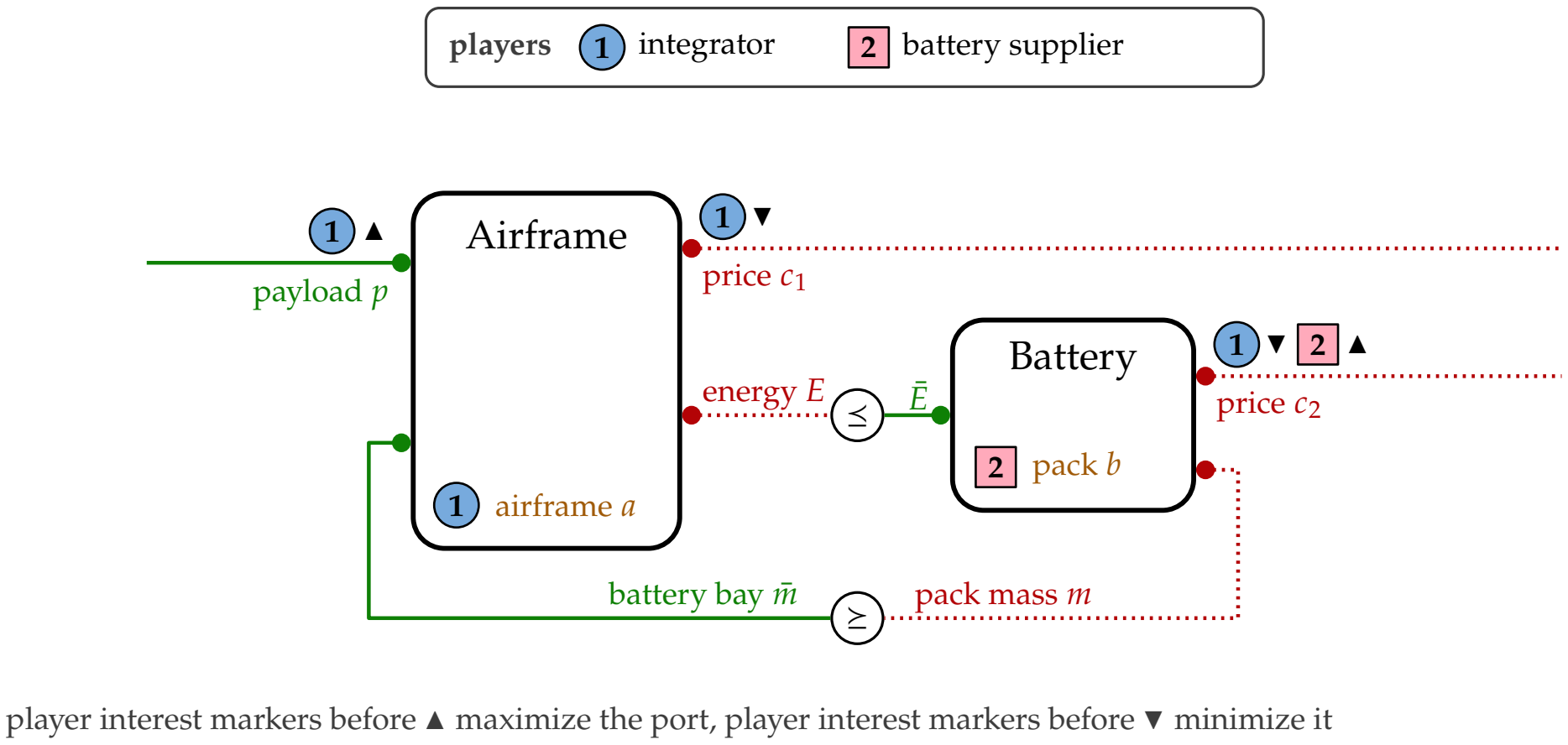

\begin{table}[!htb]
  \centering
  \caption{The players of stage 1 of the \glsuav, with their player markers of \cref{fig:drone-platform}, their actions and their interests.}
  \label{tab:drone-players}
  \footnotesize
  \begin{tabular}{@{}lll@{}}
    \toprule
    Player & Action & Interest \\
    \midrule
    \playerMarker{p1}{1} integrator & the airframe, $\designOption{small}$ or $\designOption{large}$ & maximizes $p$, minimizes $c_1$ and $c_2$ \\
    \playerMarker{p2}{2} battery supplier & the pack, $\designOption{small}$ or $\designOption{large}$ & maximizes $c_2$ \\
    \bottomrule
  \end{tabular}
\end{table}

Stage 1 shows two players whose actions are coupled by a loop of the diagram and whose interests in one port point in opposite directions.
An integrator chooses the airframe and a battery supplier chooses the battery pack, each between a small and a large one.
The small airframe cannot carry the large pack, and the small pack stores too little energy for the large airframe, so the airframe and the pack must have the same size.
The battery supplier wants a high price for its pack and prefers the large \glsuav, whose pack has the higher price.
The integrator wants a large payload and low prices, the price of the pack included.
The large \glsuav carries more and costs more, so the integrator cannot rank the two.

\begin{example}[UAV, stage 1: players on two nodes]
  \label{ex:drone-players}
  Stage 1 of the \glsuav, in \cref{fig:drone-platform}, keeps two nodes of the \glsuav of \cref{ex:drone-codesign}, the airframe and the battery, and gives each of them a designer.
  The airframe provides the payload $p$ and the battery bay $\bar m$, and requires the energy $E$ and its price $c_1$.
  The battery provides the pack energy $\bar E$, and requires the pack mass $m$ and its price $c_2$.
  The edges $E \posetleq \bar E$ and $m \posetleq \bar m$ form a loop, since the airframe draws its energy from the pack and carries the pack in its bay.
  The payload is the exposed functionality, and the two prices are the exposed resources.

  The integrator chooses the airframe in $\set{\designOption{small}, \designOption{large}}$ and the battery supplier chooses the pack in $\{\designOption{small}, \allowbreak \designOption{large}\}$, as \cref{tab:drone-players} lists.
  The battery is thus simpler than in stage 0, since its supplier offers two finished packs, of \SIlist{200;400}{\watthour}, instead of two kinds of cells.
  Every implementation has one operating point.
  The airframes have the operating points of \cref{tab:drone-codesign}, without the avionics power.
  The small pack provides \SI{200}{\watthour} and requires \SI{1}{\kilogram} and \SI{1}{\priceUnit}, and the large pack provides \SI{400}{\watthour} and requires \SI{2}{\kilogram} and \SI{2}{\priceUnit}.
  The integrator maximizes $p$ and minimizes $c_1$ and $c_2$, and the battery supplier maximizes $c_2$.
  The integrator is thus interested in $c_2$, a port of a node that it does not design, and the battery supplier is interested in the same port against the query.
  The outcomes of the integrator are the triples of values of $p$, $c_1$ and $c_2$, ordered by a larger payload and smaller prices.
  The outcomes of the battery supplier are the values of $c_2$, ordered as numbers.

  Two of the four action profiles cannot be built.
  The large pack of \SI{2}{\kilogram} exceeds the bay of \SI{1.5}{\kilogram} of the small airframe, and the small pack of \SI{200}{\watthour} stores less than the \SI{400}{\watthour} that the large airframe requires.
  The small \glsuav gives the integrator the values $\tup{1, 2, 1}$ of $p$, $c_1$ and $c_2$, in \si{\kilogram} and \si{\priceUnit}, and the large \glsuav gives it $\tup{2, 3, 2}$.
  The battery supplier prefers the large \glsuav, which earns it \SI{2}{\priceUnit} instead of \SI{1}{\priceUnit}.
  The integrator cannot rank the two, since the large \glsuav carries more and costs more.
\end{example}

In the order of the integrator, one outcome is at least as good as another when it is at least as good in the payload and in each of the two prices.
A single number, such as the payload minus a weighted sum of the prices, would rank the two \glspluav.
Its weight, such as a price per kilogram of payload, is a choice that the integrator may not have made.
The order of the integrator keeps the trade-off between the payload and the prices open, as a Pareto front of a multi-objective problem does.
A change of action therefore improves the outcome of a player only when the new outcome is strictly larger in its order.
\Cref{sec:equilibria} compares outcomes in this way when it defines the equilibria.

The values of the two \glspluav, like the outcomes of stage 2 below, are the values that the catalogs list.
Reading the catalogs is already a choice of the auxiliary player of \cref{sec:auxiliary-player}, because the implementations also allow a smaller payload or a higher price.

\begin{figure}[!t]
  \centering
  \input{figs/drone-perception.tikz}
  \caption{Stage 2 of the delivery \glsuav, the diagram of \cref{ex:drone-perception}, which adds the perception node to stage 1.
    The perception node holds the player markers of the sensor maker and of the software firm, who design it together, one stripe each.
    The player interest markers of the integrator beside the envelope $w$ and the kit price $c_3$ show that it is interested in ports of a node that it does not design.}
  \label{fig:drone-perception}
\end{figure}
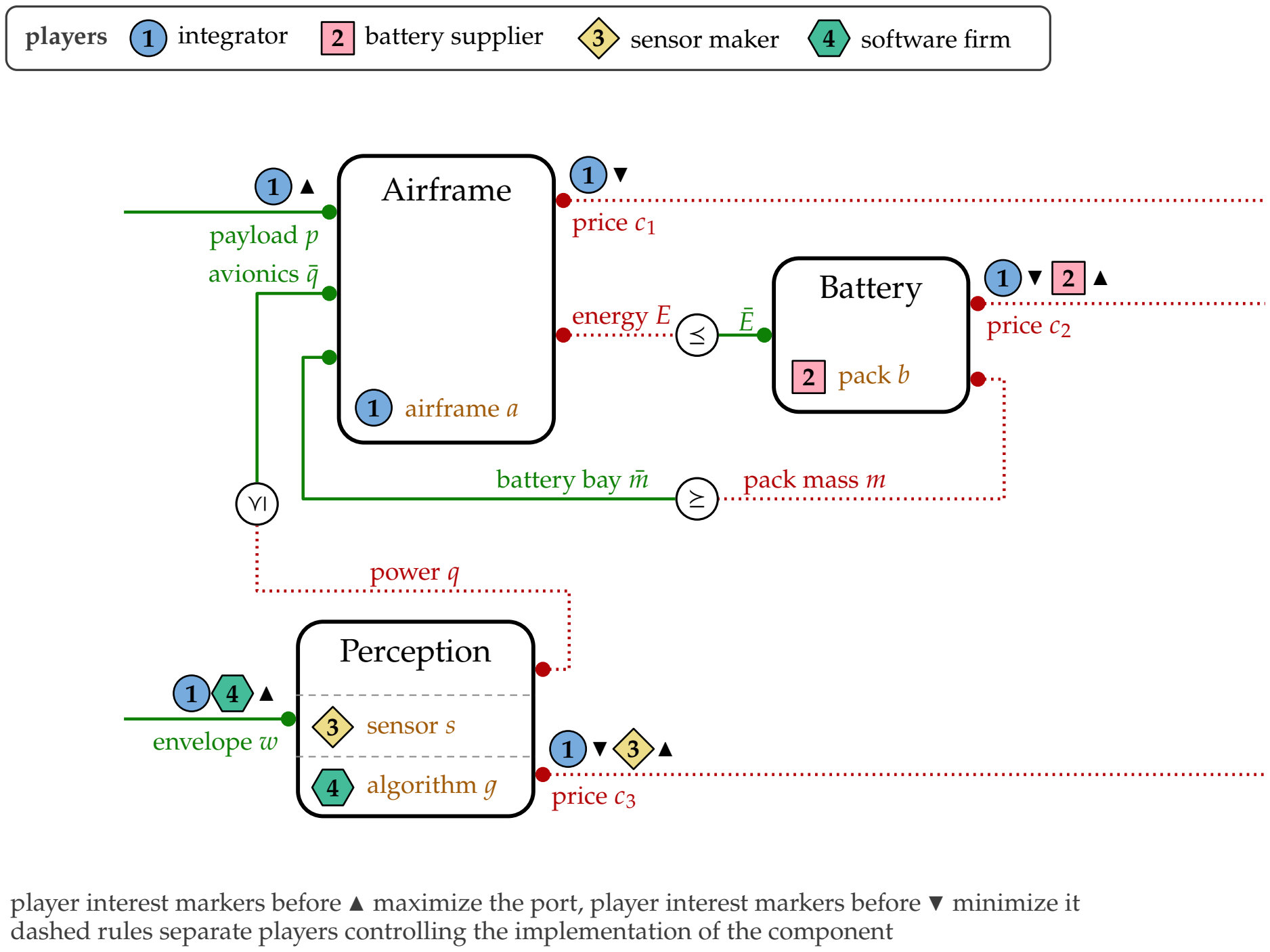

Stage 2 adds a node that two players design together, the perception node.
A sensor maker chooses a camera or a LiDAR, a software firm chooses a lite or a deep detection algorithm, and the implementation of the node consists of their two choices.
The envelope of the \glsuav depends on both choices, since the LiDAR adds flight at night, the deep algorithm adds flight in rain, and only the two together allow all conditions.
The deep algorithm draws more power than the small airframe supplies, so it needs the large airframe of the integrator.
The price of the kit depends on the sensor alone and is higher with the LiDAR, so the sensor maker, who wants a high price, prefers the LiDAR.
The software firm earns nothing from this price and wants a large envelope.
The integrator wants a large envelope and a low price of the kit, although it does not design the node.

\begin{example}[UAV, stage 2: a perception node with two designers]
  \label{ex:drone-perception}
  Stage 2, in \cref{fig:drone-perception}, adds the perception node to the \glsuav of \cref{ex:drone-players}.
  The node provides the envelope $w$, the conditions in which the \glsuav can fly, and requires the kit power $q$ and the kit price $c_3$.
  The envelopes form the \glsposet{} of \cref{ex:drone-codesign-orders}, with $\designOption{day} \posetlt \designOption{night} \posetlt \designOption{all}$ and $\designOption{day} \posetlt \designOption{rain} \posetlt \designOption{all}$, in which $\designOption{night}$ and $\designOption{rain}$ are incomparable.
  The airframe also provides the avionics power $\bar q$, which is \SI{20}{\watt} on the small airframe and \SI{40}{\watt} on the large one, and the edge $q \posetleq \bar q$ powers the kit.

  The sensor maker chooses the sensor in $\set{\designOption{camera}, \designOption{lidar}}$ and the software firm chooses the detection algorithm in $\set{\designOption{lite}, \designOption{deep}}$, both at the perception node, as \cref{tab:drone-perception} lists.
  The node therefore has four implementations, the pairs of a sensor and an algorithm, each with the one operating point that \cref{tab:drone-codesign} lists.
  Neither designer fixes the envelope alone.
  With the lite algorithm, the LiDAR of the sensor maker raises the envelope from $\designOption{day}$ to $\designOption{night}$, and only the LiDAR with the deep algorithm reaches $\designOption{all}$.
  The software firm, in turn, raises the envelope from $\designOption{day}$ to $\designOption{rain}$ with the deep algorithm on the camera.
  The deep algorithm draws at least \SI{30}{\watt}, so it cannot run on the small airframe.

  The exposed ports are now $p$, $w$ and the three prices.
  The integrator maximizes $p$ and $w$ and minimizes the three prices, the battery supplier maximizes $c_2$, and the sensor maker maximizes $c_3$ against the query.
  The software firm earns nothing from the price of the kit, which depends on the sensor alone, and maximizes $w$.
  The integrator is interested in $w$ and $c_3$, ports of a node that it does not design.
\end{example}

In stages 1 and 2, an action of a player is a choice of implementations at the nodes that it designs, and an interest of a player is a direction at some ports of the diagram.
The actions and the interests of every player are thus expressed in the language of \glspldp.

\begin{table}[!htb]
  \centering
  \caption{The players of stage 2 of the \glsuav, with their player markers of \cref{fig:drone-perception}, their actions and their interests.}
  \label{tab:drone-perception}
  \footnotesize
  \begin{tabular}{@{}lll@{}}
    \toprule
    Player & Action & Interest \\
    \midrule
    \playerMarker{p1}{1} integrator & the airframe, $\designOption{small}$ or $\designOption{large}$ & maximizes $p$ and $w$, minimizes $c_1$, $c_2$ and $c_3$ \\
    \playerMarker{p2}{2} battery supplier & the pack, $\designOption{small}$ or $\designOption{large}$ & maximizes $c_2$ \\
    \playerMarker{p3}{3} sensor maker & the sensor of the kit, $\designOption{camera}$ or $\designOption{lidar}$ & maximizes $c_3$ \\
    \playerMarker{p4}{4} software firm & the algorithm of the kit, $\designOption{lite}$ or $\designOption{deep}$ & maximizes $w$ \\
    \bottomrule
  \end{tabular}
\end{table}

\subsection{Port valuations and the auxiliary strategy of the auxiliary player}
\label{sec:auxiliary-player}

The actions of the players do not fix the value of every port of the diagram.
Some of the open ports belong to nodes that no player designs.
The total cost of a bid, for instance, adds the prices of the parts.
No party chooses the total cost, while the integrator minimizes it and a customer may bound it.
Other ports are left open inside the implementation that a player chooses.
A battery supplier who chooses the kind of cells leaves the size of the pack open.
The size follows the airframe, whose energy the pack must store and whose bay must hold the pack.
The outcome of a player reads the values of its ports of interest, so every open port needs a value before the outcomes are defined.
An auxiliary player fixes these values after the players have acted, by an auxiliary strategy such as paying exactly the prices of the parts and sizing the pack to the airframe.
The auxiliary strategy is part of the game, and the outcomes and the equilibria depend on it.
The auxiliary player is part of the model and not a party with interests of its own.
We first describe the values that the actions of the players allow and the auxiliary strategies, with stage 3 of the \glsuav.
We then turn to the plausible auxiliary strategies, with examples from the \glsuav, and to the properties of an auxiliary strategy that the later sections assume.

Once the players have chosen their actions, the implementations of the nodes constrain the values of the ports, and the edges constrain them further.

\begin{definition}[Admitted port valuations]
  \label{def:admitted-valuations}
  A \emph{port valuation} of $\diagramD$ is a tuple $\portVals = \tupWithIndex{\portVal{\portp}}{\portp \in \PortsPOfFunAll \setsum \PortsPOfResAll}$ that gives each port a value in the \glsposet of the port.
  For a set $J$ of ports, $\portVal{J} \defeq \tupWithIndex{\portVal{\portp}}{\portp \in J}$ denotes the \emph{subtuple} of $\portVals$ on $J$.
  For a node $\nodev$, the pair of the values of $\portVals$ at the ports of $\nodev$ is
  \begin{equation*}
    \portVal{\nodev} \defeq \tup{\tupWithIndex{\portVal{\tup{\nodev, k}}}{k \in \indexUntil{n_\nodev}}, \tupWithIndex{\portVal{\tup{\nodev, l}}}{l \in \indexUntil{m_\nodev}}} \in \funPosetFof{\nodev} \setproduct \resPosetRof{\nodev}.
  \end{equation*}
  The port valuations that an action profile $\actionProfile$ \emph{admits} form the set
  \begin{equation*}
    \portValSetOf{\actionProfile} \defeq \{\portVals \mid \portVal{\nodev} \in \realize_\nodev(\impOf{\nodev}) \text{ for every } \nodev \in \NodesV, \text{and } \portVal{\portq} \posetleq \portVal{\portp} \text{ for every } \tup{\portq, \portp} \in \EdgesE\}.
  \end{equation*}
  An environment requirement of $\diagramD$ is an environment requirement $\dprb \in \dpOf{\resPosetR}{\funPosetF}$ of its \glscdp, as in \cref{def:environment-requirement}.
  A port valuation $\portVals$ \emph{meets} $\dprb$ when $\dprb$ accepts the pair $\tup{\portVal{\PortsPOfFun}, \portVal{\PortsPOfRes}}$ of its exposed values, that is, when $\tup{\portVal{\PortsPOfRes}, \portVal{\PortsPOfFun}} \in \dprb$, and the valuations that $\actionProfile$ admits and that meet $\dprb$ form the set
  \begin{equation*}
    \portValSetOf{\actionProfile, \dprb} \defeq \setWithArg{\portVals \in \portValSetOf{\actionProfile}}{\tup{\portVal{\PortsPOfRes}, \portVal{\PortsPOfFun}} \in \dprb}.
  \end{equation*}
\end{definition}

In words, a valuation in $\portValSetOf{\actionProfile}$ is a design of the whole system that the implementations chosen by $\actionProfile$ make feasible at every node and that respects every edge.
The valuation meets $\dprb$ when the environment accepts its system-level resource $\portVal{\PortsPOfRes}$ together with its system-level functionality $\portVal{\PortsPOfFun}$, as \cref{def:environment-requirement} reads $\dprb$.
The edges couple the decisions of the players, because whether an action profile admits a valuation depends on the actions of several players together, as the bay of the airframe and the mass of the pack in \cref{ex:drone-players} show.
\Cref{sec:equilibria} returns to the environment requirement.

The set $\portValSetOf{\actionProfile, \dprb}$ usually holds many valuations, because each $\realize_\nodev(\impOf{\nodev})$ is an upper set.
An implementation may provide a functionality in several ways, at incomparable resources, and a value may be raised or lowered wherever an edge or the requirement leaves room.
A node that no player designs leaves the values of all its ports open in this way.
An auxiliary player fixes them.

\begin{definition}[Strategy of the auxiliary player]
  \label{def:aux-strategy}
  A \emph{strategy of the auxiliary player} $\playerAux$ of $\diagramD$ is a map $\auxStrategy$ that sends each action profile $\actionProfile$ and each environment requirement $\dprb \in \dpOf{\resPosetR}{\funPosetF}$ with $\portValSetOf{\actionProfile, \dprb} \neq \emptySet$ to a valuation $\auxStrategy(\actionProfile, \dprb) \in \portValSetOf{\actionProfile, \dprb}$.
  We use ``auxiliary strategy'' in place of ``strategy of the auxiliary player''.
\end{definition}

The auxiliary player acts after every player, sees their actions and the requirement, and fixes the value of every port at once, so that the values at the two ends of every edge respect the edge.
The auxiliary strategy models the choices that no player makes.
Examples are the values of the ports of a node that no player designs and the operating point of an implementation whose \glsdp has several minimal points.
The auxiliary player has no objective and no outcome, so it is not a player of the game of \cref{sec:equilibria}.
The auxiliary strategy is part of the model, as the diagram, the actions and the interests of the players are.
The environment may prescribe the auxiliary strategy, as a customer who pays the parts at cost does, or the parties may agree on it before they act.
In both cases the auxiliary strategy is one map that is fixed before the players act, so a deviation of a player is evaluated under the same auxiliary strategy as the action profile from which it deviates.
\Cref{sec:game-of-diagram} writes the auxiliary strategy as an argument of the game.
At a port with several edges, or an exposed port on an edge, as \cref{multiple-connections-exposure} allows, an order node could take the place of the edges, and \cref{lem:structural-extension} of \cref{sec:structural-design-problems} shows that the auxiliary strategy that copies the value of the port to the added ports of the order node keeps the outcomes.

The bid of stage 3, the next stage of the \glsuav, is an adder.
An adder provides amounts $\bar c_1, \dots, \bar c_k$, requires a total $c \posetgeq \bar c_1 + \dots + \bar c_k$, and has one implementation, so no player designs it.

\begin{figure}[!t]
  \centering
  \input{figs/drone-tender.tikz}
  \caption{Stage 3 of the delivery \glsuav, the diagram of \cref{ex:drone-least-pick}, which has the four nodes of stage 0.
    The strip at the top shows that the four players move first and that the auxiliary player, player marker~$a$, moves second and sees every action.
    The bid has no designer, and the auxiliary player sizes the pack at the battery and sets the total cost at the bid.}
  \label{fig:drone-tender}
\end{figure}
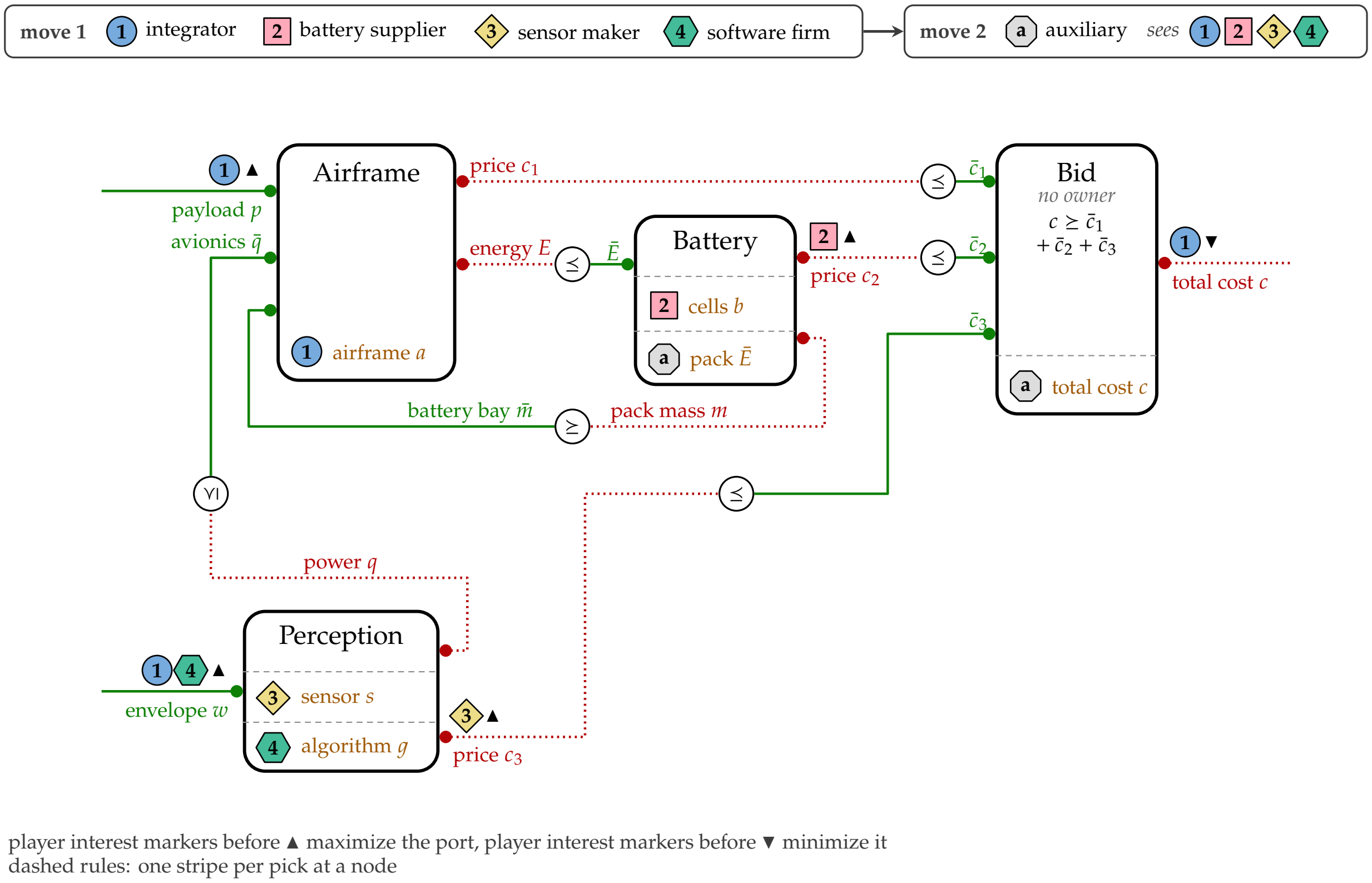

\begin{table}[!htb]
  \centering
  \caption{The players of stage 3 of the \glsuav and the auxiliary player, with their player markers of \cref{fig:drone-tender}, their actions and their interests.}
  \label{tab:drone-least-pick}
  \footnotesize
  \adjustbox{max width=\linewidth}{%
  \begin{tabular}{@{}lll@{}}
    \toprule
    Player & Action & Interest \\
    \midrule
    \playerMarker{p1}{1} integrator & the airframe, $\designOption{small}$ or $\designOption{large}$ & maximizes $p$ and $w$, minimizes $c$ \\
    \playerMarker{p2}{2} battery supplier & the cells, $\designOption{standard}$ or $\designOption{dense}$ & maximizes $c_2$ \\
    \playerMarker{p3}{3} sensor maker & the sensor of the kit, $\designOption{camera}$ or $\designOption{lidar}$ & maximizes $c_3$ \\
    \playerMarker{p4}{4} software firm & the algorithm of the kit, $\designOption{lite}$ or $\designOption{deep}$ & maximizes $w$ \\
    \midrule
    \playerMarker{p8}{a} auxiliary player & an auxiliary strategy, such as payment at cost, which fixes the size $\bar E$ of the pack, the payments and the total cost $c$ & none of its own \\
    \bottomrule
  \end{tabular}}
\end{table}

Stage 3 shows the two kinds of values that the auxiliary player fixes.
First, a bid that no player designs adds the prices of the parts, and its total cost can be any value that is at least their sum.
Second, the battery supplier now chooses the kind of cells instead of a finished pack, and the size of the pack is left open.
The auxiliary strategy that we call payment at cost takes the pack that stores exactly the energy of the airframe, and sets the total cost to the sum of the prices.
Every other choice of the open values costs at least as much and provides at most the same payload and envelope, so payment at cost meets every requirement that some choice meets.
The price that the battery supplier receives then depends on the airframe of the integrator as well as on its own cells, since the large airframe needs a larger pack.

\begin{example}[UAV, stage 3: a bid and cells of open size]
  \label{ex:drone-least-pick}
  Stage 3, in \cref{fig:drone-tender}, changes two nodes of the \glsuav of \cref{ex:drone-perception}, and its diagram is the one of stage 0 in \cref{ex:drone-codesign}.
  First, the bid joins as an adder that no player designs.
  The bid provides the amounts $\bar c_1$, $\bar c_2$ and $\bar c_3$ along the edges $c_i \posetleq \bar c_i$ for $i \in \set{1, 2, 3}$, and requires the total cost $c \posetgeq \bar c_1 + \bar c_2 + \bar c_3$.
  The total cost $c$ is the only exposed resource, and the integrator minimizes it in place of the three prices.
  Second, the battery supplier chooses the cells in $\set{\designOption{standard}, \designOption{dense}}$ instead of a pack, as \cref{tab:drone-least-pick} lists.
  Per \SI{200}{\watthour}, a pack of standard cells weighs \SI{1}{\kilogram} and costs \SI{1}{\priceUnit}, and a pack of dense cells weighs \SI{0.5}{\kilogram} and costs \SI{2}{\priceUnit}, as in \cref{ex:drone-codesign-implementations}.
  For each choice of cells, the battery realizes the packs of every energy, with one minimal point per energy, so the size of the pack is left open.

  An action profile lists the actions of the integrator, the battery supplier, the sensor maker and the software firm, in this order.
  \emph{Payment at cost} is the auxiliary strategy that chooses the following valuation at an action profile that admits a valuation.
  The valuation gives the airframe and the perception node the single operating points of their implementations, takes the pack that stores exactly the energy $E$ of the airframe, and pays exactly the three prices at the bid.
  Payment at cost computes this valuation from the demands at the nodes, one node at a time.
  The energy of the airframe fixes the pack, and the prices fix the amounts and the total cost at the bid.
  This valuation respects the edges at the bid and at the energy with equality.
  Every valuation of the action profile requires at least the pack mass and the kit power of this valuation, and provides at most the bay and the avionics power of the catalog of the airframe.
  This valuation therefore respects the edges of the pack mass and of the kit power as well.
  A pack that stores more weighs more and costs more, and larger amounts require a larger total cost, so every valuation of the action profile has at least the total cost and at most the payload and the envelope of this valuation.
  This valuation therefore meets every requirement that some valuation of its action profile meets, and payment at cost is an auxiliary strategy.

  At the battery, payment at cost takes \SI{200}{\watthour} on the small and \SI{400}{\watthour} on the large airframe.
  At the bid, it sets $c = c_1 + c_2 + c_3$.
  The pack that payment at cost takes depends on the airframe of the integrator and on the cells of the battery supplier, and so does the outcome of the battery supplier.
  Dense cells earn the battery supplier \SI{2}{\priceUnit} on the small airframe and \SI{4}{\priceUnit} on the large one.
  The total cost is a port, so the integrator ranks the cheapest \glsuav $\tup{\designOption{small}, \allowbreak \designOption{standard}, \allowbreak \designOption{camera}, \allowbreak \designOption{lite}}$ at \SI{4}{\priceUnit} above the same \glsuav with dense cells, at \SI{5}{\priceUnit}.
\end{example}

\Cref{sec:computation-strategies} gives the general construction that computes one valuation from the demands at the nodes, as payment at cost does, with the catalogs as its special case.
Reading the catalogs and sizing the pack to the airframe are modeling choices, because the same implementations also allow a higher price or a larger pack.

Some auxiliary strategies are more plausible than others in specific situations and the corresponding co-design games modeling those situations.
Plausibility of the auxiliary strategy indicates that the players are willing to participate in the game under this auxiliary strategy.
This willingness is conceptually the same as the players agreeing on the diagram and the environment requirement.
There's no universal criterion for plausibility of auxiliary strategies that apply to every situation and every co-design game.

The bid of stage 3 admits auxiliary strategies that the players rank differently.
The customer of stage 0 limits the total cost that it accepts for each \glsuav, and for some \glspluav the prices of the parts sum to less than the limit, which leaves a surplus.
A spectrum of auxiliary strategies then leads from payment at cost, where the customer pays the sum of the prices, through the midpoint, where the customer also pays half of the surplus, to the full budget, where the customer pays the limit.
One of the two suppliers receives what the customer pays above the sum of the prices, and which of them receives it depends on the \glsuav.
A larger total cost is worse for the integrator, who minimizes it, and better for this supplier, while the two other players are indifferent.
No auxiliary strategy of the spectrum is therefore the best one for every player.
\Cref{ex:drone-bid-spectrum} gives the rule that assigns the surplus to a supplier, and the values at two \glspluav.

\begin{example}[UAV, stage 3: a spectrum of auxiliary strategies at the bid]
  \label{ex:drone-bid-spectrum}
  Under the customer of \cref{ex:drone-codesign-customer}, which stage 4 adds as the environment requirement, payment at cost of \cref{ex:drone-least-pick} is one end of a spectrum of auxiliary strategies at the bid.
  At an action profile that the customer accepts, let $C$ be the total cost of payment at cost, the sum of the least prices.
  Let $B$ be the largest total cost that the customer accepts with the payload and the envelope of the catalogs.
  For a share $\lambda \in [0, 1]$ that is common to all the action profiles, the auxiliary strategy $\auxStrategyShare{\lambda}$ takes the valuation of payment at cost and changes it at the bid and at the price of the part that receives the surplus.
  It sets the total cost to $C + \lambda (B - C)$, and it pays the surplus $\lambda (B - C)$ to the supplier with the lower least price among the battery supplier and the sensor maker, and to the battery supplier in a tie.
  It sets the price $c_i$ and the amount $\bar c_i$ of each part to the payment for that part.
  The valuation is admitted, because a price may lie above the catalog, and the customer accepts it, because its total cost is at most $B$.
  Under every other requirement, $\auxStrategyShare{\lambda}$ pays at cost, and the games of the \glsuav use its valuations under the customer alone.
  The share $\lambda = 0$ gives payment at cost, the share $\lambda = 1/2$ gives the \emph{midpoint}, and the share $\lambda = 1$ gives the \emph{full budget}.
  The surplus $B - C$ is positive at two of the action profiles that the customer accepts.
  At the cheapest \glsuav, $C = 4$ and $B = 6$, and the least prices of the battery supplier and of the sensor maker are both \SI{1}{\priceUnit}, so the battery supplier receives the surplus.
  Payment at cost, the midpoint and the full budget set the total cost to \SIlist{4;5;6}{\priceUnit} there, and pay the battery supplier \SIlist{1;2;3}{\priceUnit}.
  At $\tup{\designOption{small}, \allowbreak \designOption{dense}, \allowbreak \designOption{camera}, \allowbreak \designOption{lite}}$, $C = 5$ and $B = 6$, and the sensor maker receives the surplus, because its least price of \SI{1}{\priceUnit} lies below the \SI{2}{\priceUnit} of the dense cells.
  The three auxiliary strategies set the total cost to \SIlist{5;5.5;6}{\priceUnit} there, and pay the sensor maker \SIlist{1;1.5;2}{\priceUnit}.
  At each of the two action profiles, the integrator prefers payment at cost, and the supplier who receives the surplus prefers the full budget.
  At the other action profiles that the customer accepts, $B = C$, and the three auxiliary strategies agree.
\end{example}
{}

Raising the total cost alone leaves the payments $c_i = \bar c_i$ as they are, so an auxiliary strategy that moves money to a supplier raises the price of its part as well.
Whether the players would take part in the bid under one of the auxiliary strategies of the spectrum depends on the situation that the game models.
\Cref{ex:drone-bid-rules} shows that the full budget gives other equilibria than payment at cost.

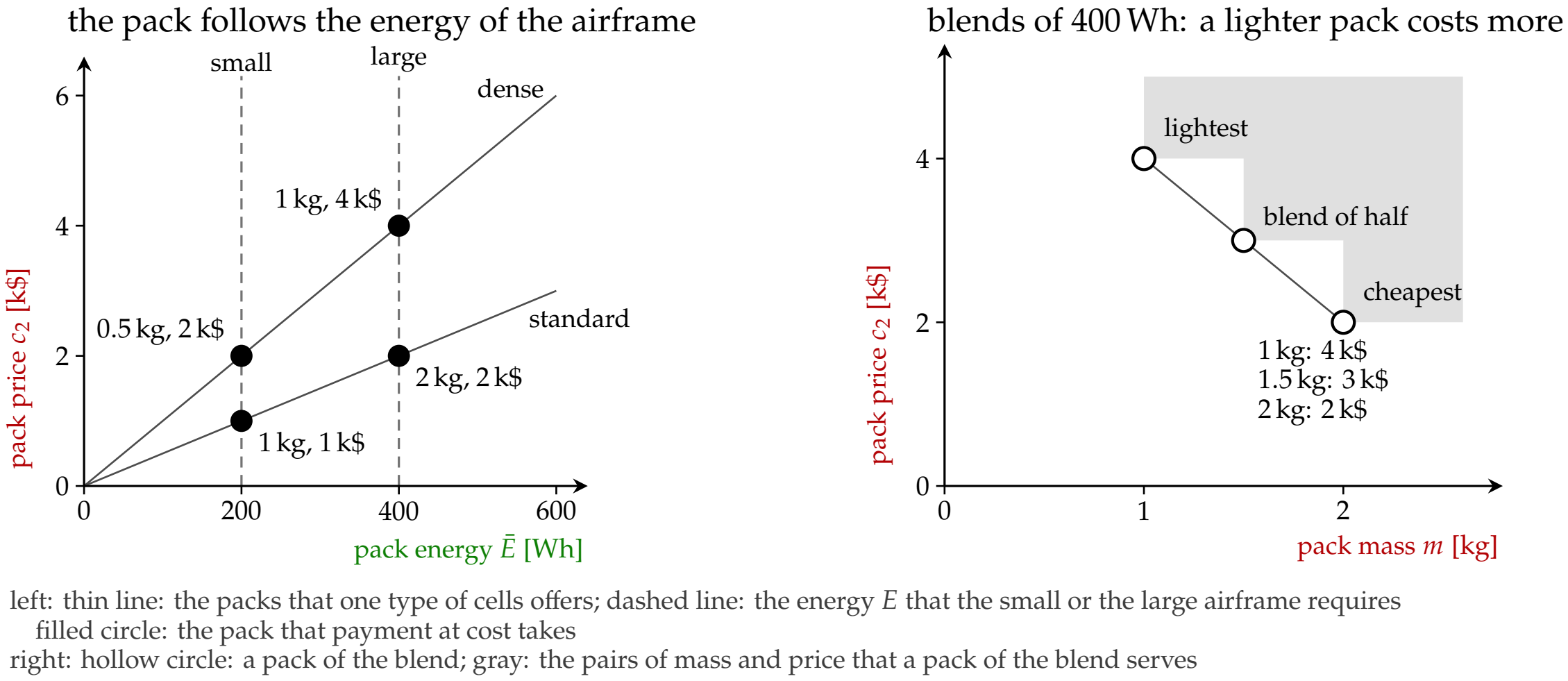
\begin{figure}[!t]
  \centering
  \input{figs/drone-pack-menu.tikz}
  \caption{The packs among which the auxiliary player picks at the battery in \cref{ex:drone-least-pick,ex:drone-blend}.
    Left, the packs of the standard and of the dense cells, with the pack that payment at cost takes for each airframe.
    Right, the packs of a blend of \SI{400}{\watthour} at an action profile with the large airframe, of which none is both the lightest and the cheapest.}
  \label{fig:drone-pack-menu}
\end{figure}

The players can also disagree on a value that the implementation of one player leaves open.
Suppose that the battery supplier offers a blend of the two kinds of cells and leaves the share of dense cells open.
For the same energy, a blend with more dense cells is lighter and costs more, so no pack of the blend is both the lightest and the cheapest.
The battery supplier, who wants a high price, prefers the auxiliary strategy that takes the lightest pack, and the integrator, who wants a low total cost, prefers the one that takes the cheapest pack.
When every consistent design is feasible, the two auxiliary strategies also give different equilibria.
The lightest pack earns the battery supplier as much as the dense cells do, so the supplier can stay with the blend, while the cheapest pack earns it less, so the supplier leaves the blend for the dense cells.
The outcome of the battery supplier and these equilibria thus depend on a choice of the pack that no player makes.

\begin{example}[UAV, stage 3: blended cells]
  \label{ex:drone-blend}
  Let the battery supplier of \cref{ex:drone-least-pick} offer a blend as a third choice, whose share of dense cells is $0$, $0.5$ or $1$ and is left open.
  At \SI{400}{\watthour}, the three blends weigh \SIlist{2;1.5;1}{\kilogram} and cost \SIlist{2;3;4}{\priceUnit}, as the right part of \cref{fig:drone-pack-menu} shows.
  A lighter blend costs more, so the three packs require incomparable resources.
  Consider the two auxiliary strategies that take the single operating point of the implementation at the airframe and at the perception node, pay at cost and take the pack of exactly the energy $E$ of the airframe, the first in the lightest blend and the second in the cheapest blend, at every action profile with the blend.
  At $\tup{\designOption{large}, \allowbreak \designOption{blend}, \allowbreak \designOption{camera}, \allowbreak \designOption{lite}}$, the battery supplier earns \SI{4}{\priceUnit} under the first and \SI{2}{\priceUnit} under the second.
  The battery supplier therefore prefers the first auxiliary strategy there, and the integrator, who minimizes the total cost, prefers the second.
  With every consistent design feasible, the first auxiliary strategy makes $\tup{\designOption{small}, \allowbreak \designOption{blend}, \allowbreak \designOption{lidar}, \allowbreak \designOption{lite}}$ and $\tup{\designOption{large}, \allowbreak \designOption{blend}, \allowbreak \designOption{lidar}, \allowbreak \designOption{deep}}$ Nash equilibria in the sense of \cref{def:nash-equilibrium}, and the second does not.
\end{example}

The players would thus choose different auxiliary strategies at the bid and at the blend, and \cref{rem:pareto-strategy-choice} says what such a disagreement means for the model.

At a node of the same kind as the bid, the players can also agree on the values.
Suppose that a ledger, an adder that no player designs, adds the $\mathrm{CO}_2$ emissions of the parts of the \glsuav, and that every party prefers a lower emission of the \glsuav.
An emission above the least one is an emission that no part makes and that no party receives.
The parties therefore agree on the least emission, whatever values they agree on at the other ports, and taking it is plausible at the ledger.

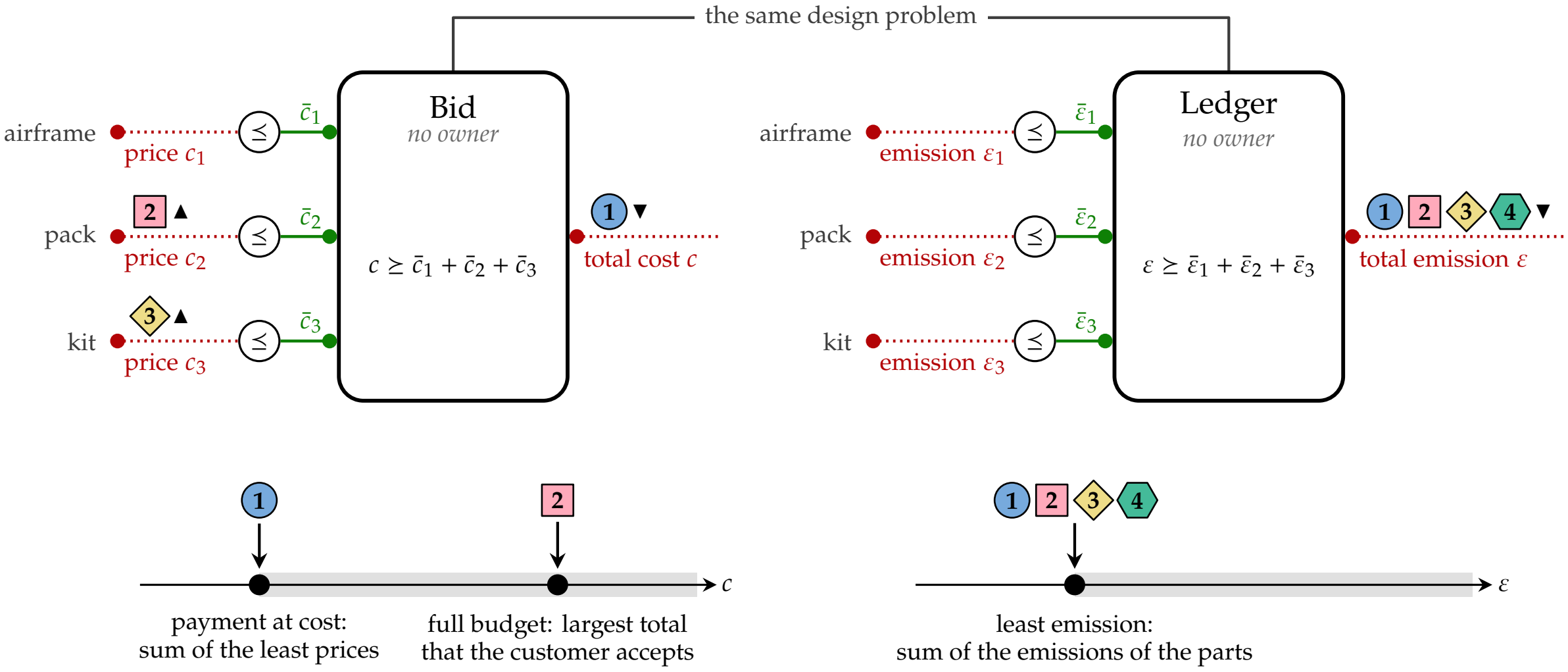
\begin{figure}[!t]
  \centering
  \input{figs/drone-bid-ledger.tikz}
  \caption{The bid of \cref{ex:drone-least-pick} and the ledger of \cref{ex:drone-emission} are the same \glsdp, and the players agree on the auxiliary strategy at the ledger alone.
    Top, each node provides three amounts and requires a total of at least their sum.
    Bottom, the values that each node allows for the total at the cheapest \glsuav, in grey, with an arrow from each player to the value that the player prefers.
    At the bid, the integrator prefers payment at cost, the battery supplier, who receives the surplus, prefers the full budget of \cref{ex:drone-bid-spectrum}, and the two other players are indifferent.
    At the ledger, every player prefers the least emission.}
  \label{fig:drone-bid-ledger}
\end{figure}

\begin{example}[UAV, stage 3: a ledger of emissions]
  \label{ex:drone-emission}
  Let each part of the \glsuav of \cref{ex:drone-least-pick} emit some $\mathrm{CO}_2$ per delivery, at a resource port of its node whose value the catalog of each implementation lists.
  A ledger, an adder that no player designs, receives the emissions of the airframe, the pack and the kit, and requires the emission of the \glsuav, an exposed resource, to be at least their sum.
  \Cref{fig:drone-bid-ledger} shows the bid and the ledger side by side.
  In contrast to the bid case, where players prefer different auxiliary strategies, the only plausible auxiliary strategy for this ledger is to take the least total emission, despite the fact that they are both represented by the summation \glsdp.
  Additionally, it's also plausible in this situation to assume every player prefers a lower total emission of the \glsuav.
\end{example}
{}

The ledger and the bid are the same kind of node, and they differ in who receives a value above the catalog at the ports that feed them.
An emission above the catalog reaches no party, while a price above the catalog is money that its supplier receives.
At the bid of the same \glsuav, the choice of the least total cost therefore lowers the payments to the suppliers, who want more, as \cref{ex:drone-bid-spectrum} shows, and the values at the bid stay disputed.
The two adders have the same feasibility and the same orders of the ports and differ in the interests of the players, so a criterion of plausibility on the feasibility and the orders alone cannot tell them apart.

\begin{remark}[Co-design games without a plausible auxiliary strategy]
  \label{rem:pareto-strategy-choice}
  When the players of a co-design game would choose different auxiliary strategies, as at the bid of \cref{ex:drone-bid-spectrum} and at the blend of \cref{ex:drone-blend}, the game has no plausible auxiliary strategy.
  The choice of the auxiliary strategy is then an interaction between the players that the design game does not capture.
  The game takes the auxiliary strategy as given, so it predicts the designs and outcomes of players under one specific auxiliary strategy, without modeling the interactions and discussions among players to settle this auxiliary strategy.
  One might want to include this interaction into co-design games as implementations, such as the offers of prices of the suppliers, or the share of dense cells of the blend as an action of the battery supplier.
  This can be hard, if it is possible at all, because a player who chooses an implementation decides alone, while the parties choose an auxiliary strategy together.
  The bid component shows this limit from another perspective.
  One can include the bid component in the environment requirement, so the total cost is not a port in the co-design game any more and needs no auxiliary strategy.
  However, the total cost is then internal to the environment, and the integrator can no longer be interested in it.
  When the choice belongs to one player, the model gives that player the choice as an action, as the margin of the integrator at the bid of \cref{ex:drone-motivations} does.
  \Cref{sec:discussion-auxiliary-player} discusses further cases.
\end{remark}

Values of some ports are determined by the action profile of players.
For those ports, auxiliary strategies do not affect the final value.

\begin{remark}[Determined ports]
  \label{rem:determined-ports}
  A port $\portp$ is \emph{determined} at $\tup{\actionProfile, \dprb}$ when every valuation in $\portValSetOf{\actionProfile, \dprb}$ gives $\portp$ the same value.
  If every port of interest is determined at every action profile and environment requirement, the outcomes of the players would not depend on the auxiliary player.
\end{remark}

The results of the later sections might involve some properties of the auxiliary strategy.
Whether or not those properties make the auxiliary strategy plausible still depends on the specific situation.
\Cref{sec:discussion-auxiliary-player} discusses some notions of equilibria that do not rely on one single auxiliary strategy.

\subsection{Interests against the query through a mirrored port}
\label{sec:mirrored-port}

\begin{figure}[!t]
  \centering
  \adjustbox{max width=\linewidth}{\input{figs/mirrored-port.tikz}}
  \caption{Mirroring a resource port $\portq$ that player 1 maximizes against the query.
    The mirrored node provides the additional functionality $\mirrorPortOf{\portq}$, at most the value of $\portq$, which player 1 maximizes with the query.
    No player is interested in $\portq$ any more.
    The other functionality ports $f_1, \dots, f_{n_\nodev}$ and resource ports $r_1, \dots, r_{m_\nodev}$ of the node keep their \glsplposet and their interests.}
  \label{fig:mirrored-port}
\end{figure}
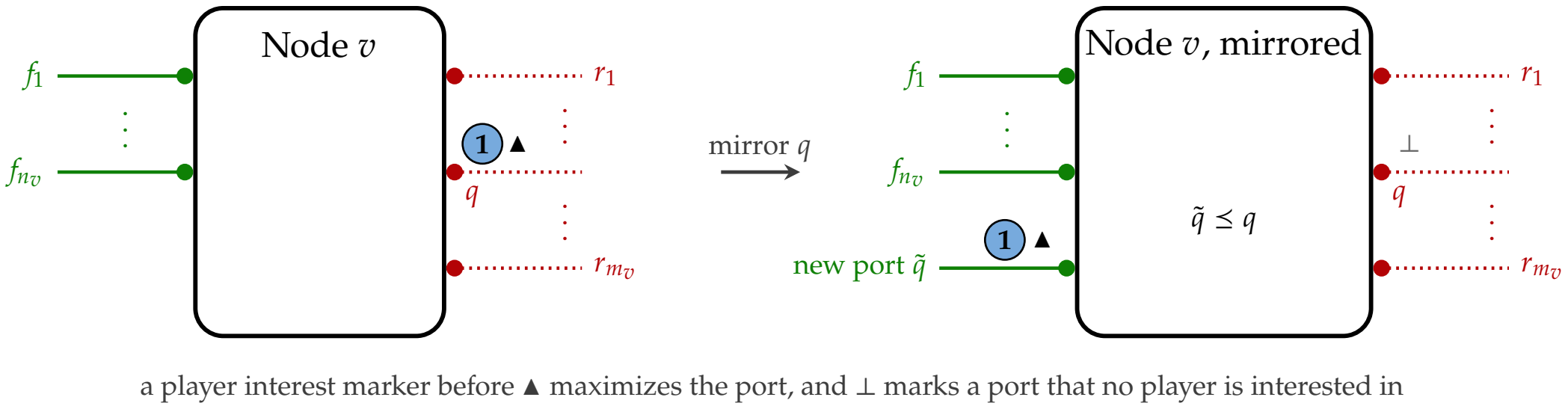

Interests against the query arise wherever money or effort passes between the parties that design a system.
A supplier wants a high price for its part, while the price is a resource of the system, which the co-design query minimizes.
A team that receives a budget of power, of mass or of computation for its module wants a larger budget, while the budget is a resource of the system as well.
The direction of the co-design query is less resource and more functionality, so such an interest is against the query.
A player with an interest against the query wants a larger value of a resource or a smaller value of a functionality.
The value of a port is still a value of the diagram, and an additional port can carry the same value in the direction of the query.
Consider a battery that also provides the revenue of its supplier, an additional functionality whose value is at most the price that the battery requires, since what the system pays for the battery is what the supplier earns.
The supplier maximizes the revenue, which is a functionality, and so its interest is with the query.
An interest against the query is thus expressed in the language of \glspldp as well, by one more port of the node.
\Cref{fig:mirrored-port} shows the construction for a resource port that a player maximizes, with the other ports of the node unchanged, and the next definition makes it precise.

\begin{definition}[Mirrored port]
  \label{def:mirrored-port}
  Let $\portq = \tup{\nodev, l}$ be a resource port of a node $\nodev$ of $\diagramD$.
  The diagram $\diagramD'$ that \emph{mirrors} $\portq$ differs from $\diagramD$ in three parts:
  \begin{itemize}[nosep]
    \item the node $\nodev$ has the additional functionality port $\mirrorPortOf{\portq} \defeq \tup{\nodev, n_\nodev + 1}$ with the \glsposet $\funPosetFof{\mirrorPortOf{\portq}} \defeq \resPosetRof{\portq}$, which lies on no edge and is not exposed;
    \item the realization map of $\nodev$ sends each implementation $\impi \in \impSetOf{\nodev}$ to
    \begin{equation*}
      \realize_\nodev'(\impi) \defeq \{\tup{\tup{\poselxF, \posely}, \poselxR} \mid \tup{\poselxF, \poselxR} \in \realize_\nodev(\impi) \text{ and } \posely \posetleq \projOf{l}(\poselxR)\},
    \end{equation*}
    and the \glsdp at node $\nodev$ is the one that $\tup{\impSetOf{\nodev}, \realize_\nodev'}$ induces;
    \item the interest function $\interestFunc'$ gives each player $\playerAlpha$ with $\interestFunc(\playerAlpha)(\portq) = \max$ the interest $\interestFunc'(\playerAlpha)(\mirrorPortOf{\portq}) \defeq \max$ and $\interestFunc'(\playerAlpha)(\portq) \defeq \nointerest$, gives every other player $\playerAlpha$ the interest $\interestFunc'(\playerAlpha)(\mirrorPortOf{\portq}) \defeq \nointerest$, and agrees with $\interestFunc$ at every other pair of a player and a port.
  \end{itemize}
  Mirroring a functionality port $\portp = \tup{\nodev, k}$ is dual.
  The node $\nodev$ has the additional resource port $\mirrorPortOf{\portp} \defeq \tup{\nodev, m_\nodev + 1}$ with the \glsposet $\resPosetRof{\mirrorPortOf{\portp}} \defeq \funPosetFof{\portp}$, which lies on no edge and is not exposed.
  The realization map of $\nodev$ sends each implementation $\impi$ to
  \begin{equation*}
    \realize_\nodev'(\impi) \defeq \{\tup{\poselxF, \tup{\poselxR, \posely}} \mid \tup{\poselxF, \poselxR} \in \realize_\nodev(\impi) \text{ and } \projOf{k}(\poselxF) \posetleq \posely\},
  \end{equation*}
  and the interest of each player $\playerAlpha$ with $\interestFunc(\playerAlpha)(\portp) = \min$ moves from $\portp$ to $\mirrorPortOf{\portp}$ in the same way, while the interest of every other player stays at $\portp$.
\end{definition}

The mirrored port $\mirrorPortOf{\portq}$ of a resource port is a functionality that can be at most the value of $\portq$.
A player who maximizes $\portq$ against the query maximizes $\mirrorPortOf{\portq}$ with the query instead.
A player who minimizes $\portq$ already has an interest with the query, so its interest stays at $\portq$.
The mirrored port is not exposed, so the system-level \glsplposet and the environment requirements of $\diagramD'$ are those of $\diagramD$.
The next result shows that the players have the same outcomes in the two diagrams.

\begin{lemma}[A mirrored port carries its value]
  \label{prop:mirrored-port}
  Let $\diagramD'$ mirror a port $\portq$ of $\diagramD$, and let $\portValSetOf{\actionProfile, \dprb}'$ denote the valuations of $\diagramD'$ that $\actionProfile$ admits and that meet $\dprb$.
  \begin{enumerate}
    \item For every action profile $\actionProfile$ and every environment requirement $\dprb$, the set $\portValSetOf{\actionProfile, \dprb}'$ is nonempty if and only if $\portValSetOf{\actionProfile, \dprb}$ is nonempty.
    \item For every auxiliary strategy $\auxStrategy$ of $\diagramD$, the map $\auxStrategy'$ that extends each valuation $\auxStrategy(\actionProfile, \dprb)$ by the value $\auxStrategy(\actionProfile, \dprb)_{\portq}$ at $\mirrorPortOf{\portq}$ is an auxiliary strategy of $\diagramD'$.
    Each player has the same outcome \glsposet in $\diagramD$ and in $\diagramD'$, up to the name of the mirrored port.
    The values of $\auxStrategy'(\actionProfile, \dprb)$ at the ports of interest of a player in $\diagramD'$ are the values of $\auxStrategy(\actionProfile, \dprb)$ at its ports of interest in $\diagramD$.
  \end{enumerate}
\end{lemma}

\seeproof{prop:mirrored-port}
By \cref{prop:mirrored-port}, mirroring the ports one at a time writes every interest against the query as an interest with the query at a mirrored port.
\Cref{sec:game-of-diagram} shows that the two diagrams give the same game.
The extension $\auxStrategy'$ of part (ii) copies the value of $\portq$ to $\mirrorPortOf{\portq}$, and this copy is the fixed auxiliary strategy at the added port.
The parties agree on this auxiliary strategy, because the two ports carry one quantity seen from two sides, such as a price that the system pays and its supplier receives.
The mirror itself only asks that $\mirrorPortOf{\portq}$ be at most $\portq$, so another auxiliary strategy could pay a supplier less than the system pays for its part, and the copy rules out such a payment.
\Cref{sec:computation-strategies} shows how the auxiliary strategies that the methods of computation pick behave at a mirrored port.

In the \glsuav, the battery supplier and the sensor maker want high prices for their parts, so both have interests against the query.
With a mirrored port for each of the two prices, each supplier maximizes its revenue, a functionality that is at most the price, in place of the price.
When the auxiliary strategy copies each price to the revenue, each supplier receives what the system pays for its part, and the outcomes of the players stay the same.
Every interest of a player is then an interest with the query at a port of one co-design diagram.

\begin{example}[UAV, stage 3: mirrored prices]
  \label{ex:drone-mirrored-port}
  In \cref{ex:drone-least-pick}, the battery supplier maximizes the pack price $c_2$ and the sensor maker maximizes the kit price $c_3$, two resources, so both have interests against the query.
  Mirroring $c_2$ adds to the battery the pack revenue $\mirrorPortOf{c_2} \posetleq c_2$, a functionality, and mirroring $c_3$ adds to the perception node the kit revenue $\mirrorPortOf{c_3} \posetleq c_3$.
  The battery supplier then maximizes $\mirrorPortOf{c_2}$ and the sensor maker maximizes $\mirrorPortOf{c_3}$, while the integrator keeps minimizing the total cost $c$, so the interest of every player is with the query.
  By part (ii) of \cref{prop:mirrored-port}, every auxiliary strategy of stage~3, such as $\auxStrategyShare{\lambda}$, extends to the mirrored diagram by copying the prices to the revenues, $\mirrorPortOf{c_2} = c_2$ and $\mirrorPortOf{c_3} = c_3$, so each supplier receives what the system pays for its part.
\end{example}

The text after \cref{ex:drone-customer} returns to the mirrored diagram once the game is defined.

%% file: figs/drone-platform.tikz
\definecolor{cdF}{HTML}{0E8005}%
\definecolor{cdR}{HTML}{B30306}%
\definecolor{cdI}{HTML}{D6780A}%
\definecolor{cdK}{HTML}{004D7F}%
\definecolor{cdD}{HTML}{800080}%
\providecommand{\cdImpl}[1]{\textcolor{cdI}{#1}}%
\providecommand{\cdDtext}[1]{\textcolor{cdD}{#1}}%
\providecommand{\cdFtext}[1]{\textcolor{cdF}{#1}}%
\providecommand{\cdRtext}[1]{\textcolor{cdR}{#1}}%
\providecommand{\cdKtext}[1]{\textcolor{cdK}{#1}}%

\tikzset{%
  cd/.style={font=\rmfamily, line cap=butt, line join=round, >=Stealth},%
  dp/.style={draw, line width=1.1pt, rounded corners=7pt, fill=white, align=center, inner xsep=5pt, inner ysep=4pt},%
  dp op/.style={dp, rounded corners=6pt, inner sep=2pt},%
  dp container/.style={draw, line width=1.9pt, rounded corners=11pt, inner sep=0pt},%
  cmp/.style={circle, draw, line width=0.6pt, fill=white, inner sep=0pt, minimum size=11.5pt, font=\scriptsize},%
  cmp v/.style={cmp, rotate=90},%
  F/.style={draw=cdF, line width=0.85pt},%
  R/.style={draw=cdR, line width=0.85pt, dash pattern=on 0.7pt off 1.3pt},%
  F dot/.style={-{Circle[length=4.2pt, width=4.2pt]}},%
  R dot/.style={{Circle[length=4.2pt, width=4.2pt]}-},%
  Fwire/.style={F, F dot},%
  Rwire/.style={R, R dot},%
  zoom/.style={draw, line width=0.8pt},%
  stem/.style={draw, line width=0.9pt},%
  choose/.style={draw, line width=1pt, fill=white, isosceles triangle, isosceles triangle apex angle=100,%
                 shape border rotate=-90, inner sep=0pt, align=center, text=cdI},%
  observe/.style={draw, line width=1pt, fill=white, rectangle, align=center, inner sep=3pt},%
  F label/.style={text=cdF, inner sep=1pt, font=\tiny},%
  R label/.style={text=cdR, inner sep=1pt, font=\tiny},%
  I label/.style={text=cdI, inner sep=1pt, font=\tiny},%
  K label/.style={text=cdK, inner sep=1pt, font=\tiny},%
  F big/.style={text=cdF, font=\small\bfseries, inner sep=1pt},%
  R big/.style={text=cdR, font=\small\bfseries, inner sep=1pt},%
  I big/.style={text=cdI, font=\small, inner sep=1pt},%
}%

\definecolor{cdPone}{HTML}{77AADD}%
\definecolor{cdPtwo}{HTML}{FFAABB}%
\definecolor{cdPthree}{HTML}{EEDD88}%
\definecolor{cdPfour}{HTML}{44BB99}%
\definecolor{cdPfive}{HTML}{99DDFF}%
\definecolor{cdPsix}{HTML}{BBCC33}%
\definecolor{cdPseven}{HTML}{AAAA00}%
\definecolor{cdPeight}{HTML}{DDDDDD}%
\definecolor{cdFactor}{HTML}{A05A08}%
\definecolor{cdNone}{HTML}{6A6A6A}%
\definecolor{cdMove}{HTML}{3C3C3C}%
\definecolor{cdComp}{HTML}{7A7A7A}%
\definecolor{cdNote}{HTML}{3C3C3C}%
\providecommand{\cdMax}{$\blacktriangle$}%
\providecommand{\cdMin}{$\blacktriangledown$}%
\providecommand{\cdBot}{$\bot$}%
\providecommand{\cdAssumed}{$^{\dagger}$}%
\tikzset{
  player marker/.style={draw=black, line width=0.5pt, inner sep=0pt, font=\scriptsize\bfseries, text=black},
  p1/.style={circle, minimum size=10pt, fill=cdPone},
  p2/.style={rectangle, minimum size=9pt, fill=cdPtwo},
  p3/.style={diamond, minimum size=11.5pt, fill=cdPthree},
  p4/.style={regular polygon, regular polygon sides=6, minimum size=11.5pt, fill=cdPfour},
  p5/.style={regular polygon, regular polygon sides=5, minimum size=12pt, fill=cdPfive},
  p6/.style={star, star points=6, star point ratio=1.55, minimum size=13pt, fill=cdPsix},
  p7/.style={regular polygon, regular polygon sides=5, shape border rotate=180, minimum size=12pt, fill=cdPseven},
  p8/.style={regular polygon, regular polygon sides=8, minimum size=11pt, fill=cdPeight},
  player name/.style={font=\scriptsize, inner sep=1pt, anchor=west},
  owner/.style={player marker},
  factor/.style={text=cdFactor, font=\scriptsize, inner sep=1pt, anchor=west, align=left},
  box name/.style={font=\small, inner sep=1pt, align=center},
  stripe rule/.style={draw=black!45, line width=0.4pt, dash pattern=on 2pt off 1.5pt},  %
  no owner/.style={text=cdNone, font=\scriptsize\itshape, inner sep=1pt},              %
  interest marker/.style={player marker},
  interest glyph/.style={font=\scriptsize, text=black, inner sep=0pt},
  interest none/.style={font=\scriptsize, text=cdNone, inner sep=0pt},
  F name/.style={F label, font=\scriptsize},
  R name/.style={R label, font=\scriptsize},
  req/.style={draw=black, line width=0.5pt, fill=white, rounded corners=1.5pt, inner sep=1.6pt, font=\scriptsize},
  req F/.style={req, text=cdF, anchor=east},
  req R/.style={req, text=cdR, anchor=west},
  move/.style={draw=cdMove, line width=0.6pt, rounded corners=3pt, fill=white, minimum height=0.62cm},
  move title/.style={text=cdMove, font=\scriptsize\bfseries, inner sep=1pt, anchor=west},
  sees/.style={text=cdMove, font=\scriptsize\itshape, inner sep=1pt, anchor=west},  %
  move arrow/.style={draw=cdMove, line width=0.9pt, -{Stealth[length=4pt, width=4pt]}},
  component/.style={draw=cdComp, line width=1.1pt, dash pattern=on 4pt off 2pt, rounded corners=9pt},
  component label/.style={text=cdComp, font=\scriptsize\itshape, fill=white, inner sep=1.5pt},
  note/.style={text=cdNote, font=\scriptsize, inner sep=1pt, align=left},
  box law/.style={font=\scriptsize, inner sep=1pt, align=center},
  req joint/.style={req F, align=center},
  agree rail/.style={draw=black, line width=0.7pt},
  agree dot/.style={circle, fill=black, draw=none, inner sep=0pt, minimum size=3.4pt},
  crossing gap/.style={draw=white, line width=3.4pt},  %
  sketch node/.style={circle, draw=cdMove, fill=white, line width=0.6pt, minimum size=11pt, inner sep=0pt, font=\scriptsize},
  sketch edge/.style={draw=cdMove, line width=0.8pt},
  sketch label/.style={font=\scriptsize, inner sep=1pt, fill=white},
  plot axis/.style={draw=black, line width=0.6pt, -{Stealth[length=4pt, width=4pt]}},
  plot label/.style={font=\scriptsize, inner sep=1pt},
  label leader/.style={draw=black!50, line width=0.4pt},                           %
  feasible set/.style={fill=black!12, draw=none},                                  %
  target line/.style={draw=black!70, line width=0.5pt},                            %
  best response/.style={draw=black, line width=1.5pt},                             %
  cap line/.style={draw=black!55, line width=0.6pt, dash pattern=on 3pt off 2pt},  %
  iterate/.style={circle, draw=black, fill=white, line width=0.5pt, inner sep=0pt, minimum size=4pt},
  iterate step/.style={draw=black!60, line width=0.5pt, -{Stealth[length=3pt, width=3pt]}},
  least point/.style={circle, fill=black, inner sep=0pt, minimum size=6pt},        %
  deviation/.style={draw=black, line width=0.8pt, -{Stealth[length=4.5pt, width=4.5pt]}},  %
}%

\begin{tikzpicture}[cd]
  \coordinate (rimL) at (-3.15,0);
  \coordinate (rimR) at (8.0,0);
  \coordinate (laneMR) at (5.45,0);     %
  \coordinate (laneMB) at (0,-1.95);    %
  \coordinate (laneML) at (-1.4,0);     %

  \node[move, minimum width=6.6cm] (st1) at (2.35,2.55) {};
  \node[move title] at ([xshift=1.5mm]st1.west) {players};
  \node[player marker, p1] (k1) at ([xshift=14mm]st1.west) {1}; \node[player name] at ([xshift=0.6mm]k1.east) {integrator};
  \node[player marker, p2] (k2) at ([xshift=35mm]st1.west) {2}; \node[player name] at ([xshift=0.6mm]k2.east) {battery supplier};

  \node[dp, minimum width=2.1cm, minimum height=2.8cm] (A) at (0,0) {};
  \node[box name] at ([yshift=-3.4mm]A.north) {Airframe};
  \node[owner, p1] (A1) at ([xshift=3.6mm, yshift=3.6mm]A.south west) {1};
  \node[factor] at ([xshift=0.8mm]A1.east) {airframe $a$};

  \node[dp, minimum width=1.9cm, minimum height=1.5cm] (B) at (4.15,-0.35) {};
  \node[box name] at ([yshift=-3.4mm]B.north) {Battery};
  \node[owner, p2] (B2) at ([xshift=3.6mm, yshift=3.6mm]B.south west) {2};
  \node[factor] at ([xshift=0.8mm]B2.east) {pack $b$};

  \coordinate (aP) at ($(A.north west)!0.2!(A.south west)$);
  \draw[Fwire] (aP -| rimL) -- (aP);
  \node[interest marker, p1] at ([xshift=-6.2mm, yshift=2.5mm]aP) {1};
  \node[interest glyph] at ([xshift=-2.8mm, yshift=2.5mm]aP) {\cdMax};
  \node[F name, anchor=north east] at ([xshift=-1.2mm, yshift=-0.8mm]aP) {payload $p$};

  \node[cmp] (nE) at (2.45,-0.35) {$\preceq$};
  \coordinate (aE) at (A.east |- nE);
  \coordinate (bE) at (B.west |- nE);
  \draw[Rwire] (aE) -- (nE.west);
  \draw[Fwire] (nE.east) -- (bE);
  \node[R name, anchor=south west] at ([xshift=1.2mm]aE) {energy $E$};
  \node[F name, anchor=south east] at ([xshift=-1.2mm]bE) {$\bar E$};

  \node[cmp] (nM) at (2.45,0 |- laneMB) {$\succeq$};
  \coordinate (bM) at ($(B.north east)!0.78!(B.south east)$);
  \coordinate (aM) at ($(A.north west)!0.7!(A.south west)$);
  \draw[Rwire] (bM) -- (bM -| laneMR) |- (nM.east);
  \draw[Fwire] (nM.west) -- (nM -| laneML) |- (aM);
  \node[R name, anchor=south west] at ([xshift=2mm]nM.east) {pack mass $m$};
  \node[F name, anchor=south east] at ([xshift=-2mm]nM.west) {battery bay $\bar m$};

  \coordinate (aC) at ($(A.north east)!0.16!(A.south east)$);
  \draw[Rwire] (aC) -- (aC -| rimR);
  \node[interest marker, p1] at ([xshift=3.2mm, yshift=2.5mm]aC) {1};
  \node[interest glyph] at ([xshift=6.4mm, yshift=2.5mm]aC) {\cdMin};
  \node[R name, anchor=north west] at ([xshift=1.2mm, yshift=-0.8mm]aC) {price $c_1$};

  \coordinate (bC) at ($(B.north east)!0.3!(B.south east)$);
  \draw[Rwire] (bC) -- (bC -| rimR);
  \node[interest marker, p1] at ([xshift=3.2mm, yshift=2.5mm]bC) {1};
  \node[interest glyph] at ([xshift=6.4mm, yshift=2.5mm]bC) {\cdMin};
  \node[interest marker, p2] at ([xshift=9.6mm, yshift=2.5mm]bC) {2};
  \node[interest glyph] at ([xshift=12.8mm, yshift=2.5mm]bC) {\cdMax};
  \node[R name, anchor=north west] at ([xshift=1.2mm, yshift=-0.8mm]bC) {price $c_2$};

  \node[note, anchor=north west] at (-4.3,-2.6
  ) {player interest markers before \cdMax\ maximize the port, player interest markers before \cdMin\ minimize it};
\end{tikzpicture}

%% file: figs/drone-perception.tikz
\definecolor{cdF}{HTML}{0E8005}%
\definecolor{cdR}{HTML}{B30306}%
\definecolor{cdI}{HTML}{D6780A}%
\definecolor{cdK}{HTML}{004D7F}%
\definecolor{cdD}{HTML}{800080}%
\providecommand{\cdImpl}[1]{\textcolor{cdI}{#1}}%
\providecommand{\cdDtext}[1]{\textcolor{cdD}{#1}}%
\providecommand{\cdFtext}[1]{\textcolor{cdF}{#1}}%
\providecommand{\cdRtext}[1]{\textcolor{cdR}{#1}}%
\providecommand{\cdKtext}[1]{\textcolor{cdK}{#1}}%

\tikzset{%
  cd/.style={font=\rmfamily, line cap=butt, line join=round, >=Stealth},%
  dp/.style={draw, line width=1.1pt, rounded corners=7pt, fill=white, align=center, inner xsep=5pt, inner ysep=4pt},%
  dp op/.style={dp, rounded corners=6pt, inner sep=2pt},%
  dp container/.style={draw, line width=1.9pt, rounded corners=11pt, inner sep=0pt},%
  cmp/.style={circle, draw, line width=0.6pt, fill=white, inner sep=0pt, minimum size=11.5pt, font=\scriptsize},%
  cmp v/.style={cmp, rotate=90},%
  F/.style={draw=cdF, line width=0.85pt},%
  R/.style={draw=cdR, line width=0.85pt, dash pattern=on 0.7pt off 1.3pt},%
  F dot/.style={-{Circle[length=4.2pt, width=4.2pt]}},%
  R dot/.style={{Circle[length=4.2pt, width=4.2pt]}-},%
  Fwire/.style={F, F dot},%
  Rwire/.style={R, R dot},%
  zoom/.style={draw, line width=0.8pt},%
  stem/.style={draw, line width=0.9pt},%
  choose/.style={draw, line width=1pt, fill=white, isosceles triangle, isosceles triangle apex angle=100,%
                 shape border rotate=-90, inner sep=0pt, align=center, text=cdI},%
  observe/.style={draw, line width=1pt, fill=white, rectangle, align=center, inner sep=3pt},%
  F label/.style={text=cdF, inner sep=1pt, font=\tiny},%
  R label/.style={text=cdR, inner sep=1pt, font=\tiny},%
  I label/.style={text=cdI, inner sep=1pt, font=\tiny},%
  K label/.style={text=cdK, inner sep=1pt, font=\tiny},%
  F big/.style={text=cdF, font=\small\bfseries, inner sep=1pt},%
  R big/.style={text=cdR, font=\small\bfseries, inner sep=1pt},%
  I big/.style={text=cdI, font=\small, inner sep=1pt},%
}%

\definecolor{cdPone}{HTML}{77AADD}%
\definecolor{cdPtwo}{HTML}{FFAABB}%
\definecolor{cdPthree}{HTML}{EEDD88}%
\definecolor{cdPfour}{HTML}{44BB99}%
\definecolor{cdPfive}{HTML}{99DDFF}%
\definecolor{cdPsix}{HTML}{BBCC33}%
\definecolor{cdPseven}{HTML}{AAAA00}%
\definecolor{cdPeight}{HTML}{DDDDDD}%
\definecolor{cdFactor}{HTML}{A05A08}%
\definecolor{cdNone}{HTML}{6A6A6A}%
\definecolor{cdMove}{HTML}{3C3C3C}%
\definecolor{cdComp}{HTML}{7A7A7A}%
\definecolor{cdNote}{HTML}{3C3C3C}%
\providecommand{\cdMax}{$\blacktriangle$}%
\providecommand{\cdMin}{$\blacktriangledown$}%
\providecommand{\cdBot}{$\bot$}%
\providecommand{\cdAssumed}{$^{\dagger}$}%
\tikzset{
  player marker/.style={draw=black, line width=0.5pt, inner sep=0pt, font=\scriptsize\bfseries, text=black},
  p1/.style={circle, minimum size=10pt, fill=cdPone},
  p2/.style={rectangle, minimum size=9pt, fill=cdPtwo},
  p3/.style={diamond, minimum size=11.5pt, fill=cdPthree},
  p4/.style={regular polygon, regular polygon sides=6, minimum size=11.5pt, fill=cdPfour},
  p5/.style={regular polygon, regular polygon sides=5, minimum size=12pt, fill=cdPfive},
  p6/.style={star, star points=6, star point ratio=1.55, minimum size=13pt, fill=cdPsix},
  p7/.style={regular polygon, regular polygon sides=5, shape border rotate=180, minimum size=12pt, fill=cdPseven},
  p8/.style={regular polygon, regular polygon sides=8, minimum size=11pt, fill=cdPeight},
  player name/.style={font=\scriptsize, inner sep=1pt, anchor=west},
  owner/.style={player marker},
  factor/.style={text=cdFactor, font=\scriptsize, inner sep=1pt, anchor=west, align=left},
  box name/.style={font=\small, inner sep=1pt, align=center},
  stripe rule/.style={draw=black!45, line width=0.4pt, dash pattern=on 2pt off 1.5pt},  %
  no owner/.style={text=cdNone, font=\scriptsize\itshape, inner sep=1pt},              %
  interest marker/.style={player marker},
  interest glyph/.style={font=\scriptsize, text=black, inner sep=0pt},
  interest none/.style={font=\scriptsize, text=cdNone, inner sep=0pt},
  F name/.style={F label, font=\scriptsize},
  R name/.style={R label, font=\scriptsize},
  req/.style={draw=black, line width=0.5pt, fill=white, rounded corners=1.5pt, inner sep=1.6pt, font=\scriptsize},
  req F/.style={req, text=cdF, anchor=east},
  req R/.style={req, text=cdR, anchor=west},
  move/.style={draw=cdMove, line width=0.6pt, rounded corners=3pt, fill=white, minimum height=0.62cm},
  move title/.style={text=cdMove, font=\scriptsize\bfseries, inner sep=1pt, anchor=west},
  sees/.style={text=cdMove, font=\scriptsize\itshape, inner sep=1pt, anchor=west},  %
  move arrow/.style={draw=cdMove, line width=0.9pt, -{Stealth[length=4pt, width=4pt]}},
  component/.style={draw=cdComp, line width=1.1pt, dash pattern=on 4pt off 2pt, rounded corners=9pt},
  component label/.style={text=cdComp, font=\scriptsize\itshape, fill=white, inner sep=1.5pt},
  note/.style={text=cdNote, font=\scriptsize, inner sep=1pt, align=left},
  box law/.style={font=\scriptsize, inner sep=1pt, align=center},
  req joint/.style={req F, align=center},
  agree rail/.style={draw=black, line width=0.7pt},
  agree dot/.style={circle, fill=black, draw=none, inner sep=0pt, minimum size=3.4pt},
  crossing gap/.style={draw=white, line width=3.4pt},  %
  sketch node/.style={circle, draw=cdMove, fill=white, line width=0.6pt, minimum size=11pt, inner sep=0pt, font=\scriptsize},
  sketch edge/.style={draw=cdMove, line width=0.8pt},
  sketch label/.style={font=\scriptsize, inner sep=1pt, fill=white},
  plot axis/.style={draw=black, line width=0.6pt, -{Stealth[length=4pt, width=4pt]}},
  plot label/.style={font=\scriptsize, inner sep=1pt},
  label leader/.style={draw=black!50, line width=0.4pt},                           %
  feasible set/.style={fill=black!12, draw=none},                                  %
  target line/.style={draw=black!70, line width=0.5pt},                            %
  best response/.style={draw=black, line width=1.5pt},                             %
  cap line/.style={draw=black!55, line width=0.6pt, dash pattern=on 3pt off 2pt},  %
  iterate/.style={circle, draw=black, fill=white, line width=0.5pt, inner sep=0pt, minimum size=4pt},
  iterate step/.style={draw=black!60, line width=0.5pt, -{Stealth[length=3pt, width=3pt]}},
  least point/.style={circle, fill=black, inner sep=0pt, minimum size=6pt},        %
  deviation/.style={draw=black, line width=0.8pt, -{Stealth[length=4.5pt, width=4.5pt]}},  %
}%

\begin{tikzpicture}[cd]
  \coordinate (rimL) at (-3.15,0);
  \coordinate (rimR) at (8.0,0);
  \coordinate (laneMR) at (5.45,0);     %
  \coordinate (laneMB) at (0,-1.95);    %
  \coordinate (laneML) at (-1.4,0);     %
  \coordinate (laneQ) at (-1.85,0);     %
  \coordinate (loopR) at (1.2,0);       %
  \coordinate (loopT) at (0,-2.85);     %
  \coordinate (gap) at (0,-2.0);

  \node[move, minimum width=10.2cm] (st1) at (0.8,2.55) {};
  \node[move title] at ([xshift=1.5mm]st1.west) {players};
  \node[player marker, p1] (k1) at ([xshift=14mm]st1.west) {1}; \node[player name] at ([xshift=0.6mm]k1.east) {integrator};
  \node[player marker, p2] (k2) at ([xshift=32.5mm]st1.west) {2}; \node[player name] at ([xshift=0.6mm]k2.east) {battery supplier};
  \node[player marker, p3] (k3) at ([xshift=58mm]st1.west) {3}; \node[player name] at ([xshift=0.6mm]k3.east) {sensor maker};
  \node[player marker, p4] (k4) at ([xshift=80.5mm]st1.west) {4}; \node[player name] at ([xshift=0.6mm]k4.east) {software firm};

  \node[dp, minimum width=2.1cm, minimum height=2.8cm] (A) at (0,0) {};
  \node[box name] at ([yshift=-3.4mm]A.north) {Airframe};
  \node[owner, p1] (A1) at ([xshift=3.6mm, yshift=3.6mm]A.south west) {1};
  \node[factor] at ([xshift=0.8mm]A1.east) {airframe $a$};

  \node[dp, minimum width=1.9cm, minimum height=1.5cm] (B) at (4.15,-0.35) {};
  \node[box name] at ([yshift=-3.4mm]B.north) {Battery};
  \node[owner, p2] (B2) at ([xshift=3.6mm, yshift=3.6mm]B.south west) {2};
  \node[factor] at ([xshift=0.8mm]B2.east) {pack $b$};

  \node[dp, minimum width=2.3cm, minimum height=1.9cm] (K) at (-0.3,-4.1) {};
  \node[box name] at ([yshift=-3.4mm]K.north) {Perception};
  \draw[stripe rule] ($(K.north west)!0.38!(K.south west)$) -- ($(K.north east)!0.38!(K.south east)$);
  \draw[stripe rule] ($(K.north west)!0.69!(K.south west)$) -- ($(K.north east)!0.69!(K.south east)$);
  \node[owner, p3] (K3) at ([xshift=3.6mm, yshift=8.9mm]K.south west) {3};
  \node[factor] at ([xshift=0.8mm]K3.east) {sensor $s$};
  \node[owner, p4] (K4) at ([xshift=3.6mm, yshift=3.0mm]K.south west) {4};
  \node[factor] at ([xshift=0.8mm]K4.east) {algorithm $g$};

  \coordinate (aP) at ($(A.north west)!0.2!(A.south west)$);
  \draw[Fwire] (aP -| rimL) -- (aP);
  \node[interest marker, p1] at ([xshift=-6.2mm, yshift=2.5mm]aP) {1};
  \node[interest glyph] at ([xshift=-2.8mm, yshift=2.5mm]aP) {\cdMax};
  \node[F name, anchor=north east] at ([xshift=-1.2mm, yshift=-0.8mm]aP) {payload $p$};

  \coordinate (kW) at ($(K.north west)!0.5!(K.south west)$);
  \draw[Fwire] (kW -| rimL) -- (kW);
  \node[interest marker, p1] at ([xshift=-10.2mm, yshift=2.5mm]kW) {1};
  \node[interest marker, p4] at ([xshift=-6.2mm, yshift=2.5mm]kW) {4};
  \node[interest glyph] at ([xshift=-2.8mm, yshift=2.5mm]kW) {\cdMax};
  \node[F name, anchor=north east] at ([xshift=-1.2mm, yshift=-0.8mm]kW) {envelope $w$};

  \node[cmp] (nE) at (2.45,-0.35) {$\preceq$};
  \coordinate (aE) at (A.east |- nE);
  \coordinate (bE) at (B.west |- nE);
  \draw[Rwire] (aE) -- (nE.west);
  \draw[Fwire] (nE.east) -- (bE);
  \node[R name, anchor=south west] at ([xshift=1.2mm]aE) {energy $E$};
  \node[F name, anchor=south east] at ([xshift=-1.2mm]bE) {$\bar E$};

  \node[cmp] (nM) at (2.45,0 |- laneMB) {$\succeq$};
  \coordinate (bM) at ($(B.north east)!0.78!(B.south east)$);
  \coordinate (aM) at ($(A.north west)!0.7!(A.south west)$);
  \draw[Rwire] (bM) -- (bM -| laneMR) |- (nM.east);
  \draw[Fwire] (nM.west) -- (nM -| laneML) |- (aM);
  \node[R name, anchor=south west] at ([xshift=2mm]nM.east) {pack mass $m$};
  \node[F name, anchor=south east] at ([xshift=-2mm]nM.west) {battery bay $\bar m$};

  \coordinate (aC) at ($(A.north east)!0.16!(A.south east)$);
  \draw[Rwire] (aC) -- (aC -| rimR);
  \node[interest marker, p1] at ([xshift=3.2mm, yshift=2.5mm]aC) {1};
  \node[interest glyph] at ([xshift=6.4mm, yshift=2.5mm]aC) {\cdMin};
  \node[R name, anchor=north west] at ([xshift=1.2mm, yshift=-0.8mm]aC) {price $c_1$};

  \coordinate (bC) at ($(B.north east)!0.3!(B.south east)$);
  \draw[Rwire] (bC) -- (bC -| rimR);
  \node[interest marker, p1] at ([xshift=3.2mm, yshift=2.5mm]bC) {1};
  \node[interest glyph] at ([xshift=6.4mm, yshift=2.5mm]bC) {\cdMin};
  \node[interest marker, p2] at ([xshift=9.6mm, yshift=2.5mm]bC) {2};
  \node[interest glyph] at ([xshift=12.8mm, yshift=2.5mm]bC) {\cdMax};
  \node[R name, anchor=north west] at ([xshift=1.2mm, yshift=-0.8mm]bC) {price $c_2$};

  \node[cmp v] (nQ) at (laneQ |- gap) {$\preceq$};
  \coordinate (kQ) at ($(K.north east)!0.25!(K.south east)$);
  \coordinate (aQ) at ($(A.north west)!0.48!(A.south west)$);
  \draw[Rwire] (kQ) -- (kQ -| loopR) |- (loopT -| laneQ) -- (nQ.west);
  \draw[Fwire] (nQ.east) |- (aQ);
  \node[R name, anchor=south] at (-0.3,0 |- loopT) {power $q$};
  \node[F name, anchor=south east] at ([xshift=-1.2mm]aQ) {avionics $\bar q$};

  \coordinate (kC) at ($(K.north east)!0.78!(K.south east)$);
  \draw[Rwire] (kC) -- (kC -| rimR);
  \node[interest marker, p1] at ([xshift=3.2mm, yshift=2.5mm]kC) {1};
  \node[interest glyph] at ([xshift=6.4mm, yshift=2.5mm]kC) {\cdMin};
  \node[interest marker, p3] at ([xshift=9.6mm, yshift=2.5mm]kC) {3};
  \node[interest glyph] at ([xshift=12.8mm, yshift=2.5mm]kC) {\cdMax};
  \node[R name, anchor=north west] at ([xshift=1.2mm, yshift=-0.8mm]kC) {price $c_3$};

  \node[note, anchor=north west] at (-4.3,-5.75) {player interest markers before \cdMax\ maximize the port, player interest markers before \cdMin\ minimize it\\
    dashed rules separate players controlling the implementation of the component};
\end{tikzpicture}

%% file: figs/drone-tender.tikz
\definecolor{cdF}{HTML}{0E8005}%
\definecolor{cdR}{HTML}{B30306}%
\definecolor{cdI}{HTML}{D6780A}%
\definecolor{cdK}{HTML}{004D7F}%
\definecolor{cdD}{HTML}{800080}%
\providecommand{\cdImpl}[1]{\textcolor{cdI}{#1}}%
\providecommand{\cdDtext}[1]{\textcolor{cdD}{#1}}%
\providecommand{\cdFtext}[1]{\textcolor{cdF}{#1}}%
\providecommand{\cdRtext}[1]{\textcolor{cdR}{#1}}%
\providecommand{\cdKtext}[1]{\textcolor{cdK}{#1}}%

\tikzset{%
  cd/.style={font=\rmfamily, line cap=butt, line join=round, >=Stealth},%
  dp/.style={draw, line width=1.1pt, rounded corners=7pt, fill=white, align=center, inner xsep=5pt, inner ysep=4pt},%
  dp op/.style={dp, rounded corners=6pt, inner sep=2pt},%
  dp container/.style={draw, line width=1.9pt, rounded corners=11pt, inner sep=0pt},%
  cmp/.style={circle, draw, line width=0.6pt, fill=white, inner sep=0pt, minimum size=11.5pt, font=\scriptsize},%
  cmp v/.style={cmp, rotate=90},%
  F/.style={draw=cdF, line width=0.85pt},%
  R/.style={draw=cdR, line width=0.85pt, dash pattern=on 0.7pt off 1.3pt},%
  F dot/.style={-{Circle[length=4.2pt, width=4.2pt]}},%
  R dot/.style={{Circle[length=4.2pt, width=4.2pt]}-},%
  Fwire/.style={F, F dot},%
  Rwire/.style={R, R dot},%
  zoom/.style={draw, line width=0.8pt},%
  stem/.style={draw, line width=0.9pt},%
  choose/.style={draw, line width=1pt, fill=white, isosceles triangle, isosceles triangle apex angle=100,%
                 shape border rotate=-90, inner sep=0pt, align=center, text=cdI},%
  observe/.style={draw, line width=1pt, fill=white, rectangle, align=center, inner sep=3pt},%
  F label/.style={text=cdF, inner sep=1pt, font=\tiny},%
  R label/.style={text=cdR, inner sep=1pt, font=\tiny},%
  I label/.style={text=cdI, inner sep=1pt, font=\tiny},%
  K label/.style={text=cdK, inner sep=1pt, font=\tiny},%
  F big/.style={text=cdF, font=\small\bfseries, inner sep=1pt},%
  R big/.style={text=cdR, font=\small\bfseries, inner sep=1pt},%
  I big/.style={text=cdI, font=\small, inner sep=1pt},%
}%

\definecolor{cdPone}{HTML}{77AADD}%
\definecolor{cdPtwo}{HTML}{FFAABB}%
\definecolor{cdPthree}{HTML}{EEDD88}%
\definecolor{cdPfour}{HTML}{44BB99}%
\definecolor{cdPfive}{HTML}{99DDFF}%
\definecolor{cdPsix}{HTML}{BBCC33}%
\definecolor{cdPseven}{HTML}{AAAA00}%
\definecolor{cdPeight}{HTML}{DDDDDD}%
\definecolor{cdFactor}{HTML}{A05A08}%
\definecolor{cdNone}{HTML}{6A6A6A}%
\definecolor{cdMove}{HTML}{3C3C3C}%
\definecolor{cdComp}{HTML}{7A7A7A}%
\definecolor{cdNote}{HTML}{3C3C3C}%
\providecommand{\cdMax}{$\blacktriangle$}%
\providecommand{\cdMin}{$\blacktriangledown$}%
\providecommand{\cdBot}{$\bot$}%
\providecommand{\cdAssumed}{$^{\dagger}$}%
\tikzset{
  player marker/.style={draw=black, line width=0.5pt, inner sep=0pt, font=\scriptsize\bfseries, text=black},
  p1/.style={circle, minimum size=10pt, fill=cdPone},
  p2/.style={rectangle, minimum size=9pt, fill=cdPtwo},
  p3/.style={diamond, minimum size=11.5pt, fill=cdPthree},
  p4/.style={regular polygon, regular polygon sides=6, minimum size=11.5pt, fill=cdPfour},
  p5/.style={regular polygon, regular polygon sides=5, minimum size=12pt, fill=cdPfive},
  p6/.style={star, star points=6, star point ratio=1.55, minimum size=13pt, fill=cdPsix},
  p7/.style={regular polygon, regular polygon sides=5, shape border rotate=180, minimum size=12pt, fill=cdPseven},
  p8/.style={regular polygon, regular polygon sides=8, minimum size=11pt, fill=cdPeight},
  player name/.style={font=\scriptsize, inner sep=1pt, anchor=west},
  owner/.style={player marker},
  factor/.style={text=cdFactor, font=\scriptsize, inner sep=1pt, anchor=west, align=left},
  box name/.style={font=\small, inner sep=1pt, align=center},
  stripe rule/.style={draw=black!45, line width=0.4pt, dash pattern=on 2pt off 1.5pt},  %
  no owner/.style={text=cdNone, font=\scriptsize\itshape, inner sep=1pt},              %
  interest marker/.style={player marker},
  interest glyph/.style={font=\scriptsize, text=black, inner sep=0pt},
  interest none/.style={font=\scriptsize, text=cdNone, inner sep=0pt},
  F name/.style={F label, font=\scriptsize},
  R name/.style={R label, font=\scriptsize},
  req/.style={draw=black, line width=0.5pt, fill=white, rounded corners=1.5pt, inner sep=1.6pt, font=\scriptsize},
  req F/.style={req, text=cdF, anchor=east},
  req R/.style={req, text=cdR, anchor=west},
  move/.style={draw=cdMove, line width=0.6pt, rounded corners=3pt, fill=white, minimum height=0.62cm},
  move title/.style={text=cdMove, font=\scriptsize\bfseries, inner sep=1pt, anchor=west},
  sees/.style={text=cdMove, font=\scriptsize\itshape, inner sep=1pt, anchor=west},  %
  move arrow/.style={draw=cdMove, line width=0.9pt, -{Stealth[length=4pt, width=4pt]}},
  component/.style={draw=cdComp, line width=1.1pt, dash pattern=on 4pt off 2pt, rounded corners=9pt},
  component label/.style={text=cdComp, font=\scriptsize\itshape, fill=white, inner sep=1.5pt},
  note/.style={text=cdNote, font=\scriptsize, inner sep=1pt, align=left},
  box law/.style={font=\scriptsize, inner sep=1pt, align=center},
  req joint/.style={req F, align=center},
  agree rail/.style={draw=black, line width=0.7pt},
  agree dot/.style={circle, fill=black, draw=none, inner sep=0pt, minimum size=3.4pt},
  crossing gap/.style={draw=white, line width=3.4pt},  %
  sketch node/.style={circle, draw=cdMove, fill=white, line width=0.6pt, minimum size=11pt, inner sep=0pt, font=\scriptsize},
  sketch edge/.style={draw=cdMove, line width=0.8pt},
  sketch label/.style={font=\scriptsize, inner sep=1pt, fill=white},
  plot axis/.style={draw=black, line width=0.6pt, -{Stealth[length=4pt, width=4pt]}},
  plot label/.style={font=\scriptsize, inner sep=1pt},
  label leader/.style={draw=black!50, line width=0.4pt},                           %
  feasible set/.style={fill=black!12, draw=none},                                  %
  target line/.style={draw=black!70, line width=0.5pt},                            %
  best response/.style={draw=black, line width=1.5pt},                             %
  cap line/.style={draw=black!55, line width=0.6pt, dash pattern=on 3pt off 2pt},  %
  iterate/.style={circle, draw=black, fill=white, line width=0.5pt, inner sep=0pt, minimum size=4pt},
  iterate step/.style={draw=black!60, line width=0.5pt, -{Stealth[length=3pt, width=3pt]}},
  least point/.style={circle, fill=black, inner sep=0pt, minimum size=6pt},        %
  deviation/.style={draw=black, line width=0.8pt, -{Stealth[length=4.5pt, width=4.5pt]}},  %
}%

\begin{tikzpicture}[cd]
  \coordinate (rimL) at (-3.15,0);
  \coordinate (rimR) at (11.0,0);
  \coordinate (laneMR) at (5.45,0);     %
  \coordinate (laneMB) at (0,-1.95);    %
  \coordinate (laneML) at (-1.4,0);     %
  \coordinate (laneQ) at (-1.85,0);     %
  \coordinate (loopR) at (1.2,0);       %
  \coordinate (loopT) at (0,-3.75);     %
  \coordinate (laneCU) at (2.6,0);      %
  \coordinate (rowC) at (0,-2.75);      %
  \coordinate (laneCD) at (6.2,0);      %
  \coordinate (gap) at (0,-2.75);

  \node[move, minimum width=10.2cm] (st1) at (0.8,2.75) {};
  \node[move title] at ([xshift=1.5mm]st1.west) {move 1};
  \node[player marker, p1] (k1) at ([xshift=14mm]st1.west) {1}; \node[player name] at ([xshift=0.6mm]k1.east) {integrator};
  \node[player marker, p2] (k2) at ([xshift=32.5mm]st1.west) {2}; \node[player name] at ([xshift=0.6mm]k2.east) {battery supplier};
  \node[player marker, p3] (k3) at ([xshift=58mm]st1.west) {3}; \node[player name] at ([xshift=0.6mm]k3.east) {sensor maker};
  \node[player marker, p4] (k4) at ([xshift=80.5mm]st1.west) {4}; \node[player name] at ([xshift=0.6mm]k4.east) {software firm};
  \node[move, minimum width=5.5cm] (st2) at (9.15,2.75) {};
  \node[move title] at ([xshift=1.5mm]st2.west) {move 2};
  \node[player marker, p8] (ka) at ([xshift=14mm]st2.west) {a}; \node[player name] (kaN) at ([xshift=0.6mm]ka.east) {auxiliary};
  \node[sees] (sees2) at ([xshift=1.5mm]kaN.east) {sees};
  \node[player marker, p1] at ([xshift=2.6mm]sees2.east) {1};
  \node[player marker, p2] at ([xshift=6.6mm]sees2.east) {2};
  \node[player marker, p3] at ([xshift=10.8mm]sees2.east) {3};
  \node[player marker, p4] at ([xshift=15.2mm]sees2.east) {4};
  \draw[move arrow] (st1.east) -- (st2.west);

  \node[dp, minimum width=2.1cm, minimum height=2.8cm] (A) at (0,0) {};
  \node[box name] at ([yshift=-3.4mm]A.north) {Airframe};
  \node[owner, p1] (A1) at ([xshift=3.6mm, yshift=3.6mm]A.south west) {1};
  \node[factor] at ([xshift=0.8mm]A1.east) {airframe $a$};

  \node[dp, minimum width=1.9cm, minimum height=2.0cm] (B) at (4.15,-0.45) {};
  \node[box name] at ([yshift=-3.4mm]B.north) {Battery};
  \draw[stripe rule] ($(B.north west)!0.36!(B.south west)$) -- ($(B.north east)!0.36!(B.south east)$);
  \draw[stripe rule] ($(B.north west)!0.68!(B.south west)$) -- ($(B.north east)!0.68!(B.south east)$);
  \node[owner, p2] (B2) at ([xshift=3.6mm, yshift=9.6mm]B.south west) {2};
  \node[factor] at ([xshift=0.8mm]B2.east) {cells $b$};
  \node[owner, p8] (Ba) at ([xshift=3.6mm, yshift=3.2mm]B.south west) {a};
  \node[factor] at ([xshift=0.8mm]Ba.east) {pack $\bar E$};

  \node[dp, minimum width=1.9cm, minimum height=3.2cm] (D) at (8.45,-0.2) {};
  \node[box name] (DN) at ([yshift=-3.4mm]D.north) {Bid};
  \node[no owner] (DO) at ([yshift=-1.4mm]DN.south) {no owner};
  \node[box law, anchor=north] at ([yshift=-0.6mm]DO.south) {$c \succeq \bar c_1$\\$+\, \bar c_2 + \bar c_3$};
  \draw[stripe rule] ($(D.north west)!0.78!(D.south west)$) -- ($(D.north east)!0.78!(D.south east)$);
  \node[owner, p8] (Da) at ([xshift=3.6mm, yshift=3.5mm]D.south west) {a};
  \node[factor] at ([xshift=0.8mm]Da.east) {total cost $c$};

  \node[dp, minimum width=2.3cm, minimum height=1.9cm] (K) at (-0.3,-5.1) {};
  \node[box name] at ([yshift=-3.4mm]K.north) {Perception};
  \draw[stripe rule] ($(K.north west)!0.38!(K.south west)$) -- ($(K.north east)!0.38!(K.south east)$);
  \draw[stripe rule] ($(K.north west)!0.69!(K.south west)$) -- ($(K.north east)!0.69!(K.south east)$);
  \node[owner, p3] (K3) at ([xshift=3.6mm, yshift=8.9mm]K.south west) {3};
  \node[factor] at ([xshift=0.8mm]K3.east) {sensor $s$};
  \node[owner, p4] (K4) at ([xshift=3.6mm, yshift=3.0mm]K.south west) {4};
  \node[factor] at ([xshift=0.8mm]K4.east) {algorithm $g$};

  \coordinate (aP) at ($(A.north west)!0.2!(A.south west)$);
  \draw[Fwire] (aP -| rimL) -- (aP);
  \node[interest marker, p1] at ([xshift=-6.2mm, yshift=2.5mm]aP) {1};
  \node[interest glyph] at ([xshift=-2.8mm, yshift=2.5mm]aP) {\cdMax};
  \node[F name, anchor=north east] at ([xshift=-1.2mm, yshift=-0.8mm]aP) {payload $p$};

  \coordinate (kW) at ($(K.north west)!0.5!(K.south west)$);
  \draw[Fwire] (kW -| rimL) -- (kW);
  \node[interest marker, p1] at ([xshift=-10.2mm, yshift=2.5mm]kW) {1};
  \node[interest marker, p4] at ([xshift=-6.2mm, yshift=2.5mm]kW) {4};
  \node[interest glyph] at ([xshift=-2.8mm, yshift=2.5mm]kW) {\cdMax};
  \node[F name, anchor=north east] at ([xshift=-1.2mm, yshift=-0.8mm]kW) {envelope $w$};

  \node[cmp] (nE) at (2.45,-0.02) {$\preceq$};
  \coordinate (aE) at (A.east |- nE);
  \coordinate (bE) at (B.west |- nE);
  \draw[Rwire] (aE) -- (nE.west);
  \draw[Fwire] (nE.east) -- (bE);
  \node[R name, anchor=south west] at ([xshift=1.2mm]aE) {energy $E$};
  \node[F name, anchor=south east] at ([xshift=-1.2mm]bE) {$\bar E$};

  \node[cmp] (nM) at (2.45,0 |- laneMB) {$\succeq$};
  \coordinate (bM) at ($(B.north east)!0.72!(B.south east)$);
  \coordinate (aM) at ($(A.north west)!0.7!(A.south west)$);
  \draw[Rwire] (bM) -- (bM -| laneMR) |- (nM.east);
  \draw[Fwire] (nM.west) -- (nM -| laneML) |- (aM);
  \node[R name, anchor=south west] at ([xshift=2mm]nM.east) {pack mass $m$};
  \node[F name, anchor=south east] at ([xshift=-2mm]nM.west) {battery bay $\bar m$};

  \node[cmp v] (nQ) at (laneQ |- gap) {$\preceq$};
  \coordinate (kQ) at ($(K.north east)!0.25!(K.south east)$);
  \coordinate (aQ) at ($(A.north west)!0.48!(A.south west)$);
  \draw[Rwire] (kQ) -- (kQ -| loopR) |- (loopT -| laneQ) -- (nQ.west);
  \draw[Fwire] (nQ.east) |- (aQ);
  \node[R name, anchor=south] at (-0.3,0 |- loopT) {power $q$};
  \node[F name, anchor=south east] at ([xshift=-1.2mm]aQ) {avionics $\bar q$};

  \coordinate (aC) at ($(A.north east)!0.16!(A.south east)$);
  \node[cmp] (nC1) at (6.8,0 |- aC) {$\preceq$};
  \coordinate (dA) at (D.west |- nC1);
  \draw[Rwire] (aC) -- (nC1.west);
  \draw[Fwire] (nC1.east) -- (dA);
  \node[R name, anchor=south west] at ([xshift=1.2mm]aC) {price $c_1$};
  \node[F name, anchor=south east] at ([xshift=-0.4mm]dA) {$\bar c_1$};

  \coordinate (bC) at ($(B.north east)!0.25!(B.south east)$);
  \node[cmp] (nC2) at (6.8,0 |- bC) {$\preceq$};
  \coordinate (dB) at (D.west |- nC2);
  \draw[Rwire] (bC) -- (nC2.west);
  \draw[Fwire] (nC2.east) -- (dB);
  \node[interest marker, p2] at ([xshift=3.2mm, yshift=2.5mm]bC) {2};
  \node[interest glyph] at ([xshift=6.4mm, yshift=2.5mm]bC) {\cdMax};
  \node[R name, anchor=north west] at ([xshift=1.2mm, yshift=-0.8mm]bC) {price $c_2$};
  \node[F name, anchor=south east] at ([xshift=-0.4mm]dB) {$\bar c_2$};

  \coordinate (kC) at ($(K.north east)!0.78!(K.south east)$);
  \node[cmp] (nC3) at (4.4,0 |- rowC) {$\preceq$};
  \coordinate (dK) at ($(D.north west)!0.7!(D.south west)$);
  \draw[Rwire] (kC) -- (kC -| laneCU) |- (nC3.west);
  \draw[Fwire] (nC3.east) -- (nC3 -| laneCD) |- (dK);
  \node[interest marker, p3] at ([xshift=3.2mm, yshift=2.5mm]kC) {3};
  \node[interest glyph] at ([xshift=6.4mm, yshift=2.5mm]kC) {\cdMax};
  \node[R name, anchor=north west] at ([xshift=1.2mm, yshift=-0.8mm]kC) {price $c_3$};
  \node[F name, anchor=south east] at ([xshift=-0.4mm]dK) {$\bar c_3$};

  \coordinate (dC) at ($(D.north east)!0.44!(D.south east)$);
  \draw[Rwire] (dC) -- (dC -| rimR);
  \node[interest marker, p1] at ([xshift=3.2mm, yshift=2.5mm]dC) {1};
  \node[interest glyph] at ([xshift=6.4mm, yshift=2.5mm]dC) {\cdMin};
  \node[R name, anchor=north west] at ([xshift=1.2mm, yshift=-0.8mm]dC) {total cost $c$};

  \node[note, anchor=north west] at (-4.3,-6.75) {player interest markers before \cdMax\ maximize the port, player interest markers before \cdMin\ minimize it\\
    dashed rules: one stripe per pick at a node};
\end{tikzpicture}

%% file: figs/drone-pack-menu.tikz
\definecolor{cdF}{HTML}{0E8005}%
\definecolor{cdR}{HTML}{B30306}%
\definecolor{cdI}{HTML}{D6780A}%
\definecolor{cdK}{HTML}{004D7F}%
\definecolor{cdD}{HTML}{800080}%
\providecommand{\cdImpl}[1]{\textcolor{cdI}{#1}}%
\providecommand{\cdDtext}[1]{\textcolor{cdD}{#1}}%
\providecommand{\cdFtext}[1]{\textcolor{cdF}{#1}}%
\providecommand{\cdRtext}[1]{\textcolor{cdR}{#1}}%
\providecommand{\cdKtext}[1]{\textcolor{cdK}{#1}}%

\tikzset{%
  cd/.style={font=\rmfamily, line cap=butt, line join=round, >=Stealth},%
  dp/.style={draw, line width=1.1pt, rounded corners=7pt, fill=white, align=center, inner xsep=5pt, inner ysep=4pt},%
  dp op/.style={dp, rounded corners=6pt, inner sep=2pt},%
  dp container/.style={draw, line width=1.9pt, rounded corners=11pt, inner sep=0pt},%
  cmp/.style={circle, draw, line width=0.6pt, fill=white, inner sep=0pt, minimum size=11.5pt, font=\scriptsize},%
  cmp v/.style={cmp, rotate=90},%
  F/.style={draw=cdF, line width=0.85pt},%
  R/.style={draw=cdR, line width=0.85pt, dash pattern=on 0.7pt off 1.3pt},%
  F dot/.style={-{Circle[length=4.2pt, width=4.2pt]}},%
  R dot/.style={{Circle[length=4.2pt, width=4.2pt]}-},%
  Fwire/.style={F, F dot},%
  Rwire/.style={R, R dot},%
  zoom/.style={draw, line width=0.8pt},%
  stem/.style={draw, line width=0.9pt},%
  choose/.style={draw, line width=1pt, fill=white, isosceles triangle, isosceles triangle apex angle=100,%
                 shape border rotate=-90, inner sep=0pt, align=center, text=cdI},%
  observe/.style={draw, line width=1pt, fill=white, rectangle, align=center, inner sep=3pt},%
  F label/.style={text=cdF, inner sep=1pt, font=\tiny},%
  R label/.style={text=cdR, inner sep=1pt, font=\tiny},%
  I label/.style={text=cdI, inner sep=1pt, font=\tiny},%
  K label/.style={text=cdK, inner sep=1pt, font=\tiny},%
  F big/.style={text=cdF, font=\small\bfseries, inner sep=1pt},%
  R big/.style={text=cdR, font=\small\bfseries, inner sep=1pt},%
  I big/.style={text=cdI, font=\small, inner sep=1pt},%
}%

\definecolor{cdPone}{HTML}{77AADD}%
\definecolor{cdPtwo}{HTML}{FFAABB}%
\definecolor{cdPthree}{HTML}{EEDD88}%
\definecolor{cdPfour}{HTML}{44BB99}%
\definecolor{cdPfive}{HTML}{99DDFF}%
\definecolor{cdPsix}{HTML}{BBCC33}%
\definecolor{cdPseven}{HTML}{AAAA00}%
\definecolor{cdPeight}{HTML}{DDDDDD}%
\definecolor{cdFactor}{HTML}{A05A08}%
\definecolor{cdNone}{HTML}{6A6A6A}%
\definecolor{cdMove}{HTML}{3C3C3C}%
\definecolor{cdComp}{HTML}{7A7A7A}%
\definecolor{cdNote}{HTML}{3C3C3C}%
\providecommand{\cdMax}{$\blacktriangle$}%
\providecommand{\cdMin}{$\blacktriangledown$}%
\providecommand{\cdBot}{$\bot$}%
\providecommand{\cdAssumed}{$^{\dagger}$}%
\tikzset{
  player marker/.style={draw=black, line width=0.5pt, inner sep=0pt, font=\scriptsize\bfseries, text=black},
  p1/.style={circle, minimum size=10pt, fill=cdPone},
  p2/.style={rectangle, minimum size=9pt, fill=cdPtwo},
  p3/.style={diamond, minimum size=11.5pt, fill=cdPthree},
  p4/.style={regular polygon, regular polygon sides=6, minimum size=11.5pt, fill=cdPfour},
  p5/.style={regular polygon, regular polygon sides=5, minimum size=12pt, fill=cdPfive},
  p6/.style={star, star points=6, star point ratio=1.55, minimum size=13pt, fill=cdPsix},
  p7/.style={regular polygon, regular polygon sides=5, shape border rotate=180, minimum size=12pt, fill=cdPseven},
  p8/.style={regular polygon, regular polygon sides=8, minimum size=11pt, fill=cdPeight},
  player name/.style={font=\scriptsize, inner sep=1pt, anchor=west},
  owner/.style={player marker},
  factor/.style={text=cdFactor, font=\scriptsize, inner sep=1pt, anchor=west, align=left},
  box name/.style={font=\small, inner sep=1pt, align=center},
  stripe rule/.style={draw=black!45, line width=0.4pt, dash pattern=on 2pt off 1.5pt},  %
  no owner/.style={text=cdNone, font=\scriptsize\itshape, inner sep=1pt},              %
  interest marker/.style={player marker},
  interest glyph/.style={font=\scriptsize, text=black, inner sep=0pt},
  interest none/.style={font=\scriptsize, text=cdNone, inner sep=0pt},
  F name/.style={F label, font=\scriptsize},
  R name/.style={R label, font=\scriptsize},
  req/.style={draw=black, line width=0.5pt, fill=white, rounded corners=1.5pt, inner sep=1.6pt, font=\scriptsize},
  req F/.style={req, text=cdF, anchor=east},
  req R/.style={req, text=cdR, anchor=west},
  move/.style={draw=cdMove, line width=0.6pt, rounded corners=3pt, fill=white, minimum height=0.62cm},
  move title/.style={text=cdMove, font=\scriptsize\bfseries, inner sep=1pt, anchor=west},
  sees/.style={text=cdMove, font=\scriptsize\itshape, inner sep=1pt, anchor=west},  %
  move arrow/.style={draw=cdMove, line width=0.9pt, -{Stealth[length=4pt, width=4pt]}},
  component/.style={draw=cdComp, line width=1.1pt, dash pattern=on 4pt off 2pt, rounded corners=9pt},
  component label/.style={text=cdComp, font=\scriptsize\itshape, fill=white, inner sep=1.5pt},
  note/.style={text=cdNote, font=\scriptsize, inner sep=1pt, align=left},
  box law/.style={font=\scriptsize, inner sep=1pt, align=center},
  req joint/.style={req F, align=center},
  agree rail/.style={draw=black, line width=0.7pt},
  agree dot/.style={circle, fill=black, draw=none, inner sep=0pt, minimum size=3.4pt},
  crossing gap/.style={draw=white, line width=3.4pt},  %
  sketch node/.style={circle, draw=cdMove, fill=white, line width=0.6pt, minimum size=11pt, inner sep=0pt, font=\scriptsize},
  sketch edge/.style={draw=cdMove, line width=0.8pt},
  sketch label/.style={font=\scriptsize, inner sep=1pt, fill=white},
  plot axis/.style={draw=black, line width=0.6pt, -{Stealth[length=4pt, width=4pt]}},
  plot label/.style={font=\scriptsize, inner sep=1pt},
  label leader/.style={draw=black!50, line width=0.4pt},                           %
  feasible set/.style={fill=black!12, draw=none},                                  %
  target line/.style={draw=black!70, line width=0.5pt},                            %
  best response/.style={draw=black, line width=1.5pt},                             %
  cap line/.style={draw=black!55, line width=0.6pt, dash pattern=on 3pt off 2pt},  %
  iterate/.style={circle, draw=black, fill=white, line width=0.5pt, inner sep=0pt, minimum size=4pt},
  iterate step/.style={draw=black!60, line width=0.5pt, -{Stealth[length=3pt, width=3pt]}},
  least point/.style={circle, fill=black, inner sep=0pt, minimum size=6pt},        %
  deviation/.style={draw=black, line width=0.8pt, -{Stealth[length=4.5pt, width=4.5pt]}},  %
}%

\tikzset{%
  cell/.style={draw=black!40, line width=0.4pt, rounded corners=1.5pt, fill=white, inner sep=0pt},%
  cell feasible/.style={cell, fill=black!12},%
  cell equilibrium/.style={draw=black, line width=1.5pt},%
  cell text/.style={font=\scriptsize, inner sep=0pt, text=black},%
  cell text off/.style={cell text, text=cdNone},%
  cell detail/.style={font=\scriptsize, inner sep=0pt, text=cdNone},%
  fix marker/.style={player marker, scale=0.8},%
  map head/.style={font=\scriptsize, inner sep=1pt, text=cdNote, align=center},%
  block title/.style={font=\scriptsize, inner sep=1pt, align=center},%
  panel title/.style={font=\small, inner sep=1pt, anchor=south west},%
  accepted bar/.style={fill=black!12, draw=none},%
  tick/.style={draw=black, line width=0.5pt},%
  menu line/.style={draw=black!70, line width=0.5pt},%
  design/.style={iterate, minimum size=5pt},%
  hollow point/.style={circle, draw=black, fill=white, line width=0.8pt, inner sep=0pt, minimum size=6pt},%
}%

\begin{tikzpicture}[cd]
  \node[panel title] at (-0.200,4.200) {the pack follows the energy of the airframe};
  \draw[cap line] (1.500,0.000) -- (1.500,3.906);
  \draw[cap line] (3.000,0.000) -- (3.000,3.906);
  \node[plot label, anchor=south] at (1.500,3.906) {small};
  \node[plot label, anchor=south] at (3.000,3.906) {large};
  \draw[menu line] (0.000,0.000) -- (4.500,1.860);
  \node[plot label, anchor=north west] at (4.200,1.736) {standard};
  \draw[menu line] (0.000,0.000) -- (4.500,3.720);
  \node[plot label, anchor=south east] at (4.425,3.658) {dense};
  \node[least point] at (1.500,0.620) {};
  \node[plot label, anchor=north west] at ([xshift=1.2mm, yshift=-0.6mm]1.500,0.620) {\SI{1}{\kilogram}, \SI{1}{\priceUnit}};
  \node[least point] at (1.500,1.240) {};
  \node[plot label, anchor=south east] at ([xshift=-1.2mm, yshift=0.6mm]1.500,1.240) {\SI{0.5}{\kilogram}, \SI{2}{\priceUnit}};
  \node[least point] at (3.000,1.240) {};
  \node[plot label, anchor=north west] at ([xshift=1.2mm, yshift=-0.6mm]3.000,1.240) {\SI{2}{\kilogram}, \SI{2}{\priceUnit}};
  \node[least point] at (3.000,2.480) {};
  \node[plot label, anchor=south east] at ([xshift=-1.2mm, yshift=0.6mm]3.000,2.480) {\SI{1}{\kilogram}, \SI{4}{\priceUnit}};
  \draw[plot axis] (0.000,0.000) -- (4.800,0.000);
  \draw[plot axis] (0.000,0.000) -- (0.000,4.092);
  \draw[tick] (0.000,0.000) -- (0.000,-0.080);
  \node[plot label, anchor=north] at (0.000,-0.100) {$0$};
  \draw[tick] (1.500,0.000) -- (1.500,-0.080);
  \node[plot label, anchor=north] at (1.500,-0.100) {$200$};
  \draw[tick] (3.000,0.000) -- (3.000,-0.080);
  \node[plot label, anchor=north] at (3.000,-0.100) {$400$};
  \draw[tick] (4.500,0.000) -- (4.500,-0.080);
  \node[plot label, anchor=north] at (4.500,-0.100) {$600$};
  \draw[tick] (0.000,0.000) -- (-0.080,0.000);
  \node[plot label, anchor=east] at (-0.100,0.000) {$0$};
  \draw[tick] (0.000,1.240) -- (-0.080,1.240);
  \node[plot label, anchor=east] at (-0.100,1.240) {$2$};
  \draw[tick] (0.000,2.480) -- (-0.080,2.480);
  \node[plot label, anchor=east] at (-0.100,2.480) {$4$};
  \draw[tick] (0.000,3.720) -- (-0.080,3.720);
  \node[plot label, anchor=east] at (-0.100,3.720) {$6$};
  \node[F name, anchor=north east] at (4.800,-0.420) {pack energy $\bar E$ [\si{\watthour}]};
  \node[R name, anchor=south west, rotate=90] at (-0.450,0.124) {pack price $c_2$ [\si{\priceUnit}]};
  \node[panel title] at (8.000,4.200) {blends of \SI{400}{\watthour}: a lighter pack costs more};
  \fill[feasible set] (10.100,3.900) -- (10.100,3.120) -- (11.050,3.120) -- (11.050,2.340) -- (12.000,2.340) -- (12.000,1.560) -- (13.140,1.560) -- (13.140,3.900) -- cycle;
  \draw[menu line] (10.100,3.120) -- (11.050,2.340) -- (12.000,1.560);
  \node[hollow point] at (10.100,3.120) {};
  \node[plot label, anchor=south west] at ([xshift=1.5mm, yshift=1.0mm]10.100,3.120) {lightest};
  \node[hollow point] at (11.050,2.340) {};
  \node[plot label, anchor=south west] at ([xshift=1.5mm, yshift=1.0mm]11.050,2.340) {blend of half};
  \node[hollow point] at (12.000,1.560) {};
  \node[plot label, anchor=south west] at ([xshift=1.5mm, yshift=1.0mm]12.000,1.560) {cheapest};
  \node[plot label, anchor=north west, align=left] at (11.145,1.443) {\SI{1}{\kilogram}: \SI{4}{\priceUnit}\\ \SI{1.5}{\kilogram}: \SI{3}{\priceUnit}\\ \SI{2}{\kilogram}: \SI{2}{\priceUnit}};
  \draw[plot axis] (8.200,0.000) -- (13.520,0.000);
  \draw[plot axis] (8.200,0.000) -- (8.200,4.212);
  \draw[tick] (8.200,0.000) -- (8.200,-0.080);
  \node[plot label, anchor=north] at (8.200,-0.100) {$0$};
  \draw[tick] (10.100,0.000) -- (10.100,-0.080);
  \node[plot label, anchor=north] at (10.100,-0.100) {$1$};
  \draw[tick] (12.000,0.000) -- (12.000,-0.080);
  \node[plot label, anchor=north] at (12.000,-0.100) {$2$};
  \draw[tick] (8.200,0.000) -- (8.120,0.000);
  \node[plot label, anchor=east] at (8.100,0.000) {$0$};
  \draw[tick] (8.200,1.560) -- (8.120,1.560);
  \node[plot label, anchor=east] at (8.100,1.560) {$2$};
  \draw[tick] (8.200,3.120) -- (8.120,3.120);
  \node[plot label, anchor=east] at (8.100,3.120) {$4$};
  \node[R name, anchor=north east] at (13.520,-0.420) {pack mass $m$ [\si{\kilogram}]};
  \node[R name, anchor=south west, rotate=90] at (7.750,0.156) {pack price $c_2$ [\si{\priceUnit}]};
  \node[note, anchor=north west] at (-0.750,-0.950) {left: thin line: the packs that one type of cells offers; dashed line: the energy $E$ that the small or the large airframe requires\\
    \quad filled circle: the pack that payment at cost takes\\
    right: hollow circle: a pack of the blend; gray: the pairs of mass and price that a pack of the blend serves};
\end{tikzpicture}

%% file: figs/drone-bid-ledger.tikz
\definecolor{cdF}{HTML}{0E8005}%
\definecolor{cdR}{HTML}{B30306}%
\definecolor{cdI}{HTML}{D6780A}%
\definecolor{cdK}{HTML}{004D7F}%
\definecolor{cdD}{HTML}{800080}%
\providecommand{\cdImpl}[1]{\textcolor{cdI}{#1}}%
\providecommand{\cdDtext}[1]{\textcolor{cdD}{#1}}%
\providecommand{\cdFtext}[1]{\textcolor{cdF}{#1}}%
\providecommand{\cdRtext}[1]{\textcolor{cdR}{#1}}%
\providecommand{\cdKtext}[1]{\textcolor{cdK}{#1}}%

\tikzset{%
  cd/.style={font=\rmfamily, line cap=butt, line join=round, >=Stealth},%
  dp/.style={draw, line width=1.1pt, rounded corners=7pt, fill=white, align=center, inner xsep=5pt, inner ysep=4pt},%
  dp op/.style={dp, rounded corners=6pt, inner sep=2pt},%
  dp container/.style={draw, line width=1.9pt, rounded corners=11pt, inner sep=0pt},%
  cmp/.style={circle, draw, line width=0.6pt, fill=white, inner sep=0pt, minimum size=11.5pt, font=\scriptsize},%
  cmp v/.style={cmp, rotate=90},%
  F/.style={draw=cdF, line width=0.85pt},%
  R/.style={draw=cdR, line width=0.85pt, dash pattern=on 0.7pt off 1.3pt},%
  F dot/.style={-{Circle[length=4.2pt, width=4.2pt]}},%
  R dot/.style={{Circle[length=4.2pt, width=4.2pt]}-},%
  Fwire/.style={F, F dot},%
  Rwire/.style={R, R dot},%
  zoom/.style={draw, line width=0.8pt},%
  stem/.style={draw, line width=0.9pt},%
  choose/.style={draw, line width=1pt, fill=white, isosceles triangle, isosceles triangle apex angle=100,%
                 shape border rotate=-90, inner sep=0pt, align=center, text=cdI},%
  observe/.style={draw, line width=1pt, fill=white, rectangle, align=center, inner sep=3pt},%
  F label/.style={text=cdF, inner sep=1pt, font=\tiny},%
  R label/.style={text=cdR, inner sep=1pt, font=\tiny},%
  I label/.style={text=cdI, inner sep=1pt, font=\tiny},%
  K label/.style={text=cdK, inner sep=1pt, font=\tiny},%
  F big/.style={text=cdF, font=\small\bfseries, inner sep=1pt},%
  R big/.style={text=cdR, font=\small\bfseries, inner sep=1pt},%
  I big/.style={text=cdI, font=\small, inner sep=1pt},%
}%

\definecolor{cdPone}{HTML}{77AADD}%
\definecolor{cdPtwo}{HTML}{FFAABB}%
\definecolor{cdPthree}{HTML}{EEDD88}%
\definecolor{cdPfour}{HTML}{44BB99}%
\definecolor{cdPfive}{HTML}{99DDFF}%
\definecolor{cdPsix}{HTML}{BBCC33}%
\definecolor{cdPseven}{HTML}{AAAA00}%
\definecolor{cdPeight}{HTML}{DDDDDD}%
\definecolor{cdFactor}{HTML}{A05A08}%
\definecolor{cdNone}{HTML}{6A6A6A}%
\definecolor{cdMove}{HTML}{3C3C3C}%
\definecolor{cdComp}{HTML}{7A7A7A}%
\definecolor{cdNote}{HTML}{3C3C3C}%
\providecommand{\cdMax}{$\blacktriangle$}%
\providecommand{\cdMin}{$\blacktriangledown$}%
\providecommand{\cdBot}{$\bot$}%
\providecommand{\cdAssumed}{$^{\dagger}$}%
\tikzset{
  player marker/.style={draw=black, line width=0.5pt, inner sep=0pt, font=\scriptsize\bfseries, text=black},
  p1/.style={circle, minimum size=10pt, fill=cdPone},
  p2/.style={rectangle, minimum size=9pt, fill=cdPtwo},
  p3/.style={diamond, minimum size=11.5pt, fill=cdPthree},
  p4/.style={regular polygon, regular polygon sides=6, minimum size=11.5pt, fill=cdPfour},
  p5/.style={regular polygon, regular polygon sides=5, minimum size=12pt, fill=cdPfive},
  p6/.style={star, star points=6, star point ratio=1.55, minimum size=13pt, fill=cdPsix},
  p7/.style={regular polygon, regular polygon sides=5, shape border rotate=180, minimum size=12pt, fill=cdPseven},
  p8/.style={regular polygon, regular polygon sides=8, minimum size=11pt, fill=cdPeight},
  player name/.style={font=\scriptsize, inner sep=1pt, anchor=west},
  owner/.style={player marker},
  factor/.style={text=cdFactor, font=\scriptsize, inner sep=1pt, anchor=west, align=left},
  box name/.style={font=\small, inner sep=1pt, align=center},
  stripe rule/.style={draw=black!45, line width=0.4pt, dash pattern=on 2pt off 1.5pt},  %
  no owner/.style={text=cdNone, font=\scriptsize\itshape, inner sep=1pt},              %
  interest marker/.style={player marker},
  interest glyph/.style={font=\scriptsize, text=black, inner sep=0pt},
  interest none/.style={font=\scriptsize, text=cdNone, inner sep=0pt},
  F name/.style={F label, font=\scriptsize},
  R name/.style={R label, font=\scriptsize},
  req/.style={draw=black, line width=0.5pt, fill=white, rounded corners=1.5pt, inner sep=1.6pt, font=\scriptsize},
  req F/.style={req, text=cdF, anchor=east},
  req R/.style={req, text=cdR, anchor=west},
  move/.style={draw=cdMove, line width=0.6pt, rounded corners=3pt, fill=white, minimum height=0.62cm},
  move title/.style={text=cdMove, font=\scriptsize\bfseries, inner sep=1pt, anchor=west},
  sees/.style={text=cdMove, font=\scriptsize\itshape, inner sep=1pt, anchor=west},  %
  move arrow/.style={draw=cdMove, line width=0.9pt, -{Stealth[length=4pt, width=4pt]}},
  component/.style={draw=cdComp, line width=1.1pt, dash pattern=on 4pt off 2pt, rounded corners=9pt},
  component label/.style={text=cdComp, font=\scriptsize\itshape, fill=white, inner sep=1.5pt},
  note/.style={text=cdNote, font=\scriptsize, inner sep=1pt, align=left},
  box law/.style={font=\scriptsize, inner sep=1pt, align=center},
  req joint/.style={req F, align=center},
  agree rail/.style={draw=black, line width=0.7pt},
  agree dot/.style={circle, fill=black, draw=none, inner sep=0pt, minimum size=3.4pt},
  crossing gap/.style={draw=white, line width=3.4pt},  %
  sketch node/.style={circle, draw=cdMove, fill=white, line width=0.6pt, minimum size=11pt, inner sep=0pt, font=\scriptsize},
  sketch edge/.style={draw=cdMove, line width=0.8pt},
  sketch label/.style={font=\scriptsize, inner sep=1pt, fill=white},
  plot axis/.style={draw=black, line width=0.6pt, -{Stealth[length=4pt, width=4pt]}},
  plot label/.style={font=\scriptsize, inner sep=1pt},
  label leader/.style={draw=black!50, line width=0.4pt},                           %
  feasible set/.style={fill=black!12, draw=none},                                  %
  target line/.style={draw=black!70, line width=0.5pt},                            %
  best response/.style={draw=black, line width=1.5pt},                             %
  cap line/.style={draw=black!55, line width=0.6pt, dash pattern=on 3pt off 2pt},  %
  iterate/.style={circle, draw=black, fill=white, line width=0.5pt, inner sep=0pt, minimum size=4pt},
  iterate step/.style={draw=black!60, line width=0.5pt, -{Stealth[length=3pt, width=3pt]}},
  least point/.style={circle, fill=black, inner sep=0pt, minimum size=6pt},        %
  deviation/.style={draw=black, line width=0.8pt, -{Stealth[length=4.5pt, width=4.5pt]}},  %
}%

\begin{tikzpicture}[cd]
  \node[dp, minimum width=2.3cm, minimum height=3.3cm] (D) at (3.55,0) {};
  \node[box name] (DN) at ([yshift=-3.6mm]D.north) {Bid};
  \node[no owner] (DO) at ([yshift=-1.4mm]DN.south) {no owner};
  \node[box law] at ([yshift=-3mm]D.center) {$c \succeq \bar c_1 + \bar c_2 + \bar c_3$};
  \node[dp, minimum width=2.3cm, minimum height=3.3cm] (L) at (11.35,0) {};
  \node[box name] (LN) at ([yshift=-3.6mm]L.north) {Ledger};
  \node[no owner] (LO) at ([yshift=-1.4mm]LN.south) {no owner};
  \node[box law] at ([yshift=-3mm]L.center) {$\varepsilon \succeq \bar\varepsilon_1 + \bar\varepsilon_2 + \bar\varepsilon_3$};
  \coordinate (rowA) at (0,1.05);
  \coordinate (rowB) at (0,0);
  \coordinate (rowC) at (0,-1.05);
  \coordinate (top) at (0,2.2);
  \draw[sketch edge] (D.north) -- (D.north |- top) -- (L.north |- top) -- (L.north);
  \node[note, fill=white, inner sep=3pt, align=center] at (7.45,2.2) {the same design problem};

  \coordinate (pA) at (0.1,0 |- rowA);
  \node[cmp] (nA) at (1.6,0 |- rowA) {$\preceq$};
  \draw[Rwire] (pA) -- (nA.west);
  \draw[Fwire] (nA.east) -- (D.west |- nA);
  \node[note, anchor=east] at ([xshift=-1mm]pA) {airframe};
  \node[R name, anchor=north west] at ([xshift=1mm, yshift=-0.8mm]pA) {price $c_1$};
  \node[F name, anchor=south east] at ([xshift=-1mm, yshift=0.4mm]D.west |- nA) {$\bar c_1$};

  \coordinate (pB) at (0.1,0 |- rowB);
  \node[cmp] (nB) at (1.6,0 |- rowB) {$\preceq$};
  \draw[Rwire] (pB) -- (nB.west);
  \draw[Fwire] (nB.east) -- (D.west |- nB);
  \node[note, anchor=east] at ([xshift=-1mm]pB) {pack};
  \node[interest marker, p2] at ([xshift=4mm, yshift=2.5mm]pB) {2};
  \node[interest glyph] at ([xshift=7.2mm, yshift=2.5mm]pB) {\cdMax};
  \node[R name, anchor=north west] at ([xshift=1mm, yshift=-0.8mm]pB) {price $c_2$};
  \node[F name, anchor=south east] at ([xshift=-1mm, yshift=0.4mm]D.west |- nB) {$\bar c_2$};

  \coordinate (pC) at (0.1,0 |- rowC);
  \node[cmp] (nC) at (1.6,0 |- rowC) {$\preceq$};
  \draw[Rwire] (pC) -- (nC.west);
  \draw[Fwire] (nC.east) -- (D.west |- nC);
  \node[note, anchor=east] at ([xshift=-1mm]pC) {kit};
  \node[interest marker, p3] at ([xshift=4mm, yshift=2.5mm]pC) {3};
  \node[interest glyph] at ([xshift=7.2mm, yshift=2.5mm]pC) {\cdMax};
  \node[R name, anchor=north west] at ([xshift=1mm, yshift=-0.8mm]pC) {price $c_3$};
  \node[F name, anchor=south east] at ([xshift=-1mm, yshift=0.4mm]D.west |- nC) {$\bar c_3$};

  \draw[Rwire] (D.east) -- ([xshift=1.5cm]D.east);
  \node[interest marker, p1] at ([xshift=4mm, yshift=2.5mm]D.east) {1};
  \node[interest glyph] at ([xshift=7.2mm, yshift=2.5mm]D.east) {\cdMin};
  \node[R name, anchor=north west] at ([xshift=1mm, yshift=-0.8mm]D.east) {total cost $c$};

  \coordinate (eA) at (7.7,0 |- rowA);
  \node[cmp] (mA) at (9.4,0 |- rowA) {$\preceq$};
  \draw[Rwire] (eA) -- (mA.west);
  \draw[Fwire] (mA.east) -- (L.west |- mA);
  \node[note, anchor=east] at ([xshift=-1mm]eA) {airframe};
  \node[R name, anchor=north west] at ([xshift=1mm, yshift=-0.8mm]eA) {emission $\varepsilon_1$};
  \node[F name, anchor=south east] at ([xshift=-1mm, yshift=0.4mm]L.west |- mA) {$\bar\varepsilon_1$};

  \coordinate (eB) at (7.7,0 |- rowB);
  \node[cmp] (mB) at (9.4,0 |- rowB) {$\preceq$};
  \draw[Rwire] (eB) -- (mB.west);
  \draw[Fwire] (mB.east) -- (L.west |- mB);
  \node[note, anchor=east] at ([xshift=-1mm]eB) {pack};
  \node[R name, anchor=north west] at ([xshift=1mm, yshift=-0.8mm]eB) {emission $\varepsilon_2$};
  \node[F name, anchor=south east] at ([xshift=-1mm, yshift=0.4mm]L.west |- mB) {$\bar\varepsilon_2$};

  \coordinate (eC) at (7.7,0 |- rowC);
  \node[cmp] (mC) at (9.4,0 |- rowC) {$\preceq$};
  \draw[Rwire] (eC) -- (mC.west);
  \draw[Fwire] (mC.east) -- (L.west |- mC);
  \node[note, anchor=east] at ([xshift=-1mm]eC) {kit};
  \node[R name, anchor=north west] at ([xshift=1mm, yshift=-0.8mm]eC) {emission $\varepsilon_3$};
  \node[F name, anchor=south east] at ([xshift=-1mm, yshift=0.4mm]L.west |- mC) {$\bar\varepsilon_3$};

  \draw[Rwire] (L.east) -- ([xshift=2.2cm]L.east);
  \node[interest marker, p1] at ([xshift=4mm, yshift=2.5mm]L.east) {1};
  \node[interest marker, p2] at ([xshift=8mm, yshift=2.5mm]L.east) {2};
  \node[interest marker, p3] at ([xshift=12.2mm, yshift=2.5mm]L.east) {3};
  \node[interest marker, p4] at ([xshift=16.6mm, yshift=2.5mm]L.east) {4};
  \node[interest glyph] at ([xshift=20mm, yshift=2.5mm]L.east) {\cdMin};
  \node[R name, anchor=north west] at ([xshift=1mm, yshift=-0.8mm]L.east) {total emission $\varepsilon$};

  \coordinate (cO) at (0.4,-3.5);
  \coordinate (cC) at (1.6,-3.5);
  \coordinate (cB) at (4.6,-3.5);
  \coordinate (cE) at (6.0,-3.5);
  \fill[feasible set] ([yshift=-1.2mm]cC) rectangle ([yshift=1.2mm]cE);
  \draw[plot axis] (cO) -- ([xshift=2mm]cE) node[plot label, anchor=west] {$c$};
  \node[least point] at (cC) {};
  \node[least point] at (cB) {};
  \node[interest marker, p1] (cM1) at ([yshift=8.5mm]cC) {1};
  \draw[deviation] ([yshift=-0.5mm]cM1.south) -- ([yshift=1.6mm]cC);
  \node[interest marker, p2] (cM2) at ([yshift=8.5mm]cB) {2};
  \draw[deviation] ([yshift=-0.5mm]cM2.south) -- ([yshift=1.6mm]cB);
  \node[plot label, anchor=north, align=center] at ([yshift=-2.5mm]cC) {payment at cost:\\sum of the least prices};
  \node[plot label, anchor=north, align=center] at ([yshift=-2.5mm]cB) {full budget: largest total\\that the customer accepts};

  \coordinate (gO) at (8.2,-3.5);
  \coordinate (gC) at (9.8,-3.5);
  \coordinate (gE) at (13.8,-3.5);
  \fill[feasible set] ([yshift=-1.2mm]gC) rectangle ([yshift=1.2mm]gE);
  \draw[plot axis] (gO) -- ([xshift=2mm]gE) node[plot label, anchor=west] {$\varepsilon$};
  \node[least point] at (gC) {};
  \node[interest marker, p1] at ([xshift=-6.3mm, yshift=8.5mm]gC) {1};
  \node[interest marker, p2] at ([xshift=-2.3mm, yshift=8.5mm]gC) {2};
  \node[interest marker, p3] at ([xshift=1.9mm, yshift=8.5mm]gC) {3};
  \node[interest marker, p4] at ([xshift=6.3mm, yshift=8.5mm]gC) {4};
  \draw[deviation] ([yshift=6.2mm]gC) -- ([yshift=1.6mm]gC);
  \node[plot label, anchor=north, align=center] at ([yshift=-2.5mm]gC) {least emission:\\sum of the emissions of the parts};
\end{tikzpicture}

%% file: figs/mirrored-port.tikz
\definecolor{cdF}{HTML}{0E8005}%
\definecolor{cdR}{HTML}{B30306}%
\definecolor{cdI}{HTML}{D6780A}%
\definecolor{cdK}{HTML}{004D7F}%
\definecolor{cdD}{HTML}{800080}%
\providecommand{\cdImpl}[1]{\textcolor{cdI}{#1}}%
\providecommand{\cdDtext}[1]{\textcolor{cdD}{#1}}%
\providecommand{\cdFtext}[1]{\textcolor{cdF}{#1}}%
\providecommand{\cdRtext}[1]{\textcolor{cdR}{#1}}%
\providecommand{\cdKtext}[1]{\textcolor{cdK}{#1}}%

\tikzset{%
  cd/.style={font=\rmfamily, line cap=butt, line join=round, >=Stealth},%
  dp/.style={draw, line width=1.1pt, rounded corners=7pt, fill=white, align=center, inner xsep=5pt, inner ysep=4pt},%
  dp op/.style={dp, rounded corners=6pt, inner sep=2pt},%
  dp container/.style={draw, line width=1.9pt, rounded corners=11pt, inner sep=0pt},%
  cmp/.style={circle, draw, line width=0.6pt, fill=white, inner sep=0pt, minimum size=11.5pt, font=\scriptsize},%
  cmp v/.style={cmp, rotate=90},%
  F/.style={draw=cdF, line width=0.85pt},%
  R/.style={draw=cdR, line width=0.85pt, dash pattern=on 0.7pt off 1.3pt},%
  F dot/.style={-{Circle[length=4.2pt, width=4.2pt]}},%
  R dot/.style={{Circle[length=4.2pt, width=4.2pt]}-},%
  Fwire/.style={F, F dot},%
  Rwire/.style={R, R dot},%
  zoom/.style={draw, line width=0.8pt},%
  stem/.style={draw, line width=0.9pt},%
  choose/.style={draw, line width=1pt, fill=white, isosceles triangle, isosceles triangle apex angle=100,%
                 shape border rotate=-90, inner sep=0pt, align=center, text=cdI},%
  observe/.style={draw, line width=1pt, fill=white, rectangle, align=center, inner sep=3pt},%
  F label/.style={text=cdF, inner sep=1pt, font=\tiny},%
  R label/.style={text=cdR, inner sep=1pt, font=\tiny},%
  I label/.style={text=cdI, inner sep=1pt, font=\tiny},%
  K label/.style={text=cdK, inner sep=1pt, font=\tiny},%
  F big/.style={text=cdF, font=\small\bfseries, inner sep=1pt},%
  R big/.style={text=cdR, font=\small\bfseries, inner sep=1pt},%
  I big/.style={text=cdI, font=\small, inner sep=1pt},%
}%

\definecolor{cdPone}{HTML}{77AADD}%
\definecolor{cdPtwo}{HTML}{FFAABB}%
\definecolor{cdPthree}{HTML}{EEDD88}%
\definecolor{cdPfour}{HTML}{44BB99}%
\definecolor{cdPfive}{HTML}{99DDFF}%
\definecolor{cdPsix}{HTML}{BBCC33}%
\definecolor{cdPseven}{HTML}{AAAA00}%
\definecolor{cdPeight}{HTML}{DDDDDD}%
\definecolor{cdFactor}{HTML}{A05A08}%
\definecolor{cdNone}{HTML}{6A6A6A}%
\definecolor{cdMove}{HTML}{3C3C3C}%
\definecolor{cdComp}{HTML}{7A7A7A}%
\definecolor{cdNote}{HTML}{3C3C3C}%
\providecommand{\cdMax}{$\blacktriangle$}%
\providecommand{\cdMin}{$\blacktriangledown$}%
\providecommand{\cdBot}{$\bot$}%
\providecommand{\cdAssumed}{$^{\dagger}$}%
\tikzset{
  player marker/.style={draw=black, line width=0.5pt, inner sep=0pt, font=\scriptsize\bfseries, text=black},
  p1/.style={circle, minimum size=10pt, fill=cdPone},
  p2/.style={rectangle, minimum size=9pt, fill=cdPtwo},
  p3/.style={diamond, minimum size=11.5pt, fill=cdPthree},
  p4/.style={regular polygon, regular polygon sides=6, minimum size=11.5pt, fill=cdPfour},
  p5/.style={regular polygon, regular polygon sides=5, minimum size=12pt, fill=cdPfive},
  p6/.style={star, star points=6, star point ratio=1.55, minimum size=13pt, fill=cdPsix},
  p7/.style={regular polygon, regular polygon sides=5, shape border rotate=180, minimum size=12pt, fill=cdPseven},
  p8/.style={regular polygon, regular polygon sides=8, minimum size=11pt, fill=cdPeight},
  player name/.style={font=\scriptsize, inner sep=1pt, anchor=west},
  owner/.style={player marker},
  factor/.style={text=cdFactor, font=\scriptsize, inner sep=1pt, anchor=west, align=left},
  box name/.style={font=\small, inner sep=1pt, align=center},
  stripe rule/.style={draw=black!45, line width=0.4pt, dash pattern=on 2pt off 1.5pt},  %
  no owner/.style={text=cdNone, font=\scriptsize\itshape, inner sep=1pt},              %
  interest marker/.style={player marker},
  interest glyph/.style={font=\scriptsize, text=black, inner sep=0pt},
  interest none/.style={font=\scriptsize, text=cdNone, inner sep=0pt},
  F name/.style={F label, font=\scriptsize},
  R name/.style={R label, font=\scriptsize},
  req/.style={draw=black, line width=0.5pt, fill=white, rounded corners=1.5pt, inner sep=1.6pt, font=\scriptsize},
  req F/.style={req, text=cdF, anchor=east},
  req R/.style={req, text=cdR, anchor=west},
  move/.style={draw=cdMove, line width=0.6pt, rounded corners=3pt, fill=white, minimum height=0.62cm},
  move title/.style={text=cdMove, font=\scriptsize\bfseries, inner sep=1pt, anchor=west},
  sees/.style={text=cdMove, font=\scriptsize\itshape, inner sep=1pt, anchor=west},  %
  move arrow/.style={draw=cdMove, line width=0.9pt, -{Stealth[length=4pt, width=4pt]}},
  component/.style={draw=cdComp, line width=1.1pt, dash pattern=on 4pt off 2pt, rounded corners=9pt},
  component label/.style={text=cdComp, font=\scriptsize\itshape, fill=white, inner sep=1.5pt},
  note/.style={text=cdNote, font=\scriptsize, inner sep=1pt, align=left},
  box law/.style={font=\scriptsize, inner sep=1pt, align=center},
  req joint/.style={req F, align=center},
  agree rail/.style={draw=black, line width=0.7pt},
  agree dot/.style={circle, fill=black, draw=none, inner sep=0pt, minimum size=3.4pt},
  crossing gap/.style={draw=white, line width=3.4pt},  %
  sketch node/.style={circle, draw=cdMove, fill=white, line width=0.6pt, minimum size=11pt, inner sep=0pt, font=\scriptsize},
  sketch edge/.style={draw=cdMove, line width=0.8pt},
  sketch label/.style={font=\scriptsize, inner sep=1pt, fill=white},
  plot axis/.style={draw=black, line width=0.6pt, -{Stealth[length=4pt, width=4pt]}},
  plot label/.style={font=\scriptsize, inner sep=1pt},
  label leader/.style={draw=black!50, line width=0.4pt},                           %
  feasible set/.style={fill=black!12, draw=none},                                  %
  target line/.style={draw=black!70, line width=0.5pt},                            %
  best response/.style={draw=black, line width=1.5pt},                             %
  cap line/.style={draw=black!55, line width=0.6pt, dash pattern=on 3pt off 2pt},  %
  iterate/.style={circle, draw=black, fill=white, line width=0.5pt, inner sep=0pt, minimum size=4pt},
  iterate step/.style={draw=black!60, line width=0.5pt, -{Stealth[length=3pt, width=3pt]}},
  least point/.style={circle, fill=black, inner sep=0pt, minimum size=6pt},        %
  deviation/.style={draw=black, line width=0.8pt, -{Stealth[length=4.5pt, width=4.5pt]}},  %
}%

\begin{tikzpicture}[cd]
  \node[dp, minimum width=2.2cm, minimum height=2.9cm] (V) at (0,0) {};
  \node[box name] at ([yshift=-3.4mm]V.north) {Node $v$};
  \node[dp, minimum width=2.6cm, minimum height=2.9cm] (W) at (8.0,0) {};
  \node[box name] at ([yshift=-3.4mm]W.north) {Node $v$, mirrored};

  \coordinate (fLa) at ([yshift=8.5mm]V.west);
  \coordinate (fLb) at (V.west);
  \draw[Fwire] ([xshift=-12mm]fLa) -- (fLa);
  \draw[Fwire] ([xshift=-12mm]fLb) -- (fLb);
  \node[F name, anchor=east] at ([xshift=-12.6mm]fLa) {$f_1$};
  \node[F name, anchor=east] at ([xshift=-12.6mm]fLb) {$f_{n_v}$};
  \node[F name] at ([xshift=-6mm, yshift=4.8mm]fLb) {$\vdots$};

  \coordinate (rLa) at ([yshift=8.5mm]V.east);
  \coordinate (rLb) at ([yshift=-8.5mm]V.east);
  \draw[Rwire] (rLa) -- ([xshift=12mm]rLa);
  \draw[Rwire] (rLb) -- ([xshift=12mm]rLb);
  \node[R name, anchor=west] at ([xshift=12.6mm]rLa) {$r_1$};
  \node[R name, anchor=west] at ([xshift=12.6mm]rLb) {$r_{m_v}$};
  \node[R name] at ([xshift=10.5mm, yshift=-3.4mm]rLa) {$\vdots$};
  \node[R name] at ([xshift=10.5mm, yshift=5.1mm]rLb) {$\vdots$};

  \coordinate (qL) at (V.east);
  \draw[Rwire] (qL) -- ([xshift=12mm]qL);
  \node[interest marker, p1] at ([xshift=3.2mm, yshift=2.5mm]qL) {1};
  \node[interest glyph] at ([xshift=6.4mm, yshift=2.5mm]qL) {\cdMax};
  \node[R name, anchor=north west] at ([xshift=1.2mm, yshift=-0.8mm]qL) {$q$};

  \coordinate (fRa) at ([yshift=8.5mm]W.west);
  \coordinate (fRb) at (W.west);
  \draw[Fwire] ([xshift=-12mm]fRa) -- (fRa);
  \draw[Fwire] ([xshift=-12mm]fRb) -- (fRb);
  \node[F name, anchor=east] at ([xshift=-12.6mm]fRa) {$f_1$};
  \node[F name, anchor=east] at ([xshift=-12.6mm]fRb) {$f_{n_v}$};
  \node[F name] at ([xshift=-6mm, yshift=4.8mm]fRb) {$\vdots$};

  \coordinate (rRa) at ([yshift=8.5mm]W.east);
  \coordinate (rRb) at ([yshift=-8.5mm]W.east);
  \draw[Rwire] (rRa) -- ([xshift=12mm]rRa);
  \draw[Rwire] (rRb) -- ([xshift=12mm]rRb);
  \node[R name, anchor=west] at ([xshift=12.6mm]rRa) {$r_1$};
  \node[R name, anchor=west] at ([xshift=12.6mm]rRb) {$r_{m_v}$};
  \node[R name] at ([xshift=10.5mm, yshift=-3.4mm]rRa) {$\vdots$};
  \node[R name] at ([xshift=10.5mm, yshift=5.1mm]rRb) {$\vdots$};

  \coordinate (qR) at (W.east);
  \draw[Rwire] (qR) -- ([xshift=12mm]qR);
  \node[interest none] at ([xshift=3.2mm, yshift=2.5mm]qR) {\cdBot};
  \node[R name, anchor=north west] at ([xshift=1.2mm, yshift=-0.8mm]qR) {$q$};

  \coordinate (mR) at ([yshift=-8.5mm]W.west);
  \draw[Fwire] ([xshift=-12mm]mR) -- (mR);
  \node[interest marker, p1] at ([xshift=-6.2mm, yshift=2.5mm]mR) {1};
  \node[interest glyph] at ([xshift=-2.8mm, yshift=2.5mm]mR) {\cdMax};
  \node[F name, anchor=east] at ([xshift=-12.6mm]mR) {new port $\tilde q$};
  \node[box law] at ([yshift=-4.3mm]W.center) {$\tilde q \preceq q$};

  \draw[move arrow] (3.55,0) -- node[above, font=\scriptsize, text=cdMove, inner sep=2pt, align=center]{mirror $q$} (4.25,0);

  \node[note, anchor=north] at (4.0,-1.75) {a player interest marker before \cdMax\ maximizes the port, and \cdBot\ marks a port that no player is interested in};
\end{tikzpicture}

%% file: sections/equilibria.tex
\section{Design games and their equilibria under an environment requirement}
\label{sec:equilibria}

In this section, we define the game that a co-design diagram with players and interests gives under an environment requirement and an auxiliary strategy, and we ask two questions about its equilibria.
How do the equilibria relate to the designs that are best for the system as a whole by a given criterion, such as the least system-level resource that a co-design query minimizes?
Which equilibria persist when the requirement changes?
\Cref{sec:games-poset-outcomes} recalls games whose outcomes lie in \glsplposet.
\Cref{sec:game-of-diagram} defines the design game, in which an infeasible action profile gives every player an outcome below every outcome of a feasible action profile.
\Cref{sec:equilibria-optimal-designs} answers the first question by conditions at one design under which a best design is or is not an equilibrium, and under which a feasible design that is not best is no equilibrium.
The conditions concern the interests of the players and the changes that one player can make at the design.
\Cref{sec:requirement-equilibria} answers the second question.
The examples follow the \glsuav from the customer of stage 4 to the motivations of stage 5.
Deviations of several players together and an order of moves change assumptions of this game, and \cref{sec:coalitions,sec:order-of-moves} treat them as extensions.

\subsection{Games with outcomes in posets}
\label{sec:games-poset-outcomes}

The outcomes of a player of \cref{sec:games-from-diagrams} form a \glsposet, so a player may be unable to rank two outcomes.
Games with such outcomes generalize games with vector payoffs~\cite{shapley1959vector} and posetal games~\cite{zanardi2022posetal}.

\begin{definition}[Games with outcomes in posets and Nash equilibria]
  \label{def:nash-equilibrium}
  A \emph{game with outcomes in \glsplposet} is a tuple $\tup{\PlayersN, \tupWithIndex{\actionSpaceAOf{\playerAlpha}}{\playerAlpha \in \PlayersN}, \tupWithIndex{\outcomeSpaceOf{\playerAlpha}}{\playerAlpha \in \PlayersN}, \tupWithIndex{\outcomeMapOf{\playerAlpha}}{\playerAlpha \in \PlayersN}}$ with
  \begin{itemize}[nosep]
    \item a finite set $\PlayersN$ of players;
    \item a set $\actionSpaceAOf{\playerAlpha}$ of actions of each player $\playerAlpha \in \PlayersN$;
    \item a \glsposet $\outcomeSpaceOf{\playerAlpha}$ of outcomes of each player $\playerAlpha$, in which the player prefers larger outcomes;
    \item an \emph{outcome map} $\outcomeMapOf{\playerAlpha} \colon \setproductIndex{\playerBeta \in \PlayersN} \actionSpaceAOf{\playerBeta} \mapArr \outcomeSpaceOf{\playerAlpha}$ of each player $\playerAlpha$.
  \end{itemize}
  For an action profile $\actionProfile = \tupWithIndex{\impOf{\playerBeta}}{\playerBeta \in \PlayersN}$, a player $\playerAlpha$ and an action $\impOf{\playerAlpha}' \in \actionSpaceAOf{\playerAlpha}$, the action profile $\tup{\impOf{\playerAlpha}', \actionProfileOf{-\playerAlpha}}$ replaces the action of $\playerAlpha$ in $\actionProfile$ by $\impOf{\playerAlpha}'$.
  The action profile $\actionProfile$ is a \emph{Nash equilibrium}~\cite{nash1950} when no player $\playerAlpha \in \PlayersN$ has an action $\impOf{\playerAlpha}' \in \actionSpaceAOf{\playerAlpha}$ with
  \begin{equation*}
    \outcomeMapOf{\playerAlpha}(\actionProfile) \posetlt \outcomeMapOf{\playerAlpha}(\tup{\impOf{\playerAlpha}', \actionProfileOf{-\playerAlpha}}),
  \end{equation*}
  where $\poselx \posetlt \posely$ means that $\poselx \posetleq \posely$ and $\poselx \neq \posely$.
\end{definition}

In words, an action profile is a Nash equilibrium when no player can obtain a strictly larger outcome by changing its own action while the other players keep theirs.
A deviation to an outcome that is incomparable with the current one does not count, because the player cannot rank the two.
When the outcomes are tuples of values of interest in the product order, as below, a deviation counts exactly when it leaves each value of interest at least as good and makes at least one of them better.
Two games are equal when they have the same players, action sets, outcome \glsplposet and outcome maps, and equal games have the same Nash equilibria.

Posetal games~\cite{zanardi2022posetal} also order the outcomes of each player partially, through a partial order of priorities among metrics.
In a posetal game, two outcomes of a player can be indifferent without being equal.
Merging the outcomes that a player finds indifferent turns a posetal game into a game with outcomes in \glsplposet, and the merge keeps the weak Nash equilibria of posetal games.
The Nash equilibrium of \cref{def:nash-equilibrium} is thus the weak Nash equilibrium of posetal games, read in a \glsposet of outcomes.

\subsection{The design game from a diagram under an environment requirement}
\label{sec:game-of-diagram}

The players of a diagram choose their actions, and the auxiliary player then picks a valuation for the requirement at hand.
The outcome of a player is the tuple of the values that the picked valuation gives to the ports in which the player is interested.

\begin{definition}[Design game from a diagram]
  \label{def:game-from-diagram-and-environment-requirement}
  Let $\diagramD$ be a co-design diagram with players and interests, $\dprb \in \dpOf{\resPosetR}{\funPosetF}$ an environment requirement as in \cref{def:environment-requirement}, and $\auxStrategy$ an auxiliary strategy.
  The \emph{design game from $\diagramD$} under $\dprb$ and $\auxStrategy$ is the game $\designGameOf{\diagramD}{\dprb}{\auxStrategy}$ with outcomes in \glsplposet that has
  \begin{itemize}[nosep]
    \item the players $\PlayersN$;
    \item the action set $\impSetOf{\playerAlpha}$ of each player $\playerAlpha$;
    \item the outcome \glsposet $\outcomeSpaceOf{\playerAlpha} \setsum \set{\inffeas}$ of each player $\playerAlpha$, in which the outcome $\inffeas$ lies below every element of $\outcomeSpaceOf{\playerAlpha}$;
    \item the outcome map $\outcomeMapOf{\playerAlpha, \dprb, \auxStrategy}$ of each player $\playerAlpha$ defined below.
  \end{itemize}
  The outcome map sends each action profile $\actionProfile$ to
  \begin{equation*}
    \outcomeMapOf{\playerAlpha, \dprb, \auxStrategy}(\actionProfile) \defeq
    \begin{cases}
      \auxStrategy(\actionProfile, \dprb)_{\interestPortsOf{\playerAlpha}} & \text{if } \portValSetOf{\actionProfile, \dprb} \neq \emptySet,\\
      \inffeas & \text{otherwise}.
    \end{cases}
  \end{equation*}
\end{definition}

An action profile $\actionProfile$ satisfies $\dprb$, and is \emph{feasible}, when $\portValSetOf{\actionProfile, \dprb} \neq \emptySet$, that is, when the system that the actions define can be built so that the environment accepts it.
An action profile that does not satisfy $\dprb$ is \emph{infeasible}.
An action profile is \emph{consistent} when $\portValSetOf{\actionProfile} \neq \emptySet$, and \emph{inconsistent} otherwise, when no valuation respects the implementations and the edges.
An infeasible action profile is therefore either inconsistent, or consistent but infeasible, when the environment accepts none of its valuations.
\Cref{tab:profile-terms} gathers these terms.

\begin{table}[!htb]
  \centering
  \caption{The terms for an action profile $\actionProfile$ under an environment requirement $\dprb$, in complementary pairs.
    The terms in one cell are synonyms.}
  \label{tab:profile-terms}
  \footnotesize
  \begin{tabular}{@{}>{\raggedright\arraybackslash}p{\dimexpr0.24\linewidth-2\tabcolsep\relax}>{\raggedright\arraybackslash}p{\dimexpr0.26\linewidth-2\tabcolsep\relax}>{\raggedright\arraybackslash}p{\dimexpr0.24\linewidth-2\tabcolsep\relax}>{\raggedright\arraybackslash}p{\dimexpr0.26\linewidth-2\tabcolsep\relax}@{}}
    \toprule
    Term & Condition & Complement & Condition \\
    \midrule
    Consistent & $\portValSetOf{\actionProfile} \neq \emptySet$ & Inconsistent & $\portValSetOf{\actionProfile} = \emptySet$ \\
    Feasible, satisfies $\dprb$ & $\portValSetOf{\actionProfile, \dprb} \neq \emptySet$ & Infeasible, a failure & $\portValSetOf{\actionProfile, \dprb} = \emptySet$ \\
    Feasible equilibrium & A Nash equilibrium of $\designGameOf{\diagramD}{\dprb}{\auxStrategy}$ that satisfies $\dprb$ & Infeasible equilibrium & A Nash equilibrium of $\designGameOf{\diagramD}{\dprb}{\auxStrategy}$ that does not satisfy $\dprb$ \\
    \bottomrule
  \end{tabular}
\end{table}

Both kinds of infeasible action profiles give every player the outcome $\inffeas$, which models a project that fails and which every player ranks below every project that succeeds.
Every player thus needs an action profile that satisfies $\dprb$, so the players cooperate to meet the requirement, while their interests may conflict and make them compete.
The requirement and the edges constrain the actions of all the players jointly, as the shared constraints of a generalized Nash equilibrium problem do~\cite{facchinei2007}.
An action profile that violates them is not excluded from the game, and it gives every player the outcome $\inffeas$ instead.
Conversely, every finite generalized Nash equilibrium problem with shared constraints gives a design game whose feasible Nash equilibria are its generalized Nash equilibria, by \cref{lem:universality}.
The outcome of a player depends on the actions of the other players in three ways, through whether the action profile satisfies $\dprb$, through the ports in which the player is interested at nodes that others design, and through the valuation that the auxiliary player picks.

Like a posetal game~\cite{zanardi2022posetal}, the design game from a diagram gives each player outcomes that the player may be unable to rank.
The two games differ in where the outcomes and the feasibility come from.
The outcomes of a posetal game are metrics of the joint decisions, ordered by the priorities of the player.
The outcomes of the design game from a diagram are the values of interest of the valuation that the auxiliary player picks, in the product order.
An action profile that the edges or the requirement rule out receives the outcome $\inffeas$.

The game $\designGameOf{\diagramD}{\dprb}{\auxStrategy}$ depends on the auxiliary strategy $\auxStrategy$ only through the valuations $\auxStrategy(\actionProfile, \dprb)$ for the requirement $\dprb$ at hand.
A diagram and a requirement thus give one game for each auxiliary strategy, and two auxiliary strategies that pick the same valuations at the action profiles that satisfy $\dprb$ give the same game.
The auxiliary strategy is the one part of the game that either the environment prescribes or the parties agree on before they act.
A customer may prescribe payment at cost, under which the auxiliary player pays each part its price and charges the customer their sum.
The suppliers and the integrator may instead agree to share the surplus that the customer leaves, as the midpoint and the full budget of \cref{ex:drone-bid-spectrum} do.
Both auxiliary strategies can meet the same requirement, and they give different games, as \cref{ex:drone-bid-rules} shows.
When the parties of a co-design game would choose different auxiliary strategies, the game has no plausible auxiliary strategy, as \cref{rem:pareto-strategy-choice} discusses, and \cref{sec:discussion-auxiliary-player} returns to the choice of the auxiliary strategy.
The results of this section therefore hold for a given auxiliary strategy, and each result names the property of the auxiliary strategy that its proof uses.

\begin{remark}[Feasible and infeasible equilibria]
  \label{rem:feasible-and-infeasible-equilibria}
  We call a Nash equilibrium of $\designGameOf{\diagramD}{\dprb}{\auxStrategy}$ \emph{feasible} when its action profile satisfies $\dprb$, and \emph{infeasible} otherwise.
  The paper uses this one notion of equilibrium, which includes the infeasible equilibria.
  Every player has the outcome $\inffeas$ at an action profile that does not satisfy $\dprb$.
  A deviation to an action profile that satisfies $\dprb$ gives the deviating player an outcome above $\inffeas$, and a deviation to another action profile that does not satisfy $\dprb$ leaves its outcome at $\inffeas$.
  An infeasible action profile is therefore a Nash equilibrium exactly when no player can make it satisfy $\dprb$ by changing its own action.
  Whether an infeasible action profile is a Nash equilibrium therefore does not depend on the auxiliary strategy $\auxStrategy$.
  When no action profile satisfies $\dprb$, every action profile is an infeasible equilibrium.
  An infeasible equilibrium predicts that the system is not built, although a design that the environment accepts may exist, because no player can reach that design alone.
\end{remark}

A player who gains by changing its own action reaches an action profile that satisfies the requirement, as the next lemma shows.

\begin{lemma}[Profitable deviations reach feasible designs]
  \label{lem:profitable-deviations-feasible}
  Let $\dprb$ be an environment requirement of $\diagramD$ and $\auxStrategy$ an auxiliary strategy.
  Call an action profile $\actionProfile' \defeq \tup{\impOf{\playerAlpha}', \actionProfileOf{-\playerAlpha}}$ a \emph{profitable deviation} of a player $\playerAlpha$ from an action profile $\actionProfile$ when it gives $\playerAlpha$ a strictly larger outcome than $\actionProfile$ in $\designGameOf{\diagramD}{\dprb}{\auxStrategy}$.
  If a player has a profitable deviation $\actionProfile'$ from an action profile $\actionProfile$, then $\actionProfile'$ satisfies $\dprb$.
  Consider a sequence of action profiles in which each action profile is a profitable deviation of some player from the action profile before it.
  Every action profile of the sequence after the first satisfies $\dprb$, and a sequence that ends at an action profile that does not satisfy $\dprb$ consists of that action profile alone.
\end{lemma}

\seeproof{lem:profitable-deviations-feasible}
In words, parties who change their actions only when the change pays never turn a project into a failure.
A sequence of such changes that ends at a failure has therefore started at that failure, and no party has changed its action.
The infeasible equilibria are the failures that no player repairs alone, and no sequence of profitable deviations reaches them from another action profile.
\Cref{sec:coalitions} extends the lemma to deviations of several players together.
{}

The players who can change their own action and still meet the requirement recur in the results of this section.
For every other player, each other action makes the project fail.
By \cref{lem:profitable-deviations-feasible}, a player who gains by changing its own action still meets the requirement.

An action profile can be an equilibrium under one auxiliary strategy and fail to be one under another, and the next definition names the three ways of quantifying over the auxiliary strategies.

\begin{definition}[Equilibria under a given, some or every auxiliary strategy]
  \label{def:equilibrium-quantifiers}
  Let $\dprb$ be an environment requirement of $\diagramD$ and $\actionProfile$ an action profile.
  The action profile $\actionProfile$ is an \emph{equilibrium of $\dprb$ under} an auxiliary strategy $\auxStrategy$ when it is a Nash equilibrium of $\designGameOf{\diagramD}{\dprb}{\auxStrategy}$.
  The action profile $\actionProfile$ is an equilibrium of $\dprb$ \emph{under some auxiliary strategy} when an auxiliary strategy exists under which it is an equilibrium of $\dprb$.
  The action profile $\actionProfile$ is an equilibrium of $\dprb$ \emph{under every auxiliary strategy} when it is an equilibrium of $\dprb$ under each auxiliary strategy.
\end{definition}

An equilibrium under every auxiliary strategy is an equilibrium under a given auxiliary strategy, which is in turn an equilibrium under some auxiliary strategy.
By \cref{rem:feasible-and-infeasible-equilibria}, the three notions agree at the action profiles that do not satisfy $\dprb$, so they differ only at the action profiles that satisfy $\dprb$.
In each notion, one auxiliary strategy gives the outcomes at the action profile and at every deviation from it, because the game takes the auxiliary strategy as a whole.
A query that returns an action profile together with one valuation fixes the auxiliary strategy at that action profile alone, and it leaves the outcomes of the deviations open.
The auxiliary strategy under which an action profile is an equilibrium under some auxiliary strategy need not be plausible for the co-design game.
\Cref{sec:discussion-auxiliary-player} compares the three notions, and the text after \cref{lem:strategy-class-test} in the appendix gives the cost of testing each of them.
{}

The mirrored port of \cref{sec:mirrored-port} leaves the game unchanged.
Let $\diagramD'$ mirror a port of $\diagramD$, and let $\auxStrategy'$ be the auxiliary strategy of $\diagramD'$ that \cref{prop:mirrored-port} gives for an auxiliary strategy $\auxStrategy$ of $\diagramD$.
The outcome map of \cref{def:game-from-diagram-and-environment-requirement} depends on an action profile only through whether $\portValSetOf{\actionProfile, \dprb}$ is empty and through the values of interest of the picked valuation.
Parts (i) and (ii) of \cref{prop:mirrored-port} therefore give $\designGameOf{\diagramD'}{\dprb}{\auxStrategy'} = \designGameOf{\diagramD}{\dprb}{\auxStrategy}$, up to the name of the mirrored port in the outcome \glsplposet.

The next examples add a customer to the running example.
Each example of stage 4 first sorts the action profiles into those that the customer accepts and those that fail, and then finds the action profiles that no player leaves by changing its own action.

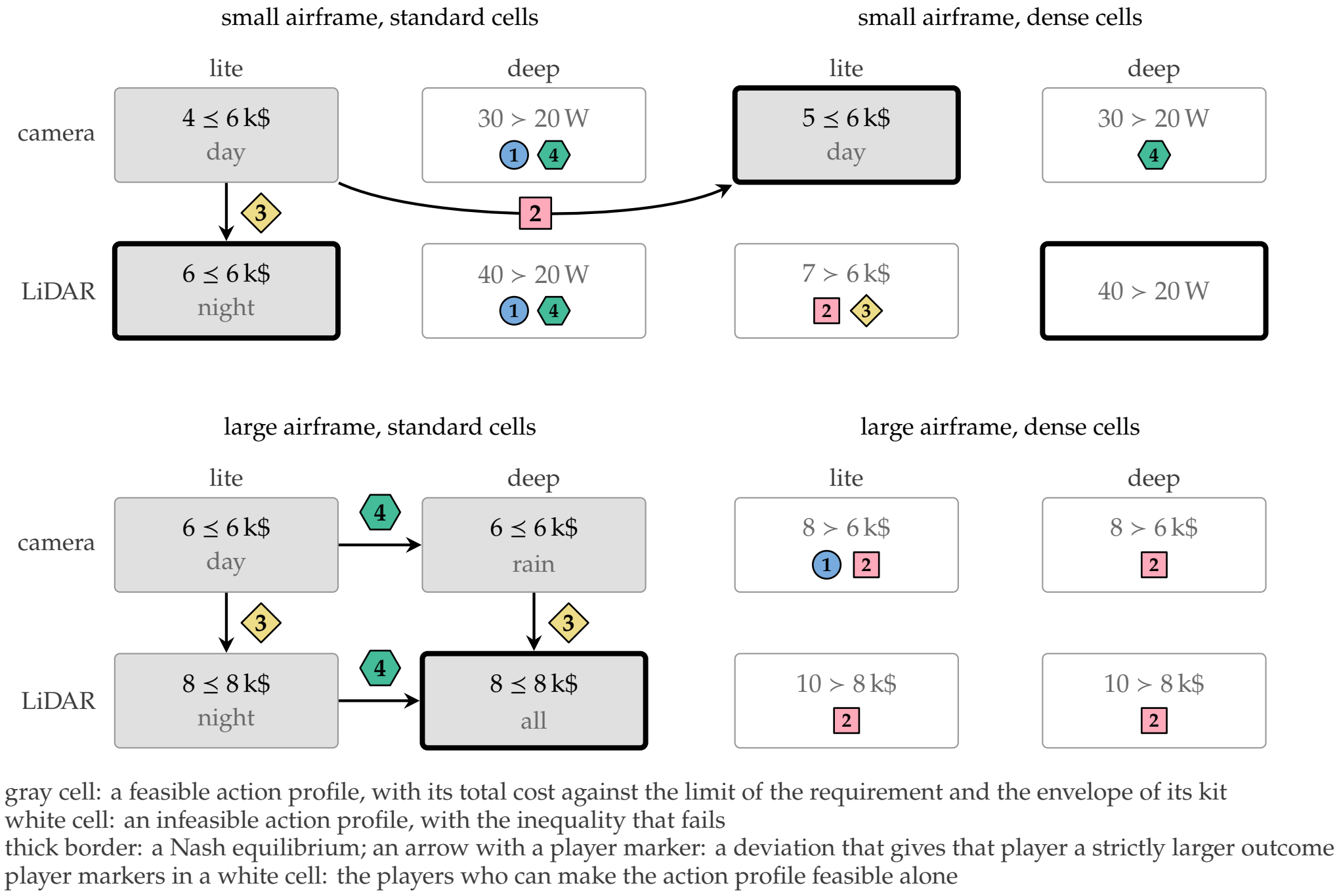
\begin{figure}[!t]
  \centering
  \input{figs/drone-map.tikz}
  \caption{Every action profile of stage 4 of the delivery \glsuav, the game of \cref{ex:drone-customer}.
    A gray cell is a feasible action profile, a thick border marks a Nash equilibrium, and an arrow with a player marker is a deviation that gives that player a strictly larger outcome.
    The infeasible equilibrium has no player who makes it feasible alone.}
  \label{fig:drone-map}
\end{figure}

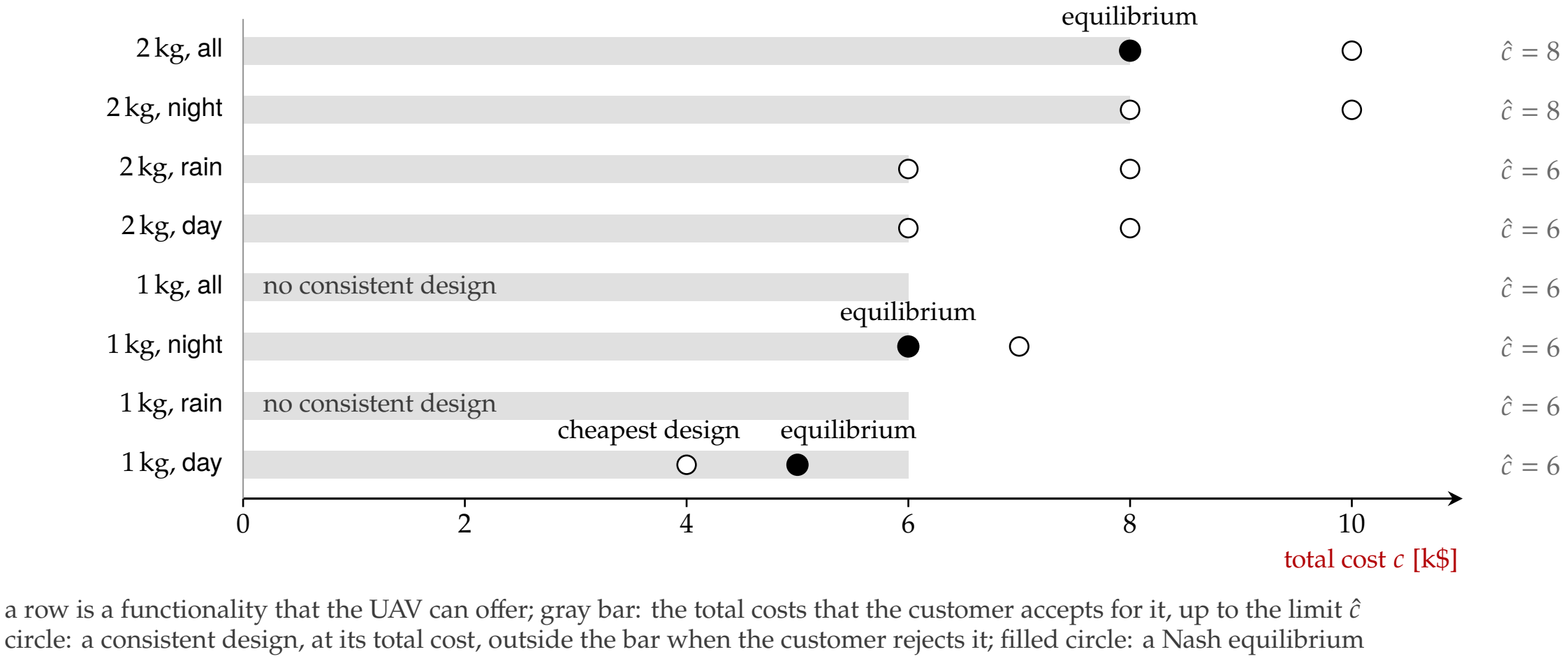
\begin{figure}[!t]
  \centering
  \input{figs/drone-accepted.tikz}
  \caption{The requirement of the customer of \cref{ex:drone-customer} as a limit on the total cost for each payload and envelope, with the total costs of the $12$ designs that admit a valuation.
    The cheapest design is no equilibrium, and every design with dense cells but one exceeds the limit of its row.}
  \label{fig:drone-accepted}
\end{figure}

In stage 4, the four parties design the \glsuav for the customer of stage 0 under payment at cost, and we ask on which \glspluav they can settle.
The battery supplier and the sensor maker want a high price for their part, and the software firm wants a large envelope.
Each of them therefore changes to the more expensive part, or to the deep algorithm, which widens the envelope, as long as the new \glsuav can be built and the customer accepts it.
The integrator gains by no change of the airframe of a feasible \glsuav, because the large airframe carries more and costs more.
The parties can therefore settle on the three feasible \glspluav at which no such change is left, the feasible Nash equilibria of the game.
The integrator cannot rank any two of the three, because the one that costs more also has a larger payload or envelope.
A fourth equilibrium is a failed project that no party can repair alone.

\begin{example}[UAV, stage 4: a customer with two tiers]
  \label{ex:drone-customer}
  Stage 4 adds the customer of \cref{ex:drone-codesign-customer} to the \glsuav of \cref{ex:drone-least-pick}, as the environment requirement $\dprb$.
  The customer accepts a \glsuav in either of two tiers.
  The basic tier asks for a payload of at least \SI{1}{\kilogram} at a total cost of at most \SI{6}{\priceUnit}.
  The night tier asks for a payload of at least \SI{2}{\kilogram} and an envelope of at least $\designOption{night}$ at a total cost of at most \SI{8}{\priceUnit}.
  The requirement $\dprb$ is the union of the two tiers, so it is generated by two points and is not the upper closure of one point.
  The auxiliary player pays at cost, the auxiliary strategy $\auxStrategyShare{0}$ of \cref{ex:drone-least-pick,ex:drone-bid-spectrum}, which takes the single operating point of the implementation at the airframe and at the perception node, sizes the pack to the airframe and pays exactly the prices.
  The selected valuation has the least total cost and the greatest payload and envelope among the valuations of its action profile, so the customer accepts it at every action profile that satisfies $\dprb$.
  \Cref{fig:drone-map} shows the game $\designGameOf{\diagramD}{\dprb}{\auxStrategyShare{0}}$.
  Of its $16$ action profiles, $7$ are feasible, $5$ are consistent but infeasible, and $4$ are inconsistent, because they put the deep algorithm on the small airframe.
  The game has three feasible equilibria, $\tup{\designOption{small}, \allowbreak \designOption{standard}, \allowbreak \designOption{lidar}, \allowbreak \designOption{lite}}$ at \SI{6}{\priceUnit}, $\tup{\designOption{small}, \allowbreak \designOption{dense}, \allowbreak \designOption{camera}, \allowbreak \designOption{lite}}$ at \SI{5}{\priceUnit} and $\tup{\designOption{large}, \allowbreak \designOption{standard}, \allowbreak \designOption{lidar}, \allowbreak \designOption{deep}}$ at \SI{8}{\priceUnit}.
  At these equilibria, the integrator receives the outcomes $\tup{1, \designOption{night}, 6}$, $\tup{1, \designOption{day}, 5}$ and $\tup{2, \designOption{all}, 8}$ of $p$, $w$ and $c$, no two of which it can rank.
  The action profile $\tup{\designOption{small}, \allowbreak \designOption{dense}, \allowbreak \designOption{lidar}, \allowbreak \designOption{deep}}$ is an infeasible equilibrium, as \cref{rem:feasible-and-infeasible-equilibria} allows.
  No player makes it feasible alone.
\end{example}

\Cref{fig:drone-accepted} draws the two tiers as a limit on the total cost for each payload and envelope.
Two of the three feasible equilibria meet the basic tier and one meets the night tier, and \cref{ex:drone-cheapest} explains why none of them is the cheapest \glsuav at \SI{4}{\priceUnit}.
\Cref{sec:case-study-customer} discusses the game in detail.
The diagram with the mirrored prices of \cref{ex:drone-mirrored-port} gives the same game, both under this customer and when every consistent design is feasible, by the paragraph on the mirrored port before the examples of stage 4.
This equality holds for every auxiliary strategy of the \glsuav of \cref{ex:drone-least-pick}, with the auxiliary strategy of the mirrored diagram that \cref{prop:mirrored-port} gives for it.

Leaving the size of the pack to the auxiliary player adds a feasible equilibrium.
In stage 1, the battery supplier offers two finished packs, with the mass and the price of packs of standard cells, and each airframe works with exactly one of them.
From a \glsuav that can be built, no party can then change the pack or the airframe alone without making the project fail.
In stage 3, both kinds of cells serve both airframes, because the auxiliary player sizes the pack, so the battery supplier can raise its price by dense cells as long as the customer accepts the \glsuav.
Under the customer and payment at cost, the two \glspluav that are equilibria with the finished packs stay equilibria with standard cells, and a \glsuav with dense cells joins them.

\begin{example}[UAV, stage 4: the sized pack against the packs of stage 1]
  \label{ex:drone-sized-pack}
  Under the customer of \cref{ex:drone-customer}, the \glsuav with the packs of stage~1 in place of the sized pack has $6$ feasible and $10$ inconsistent action profiles.
  Under payment at cost, its equilibria are $\tup{\designOption{small}, \allowbreak \designOption{small}, \allowbreak \designOption{lidar}, \allowbreak \designOption{lite}}$ at \SI{6}{\priceUnit} and $\tup{\designOption{large}, \allowbreak \designOption{large}, \allowbreak \designOption{lidar}, \allowbreak \designOption{deep}}$ at \SI{8}{\priceUnit}.
  With these packs, the price of the battery supplier is its own choice, and no deviation of the integrator leads from a feasible action profile to another, because a new airframe needs a new pack.
  The sized pack of \cref{ex:drone-least-pick} makes the valuation that the auxiliary player selects depend on the actions of the integrator and of the battery supplier.
  The integrator can then change the airframe alone, and the price of the battery supplier depends on the airframe.
  Besides the infeasible equilibrium of \cref{ex:drone-customer}, the game gains the feasible equilibrium $\tup{\designOption{small}, \allowbreak \designOption{dense}, \allowbreak \designOption{camera}, \allowbreak \designOption{lite}}$, in which the battery supplier takes \SI{1}{\priceUnit} of the \SI{2}{\priceUnit} between the cheapest \glsuav and the limit of the basic tier under payment at cost.
\end{example}

The auxiliary player also sets the total cost of the bid, and the auxiliary strategy by which it does so changes these equilibria as well.
The auxiliary strategies of \cref{ex:drone-bid-spectrum} pay a share of the surplus to one supplier, and they leave the feasible \glspluav and the failed equilibrium as they are.
At the \glsuav with dense cells, the surplus goes to the sensor maker, so the battery supplier receives the price of its pack alone.
Only the battery supplier can change its own action at this \glsuav and still meet the requirement, by a return to standard cells, and it then receives their lower price and the share of the surplus of the cheapest \glsuav.
Up to the midpoint, this share is at most what the dense cells add to its price, so the \glsuav with dense cells stays an equilibrium.
Under a larger share, as under the full budget, the battery supplier gains by standard cells, and only the two other feasible equilibria remain.

\begin{example}[UAV, stage 4: three auxiliary strategies at the bid]
  \label{ex:drone-bid-rules}
  The example compares the games of the customer of \cref{ex:drone-customer} under payment at cost $\auxStrategyShare{0}$, the midpoint $\auxStrategyShare{1/2}$ and the full budget $\auxStrategyShare{1}$.
  Whether an action profile satisfies $\dprb$ does not depend on the auxiliary strategy, so the three games have the same $7$ feasible action profiles and the same infeasible equilibrium $\tup{\designOption{small}, \allowbreak \designOption{dense}, \allowbreak \designOption{lidar}, \allowbreak \designOption{deep}}$.
  The customer leaves a surplus at two feasible action profiles alone, \SI{2}{\priceUnit} at the cheapest \glsuav and \SI{1}{\priceUnit} at $\tup{\designOption{small}, \allowbreak \designOption{dense}, \allowbreak \designOption{camera}, \allowbreak \designOption{lite}}$.
  At the second action profile, the prices sum to \SI{5}{\priceUnit} and the basic tier accepts \SI{6}{\priceUnit}.
  Its surplus goes to the sensor maker, whose kit at \SI{1}{\priceUnit} is the cheaper part, so the battery supplier earns \SI{2}{\priceUnit} under every auxiliary strategy of the spectrum.
  Only the battery supplier can change its own action at the action profile and still meet the requirement, by standard cells.
  The battery supplier then reaches the cheapest \glsuav, whose surplus is \SI{2}{\priceUnit} and whose two suppliers tie at the price \SI{1}{\priceUnit}.
  The surplus therefore goes to the battery supplier, who earns $1 + 2\lambda$ under $\auxStrategyShare{\lambda}$.
  The action profile $\tup{\designOption{small}, \allowbreak \designOption{dense}, \allowbreak \designOption{camera}, \allowbreak \designOption{lite}}$ is therefore an equilibrium of $\dprb$ under $\auxStrategyShare{\lambda}$ exactly when $1 + 2\lambda \leq 2$, that is, when $\lambda \leq 1/2$.
  Payment at cost and the midpoint give the three feasible equilibria of \cref{ex:drone-customer}, with the total cost \SI{5.5}{\priceUnit} at this action profile under the midpoint.
  The full budget keeps the two other feasible equilibria, at $6$ and at \SI{8}{\priceUnit}.
\end{example}

The \glsuav with dense cells is thus an equilibrium of $\dprb$ under some auxiliary strategy and not under every auxiliary strategy, in the sense of \cref{def:equilibrium-quantifiers}.
\Cref{sec:discussion-auxiliary-player} returns to this \glsuav when it compares the notions of that definition, and \cref{sec:case-study-strategies} compares payment at cost and the full budget in stage 5.
{}

\begin{figure}[!t]
  \centering
  \adjustbox{max width=\linewidth}{\input{figs/drone-programme.tikz}}
  \caption{Stage 5 of the delivery \glsuav of \cref{ex:drone-motivations}.
    The bid pays the parts at cost and adds the margin that the integrator picks with its airframe.
    Each player has one of three motivations, and the figure draws the interests of stage 4.}
  \label{fig:drone-programme}
\end{figure}
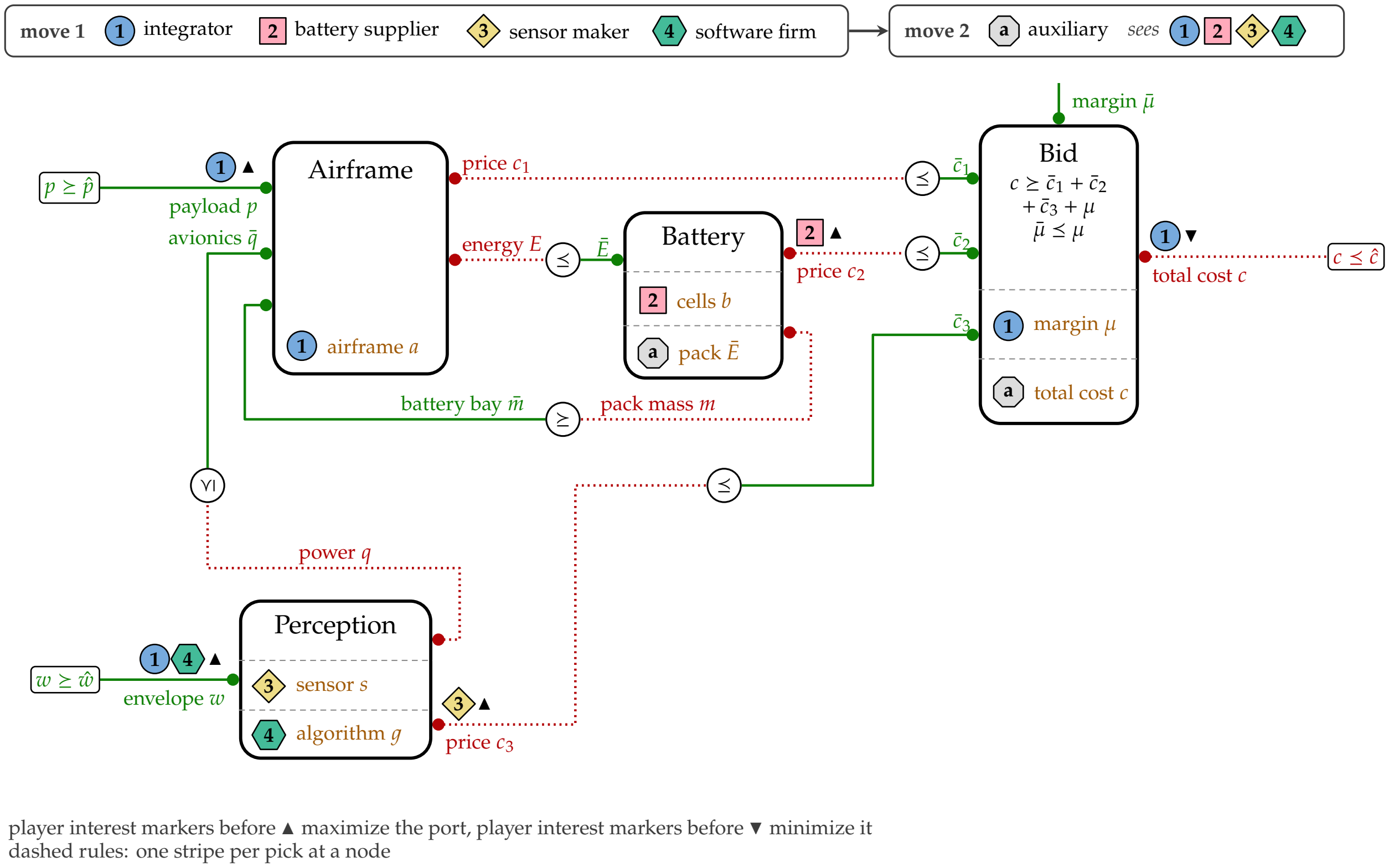

Stage 5 lets the motivations of the players vary.
We ask for which motivations of the players the cheapest \glsuav, the design that a single designer would choose, is a Nash equilibrium under payment at cost.
Each player has one of three motivations.
With the private motivation, it wants a gain of its own, with the budget motivation a large total cost, and with the mission motivation what the customer wants, a larger payload and envelope at a smaller total cost.
The private gain of a supplier is the price of its part, and that of the integrator is a margin that it can add to the bid.
The integrator can change its own action at the cheapest \glsuav and still meet the requirement, by a margin, the battery supplier by dense cells and the sensor maker by the LiDAR, and each of these changes raises both the private gain of the player and the total cost.
Every other feasible \glsuav costs more, so the cheapest \glsuav is an equilibrium exactly when these three players all have the mission motivation.
Every other action of the software firm makes the cheapest \glsuav fail, so its motivation is free, and the condition holds for $3$ of the $81$ combinations of motivations.

\begin{example}[UAV, stage 5: the margin and three motivations]
  \label{ex:drone-motivations}
  Stage 5, in \cref{fig:drone-programme}, lets the integrator add a margin $\mu \in \set{0, 1, 2}$, in \si{\priceUnit}, to the bid of \cref{ex:drone-customer}.
  The bid then provides the margin $\bar\mu \posetleq \mu$ and requires the total cost $c \posetgeq \bar c_1 + \bar c_2 + \bar c_3 + \mu$, so the customer pays the parts at cost and the margin on top.
  The integrator designs the airframe and the bid, so it has six actions, and the game has $48$ action profiles.
  An action of the integrator is written as its airframe and its margin, as in $\designOption{small}/2$.
  Each player has one of three motivations.
  Under the private motivation, the integrator maximizes $\bar\mu$, the battery supplier maximizes $c_2$, the sensor maker maximizes $c_3$, and the software firm maximizes $w$.
  Under the budget motivation, a player maximizes the total cost $c$, against the query.
  The budget motivation is an interest of a player and differs from the full budget, an auxiliary strategy.
  Under the mission motivation, a player maximizes $p$ and $w$ and minimizes $c$, as the customer does.
  The interests of stage~4 are the mission motivation for the integrator and the private motivation for the three other players.
  The $81$ profiles of motivations give $81$ games on the same $48$ action profiles.
  In each game, the cheapest \glsuav $\tup{\designOption{small}/0, \allowbreak \designOption{standard}, \allowbreak \designOption{camera}, \allowbreak \designOption{lite}}$ at \SI{4}{\priceUnit} is the only feasible design that attains the least total cost.
  Under payment at cost, the cheapest \glsuav is an equilibrium under exactly $3$ of the $81$ profiles of motivations, those in which the integrator, the battery supplier and the sensor maker all have the mission motivation.
\end{example}

\Cref{thm:optimal-design-equilibrium} below gives a general condition for a design at a minimal system-level resource to be an equilibrium, which the cheapest \glsuav meets in these $3$ games.
\Cref{sec:case-study-motivations} computes the equilibria of all $81$ games, shows which motivations are equivalent, and shows how the stable action profiles of each player generate the equilibria.

In every stage, the customer is a \glsdp on the system-level \glsplposet and each motivation is a choice of interests at ports of the diagram, so the environment and the goals of the players are expressed in the language of \glspldp, as the actions are.

The \glspldp of a diagram can encode any outcome map, as the next result shows, so a design game need not have a Nash equilibrium.
{}
\begin{lemma}[Every finite game is a design game]
  \label{lem:universality}
  Let $\tup{\PlayersN, \tupWithIndex{\actionSpaceAOf{\playerAlpha}}{\playerAlpha \in \PlayersN}, \tupWithIndex{\outcomeSpaceOf{\playerAlpha}}{\playerAlpha \in \PlayersN}, \tupWithIndex{\outcomeMapOf{\playerAlpha}}{\playerAlpha \in \PlayersN}}$ be a game with outcomes in \glsplposet as in \cref{def:nash-equilibrium}, in which every action set is finite and nonempty, and let $\sharedSetK \subseteq \setproductIndex{\playerAlpha \in \PlayersN} \actionSpaceAOf{\playerAlpha}$ be a set of action profiles.
  A \emph{generalized Nash equilibrium} with the shared constraint $\sharedSetK$ is an action profile $\actionProfile \in \sharedSetK$ such that no player $\playerAlpha$ has an action $\impOf{\playerAlpha}'$ with $\tup{\impOf{\playerAlpha}', \actionProfileOf{-\playerAlpha}} \in \sharedSetK$ and $\outcomeMapOf{\playerAlpha}(\actionProfile) \posetlt \outcomeMapOf{\playerAlpha}(\tup{\impOf{\playerAlpha}', \actionProfileOf{-\playerAlpha}})$.
  There are a co-design diagram $\diagramD_{\sharedSetK}$ with players and interests, with one node, whose implementations are the action profiles of the given game and have one operating point each, an environment requirement $\dprb_{\sharedSetK}$, and an auxiliary strategy $\auxStrategy$, such that the following hold:
  \begin{enumerate}
    \item the game $\designGameOf{\diagramD_{\sharedSetK}}{\dprb_{\sharedSetK}}{\auxStrategy}$ has the players $\PlayersN$ and the action sets $\actionSpaceAOf{\playerAlpha}$ of the given game;
    \item an action profile satisfies $\dprb_{\sharedSetK}$ exactly when it lies in $\sharedSetK$, and the outcome of each player $\playerAlpha$ at each action profile $\actionProfile \in \sharedSetK$ is $\outcomeMapOf{\playerAlpha}(\actionProfile)$;
    \item the feasible Nash equilibria of $\designGameOf{\diagramD_{\sharedSetK}}{\dprb_{\sharedSetK}}{\auxStrategy}$ are exactly the generalized Nash equilibria with the shared constraint $\sharedSetK$, and its infeasible Nash equilibria are exactly the action profiles outside $\sharedSetK$ from which no player reaches $\sharedSetK$ by changing its own action;
    \item when $\sharedSetK$ holds every action profile, the two games differ only in the outcome $\inffeas$, which the design game adds below the outcomes of each player and which no action profile attains, and they have the same Nash equilibria.
  \end{enumerate}
\end{lemma}

\seeproof{lem:universality}
In words, a single node whose implementations are the action profiles, and whose catalog lists the outcomes of the players as functionalities, reproduces any finite game with outcomes in \glsplposet.
The generalized Nash equilibrium of the lemma extends the notion of~\cite{rosen1965, facchinei2007} from real-valued payoffs to outcomes in \glsplposet.
The proof does not use that the action sets are finite.
In the construction of the proof, a resource port at which the implementation requires $0$ for the action profiles of $\sharedSetK$ and $1$ for the other action profiles, together with the requirement that accepts only $0$ there, turns the shared constraint of a generalized Nash equilibrium problem into an environment requirement.
The design game from a diagram thus inherits every counterexample among such games.
A game without a pure Nash equilibrium, such as matching pennies, gives a design game without a Nash equilibrium, by part (iv).
\Cref{prop:co-designed-node} gives such a design game, with matching pennies at a perception node.
The results of the paper therefore come from the structure of the diagram, such as the nodes that each player designs, the operating points of the implementations and the ports of interest, and not from a restriction of the class of games.
{}

\subsection{Equilibria and the best designs of a criterion}
\label{sec:equilibria-optimal-designs}

A single designer of the whole system chooses the designs that are best for one criterion, such as the least total cost, while each player of the game pursues its own interests.
In this subsection, we state a criterion in the form of an interest function and define its best designs among the feasible designs.
We then ask, for one design at a time, when a best design is an equilibrium and when a feasible design that is not best is no equilibrium.
Each result on equilibria except \cref{prop:optimal-designs-equilibria,prop:equilibria-not-optimal} on the resource criterion answers one of these questions by a condition at the design at hand, and a stage of the \glsuav shows each answer.
A best design is an equilibrium when the players who can change their own action at that design and still meet the requirement share the criterion and gain nothing else at the same values of the criterion.
A best design is no equilibrium when a player who wants the opposite of the criterion can change its own action at that design, still meet the requirement and make the selected values worse for the criterion.
A feasible design that is not best is no equilibrium when a player who has the criterion as its interest can improve that design alone.
When every player has the criterion as its interest, a feasible design is an equilibrium exactly when no player improves it alone.

A criterion says, for each port of the diagram, whether a larger value of the port is better for the system as a whole, a smaller value, or neither.
The criterion has the form of the interest of a player, and it may stand for a customer, a regulator or the designer of the contract, who chooses no action.
A criterion judges a design by the valuation that the auxiliary strategy selects, as the outcomes of the players do, so a best design and an equilibrium are judged on the same values.

\begin{definition}[Criteria and best designs]
  \label{def:criterion}
  \label{def:optimal-designs}
  A \emph{criterion} of $\diagramD$ is a map $\criterionFunc \colon \PortsPOfFunAll \setsum \PortsPOfResAll \mapArr \set{\max, \min, \nointerest}$, and its \emph{ports} form the set $\criterionPorts \defeq \setWithArg{\portq \in \PortsPOfFunAll \setsum \PortsPOfResAll}{\criterionFunc(\portq) \neq \nointerest}$.
  For a port $\portq \in \criterionPorts$, the \glsposet $\portPosetOf{\criterionPorts, \portq}$ is the \glsposet of $\portq$ when $\criterionFunc(\portq) = \max$ and its opposite when $\criterionFunc(\portq) = \min$, and $\portPosetOf{\criterionPorts} \defeq \posetproductIndex{\portq \in \criterionPorts} \portPosetOf{\criterionPorts, \portq}$.
  Let $\dprb$ be an environment requirement of $\diagramD$ and $\auxStrategy$ an auxiliary strategy.
  For action profiles $\actionProfile$ and $\actionProfile'$ that satisfy $\dprb$, the action profile $\actionProfile'$ \emph{improves} $\actionProfile$ for $\criterionFunc$ under $\auxStrategy$ when
  \begin{equation*}
    \auxStrategy(\actionProfile, \dprb)_{\criterionPorts} \posetlt \auxStrategy(\actionProfile', \dprb)_{\criterionPorts}
    \quad \text{in} \quad \portPosetOf{\criterionPorts}.
  \end{equation*}
  An action profile $\actionProfile$ that satisfies $\dprb$ is a \emph{best design} of $\criterionFunc$ under $\dprb$ and $\auxStrategy$ when no action profile that satisfies $\dprb$ improves it for $\criterionFunc$ under $\auxStrategy$.
  A player $\playerAlpha$ \emph{improves} an action profile $\actionProfile$ that satisfies $\dprb$ for $\criterionFunc$ under $\auxStrategy$ when it has an action $\impOf{\playerAlpha}'$ such that the action profile $\tup{\impOf{\playerAlpha}', \actionProfileOf{-\playerAlpha}}$ satisfies $\dprb$ and improves $\actionProfile$ for $\criterionFunc$ under $\auxStrategy$.
\end{definition}

In words, a criterion states which values of which ports are better, as the interest function does for one player.
A best design is a feasible design whose selected values no other feasible design improves for the criterion.
A best design satisfies $\dprb$, so the comparison with the equilibria concerns the feasible equilibria, and an infeasible equilibrium is never a best design.
With finite action sets and an action profile that satisfies $\dprb$, a best design exists, because a finite nonempty set of action profiles has an action profile that no other action profile of the set improves.

The \emph{resource criterion} sends every exposed resource port to $\min$ and every other port to $\nointerest$, as a single designer who minimizes the system-level resource does.
The \emph{trade-off criterion} sends every exposed functionality port to $\max$, every exposed resource port to $\min$ and every other port to $\nointerest$, as the customer of stage 4 wants a larger payload and envelope at a smaller total cost.
We call a best design of the trade-off criterion under $\dprb$ and $\auxStrategy$ a \emph{Pareto-optimal design} of $\dprb$ under $\auxStrategy$.

The interest $\interestFunc(\playerAlpha)$ of a player $\playerAlpha$ is a criterion as well, and three relations between it and a criterion $\criterionFunc$ recur in the results.
The player \emph{shares} $\criterionFunc$ when $\interestFunc(\playerAlpha)(\portq) = \criterionFunc(\portq)$ for every port $\portq \in \criterionPorts$, so that its ports of interest contain those of the criterion.
The player has $\criterionFunc$ as its interest when $\interestFunc(\playerAlpha) = \criterionFunc$.
The player \emph{opposes} $\criterionFunc$ when $\interestFunc(\playerAlpha)$ sends every port of $\criterionPorts$ to the direction opposite to that of $\criterionFunc$ and every other port to $\nointerest$.
{}

Several results below concern the resource criterion and an auxiliary strategy that selects, at each action profile, the least system-level resource that the action profile attains.
Restricting these results to the resource criterion loses little generality, because the structural design problems of \cref{sec:structural-design-problems} and the mirrored port of \cref{def:mirrored-port} turn every criterion into the resource criterion of another diagram.
Let $\criterionFunc$ be a criterion with the ports $\criterionPorts$.
The criterion $\criterionFunc$ is against the query at a resource port that it sends to $\max$ and at a functionality port that it sends to $\min$.
Such a port is first mirrored, and $\criterionFunc$ moves to the mirrored port as an interest does in \cref{def:mirrored-port}.
The mirrored port carries the same quantity, and $\criterionFunc$ is with the query at it.
A resource port that $\criterionFunc$ sends to $\min$ keeps its role, and a functionality port that it sends to $\max$ receives the coevaluation design problem of \cref{sec:role-change}, whose new resource port has the opposite \glsposet.
Let $\diagramD'$ be the resulting diagram, which has the environment requirements of $\diagramD$.
The requirement $\dprb$ is then drawn as a node of $\diagramD'$, as in \cref{def:requirement-node} with $\diagramD'$ in place of $\diagramD$.
The new diagram exposes one resource port for each port of $\criterionPorts$ and no other resource port, and its requirement accepts every functionality and resource.
For the trade-off criterion of the \glsuav, the new diagram exposes the total cost and two resource ports that carry the payload and the envelope with the opposite orders, as the text after \cref{lem:query-reduction} rewrites the query of \cref{ex:drone-codesign-query}.
Let the auxiliary strategy of the new diagram copy a given auxiliary strategy $\auxStrategy$ at every added port.
The parties agree on the copy at the added ports, as \cref{sec:structural-design-problems} explains for each construction.
By \cref{lem:structural-extension,prop:mirrored-port,lem:requirement-node}, the new diagram then has the game of $\diagramD$ under $\dprb$ and $\auxStrategy$, and each exposed resource port carries the value of its port of $\criterionPorts$.
The exposed resource port has the \glsposet of its port of $\criterionPorts$ when $\criterionFunc$ sends that port to $\min$, and the opposite \glsposet when $\criterionFunc$ sends it to $\max$.
A smaller value at the exposed resource port is a better value for $\criterionFunc$ at that port.
The best designs of $\criterionFunc$ under $\dprb$ and $\auxStrategy$ are therefore the best designs of the resource criterion of the new diagram under its requirement and the auxiliary strategy that copies $\auxStrategy$.
Under this auxiliary strategy, a player keeps its outcomes when each of its interests at a port of $\criterionPorts$, or at the mirrored port to which \cref{def:mirrored-port} has moved it, moves to the exposed resource port that carries the same quantity.
The interest keeps the direction in which the player wants the quantity to move.
A player who shares $\criterionFunc$, has it as its interest or opposes it then shares the resource criterion of the new diagram, has it as its interest or opposes it.

The results below can thus be read on a diagram with the requirement as a node, whose resource criterion minimizes every resource port that the diagram exposes.
Such a diagram may expose any resource port of a node of the diagram to which the node of the requirement is added, such as an internal port of $\diagramD$ or a port that the constructions above add.
The results below are stated for $\diagramD$ under $\dprb$ with the exposed resource ports $\PortsPOfRes$ of $\diagramD$.
Each of them, apart from the examples of \cref{rem:own-resources-not-sufficient,prop:equilibria-not-optimal}, holds for every diagram and every requirement that meet its assumptions.
Each such result therefore also holds for a diagram $\diagramWithRequirementOf{\dprb}$ with $\dprb$ as a node that meets its assumptions, under the requirement that accepts every functionality and resource, with the resource ports that $\diagramWithRequirementOf{\dprb}$ exposes as the system-level resource.
When $\diagramWithRequirementOf{\dprb}$ exposes exactly the ports of $\PortsPOfRes$ as its resource ports, its best designs of the resource criterion under the auxiliary strategy that copies $\auxStrategy$ are those of $\diagramD$ under $\dprb$ and $\auxStrategy$, by \cref{lem:requirement-node}.

An auxiliary strategy that takes the least system-level resource, as defined before \cref{lem:least-resource-query}, is the critical assumption that relates the best designs of the resource criterion to the designs of a single designer, by that lemma.
On the new diagram of a criterion $\criterionFunc$, such an auxiliary strategy selects, at each action profile that satisfies $\dprb$, the greatest values for $\criterionFunc$ at $\criterionPorts$ among the valuations of the action profile that meet $\dprb$, when these greatest values exist.
The reason is that each exposed resource port takes every value that is at most as good for $\criterionFunc$ as the value of its port of $\criterionPorts$.
Such an auxiliary strategy reoptimizes the diagram, so it can differ from the copy of the auxiliary strategy on which the parties agree.
The parties need not agree on such an auxiliary strategy.
For instance, at the bid of the \glsuav, the supplier who receives the surplus prefers the full budget to the least total cost, as \cref{ex:drone-bid-spectrum} shows.
\Cref{sec:computation} discusses when the players would agree on an auxiliary strategy that takes the least system-level resource.
The results that hold for every auxiliary strategy compare the equilibria with the best designs under the given auxiliary strategy.
These best designs can differ from the designs that a single designer chooses, as \cref{ex:drone-criteria} shows under the full budget.
Under an arbitrary auxiliary strategy, \cref{thm:optimal-design-equilibrium} still treats a design of a single designer whose selected system-level resource is minimal among the attainable ones, and the comparison of the equilibria with the other designs of a single designer is open.
{}

At each action profile, a co-design query ranges over every system-level resource that a valuation which meets $\dprb$ attains, while the game and the best designs depend on the one valuation that the auxiliary strategy selects.
The system-level resources of the valuations of an action profile $\actionProfile$ that meet $\dprb$, and those of all the action profiles, form the sets
\begin{equation*}
  \setOfResources{\actionProfile, \dprb} \defeq \setWithArg{\portVal{\PortsPOfRes}}{\portVals \in \portValSetOf{\actionProfile, \dprb}}
  \quad \text{and} \quad
  \setOfResources{\dprb} \defeq \bigcup_{\actionProfile} \setOfResources{\actionProfile, \dprb}.
\end{equation*}
We call $\setOfResources{\actionProfile, \dprb}$ the \emph{attainable} system-level resources of an action profile $\actionProfile$ that satisfies $\dprb$, and $\auxStrategy(\actionProfile, \dprb)_{\PortsPOfRes}$ its \emph{selected} system-level resource under an auxiliary strategy $\auxStrategy$.
The two can differ.
The cheapest \glsuav of \cref{ex:drone-customer} attains the total cost \SI{4}{\priceUnit}, and its selected total cost is \SI{5}{\priceUnit} under the midpoint and \SI{6}{\priceUnit} under the full budget of \cref{ex:drone-bid-spectrum}.
The action profiles $\actionProfile$ with $\setOfResources{\actionProfile, \dprb} \setIntersection \Min \setOfResources{\dprb} \neq \emptySet$ attain a minimal element of $\setOfResources{\dprb}$.
A single designer who chooses all the actions and minimizes the system-level resource subject to the requirement chooses such an action profile.
In stage 0, the single designer of \cref{ex:drone-codesign-customer} chooses the cheapest \glsuav, the only feasible design that attains the least total cost.

An auxiliary strategy $\auxStrategy$ \emph{takes the least system-level resource} at $\tup{\actionProfile, \dprb}$ when $\auxStrategy(\actionProfile, \dprb)_{\PortsPOfRes} \posetleq \portVal{\PortsPOfRes}$ for every $\portVals \in \portValSetOf{\actionProfile, \dprb}$, and it takes the least system-level resource \emph{for $\dprb$} when it does so at every action profile that satisfies $\dprb$.
Such an auxiliary strategy selects the least attainable system-level resource, as payment at cost does in the \glsuav.
Let a diagram $\diagramWithRequirementOf{\dprb}$ with $\dprb$ as a node expose a set $J$ of resource ports of the nodes of $\diagramD$ as its resource ports, under the requirement that accepts every functionality and resource.
By part (ii) of \cref{lem:requirement-node}, its attainable system-level resources at an action profile $\actionProfile$ are the values $\portVal{J}$ of the valuations $\portVals \in \portValSetOf{\actionProfile, \dprb}$.
An auxiliary strategy of $\diagramWithRequirementOf{\dprb}$ therefore takes the least system-level resource for this requirement exactly when it selects at $J$ the least of these values at every action profile that satisfies $\dprb$.
For $J = \PortsPOfRes$, these attainable system-level resources are those of $\diagramD$ under $\dprb$, and the valuations that such an auxiliary strategy selects restrict to valuations of $\diagramD$ at the least attainable system-level resource.

\begin{lemma}[Attainable resources and best designs under the least system-level resource]
  \label{lem:least-resource-query}
  Let $\dprb$ be an environment requirement of $\diagramD$ and $\auxStrategy$ an auxiliary strategy.
  \begin{enumerate}
    \item Let $\actionProfile$ be an action profile that satisfies $\dprb$, and assume that $\auxStrategy$ takes the least system-level resource at $\tup{\actionProfile, \dprb}$.
    Then $\auxStrategy(\actionProfile, \dprb)_{\PortsPOfRes}$ is the least element of $\setOfResources{\actionProfile, \dprb}$, and $\setOfResources{\actionProfile, \dprb} \setIntersection \Min \setOfResources{\dprb} \neq \emptySet$ if and only if $\auxStrategy(\actionProfile, \dprb)_{\PortsPOfRes} \in \Min \setOfResources{\dprb}$.
    \item If $\auxStrategy$ takes the least system-level resource for $\dprb$, then the best designs of the resource criterion under $\dprb$ and $\auxStrategy$ are exactly the action profiles $\actionProfile$ with $\setOfResources{\actionProfile, \dprb} \setIntersection \Min \setOfResources{\dprb} \neq \emptySet$.
  \end{enumerate}
\end{lemma}

\seeproof{lem:least-resource-query}
In words, under such an auxiliary strategy, the action profiles that attain a minimal element of $\setOfResources{\dprb}$ are those whose selected system-level resource is minimal among the attainable system-level resources of all the action profiles.
These action profiles are exactly the best designs of the resource criterion.
The results on best designs below therefore apply to them.
For a requirement that accepts every resource together with every functionality above a given one, they are the implementations of the optima of the query that fixes the exposed functionalities and minimizes the exposed resources, as \cref{rem:optimal-designs-query} in \cref{sec:computation} shows.
\Cref{sec:computation} draws the requirement as a node of the diagram and computes, with co-design queries, these action profiles, the best responses of the players and, when some player owns each port of interest, equilibria.
{}

In stage 4, the two criteria single out different designs among the $7$ that the customer accepts.
Under payment at cost, the resource criterion has the cheapest \glsuav as its only best design, and the trade-off criterion has the four designs that the query of stage 0 finds.
Payment at cost selects the payload and the envelope of the catalogs and the least total cost, and none of the four designs is improved by another feasible design.
Under the full budget, the customer pays its limit for the cheapest \glsuav, so the \glsuav that flies at night for the same total cost improves it for the trade-off criterion.
Every design of the basic tier then costs the limit of the tier and is a best design of the resource criterion.
The best designs depend on the auxiliary strategy, while the feasible designs that attain the least total cost do not.

\begin{example}[UAV, stage 4: the best designs of two criteria]
  \label{ex:drone-criteria}
  In the game of \cref{ex:drone-customer}, payment at cost selects the payload, the envelope and the total cost $\tup{1, \designOption{day}, 4}$ at the cheapest \glsuav, $\tup{1, \designOption{day}, 5}$ with dense cells, $\tup{1, \designOption{night}, 6}$ with the LiDAR on the small airframe, and $\tup{2, \designOption{day}, 6}$, $\tup{2, \designOption{rain}, 6}$, $\tup{2, \designOption{night}, 8}$ and $\tup{2, \designOption{all}, 8}$ on the large airframe.
  The only best design of the resource criterion is the cheapest \glsuav $\tup{\designOption{small}, \allowbreak \designOption{standard}, \allowbreak \designOption{camera}, \allowbreak \designOption{lite}}$, which is also the only feasible design that attains the least total cost, as part (ii) of \cref{lem:least-resource-query} states.
  The best designs of the trade-off criterion are the four designs with $\tup{1, \designOption{day}, 4}$, $\tup{1, \designOption{night}, 6}$, $\tup{2, \designOption{rain}, 6}$ and $\tup{2, \designOption{all}, 8}$, the designs that \cref{ex:drone-codesign-query} finds.
  Under the full budget $\auxStrategyShare{1}$ of \cref{ex:drone-bid-spectrum}, the cheapest \glsuav has the selected values $\tup{1, \designOption{day}, 6}$, which $\tup{\designOption{small}, \allowbreak \designOption{standard}, \allowbreak \designOption{lidar}, \allowbreak \designOption{lite}}$ improves with $\tup{1, \designOption{night}, 6}$.
  The trade-off criterion then has the three other designs of the four as its best designs.
  The resource criterion has the $5$ designs of the basic tier, each at \SI{6}{\priceUnit}, while the cheapest \glsuav is still the only feasible design that attains the least total cost.
\end{example}

The examples below compare these best designs with the equilibria of stage 4 and of stage 5.
{}

The first result says when a best design is an equilibrium under a given auxiliary strategy.

\begin{theorem}[Equilibria at a shared criterion]
  \label{thm:shared-criterion-equilibrium}
  Let $\dprb$ be an environment requirement of $\diagramD$, $\auxStrategy$ an auxiliary strategy, $\criterionFunc$ a criterion with the ports $\criterionPorts$, and $\actionProfile = \tupWithIndex{\impOf{\playerBeta}}{\playerBeta \in \PlayersN}$ a best design of $\criterionFunc$ under $\dprb$ and $\auxStrategy$.
  Assume that every player $\playerAlpha$ with an action $\impOf{\playerAlpha}' \neq \impOf{\playerAlpha}$ such that $\tup{\impOf{\playerAlpha}', \actionProfileOf{-\playerAlpha}}$ satisfies $\dprb$ has the following two properties:
  \begin{enumerate}
    \item $\playerAlpha$ shares the criterion, that is, $\criterionPorts \subseteq \interestPortsOf{\playerAlpha}$ and $\interestFunc(\playerAlpha)(\portq) = \criterionFunc(\portq)$ for every $\portq \in \criterionPorts$;
    \item no action profile $\actionProfile'$ that satisfies $\dprb$ and has $\auxStrategy(\actionProfile', \dprb)_{\criterionPorts} = \auxStrategy(\actionProfile, \dprb)_{\criterionPorts}$ improves the values at the other ports of interest of $\playerAlpha$, that is, no such action profile has
    \begin{equation*}
      \auxStrategy(\actionProfile, \dprb)_{\interestPortsOf{\playerAlpha} \setminus \criterionPorts} \posetlt \auxStrategy(\actionProfile', \dprb)_{\interestPortsOf{\playerAlpha} \setminus \criterionPorts}
      \quad \text{in} \quad
      \posetproductIndex{\portp \in \interestPortsOf{\playerAlpha} \setminus \criterionPorts} \portPosetOf{\playerAlpha, \portp}.
    \end{equation*}
  \end{enumerate}
  Then $\actionProfile$ is a Nash equilibrium of $\designGameOf{\diagramD}{\dprb}{\auxStrategy}$.
\end{theorem}

\seeproof{thm:shared-criterion-equilibrium}
In words, a best design is an equilibrium when every player who can change its own action at the design and still meet the requirement shares the criterion.
Such a player may have other ports of interest, as long as no feasible design with the same selected values at the criterion gives it better values at these ports.
The other players can be interested in any ports, because each of their other actions makes the design fail and gives them the outcome $\inffeas$.
The theorem holds for every auxiliary strategy, because it states its assumptions on the valuations that the auxiliary strategy selects.

A player who has the criterion as its interest has no other port of interest.
Such a player has property (ii), because the product over the empty set of ports is the one-point \glsposet, in which no element lies strictly below another.
A best design is therefore an equilibrium when every player who can change its own action at the design and still meet the requirement has the criterion as its interest.
The two cases of the theorem that follow are the resource criterion in \cref{thm:optimal-design-equilibrium}, for a design whose selected system-level resource is minimal among the attainable ones, and the trade-off criterion in \cref{cor:pareto-designs-equilibria}.
{}

\begin{corollary}[Designs at a minimal attainable resource that are equilibria]
  \label{thm:optimal-design-equilibrium}
  Let $\dprb$ be an environment requirement of $\diagramD$, let $\auxStrategy$ be an auxiliary strategy, and let $\actionProfile = \tupWithIndex{\impOf{\playerBeta}}{\playerBeta \in \PlayersN}$ be an action profile that satisfies $\dprb$ with $\auxStrategy(\actionProfile, \dprb)_{\PortsPOfRes} \in \Min \setOfResources{\dprb}$.
  Assume that every player $\playerAlpha$ with an action $\impOf{\playerAlpha}' \neq \impOf{\playerAlpha}$ such that $\tup{\impOf{\playerAlpha}', \actionProfileOf{-\playerAlpha}}$ satisfies $\dprb$ has the following two properties:
  \begin{enumerate}[label=(\roman*)]
    \item $\playerAlpha$ shares the resource criterion, that is, $\PortsPOfRes \subseteq \interestPortsOf{\playerAlpha}$ and $\interestFunc(\playerAlpha)(\portq) = \min$ for every $\portq \in \PortsPOfRes$;
    \item no action profile $\actionProfile'$ that satisfies $\dprb$ and has the system-level resource $\auxStrategy(\actionProfile', \dprb)_{\PortsPOfRes} = \auxStrategy(\actionProfile, \dprb)_{\PortsPOfRes}$ improves the values at the other ports of interest $\otherInterestPortsOf{\playerAlpha} \defeq \interestPortsOf{\playerAlpha} \setminus \PortsPOfRes$ of $\playerAlpha$, where $\actionProfile'$ improves these values when
    \begin{equation*}
      \auxStrategy(\actionProfile, \dprb)_{\otherInterestPortsOf{\playerAlpha}} \posetlt \auxStrategy(\actionProfile', \dprb)_{\otherInterestPortsOf{\playerAlpha}}
      \quad \text{in} \quad
      \posetproductIndex{\portp \in \otherInterestPortsOf{\playerAlpha}} \portPosetOf{\playerAlpha, \portp}.
    \end{equation*}
  \end{enumerate}
  Then $\actionProfile$ is a best design of the resource criterion under $\dprb$ and $\auxStrategy$ and a Nash equilibrium of $\designGameOf{\diagramD}{\dprb}{\auxStrategy}$.
\end{corollary}

\seeproof{thm:optimal-design-equilibrium}
In words, a design whose selected system-level resource is minimal among the attainable system-level resources of all the action profiles is a best design of the resource criterion.
Such a design is an equilibrium when each player who can change its own action at the design and still meet the requirement minimizes the system-level resource and has nothing else to gain at the same system-level resource.
A player who can change its own action at such a design and still meet the requirement, and who minimizes the system-level resource, cannot lower the selected system-level resource, because it is minimal among the attainable ones.
Such a player therefore gains only by a design with the same selected system-level resource and better values at its other ports of interest, and property (ii) excludes such a design.

By \cref{lem:least-resource-query}, under an auxiliary strategy that takes the least system-level resource for $\dprb$, every best design of the resource criterion meets the assumption on its selected system-level resource.
Property (ii) holds whenever no other action profile that satisfies $\dprb$ has the selected system-level resource of $\actionProfile$, and whenever $\otherInterestPortsOf{\playerAlpha}$ is empty.
Let a single designer rank the action profiles by their selected valuations, first by the system-level resource and then by the values at $\otherInterestPortsOf{\playerAlpha}$.
Together with the minimal selected system-level resource, property (ii) says that $\actionProfile$ is among the designs that this designer chooses.
The proof uses property (ii) only at the action profiles that satisfy $\dprb$ and differ from $\actionProfile$ in the action of $\playerAlpha$ alone, so the corollary holds with property (ii) restricted to these action profiles.

In stage 5 of the \glsuav, the corollary accounts for the games in which the cheapest \glsuav is an equilibrium under payment at cost of \cref{ex:drone-least-pick}.
In each of the $81$ games of \cref{ex:drone-motivations}, the cheapest \glsuav $\tup{\designOption{small}/0, \allowbreak \designOption{standard}, \allowbreak \designOption{camera}, \allowbreak \designOption{lite}}$ is the only feasible design that attains the least total cost, so its total cost of \SI{4}{\priceUnit} is the least element of $\setOfResources{\dprb}$, and payment at cost selects this total cost at the cheapest \glsuav.
The players who can change their own action at the cheapest \glsuav and still meet the requirement are the integrator, the battery supplier and the sensor maker, as the text before \cref{ex:drone-motivations} says.
Every other action of the software firm makes the cheapest \glsuav fail, because the deep algorithm draws at least \SI{30}{\watt} and the small airframe supplies \SI{20}{\watt}.
Under the mission motivation, a player minimizes the total cost, the only exposed resource, and its other ports of interest are the payload and the envelope, which it maximizes.
No other action profile that satisfies the requirement costs \SI{4}{\priceUnit}, so property (ii) holds.
By \cref{thm:optimal-design-equilibrium}, the cheapest \glsuav is a Nash equilibrium whenever the integrator, the battery supplier and the sensor maker have the mission motivation, whatever the motivation of the software firm, which holds in $3$ of the $81$ games.
\Cref{sec:case-study-motivations} shows that the cheapest \glsuav is an equilibrium in no other game.
Under the full budget, the selected total cost of the cheapest \glsuav is \SI{6}{\priceUnit}, above the least total cost, so the corollary says nothing, and \cref{sec:case-study-strategies} finds the cheapest \glsuav an equilibrium of $9$ games.

The next corollary states the case of the trade-off criterion, the criterion of a customer who wants more of every exposed functionality for less of every exposed resource.

\begin{corollary}[Pareto-optimal designs that are equilibria]
  \label{cor:pareto-designs-equilibria}
  Let $\dprb$ be an environment requirement of $\diagramD$ and $\auxStrategy$ an auxiliary strategy.
  A Pareto-optimal design of $\dprb$ under $\auxStrategy$, as defined after \cref{def:criterion}, is an action profile $\actionProfile$ that satisfies $\dprb$ such that no action profile $\actionProfile'$ that satisfies $\dprb$ has a selected valuation $\auxStrategy(\actionProfile', \dprb)$ that provides at least as much at every exposed functionality port, requires at most as much at every exposed resource port, and differs from $\auxStrategy(\actionProfile, \dprb)$ at an exposed port.
  A Pareto-optimal design is a Nash equilibrium of $\designGameOf{\diagramD}{\dprb}{\auxStrategy}$ when every player who has another action with which the design still satisfies $\dprb$ is interested in exactly the exposed ports, maximizes each exposed functionality and minimizes each exposed resource.
\end{corollary}

\seeproof{cor:pareto-designs-equilibria}
In words, a Pareto-optimal design is an equilibrium when the players who can change their own action at the design and still meet the requirement want what the customer wants.
Let the selected valuation at every action profile that satisfies $\dprb$ require the least and provide the most at the exposed ports among the valuations of the action profile that meet $\dprb$.
The Pareto-optimal designs of the corollary are then the points of the trade-off between what the system provides and what it costs.
When every node has one operating point per implementation, the auxiliary strategy that gives each node the operating point of its implementation selects such a valuation, because every admitted valuation requires at least and provides at most this operating point at each node.
In the \glsuav, payment at cost selects such a valuation, because the catalogs give the payload and the envelope and the total cost that it selects is the least one.
The midpoint and the full budget do not, because their total costs exceed the least total cost at the two action profiles where the customer leaves a surplus.
In stage 5 of the \glsuav of \cref{ex:drone-motivations}, the exposed ports are the payload, the envelope and the total cost, and the margin $\bar\mu$ is an internal port that lies on no edge.
The players who want what the customer wants are therefore the players with the mission motivation.
{}

\Cref{thm:optimal-design-equilibrium,cor:pareto-designs-equilibria} ask each player who can change its own action at the design and still meet the requirement to share the criterion.
Let every player instead minimize exactly the exposed resource ports of the nodes that it designs alone.
A best design of the resource criterion need not be a Nash equilibrium then, because the action of one player can lower the resource of its own node and raise the resource of another node.
Consider a part and its power supply, designed by two players who each minimize the price of their own node.
The part has a cheap version that needs more power and an expensive version that needs less.
The supply has two versions as well, each of which provides any power at a price that grows with the power, and one version costs less than the other at the same power.
Under an auxiliary strategy that takes the least system-level resource, the expensive part with the less expensive version of the supply is a best design of the resource criterion, because every design with the cheap part pays more for the power.
The designer of the part still gains by the cheap part, since the additional power raises only the price of the supply, so this best design is no equilibrium.

\begin{remark}[Players who minimize the resources of their own nodes]
  \label{rem:own-resources-not-sufficient}
  Consider a part that a player $\playerAlpha$ designs, with the exposed price $c_1$ and the internal power $w$ as resources.
  A supply that a player $\playerBeta$ designs provides the power $\bar w$ along the edge $w \posetleq \bar w$ and requires the exposed price $c_2$, and every port takes values in $\RealsNonNeg$.
  The action $\designOption{s}$ of $\playerAlpha$ realizes the upper closure of the point $\tup{c_1, w} = \tup{1, 2}$, and the action $\designOption{t}$ the upper closure of $\tup{2, 1}$.
  The action $\designOption{u}$ of $\playerBeta$ realizes the values of $\bar w$ and $c_2$ with $c_2 \posetgeq 2 \bar w$, and the action $\designOption{v}$ the values with $c_2 \posetgeq 3 \bar w$.
  The player $\playerAlpha$ minimizes $c_1$, the player $\playerBeta$ minimizes $c_2$, and the requirement $\dprb$ accepts every design.
  Every auxiliary strategy that takes the least system-level resource for $\dprb$ selects the point of the part, $\bar w = w$, and the least price $c_2$.
  The selected system-level resource $\tup{c_1, c_2}$ is therefore $\tup{1, 4}$ at $\tup{\designOption{s}, \designOption{u}}$, $\tup{1, 6}$ at $\tup{\designOption{s}, \designOption{v}}$, $\tup{2, 2}$ at $\tup{\designOption{t}, \designOption{u}}$ and $\tup{2, 3}$ at $\tup{\designOption{t}, \designOption{v}}$.
  The best designs of the resource criterion under each such auxiliary strategy are $\tup{\designOption{s}, \designOption{u}}$ and $\tup{\designOption{t}, \designOption{u}}$, whose selected resources are incomparable.
  From $\tup{\designOption{t}, \designOption{u}}$, the player $\playerAlpha$ lowers its price from $2$ to $1$ with $\designOption{s}$, so the best design $\tup{\designOption{t}, \designOption{u}}$ is not a Nash equilibrium of $\designGameOf{\diagramD}{\dprb}{\auxStrategy}$ for any such auxiliary strategy $\auxStrategy$.
\end{remark}
The player $\playerAlpha$ can change its own action at the best design $\tup{\designOption{t}, \designOption{u}}$ and still meet the requirement, and it is not interested in the price $c_2$ of the supply, so it lacks property (i) of \cref{thm:optimal-design-equilibrium}.
{}

A failure like that of \cref{rem:own-resources-not-sufficient} cannot occur when every node has one operating point per implementation and the auxiliary strategy selects these operating points, even when several players design one node.
Let $W$ be a set of nodes whose implementations have one operating point each, as in \cref{def:implementation-prov-req}.
Given an auxiliary strategy, the auxiliary strategy that \emph{takes the single operating point of the implementation} at $W$ gives the ports of each node $\nodev \in W$ the operating point $\tup{\prov_\nodev(\impOf{\nodev}), \req_\nodev(\impOf{\nodev})}$ and keeps the values of the given auxiliary strategy at the other ports.
The new map is an auxiliary strategy.
Indeed, every valuation $\portVals \in \portValSetOf{\actionProfile, \dprb}$ is at most $\prov_\nodev(\impOf{\nodev})$ at the functionality ports and at least $\req_\nodev(\impOf{\nodev})$ at the resource ports of each $\nodev \in W$, because $\realize_\nodev(\impOf{\nodev})$ is the upper closure of the operating point.
Raising the functionalities and lowering the resources of $\portVals$ to the operating point at these nodes therefore keeps every edge, which runs from a resource port to a functionality port, and keeps the requirement, which is an upper set, so the new valuation lies in $\portValSetOf{\actionProfile, \dprb}$.
When $W$ holds every node, we speak of the auxiliary strategy that takes the single operating point of the implementation.

\begin{corollary}[Players who minimize their own resources, with one operating point]
  \label{cor:own-resources-one-operating-point}
  Let $\dprb$ be an environment requirement of $\diagramD$.
  Assume that every node of $\diagramD$ has one operating point per implementation, as in \cref{def:implementation-prov-req}, let $\auxStrategy$ be the auxiliary strategy that takes the single operating point of the implementation at every node, and let $\actionProfile = \tupWithIndex{\impOf{\playerBeta}}{\playerBeta \in \PlayersN}$ be a best design of the resource criterion under $\dprb$ and $\auxStrategy$.
  Assume that every player $\playerAlpha$ with an action $\impOf{\playerAlpha}' \neq \impOf{\playerAlpha}$ such that $\tup{\impOf{\playerAlpha}', \actionProfileOf{-\playerAlpha}}$ satisfies $\dprb$ is interested in exactly the exposed resource ports of the nodes that it designs, and minimizes each of them.
  Then $\actionProfile$ is a Nash equilibrium of $\designGameOf{\diagramD}{\dprb}{\auxStrategy}$.
\end{corollary}

\seeproof{cor:own-resources-one-operating-point}
In words, a best design of the resource criterion is a Nash equilibrium when each player who can change its own action at the design and still meet the requirement minimizes exactly the exposed resources of its own nodes, every node has one operating point per implementation, and the auxiliary strategy takes the single operating point of the implementation.
{}
{}

The converse asks when a feasible equilibrium is a best design.
From a feasible design, a player who has the criterion as its interest gains by a change of its own action exactly when the change leads to a feasible design that improves the current one for the criterion.
When every player has the criterion as its interest, a design that only a change of several players improves, such as an expensive interface standard that two suppliers must leave together, is an equilibrium and no best design.

\begin{lemma}[Players who have the criterion as their interest]
  \label{lem:equilibria-best-designs}
  Let $\dprb$ be an environment requirement of $\diagramD$, $\auxStrategy$ an auxiliary strategy, $\criterionFunc$ a criterion, and $\actionProfile$ an action profile that satisfies $\dprb$.
  \begin{enumerate}
    \item Assume that some player who has $\criterionFunc$ as its interest improves $\actionProfile$ for $\criterionFunc$ under $\auxStrategy$.
    Then $\actionProfile$ is not a Nash equilibrium of $\designGameOf{\diagramD}{\dprb}{\auxStrategy}$.
    \item Assume that every player has $\criterionFunc$ as its interest.
    Then $\actionProfile$ is a Nash equilibrium of $\designGameOf{\diagramD}{\dprb}{\auxStrategy}$ if and only if no player improves $\actionProfile$ for $\criterionFunc$ under $\auxStrategy$.
    In particular, $\actionProfile$ is a Nash equilibrium of $\designGameOf{\diagramD}{\dprb}{\auxStrategy}$ if it is a best design of $\criterionFunc$ under $\dprb$ and $\auxStrategy$.
  \end{enumerate}
\end{lemma}

\seeproof{lem:equilibria-best-designs}
In words, a feasible design that a player who has the criterion as its interest can improve alone is no equilibrium.
When every player has the criterion as its interest, a feasible design is an equilibrium exactly when no player improves it alone, so every best design is an equilibrium.

When each feasible design that is not best is improved by some player who has the criterion as its interest, part (i) applied at each of these designs shows that every feasible Nash equilibrium is a best design.
When every player has the criterion as its interest, part (ii) applied at each feasible design shows that the feasible Nash equilibria are exactly the best designs if and only if each feasible design that is not best is improved by some player.

The assumption of part (i) concerns the changes that one player can make in the game.
These changes depend on the requirement and on the auxiliary strategy as well as on the diagram, so the structure of the diagram alone does not show them.
Part (i) does not apply at a lock-in, a design that only a change of several players improves.
Part (i) asks nothing of the other players, because a profitable deviation of one player already makes a design no equilibrium.
When every other player has a single action, a player with several actions reaches every action profile and so improves every feasible design that is not best.
{}

\Cref{thm:optimal-design-equilibrium} asks only the players who can change their own action at the design of the corollary and still meet the requirement to minimize the system-level resource.
The next result asks the same of every player, and its part (ii), the case of a single designer, recovers the query under an auxiliary strategy that takes the least system-level resource.

\begin{theorem}[Equilibria under a shared objective]
  \label{prop:optimal-designs-equilibria}
  Let $\dprb$ be an environment requirement of $\diagramD$, and let $\auxStrategy$ be an auxiliary strategy.
  \begin{enumerate}
    \item If every player $\playerAlpha$ is interested in exactly the exposed resource ports and minimizes each of them, that is, $\interestPortsOf{\playerAlpha} = \PortsPOfRes$ and $\interestFunc(\playerAlpha)(\portq) = \min$ for every port $\portq \in \PortsPOfRes$, then every best design of the resource criterion under $\dprb$ and $\auxStrategy$ is a Nash equilibrium of $\designGameOf{\diagramD}{\dprb}{\auxStrategy}$.
    \item If some action profile satisfies $\dprb$, and a player $\playerBeta$ is interested in exactly the exposed resource ports and minimizes each of them while every other player has a single action, then the Nash equilibria of $\designGameOf{\diagramD}{\dprb}{\auxStrategy}$ are exactly the best designs of the resource criterion under $\dprb$ and $\auxStrategy$.
  \end{enumerate}
\end{theorem}

\seeproof{prop:optimal-designs-equilibria}
In words, a best design of the resource criterion is an equilibrium when every player minimizes the system-level resource.
When one player chooses every action and minimizes the system-level resource, and some action profile meets the requirement, an action profile is an equilibrium exactly when it is a best design of the resource criterion.
Part (i) says that no player can lower the selected system-level resource of a best design alone.
Part (i) is the case of \cref{thm:shared-criterion-equilibrium} for the resource criterion in which every player has the criterion as its interest.

Under an auxiliary strategy that takes the least system-level resource for $\dprb$, the best designs of the resource criterion are the action profiles that attain a minimal element of $\setOfResources{\dprb}$, by \cref{lem:least-resource-query}.
For a requirement that accepts every resource together with every functionality above a given one, these action profiles are the implementations of the optima of the query of \cref{rem:optimal-designs-query}.
Part (ii) therefore says that the design game from a diagram with a single designer then recovers the query, so co-design games extend co-design queries.
The statement of part (ii) on the feasible equilibria also follows from part (i) of \cref{lem:equilibria-best-designs} and from \cref{thm:shared-criterion-equilibrium}, by the argument before the theorem.

With several players, a feasible equilibrium need not be a best design, as \cref{ex:drone-lock-in} shows, and with players who are interested in other ports, a best design need not be an equilibrium, as \cref{ex:drone-cheapest} shows.
Both parts of the theorem hold for every auxiliary strategy, because a best design and the outcomes of the players are judged on the same selected valuation.

Without an auxiliary strategy that takes the least system-level resource, part (ii) need not recover the query.
Let a single player choose between two implementations, the first with two operating points, the price $1$ at a larger internal load and the price $2$ at a smaller one, and the second with the price $1.5$.
Under the auxiliary strategy that takes the price $2$ at the first implementation and the price $1.5$ at the second, the second is the only equilibrium and the only best design of the resource criterion, while the optimum of the query is the price $1$, which the first implementation alone attains, as \cref{rem:pareto-picks-query} details.

When every player of stage 5 has the mission motivation, every player has the trade-off criterion as its interest, and under payment at cost a feasible \glsuav is an equilibrium exactly when it is one of the four Pareto-optimal designs.
For each other feasible \glsuav, some player can improve it alone.
The integrator can lower its margin, the battery supplier can return from dense to standard cells, which cost less at the same payload, and the software firm can replace the lite algorithm on the large airframe by the deep one, which widens the envelope at the same total cost.

\begin{example}[UAV, stage 5: parties who share the criterion of the customer]
  \label{ex:drone-mission-best-designs}
  In the game of \cref{ex:drone-motivations} in which every player has the mission motivation, every player is interested in exactly the payload, the envelope and the total cost, in the directions of the trade-off criterion, and the auxiliary player pays at cost.
  The best designs of the trade-off criterion are the four action profiles $\tup{\designOption{small}/0, \allowbreak \designOption{standard}, \allowbreak \designOption{camera}, \allowbreak \designOption{lite}}$, $\tup{\designOption{small}/0, \allowbreak \designOption{standard}, \allowbreak \designOption{lidar}, \allowbreak \designOption{lite}}$, $\tup{\designOption{large}/0, \allowbreak \designOption{standard}, \allowbreak \designOption{camera}, \allowbreak \designOption{deep}}$ and $\tup{\designOption{large}/0, \allowbreak \designOption{standard}, \allowbreak \designOption{lidar}, \allowbreak \designOption{deep}}$, with the values $\tup{1, \designOption{day}, 4}$, $\tup{1, \designOption{night}, 6}$, $\tup{2, \designOption{rain}, 6}$ and $\tup{2, \designOption{all}, 8}$.
  Some player improves each of the $6$ other feasible action profiles alone.
  The integrator lowers the margin of $\tup{\designOption{small}/1, \allowbreak \designOption{standard}, \allowbreak \designOption{camera}, \allowbreak \designOption{lite}}$, $\tup{\designOption{small}/1, \allowbreak \designOption{dense}, \allowbreak \designOption{camera}, \allowbreak \designOption{lite}}$ and $\tup{\designOption{small}/2, \allowbreak \designOption{standard}, \allowbreak \designOption{camera}, \allowbreak \designOption{lite}}$.
  The battery supplier returns to standard cells from $\tup{\designOption{small}/0, \allowbreak \designOption{dense}, \allowbreak \designOption{camera}, \allowbreak \designOption{lite}}$.
  The software firm moves to the deep algorithm from $\tup{\designOption{large}/0, \allowbreak \designOption{standard}, \allowbreak \designOption{camera}, \allowbreak \designOption{lite}}$ and from $\tup{\designOption{large}/0, \allowbreak \designOption{standard}, \allowbreak \designOption{lidar}, \allowbreak \designOption{lite}}$.
  By part (ii) of \cref{lem:equilibria-best-designs}, each of the four best designs is a Nash equilibrium, and none of the $6$ other feasible action profiles is one.
  The feasible Nash equilibria are therefore exactly the four best designs.
\end{example}

The game also has the $11$ infeasible equilibria of \cref{tab:case-study-failures}.
\Cref{fig:case-study-tradeoff-mission} places the four feasible equilibria on the trade-off of the \glsuav.
{}

When the sensor maker wants a high price for its kit and the three other parties keep the mission motivation, only two of the four best designs remain equilibria.
At each feasible \glsuav that is not best, the integrator, the battery supplier or the software firm still improves the \glsuav alone, so no such \glsuav is an equilibrium, and every feasible equilibrium is a best design.
At the cheapest \glsuav and at the \glsuav of \SI{2}{\kilogram} that flies in the rain, the sensor maker gains by the LiDAR, which raises the price of its kit, and both new \glspluav are feasible.
The interest of a player who does not share the criterion thus selects among the best designs.

\begin{example}[UAV, stage 5: a sensor maker who wants a high price]
  \label{ex:drone-sensor-best-designs}
  In the game of \cref{ex:drone-motivations} in which the sensor maker has the private motivation and the three other players have the mission motivation, the integrator, the battery supplier and the software firm improve the $6$ feasible action profiles of \cref{ex:drone-mission-best-designs} that are not best designs, by the same changes.
  These three players have the trade-off criterion as their interest, so none of the $6$ action profiles is a Nash equilibrium, by part (i) of \cref{lem:equilibria-best-designs}.
  Each feasible Nash equilibrium is therefore a best design of the trade-off criterion under payment at cost.
  From the cheapest \glsuav, the sensor maker gains by the LiDAR, which raises the price of its kit from $1$ to \SI{3}{\priceUnit} and leads to $\tup{\designOption{small}/0, \allowbreak \designOption{standard}, \allowbreak \designOption{lidar}, \allowbreak \designOption{lite}}$ with $\tup{1, \designOption{night}, 6}$.
  From $\tup{\designOption{large}/0, \allowbreak \designOption{standard}, \allowbreak \designOption{camera}, \allowbreak \designOption{deep}}$, it gains by the LiDAR as well, which leads to $\tup{\designOption{large}/0, \allowbreak \designOption{standard}, \allowbreak \designOption{lidar}, \allowbreak \designOption{deep}}$ with $\tup{2, \designOption{all}, 8}$.
  At these two designs, the sensor maker would lower the price of its kit with the camera.
  The three other players gain nothing there, because they have the trade-off criterion as their interest and no feasible design improves a best design for it.
  The feasible Nash equilibria are these two best designs, at \SIlist{6;8}{\priceUnit}.
\end{example}

A customer can also make every feasible equilibrium a Pareto-optimal design of $\dprb$ under $\auxStrategy$, whatever the players want, by accepting exactly these designs, as \cref{cor:trade-off-requirement} in \cref{sec:requirement-equilibria} shows.
\Cref{sec:case-study-tradeoffs} places the feasible equilibria of four games of stage 5 on the trade-off.
{}

Part (i) of \cref{lem:equilibria-best-designs} does not apply at a lock-in, even when every player has the criterion as its interest.
In stage 4, let every player minimize the total cost.
Every player then has the resource criterion as its interest, so the cheapest \glsuav is an equilibrium, as every best design is by \cref{thm:shared-criterion-equilibrium}.
The large airframe with the camera and the deep algorithm at \SI{6}{\priceUnit} is an equilibrium as well.
The deep algorithm needs the power of the large airframe, so the integrator cannot move to the small airframe alone, and the lite algorithm costs as much on the large airframe, so the software firm gains nothing by it.
Only the two together reach the cheapest \glsuav.

\begin{example}[UAV, stage 4: a lock-in at the large airframe]
  \label{ex:drone-lock-in}
  In the game of \cref{ex:drone-customer}, let every player be interested in the total cost alone and minimize it, so that every player has the resource criterion as its interest, and let the auxiliary player pay at cost.
  The only best design of the resource criterion is the cheapest \glsuav at \SI{4}{\priceUnit}.
  The feasible Nash equilibria are the cheapest \glsuav and $\tup{\designOption{large}, \allowbreak \designOption{standard}, \allowbreak \designOption{camera}, \allowbreak \designOption{deep}}$ at \SI{6}{\priceUnit}, and the infeasible equilibrium of \cref{ex:drone-customer} remains.
  From the second, the small airframe makes the action profile inconsistent, because the deep algorithm draws at least \SI{30}{\watt} and the small airframe supplies \SI{20}{\watt}.
  Dense cells give a consistent but infeasible \glsuav at \SI{8}{\priceUnit}, the LiDAR raises the total cost to \SI{8}{\priceUnit}, and the lite algorithm keeps it at \SI{6}{\priceUnit}.
  No player improves this action profile for the resource criterion.
\end{example}

When every player has the same interest, deviations of several players together remove such an equilibrium, because a feasible action profile is then a strong equilibrium exactly when it is a best design of that interest, as \cref{sec:coalitions} shows.
{}

Under every auxiliary strategy that takes the least system-level resource, two failures can give an equilibrium that is no best design of the resource criterion, as the next result shows.
The first is a lock-in at which every change of the action of one player leads to an infeasible design, and the second is a player whose interests differ from the criterion.
The second failure can also give a best design that is no equilibrium, as part (ii) of the result shows.

\begin{theorem}[Equilibria and best designs differ]
  \label{prop:equilibria-not-optimal}
  There exist co-design diagrams with players and interests, with environment requirements $\dprb$, in which every player has an interest with the query at each of its ports of interest and some auxiliary strategy takes the least system-level resource for $\dprb$, such that the following hold for every such auxiliary strategy $\auxStrategy$:
  \begin{enumerate}
    \item in one diagram, every player is interested in exactly the exposed resource ports and minimizes each of them, and some Nash equilibrium of $\designGameOf{\diagramD}{\dprb}{\auxStrategy}$ is not a best design of the resource criterion under $\dprb$ and $\auxStrategy$;
    \item in another diagram, no Nash equilibrium of $\designGameOf{\diagramD}{\dprb}{\auxStrategy}$ is a best design of the resource criterion under $\dprb$ and $\auxStrategy$, and no such best design is a Nash equilibrium.
  \end{enumerate}
\end{theorem}

In words, a lock-in gives an equilibrium that is no best design of the resource criterion, and with an externality no best design of the resource criterion is an equilibrium, already when every player has an interest with the query.
The proof on \proofpage{prop:equilibria-not-optimal} builds the two diagrams.
The first diagram is a lock-in like that of \cref{ex:drone-lock-in}, in which two suppliers with two actions each must agree on an interface standard.
Neither can change its own action at the expensive standard and still meet the requirement, because a mismatch makes the design inconsistent, so the expensive standard is an equilibrium under every auxiliary strategy.
The expensive standard is no best design of the resource criterion under an auxiliary strategy that selects a smaller total cost at the cheap standard, such as every auxiliary strategy that takes the least system-level resource.
The second diagram is an externality, in which a player who minimizes the price of its own part chooses a part that needs more of a resource that the player does not pay for, and the system costs more.
In the second diagram, the only best design is no equilibrium although no player opposes the resource criterion, because its only player minimizes the price of its own part, one term of the total cost.

A player who opposes the criterion gains by every change of its own action that makes the selected values worse for the criterion.
At a best design, a change that the environment accepts and that leads to selected values comparable with and different from the current ones makes them worse, so such a player leaves the best design.
A party that is paid by the size of the contract opposes a customer who judges the designs by their total cost.

\begin{lemma}[A player who opposes the criterion]
  \label{lem:opposing-player}
  Let $\dprb$ be an environment requirement of $\diagramD$, $\auxStrategy$ an auxiliary strategy, $\criterionFunc$ a criterion with the ports $\criterionPorts$, and $\actionProfile$ a best design of $\criterionFunc$ under $\dprb$ and $\auxStrategy$.
  Let a player $\playerAlpha$ who opposes $\criterionFunc$ have an action $\impOf{\playerAlpha}'$ such that the action profile $\actionProfile' \defeq \tup{\impOf{\playerAlpha}', \actionProfileOf{-\playerAlpha}}$ satisfies $\dprb$, and the values $\auxStrategy(\actionProfile, \dprb)_{\criterionPorts}$ and $\auxStrategy(\actionProfile', \dprb)_{\criterionPorts}$ are comparable and different in $\portPosetOf{\criterionPorts}$.
  Then $\actionProfile$ is not a Nash equilibrium of $\designGameOf{\diagramD}{\dprb}{\auxStrategy}$.
\end{lemma}

\seeproof{lem:opposing-player}
In words, a player whose gain is the loss of the criterion leaves every best design that it can make worse for the criterion.
When the criterion has one port and the \glsposet of the port is totally ordered, as for the total cost, any two different values are comparable, so a single change of the selected value that the environment accepts suffices.
When every best design has such a player, no best design is an equilibrium.
{}

In stage 5, an integrator with the budget motivation wants a large total cost, so it opposes the resource criterion.
The only best design of the resource criterion under payment at cost is the cheapest \glsuav, and the integrator leaves it by a margin that the customer still accepts.
No feasible equilibrium of these games is therefore a best design of the resource criterion, whatever the three other parties want.

\begin{example}[UAV, stage 5: an integrator paid by the size of the contract]
  \label{ex:drone-budget-integrator}
  Let the integrator of \cref{ex:drone-motivations} have the budget motivation, under which it maximizes the total cost $c$, let each of the three other players have any of its three motivations, and let the auxiliary player pay at cost.
  The integrator opposes the resource criterion, which minimizes $c$.
  The only best design of the resource criterion is the cheapest \glsuav $\tup{\designOption{small}/0, \allowbreak \designOption{standard}, \allowbreak \designOption{camera}, \allowbreak \designOption{lite}}$ at \SI{4}{\priceUnit}.
  With the margin $1$, the integrator reaches $\tup{\designOption{small}/1, \allowbreak \designOption{standard}, \allowbreak \designOption{camera}, \allowbreak \designOption{lite}}$ at \SI{5}{\priceUnit}, which the basic tier accepts.
  By \cref{lem:opposing-player}, the cheapest \glsuav is no Nash equilibrium, so in each of these $27$ games no feasible Nash equilibrium is a best design of the resource criterion.
\end{example}
{}

The suppliers of stage 4 do not oppose the resource criterion, and they still leave the cheapest \glsuav.
A supplier who maximizes its price against the query can keep the cheapest design from being an equilibrium.
In stage 4, the cheapest \glsuav is the only best design of the resource criterion under payment at cost, and it costs less than the limit of the basic tier.
Under payment at cost, the battery supplier then gains by dense cells, and the sensor maker by the LiDAR, because each raises the price of its part and the customer still accepts the \glsuav after either change.
The cheapest \glsuav is therefore no equilibrium.

\begin{example}[UAV, stage 4: the cheapest design is no equilibrium]
  \label{ex:drone-cheapest}
  In the game of \cref{ex:drone-customer}, under payment at cost, the only best design of the resource criterion is the cheapest \glsuav $\tup{\designOption{small}, \allowbreak \designOption{standard}, \allowbreak \designOption{camera}, \allowbreak \designOption{lite}}$ at \SI{4}{\priceUnit}.
  From the cheapest \glsuav, the battery supplier gains by dense cells, at \SI{5}{\priceUnit}, and the sensor maker gains by the LiDAR, at \SI{6}{\priceUnit}, since each maximizes the price of its part and the basic tier still accepts the \glsuav.
  The cheapest \glsuav is therefore no equilibrium, and no equilibrium is a best design of the resource criterion.
  The two moves together give \SI{7}{\priceUnit}, above the basic tier.
  The equilibria $\tup{\designOption{small}, \allowbreak \designOption{dense}, \allowbreak \designOption{camera}, \allowbreak \designOption{lite}}$ and $\tup{\designOption{small}, \allowbreak \designOption{standard}, \allowbreak \designOption{lidar}, \allowbreak \designOption{lite}}$ therefore each give one supplier a share of the \SI{2}{\priceUnit} between the cheapest \glsuav and the limit of the basic tier.
  The battery supplier takes \SI{1}{\priceUnit} in the first, and the sensor maker takes \SI{2}{\priceUnit} in the second.
\end{example}

The two suppliers thus cooperate to keep the \glsuav in the basic tier and compete for the amount that the tier leaves above the cheapest \glsuav.
At every feasible action profile, payment at cost takes the least system-level resource, so by \cref{lem:least-resource-query} its only best design of the resource criterion is the feasible design that attains the least total cost.
The gap between the equilibria and this design therefore comes from the interests of the players.
If every player minimized the total cost instead, the cheapest \glsuav would be an equilibrium, as part (i) of \cref{prop:optimal-designs-equilibria} states, though not the only one, by \cref{ex:drone-lock-in}.

When no condition of this subsection holds at a feasible design, the design can be an equilibrium or not, whether it is a best design or not.
Under the trade-off criterion and payment at cost, two of the three feasible equilibria of \cref{ex:drone-customer}, $\tup{1, \designOption{night}, 6}$ and $\tup{2, \designOption{all}, 8}$, are Pareto-optimal designs, while the third, the \glsuav with dense cells, offers what the cheapest \glsuav offers for \SI{1}{\priceUnit} more.
The Pareto-optimal designs $\tup{1, \designOption{day}, 4}$ and $\tup{2, \designOption{rain}, 6}$ are no equilibria, because the two suppliers leave the first, as \cref{ex:drone-cheapest} shows, and the sensor maker leaves the second for the LiDAR at \SI{8}{\priceUnit}.
The feasible designs with $\tup{2, \designOption{day}, 6}$ and $\tup{2, \designOption{night}, 8}$ are neither Pareto-optimal designs nor equilibria.

\Cref{tab:criterion-relations} gathers the questions about one design that the results of this subsection answer, with the condition at the design under which a result gives each answer, the result, and the example of the \glsuav that shows the answer.

\begin{table}[!htb]
  \centering
  \caption{The questions about one design that the results of this subsection answer under a given auxiliary strategy, with the condition at the design under which a result gives each answer, the result, and the example that shows the answer.}
  \label{tab:criterion-relations}
  \footnotesize
  \begin{tabular}{@{}>{\raggedright\arraybackslash}p{\dimexpr0.22\linewidth-2\tabcolsep\relax}>{\raggedright\arraybackslash}p{\dimexpr0.4\linewidth-2\tabcolsep\relax}>{\raggedright\arraybackslash}p{\dimexpr0.19\linewidth-2\tabcolsep\relax}>{\raggedright\arraybackslash}p{\dimexpr0.19\linewidth-2\tabcolsep\relax}@{}}
    \toprule
    Question about one design & Answer and condition at the design & Result & Example \\
    \midrule
    Is a best design an equilibrium? & Yes, when every player who can change its own action at the design and still meet the requirement shares the criterion, and no feasible design with the same selected values of the criterion improves the other ports of interest of that player & \cref{thm:shared-criterion-equilibrium} & \cref{ex:drone-lock-in} \\
    Is a best design an equilibrium? & No, when a player who opposes the criterion can change its own action at the design and reach a feasible design with comparable and different selected values & \cref{lem:opposing-player} & \cref{ex:drone-budget-integrator} \\
    Is a feasible design that is not best an equilibrium? & No, when a player who has the criterion as its interest improves it alone & Part (i) of \cref{lem:equilibria-best-designs} & \cref{ex:drone-sensor-best-designs} \\
    Is a feasible design an equilibrium? & If every player has the criterion as its interest, yes exactly when no player improves it alone, and so yes when it is a best design & Part (ii) of \cref{lem:equilibria-best-designs} & \cref{ex:drone-mission-best-designs} \\
    Is a feasible design an equilibrium where no condition above holds? & Either answer occurs, for a best design and for a design that is not best & None & \cref{ex:drone-customer,ex:drone-criteria} \\
    \bottomrule
  \end{tabular}
\end{table}
{}

\subsection{The requirement and the equilibria}
\label{sec:requirement-equilibria}

In this subsection, we ask how the requirement shapes the equilibria.
A requirement $\dprb'$ is tighter than $\dprb$ when $\dprb' \subseteq \dprb$, that is, when $\dprb'$ accepts a functionality together with a resource only if $\dprb$ accepts the same functionality and resource together.

\begin{lemma}[A tighter requirement]
  \label{lem:tighter-requirement}
  Let $\dprb$ and $\dprb'$ be environment requirements of $\diagramD$ with $\dprb' \subseteq \dprb$, and let $\auxStrategy$ and $\auxStrategy'$ be auxiliary strategies.
  \begin{enumerate}
    \item Every infeasible Nash equilibrium of $\designGameOf{\diagramD}{\dprb}{\auxStrategy}$ is an infeasible Nash equilibrium of $\designGameOf{\diagramD}{\dprb'}{\auxStrategy'}$.
    \item Assume that $\auxStrategy'(\actionProfile, \dprb') = \auxStrategy(\actionProfile, \dprb)$ for every action profile $\actionProfile$ that satisfies $\dprb'$.
    Then every Nash equilibrium of $\designGameOf{\diagramD}{\dprb}{\auxStrategy}$ that satisfies $\dprb'$ is a Nash equilibrium of $\designGameOf{\diagramD}{\dprb'}{\auxStrategy'}$.
  \end{enumerate}
\end{lemma}

\seeproof{lem:tighter-requirement}
In words, a tighter requirement keeps every failure that no single player can repair.
A tighter requirement turns some action profiles that satisfy $\dprb$ into action profiles that fail and turns no failure into a success, so it removes deviations that would repair a failure and adds none.
When the auxiliary player keeps its valuations at the action profiles that the tighter requirement accepts, the tighter requirement also keeps every equilibrium that it still accepts.
Payment at cost keeps its valuations in the \glsuav, because it takes the single operating point of the implementation at the airframe and at the perception node, sizes the pack and pays the prices whatever the requirement, and its valuation meets every requirement that its action profile satisfies.
The midpoint and the full budget do not, because under the customer their total costs read the limit $B$ of \cref{ex:drone-bid-spectrum}, and under every other requirement they pay at cost, so a fixed auxiliary strategy can respond to a lower budget.
A tighter requirement can add equilibria of both kinds, because a deviation that the old requirement accepted may now fail.
A tighter requirement therefore cannot remove an infeasible equilibrium, while a looser requirement, a change of the action sets or a change of the edges can.
Among the requirements that some action profile satisfies, the extreme case is a requirement that a single design meets.

\begin{corollary}[A requirement that one design meets]
  \label{cor:exact-specification}
  Let $\dprb$ be an environment requirement of $\diagramD$ that exactly one action profile $\actionProfile$ satisfies.
  For every auxiliary strategy $\auxStrategy$ and every interest function, $\actionProfile$ is the only feasible Nash equilibrium of $\designGameOf{\diagramD}{\dprb}{\auxStrategy}$, and the infeasible Nash equilibria are exactly the action profiles that differ from $\actionProfile$ in the actions of at least two players.
\end{corollary}

\seeproof{cor:exact-specification}
In words, a specification that only one design meets makes that design the only feasible equilibrium whatever the players want, and every other design from which a single player reaches it is no equilibrium.
Every other design from which no single player reaches the one design is an infeasible equilibrium, so a project that starts there fails unless several players change their actions together.
With finite action sets, the number of infeasible equilibria is
\begin{equation*}
  \prod_{\playerAlpha \in \PlayersN} \cardOf{\impSetOf{\playerAlpha}} - 1 - \sum_{\playerAlpha \in \PlayersN} \left( \cardOf{\impSetOf{\playerAlpha}} - 1 \right),
\end{equation*}
which is positive exactly when at least two players have several actions each and does not decrease when a player or an action is added.
A tight specification thus trades the choice of the design for more ways in which the project can fail.

A requirement that one design meets fixes the design.
A customer who wants the trade-off between what the system provides and what it costs can instead ask for exactly the designs of that trade-off, which a co-design query returns.

\begin{corollary}[The trade-off as a requirement]
  \label{cor:trade-off-requirement}
  Let $\dprb$ be an environment requirement of $\diagramD$, and let $\auxStrategy$ be an auxiliary strategy such that, at every action profile $\actionProfile$ that satisfies $\dprb$, every valuation $\portVals \in \portValSetOf{\actionProfile, \dprb}$ has $\auxStrategy(\actionProfile, \dprb)_{\PortsPOfRes} \posetleq \portVal{\PortsPOfRes}$ and $\portVal{\PortsPOfFun} \posetleq \auxStrategy(\actionProfile, \dprb)_{\PortsPOfFun}$.
  Let $\dprbPareto$ be the set of the pairs $\tup{\poselxR, \poselxF}$ of a resource $\poselxR \in \resPosetR$ and a functionality $\poselxF \in \funPosetF$ such that some Pareto-optimal design $\actionProfile^\circ$ of $\dprb$ under $\auxStrategy$, as in \cref{cor:pareto-designs-equilibria}, has $\poselxR \posetleq \auxStrategy(\actionProfile^\circ, \dprb)_{\PortsPOfRes}$ and $\auxStrategy(\actionProfile^\circ, \dprb)_{\PortsPOfFun} \posetleq \poselxF$.
  \begin{enumerate}
    \item The set $\dprbPareto$ is an environment requirement of $\diagramD$ with $\dprbPareto \subseteq \dprb$, and an action profile satisfies $\dprbPareto$ if and only if it is a Pareto-optimal design of $\dprb$ under $\auxStrategy$.
    \item There is an auxiliary strategy $\auxStrategy'$ with $\auxStrategy'(\actionProfile, \dprbPareto) = \auxStrategy(\actionProfile, \dprb)$ at every action profile $\actionProfile$ that satisfies $\dprbPareto$.
    For every such auxiliary strategy and every interest function, every feasible Nash equilibrium of $\designGameOf{\diagramD}{\dprbPareto}{\auxStrategy'}$ is a Pareto-optimal design of $\dprb$ under $\auxStrategy$, and every Nash equilibrium of $\designGameOf{\diagramD}{\dprb}{\auxStrategy}$ that is a Pareto-optimal design of $\dprb$ under $\auxStrategy$ is a Nash equilibrium of $\designGameOf{\diagramD}{\dprbPareto}{\auxStrategy'}$.
  \end{enumerate}
\end{corollary}

\seeproof{cor:trade-off-requirement}
In words, a customer who asks for exactly the trade-off makes every project that succeeds a point of the trade-off, whatever the players want.
The interests of the players then decide only which designs of the trade-off are equilibria, and every deviation that pays ends at a design of the trade-off, by \cref{lem:profitable-deviations-feasible}.
The assumption on $\auxStrategy$ holds for payment at cost in the \glsuav, and for the auxiliary strategy that takes the single operating point of the implementation when every node has one operating point per implementation, as the text after \cref{cor:pareto-designs-equilibria} states.
Payment at cost then takes at $\dprbPareto$ the valuation that it takes at $\dprb$, because its valuation does not depend on the requirement, so it is an auxiliary strategy $\auxStrategy'$ of part (ii).
The guarantee removes no infeasible equilibrium and can add some, since $\dprbPareto$ is tighter than $\dprb$.
For every auxiliary strategy $\auxStrategy'$ of part (ii), the infeasible Nash equilibria of $\designGameOf{\diagramD}{\dprbPareto}{\auxStrategy'}$ are the action profiles outside the Pareto-optimal designs from which no player reaches a Pareto-optimal design by changing its own action, by part (i) and \cref{rem:feasible-and-infeasible-equilibria}.
They include every infeasible Nash equilibrium of $\designGameOf{\diagramD}{\dprb}{\auxStrategy}$, by part (i) of \cref{lem:tighter-requirement}.
When exactly one action profile is a Pareto-optimal design, exactly one action profile satisfies $\dprbPareto$, by part (i), so by \cref{cor:exact-specification} that action profile is the only feasible equilibrium of $\designGameOf{\diagramD}{\dprbPareto}{\auxStrategy'}$, whatever the players want.

A player who gains when the system costs more, such as an integrator who adds a margin to the price, can push a real-valued system-level resource to within one step of the limit that the requirement sets.
The player needs an action that raises the resource by that step and leaves the other exposed values unchanged.
The auxiliary strategy has to select the raised value whenever the environment accepts it.

\begin{lemma}[A markup stops at the limit of the requirement]
  \label{lem:markup-limit}
  Let $\dprb$ be an environment requirement of $\diagramD$, $\auxStrategy$ an auxiliary strategy, $\actionProfile$ a feasible Nash equilibrium of $\designGameOf{\diagramD}{\dprb}{\auxStrategy}$, and $\portVals \defeq \auxStrategy(\actionProfile, \dprb)$.
  Let $\portq \in \PortsPOfRes$ be an exposed resource port with the \glsposet $\Reals$ or $\RealsNonNeg$, and let $\markupDelta > 0$.
  Assume that a player $\playerAlpha$ has an action $\impOf{\playerAlpha}^{+}$ and a valuation $\portVals^{+} \in \portValSetOf{\actionProfile^{+}}$ that the action profile $\actionProfile^{+} \defeq \tup{\impOf{\playerAlpha}^{+}, \actionProfileOf{-\playerAlpha}}$ admits, with the following three properties:
  \begin{enumerate}
    \item $\portVals^{+}$ has the values of $\portVals$ at every exposed port except $\portq$, and $\portVal{\portq}^{+} = \portVal{\portq} + \markupDelta$;
    \item $\portVals^{+}$ gives $\playerAlpha$ a strictly larger outcome, $\portVal{\interestPortsOf{\playerAlpha}} \posetlt \portVal{\interestPortsOf{\playerAlpha}}^{+}$ in $\outcomeSpaceOf{\playerAlpha}$;
    \item if $\portVals^{+}$ meets $\dprb$, then the auxiliary strategy gives $\playerAlpha$ at least the values of $\portVals^{+}$, that is, $\portVal{\interestPortsOf{\playerAlpha}}^{+} \posetleq \auxStrategy(\actionProfile^{+}, \dprb)_{\interestPortsOf{\playerAlpha}}$ in $\outcomeSpaceOf{\playerAlpha}$.
  \end{enumerate}
  Then $\dprb$ does not accept the exposed values of $\portVals^{+}$, that is, $\tup{\portVal{\PortsPOfRes}^{+}, \portVal{\PortsPOfFun}^{+}} \notin \dprb$.
  If, moreover, the values $t$ of $\portq$ such that $\dprb$ accepts the exposed values of $\portVals$ with $t$ in place of $\portVal{\portq}$ have a largest element $\bar{t}$, then
  \begin{equation*}
    \bar{t} - \markupDelta < \portVal{\portq} \leq \bar{t}.
  \end{equation*}
\end{lemma}

\seeproof{lem:markup-limit}
In words, at an equilibrium, one more step of the markup would make the environment reject the design.
The first claim uses properties (ii) and (iii) alone, and property (i), the order of $\portq$ and the step $\markupDelta$ serve the bound.
The values $t$ of the second claim form a lower set of the \glsposet of $\portq$, because the requirement accepts less of a resource.
Their largest element $\bar{t}$ is the limit that the requirement sets on $\portq$ for what the design provides.
When the set has no largest element and has a supremum $s$, the same argument gives $s - \markupDelta \leq \portVal{\portq} < s$.
Property (iii) holds when $\portVals^{+}$ is the valuation that $\auxStrategy$ selects at $\actionProfile^{+}$ when the environment accepts every design, and $\auxStrategy$ keeps that valuation under $\dprb$ whenever it meets $\dprb$.
Payment at cost does so, because its valuation does not depend on the requirement, so it selects the raised margin of stage 5 whenever the customer accepts it.
Under an auxiliary strategy that shares the surplus, property (i) or (iii) can fail, and the lemma then says nothing.

The requirement thus also acts on the equilibria through the auxiliary strategy.
The full budget reads the limit of the requirement and raises the total cost to it, a choice that this auxiliary strategy leaves to the auxiliary player.
A markup, such as the margin of stage 5 under payment at cost, gives this choice to a player.
By the lemma, the total cost at a feasible equilibrium then lies within one step of the same limit whenever that player strictly gains from one more step.

\begin{remark}[The requirement prices the equilibria]
  \label{rem:requirement-prices-equilibria}
  Keep the assumptions of \cref{lem:markup-limit}, let $\PortsPOfRes = \set{\portq}$, and assume that $\setOfResources{\dprb}$ has a minimal element.
  This minimal element is the least element $t^\star$ of $\setOfResources{\dprb}$, because the \glsposet of $\portq$ is totally ordered, so $t^\star$ is the least value of $\portq$ at a design that the environment accepts.
  By \cref{lem:least-resource-query}, an auxiliary strategy that takes the least system-level resource for $\dprb$ selects $t^\star$ at every best design of the resource criterion.
  Assume also that $t^\star > 0$, and that, at the equilibrium $\actionProfile$ of the lemma, the set of the values $t$ of the lemma has a largest element $\bar{t}$.
  Then the ratio $\portVal{\portq} / t^\star$, which a price of anarchy would bound, lies between $(\bar{t} - \markupDelta) / t^\star$ and $\bar{t} / t^\star$.
  The upper bound holds at every feasible equilibrium, whatever the players want, because the equilibrium satisfies $\dprb$.
  The lower bound shows that a single player who gains from a markup brings the equilibrium to that upper bound, up to one step.
  The ratio is then set by the limit that the requirement puts on $\portq$ at the exposed functionalities of the equilibrium and by what the cheapest design costs.
  The two bounds depend on the other players only through these functionalities, such as the tier of the requirement that the equilibrium meets.
\end{remark}
{}

%% file: figs/drone-map.tikz
\definecolor{cdF}{HTML}{0E8005}%
\definecolor{cdR}{HTML}{B30306}%
\definecolor{cdI}{HTML}{D6780A}%
\definecolor{cdK}{HTML}{004D7F}%
\definecolor{cdD}{HTML}{800080}%
\providecommand{\cdImpl}[1]{\textcolor{cdI}{#1}}%
\providecommand{\cdDtext}[1]{\textcolor{cdD}{#1}}%
\providecommand{\cdFtext}[1]{\textcolor{cdF}{#1}}%
\providecommand{\cdRtext}[1]{\textcolor{cdR}{#1}}%
\providecommand{\cdKtext}[1]{\textcolor{cdK}{#1}}%

\tikzset{%
  cd/.style={font=\rmfamily, line cap=butt, line join=round, >=Stealth},%
  dp/.style={draw, line width=1.1pt, rounded corners=7pt, fill=white, align=center, inner xsep=5pt, inner ysep=4pt},%
  dp op/.style={dp, rounded corners=6pt, inner sep=2pt},%
  dp container/.style={draw, line width=1.9pt, rounded corners=11pt, inner sep=0pt},%
  cmp/.style={circle, draw, line width=0.6pt, fill=white, inner sep=0pt, minimum size=11.5pt, font=\scriptsize},%
  cmp v/.style={cmp, rotate=90},%
  F/.style={draw=cdF, line width=0.85pt},%
  R/.style={draw=cdR, line width=0.85pt, dash pattern=on 0.7pt off 1.3pt},%
  F dot/.style={-{Circle[length=4.2pt, width=4.2pt]}},%
  R dot/.style={{Circle[length=4.2pt, width=4.2pt]}-},%
  Fwire/.style={F, F dot},%
  Rwire/.style={R, R dot},%
  zoom/.style={draw, line width=0.8pt},%
  stem/.style={draw, line width=0.9pt},%
  choose/.style={draw, line width=1pt, fill=white, isosceles triangle, isosceles triangle apex angle=100,%
                 shape border rotate=-90, inner sep=0pt, align=center, text=cdI},%
  observe/.style={draw, line width=1pt, fill=white, rectangle, align=center, inner sep=3pt},%
  F label/.style={text=cdF, inner sep=1pt, font=\tiny},%
  R label/.style={text=cdR, inner sep=1pt, font=\tiny},%
  I label/.style={text=cdI, inner sep=1pt, font=\tiny},%
  K label/.style={text=cdK, inner sep=1pt, font=\tiny},%
  F big/.style={text=cdF, font=\small\bfseries, inner sep=1pt},%
  R big/.style={text=cdR, font=\small\bfseries, inner sep=1pt},%
  I big/.style={text=cdI, font=\small, inner sep=1pt},%
}%

\definecolor{cdPone}{HTML}{77AADD}%
\definecolor{cdPtwo}{HTML}{FFAABB}%
\definecolor{cdPthree}{HTML}{EEDD88}%
\definecolor{cdPfour}{HTML}{44BB99}%
\definecolor{cdPfive}{HTML}{99DDFF}%
\definecolor{cdPsix}{HTML}{BBCC33}%
\definecolor{cdPseven}{HTML}{AAAA00}%
\definecolor{cdPeight}{HTML}{DDDDDD}%
\definecolor{cdFactor}{HTML}{A05A08}%
\definecolor{cdNone}{HTML}{6A6A6A}%
\definecolor{cdMove}{HTML}{3C3C3C}%
\definecolor{cdComp}{HTML}{7A7A7A}%
\definecolor{cdNote}{HTML}{3C3C3C}%
\providecommand{\cdMax}{$\blacktriangle$}%
\providecommand{\cdMin}{$\blacktriangledown$}%
\providecommand{\cdBot}{$\bot$}%
\providecommand{\cdAssumed}{$^{\dagger}$}%
\tikzset{
  player marker/.style={draw=black, line width=0.5pt, inner sep=0pt, font=\scriptsize\bfseries, text=black},
  p1/.style={circle, minimum size=10pt, fill=cdPone},
  p2/.style={rectangle, minimum size=9pt, fill=cdPtwo},
  p3/.style={diamond, minimum size=11.5pt, fill=cdPthree},
  p4/.style={regular polygon, regular polygon sides=6, minimum size=11.5pt, fill=cdPfour},
  p5/.style={regular polygon, regular polygon sides=5, minimum size=12pt, fill=cdPfive},
  p6/.style={star, star points=6, star point ratio=1.55, minimum size=13pt, fill=cdPsix},
  p7/.style={regular polygon, regular polygon sides=5, shape border rotate=180, minimum size=12pt, fill=cdPseven},
  p8/.style={regular polygon, regular polygon sides=8, minimum size=11pt, fill=cdPeight},
  player name/.style={font=\scriptsize, inner sep=1pt, anchor=west},
  owner/.style={player marker},
  factor/.style={text=cdFactor, font=\scriptsize, inner sep=1pt, anchor=west, align=left},
  box name/.style={font=\small, inner sep=1pt, align=center},
  stripe rule/.style={draw=black!45, line width=0.4pt, dash pattern=on 2pt off 1.5pt},  %
  no owner/.style={text=cdNone, font=\scriptsize\itshape, inner sep=1pt},              %
  interest marker/.style={player marker},
  interest glyph/.style={font=\scriptsize, text=black, inner sep=0pt},
  interest none/.style={font=\scriptsize, text=cdNone, inner sep=0pt},
  F name/.style={F label, font=\scriptsize},
  R name/.style={R label, font=\scriptsize},
  req/.style={draw=black, line width=0.5pt, fill=white, rounded corners=1.5pt, inner sep=1.6pt, font=\scriptsize},
  req F/.style={req, text=cdF, anchor=east},
  req R/.style={req, text=cdR, anchor=west},
  move/.style={draw=cdMove, line width=0.6pt, rounded corners=3pt, fill=white, minimum height=0.62cm},
  move title/.style={text=cdMove, font=\scriptsize\bfseries, inner sep=1pt, anchor=west},
  sees/.style={text=cdMove, font=\scriptsize\itshape, inner sep=1pt, anchor=west},  %
  move arrow/.style={draw=cdMove, line width=0.9pt, -{Stealth[length=4pt, width=4pt]}},
  component/.style={draw=cdComp, line width=1.1pt, dash pattern=on 4pt off 2pt, rounded corners=9pt},
  component label/.style={text=cdComp, font=\scriptsize\itshape, fill=white, inner sep=1.5pt},
  note/.style={text=cdNote, font=\scriptsize, inner sep=1pt, align=left},
  box law/.style={font=\scriptsize, inner sep=1pt, align=center},
  req joint/.style={req F, align=center},
  agree rail/.style={draw=black, line width=0.7pt},
  agree dot/.style={circle, fill=black, draw=none, inner sep=0pt, minimum size=3.4pt},
  crossing gap/.style={draw=white, line width=3.4pt},  %
  sketch node/.style={circle, draw=cdMove, fill=white, line width=0.6pt, minimum size=11pt, inner sep=0pt, font=\scriptsize},
  sketch edge/.style={draw=cdMove, line width=0.8pt},
  sketch label/.style={font=\scriptsize, inner sep=1pt, fill=white},
  plot axis/.style={draw=black, line width=0.6pt, -{Stealth[length=4pt, width=4pt]}},
  plot label/.style={font=\scriptsize, inner sep=1pt},
  label leader/.style={draw=black!50, line width=0.4pt},                           %
  feasible set/.style={fill=black!12, draw=none},                                  %
  target line/.style={draw=black!70, line width=0.5pt},                            %
  best response/.style={draw=black, line width=1.5pt},                             %
  cap line/.style={draw=black!55, line width=0.6pt, dash pattern=on 3pt off 2pt},  %
  iterate/.style={circle, draw=black, fill=white, line width=0.5pt, inner sep=0pt, minimum size=4pt},
  iterate step/.style={draw=black!60, line width=0.5pt, -{Stealth[length=3pt, width=3pt]}},
  least point/.style={circle, fill=black, inner sep=0pt, minimum size=6pt},        %
  deviation/.style={draw=black, line width=0.8pt, -{Stealth[length=4.5pt, width=4.5pt]}},  %
}%

\tikzset{%
  cell/.style={draw=black!40, line width=0.4pt, rounded corners=1.5pt, fill=white, inner sep=0pt},%
  cell feasible/.style={cell, fill=black!12},%
  cell equilibrium/.style={draw=black, line width=1.5pt},%
  cell text/.style={font=\scriptsize, inner sep=0pt, text=black},%
  cell text off/.style={cell text, text=cdNone},%
  cell detail/.style={font=\scriptsize, inner sep=0pt, text=cdNone},%
  fix marker/.style={player marker, scale=0.8},%
  map head/.style={font=\scriptsize, inner sep=1pt, text=cdNote, align=center},%
  block title/.style={font=\scriptsize, inner sep=1pt, align=center},%
  panel title/.style={font=\small, inner sep=1pt, anchor=south west},%
  accepted bar/.style={fill=black!12, draw=none},%
  tick/.style={draw=black, line width=0.5pt},%
  menu line/.style={draw=black!70, line width=0.5pt},%
  design/.style={iterate, minimum size=5pt},%
  hollow point/.style={circle, draw=black, fill=white, line width=0.8pt, inner sep=0pt, minimum size=6pt},%
}%

\begin{tikzpicture}[cd]
  \node[block title, anchor=north] at (3.825,-0.300) {small airframe, standard cells};
  \node[map head, anchor=base] at (2.275,-1.040) {lite};
  \node[map head, anchor=base] at (5.375,-1.040) {deep};
  \node[map head, anchor=east] at (1.000,-1.635) {camera};
  \node[cell feasible, minimum width=2.25cm, minimum height=0.95cm] (m0) at (2.275,-1.635) {};
  \node[cell text] at ([yshift=1.7mm]m0.center) {$4 \preceq \SI{6}{\priceUnit}$};
  \node[cell detail] at ([yshift=-1.9mm]m0.center) {day};
  \node[cell, minimum width=2.25cm, minimum height=0.95cm] (m1) at (5.375,-1.635) {};
  \node[cell text off] at ([yshift=1.7mm]m1.center) {$30 \succ \SI{20}{\watt}$};
  \node[fix marker, p1] at ([xshift=-2.0mm, yshift=-2.0mm]m1.center) {1};
  \node[fix marker, p4] at ([xshift=2.0mm, yshift=-2.0mm]m1.center) {4};
  \node[map head, anchor=east] at (1.000,-3.205) {LiDAR};
  \node[cell feasible, cell equilibrium, minimum width=2.25cm, minimum height=0.95cm] (m2) at (2.275,-3.205) {};
  \node[cell text] at ([yshift=1.7mm]m2.center) {$6 \preceq \SI{6}{\priceUnit}$};
  \node[cell detail] at ([yshift=-1.9mm]m2.center) {night};
  \node[cell, minimum width=2.25cm, minimum height=0.95cm] (m3) at (5.375,-3.205) {};
  \node[cell text off] at ([yshift=1.7mm]m3.center) {$40 \succ \SI{20}{\watt}$};
  \node[fix marker, p1] at ([xshift=-2.0mm, yshift=-2.0mm]m3.center) {1};
  \node[fix marker, p4] at ([xshift=2.0mm, yshift=-2.0mm]m3.center) {4};
  \node[block title, anchor=north] at (10.075,-0.300) {small airframe, dense cells};
  \node[map head, anchor=base] at (8.525,-1.040) {lite};
  \node[map head, anchor=base] at (11.625,-1.040) {deep};
  \node[cell feasible, cell equilibrium, minimum width=2.25cm, minimum height=0.95cm] (m4) at (8.525,-1.635) {};
  \node[cell text] at ([yshift=1.7mm]m4.center) {$5 \preceq \SI{6}{\priceUnit}$};
  \node[cell detail] at ([yshift=-1.9mm]m4.center) {day};
  \node[cell, minimum width=2.25cm, minimum height=0.95cm] (m5) at (11.625,-1.635) {};
  \node[cell text off] at ([yshift=1.7mm]m5.center) {$30 \succ \SI{20}{\watt}$};
  \node[fix marker, p4] at ([xshift=0.0mm, yshift=-2.0mm]m5.center) {4};
  \node[cell, minimum width=2.25cm, minimum height=0.95cm] (m6) at (8.525,-3.205) {};
  \node[cell text off] at ([yshift=1.7mm]m6.center) {$7 \succ \SI{6}{\priceUnit}$};
  \node[fix marker, p2] at ([xshift=-2.0mm, yshift=-2.0mm]m6.center) {2};
  \node[fix marker, p3] at ([xshift=2.0mm, yshift=-2.0mm]m6.center) {3};
  \node[cell, cell equilibrium, minimum width=2.25cm, minimum height=0.95cm] (m7) at (11.625,-3.205) {};
  \node[cell text off] at ([yshift=0mm]m7.center) {$40 \succ \SI{20}{\watt}$};
  \node[block title, anchor=north] at (3.825,-4.430) {large airframe, standard cells};
  \node[map head, anchor=base] at (2.275,-5.170) {lite};
  \node[map head, anchor=base] at (5.375,-5.170) {deep};
  \node[map head, anchor=east] at (1.000,-5.765) {camera};
  \node[cell feasible, minimum width=2.25cm, minimum height=0.95cm] (m8) at (2.275,-5.765) {};
  \node[cell text] at ([yshift=1.7mm]m8.center) {$6 \preceq \SI{6}{\priceUnit}$};
  \node[cell detail] at ([yshift=-1.9mm]m8.center) {day};
  \node[cell feasible, minimum width=2.25cm, minimum height=0.95cm] (m9) at (5.375,-5.765) {};
  \node[cell text] at ([yshift=1.7mm]m9.center) {$6 \preceq \SI{6}{\priceUnit}$};
  \node[cell detail] at ([yshift=-1.9mm]m9.center) {rain};
  \node[map head, anchor=east] at (1.000,-7.335) {LiDAR};
  \node[cell feasible, minimum width=2.25cm, minimum height=0.95cm] (m10) at (2.275,-7.335) {};
  \node[cell text] at ([yshift=1.7mm]m10.center) {$8 \preceq \SI{8}{\priceUnit}$};
  \node[cell detail] at ([yshift=-1.9mm]m10.center) {night};
  \node[cell feasible, cell equilibrium, minimum width=2.25cm, minimum height=0.95cm] (m11) at (5.375,-7.335) {};
  \node[cell text] at ([yshift=1.7mm]m11.center) {$8 \preceq \SI{8}{\priceUnit}$};
  \node[cell detail] at ([yshift=-1.9mm]m11.center) {all};
  \node[block title, anchor=north] at (10.075,-4.430) {large airframe, dense cells};
  \node[map head, anchor=base] at (8.525,-5.170) {lite};
  \node[map head, anchor=base] at (11.625,-5.170) {deep};
  \node[cell, minimum width=2.25cm, minimum height=0.95cm] (m12) at (8.525,-5.765) {};
  \node[cell text off] at ([yshift=1.7mm]m12.center) {$8 \succ \SI{6}{\priceUnit}$};
  \node[fix marker, p1] at ([xshift=-2.0mm, yshift=-2.0mm]m12.center) {1};
  \node[fix marker, p2] at ([xshift=2.0mm, yshift=-2.0mm]m12.center) {2};
  \node[cell, minimum width=2.25cm, minimum height=0.95cm] (m13) at (11.625,-5.765) {};
  \node[cell text off] at ([yshift=1.7mm]m13.center) {$8 \succ \SI{6}{\priceUnit}$};
  \node[fix marker, p2] at ([xshift=0.0mm, yshift=-2.0mm]m13.center) {2};
  \node[cell, minimum width=2.25cm, minimum height=0.95cm] (m14) at (8.525,-7.335) {};
  \node[cell text off] at ([yshift=1.7mm]m14.center) {$10 \succ \SI{8}{\priceUnit}$};
  \node[fix marker, p2] at ([xshift=0.0mm, yshift=-2.0mm]m14.center) {2};
  \node[cell, minimum width=2.25cm, minimum height=0.95cm] (m15) at (11.625,-7.335) {};
  \node[cell text off] at ([yshift=1.7mm]m15.center) {$10 \succ \SI{8}{\priceUnit}$};
  \node[fix marker, p2] at ([xshift=0.0mm, yshift=-2.0mm]m15.center) {2};
  \draw[deviation] (m0.south east) to[out=-25, in=-155, looseness=0.6] node[interest marker, p2, pos=0.5] {2} (m4.south west);
  \draw[deviation] (m0) -- (m2);
  \node[interest marker, p3] at ($(m0)!0.5!(m2) + (3.5mm,0)$) {3};
  \draw[deviation] (m8) -- (m10);
  \node[interest marker, p3] at ($(m8)!0.5!(m10) + (3.5mm,0)$) {3};
  \draw[deviation] (m8) -- (m9);
  \node[interest marker, p4] at ($(m8)!0.5!(m9) + (0,3.3mm)$) {4};
  \draw[deviation] (m9) -- (m11);
  \node[interest marker, p3] at ($(m9)!0.5!(m11) + (3.5mm,0)$) {3};
  \draw[deviation] (m10) -- (m11);
  \node[interest marker, p4] at ($(m10)!0.5!(m11) + (0,3.3mm)$) {4};
  \node[note, anchor=north west] at (0.000,-8.110) {gray cell: a feasible action profile, with its total cost against the limit of the requirement and the envelope of its kit\\
    white cell: an infeasible action profile, with the inequality that fails\\
    thick border: a Nash equilibrium; an arrow with a player marker: a deviation that gives that player a strictly larger outcome\\
    player markers in a white cell: the players who can make the action profile feasible alone};
\end{tikzpicture}

%% file: figs/drone-accepted.tikz
\definecolor{cdF}{HTML}{0E8005}%
\definecolor{cdR}{HTML}{B30306}%
\definecolor{cdI}{HTML}{D6780A}%
\definecolor{cdK}{HTML}{004D7F}%
\definecolor{cdD}{HTML}{800080}%
\providecommand{\cdImpl}[1]{\textcolor{cdI}{#1}}%
\providecommand{\cdDtext}[1]{\textcolor{cdD}{#1}}%
\providecommand{\cdFtext}[1]{\textcolor{cdF}{#1}}%
\providecommand{\cdRtext}[1]{\textcolor{cdR}{#1}}%
\providecommand{\cdKtext}[1]{\textcolor{cdK}{#1}}%

\tikzset{%
  cd/.style={font=\rmfamily, line cap=butt, line join=round, >=Stealth},%
  dp/.style={draw, line width=1.1pt, rounded corners=7pt, fill=white, align=center, inner xsep=5pt, inner ysep=4pt},%
  dp op/.style={dp, rounded corners=6pt, inner sep=2pt},%
  dp container/.style={draw, line width=1.9pt, rounded corners=11pt, inner sep=0pt},%
  cmp/.style={circle, draw, line width=0.6pt, fill=white, inner sep=0pt, minimum size=11.5pt, font=\scriptsize},%
  cmp v/.style={cmp, rotate=90},%
  F/.style={draw=cdF, line width=0.85pt},%
  R/.style={draw=cdR, line width=0.85pt, dash pattern=on 0.7pt off 1.3pt},%
  F dot/.style={-{Circle[length=4.2pt, width=4.2pt]}},%
  R dot/.style={{Circle[length=4.2pt, width=4.2pt]}-},%
  Fwire/.style={F, F dot},%
  Rwire/.style={R, R dot},%
  zoom/.style={draw, line width=0.8pt},%
  stem/.style={draw, line width=0.9pt},%
  choose/.style={draw, line width=1pt, fill=white, isosceles triangle, isosceles triangle apex angle=100,%
                 shape border rotate=-90, inner sep=0pt, align=center, text=cdI},%
  observe/.style={draw, line width=1pt, fill=white, rectangle, align=center, inner sep=3pt},%
  F label/.style={text=cdF, inner sep=1pt, font=\tiny},%
  R label/.style={text=cdR, inner sep=1pt, font=\tiny},%
  I label/.style={text=cdI, inner sep=1pt, font=\tiny},%
  K label/.style={text=cdK, inner sep=1pt, font=\tiny},%
  F big/.style={text=cdF, font=\small\bfseries, inner sep=1pt},%
  R big/.style={text=cdR, font=\small\bfseries, inner sep=1pt},%
  I big/.style={text=cdI, font=\small, inner sep=1pt},%
}%

\definecolor{cdPone}{HTML}{77AADD}%
\definecolor{cdPtwo}{HTML}{FFAABB}%
\definecolor{cdPthree}{HTML}{EEDD88}%
\definecolor{cdPfour}{HTML}{44BB99}%
\definecolor{cdPfive}{HTML}{99DDFF}%
\definecolor{cdPsix}{HTML}{BBCC33}%
\definecolor{cdPseven}{HTML}{AAAA00}%
\definecolor{cdPeight}{HTML}{DDDDDD}%
\definecolor{cdFactor}{HTML}{A05A08}%
\definecolor{cdNone}{HTML}{6A6A6A}%
\definecolor{cdMove}{HTML}{3C3C3C}%
\definecolor{cdComp}{HTML}{7A7A7A}%
\definecolor{cdNote}{HTML}{3C3C3C}%
\providecommand{\cdMax}{$\blacktriangle$}%
\providecommand{\cdMin}{$\blacktriangledown$}%
\providecommand{\cdBot}{$\bot$}%
\providecommand{\cdAssumed}{$^{\dagger}$}%
\tikzset{
  player marker/.style={draw=black, line width=0.5pt, inner sep=0pt, font=\scriptsize\bfseries, text=black},
  p1/.style={circle, minimum size=10pt, fill=cdPone},
  p2/.style={rectangle, minimum size=9pt, fill=cdPtwo},
  p3/.style={diamond, minimum size=11.5pt, fill=cdPthree},
  p4/.style={regular polygon, regular polygon sides=6, minimum size=11.5pt, fill=cdPfour},
  p5/.style={regular polygon, regular polygon sides=5, minimum size=12pt, fill=cdPfive},
  p6/.style={star, star points=6, star point ratio=1.55, minimum size=13pt, fill=cdPsix},
  p7/.style={regular polygon, regular polygon sides=5, shape border rotate=180, minimum size=12pt, fill=cdPseven},
  p8/.style={regular polygon, regular polygon sides=8, minimum size=11pt, fill=cdPeight},
  player name/.style={font=\scriptsize, inner sep=1pt, anchor=west},
  owner/.style={player marker},
  factor/.style={text=cdFactor, font=\scriptsize, inner sep=1pt, anchor=west, align=left},
  box name/.style={font=\small, inner sep=1pt, align=center},
  stripe rule/.style={draw=black!45, line width=0.4pt, dash pattern=on 2pt off 1.5pt},  %
  no owner/.style={text=cdNone, font=\scriptsize\itshape, inner sep=1pt},              %
  interest marker/.style={player marker},
  interest glyph/.style={font=\scriptsize, text=black, inner sep=0pt},
  interest none/.style={font=\scriptsize, text=cdNone, inner sep=0pt},
  F name/.style={F label, font=\scriptsize},
  R name/.style={R label, font=\scriptsize},
  req/.style={draw=black, line width=0.5pt, fill=white, rounded corners=1.5pt, inner sep=1.6pt, font=\scriptsize},
  req F/.style={req, text=cdF, anchor=east},
  req R/.style={req, text=cdR, anchor=west},
  move/.style={draw=cdMove, line width=0.6pt, rounded corners=3pt, fill=white, minimum height=0.62cm},
  move title/.style={text=cdMove, font=\scriptsize\bfseries, inner sep=1pt, anchor=west},
  sees/.style={text=cdMove, font=\scriptsize\itshape, inner sep=1pt, anchor=west},  %
  move arrow/.style={draw=cdMove, line width=0.9pt, -{Stealth[length=4pt, width=4pt]}},
  component/.style={draw=cdComp, line width=1.1pt, dash pattern=on 4pt off 2pt, rounded corners=9pt},
  component label/.style={text=cdComp, font=\scriptsize\itshape, fill=white, inner sep=1.5pt},
  note/.style={text=cdNote, font=\scriptsize, inner sep=1pt, align=left},
  box law/.style={font=\scriptsize, inner sep=1pt, align=center},
  req joint/.style={req F, align=center},
  agree rail/.style={draw=black, line width=0.7pt},
  agree dot/.style={circle, fill=black, draw=none, inner sep=0pt, minimum size=3.4pt},
  crossing gap/.style={draw=white, line width=3.4pt},  %
  sketch node/.style={circle, draw=cdMove, fill=white, line width=0.6pt, minimum size=11pt, inner sep=0pt, font=\scriptsize},
  sketch edge/.style={draw=cdMove, line width=0.8pt},
  sketch label/.style={font=\scriptsize, inner sep=1pt, fill=white},
  plot axis/.style={draw=black, line width=0.6pt, -{Stealth[length=4pt, width=4pt]}},
  plot label/.style={font=\scriptsize, inner sep=1pt},
  label leader/.style={draw=black!50, line width=0.4pt},                           %
  feasible set/.style={fill=black!12, draw=none},                                  %
  target line/.style={draw=black!70, line width=0.5pt},                            %
  best response/.style={draw=black, line width=1.5pt},                             %
  cap line/.style={draw=black!55, line width=0.6pt, dash pattern=on 3pt off 2pt},  %
  iterate/.style={circle, draw=black, fill=white, line width=0.5pt, inner sep=0pt, minimum size=4pt},
  iterate step/.style={draw=black!60, line width=0.5pt, -{Stealth[length=3pt, width=3pt]}},
  least point/.style={circle, fill=black, inner sep=0pt, minimum size=6pt},        %
  deviation/.style={draw=black, line width=0.8pt, -{Stealth[length=4.5pt, width=4.5pt]}},  %
}%

\tikzset{%
  cell/.style={draw=black!40, line width=0.4pt, rounded corners=1.5pt, fill=white, inner sep=0pt},%
  cell feasible/.style={cell, fill=black!12},%
  cell equilibrium/.style={draw=black, line width=1.5pt},%
  cell text/.style={font=\scriptsize, inner sep=0pt, text=black},%
  cell text off/.style={cell text, text=cdNone},%
  cell detail/.style={font=\scriptsize, inner sep=0pt, text=cdNone},%
  fix marker/.style={player marker, scale=0.8},%
  map head/.style={font=\scriptsize, inner sep=1pt, text=cdNote, align=center},%
  block title/.style={font=\scriptsize, inner sep=1pt, align=center},%
  panel title/.style={font=\small, inner sep=1pt, anchor=south west},%
  accepted bar/.style={fill=black!12, draw=none},%
  tick/.style={draw=black, line width=0.5pt},%
  menu line/.style={draw=black!70, line width=0.5pt},%
  design/.style={iterate, minimum size=5pt},%
  hollow point/.style={circle, draw=black, fill=white, line width=0.8pt, inner sep=0pt, minimum size=6pt},%
}%

\begin{tikzpicture}[cd]
  \fill[accepted bar] (0.000,-0.130) rectangle (8.400,0.130);
  \node[plot label, anchor=east] at (-0.150,-0.000) {\SI{2}{\kilogram}, $\mathsf{all}$};
  \node[plot label, anchor=west, text=cdNone] at (11.865,-0.000) {$\hat c = 8$};
  \node[least point] at (8.400,-0.000) {};
  \node[design] at (10.500,-0.000) {};
  \fill[accepted bar] (0.000,-0.690) rectangle (8.400,-0.430);
  \node[plot label, anchor=east] at (-0.150,-0.560) {\SI{2}{\kilogram}, $\mathsf{night}$};
  \node[plot label, anchor=west, text=cdNone] at (11.865,-0.560) {$\hat c = 8$};
  \node[design] at (8.400,-0.560) {};
  \node[design] at (10.500,-0.560) {};
  \fill[accepted bar] (0.000,-1.250) rectangle (6.300,-0.990);
  \node[plot label, anchor=east] at (-0.150,-1.120) {\SI{2}{\kilogram}, $\mathsf{rain}$};
  \node[plot label, anchor=west, text=cdNone] at (11.865,-1.120) {$\hat c = 6$};
  \node[design] at (6.300,-1.120) {};
  \node[design] at (8.400,-1.120) {};
  \fill[accepted bar] (0.000,-1.810) rectangle (6.300,-1.550);
  \node[plot label, anchor=east] at (-0.150,-1.680) {\SI{2}{\kilogram}, $\mathsf{day}$};
  \node[plot label, anchor=west, text=cdNone] at (11.865,-1.680) {$\hat c = 6$};
  \node[design] at (6.300,-1.680) {};
  \node[design] at (8.400,-1.680) {};
  \fill[accepted bar] (0.000,-2.370) rectangle (6.300,-2.110);
  \node[plot label, anchor=east] at (-0.150,-2.240) {\SI{1}{\kilogram}, $\mathsf{all}$};
  \node[plot label, anchor=west, text=cdNone] at (11.865,-2.240) {$\hat c = 6$};
  \node[plot label, anchor=west, text=cdNote] at (0.150,-2.240) {no consistent design};
  \fill[accepted bar] (0.000,-2.930) rectangle (6.300,-2.670);
  \node[plot label, anchor=east] at (-0.150,-2.800) {\SI{1}{\kilogram}, $\mathsf{night}$};
  \node[plot label, anchor=west, text=cdNone] at (11.865,-2.800) {$\hat c = 6$};
  \node[least point] at (6.300,-2.800) {};
  \node[design] at (7.350,-2.800) {};
  \fill[accepted bar] (0.000,-3.490) rectangle (6.300,-3.230);
  \node[plot label, anchor=east] at (-0.150,-3.360) {\SI{1}{\kilogram}, $\mathsf{rain}$};
  \node[plot label, anchor=west, text=cdNone] at (11.865,-3.360) {$\hat c = 6$};
  \node[plot label, anchor=west, text=cdNote] at (0.150,-3.360) {no consistent design};
  \fill[accepted bar] (0.000,-4.050) rectangle (6.300,-3.790);
  \node[plot label, anchor=east] at (-0.150,-3.920) {\SI{1}{\kilogram}, $\mathsf{day}$};
  \node[plot label, anchor=west, text=cdNone] at (11.865,-3.920) {$\hat c = 6$};
  \node[design] at (4.200,-3.920) {};
  \node[least point] at (5.250,-3.920) {};
  \draw[plot axis] (0.000,-4.240) -- (11.550,-4.240);
  \draw[tick] (0.000,-4.240) -- (0.000,-4.320);
  \node[plot label, anchor=north] at (0.000,-4.340) {$0$};
  \draw[tick] (2.100,-4.240) -- (2.100,-4.320);
  \node[plot label, anchor=north] at (2.100,-4.340) {$2$};
  \draw[tick] (4.200,-4.240) -- (4.200,-4.320);
  \node[plot label, anchor=north] at (4.200,-4.340) {$4$};
  \draw[tick] (6.300,-4.240) -- (6.300,-4.320);
  \node[plot label, anchor=north] at (6.300,-4.340) {$6$};
  \draw[tick] (8.400,-4.240) -- (8.400,-4.320);
  \node[plot label, anchor=north] at (8.400,-4.340) {$8$};
  \draw[tick] (10.500,-4.240) -- (10.500,-4.320);
  \node[plot label, anchor=north] at (10.500,-4.340) {$10$};
  \draw[draw=black!40, line width=0.4pt] (0.000,-4.240) -- (0.000,0.300);
  \node[R name, anchor=north east] at (11.550,-4.660) {total cost $c$ [\si{\priceUnit}]};
  \node[plot label, anchor=south east] at (4.750,-3.780) {cheapest design};
  \node[plot label, anchor=south west] at (5.050,-3.780) {equilibrium};
  \node[plot label, anchor=south] at (6.300,-2.660) {equilibrium};
  \node[plot label, anchor=south] at (8.400,0.140) {equilibrium};
  \node[note, anchor=north west] at (-2.300,-5.140) {a row is a functionality that the UAV can offer; gray bar: the total costs that the customer accepts for it, up to the limit $\hat c$\\
    circle: a consistent design, at its total cost, outside the bar when the customer rejects it; filled circle: a Nash equilibrium};
\end{tikzpicture}

%% file: figs/drone-programme.tikz
\definecolor{cdF}{HTML}{0E8005}%
\definecolor{cdR}{HTML}{B30306}%
\definecolor{cdI}{HTML}{D6780A}%
\definecolor{cdK}{HTML}{004D7F}%
\definecolor{cdD}{HTML}{800080}%
\providecommand{\cdImpl}[1]{\textcolor{cdI}{#1}}%
\providecommand{\cdDtext}[1]{\textcolor{cdD}{#1}}%
\providecommand{\cdFtext}[1]{\textcolor{cdF}{#1}}%
\providecommand{\cdRtext}[1]{\textcolor{cdR}{#1}}%
\providecommand{\cdKtext}[1]{\textcolor{cdK}{#1}}%

\tikzset{%
  cd/.style={font=\rmfamily, line cap=butt, line join=round, >=Stealth},%
  dp/.style={draw, line width=1.1pt, rounded corners=7pt, fill=white, align=center, inner xsep=5pt, inner ysep=4pt},%
  dp op/.style={dp, rounded corners=6pt, inner sep=2pt},%
  dp container/.style={draw, line width=1.9pt, rounded corners=11pt, inner sep=0pt},%
  cmp/.style={circle, draw, line width=0.6pt, fill=white, inner sep=0pt, minimum size=11.5pt, font=\scriptsize},%
  cmp v/.style={cmp, rotate=90},%
  F/.style={draw=cdF, line width=0.85pt},%
  R/.style={draw=cdR, line width=0.85pt, dash pattern=on 0.7pt off 1.3pt},%
  F dot/.style={-{Circle[length=4.2pt, width=4.2pt]}},%
  R dot/.style={{Circle[length=4.2pt, width=4.2pt]}-},%
  Fwire/.style={F, F dot},%
  Rwire/.style={R, R dot},%
  zoom/.style={draw, line width=0.8pt},%
  stem/.style={draw, line width=0.9pt},%
  choose/.style={draw, line width=1pt, fill=white, isosceles triangle, isosceles triangle apex angle=100,%
                 shape border rotate=-90, inner sep=0pt, align=center, text=cdI},%
  observe/.style={draw, line width=1pt, fill=white, rectangle, align=center, inner sep=3pt},%
  F label/.style={text=cdF, inner sep=1pt, font=\tiny},%
  R label/.style={text=cdR, inner sep=1pt, font=\tiny},%
  I label/.style={text=cdI, inner sep=1pt, font=\tiny},%
  K label/.style={text=cdK, inner sep=1pt, font=\tiny},%
  F big/.style={text=cdF, font=\small\bfseries, inner sep=1pt},%
  R big/.style={text=cdR, font=\small\bfseries, inner sep=1pt},%
  I big/.style={text=cdI, font=\small, inner sep=1pt},%
}%

\definecolor{cdPone}{HTML}{77AADD}%
\definecolor{cdPtwo}{HTML}{FFAABB}%
\definecolor{cdPthree}{HTML}{EEDD88}%
\definecolor{cdPfour}{HTML}{44BB99}%
\definecolor{cdPfive}{HTML}{99DDFF}%
\definecolor{cdPsix}{HTML}{BBCC33}%
\definecolor{cdPseven}{HTML}{AAAA00}%
\definecolor{cdPeight}{HTML}{DDDDDD}%
\definecolor{cdFactor}{HTML}{A05A08}%
\definecolor{cdNone}{HTML}{6A6A6A}%
\definecolor{cdMove}{HTML}{3C3C3C}%
\definecolor{cdComp}{HTML}{7A7A7A}%
\definecolor{cdNote}{HTML}{3C3C3C}%
\providecommand{\cdMax}{$\blacktriangle$}%
\providecommand{\cdMin}{$\blacktriangledown$}%
\providecommand{\cdBot}{$\bot$}%
\providecommand{\cdAssumed}{$^{\dagger}$}%
\tikzset{
  player marker/.style={draw=black, line width=0.5pt, inner sep=0pt, font=\scriptsize\bfseries, text=black},
  p1/.style={circle, minimum size=10pt, fill=cdPone},
  p2/.style={rectangle, minimum size=9pt, fill=cdPtwo},
  p3/.style={diamond, minimum size=11.5pt, fill=cdPthree},
  p4/.style={regular polygon, regular polygon sides=6, minimum size=11.5pt, fill=cdPfour},
  p5/.style={regular polygon, regular polygon sides=5, minimum size=12pt, fill=cdPfive},
  p6/.style={star, star points=6, star point ratio=1.55, minimum size=13pt, fill=cdPsix},
  p7/.style={regular polygon, regular polygon sides=5, shape border rotate=180, minimum size=12pt, fill=cdPseven},
  p8/.style={regular polygon, regular polygon sides=8, minimum size=11pt, fill=cdPeight},
  player name/.style={font=\scriptsize, inner sep=1pt, anchor=west},
  owner/.style={player marker},
  factor/.style={text=cdFactor, font=\scriptsize, inner sep=1pt, anchor=west, align=left},
  box name/.style={font=\small, inner sep=1pt, align=center},
  stripe rule/.style={draw=black!45, line width=0.4pt, dash pattern=on 2pt off 1.5pt},  %
  no owner/.style={text=cdNone, font=\scriptsize\itshape, inner sep=1pt},              %
  interest marker/.style={player marker},
  interest glyph/.style={font=\scriptsize, text=black, inner sep=0pt},
  interest none/.style={font=\scriptsize, text=cdNone, inner sep=0pt},
  F name/.style={F label, font=\scriptsize},
  R name/.style={R label, font=\scriptsize},
  req/.style={draw=black, line width=0.5pt, fill=white, rounded corners=1.5pt, inner sep=1.6pt, font=\scriptsize},
  req F/.style={req, text=cdF, anchor=east},
  req R/.style={req, text=cdR, anchor=west},
  move/.style={draw=cdMove, line width=0.6pt, rounded corners=3pt, fill=white, minimum height=0.62cm},
  move title/.style={text=cdMove, font=\scriptsize\bfseries, inner sep=1pt, anchor=west},
  sees/.style={text=cdMove, font=\scriptsize\itshape, inner sep=1pt, anchor=west},  %
  move arrow/.style={draw=cdMove, line width=0.9pt, -{Stealth[length=4pt, width=4pt]}},
  component/.style={draw=cdComp, line width=1.1pt, dash pattern=on 4pt off 2pt, rounded corners=9pt},
  component label/.style={text=cdComp, font=\scriptsize\itshape, fill=white, inner sep=1.5pt},
  note/.style={text=cdNote, font=\scriptsize, inner sep=1pt, align=left},
  box law/.style={font=\scriptsize, inner sep=1pt, align=center},
  req joint/.style={req F, align=center},
  agree rail/.style={draw=black, line width=0.7pt},
  agree dot/.style={circle, fill=black, draw=none, inner sep=0pt, minimum size=3.4pt},
  crossing gap/.style={draw=white, line width=3.4pt},  %
  sketch node/.style={circle, draw=cdMove, fill=white, line width=0.6pt, minimum size=11pt, inner sep=0pt, font=\scriptsize},
  sketch edge/.style={draw=cdMove, line width=0.8pt},
  sketch label/.style={font=\scriptsize, inner sep=1pt, fill=white},
  plot axis/.style={draw=black, line width=0.6pt, -{Stealth[length=4pt, width=4pt]}},
  plot label/.style={font=\scriptsize, inner sep=1pt},
  label leader/.style={draw=black!50, line width=0.4pt},                           %
  feasible set/.style={fill=black!12, draw=none},                                  %
  target line/.style={draw=black!70, line width=0.5pt},                            %
  best response/.style={draw=black, line width=1.5pt},                             %
  cap line/.style={draw=black!55, line width=0.6pt, dash pattern=on 3pt off 2pt},  %
  iterate/.style={circle, draw=black, fill=white, line width=0.5pt, inner sep=0pt, minimum size=4pt},
  iterate step/.style={draw=black!60, line width=0.5pt, -{Stealth[length=3pt, width=3pt]}},
  least point/.style={circle, fill=black, inner sep=0pt, minimum size=6pt},        %
  deviation/.style={draw=black, line width=0.8pt, -{Stealth[length=4.5pt, width=4.5pt]}},  %
}%

\begin{tikzpicture}[cd]
  \coordinate (rimL) at (-3.15,0);
  \coordinate (rimR) at (11.7,0);
  \coordinate (laneMR) at (5.45,0);     %
  \coordinate (laneMB) at (0,-1.95);    %
  \coordinate (laneML) at (-1.4,0);     %
  \coordinate (laneQ) at (-1.85,0);     %
  \coordinate (loopR) at (1.2,0);       %
  \coordinate (loopT) at (0,-3.75);     %
  \coordinate (laneCU) at (2.6,0);      %
  \coordinate (rowC) at (0,-2.75);      %
  \coordinate (laneCD) at (6.2,0);      %
  \coordinate (gap) at (0,-2.75);

  \node[move, minimum width=10.2cm] (st1) at (0.8,2.75) {};
  \node[move title] at ([xshift=1.5mm]st1.west) {move 1};
  \node[player marker, p1] (k1) at ([xshift=14mm]st1.west) {1}; \node[player name] at ([xshift=0.6mm]k1.east) {integrator};
  \node[player marker, p2] (k2) at ([xshift=32.5mm]st1.west) {2}; \node[player name] at ([xshift=0.6mm]k2.east) {battery supplier};
  \node[player marker, p3] (k3) at ([xshift=58mm]st1.west) {3}; \node[player name] at ([xshift=0.6mm]k3.east) {sensor maker};
  \node[player marker, p4] (k4) at ([xshift=80.5mm]st1.west) {4}; \node[player name] at ([xshift=0.6mm]k4.east) {software firm};
  \node[move, minimum width=5.5cm] (st2) at (9.15,2.75) {};
  \node[move title] at ([xshift=1.5mm]st2.west) {move 2};
  \node[player marker, p8] (ka) at ([xshift=14mm]st2.west) {a}; \node[player name] (kaN) at ([xshift=0.6mm]ka.east) {auxiliary};
  \node[sees] (sees2) at ([xshift=1.5mm]kaN.east) {sees};
  \node[player marker, p1] at ([xshift=2.6mm]sees2.east) {1};
  \node[player marker, p2] at ([xshift=6.6mm]sees2.east) {2};
  \node[player marker, p3] at ([xshift=10.8mm]sees2.east) {3};
  \node[player marker, p4] at ([xshift=15.2mm]sees2.east) {4};
  \draw[move arrow] (st1.east) -- (st2.west);

  \node[dp, minimum width=2.1cm, minimum height=2.8cm] (A) at (0,0) {};
  \node[box name] at ([yshift=-3.4mm]A.north) {Airframe};
  \node[owner, p1] (A1) at ([xshift=3.6mm, yshift=3.6mm]A.south west) {1};
  \node[factor] at ([xshift=0.8mm]A1.east) {airframe $a$};

  \node[dp, minimum width=1.9cm, minimum height=2.0cm] (B) at (4.15,-0.45) {};
  \node[box name] at ([yshift=-3.4mm]B.north) {Battery};
  \draw[stripe rule] ($(B.north west)!0.36!(B.south west)$) -- ($(B.north east)!0.36!(B.south east)$);
  \draw[stripe rule] ($(B.north west)!0.68!(B.south west)$) -- ($(B.north east)!0.68!(B.south east)$);
  \node[owner, p2] (B2) at ([xshift=3.6mm, yshift=9.6mm]B.south west) {2};
  \node[factor] at ([xshift=0.8mm]B2.east) {cells $b$};
  \node[owner, p8] (Ba) at ([xshift=3.6mm, yshift=3.2mm]B.south west) {a};
  \node[factor] at ([xshift=0.8mm]Ba.east) {pack $\bar E$};

  \node[dp, minimum width=1.9cm, minimum height=3.6cm] (D) at (8.45,-0.2) {};
  \node[box name] (DN) at ([yshift=-3.4mm]D.north) {Bid};
  \node[box law, anchor=north] at ([yshift=-0.8mm]DN.south) {$c \succeq \bar c_1 + \bar c_2$\\$+\, \bar c_3 + \mu$\\$\bar\mu \preceq \mu$};
  \draw[stripe rule] ($(D.north west)!0.55!(D.south west)$) -- ($(D.north east)!0.55!(D.south east)$);
  \draw[stripe rule] ($(D.north west)!0.78!(D.south west)$) -- ($(D.north east)!0.78!(D.south east)$);
  \node[owner, p1] (D1) at ([xshift=3.6mm, yshift=12mm]D.south west) {1};
  \node[factor] at ([xshift=0.8mm]D1.east) {margin $\mu$};
  \node[owner, p8] (Da) at ([xshift=3.6mm, yshift=4mm]D.south west) {a};
  \node[factor] at ([xshift=0.8mm]Da.east) {total cost $c$};

  \node[dp, minimum width=2.3cm, minimum height=1.9cm] (K) at (-0.3,-5.1) {};
  \node[box name] at ([yshift=-3.4mm]K.north) {Perception};
  \draw[stripe rule] ($(K.north west)!0.38!(K.south west)$) -- ($(K.north east)!0.38!(K.south east)$);
  \draw[stripe rule] ($(K.north west)!0.69!(K.south west)$) -- ($(K.north east)!0.69!(K.south east)$);
  \node[owner, p3] (K3) at ([xshift=3.6mm, yshift=8.9mm]K.south west) {3};
  \node[factor] at ([xshift=0.8mm]K3.east) {sensor $s$};
  \node[owner, p4] (K4) at ([xshift=3.6mm, yshift=3.0mm]K.south west) {4};
  \node[factor] at ([xshift=0.8mm]K4.east) {algorithm $g$};

  \coordinate (aP) at ($(A.north west)!0.2!(A.south west)$);
  \draw[Fwire] (aP -| rimL) -- (aP);
  \node[req F] at (aP -| rimL) {$p \succeq \hat p$};
  \node[interest marker, p1] at ([xshift=-6.2mm, yshift=2.5mm]aP) {1};
  \node[interest glyph] at ([xshift=-2.8mm, yshift=2.5mm]aP) {\cdMax};
  \node[F name, anchor=north east] at ([xshift=-1.2mm, yshift=-0.8mm]aP) {payload $p$};

  \coordinate (kW) at ($(K.north west)!0.5!(K.south west)$);
  \draw[Fwire] (kW -| rimL) -- (kW);
  \node[req F] at (kW -| rimL) {$w \succeq \hat w$};
  \node[interest marker, p1] at ([xshift=-10.2mm, yshift=2.5mm]kW) {1};
  \node[interest marker, p4] at ([xshift=-6.2mm, yshift=2.5mm]kW) {4};
  \node[interest glyph] at ([xshift=-2.8mm, yshift=2.5mm]kW) {\cdMax};
  \node[F name, anchor=north east] at ([xshift=-1.2mm, yshift=-0.8mm]kW) {envelope $w$};

  \node[cmp] (nE) at (2.45,-0.02) {$\preceq$};
  \coordinate (aE) at (A.east |- nE);
  \coordinate (bE) at (B.west |- nE);
  \draw[Rwire] (aE) -- (nE.west);
  \draw[Fwire] (nE.east) -- (bE);
  \node[R name, anchor=south west] at ([xshift=1.2mm]aE) {energy $E$};
  \node[F name, anchor=south east] at ([xshift=-1.2mm]bE) {$\bar E$};

  \node[cmp] (nM) at (2.45,0 |- laneMB) {$\succeq$};
  \coordinate (bM) at ($(B.north east)!0.72!(B.south east)$);
  \coordinate (aM) at ($(A.north west)!0.7!(A.south west)$);
  \draw[Rwire] (bM) -- (bM -| laneMR) |- (nM.east);
  \draw[Fwire] (nM.west) -- (nM -| laneML) |- (aM);
  \node[R name, anchor=south west] at ([xshift=2mm]nM.east) {pack mass $m$};
  \node[F name, anchor=south east] at ([xshift=-2mm]nM.west) {battery bay $\bar m$};

  \node[cmp v] (nQ) at (laneQ |- gap) {$\preceq$};
  \coordinate (kQ) at ($(K.north east)!0.25!(K.south east)$);
  \coordinate (aQ) at ($(A.north west)!0.48!(A.south west)$);
  \draw[Rwire] (kQ) -- (kQ -| loopR) |- (loopT -| laneQ) -- (nQ.west);
  \draw[Fwire] (nQ.east) |- (aQ);
  \node[R name, anchor=south] at (-0.3,0 |- loopT) {power $q$};
  \node[F name, anchor=south east] at ([xshift=-1.2mm]aQ) {avionics $\bar q$};

  \coordinate (aC) at ($(A.north east)!0.16!(A.south east)$);
  \node[cmp] (nC1) at (6.8,0 |- aC) {$\preceq$};
  \coordinate (dA) at (D.west |- nC1);
  \draw[Rwire] (aC) -- (nC1.west);
  \draw[Fwire] (nC1.east) -- (dA);
  \node[R name, anchor=south west] at ([xshift=1.2mm]aC) {price $c_1$};
  \node[F name, anchor=south east] at ([xshift=-0.4mm]dA) {$\bar c_1$};

  \coordinate (bC) at ($(B.north east)!0.25!(B.south east)$);
  \node[cmp] (nC2) at (6.8,0 |- bC) {$\preceq$};
  \coordinate (dB) at (D.west |- nC2);
  \draw[Rwire] (bC) -- (nC2.west);
  \draw[Fwire] (nC2.east) -- (dB);
  \node[interest marker, p2] at ([xshift=3.2mm, yshift=2.5mm]bC) {2};
  \node[interest glyph] at ([xshift=6.4mm, yshift=2.5mm]bC) {\cdMax};
  \node[R name, anchor=north west] at ([xshift=1.2mm, yshift=-0.8mm]bC) {price $c_2$};
  \node[F name, anchor=south east] at ([xshift=-0.4mm]dB) {$\bar c_2$};

  \coordinate (kC) at ($(K.north east)!0.78!(K.south east)$);
  \node[cmp] (nC3) at (4.4,0 |- rowC) {$\preceq$};
  \coordinate (dK) at ($(D.north west)!0.7!(D.south west)$);
  \draw[Rwire] (kC) -- (kC -| laneCU) |- (nC3.west);
  \draw[Fwire] (nC3.east) -- (nC3 -| laneCD) |- (dK);
  \node[interest marker, p3] at ([xshift=3.2mm, yshift=2.5mm]kC) {3};
  \node[interest glyph] at ([xshift=6.4mm, yshift=2.5mm]kC) {\cdMax};
  \node[R name, anchor=north west] at ([xshift=1.2mm, yshift=-0.8mm]kC) {price $c_3$};
  \node[F name, anchor=south east] at ([xshift=-0.4mm]dK) {$\bar c_3$};

  \coordinate (dM) at ($(D.north west)!0.5!(D.north east)$);
  \draw[Fwire] ([yshift=5mm]dM) -- (dM);
  \node[F name, anchor=west] at ([xshift=1.2mm, yshift=2.5mm]dM) {margin $\bar\mu$};

  \coordinate (dC) at ($(D.north east)!0.44!(D.south east)$);
  \draw[Rwire] (dC) -- (dC -| rimR);
  \node[req R] at (dC -| rimR) {$c \preceq \hat c$};
  \node[interest marker, p1] at ([xshift=3.2mm, yshift=2.5mm]dC) {1};
  \node[interest glyph] at ([xshift=6.4mm, yshift=2.5mm]dC) {\cdMin};
  \node[R name, anchor=north west] at ([xshift=1.2mm, yshift=-0.8mm]dC) {total cost $c$};

  \node[note, anchor=north west] at (-4.3,-6.75) {player interest markers before \cdMax\ maximize the port, player interest markers before \cdMin\ minimize it\\
    dashed rules: one stripe per pick at a node};
\end{tikzpicture}

%% file: sections/computation.tex
\section{Computing equilibria with co-design queries}
\label{sec:computation}

In this section, we compute the Nash equilibria of the design game $\designGameOf{\diagramD}{\dprb}{\auxStrategy}$ under a given auxiliary strategy $\auxStrategy$, where $\diagramD$ is a co-design diagram with players and interests and $\dprb$ an environment requirement, as in \cref{sec:equilibria}.
Each result names, in one clause, the property of $\auxStrategy$ that it needs.
With finite action sets, the enumeration of the action profiles finds every equilibrium, and it evaluates the game at as many action profiles as the product of the numbers of the actions of the players, by \cref{prop:enumeration} in the appendix.
Deciding whether a game of this kind has a Nash equilibrium is NP-hard in general, already when every node has one designer and the implementations of a node can have several operating points, by \cref{lem:hardness} in the appendix, whose proof reduces graphical games~\cite{gottlob2005pure} to co-design games.
Co-design queries have solvers that build the solution of a diagram from the solutions of its nodes, as \cref{sec:preliminaries} recalls, so the section asks when such queries compute the best responses and the Nash equilibria of the game.
The first answer is that a player whose interests point the way that a query optimizes finds its best responses with one query on the diagram with the requirement as a node, under an auxiliary strategy that gives the player the best values at its ports of interest that the action profile allows, as \cref{sec:queries-best-response} shows.
The second answer, the main result of the section, is that when the action of a single player fixes each value of interest under the given auxiliary strategy, the game has a potential, and one query over the actions of all the players returns feasible Nash equilibria without checking a deviation, as \cref{sec:potential} shows.
\Cref{sec:computation-limits} shows that a node that two players design can leave the game without an equilibrium.
\Cref{sec:computation-further} in the appendix holds the results on computation that the two answers do not need.
\Cref{sec:computation-strategies} in the appendix says which auxiliary strategy each method of computation picks, how to test an action profile under all the auxiliary strategies of a class, and what it costs to test an action profile under a given, some and every auxiliary strategy.
{}

\subsection{A best response is a co-design query}
\label{sec:queries-best-response}

This subsection gives the first answer.
An action profile is an equilibrium when the action of each player answers the actions of the other players as well as the player can.
The next definition names these answers.

\begin{definition}[Best responses]
  \label{def:best-responses}
  Let $\playerAlpha$ be a player of a game as in \cref{def:nash-equilibrium}, with the action sets $\actionSpaceAOf{\playerBeta}$ and the outcome maps $\outcomeMapOf{\playerBeta}$ of its players $\playerBeta$, and let $\actionProfileOf{-\playerAlpha} = \tupWithIndex{\impOf{\playerBeta}}{\playerBeta \neq \playerAlpha}$ be actions of the other players.
  The \emph{best responses} of $\playerAlpha$ to $\actionProfileOf{-\playerAlpha}$ are the actions $\impOf{\playerAlpha} \in \actionSpaceAOf{\playerAlpha}$ such that no action $\impOf{\playerAlpha}' \in \actionSpaceAOf{\playerAlpha}$ satisfies
  \begin{equation*}
    \outcomeMapOf{\playerAlpha}(\tup{\impOf{\playerAlpha}, \actionProfileOf{-\playerAlpha}}) \posetlt \outcomeMapOf{\playerAlpha}(\tup{\impOf{\playerAlpha}', \actionProfileOf{-\playerAlpha}}),
  \end{equation*}
  and they form the set $\bestResponsesOf{\playerAlpha}(\actionProfileOf{-\playerAlpha})$.
\end{definition}

In words, a best response is an action whose outcome is maximal among the outcomes that $\playerAlpha$ reaches by changing its own action while the other players keep theirs.
By \cref{def:nash-equilibrium}, an action profile $\actionProfile = \tupWithIndex{\impOf{\playerAlpha}}{\playerAlpha \in \PlayersN}$ is a Nash equilibrium exactly when $\impOf{\playerAlpha} \in \bestResponsesOf{\playerAlpha}(\actionProfileOf{-\playerAlpha})$ for every player $\playerAlpha$.
When $\actionSpaceAOf{\playerAlpha}$ is finite and nonempty, the best responses form a nonempty set, because every finite nonempty subset of a \glsposet has a maximal element.
A player whose outcomes form a product of several \glsplposet can have several best responses with incomparable outcomes, as a designer can have several Pareto-optimal designs.

The designs that a single designer of the whole system who minimizes the system-level resource would choose are the implementations of the optima of the co-design query that fixes the exposed functionalities and minimizes the exposed resources.
For a requirement that accepts every resource together with every functionality above a given one, they are the best designs of the resource criterion under every auxiliary strategy that takes the least system-level resource for the requirement, as \cref{rem:optimal-designs-query} below shows.
A player who wants what such a designer wants answers the other players with a query over its own actions.
For a player $\playerAlpha$ and actions $\actionProfileOf{-\playerAlpha}$ of the other players, the action profiles that $\playerAlpha$ reaches form the set $\lineProfilesOf{\actionProfileOf{-\playerAlpha}} \defeq \setWithArg{\tup{\impOf{\playerAlpha}, \actionProfileOf{-\playerAlpha}}}{\impOf{\playerAlpha} \in \impSetOf{\playerAlpha}}$.

A query under $\dprb$ about the ports of interest of a player, such as the query for its best responses below, needs $\dprb$ inside the diagram, because a query on $\diagramD$ alone ranges over all the valuations that an action profile admits, including those that the environment rejects.
The requirement can also be drawn as one more node of the diagram, as \cref{sec:environment-requirements} describes.
The valuations that an action profile admits in the larger diagram then restrict to the valuations that the action profile admits in $\diagramD$ and that meet the requirement.

\begin{definition}[Diagram with the requirement as a node]
  \label{def:requirement-node}
  Let $\dprb \in \dpOf{\resPosetR}{\funPosetF}$ be an environment requirement of $\diagramD$.
  A diagram $\diagramWithRequirementOf{\dprb}$ \emph{with $\dprb$ as a node} is built from $\diagramD$:
  \begin{itemize}[nosep]
    \item it has the additional node $\requirementNodeOf{\dprb}$, with one functionality port $\requirementPortOf{\portq}$ with the \glsposet $\resPosetRof{\portq}$ for each exposed resource port $\portq \in \PortsPOfRes$ and one resource port $\requirementPortOf{\portp}$ with the \glsposet $\funPosetFof{\portp}$ for each exposed functionality port $\portp \in \PortsPOfFun$, numbered in a fixed order of $\PortsPOfRes$ and of $\PortsPOfFun$, so that the node has the functionality \glsposet $\resPosetR$ and the resource \glsposet $\funPosetF$;
    \item it has the additional edges $\tup{\portq, \requirementPortOf{\portq}}$ for $\portq \in \PortsPOfRes$ and $\tup{\requirementPortOf{\portp}, \portp}$ for $\portp \in \PortsPOfFun$;
    \item every player has a single action at $\requirementNodeOf{\dprb}$, and the realization map of $\requirementNodeOf{\dprb}$ sends its single implementation to $\dprb$, so that the node is the \glsdp $\dprb$;
    \item the interest function remains the same with $\interestFunc$ at every port of $\diagramD$, and no player is interested in ports of $\requirementNodeOf{\dprb}$;
    \item one can choose to expose ports of the nodes of $\diagramD$ in $\diagramWithRequirementOf{\dprb}$.
  \end{itemize}
\end{definition}

In words, the node of the requirement receives the exposed resources of $\diagramD$ and feeds its exposed functionalities, and no player chooses or ranks the values at its ports.
The node needs no exposed port, so the diagram $\diagramWithRequirementOf{\dprb}$ can expose the ports that a question needs, such as the ports of interest of a player.
A port of $\diagramD$ can stay exposed while it lies on an edge to the node, as \cref{multiple-connections-exposure} allows.
The action set of each player in $\diagramWithRequirementOf{\dprb}$ is its action set in $\diagramD$ together with the single action at the node, so the two diagrams have the same action profiles, up to this single action.
A requirement that accepts every value at an exposed port leaves that port free, so its node can be drawn without that port, and the requirement then covers the other exposed ports alone.
\Cref{ex:drone-requirement-node} shows the node of a requirement on stage 0 of the \glsuav, where the requirement accepts every envelope, so that its node is drawn at the total cost and the payload alone.
The next lemma, on which the query of the first answer rests, states that the valuations of $\diagramWithRequirementOf{\dprb}$ restrict to the valuations of $\diagramD$ that meet the requirement.

\begin{lemma}[The requirement as a node]
  \label{lem:requirement-node}
  Let $\dprb$ be an environment requirement of $\diagramD$ and $\actionProfile$ an action profile, and let $\portValSetOf{\actionProfile}'$ denote the valuations of $\diagramWithRequirementOf{\dprb}$ that $\actionProfile$ admits.
  \begin{enumerate}
    \item The restriction of every valuation of $\portValSetOf{\actionProfile}'$ to the ports of $\diagramD$ lies in $\portValSetOf{\actionProfile, \dprb}$.
    Conversely, every valuation $\portVals \in \portValSetOf{\actionProfile, \dprb}$ is the restriction of a valuation of $\portValSetOf{\actionProfile}'$, constructed by extending $\portVals$ by assigning $\portVal{\portq}$ to $\requirementPortOf{\portq}$ for each $\portq \in \PortsPOfRes$ and assigning $\portVal{\portp}$ to $\requirementPortOf{\portp}$ for each $\portp \in \PortsPOfFun$.
    \item The set $\portValSetOf{\actionProfile, \dprb}$ is nonempty if and only if $\portValSetOf{\actionProfile}'$ is nonempty, and for every set $J$ of ports of $\diagramD$,
    \begin{equation*}
      \setWithArg{\portVal{J}'}{\portVals' \in \portValSetOf{\actionProfile}'} = \setWithArg{\portVal{J}}{\portVals \in \portValSetOf{\actionProfile, \dprb}}.
    \end{equation*}
    \item Let $\funPosetF'$ and $\resPosetR'$ be the system-level \glsplposet of $\diagramWithRequirementOf{\dprb}$, and $\auxStrategy$ an auxiliary strategy of $\diagramD$.
    There is an auxiliary strategy $\auxStrategy'$ of $\diagramWithRequirementOf{\dprb}$ that takes, at every action profile $\actionProfile$ that satisfies $\dprb$ and at the requirement $\resPosetR' \setproduct \funPosetF'$, the valuation that extends $\auxStrategy(\actionProfile, \dprb)$ as in part (i).
    For every such auxiliary strategy, $\designGameOf{\diagramWithRequirementOf{\dprb}}{\resPosetR' \setproduct \funPosetF'}{\auxStrategy'} = \designGameOf{\diagramD}{\dprb}{\auxStrategy}$, up to the single action at $\requirementNodeOf{\dprb}$ in the action sets.
  \end{enumerate}
\end{lemma}

\seeproof{lem:requirement-node}
In words, a valuation that an action profile admits in the diagram with the requirement as a node is a valuation that the action profile admits in $\diagramD$ and that meets the requirement, together with values at the ports of the node.
Every valuation that the action profile admits in $\diagramD$ and that meets the requirement arises in this way.
Part (ii) says that the restriction to the ports of $\diagramD$ keeps, at each action profile, the values that the valuations which meet $\dprb$ give to any set of ports, such as the ports of interest of a player.
The node thus fixes which values are feasible, and the auxiliary strategy selects among them the values that enter the game.
Part (iii) says that the auxiliary strategy which copies the exposed values of $\diagramD$ to the ports of the node keeps the game.
Under the requirement $\resPosetR' \setproduct \funPosetF'$ of part (iii), which accepts every functionality and resource, every valuation that an action profile admits meets the requirement.
An action profile therefore admits a valuation that meets $\resPosetR' \setproduct \funPosetF'$ in $\diagramWithRequirementOf{\dprb}$ exactly when it admits a valuation that meets $\dprb$ in $\diagramD$.
The lemma holds whichever ports $\diagramWithRequirementOf{\dprb}$ exposes, and the query after \cref{prop:best-response-query} exposes the ports of interest of a player.
{}
{}

The first answer covers every player whose interests point the way that a query optimizes, such as an integrator who wants a larger payload and envelope at a smaller total cost.
For a player $\playerAlpha$ and an action profile $\actionProfile$, the values at the ports of interest of $\playerAlpha$ of the valuations of $\actionProfile$ that meet $\dprb$ form the set
\begin{equation*}
  \interestValuesOf{\playerAlpha}(\actionProfile, \dprb) \defeq \setWithArg{\portVal{\interestPortsOf{\playerAlpha}}}{\portVals \in \portValSetOf{\actionProfile, \dprb}} \subseteq \outcomeSpaceOf{\playerAlpha}.
\end{equation*}
For a set $\mathcal{S}$ of action profiles, an action profile $\actionProfile \in \mathcal{S}$ is \emph{optimal for $\playerAlpha$ among $\mathcal{S}$} when $\interestValuesOf{\playerAlpha}(\actionProfile, \dprb)$ holds a maximal element of $\bigcup_{\actionProfile' \in \mathcal{S}} \interestValuesOf{\playerAlpha}(\actionProfile', \dprb)$ in $\outcomeSpaceOf{\playerAlpha}$, and these action profiles form the set $\optDesignsOf{\dprb, \playerAlpha}(\mathcal{S})$.
An auxiliary strategy $\auxStrategy$ \emph{gives $\playerAlpha$ its greatest values} at an action profile $\actionProfile$ that satisfies $\dprb$ when $\auxStrategy(\actionProfile, \dprb)_{\interestPortsOf{\playerAlpha}}$ is the greatest element of $\interestValuesOf{\playerAlpha}(\actionProfile, \dprb)$.
In words, the auxiliary strategy then gives the player the best values at its ports of interest that the action profile and the requirement allow.
When $\playerAlpha$ is interested in exactly the exposed resource ports and minimizes each of them, its outcome \glsposet is $\resPosetR^\op$ and $\interestValuesOf{\playerAlpha}(\actionProfile, \dprb) = \setOfResources{\actionProfile, \dprb}$.
A maximal element of a subset of $\resPosetR^\op$ is a minimal element of the subset in $\resPosetR$, so an action profile $\actionProfile \in \mathcal{S}$ is then optimal for $\playerAlpha$ among $\mathcal{S}$ exactly when $\setOfResources{\actionProfile, \dprb}$ holds a minimal element of $\bigcup_{\actionProfile' \in \mathcal{S}} \setOfResources{\actionProfile', \dprb}$.
The next theorem is the first answer.

\begin{theorem}[Best responses from a query]
  \label{prop:best-response-query}
  \label{cor:best-response-interest-ports}
  Let $\dprb$ be an environment requirement of $\diagramD$, let $\playerAlpha$ be a player, let $\actionProfileOf{-\playerAlpha}$ be actions of the other players, and let $\auxStrategy$ be an auxiliary strategy.
  \begin{enumerate}
    \item Assume that $\auxStrategy$ gives $\playerAlpha$ its greatest values at every action profile of $\lineProfilesOf{\actionProfileOf{-\playerAlpha}}$ that satisfies $\dprb$.
    If no action profile of $\lineProfilesOf{\actionProfileOf{-\playerAlpha}}$ satisfies $\dprb$, every action of $\playerAlpha$ is a best response to $\actionProfileOf{-\playerAlpha}$ in $\designGameOf{\diagramD}{\dprb}{\auxStrategy}$.
    Otherwise, an action $\impOf{\playerAlpha}$ is a best response to $\actionProfileOf{-\playerAlpha}$ if and only if $\tup{\impOf{\playerAlpha}, \actionProfileOf{-\playerAlpha}} \in \optDesignsOf{\dprb, \playerAlpha}(\lineProfilesOf{\actionProfileOf{-\playerAlpha}})$.
    \item Let $\actionProfile$ satisfy $\dprb$.
    The auxiliary strategy $\auxStrategy$ gives $\playerAlpha$ its greatest values at $\actionProfile$ in each of the following two cases.
    \begin{enumerate}[label=(\alph*)]
      \item The player $\playerAlpha$ has an interest with the query at each of its ports of interest, and $\auxStrategy(\actionProfile, \dprb)$ gives each resource port among them the least value that a valuation of $\portValSetOf{\actionProfile, \dprb}$ gives it.
      The nodes of the functionality ports among them have one operating point per implementation, and $\auxStrategy$ takes the single operating point of the implementation at these nodes at $\tup{\actionProfile, \dprb}$.
      \item The player $\playerAlpha$ is interested in exactly the exposed resource ports and minimizes each of them, and $\auxStrategy$ takes the least system-level resource at $\tup{\actionProfile, \dprb}$, as defined before \cref{lem:least-resource-query}.
    \end{enumerate}
  \end{enumerate}
\end{theorem}

\seeproof{prop:best-response-query}
In words, when the auxiliary strategy gives a player its greatest values, the player answers the other players with the actions whose designs are Pareto-optimal for it among the feasible designs that it reaches, and with every action when the environment accepts none of these designs.
Part (ii) gives two cases in which an auxiliary strategy has this property.
Case (a) asks for one operating point at the nodes of the functionality ports of interest, because a valuation gives such a port at most the functionality that the implementation of its node provides, and the single operating point gives the port exactly this value.
Case (b) is case (a) for the exposed resource ports as the ports of interest, because the product order compares the system-level resources port by port.
In case (b), the best responses that part (i) gives are the actions at which the selected system-level resource is minimal among those of the action profiles that $\playerAlpha$ reaches and that satisfy $\dprb$.
For a requirement $\resPosetR \setproduct \upperOf{\poselxF}$, a player who wants the cheapest system thus finds its best responses over its own actions with the query of the second paragraph of \cref{rem:optimal-designs-query} below.
Under an auxiliary strategy that takes the least system-level resource, part (i) in case (b) extends part (ii) of \cref{prop:optimal-designs-equilibria}, in which $\playerAlpha$ is the only player with several actions, to a player among several.

A player without ports of interest has a one-point \glsposet $\outcomeSpaceOf{\playerAlpha}$, so its outcome is the same at every action profile that satisfies $\dprb$, and its best responses are the actions whose action profiles satisfy $\dprb$, when some action profile that it reaches does.
Part (i) also covers a player with an interest against the query, such as a supplier who maximizes its price, under an auxiliary strategy that gives this player its greatest values.
Part (ii) and the query below do not cover such a player.

The next remark writes as a co-design query the best designs of the resource criterion under an auxiliary strategy that takes the least system-level resource.
Its second paragraph gives the best responses of case (b) by the same query over the actions of one player.

\begin{remark}[Best designs of the resource criterion and the query]
  \label{rem:optimal-designs-query}
  For a functionality $\poselxF \in \funPosetF$, the requirement $\dprb = \resPosetR \setproduct \upperOf{\poselxF}$ of \cref{sec:environment-requirements} accepts every resource together with every functionality above $\poselxF$.
  Consider the \glsmdpi whose implementations are the action profiles and whose realization map sends $\actionProfile$ to the upper closure of the exposed values $\tup{\portVal{\PortsPOfFun}, \portVal{\PortsPOfRes}}$ of the valuations $\portVals \in \portValSetOf{\actionProfile}$.
  The query $\fixopt^{\PortsPOfFun, \PortsPOfRes}$ of \cref{mdpi-queries}, which fixes the exposed functionality ports and minimizes the exposed resource ports, for the set $\set{\poselxF}$ then returns the pairs $\tup{\poselxR, \actionProfile}$ of a resource and an action profile with $\poselxR \in \upperClosure{\setOfResources{\actionProfile, \dprb}}$, because a valuation $\portVals \in \portValSetOf{\actionProfile}$ meets $\dprb$ exactly when $\poselxF \posetleq \portVal{\PortsPOfFun}$.
  The minimal resources that the query returns are the minimal elements of $\setOfResources{\dprb}$, by the argument of the last paragraph of the proof on \proofpage{prop:best-response-query}, which holds for every set of resources.
  The implementations of the minimal resources that the query returns are then the action profiles $\actionProfile$ with $\setOfResources{\actionProfile, \dprb} \setIntersection \Min \setOfResources{\dprb} \neq \emptySet$, and by part (ii) of \cref{lem:least-resource-query} they are the best designs of the resource criterion under every auxiliary strategy that takes the least system-level resource for $\dprb$.
  A general requirement in $\dpOf{\resPosetR}{\funPosetF}$ extends the query to sets of accepted pairs of functionality and resource, such as a requirement with several tiers.

  The same query over the actions of one player gives the best responses of a player who wants the cheapest system, the player of case (b) of \cref{prop:best-response-query}.
  Let $\dprb = \resPosetR \setproduct \upperOf{\poselxF}$ as above, let $\playerAlpha$ be a player who is interested in exactly the exposed resource ports and minimizes each of them, let $\actionProfileOf{-\playerAlpha}$ be actions of the other players, and let $\auxStrategy$ be an auxiliary strategy that takes the least system-level resource, as defined before \cref{lem:least-resource-query}, at every action profile of $\lineProfilesOf{\actionProfileOf{-\playerAlpha}}$ that satisfies $\dprb$.
  Consider the \glsmdpi $\tup{\impSetOf{\playerAlpha}, \realize_{\actionProfileOf{-\playerAlpha}}}$ whose realization map sends each action $\impOf{\playerAlpha}$ to the upper closure
  \begin{equation*}
    \realize_{\actionProfileOf{-\playerAlpha}}(\impOf{\playerAlpha}) \defeq \upperClosure{\setWithArg{\tup{\portVal{\PortsPOfFun}, \portVal{\PortsPOfRes}}}{\portVals \in \portValSetOf{\tup{\impOf{\playerAlpha}, \actionProfileOf{-\playerAlpha}}}}}
  \end{equation*}
  in $\funPosetF^\op \posetproduct \resPosetR$.
  If some action profile of $\lineProfilesOf{\actionProfileOf{-\playerAlpha}}$ satisfies $\dprb$, the best responses of $\playerAlpha$ to $\actionProfileOf{-\playerAlpha}$ in $\designGameOf{\diagramD}{\dprb}{\auxStrategy}$ are the actions $\impOf{\playerAlpha}$ such that the query $\fixopt^{\PortsPOfFun, \PortsPOfRes}_{\tup{\impSetOf{\playerAlpha}, \realize_{\actionProfileOf{-\playerAlpha}}}}(\set{\poselxF})$ of \cref{mdpi-queries}, which fixes the functionality ports and optimizes the resource ports, returns $\tup{\poselxR, \impOf{\playerAlpha}}$ for a resource $\poselxR$ that is minimal among the resources that it returns.
  The last paragraph of the proof on \proofpage{prop:best-response-query} proves this paragraph.
\end{remark}

In words, the implementations of the optima of the query that fixes the functionality and minimizes the exposed resources are the best designs of the resource criterion under every auxiliary strategy that takes the least system-level resource for the requirement.
Over the actions of one player, the implementations of these optima are the best responses of a player who wants the cheapest system.

For a functionality $\poselxF \in \funPosetF$ and a lower set $\subsetBresR$ of $\resPosetR$, the requirement $\subsetBresR \setproduct \upperOf{\poselxF}$ of \cref{sec:environment-requirements} adds the budget $\subsetBresR$ to the query for $\set{\poselxF}$ of \cref{rem:optimal-designs-query}.
Draw this requirement as a node of $\diagramD$, as in \cref{def:requirement-node}, with the exposed resource ports of $\diagramD$ still exposed and its exposed functionality ports no longer exposed.
By \cref{lem:requirement-node}, the minimal resources of the query on the new diagram, for the one element of its functionality \glsposet, are the minimal resources of the query for $\set{\poselxF}$ that lie in $\subsetBresR$.

For a player $\playerAlpha$ with an interest with the query at each of its ports of interest, the best responses of part (i) are the answer of a query on the diagram with the requirement as a node, when some action profile that $\playerAlpha$ reaches satisfies $\dprb$.
Let $\diagramWithRequirementOf{\dprb}$ expose the functionality ports and the resource ports among the ports of interest of $\playerAlpha$, with the system-level \glsplposet $\funPosetF'$ and $\resPosetR'$.
The outcome \glsposet $\outcomeSpaceOf{\playerAlpha}$ is then $\funPosetF' \posetproduct \resPosetR'^\op$, up to the order of the ports.
By part (ii) of \cref{lem:requirement-node} with $J = \interestPortsOf{\playerAlpha}$, the elements of the set $\interestValuesOf{\playerAlpha}(\actionProfile, \dprb)$ are exactly the exposed values of the valuations that $\actionProfile$ admits in $\diagramWithRequirementOf{\dprb}$.
An action profile is therefore optimal for $\playerAlpha$ among $\lineProfilesOf{\actionProfileOf{-\playerAlpha}}$ exactly when one of its valuations in $\diagramWithRequirementOf{\dprb}$ has a system-level functionality and resource that are together minimal, in $\funPosetF'^\op \posetproduct \resPosetR'$, among those of the valuations that the action profiles of $\lineProfilesOf{\actionProfileOf{-\playerAlpha}}$ admit in $\diagramWithRequirementOf{\dprb}$.
At these action profiles, the nodes of the other players keep the implementations that $\actionProfileOf{-\playerAlpha}$ chooses.
Finding these action profiles is the multi-objective query of $\diagramWithRequirementOf{\dprb}$ over the actions of $\playerAlpha$, which maximizes the exposed functionalities and minimizes the exposed resources, the query of \cref{mdpi-queries} that fixes no port.
The diagram $\diagramWithRequirementOf{\dprb}$ serves this query and is not played as a game of its own, as \cref{sec:computation-strategies} in the appendix explains.

Whether the parties would agree on an auxiliary strategy that gives a player its greatest values depends on the interests of the other parties.
For a diagram whose only exposed resource is an emission that every party minimizes, the parties agree on an auxiliary strategy that takes the least emission, by the argument before \cref{ex:drone-emission}, and this auxiliary strategy has the property of case (b).
For the price of the \glsuav, an auxiliary strategy that takes the least total cost pays each supplier the least price that the action profile allows, and a supplier who maximizes its price would not agree on it.
In the game of stage~5 in which every party has the mission motivation, payment at cost gives every party its greatest values at every action profile that the customer accepts, by case (a), so the parties would agree on it.

A player who is interested in more than the total cost can have best responses that a query on the total cost alone misses.
In stage~5 of the \glsuav, let the integrator have the mission motivation, which asks for a larger payload and a larger envelope at a smaller total cost.
Let the three other players keep the choices of the cheapest \glsuav, and let the auxiliary player pay at cost.
The integrator then has two best responses, the small and the large airframe without a margin, because a margin adds cost alone and the large airframe carries more and costs more.
The query that minimizes the total cost returns the small airframe alone, while the query on the diagram with the requirement of the customer as a node also maximizes the payload and the envelope and returns both.

\begin{example}[UAV, stage 5: best responses at the payload, the envelope and the total cost]
  \label{ex:drone-best-response-ports}
  In a game of \cref{ex:drone-motivations} in which the integrator has the mission motivation, let the battery supplier, the sensor maker and the software firm take the standard cells, the camera and the lite algorithm of the cheapest \glsuav.
  Under payment at cost, the auxiliary player takes the least total cost and takes the single operating point of the implementation at the airframe and at the perception node, which provide the payload and the envelope and have one operating point per implementation.
  By case (a) of part (ii) of \cref{prop:best-response-query}, payment at cost therefore gives the integrator its greatest values at every action profile that the customer accepts, and part (i) applies.
  The customer accepts the \glspluav of $\designOption{small}/0$, $\designOption{small}/1$, $\designOption{small}/2$ and $\designOption{large}/0$, which give the integrator the values $\tup{1, \designOption{day}, 4}$, $\tup{1, \designOption{day}, 5}$, $\tup{1, \designOption{day}, 6}$ and $\tup{2, \designOption{day}, 6}$ of $p$, $w$ and $c$, and the \glspluav of $\designOption{large}/1$ and $\designOption{large}/2$ are infeasible.
  The maximal values are $\tup{1, \designOption{day}, 4}$ and $\tup{2, \designOption{day}, 6}$, which the integrator cannot rank, so its best responses are $\designOption{small}/0$ and $\designOption{large}/0$.
  Among the feasible action profiles that the integrator reaches, the \glsuav of $\designOption{small}/0$ alone has the least total cost.
  A query on the total cost thus misses the best response $\designOption{large}/0$, which carries \SI{1}{\kilogram} more at \SI{2}{\priceUnit} more.
\end{example}

Case (b) does not cover the integrator of the example, who is interested in the payload and the envelope as well.
Under payment at cost, an integrator who minimizes the total cost alone falls within case (b) and has the one best response $\designOption{small}/0$, the action of the integrator at the cheapest feasible \glsuav of the example.

The players can iterate best responses with the solver as an oracle, provided that the same auxiliary strategy serves every step.
Nothing in this subsection says that the iteration ends, and \cref{sec:potential} addresses whether it does.
{}

\subsection{One query for an equilibrium}
\label{sec:potential}

This subsection gives the second answer, one query over the actions of all the players that returns Nash equilibria.
In \cref{sec:equilibria-optimal-designs}, a design that such a query returns is an equilibrium under conditions that ask the players who can change their own action at that design and still meet the requirement to share the objective of the query.
This subsection lets the players have different interests.

In a potential game, every deviation that a player prefers increases one function that is common to all the players~\cite{monderer1996}.
The next definition takes the values of this function in a \glsposet, so that it can collect the outcomes of all the players.

\begin{definition}[Potential]
  \label{def:potential}
  A \emph{potential} of a game as in \cref{def:nash-equilibrium} is a map $\potentialPhi$ from the action profiles to a \glsposet $\posetQ$ such that, for every action profile $\actionProfile$, every player $\playerAlpha$ and every action $\impOf{\playerAlpha}' \in \actionSpaceAOf{\playerAlpha}$, the inequality
  \begin{equation*}
    \outcomeMapOf{\playerAlpha}(\actionProfile) \posetlt \outcomeMapOf{\playerAlpha}(\tup{\impOf{\playerAlpha}', \actionProfileOf{-\playerAlpha}})
  \end{equation*}
  implies $\potentialPhi(\actionProfile) \posetlt \potentialPhi(\tup{\impOf{\playerAlpha}', \actionProfileOf{-\playerAlpha}})$.
\end{definition}

In words, every deviation that a player strictly prefers strictly increases the potential.
When the outcomes and the potential take values in the real numbers, a potential is a generalized ordinal potential in the sense of Monderer and Shapley~\cite{monderer1996}.
A potential as in \cref{def:potential} gives a potential relation of Kukushkin~\cite{kukushkinPotentialGamesPurely1999}, an irreflexive and transitive relation on the action profiles that contains every deviation that a player strictly prefers.
Conversely, every such relation gives a potential into the partial order that it forms with the equality of action profiles.

No player gains from a deviation at an action profile where a potential is maximal, so such an action profile is a Nash equilibrium.
In a game with a potential and finite action sets, every sequence of deviations that the deviating players strictly prefer is finite, and a sequence that no such deviation extends ends at a Nash equilibrium, as \cref{prop:potential-equilibria} in the appendix states.

The first candidate for a potential is the map $\potentialPhiOf{\dprb}$ that sends each action profile $\actionProfile$ that satisfies $\dprb$ to the outcomes $\tupWithIndex{\outcomeMapOf{\playerAlpha, \dprb, \auxStrategy}(\actionProfile)}{\playerAlpha \in \PlayersN}$ of all the players and every other action profile to $\inffeas$, in the \glsposet $\left(\posetproductIndex{\playerAlpha \in \PlayersN} \outcomeSpaceOf{\playerAlpha}\right) \setsum \set{\inffeas}$ in which $\inffeas$ lies below every element of the product.
The map fails to be a potential when a deviation that one player prefers leaves another player worse off or with an incomparable outcome, as \cref{prop:outcome-potential} in the appendix states.
A potential still exists when each port of interest has one player whose action alone fixes its value.
\begin{definition}[Owned ports]
  \label{def:owned-ports}
  A player $\playerBeta$ \emph{owns} a port $\portp$ under $\dprb$ and $\auxStrategy$ when every two action profiles $\actionProfile$ and $\actionProfile'$ that satisfy $\dprb$ and in which $\playerBeta$ takes the same action give the port the same value, $\auxStrategy(\actionProfile, \dprb)_{\portp} = \auxStrategy(\actionProfile', \dprb)_{\portp}$.
  The \emph{owned ports of interest} of a player $\playerAlpha$ are the ports $\ownedPortsOf{\playerAlpha} \defeq \setWithArg{\portp \in \interestPortsOf{\playerAlpha}}{\playerAlpha \text{ owns } \portp}$.
\end{definition}

In words, a player owns a port when, among the action profiles that the environment accepts, the action of the player alone fixes the value of the port.
A port whose value is the same at every action profile that satisfies $\dprb$ is owned by every player.
Ownership is read under the given auxiliary strategy, because the auxiliary strategy fixes the values that the actions of the players leave open.
Under the full budget of \cref{ex:drone-bid-spectrum}, for instance, the battery supplier receives \SI{3}{\priceUnit} for the pack of $\tup{\designOption{small}, \allowbreak \designOption{standard}, \allowbreak \designOption{camera}, \allowbreak \designOption{lite}}$ and \SI{1}{\priceUnit} for the same pack at $\tup{\designOption{small}, \allowbreak \designOption{standard}, \allowbreak \designOption{lidar}, \allowbreak \designOption{lite}}$, because the more expensive LiDAR of the sensor maker leaves no surplus.
The battery supplier therefore does not own the port of its payment under the full budget.

Let $\potentialPsiOf{\dprb}$ send each action profile $\actionProfile$ that satisfies $\dprb$ to the tuple $\tupWithIndex{\auxStrategy(\actionProfile, \dprb)_{\ownedPortsOf{\playerBeta}}}{\playerBeta \in \PlayersN}$ of the values of each player at its owned ports of interest, and every other action profile to $\inffeas$.
Its values lie in the \glsposet $\left(\posetproductIndex{\playerBeta \in \PlayersN} \posetproductIndex{\portp \in \ownedPortsOf{\playerBeta}} \portPosetOf{\playerBeta, \portp}\right) \setsum \set{\inffeas}$, in which $\inffeas$ lies below every element of the product.

When every port of interest has an owner, as in \cref{thm:owned-ports-potential}, the map $\potentialPsiOf{\dprb}$ of the owned ports turns the search for an equilibrium into a co-design query over the actions of all the players.
For a requirement $\dprb$ and an auxiliary strategy $\auxStrategy$, let $\ownedFunPoset$ be the product of the \glsplposet of the ports $\portp \in \ownedPortsOf{\playerBeta}$ with $\interestFunc(\playerBeta)(\portp) = \max$, over all the players $\playerBeta$, and let $\ownedResPoset$ be the product of the \glsplposet of the ports $\portp \in \ownedPortsOf{\playerBeta}$ with $\interestFunc(\playerBeta)(\portp) = \min$.
A port that two players own and are interested in enters once for each of them.
The \emph{\glsdpi of the owned ports} has the action profiles that satisfy $\dprb$ as its implementations, and its maps $\ownedProv$ and $\ownedReq$ send such an action profile $\actionProfile$ to the tuples of the values of $\auxStrategy(\actionProfile, \dprb)$ at these ports.
The operating point of $\actionProfile$ is $\tup{\ownedProv(\actionProfile), \ownedReq(\actionProfile)}$, as in \cref{def:implementation-prov-req}.
An action profile $\actionProfile$ that satisfies $\dprb$ is \emph{optimal for the owned ports} when no action profile that satisfies $\dprb$ has an operating point strictly below the one of $\actionProfile$ in $\ownedFunPoset^\op \posetproduct \ownedResPoset$.
In words, no feasible design gives every player at least as good a value at each of its owned ports of interest and some player a better one.
The next theorem is the second answer and the main result of the section.

\begin{theorem}[A potential and a query from the owned ports]
  \label{thm:owned-ports-potential}
  \label{thm:owned-ports-query}
  Let $\dprb$ be an environment requirement of $\diagramD$ and $\auxStrategy$ an auxiliary strategy, and assume that every port in which some player is interested is owned by some player under $\dprb$ and $\auxStrategy$.
  \begin{enumerate}
    \item The map $\potentialPsiOf{\dprb}$ is a potential of $\designGameOf{\diagramD}{\dprb}{\auxStrategy}$.
    \item Assume that every set $\impSetOf{\nodev, \playerAlpha}$ is finite and that some action profile satisfies $\dprb$.
    The action profiles that are optimal for the owned ports are exactly the action profiles at which $\potentialPsiOf{\dprb}$ is maximal.
    At least one such action profile exists, and each of them is a Nash equilibrium of $\designGameOf{\diagramD}{\dprb}{\auxStrategy}$ that satisfies $\dprb$.
    \item Under the assumptions of part (ii), let $\actionProfile$ be optimal for the owned ports, and let $\actionProfile^\star$ be an action profile with the operating point of $\actionProfile$ at which $\potentialPhiOf{\dprb}$ is maximal among the action profiles with that operating point.
    Then $\actionProfile^\star$ is a Nash equilibrium of $\designGameOf{\diagramD}{\dprb}{\auxStrategy}$ that satisfies $\dprb$, and $\potentialPhiOf{\dprb}$ is maximal at $\actionProfile^\star$ among all the action profiles, so the outcomes of all the players at $\actionProfile^\star$ are Pareto-optimal among the action profiles that satisfy $\dprb$.
    Moreover, for every maximal value $w$ of $\potentialPsiOf{\dprb}$, some Nash equilibrium $\actionProfile$ with $\potentialPsiOf{\dprb}(\actionProfile) = w$ is an action profile at which $\potentialPhiOf{\dprb}$ is maximal, so that $\actionProfile$ satisfies $\dprb$ and the outcomes of all the players at $\actionProfile$ are Pareto-optimal among the action profiles that satisfy $\dprb$.
  \end{enumerate}
\end{theorem}

\seeproof{thm:owned-ports-potential}
In words, the values that the players set at their owned ports of interest form a potential.
One multi-objective query over the actions of all the players, whose objectives are the owned ports of interest, returns Nash equilibria, and no deviation is checked.
The query asks a single designer to choose every action, to maximize each owned port that its owner maximizes and to minimize each owned port that its owner minimizes, among the feasible designs.
The theorem lets a player be interested in ports that other players own, and part (iii) adds that one of the equilibria is Pareto-optimal for all the players together.

Part (i) holds because a deviation that a player strictly prefers either makes the action profile satisfy $\dprb$, which raises $\potentialPsiOf{\dprb}$ above $\inffeas$, or leads from an action profile that satisfies $\dprb$ to another one.
In the second case, among the ports of interest, the deviation changes only the values of the ports that the player owns.
The deviation therefore raises the entry of that player in $\potentialPsiOf{\dprb}$ and leaves the entries of the other players as they are.
With finite action sets, by part (i) and \cref{prop:potential-equilibria} in the appendix, an iteration of best responses under the same auxiliary strategy, in which each step strictly improves the deviating player, ends at a Nash equilibrium after finitely many steps.

The computation has two steps.
\begin{enumerate}
  \item Solve the query on the owned ports.
  Each design that it returns is a feasible Nash equilibrium, by part (ii).
  \item For a returned design, solve a second query over the designs with the same operating point, whose objectives are the outcomes of all the players.
  Each design that it returns is a Nash equilibrium that is Pareto-optimal for all the players together, by part (iii).
\end{enumerate}
The query of parts (ii) and (iii) optimizes the values that the auxiliary strategy selects, which can differ from the values that the action profiles attain.
The next remark, which serves the second answer, says when this query agrees with a query of the diagram with the requirement as a node.

\begin{remark}[The query on the owned ports as a query of the diagram]
  \label{rem:owned-ports-diagram-query}
  Let $\dprb$, $\auxStrategy$ and the action sets satisfy the assumptions of \cref{thm:owned-ports-potential} and of its part (ii).
  Assume in addition that every port of $J \defeq \bigcup_{\playerBeta \in \PlayersN} \ownedPortsOf{\playerBeta}$ lies at a node whose implementations have one operating point each, that $\auxStrategy$ takes the single operating point of the implementation at the nodes of these ports, and that every player $\playerBeta$ has an interest with the query at each port of $\ownedPortsOf{\playerBeta}$.
  Let $\diagramWithRequirementOf{\dprb}$ expose the ports of $J$ and no other port, with the system-level \glsplposet $\funPosetF'$ and $\resPosetR'$.
  Then, at every action profile $\actionProfile$ that satisfies $\dprb$, the values of $\auxStrategy(\actionProfile, \dprb)$ at the exposed ports form the system-level functionality and resource that are least, in $\funPosetF'^\op \posetproduct \resPosetR'$, among those of the valuations that $\actionProfile$ admits in $\diagramWithRequirementOf{\dprb}$.
  An action profile is optimal for the owned ports if and only if one of the valuations that it admits in $\diagramWithRequirementOf{\dprb}$ has a system-level functionality and resource that are together minimal, in $\funPosetF'^\op \posetproduct \resPosetR'$, among those of the valuations that the action profiles admit in $\diagramWithRequirementOf{\dprb}$.
  The last two paragraphs of the proof on \proofpage{thm:owned-ports-potential} prove this.
\end{remark}

In words, under these assumptions the query on the owned ports is the multi-objective query of the diagram with the requirement as a node.
Under the assumptions of the remark, the auxiliary strategy takes the single operating point of the implementation at the nodes of the owned ports, so it selects there the best values that each action profile attains.
The query of $\diagramWithRequirementOf{\dprb}$ maximizes the exposed functionalities and minimizes the exposed resources over the actions of all the players, as the query for the best responses after \cref{prop:best-response-query} does over the actions of one player.
A solver of co-design problems answers this query on the diagram, and it uses the structure of the diagram as it does for a single designer.
As for the best responses, the diagram $\diagramWithRequirementOf{\dprb}$ serves the query and is not played as a game of its own.

A few comments on \cref{thm:owned-ports-potential} are in order.
First, the choice of the objectives matters.
A query whose objectives are the outcomes of all the players returns the action profiles at which $\potentialPhiOf{\dprb}$ is maximal, the designs that are Pareto-optimal for the players, and such a design need not be an equilibrium, as \cref{ex:drone-owned-ports} shows.
The owned ports keep, for each player, the values that the player sets itself, and every design that is optimal for them is a Nash equilibrium.
Second, an owner with an interest against the query, such as a supplier who maximizes its price, stays within parts (ii) and (iii), because the \glsdpi of the owned ports reads each port in the direction of its owner.
A resource that its owner maximizes is thus a functionality of this \glsdpi with the \glsposet of the port.
Such an owner lies outside \cref{rem:owned-ports-diagram-query}, because the query of $\diagramWithRequirementOf{\dprb}$ maximizes every exposed functionality and minimizes every exposed resource, against the interest of this owner.
Third, the query returns some of the equilibria, and in general not all of them.
An equilibrium at which the requirement or an edge blocks every deviation that a player prefers can have values at the owned ports that another feasible design improves, and the query does not return it.
The infeasible equilibria are not returned either.
The enumeration of \cref{prop:enumeration} in the appendix finds every equilibrium, and \cref{sec:case-study-owned-ports} gives a game of stage~5, outside the $81$ games, in which every value of interest has an owner and, under payment at cost, the query returns four of the five feasible equilibria.

The next result reads the assumption of the second answer from the diagram.

\begin{corollary}[Owned ports in a diagram]
  \label{cor:owned-ports-diagram}
  Assume that every port in which some player is interested lies at a node whose implementations have one operating point each and at which at most one player has several actions.
  Let $\auxStrategy$ be an auxiliary strategy that takes the single operating point of the implementation at the nodes of these ports.
  Then the player with several actions at the node of such a port owns the port under $\dprb$ and $\auxStrategy$, every player owns it if no player has several actions there, and \cref{thm:owned-ports-potential} applies.
\end{corollary}

\seeproof{cor:owned-ports-diagram}
In words, under an auxiliary strategy that takes the single operating point of the implementation, a port of a node whose implementations have one operating point each and that a single player designs is owned by that player, whoever else is interested in it.
When each player is interested only in ports that it owns, the potential $\potentialPsiOf{\dprb}$ of the owned ports is the tuple $\potentialPhiOf{\dprb}$ of the outcomes.

A game can have a potential although a deviation that one player prefers makes another player worse off.
In stage~1 of the \glsuav, let the battery supplier also offer a premium pack, which equals the large pack except for a higher price, let the requirement accept every design, and let the auxiliary player take the single operating point of each implementation.
With the large airframe, the battery supplier gains by the premium pack and the integrator loses, so the tuple of their outcomes is no potential.
The battery supplier alone sets the price of the pack, and the integrator alone sets the payload and the price of the airframe, so these owned values together still give a potential.
The query on the owned ports asks for a larger payload, a cheaper airframe and a more expensive pack, as the player who sets each value wants.
This query returns the two Nash equilibria, the small \glsuav and the large \glsuav with the premium pack.
A query on the outcomes of the two players also returns the large \glsuav with the large pack, because the integrator prefers the lower price of this pack.
This design is no equilibrium, since the battery supplier leaves it for the premium pack.

\begin{example}[UAV, stage~1 with a premium pack]
  \label{ex:drone-owned-ports}
  \label{ex:drone-owned-ports-query}
  Let the battery supplier of \cref{ex:drone-players} offer a third pack, a premium pack with the energy and the mass of the large pack at the price of \SI{3}{\priceUnit}, and let the requirement accept every design.
  The auxiliary player takes the single operating point of each implementation, so it pays each part the price that its catalog lists.
  The feasible action profiles are the small \glsuav $\tup{\designOption{small}, \designOption{small}}$, the large \glsuav $\tup{\designOption{large}, \designOption{large}}$ and $\tup{\designOption{large}, \designOption{premium}}$.
  The integrator receives the values $\tup{1, 2, 1}$, $\tup{2, 3, 2}$ and $\tup{2, 3, 3}$ of $p$, $c_1$ and $c_2$ at these action profiles, and the battery supplier the values $1$, $2$ and $3$ of $c_2$.
  From the large \glsuav, the battery supplier gains by the premium pack, and the integrator loses, because it minimizes $c_2$, so $\potentialPhiOf{\dprb}$ is no potential.
  Every node has one operating point per implementation and one designer, so by \cref{cor:owned-ports-diagram} the integrator owns $p$, which it maximizes, and $c_1$, which it minimizes, and the battery supplier owns $c_2$, which it maximizes.
  The \glsdpi of the owned ports has the three feasible action profiles as its implementations.
  The small \glsuav provides $\tup{p, c_2} = \tup{1, 1}$ and requires $c_1 = 2$, the large \glsuav with the large pack provides $\tup{2, 2}$ and requires $3$, and the large \glsuav with the premium pack provides $\tup{2, 3}$ and requires $3$.
  The large \glsuav with the large pack is not optimal for the owned ports, because the premium pack gives the same payload and the same price of the airframe at a higher price of the pack.
  The query returns the two other action profiles, which are Nash equilibria by part (ii) of \cref{thm:owned-ports-potential}, and the game has no other Nash equilibrium.
  Each of them is alone at its operating point, so the second query returns it as well, and both equilibria are Pareto-optimal for the two players together.
  A query whose objectives are the outcomes of the two players returns all three action profiles, because the integrator, who minimizes $c_2$, ranks the large pack above the premium pack.
\end{example}

The integrator pays the premium although it would prefer the large pack, because only the battery supplier can change $c_2$.
The battery supplier has an interest against the query at $c_2$, so the game of the example lies outside \cref{rem:owned-ports-diagram-query}, as the second comment above explains.
\Cref{sec:coalitions} returns to this game with deviations of several players together.

The next theorem serves the second answer under stronger assumptions on the diagram, under which the query splits into one query per player and the local queries together return every feasible equilibrium.
When every node of $\diagramD$ has one operating point per implementation, let $\catalogValsOf{\actionProfile}$ be the valuation that gives the ports of each node the single operating point of its implementation under $\actionProfile$.
For the next theorem, assume that every node of $\diagramD$ has one operating point per implementation and at most one designer.
We pick the auxiliary strategy $\auxStrategy$ that takes the single operating point of the implementation at every node, so that $\auxStrategy(\actionProfile, \dprb) = \catalogValsOf{\actionProfile}$ at every action profile $\actionProfile$ that satisfies $\dprb$.
For a player $\playerAlpha$, let $\NodesVOf{\playerAlpha} \subseteq \NodesV$ be the set of the nodes that $\playerAlpha$ designs.
The \emph{boundary} $\boundaryPortsOf{\NodesVOf{\playerAlpha}}$ is the set of the ports of the nodes of $\NodesVOf{\playerAlpha}$ that are exposed or lie on an edge whose other end is a port of a node outside $\NodesVOf{\playerAlpha}$.
The value $\catalogValsOf{\actionProfile}_{\portp}$ at a port $\portp$ of a node $\nodev \in \NodesVOf{\playerAlpha}$ depends on $\actionProfile$ only through $\impOf{\playerAlpha}$, because the implementation of $\nodev$ is $\tupWithIndex{\projOf{\nodev}(\impOf{\playerBeta})}{\playerBeta \in \PlayersN}$ and every other player has a single action at $\nodev$.
Assume as well that every port in which a player $\playerAlpha$ is interested is a port of a node of $\NodesVOf{\playerAlpha}$, so that the values $\catalogValsOf{\actionProfile}_{\interestPortsOf{\playerAlpha}}$ depend on $\actionProfile$ through $\impOf{\playerAlpha}$ alone as well.
The \emph{local optima} of $\playerAlpha$ are then the actions $\impOf{\playerAlpha} \in \impSetOf{\playerAlpha}$ with the following two properties, for an action profile $\actionProfile$ in which $\playerAlpha$ takes the action $\impOf{\playerAlpha}$:
\begin{itemize}
  \item the valuation $\catalogValsOf{\actionProfile}$ respects every edge that connects two ports of nodes of $\NodesVOf{\playerAlpha}$;
  \item no action $\impOf{\playerAlpha}'$ with $\actionProfile' \defeq \tup{\impOf{\playerAlpha}', \actionProfileOf{-\playerAlpha}}$ such that $\catalogValsOf{\actionProfile'}$ respects every edge that connects two ports of nodes of $\NodesVOf{\playerAlpha}$ satisfies $\catalogValsOf{\actionProfile}_{\interestPortsOf{\playerAlpha}} \posetlt \catalogValsOf{\actionProfile'}_{\interestPortsOf{\playerAlpha}}$ in $\outcomeSpaceOf{\playerAlpha}$.
\end{itemize}
The local optima of $\playerAlpha$ form the set $\localOptimaOf{\playerAlpha}$, which does not depend on the choice of $\actionProfileOf{-\playerAlpha}$.
\begin{theorem}[Local queries]
  \label{prop:local-queries}
  Assume that every node of $\diagramD$ has one operating point per implementation and at most one designer.
  Assume that every port in which a player $\playerAlpha$ is interested is a port of a node of $\NodesVOf{\playerAlpha}$, and that $\playerAlpha$ has an interest with the query at every port of $\boundaryPortsOf{\NodesVOf{\playerAlpha}}$.
  Let $\auxStrategy$ be the auxiliary strategy that takes the single operating point of the implementation at every node.
  Then an action profile $\actionProfile = \tupWithIndex{\impOf{\playerAlpha}}{\playerAlpha \in \PlayersN}$ that satisfies $\dprb$ is a Nash equilibrium of $\designGameOf{\diagramD}{\dprb}{\auxStrategy}$ if and only if $\impOf{\playerAlpha} \in \localOptimaOf{\playerAlpha}$ for every player $\playerAlpha$.
\end{theorem}

\seeproof{prop:local-queries}
In words, each player computes once the designs of its own nodes that respect the edges among them and that are Pareto-optimal for it, without knowing the actions of the other players.
The equilibria that satisfy $\dprb$ are the combinations of these designs whose valuation $\catalogValsOf{\actionProfile}$ respects every edge, including those incident to nodes without a designer, and meets $\dprb$.
By \cref{rem:feasible-and-infeasible-equilibria}, an infeasible action profile is an equilibrium exactly when every deviation of a single player leads to an infeasible action profile.

When $\playerAlpha$ is interested in exactly the ports of $\boundaryPortsOf{\NodesVOf{\playerAlpha}}$, its local optima are the designs of its nodes whose values at the boundary form a minimal point of the \glsdp of these nodes.
A co-design query on the nodes of $\playerAlpha$ returns these minimal points together with the designs that achieve them.
Computing the local optima takes at most $\sum_{\playerAlpha \in \PlayersN} \cardOf{\impSetOf{\playerAlpha}} (\cardOf{\impSetOf{\playerAlpha}} - 1)$ comparisons of outcomes, and combining them tests $\prod_{\playerAlpha \in \PlayersN} \cardOf{\localOptimaOf{\playerAlpha}}$ action profiles, which can be far fewer than the action profiles of \cref{prop:enumeration} in the appendix.

Two comments on the assumptions are in order.
First, because each player has an interest with the query at every port of its boundary, a design of its nodes that respects the edges among them and that the player prefers to its design at an action profile that satisfies $\dprb$ still respects the edges to the other nodes and meets the requirement.
A supplier who maximizes the price of its part against the query breaks this assumption, because a higher price may exceed the budget of the system.
Second, the auxiliary strategy that takes the single operating point of the implementation pays each part the price that its catalog lists.
The parties agree on it when each listed value is the value of the deal, such as a price that its supplier raises only by offering another implementation.

The game of stage~4 and the $81$ games of stage~5 lie outside \cref{thm:owned-ports-potential}.
The total cost of a bid, which adds the prices of several players, has no owner, and neither has the price of a pack that the auxiliary player sizes to the airframe.
A weaker condition, that each player order its own actions in the same way whatever the other players choose, covers the game of stage~4 and, under payment at cost, the $81$ games of stage~5.
This condition is read from the game and not from the diagram, because the order of the actions of a player depends on its outcomes at the feasible designs.
\Cref{sec:computation-rankings} in the appendix states it, with the potential that it gives and the bound that it puts on the improving deviations.
{}

\subsection{Limits of the two answers}
\label{sec:computation-limits}

The first answer computes best responses and leaves open whether an equilibrium exists.
The second answer asks that a single player set each value of interest.
When some value of interest has no owner, the game may lack a Nash equilibrium, also when every player has an interest with the query.
Deciding whether a game of this kind has a Nash equilibrium is NP-hard in general, by \cref{lem:hardness} in the appendix.
A node that two players design can leave the game without an equilibrium, already under the auxiliary strategy that takes the single operating point of the implementation.
When the two players play matching pennies at the node, each action profile gives one of them a deviation that it strictly prefers, so no action profile is an equilibrium.
A query on the outcomes of the two players still returns every action profile, because the tuple of their outcomes is maximal at every action profile.

\begin{example}[Two designers at one node]
  \label{prop:co-designed-node}
  Let a sensor maker $\playerAlpha$ and a software firm $\playerBeta$ design one perception node $\nodev$, with no edge and no exposed port, so that $\funPosetF$ and $\resPosetR$ have one element each.
  The requirement $\dprb \defeq \resPosetR \setproduct \funPosetF$ accepts every functionality and resource.
  The node has the functionality port $e$, its operating envelope, and the resource port $c$, the computation that it requires, both with the \glsposet $\RealsNonNeg$.
  The sensor maker chooses a sensor $\designOption{s}_1$ or $\designOption{s}_2$, and the software firm chooses an algorithm $\designOption{g}_1$ or $\designOption{g}_2$.
  The implementation $\tup{\designOption{s}_j, \designOption{g}_k}$ has the one operating point $\tup{1, 1}$ of $e$ and $c$ when $j = k$, and $\tup{0, 0}$ when $j \neq k$.
  The sensor maker maximizes $e$, and the software firm minimizes $c$, so each player has an interest with the query at one port.
  Let $\auxStrategy$ take the single operating point of the implementation.
  Every action profile satisfies $\dprb$, because the node has no edge and $\dprb$ accepts every functionality and resource.
  At an action profile with $j = k$, the software firm lowers $c$ from $1$ to $0$ with the other algorithm, and at an action profile with $j \neq k$, the sensor maker raises $e$ from $0$ to $1$ with the sensor $\designOption{s}_k$.
  Hence $\designGameOf{\diagramD}{\dprb}{\auxStrategy}$ has no Nash equilibrium.
  The map $\potentialPhiOf{\dprb}$ takes the values $\tup{1, 1}$ and $\tup{0, 0}$, which are incomparable in $\RealsNonNeg \posetproduct \RealsNonNeg^\op$, so it is maximal at every action profile.
  The check is on \proofpage{prop:co-designed-node}.
\end{example}
In \cref{prop:co-designed-node}, the values of the envelope $e$ and of the computation $c$ depend on the actions of both players, so no player owns them, and \cref{thm:owned-ports-potential} does not apply.
The conditions of \cref{sec:computation-outcome-potential,sec:computation-rankings} in the appendix do not cover the example either.
At a node whose implementation has several minimal points, such as an adder, the value of a port can also depend on the actions of several players, since an auxiliary strategy that takes the least total at an adder sets its total to the sum of the prices that several players choose.
Adders and nodes that several players design can thus carry ports of interest that no player owns.
A condition for the existence of an equilibrium when some player orders its own actions differently against different actions of the other players is open, as \cref{sec:discussion-computation} states.
{}

%% file: sections/co-design-games-composition.tex
\section{Co-design games and their composition}
\label{sec:co-design-games-composition}

In this section, we define co-design games, which keep the interface of a diagram with players and hide its internal ports.
We first define a co-design game, its auxiliary player and its design game under an environment requirement.
We then build the co-design game of a diagram, show that it keeps the game of every auxiliary strategy, and compose co-design games in series, in parallel, in feedback and along the edges of a diagram.
Finally, we relate the equilibria of a diagram to the equilibria of its parts.
Those results are for specific auxiliary strategies, while the players need not agree on the built auxiliary strategy.
In other words, although we state equilibria results, the corresponding auxiliary strategies need not be plausible in the sense of \cref{sec:auxiliary-player}.

\subsection{Co-design games}
\label{sec:co-design-games-definition}

A system designed by several players is usually a component of a larger system.
The larger system depends on the component only through its exposed ports and through what the component gives its players.
A co-design game keeps exactly this interface and hides the internal ports.
A co-design game is thus a module that a larger system uses through its exposed ports and the outcomes of its players alone.
The outcomes of the players are carried as functionalities of the \glsdp that an action profile realizes, so that the composition of co-design games composes the outcomes together with the \glspldp.

\begin{definition}[Co-design game]
  \label{def:co-design-game}
  A \emph{co-design game} with functionality $\funPosetF$, resource $\resPosetR$ and outcome \glsplposet $\tupWithIndex{\outcomeSpaceOf{\playerAlpha}}{\playerAlpha \in \PlayersN}$ is a tuple $\cdGame = \tup{\PlayersN, \tupWithIndex{\impSetOf{\playerAlpha}}{\playerAlpha \in \PlayersN}, \realize}$ with
  \begin{itemize}[nosep]
    \item a finite set $\PlayersN$ of players;
    \item a nonempty set $\impSetOf{\playerAlpha}$ of actions of each player $\playerAlpha \in \PlayersN$;
    \item a realization map $\realize \colon \setproductIndex{\playerAlpha \in \PlayersN} \impSetOf{\playerAlpha} \mapArr \dpOf{\funPosetF \posetproduct \posetproductIndex{\playerAlpha \in \PlayersN} \outcomeSpaceOf{\playerAlpha}}{\resPosetR}$.
  \end{itemize}
\end{definition}

For an action profile $\actionProfile$, an element $\tup{\tup{\poselxF, \outcomeProfile}, \poselxR}$ of $\realize(\actionProfile)$, with $\outcomeProfile = \tupWithIndex{\outcomeProfileOf{\playerAlpha}}{\playerAlpha \in \PlayersN}$, is a point at which the system provides the functionality $\poselxF$, requires the resource $\poselxR$, and gives each player $\playerAlpha$ the outcome $\outcomeProfileOf{\playerAlpha}$.
The outcomes enter as functionalities because a larger outcome is harder to give, as a larger functionality is harder to provide.
The upper set condition of $\realize(\actionProfile)$ then says that a point with a smaller functionality, smaller outcomes and a larger resource is also feasible.
A point of $\realize(\actionProfile)$ thus guarantees each player at least its outcome, and the auxiliary strategy below picks one point.

\begin{remark}[Other definitions of co-design games]
  \label{rem:co-design-game-alternatives}
  Two other definitions keep the outcomes outside the \glsdp.
  The first gives each player an outcome map $\outcomeMapOf{\playerAlpha} \colon \setproductIndex{\playerBeta \in \PlayersN} \impSetOf{\playerBeta} \mapArr \outcomeSpaceOf{\playerAlpha}$ beside a realization map $\realize_0$ into $\dpOf{\funPosetF}{\resPosetR}$.
  The outcome of a player is then fixed by the actions alone, as in a diagram whose ports of interest are all determined, which \cref{rem:determined-ports} discusses.
  The first alternative is the case of \cref{def:co-design-game} whose realization map sends $\actionProfile$ to the points $\tup{\tup{\poselxF, \outcomeProfile}, \poselxR}$ with $\tup{\poselxF, \poselxR} \in \realize_0(\actionProfile)$ and $\outcomeProfileOf{\playerAlpha} \posetleq \outcomeMapOf{\playerAlpha}(\actionProfile)$ for every player $\playerAlpha$, a set that is an upper set because $\realize_0(\actionProfile)$ is one.
  The second gives each player an outcome map $\outcomeMapOf{\playerAlpha} \colon \setproductIndex{\playerBeta \in \PlayersN} \impSetOf{\playerBeta} \setproduct \funPosetF \setproduct \resPosetR \mapArr \outcomeSpaceOf{\playerAlpha}$, so that the outcome depends on the system-level point.
  One system-level point of a diagram can be supported by valuations with different values at the ports of interest.
  The outcomes of a diagram therefore depend on more than its system-level point, and the second definition cannot express the co-design game of every diagram.
  \Cref{sec:discussion-computation} returns to the two alternatives.
\end{remark}

An environment requirement of a co-design game, as of a \glscdp in \cref{def:environment-requirement}, is a set of accepted pairs of system-level resource and functionality, and the auxiliary player picks a point that the environment accepts.

\begin{definition}[Auxiliary player of a co-design game]
  \label{def:co-design-game-aux-strategy}
  Let $\cdGame$ be a co-design game with functionality $\funPosetF$, resource $\resPosetR$ and outcome \glsplposet $\tupWithIndex{\outcomeSpaceOf{\playerAlpha}}{\playerAlpha \in \PlayersN}$.
  An \emph{environment requirement} of $\cdGame$ is a \glsdp $\dprb \in \dpOf{\resPosetR}{\funPosetF}$.
  An action profile $\actionProfile$ \emph{satisfies} $\dprb$ when $\tup{\tup{\poselxF, \outcomeProfile}, \poselxR} \in \realize(\actionProfile)$ and $\tup{\poselxR, \poselxF} \in \dprb$ for some $\poselxF \in \funPosetF$, $\outcomeProfile \in \posetproductIndex{\playerAlpha \in \PlayersN} \outcomeSpaceOf{\playerAlpha}$ and $\poselxR \in \resPosetR$.
  A \emph{strategy of the auxiliary player} $\playerAux$ of $\cdGame$ is a map $\auxStrategyGame$ that sends each action profile $\actionProfile$ and each environment requirement $\dprb$ such that $\actionProfile$ satisfies $\dprb$ to a point $\auxStrategyGame(\actionProfile, \dprb) = \tup{\tup{\poselxF, \outcomeProfile}, \poselxR} \in \realize(\actionProfile)$ with $\tup{\poselxR, \poselxF} \in \dprb$.
\end{definition}

The design game from a co-design game is then defined as the design game from a diagram is in \cref{def:game-from-diagram-and-environment-requirement}, with the outcomes read from the picked point.

\begin{definition}[Design game from a co-design game]
  \label{def:game-from-co-design-game-and-environment-requirement}
  Let $\cdGame$ be a co-design game, $\dprb$ an environment requirement of $\cdGame$, and $\auxStrategyGame$ a strategy of its auxiliary player.
  The \emph{design game from $\cdGame$} for $\dprb$ and $\auxStrategyGame$ is the game $\designGameOf{\cdGame}{\dprb}{\auxStrategyGame}$ with
  \begin{itemize}[nosep]
    \item the players $\PlayersN$;
    \item the action set $\impSetOf{\playerAlpha}$ of each player $\playerAlpha$;
    \item the outcome \glsposet $\outcomeSpaceOf{\playerAlpha} \setsum \set{\inffeas}$ of each player $\playerAlpha$, in which $\inffeas$ lies below every element of $\outcomeSpaceOf{\playerAlpha}$;
    \item the outcome map $\outcomeMapOf{\playerAlpha, \dprb, \auxStrategyGame}$ of each player $\playerAlpha$ defined below.
  \end{itemize}
  At an action profile $\actionProfile$ that satisfies $\dprb$, with $\auxStrategyGame(\actionProfile, \dprb) = \tup{\tup{\poselxF, \outcomeProfile}, \poselxR}$, the outcome of $\playerAlpha$ is $\outcomeMapOf{\playerAlpha, \dprb, \auxStrategyGame}(\actionProfile) \defeq \outcomeProfileOf{\playerAlpha}$.
  At every other action profile, the outcome of $\playerAlpha$ is $\outcomeMapOf{\playerAlpha, \dprb, \auxStrategyGame}(\actionProfile) \defeq \inffeas$.
\end{definition}

The Nash equilibria of $\designGameOf{\cdGame}{\dprb}{\auxStrategyGame}$ are those of \cref{def:nash-equilibrium}, and they include the infeasible equilibria, as in \cref{rem:feasible-and-infeasible-equilibria}.
The game $\designGameOf{\cdGame}{\dprb}{\auxStrategyGame}$ depends on the auxiliary strategy only through the points $\auxStrategyGame(\actionProfile, \dprb)$ for the requirement at hand.
A co-design game and a requirement thus give one game for each auxiliary strategy, as a diagram does in \cref{sec:game-of-diagram}.
An auxiliary strategy of a diagram can use the values at the internal ports, which a co-design game hides.

\subsection{The co-design game of a diagram}
\label{sec:co-design-game-of-diagram}

A diagram with players and interests defines a co-design game, whose realization map reads the valuations of the diagram at the exposed ports and at the ports of interest.
For a co-design diagram with players and interests $\diagramD$, the \emph{read map} sends each port valuation $\portVals$ of $\diagramD$ to the point
\begin{equation*}
  \readOf{\portVals} \defeq \tup{\tup{\portVal{\PortsPOfFun}, \tupWithIndex{\portVal{\interestPortsOf{\playerAlpha}}}{\playerAlpha \in \PlayersN}}, \portVal{\PortsPOfRes}} \in \left(\funPosetF \posetproduct \posetproductIndex{\playerAlpha \in \PlayersN} \outcomeSpaceOf{\playerAlpha}\right) \setproduct \resPosetR,
\end{equation*}
in which $\portVal{\interestPortsOf{\playerAlpha}}$ is read as an element of the outcome \glsposet $\outcomeSpaceOf{\playerAlpha}$ of \cref{sec:diagram-players}.

\begin{definition}[Co-design game of a diagram]
  \label{def:co-design-game-of-diagram}
  The \emph{co-design game} of a co-design diagram with players and interests $\diagramD$ is the co-design game $\cdGameOf{\diagramD} \defeq \tup{\PlayersN, \tupWithIndex{\impSetOf{\playerAlpha}}{\playerAlpha \in \PlayersN}, \realize}$ with functionality $\funPosetF$, resource $\resPosetR$ and outcome \glsplposet $\tupWithIndex{\outcomeSpaceOf{\playerAlpha}}{\playerAlpha \in \PlayersN}$, whose realization map sends each action profile $\actionProfile$ to the upper closure
  \begin{equation*}
    \realize(\actionProfile) \defeq \upperClosure{\setWithArg{\readOf{\portVals}}{\portVals \in \portValSetOf{\actionProfile}}}
  \end{equation*}
  in $\left(\funPosetF \posetproduct \posetproductIndex{\playerAlpha \in \PlayersN} \outcomeSpaceOf{\playerAlpha}\right)^\op \posetproduct \resPosetR$.
\end{definition}

In words, $\tup{\tup{\poselxF, \outcomeProfile}, \poselxR} \in \realize(\actionProfile)$ when some valuation $\portVals$ that $\actionProfile$ admits satisfies $\poselxF \posetleq \portVal{\PortsPOfFun}$, $\outcomeProfileOf{\playerAlpha} \posetleq \portVal{\interestPortsOf{\playerAlpha}}$ in $\outcomeSpaceOf{\playerAlpha}$ for every player $\playerAlpha$, and $\portVal{\PortsPOfRes} \posetleq \poselxR$.
The realization map keeps the exposed ports and the ports of interest of the diagram and hides every other port.

\begin{lemma}[The co-design game of a diagram]
  \label{lem:co-design-game-of-diagram}
  Let $\diagramD$ be a co-design diagram with players and interests.
  \begin{enumerate}
    \item For every action profile $\actionProfile$, the set $\realize(\actionProfile)$ of \cref{def:co-design-game-of-diagram} is a \glsdp in $\dpOf{\funPosetF \posetproduct \posetproductIndex{\playerAlpha \in \PlayersN} \outcomeSpaceOf{\playerAlpha}}{\resPosetR}$, so $\cdGameOf{\diagramD}$ is a co-design game.
    \item For every environment requirement $\dprb \in \dpOf{\resPosetR}{\funPosetF}$, an action profile $\actionProfile$ satisfies $\dprb$ in $\cdGameOf{\diagramD}$ if and only if $\portValSetOf{\actionProfile, \dprb} \neq \emptySet$.
  \end{enumerate}
\end{lemma}

\seeproof{lem:co-design-game-of-diagram}

The co-design game of the \glsuav keeps what the customer judges and what the parties want, and hides every other value, such as the energy of the pack and the power of the kit.
The customer judges the \glsuav by its payload, its envelope and its total cost.
The integrator wants a high margin, the battery supplier and the sensor maker want high prices for their parts, and the software firm, which is paid a royalty on the price of the \glsuav, wants a high total cost.
A point that the co-design game realizes therefore lists the payload and the envelope, the amount that each of the four parties wants to be large, and the total cost.
\Cref{ex:drone-co-design-game} lists the ports and gives the point of one equilibrium.

\begin{example}[UAV, stage 6: the co-design game of the UAV]
  \label{ex:drone-co-design-game}
  Stage 6 keeps the \glsuav of \cref{ex:drone-motivations} with one profile of motivations.
  The integrator, the battery supplier and the sensor maker have the private motivation.
  The software firm is paid a royalty on the price of the \glsuav, so it has the budget motivation and maximizes the total cost $c$.
  The co-design game $\cdGameOf{\diagramD}$ of the \glsuav keeps the exposed ports $p$, $w$ and $c$ and the ports of interest $\bar\mu$, $c_2$, $c_3$ and $c$.
  The co-design game hides the bay, the avionics power, the energy, the airframe price, the pack energy and mass, the kit power and the three amounts of the bid.
  The auxiliary player follows payment at cost $\auxStrategyShare{0}$ of \cref{ex:drone-least-pick}, with the margin of the integrator in the total cost.
  At the feasible equilibrium $\tup{\designOption{small}/0, \allowbreak \designOption{standard}, \allowbreak \designOption{lidar}, \allowbreak \designOption{lite}}$, the valuation of payment at cost reads as the point $\tup{\tup{\tup{1, \designOption{night}}, \tup{0, 1, 3, 6}}, 6}$.
  Its functionality is the payload and the envelope, its outcomes are those of the integrator, the battery supplier, the sensor maker and the software firm, and its resource is the total cost.
  The total cost enters the point twice, as the resource that the customer pays and as the outcome of the software firm, which is a functionality of $\cdGameOf{\diagramD}$.
\end{example}

\Cref{ex:drone-components} splits this co-design game into two components.
The software firm maximizes the total cost and would accept a larger one, so the parties would not agree on payment at cost, and the results of this section hold for it all the same.

\subsection{Auxiliary strategies and compositions on the interface}
\label{sec:aux-players-agree}
\label{sec:co-design-game-compositions}

The co-design game of a diagram keeps the exposed ports and the ports of interest of the diagram and hides every other port.
This subsection shows that the co-design game keeps the game of every auxiliary strategy, and then composes co-design games through their exposed ports alone.

The auxiliary player of a diagram picks a valuation, and the auxiliary player of a co-design game picks a point of the realized \glsdp.
The read map turns the first into the second.
The next result states what relates the two auxiliary players and their games.

\begin{theorem}[The two auxiliary players]
  \label{prop:aux-strategies-agree}
  Let $\diagramD$ be a co-design diagram with players and interests, and $\cdGameOf{\diagramD}$ its co-design game.
  \begin{enumerate}
    \item For every auxiliary strategy $\auxStrategy$ of $\diagramD$, the map $\readMap \mapFollowing \auxStrategy$ is an auxiliary strategy of $\cdGameOf{\diagramD}$.
    For every environment requirement $\dprb$, the games $\designGameOf{\diagramD}{\dprb}{\auxStrategy}$ and $\designGameOf{\cdGameOf{\diagramD}}{\dprb}{\readMap \mapFollowing \auxStrategy}$ are equal.
    In particular, the two games have the same Nash equilibria.
    \item An auxiliary strategy $\auxStrategyGame$ of $\cdGameOf{\diagramD}$ equals $\readMap \mapFollowing \auxStrategy$ for some auxiliary strategy $\auxStrategy$ of $\diagramD$ if and only if $\auxStrategyGame(\actionProfile, \dprb) \in \setWithArg{\readOf{\portVals}}{\portVals \in \portValSetOf{\actionProfile, \dprb}}$ at every action profile $\actionProfile$ and environment requirement $\dprb$ such that $\actionProfile$ satisfies $\dprb$.
    \item For every auxiliary strategy $\auxStrategyGame$ of $\cdGameOf{\diagramD}$, there exists an auxiliary strategy $\auxStrategy$ of $\diagramD$ such that, for every environment requirement $\dprb$, every player $\playerAlpha$ and every action profile $\actionProfile$,
    \begin{equation*}
      \outcomeMapOf{\playerAlpha, \dprb, \auxStrategyGame}(\actionProfile) \posetleq \outcomeMapOf{\playerAlpha, \dprb, \auxStrategy}(\actionProfile).
    \end{equation*}
  \end{enumerate}
\end{theorem}

\seeproof{prop:aux-strategies-agree}
Part (i) says that the game of a diagram is the game of its co-design game, so the equilibria of a diagram can be studied on its interface.
For instance, the auxiliary strategy $\readMap \mapFollowing \auxStrategyShare{0}$ of the co-design game of \cref{ex:drone-co-design-game} gives the game of the \glsuav for the customer under payment at cost, with $16$ equilibria, $5$ of them feasible.
Part (i) holds for every auxiliary strategy $\auxStrategy$ of the diagram, and the players agree on $\readMap \mapFollowing \auxStrategy$ exactly when they agree on $\auxStrategy$, because the two auxiliary strategies give the same game.
Two auxiliary strategies of $\diagramD$ give the same auxiliary strategy of $\cdGameOf{\diagramD}$ exactly when their valuations agree at the exposed ports and at the ports of interest for every action profile and environment requirement, because the read of a valuation consists of these values.
These auxiliary strategies give the same game by part (i), so the co-design game loses nothing by identifying them.
Parts (ii) and (iii) concern the converse.
They rest on one difference between the two auxiliary players.
The admitted valuations $\portValSetOf{\actionProfile, \dprb}$ is not an upper set in general, and an auxiliary strategy of the diagram picks one of them, so reads from those picks respect this non-upper-ness in general.
The realization map takes the upper closure of these reads, so an auxiliary strategy of the co-design game may also pick a point different than a direct read, with a smaller functionality, smaller outcomes or a larger resource than an admitted valuation gives.
Part (ii) says that the auxiliary strategies of the co-design game that come from the diagram are exactly those that never use this extra freedom.
Part (iii) says what the freedom can change.
A point larger than the read of an admitted valuation $\portVals$ meets $\dprb$ only if $\portVals$ meets $\dprb$, because $\dprb$ is an upper set, so the freedom changes no feasible action profile into an infeasible one, or back.
At a feasible action profile, the auxiliary strategy of the diagram that picks $\portVals$ gives each player at least the outcome of the point.
The freedom can therefore only lower the outcomes of the players, for instance by recording a lower price for a supplier than the price that the system pays, and that supplier would not agree on such an auxiliary strategy.
Lower outcomes can still change the best responses, so part (iii) bounds the outcomes and does not claim that the games are equal.
The auxiliary strategy $\auxStrategy$ of part (iii) is built from $\auxStrategyGame$, and the players need not agree on it.

The compositions below act on the interfaces alone, so a composition needs the co-design games of its components and no internal port, and its auxiliary player picks one point of the composition.
Co-design games compose as \glspldp do in \cref{def:dp-interconnections}.
The players of two composed co-design games are matched by name, so a player of both components acts in each of them and receives an outcome from each.

\begin{definition}[Compositions of co-design games]
  \label{def:co-design-game-interconnections}
  Let $\cdGameOf{1} = \tup{\PlayersN_1, \allowbreak \tupWithIndex{\impSetOf{1, \playerAlpha}}{\playerAlpha \in \PlayersN_1}, \allowbreak \realize_1}$ be a co-design game with functionality $\funPosetFof{1}$, resource $\resPosetRof{1}$ and outcome \glsplposet $\tupWithIndex{\outcomeSpaceOf{1, \playerAlpha}}{\playerAlpha \in \PlayersN_1}$.
  Let $\cdGameOf{2} = \tup{\PlayersN_2, \allowbreak \tupWithIndex{\impSetOf{2, \playerAlpha}}{\playerAlpha \in \PlayersN_2}, \allowbreak \realize_2}$ be one with functionality $\funPosetFof{2}$, resource $\resPosetRof{2}$ and outcome \glsplposet $\tupWithIndex{\outcomeSpaceOf{2, \playerAlpha}}{\playerAlpha \in \PlayersN_2}$.
  Their \emph{series} and \emph{parallel compositions} have
  \begin{itemize}[nosep]
    \item the players $\PlayersN \defeq \PlayersN_1 \setUnion \PlayersN_2$;
    \item the action set of each player $\playerAlpha \in \PlayersN$,
    \begin{equation*}
      \impSetOf{\playerAlpha} \defeq \begin{cases}
        \impSetOf{1, \playerAlpha} \setproduct \impSetOf{2, \playerAlpha} & \text{if } \playerAlpha \in \PlayersN_1 \setIntersection \PlayersN_2,\\
        \impSetOf{1, \playerAlpha} & \text{if } \playerAlpha \in \PlayersN_1 \setminus \PlayersN_2,\\
        \impSetOf{2, \playerAlpha} & \text{if } \playerAlpha \in \PlayersN_2 \setminus \PlayersN_1;
      \end{cases}
    \end{equation*}
    \item the outcome \glsposet of each player $\playerAlpha \in \PlayersN$,
    \begin{equation*}
      \outcomeSpaceOf{\playerAlpha} \defeq \begin{cases}
        \outcomeSpaceOf{1, \playerAlpha} \posetproduct \outcomeSpaceOf{2, \playerAlpha} & \text{if } \playerAlpha \in \PlayersN_1 \setIntersection \PlayersN_2,\\
        \outcomeSpaceOf{1, \playerAlpha} & \text{if } \playerAlpha \in \PlayersN_1 \setminus \PlayersN_2,\\
        \outcomeSpaceOf{2, \playerAlpha} & \text{if } \playerAlpha \in \PlayersN_2 \setminus \PlayersN_1.
      \end{cases}
    \end{equation*}
  \end{itemize}
  For $c \in \set{1, 2}$ and a player $\playerAlpha \in \PlayersN_c$, the map $\projOf{c}$ sends an element of $\impSetOf{\playerAlpha}$ or of $\outcomeSpaceOf{\playerAlpha}$ to its entry for $\cdGameOf{c}$ if $\playerAlpha \in \PlayersN_1 \setIntersection \PlayersN_2$, and to itself otherwise.
  An action profile $\actionProfile = \tupWithIndex{\impOf{\playerAlpha}}{\playerAlpha \in \PlayersN}$ and an outcome profile $\outcomeProfile = \tupWithIndex{\outcomeProfileOf{\playerAlpha}}{\playerAlpha \in \PlayersN} \in \posetproductIndex{\playerAlpha \in \PlayersN} \outcomeSpaceOf{\playerAlpha}$ \emph{restrict} to $\cdGameOf{c}$ as $\actionProfileOf{c} \defeq \tupWithIndex{\projOf{c}(\impOf{\playerAlpha})}{\playerAlpha \in \PlayersN_c}$ and $\outcomeProfileOf{c} \defeq \tupWithIndex{\projOf{c}(\outcomeProfileOf{\playerAlpha})}{\playerAlpha \in \PlayersN_c}$.
  \begin{itemize}[nosep]
    \item Series: when $\resPosetRof{1} = \funPosetFof{2}$, the \emph{series composition} $\cdGameOf{1} \mthen \cdGameOf{2}$ has functionality $\funPosetFof{1}$ and resource $\resPosetRof{2}$, and its realization map sends $\actionProfile$ to the set of the points $\tup{\tup{\poselxFof{1}, \outcomeProfile}, \poselxRof{2}}$ with
    \begin{equation*}
      \begin{aligned}
        & \tup{\tup{\poselxFof{1}, \outcomeProfileOf{1}}, \poselxRof{1}} \in \realize_1(\actionProfileOf{1}) \text{ and} \\
        & \tup{\tup{\poselxRof{1}, \outcomeProfileOf{2}}, \poselxRof{2}} \in \realize_2(\actionProfileOf{2})
      \end{aligned}
    \end{equation*}
    for some $\poselxRof{1} \in \resPosetRof{1}$.
    \item Parallel: the \emph{parallel composition} $\cdGameOf{1} \stack \cdGameOf{2}$ has functionality $\funPosetFof{1} \posetproduct \funPosetFof{2}$ and resource $\resPosetRof{1} \posetproduct \resPosetRof{2}$, and its realization map sends $\actionProfile$ to the set of the points $\tup{\tup{\tup{\poselxFof{1}, \poselxFof{2}}, \outcomeProfile}, \tup{\poselxRof{1}, \poselxRof{2}}}$ with $\tup{\tup{\poselxFof{c}, \outcomeProfileOf{c}}, \poselxRof{c}} \in \realize_c(\actionProfileOf{c})$ for $c \in \set{1, 2}$.
    \item Feedback: for a co-design game $\cdGame = \tup{\PlayersN, \tupWithIndex{\impSetOf{\playerAlpha}}{\playerAlpha \in \PlayersN}, \realize}$ with functionality $\funPosetF \posetproduct \posetQ$, resource $\resPosetR \posetproduct \posetQ$ and outcome \glsplposet $\tupWithIndex{\outcomeSpaceOf{\playerAlpha}}{\playerAlpha \in \PlayersN}$, the \emph{feedback composition} $\traceOf{\cdGame}$ has the players, the action sets and the outcome \glsplposet of $\cdGame$, functionality $\funPosetF$ and resource $\resPosetR$.
    Its realization map sends $\actionProfile$ to the set of the points $\tup{\tup{\poselxF, \outcomeProfile}, \poselxR}$ with $\tup{\tup{\tup{\poselxF, \poselxQ}, \outcomeProfile}, \tup{\poselxR, \poselxQ}} \in \realize(\actionProfile)$ for some $\poselxQ \in \posetQ$.
  \end{itemize}
\end{definition}

\begin{figure}[htb]
  \centering
  \begin{subfigure}{\linewidth}
    \centering
    \adjustbox{max width=\linewidth}{\input{figs/interconnection-series.tikz}}
    \caption{Series composition.}
    \label{fig:co-design-game-series}
  \end{subfigure}

  \medskip
  \begin{subfigure}{0.48\linewidth}
    \centering
    \adjustbox{max width=\linewidth}{\input{figs/interconnection-parallel.tikz}}
    \caption{Parallel composition.}
    \label{fig:co-design-game-parallel}
  \end{subfigure}
  \hfill
  \begin{subfigure}{0.48\linewidth}
    \centering
    \adjustbox{max width=\linewidth}{\input{figs/interconnection-feedback.tikz}}
    \caption{Feedback composition.}
    \label{fig:co-design-game-feedback}
  \end{subfigure}
  \caption{The compositions of co-design games of \cref{def:co-design-game-interconnections}.
  Each inner box is the \glsdp that a component realizes from the actions of its players, and the thick border encloses the \glsdp that the composition realizes from the action profile $\actionProfile$.
  Functionality wires are solid green, resource wires are dotted red, and the action space of the players enters each box from the top as an orange wire.
  The outcomes of the players are a functionality, drawn as the green wire that leaves each box downward and bends to the left.
  A box marked $\times$ splits the action space $\setproductIndex{\playerAlpha \in \PlayersN} \impSetOf{\playerAlpha}$ and the outcome \glsposet $\posetproductIndex{\playerAlpha \in \PlayersN} \outcomeSpaceOf{\playerAlpha}$ of the composition into those of the two components, which they are the products of.
  A short gap in a wire marks where another wire crosses it.}
  \label{fig:co-design-game-interconnections}
\end{figure}
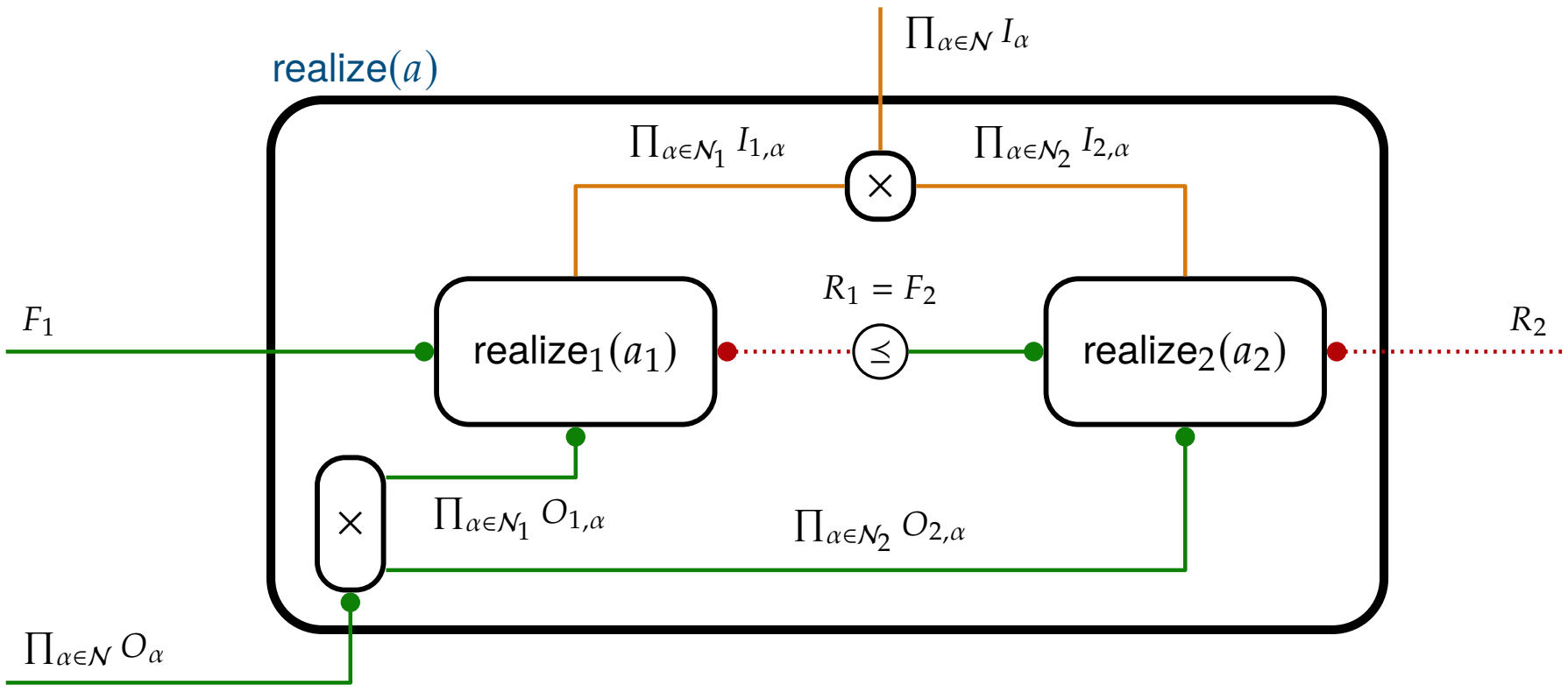
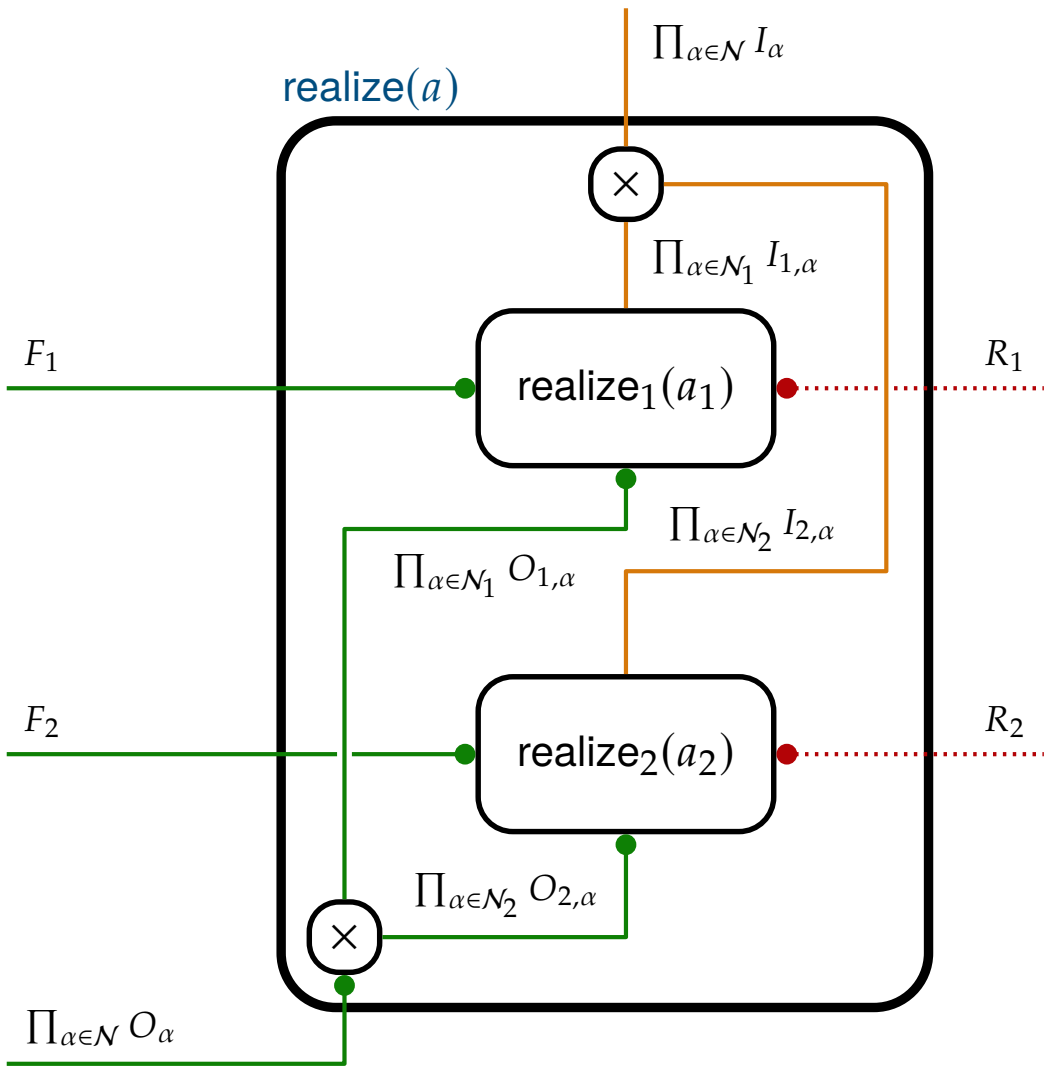
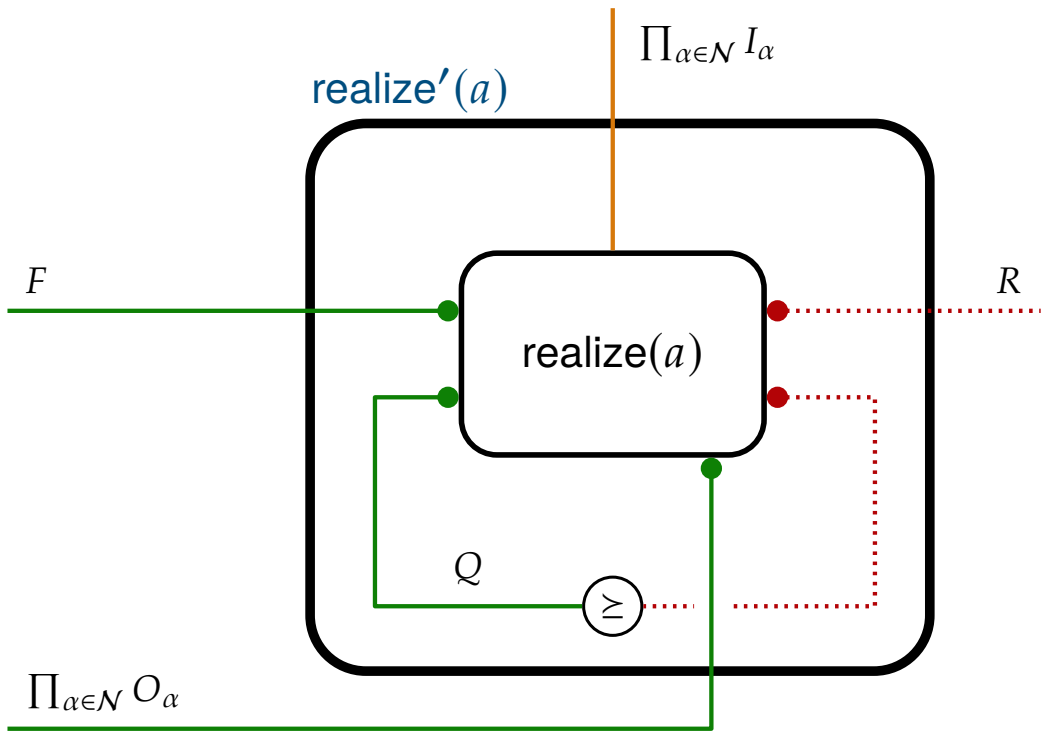

A player of both components chooses an action in each component and receives the pair of its outcomes, and a player of one component keeps its actions and its outcomes.
Matching the players by name never merges two players of one component into one player of the composition.
\Cref{fig:co-design-game-interconnections} draws the three compositions.

The three compositions connect each port at most once and hide every port that they connect.
A port of a diagram can lie on several edges and be exposed as well, as \cref{multiple-connections-exposure} allows, and the edges between two parts of a diagram can run in both directions.
The next composition connects two co-design games along such edges directly.
A co-design game has ports when its functionality and its resource are products $\funPosetF = \posetproductIndex{\portp \in \PortsPOfFun} \funPosetFof{\portp}$ and $\resPosetR = \posetproductIndex{\portq \in \PortsPOfRes} \resPosetRof{\portq}$ over finite sets $\PortsPOfFun$ of functionality ports and $\PortsPOfRes$ of resource ports.
Every co-design game has ports in this sense, with one port for its functionality and one for its resource.
The co-design game of a diagram has the exposed ports of the diagram as its ports.

\begin{definition}[Interconnection along edges]
  \label{def:co-design-game-interconnection-edges}
  Let $\cdGameOf{1}$ and $\cdGameOf{2}$ be co-design games as in \cref{def:co-design-game-interconnections}, with ports $\PortsPOfFunOf{c}$ and $\PortsPOfResOf{c}$ for $c \in \set{1, 2}$, so that $\funPosetFof{c} = \posetproductIndex{\portp \in \PortsPOfFunOf{c}} \funPosetFof{\portp}$ and $\resPosetRof{c} = \posetproductIndex{\portq \in \PortsPOfResOf{c}} \resPosetRof{\portq}$, and the four sets of ports are pairwise disjoint.
  Let $\EdgesE \subseteq (\PortsPOfResOf{1} \setproduct \PortsPOfFunOf{2}) \setUnion (\PortsPOfResOf{2} \setproduct \PortsPOfFunOf{1})$ be a set of edges with $\resPosetRof{\portq} = \funPosetFof{\portp}$ for every edge $\tup{\portq, \portp} \in \EdgesE$.
  Let $\PortsPOfFun \subseteq \PortsPOfFunOf{1} \setUnion \PortsPOfFunOf{2}$ and $\PortsPOfRes \subseteq \PortsPOfResOf{1} \setUnion \PortsPOfResOf{2}$ be the \emph{exposed ports}.
  The \emph{interconnection} $\cdGameOf{1} \interconnectOf{\EdgesE} \cdGameOf{2}$ has the players, the action sets and the outcome \glsplposet of \cref{def:co-design-game-interconnections}, the functionality $\funPosetF \defeq \posetproductIndex{\portp \in \PortsPOfFun} \funPosetFof{\portp}$ and the resource $\resPosetR \defeq \posetproductIndex{\portq \in \PortsPOfRes} \resPosetRof{\portq}$.
  A \emph{port valuation of the two components} is a tuple $\portVals$ that gives each port of the four sets a value in its \glsposet.
  The realization map of the interconnection sends an action profile $\actionProfile$ to the set $\realize(\actionProfile)$ of the points $\tup{\tup{\poselxF, \outcomeProfile}, \poselxR}$ for which some port valuation $\portVals$ of the two components satisfies
  \begin{itemize}[nosep]
    \item $\tup{\tup{\portVal{\PortsPOfFunOf{c}}, \outcomeProfileOf{c}}, \portVal{\PortsPOfResOf{c}}} \in \realize_c(\actionProfileOf{c})$ for $c \in \set{1, 2}$;
    \item $\portVal{\portq} \posetleq \portVal{\portp}$ for every edge $\tup{\portq, \portp} \in \EdgesE$;
    \item $\poselxF \posetleq \portVal{\PortsPOfFun}$ and $\portVal{\PortsPOfRes} \posetleq \poselxR$.
  \end{itemize}
  Such a valuation $\portVals$ is a \emph{witness} of the point $\tup{\tup{\poselxF, \outcomeProfile}, \poselxR}$.
\end{definition}

In words, a point of the interconnection is supported by one point of each component, whose values at the two ends of every edge respect the edge, and whose values at the exposed ports bound the functionality and the resource of the point.
A witness fixes the value of every port of the two components, including the ports on the edges, which the point hides.
In the rest of the paper, a witness is always a port valuation of the two components of an interconnection that supports a point of the interconnection in this way.
A witness plays for an interconnection the role that an admitted valuation plays for a diagram.
A witness gives values only to the ports of the two components, so the internal ports of a component that is the co-design game of a diagram stay hidden.
One point can have several witnesses, and the outcomes are entries of the point, so they do not depend on the witness.
The interconnection connects two co-design games as a \glscdp with two nodes connects two \glspldp.

\begin{lemma}[Compositions are co-design games]
  \label{lem:interconnection}
  \begin{enumerate}
    \item For every action profile $\actionProfile$, the realization of each composition of \cref{def:co-design-game-interconnections,def:co-design-game-interconnection-edges} at $\actionProfile$ is a \glsdp, so each composition is a co-design game.
    \item Give $\cdGameOf{1}$ and $\cdGameOf{2}$ one functionality port and one resource port each, $\PortsPOfFunOf{c} = \set{\portp_c}$ and $\PortsPOfResOf{c} = \set{\portq_c}$.
    When $\resPosetRof{1} = \funPosetFof{2}$, the series composition $\cdGameOf{1} \mthen \cdGameOf{2}$ is the interconnection with the edge $\tup{\portq_1, \portp_2}$ and the exposed ports $\portp_1$ and $\portq_2$.
    The parallel composition $\cdGameOf{1} \stack \cdGameOf{2}$ is the interconnection without edges in which the four ports are exposed.
    \item Assume that each port of $\cdGameOf{1}$ and of $\cdGameOf{2}$ lies on exactly one edge of $\EdgesE$ and is not exposed, or lies on no edge and is exposed.
    Then $\cdGameOf{1} \interconnectOf{\EdgesE} \cdGameOf{2} = \traceOf{\cdGameOf{1} \stack \cdGameOf{2}}$, up to the order of the ports, where the feedback runs over the product $\posetQ \defeq \posetproductIndex{\tup{\portq, \portp} \in \EdgesE} \resPosetRof{\portq}$ of the \glsplposet of the edges.
  \end{enumerate}
\end{lemma}

\seeproof{lem:interconnection}
By parts (ii) and (iii), the series and the parallel compositions are interconnections, and an interconnection whose ports each lie on one edge or are exposed is the feedback of a parallel composition.

\subsection{A diagram as an interconnection of its parts}
\label{sec:co-design-game-diagram-interconnection}

In this subsection, we split the co-design game of a diagram along a set of nodes into an interconnection of the co-design games of the two parts.
We then relate the auxiliary strategies of the diagram to those of the interconnection and of its two components.

A set of nodes of a diagram defines a diagram of its own, whose exposed ports are the ports through which the rest of the diagram and the environment reach it.

\begin{definition}[Diagram on a set of nodes]
  \label{game-on-nodes}
  Let $\diagramD$ be a co-design diagram with players and interests, and let $\NodesW \subseteq \NodesV$ be a set of its nodes.
  The \emph{diagram $\diagramD_{\NodesW}$ on $\NodesW$} has
  \begin{itemize}[nosep]
    \item the nodes of $\NodesW$, with their realization maps and the action sets $\impSetOf{\nodev, \playerAlpha}$ for $\nodev \in \NodesW$ and $\playerAlpha \in \PlayersN$;
    \item the edges of $\EdgesE$ whose two ports belong to nodes in $\NodesW$;
    \item as exposed ports, the ports of the nodes in $\NodesW$ that are exposed in $\diagramD$ or lie on an edge between a node in $\NodesW$ and a node outside $\NodesW$;
    \item the players $\PlayersN$, and the interest function that gives each player $\playerAlpha$ the restriction of $\interestFunc(\playerAlpha)$ to the ports of the nodes in $\NodesW$.
  \end{itemize}
\end{definition}

A player who designs no node of $\NodesW$ has a single action in $\diagramD_{\NodesW}$, and a player who is interested in no port of a node in $\NodesW$ has the one-point outcome \glsposet there.
The diagram on a single node $\nodev$ is written $\diagramD_{\nodev}$.
For an action profile $\actionProfile$ of $\diagramD$, the action profile $\actionProfileOf{\NodesW}$ of $\diagramD_{\NodesW}$ keeps the actions of the players at the nodes in $\NodesW$.

\begin{theorem}[A diagram splits at a set of nodes]
  \label{game-split-nodes}
  Let $\diagramD$ be a co-design diagram with players and interests, $\NodesW \subseteq \NodesV$, and $\NodesW' \defeq \NodesV \setminus \NodesW$.
  Let $\EdgesE_{\NodesW, \NodesW'}$ be the set of the edges of $\diagramD$ between a node in $\NodesW$ and a node in $\NodesW'$.
  \begin{enumerate}
    \item The co-design game of $\diagramD$ splits at $\NodesW$ as
    \begin{equation*}
      \cdGameOf{\diagramD} = \cdGameOf{\diagramD_{\NodesW}} \interconnectOf{\EdgesE_{\NodesW, \NodesW'}} \cdGameOf{\diagramD_{\NodesW'}},
    \end{equation*}
    where the interconnection exposes the exposed ports of $\diagramD$, up to the identification of the action set $\setproductIndex{\nodev \in \NodesV} \impSetOf{\nodev, \playerAlpha}$ with $\setproductIndex{\nodev \in \NodesW} \impSetOf{\nodev, \playerAlpha} \setproduct \setproductIndex{\nodev \in \NodesW'} \impSetOf{\nodev, \playerAlpha}$ and of the outcome \glsposet of each player with the product of its outcome \glsplposet in $\diagramD_{\NodesW}$ and in $\diagramD_{\NodesW'}$.
    \item Let $\nodev_1, \dots, \nodev_n$ be the nodes of $\diagramD$, with $n \geq 1$, and let $\NodesW_k \defeq \set{\nodev_1, \dots, \nodev_k}$ for $k \in \indexUntil{n}$.
    Then $\cdGameOf{\diagramD_{\NodesW_1}} = \cdGameOf{\diagramD_{\nodev_1}}$, and for $k \in \set{2, \dots, n}$,
    \begin{equation*}
      \cdGameOf{\diagramD_{\NodesW_k}} = \cdGameOf{\diagramD_{\NodesW_{k-1}}} \interconnectOf{\EdgesE_{\NodesW_{k-1}, \set{\nodev_k}}} \cdGameOf{\diagramD_{\nodev_k}},
    \end{equation*}
    where the $k$-th interconnection exposes the exposed ports of $\diagramD_{\NodesW_k}$, and each equality holds up to the identifications of part (i) for the diagram $\diagramD_{\NodesW_k}$ and its set of nodes $\NodesW_{k-1}$.
    In particular, $\cdGameOf{\diagramD} = \cdGameOf{\diagramD_{\NodesW_n}}$ is obtained from the co-design games of the nodes of $\diagramD$ by $n - 1$ interconnections.
  \end{enumerate}
\end{theorem}

\seeproof{game-split-nodes}
In words, part (i) says that cutting the edges between $\NodesW$ and $\NodesW'$ and exposing their ports splits the co-design game of the diagram into an interconnection of two co-design games, and every player of the diagram is a player of both.
The action profile $\actionProfileOf{\NodesW}$ is the restriction of $\actionProfile$ to the first component of the interconnection, as in \cref{def:co-design-game-interconnections}.
Part (ii) splits off one node at a time, and so gives the co-design game of the diagram from the co-design games of its nodes.
{}
{}
Let every port of $\diagramD$ lie on at most one edge, and let no port lie on an edge and be exposed.
Then each interconnection of part (ii) of \cref{game-split-nodes} meets the assumption of part (iii) of \cref{lem:interconnection}, so $\cdGameOf{\diagramD}$ is obtained from the co-design games of its nodes by parallel and feedback compositions alone.

\begin{figure}[!t]
  \centering
  \adjustbox{max width=\linewidth}{\input{figs/drone-components.tikz}}
  \caption{Stage 6 of the delivery \glsuav of \cref{ex:drone-components,ex:drone-composition,ex:drone-integrator-sensor}, split into the platform and the autonomy.
    The software firm, player marker~4, acts in the autonomy and is interested in the total cost, a port of the bid in the platform.
    In the variant of the inset, the integrator, player marker~1, makes the sensor and acts in both components.}
  \label{fig:drone-components}
\end{figure}
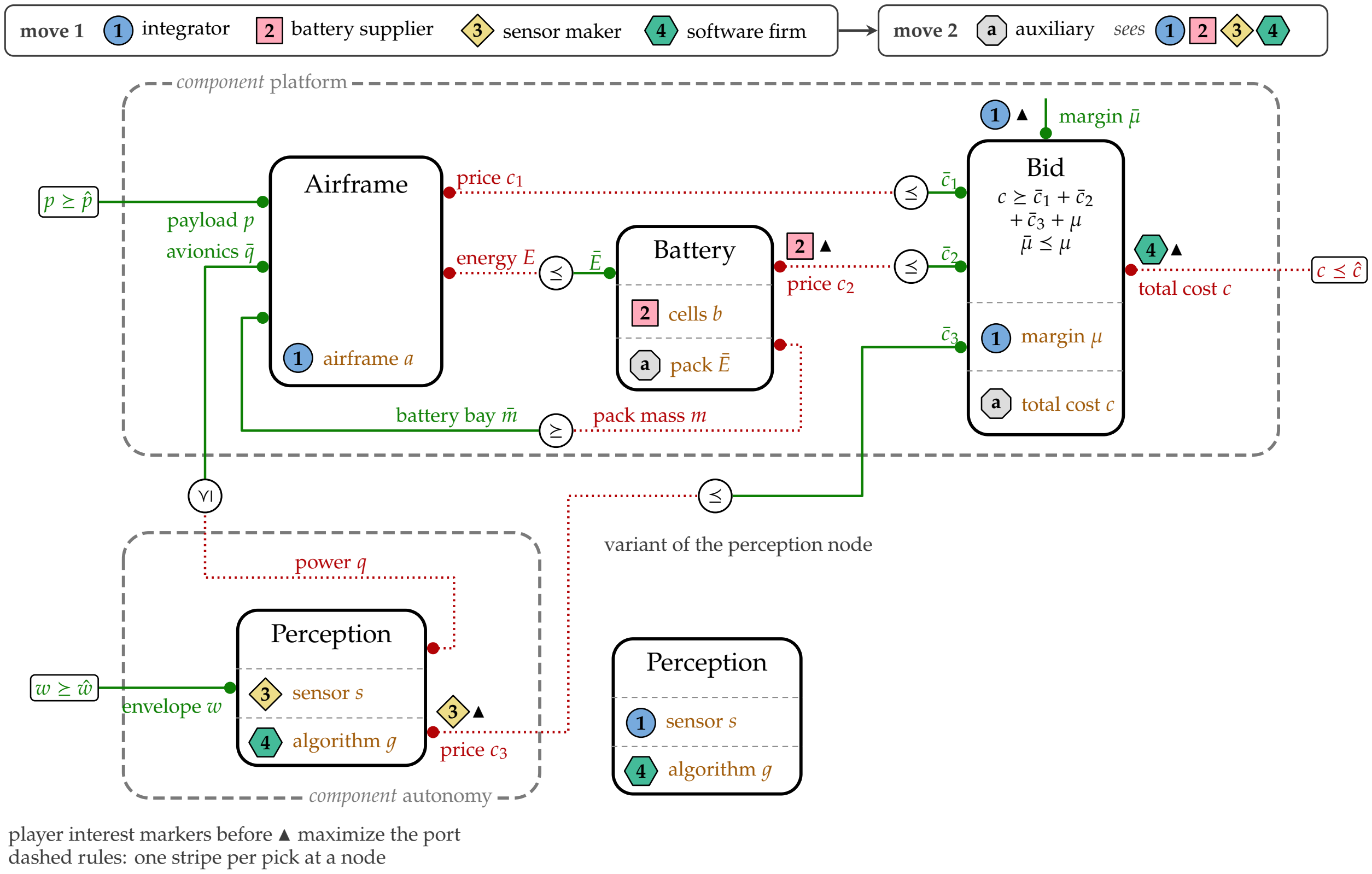

The split of \cref{game-split-nodes} cuts the \glsuav of stage 6 into a platform and an autonomy.
The platform holds the airframe, the battery and the bid, and the autonomy holds the perception node, whose kit consists of the sensor and the algorithm.
Two values couple the components, the power that the kit draws and the price of the kit, because the platform supplies the power and pays the price.
The cut exposes the ports that carry these values, and the co-design game of the \glsuav is the interconnection of the two component games along them.
Each party designs in one component alone.
The software firm is the only party whose interest lies in the other component, because it writes the algorithm of the kit and wants a high total cost, which the bid in the platform sets.
\Cref{ex:drone-components} lists the ports of the components and says in which component each party acts.

\begin{example}[UAV, stage 6: the split into platform and autonomy]
  \label{ex:drone-components}
  \Cref{fig:drone-components} splits the \glsuav of \cref{ex:drone-co-design-game} into two components.
  The platform is the set $\NodesW$ of the airframe, the battery and the bid, and the autonomy is its complement $\NodesW'$, the perception node.
  The two edges between the components, $q \posetleq \bar q$ and $c_3 \posetleq \bar c_3$, run from the autonomy to the platform.
  The diagram $\diagramD_{\NodesW}$ of the platform therefore exposes the functionalities $p$, $\bar q$ and $\bar c_3$ and the resource $c$.
  The diagram $\diagramD_{\NodesW'}$ of the autonomy exposes the functionality $w$ and the resources $q$ and $c_3$.
  By \cref{game-split-nodes}, the co-design game of the \glsuav is the interconnection of $\cdGameOf{\diagramD_{\NodesW}}$ and $\cdGameOf{\diagramD_{\NodesW'}}$ along the power and the price of the kit.
  Every player is a player of both components.
  The integrator and the battery supplier act in the platform alone, and the sensor maker and the software firm act in the autonomy alone.
  The software firm acts in the autonomy and is interested in the total cost $c$ of the platform.
  In the platform, the software firm has a single action and is interested in $c$, and in the autonomy, it has two actions and the one-point outcome \glsposet.
\end{example}

\Cref{ex:drone-composition,ex:drone-components-compose} below relate the equilibria of the \glsuav to those of the two components.

The auxiliary player of a diagram picks one valuation of all its ports, and the auxiliary player of an interconnection picks one point of the interconnection.
An auxiliary strategy of a diagram gives one of the interconnection of its two parts, with the same game.
The interconnection of part (i) of \cref{game-split-nodes} is the co-design game of $\diagramD$, up to the identifications of that theorem.
For an auxiliary strategy $\auxStrategy$ of $\diagramD$, the map $\readMap \mapFollowing \auxStrategy$ is therefore an auxiliary strategy of the interconnection, and it gives the game $\designGameOf{\diagramD}{\dprb}{\auxStrategy}$ for every environment requirement $\dprb$, by part (i) of \cref{prop:aux-strategies-agree}.
The players therefore agree on $\readMap \mapFollowing \auxStrategy$ exactly when they agree on $\auxStrategy$.
At every action profile $\actionProfile$ and environment requirement $\dprb$ at which $\auxStrategy$ is defined, the valuation $\auxStrategy(\actionProfile, \dprb)$ also gives a witness of the point $\readOf{\auxStrategy(\actionProfile, \dprb)}$.
The values of $\auxStrategy(\actionProfile, \dprb)$ at the ports of the nodes of each part form a valuation of that part that the actions of the part admit, because the node conditions and the edges inside the part hold at $\auxStrategy(\actionProfile, \dprb)$.
The read of this valuation is therefore a point of the co-design game of the part.
The values of $\auxStrategy(\actionProfile, \dprb)$ at the exposed ports of the two parts form a witness, because the edges between the parts hold at $\auxStrategy(\actionProfile, \dprb)$ as well.
An auxiliary strategy of a diagram thus fixes the values at the ports on the edges between the two parts.

An auxiliary strategy of an interconnection picks, at each action profile, one point of the interconnection, and a witness of this point gives one point of each component.
The point of $\cdGameOf{c}$ carries the outcomes that the auxiliary strategy gives the players of $\cdGameOf{c}$, whichever witness is taken.
Conversely, two points of the components form a point of the interconnection when they fit together along the edges, that is, when the value at the resource end of each edge is at most the value at its functionality end.
Consider auxiliary strategies of the two components, each applied at some environment requirement of its own component.
They form an auxiliary strategy of the interconnection for an environment requirement $\dprb$ when, at every action profile that satisfies $\dprb$, the points that they pick fit together along the edges and $\dprb$ accepts their values at the exposed ports of the interconnection.
An auxiliary strategy of a diagram meets both conditions, because it fixes the value of every port.
Auxiliary strategies chosen for the two components separately can violate them, because the auxiliary strategy of each component depends on the rest of the system only through a requirement and picks a point of its own.
\Cref{sec:restriction-composition-equilibria} defines the requirement at which each component is applied and returns to these auxiliary strategies after \cref{prop:aux-strategy-restriction}.
{}
{}

\subsection{Equilibria of parts of a diagram and compositions of diagrams}
\label{sec:restriction-composition-equilibria}

In this subsection, we relate the equilibria of a composition of co-design games, and so of a diagram, to the equilibria of its components.
Once the actions of one component are fixed, that component and the environment accept some pairs of resource and functionality of the other component.
The accepted pairs of resource and functionality form the requirement that the composition induces on the other component.
An auxiliary strategy of the composition then restricts to an auxiliary strategy of each component for its induced requirement.
We show that an equilibrium restricts to an equilibrium of each component, and that equilibria of the components compose, under conditions on the players and on the auxiliary strategy.

\begin{definition}[Induced requirements]
  \label{def:induced-environment-requirement}
  Let $\cdGame = \cdGameOf{1} \interconnectOf{\EdgesE} \cdGameOf{2}$ be an interconnection with functionality $\funPosetF$ and resource $\resPosetR$, and let $\dprb \in \dpOf{\resPosetR}{\funPosetF}$ be an environment requirement of $\cdGame$.
  For $c \in \set{1, 2}$, write $c'$ for the other index.
  For an action profile $\actionProfileOf{c'}$ of $\cdGameOf{c'}$, the \emph{requirement induced on $\cdGameOf{c}$} is the set $\dprbOf{c, \actionProfileOf{c'}} \subseteq \resPosetRof{c} \setproduct \funPosetFof{c}$ of the values $\tup{\portVal{\PortsPOfResOf{c}}, \portVal{\PortsPOfFunOf{c}}}$ at the resource and functionality ports of $\cdGameOf{c}$ in the port valuations $\portVals$ of the two components that satisfy
  \begin{itemize}[nosep]
    \item $\tup{\tup{\portVal{\PortsPOfFunOf{c'}}, \outcomeProfileOf{c'}}, \portVal{\PortsPOfResOf{c'}}} \in \realize_{c'}(\actionProfileOf{c'})$ for some outcome profile $\outcomeProfileOf{c'}$ of $\cdGameOf{c'}$;
    \item $\portVal{\portq} \posetleq \portVal{\portp}$ for every edge $\tup{\portq, \portp} \in \EdgesE$;
    \item $\tup{\portVal{\PortsPOfRes}, \portVal{\PortsPOfFun}} \in \dprb$.
  \end{itemize}
  For a co-design game $\cdGame$ with functionality $\funPosetF \posetproduct \posetQ$ and resource $\resPosetR \posetproduct \posetQ$, and an environment requirement $\dprb \in \dpOf{\resPosetR}{\funPosetF}$ of $\traceOf{\cdGame}$, the \emph{requirement induced on $\cdGame$} is
  \begin{equation*}
    \dprbOf{\posetQ} \defeq \{\tup{\tup{\poselxR, \poselxQ}, \tup{\poselxF, \poselxQ'}} \in (\resPosetR \posetproduct \posetQ) \setproduct (\funPosetF \posetproduct \posetQ) \mid \tup{\poselxR, \poselxF} \in \dprb \text{ and } \poselxQ \posetleq \poselxQ'\}.
  \end{equation*}
\end{definition}

In words, $\dprbOf{c, \actionProfileOf{c'}}$ accepts the values at the ports of $\cdGameOf{c}$ that, together with some point that $\cdGameOf{c'}$ realizes under its actions $\actionProfileOf{c'}$, respect the edges and give a system-level functionality and resource that $\dprb$ accepts.
The induced requirement is the specification that a systems engineer passes down to the team of one component once the teams of the other component have chosen.
The induced requirement states, in the language of the ports of the component alone, what the other component provides to it, what the other component needs from it, and what the environment accepts.
The team of a component can therefore analyze its part of the system from the induced requirement, without the model of the rest of the system.
For a series composition, the requirement induced on $\cdGameOf{1}$ accepts a resource of $\cdGameOf{1}$ together with a functionality of $\cdGameOf{1}$ when $\cdGameOf{2}$, under its actions, turns that resource into a resource of the system that $\dprb$ accepts with that functionality.
The requirement $\dprbOf{c, \actionProfileOf{c'}}$ depends on the actions $\actionProfileOf{c'}$ and not on a point of $\cdGameOf{c'}$, because the auxiliary player picks the point of $\cdGameOf{c'}$ again after a change in $\cdGameOf{c}$.
The requirement $\dprbOf{\posetQ}$ of the feedback keeps the environment requirement on $\funPosetF$ and $\resPosetR$, asks the resource on $\posetQ$ to be at most the functionality on $\posetQ$, and depends on no action.

\begin{remark}[Actions of the other component]
  \label{rem:induced-requirement-actions}
  A requirement induced by the point of $\cdGameOf{c'}$ that the auxiliary player picks at the current action profile would lose deviations that the whole game has.
  Let an adder of $\cdGameOf{c'}$ pay the amount $\bar y$ for the price $y$ of a part of $\cdGameOf{c}$, along the edge $y \posetleq \bar y$, and let the picked point pay exactly the price, $\bar y = y$.
  A deviation of the supplier of the part to a price $y' > y$ violates the edge $y' \posetleq \bar y$ when the amount $\bar y$ is kept, so the deviation is infeasible against that requirement.
  In the whole game, the auxiliary player picks again and pays $y'$, and the deviation is feasible whenever the environment accepts the new total.
  The amount kept would act as a budget of the component of the part, which no contract sets.
\end{remark}

\begin{remark}[Requirements and contexts]
  \label{rem:requirements-and-contexts}
  An environment requirement plays the role of a context of an open game~\cite{ghani2018,hedgesGameSemanticsGame2023}.
  A context consists of a state, which says what happened in the past, and a continuation, which gives the utility of each move.
  The best responses and the Nash equilibria of an open game are defined relative to a context.
  In a sequential composition of open games, each component is played in the context of the composite extended by the other component under its strategy action profile.
  In the same way, the requirement $\dprbOf{c, \actionProfileOf{c'}}$ is the requirement $\dprb$ extended by $\cdGameOf{c'}$ under its actions $\actionProfileOf{c'}$.
  A context determines the utilities of the players, while a requirement accepts or rejects pairs of resource and functionality, and the outcomes of the players are read from the point that the auxiliary player picks.

  The equilibria of a composite open game are defined from the equilibria of its components in their contexts, and each decision belongs to one component, so the equilibria restrict and compose by definition~\cite{ghani2018,hedgesGameSemanticsGame2023}.
  In open games with agency, a player of both components arises when the players of the composite are regrouped, and the selection functions of the players are attached after the composition~\cite{capucciTranslatingExtensiveForm2022}.
  In a co-design game, the equilibria of an interconnection are those of the whole game, and their restriction and their composition need conditions, for two reasons.
  First, one player can act in both components, which the assumption on the actions of \cref{equilibria-compose-components} addresses.
  Second, one player can act in one component and be interested in ports of the other, and the auxiliary player picks one point of both components at once, so that the picked point couples the two components.
  By contrast, the play function of an open game fixes the move that a component passes on~\cite{ghani2018}.
  The condition of \cref{def:no-spillover} enters at the picked point, and the text after \cref{equilibria-restrict-components,equilibria-compose-components} returns to the conditions on the actions and on the spillover.
\end{remark}

\begin{lemma}[Induced requirements are design problems]
  \label{induced-environment-requirement-dp}
  The induced requirements of \cref{def:induced-environment-requirement} are \glspldp, that is, $\dprbOf{c, \actionProfileOf{c'}} \in \dpOf{\resPosetRof{c}}{\funPosetFof{c}}$ and $\dprbOf{\posetQ} \in \dpOf{\resPosetR \posetproduct \posetQ}{\funPosetF \posetproduct \posetQ}$.
\end{lemma}

\seeproof{induced-environment-requirement-dp}
An induced requirement is therefore an environment requirement of $\cdGameOf{c}$ or of $\cdGame$, and the induced requirements of an interconnection are built so that satisfaction splits along it.

\begin{lemma}[Satisfaction splits]
  \label{satisfaction-splits}
  Let $\dprb$ be an environment requirement of $\cdGameOf{1} \interconnectOf{\EdgesE} \cdGameOf{2}$, and let $\actionProfile$ be an action profile of the interconnection.
  For each $c \in \set{1, 2}$, the action profile $\actionProfile$ satisfies $\dprb$ if and only if $\actionProfileOf{c}$ satisfies $\dprbOf{c, \actionProfileOf{c'}}$ in $\cdGameOf{c}$.
  For a co-design game $\cdGame$ with functionality $\funPosetF \posetproduct \posetQ$ and resource $\resPosetR \posetproduct \posetQ$, an action profile satisfies an environment requirement $\dprb$ of $\traceOf{\cdGame}$ in $\traceOf{\cdGame}$ if and only if it satisfies $\dprbOf{\posetQ}$ in $\cdGame$.
\end{lemma}

\seeproof{satisfaction-splits}
The auxiliary strategy of a composition gives each component an auxiliary strategy for its induced requirement.
An auxiliary strategy of a co-design game $\cdGame$ for a requirement $\dprb$ is a map that sends each action profile $\actionProfile$ that satisfies $\dprb$ to a point $\auxStrategyGame(\actionProfile, \dprb) \in \realize(\actionProfile)$ that $\dprb$ accepts.
We write the requirement as the second argument for a composition and for each of its components.
The game of \cref{def:game-from-co-design-game-and-environment-requirement} uses the auxiliary strategy at the requirement at hand alone, so it is defined in the same way for an auxiliary strategy for $\dprb$.
An auxiliary strategy of a diagram $\diagramD$ for a requirement $\dprb$ is likewise a map $\auxStrategy$ that sends each action profile $\actionProfile$ with $\portValSetOf{\actionProfile, \dprb} \neq \emptySet$ to a valuation $\auxStrategy(\actionProfile, \dprb) \in \portValSetOf{\actionProfile, \dprb}$.
The game $\designGameOf{\diagramD}{\dprb}{\auxStrategy}$ of \cref{def:game-from-diagram-and-environment-requirement} is defined for this auxiliary strategy, because that game uses the auxiliary strategy at $\dprb$ alone.
For an action profile $\actionProfileOf{c}$ of $\cdGameOf{c}$ and an action profile $\actionProfileOf{c'}$ of $\cdGameOf{c'}$, we write $\tup{\actionProfileOf{c}, \actionProfileOf{c'}}$ for the action profile of the interconnection whose restrictions are $\actionProfileOf{c}$ and $\actionProfileOf{c'}$.

\begin{definition}[Restriction of an auxiliary strategy]
  \label{def:aux-strategy-restriction}
  Let $\dprb$ be an environment requirement of $\cdGame = \cdGameOf{1} \interconnectOf{\EdgesE} \cdGameOf{2}$, let $\auxStrategyGame$ be an auxiliary strategy of $\cdGame$ for $\dprb$, and let $\actionProfileOf{c'}$ be an action profile of $\cdGameOf{c'}$.
  A \emph{restriction} of $\auxStrategyGame$ to $\cdGameOf{c}$ at $\actionProfileOf{c'}$ is an auxiliary strategy $\auxStrategyGameOf{c}$ of $\cdGameOf{c}$ for $\dprbOf{c, \actionProfileOf{c'}}$ such that, for every action profile $\actionProfileOf{c}$ of $\cdGameOf{c}$ that satisfies $\dprbOf{c, \actionProfileOf{c'}}$, the point $\auxStrategyGameOf{c}(\actionProfileOf{c}, \dprbOf{c, \actionProfileOf{c'}})$ has the outcome profile $\outcomeProfileOf{c}$, where $\outcomeProfile$ is the outcome profile of $\auxStrategyGame(\tup{\actionProfileOf{c}, \actionProfileOf{c'}}, \dprb)$.
\end{definition}

The point $\auxStrategyGame(\tup{\actionProfileOf{c}, \actionProfileOf{c'}}, \dprb)$ exists by \cref{satisfaction-splits}.

\begin{lemma}[Restrictions of auxiliary strategies]
  \label{prop:aux-strategy-restriction}
  \begin{enumerate}
    \item In \cref{def:aux-strategy-restriction}, a restriction of $\auxStrategyGame$ to $\cdGameOf{c}$ at $\actionProfileOf{c'}$ exists, and every such restriction $\auxStrategyGameOf{c}$ gives the same game $\designGameOf{\cdGameOf{c}}{\dprbOf{c, \actionProfileOf{c'}}}{\auxStrategyGameOf{c}}$.
    In this game, the outcome of a player $\playerAlpha \in \PlayersN_c$ at an action profile $\actionProfileOf{c}$ that satisfies $\dprbOf{c, \actionProfileOf{c'}}$ is $\projOf{c}(\outcomeProfileOf{\playerAlpha})$, where $\outcomeProfile$ is the outcome profile of $\auxStrategyGame(\tup{\actionProfileOf{c}, \actionProfileOf{c'}}, \dprb)$.
    \item There exist co-design games $\cdGameOf{1}$ and $\cdGameOf{2}$ with one player and one action each, composed in series, an environment requirement $\dprb$ of $\cdGameOf{1} \mthen \cdGameOf{2}$, and auxiliary strategies $\auxStrategyGameOf{1}$ of $\cdGameOf{1}$ for $\dprbOf{1, \actionProfileOf{2}}$ and $\auxStrategyGameOf{2}$ of $\cdGameOf{2}$ for $\dprbOf{2, \actionProfileOf{1}}$, such that no auxiliary strategy of $\cdGameOf{1} \mthen \cdGameOf{2}$ for $\dprb$ has $\auxStrategyGameOf{1}$ and $\auxStrategyGameOf{2}$ as its restrictions.
  \end{enumerate}
\end{lemma}

\seeproof{prop:aux-strategy-restriction}
A restriction exists for every auxiliary strategy of the composition, also when the players of a component would choose another auxiliary strategy for the component alone.
The two co-design games of part (ii) model a supplier, who maximizes the price that it receives, and a buyer, who minimizes the price that it pays.
Each induced requirement accepts every price, the auxiliary strategy of the supplier picks the high price, and the auxiliary strategy of the buyer picks the low one.
Each of these auxiliary strategies gives the only player of its component its best outcome, so that player agrees on it.
A point of the series composition pays the supplier at most what the buyer pays, so no auxiliary strategy of the composition gives both outcomes, and the two players of the composition would choose different auxiliary strategies of it.
Auxiliary strategies of the components therefore do not define an auxiliary strategy of their composition in general, while an auxiliary strategy of a composition always restricts to its components.
An additive emission, as in \cref{ex:drone-emission}, shows the opposite case for the auxiliary strategies.
Let each part of the \glsuav of stage 6 emit an amount that its implementation fixes, let a ledger in the platform add the emissions, and let the emission of the kit reach the ledger along an edge from the autonomy.
At every feasible design, the least emission of the kit is the amount that its implementation fixes, and the least emission of the platform at that demand on the edge is the least emission of the \glsuav.
The auxiliary strategies of the least emission of the two components are therefore the restrictions of the auxiliary strategy of the least emission of the \glsuav.
Among the auxiliary strategies that take the same values at the ports that carry no emission, the parties of both components accept these restrictions, by the argument before \cref{ex:drone-emission}.
When the two algorithms of the software firm give the kit different emissions, this auxiliary strategy has spillover in the sense of \cref{def:no-spillover} below, because the software firm acts in the autonomy, prefers a lower emission at the ledger of the platform, and changes the emission of the kit by its algorithm.
In the rest of this subsection, the game of $\cdGameOf{c}$ is $\designGameOf{\cdGameOf{c}}{\dprbOf{c, \actionProfileOf{c'}}}{\auxStrategyGameOf{c}}$ for a restriction $\auxStrategyGameOf{c}$ of the auxiliary strategy of the interconnection, which part (i) makes independent of the choice of the restriction.
When the auxiliary strategy of the interconnection is $\readMap \mapFollowing \auxStrategy$ for an auxiliary strategy $\auxStrategy$ of a diagram, \cref{cor:equilibria-split-nodes} below says which auxiliary strategy of its part each component uses.

The feedback composition keeps the players, the actions and the outcome \glsplposet of the co-design game inside it, and its games are games of that co-design game.

\begin{lemma}[Feedback preserves the games]
  \label{feedback-equilibria}
  Let $\cdGame$ be a co-design game with functionality $\funPosetF \posetproduct \posetQ$ and resource $\resPosetR \posetproduct \posetQ$, and let $\dprb \in \dpOf{\resPosetR}{\funPosetF}$.
  \begin{enumerate}
    \item Let $\auxStrategyGame$ be an auxiliary strategy of $\traceOf{\cdGame}$ for $\dprb$.
    Let $\auxStrategyGame'$ send each action profile $\actionProfile$ that satisfies $\dprbOf{\posetQ}$ to a point $\tup{\tup{\tup{\poselxF, \poselxQ}, \outcomeProfile}, \tup{\poselxR, \poselxQ}} \in \realize(\actionProfile)$, where $\tup{\tup{\poselxF, \outcomeProfile}, \poselxR} = \auxStrategyGame(\actionProfile, \dprb)$.
    Then $\auxStrategyGame'$ is an auxiliary strategy of $\cdGame$ for $\dprbOf{\posetQ}$, and $\designGameOf{\traceOf{\cdGame}}{\dprb}{\auxStrategyGame} = \designGameOf{\cdGame}{\dprbOf{\posetQ}}{\auxStrategyGame'}$.
    \item Let $\auxStrategyGame'$ be an auxiliary strategy of $\cdGame$ for $\dprbOf{\posetQ}$, and let $\auxStrategyGame$ send each action profile $\actionProfile$ that satisfies $\dprb$ in $\traceOf{\cdGame}$ to $\tup{\tup{\poselxF, \outcomeProfile}, \poselxR}$, where $\auxStrategyGame'(\actionProfile, \dprbOf{\posetQ}) = \tup{\tup{\tup{\poselxF, \poselxQ'}, \outcomeProfile}, \tup{\poselxR, \poselxQ}}$.
    Then $\auxStrategyGame$ is an auxiliary strategy of $\traceOf{\cdGame}$ for $\dprb$, and $\designGameOf{\traceOf{\cdGame}}{\dprb}{\auxStrategyGame} = \designGameOf{\cdGame}{\dprbOf{\posetQ}}{\auxStrategyGame'}$.
  \end{enumerate}
  In particular, the two games of each part have the same Nash equilibria.
\end{lemma}

\seeproof{feedback-equilibria}
Each part holds for every auxiliary strategy that it starts from, and the two auxiliary strategies of each part give the same game, so the players agree on the one exactly when they agree on the other.
The feedback thus needs no condition, because it changes no player and no action.
An interconnection needs conditions, because a player of both components can act in both, and because the auxiliary player picks the points of both components at once.
The second effect is the subject of the next definition.

\begin{definition}[No spillover]
  \label{def:no-spillover}
  Let $\dprb$ be an environment requirement of $\cdGameOf{1} \interconnectOf{\EdgesE} \cdGameOf{2}$, and let $\auxStrategyGame$ be an auxiliary strategy of the interconnection for $\dprb$.
  The auxiliary strategy $\auxStrategyGame$ \emph{has no spillover} for $\dprb$ when, for every player $\playerAlpha \in \PlayersN_1 \setIntersection \PlayersN_2$, each $c \in \set{1, 2}$, and every two action profiles $\actionProfile$ and $\actionProfile'$ that satisfy $\dprb$ and differ only in the entry of the action of $\playerAlpha$ for $\cdGameOf{c}$, the outcome profiles $\outcomeProfile$ of $\auxStrategyGame(\actionProfile, \dprb)$ and $\outcomeProfile'$ of $\auxStrategyGame(\actionProfile', \dprb)$ satisfy $\projOf{c'}(\outcomeProfileOf{\playerAlpha}) = \projOf{c'}(\outcomeProfile'_{\playerAlpha})$.
\end{definition}

In words, a player of both components cannot change its outcome in one component by changing its action in the other component, through the point that the auxiliary player picks.
The condition holds for a player who has a single action in $\cdGameOf{c}$, or the one-point outcome \glsposet in $\cdGameOf{c'}$, so it concerns only the players who act in one component and are interested in ports of the other.
The other players may still change the outcome of such a player in either component.
\Cref{lem:no-spillover-least-pick} below gives a sufficient condition on a diagram and its auxiliary strategy.
The condition belongs to the auxiliary strategy and not to the diagram alone, as the variant of the \glsuav in \cref{ex:drone-spillover} shows.

\begin{remark}[The two inequalities of no spillover]
  \label{rem:no-spillover-inequalities}
  Each of the two theorems below uses the equality of \cref{def:no-spillover} in one direction, at the deviations that its proof considers.
  Let $\playerAlpha \in \PlayersN_1 \setIntersection \PlayersN_2$, let $\actionProfile$ and $\actionProfile'$ satisfy $\dprb$ and differ only in the entry of the action of $\playerAlpha$ for $\cdGameOf{c}$, and let $\outcomeProfile$ and $\outcomeProfile'$ be the outcome profiles of $\auxStrategyGame(\actionProfile, \dprb)$ and $\auxStrategyGame(\actionProfile', \dprb)$.
  The proof of \cref{equilibria-restrict-components} on \proofpage{equilibria-restrict-components} uses $\projOf{c'}(\outcomeProfileOf{\playerAlpha}) \posetleq \projOf{c'}(\outcomeProfile'_{\playerAlpha})$ whenever $\projOf{c}(\outcomeProfileOf{\playerAlpha}) \posetlt \projOf{c}(\outcomeProfile'_{\playerAlpha})$.
  A deviation that pays in $\cdGameOf{c}$ then keeps the outcome of $\playerAlpha$ in $\cdGameOf{c'}$ at least as large, and it pays in the interconnection.
  The proof of \cref{equilibria-compose-components} on \proofpage{equilibria-compose-components} uses $\projOf{c'}(\outcomeProfile'_{\playerAlpha}) \posetleq \projOf{c'}(\outcomeProfileOf{\playerAlpha})$ whenever $\outcomeProfileOf{\playerAlpha} \posetlt \outcomeProfile'_{\playerAlpha}$.
  A deviation that pays in the interconnection then leaves the outcome of $\playerAlpha$ in $\cdGameOf{c'}$ unchanged, and it pays in $\cdGameOf{c}$.
  Each theorem holds with its own inequality in place of the condition of no spillover.
  Asked of every two such action profiles, without the condition on the deviation, either inequality gives the equality, because the two action profiles can be exchanged.
  The definition keeps the equality as one condition for both theorems and for \cref{equilibria-interconnection-characterization}, which uses both.
\end{remark}

On a diagram, the operating points of the nodes with ports in which a player is interested, together with the auxiliary strategy that takes the single operating point of the implementation at these nodes, give a sufficient condition for no spillover.

\begin{lemma}[Auxiliary strategies without spillover]
  \label{lem:no-spillover-least-pick}
  Let $\diagramD$, $\NodesW$ and $\NodesW'$ be as in \cref{game-split-nodes}, let $\dprb$ be an environment requirement of $\diagramD$, and let $\auxStrategy$ be an auxiliary strategy of $\diagramD$.
  Assume that, for every player $\playerAlpha$ and every node $\nodev$ with a port in which $\playerAlpha$ is interested, at least one of the following two conditions holds.
  Without loss of generality, suppose $\nodev \in \NodesW$.
  \begin{enumerate}
    \item The player $\playerAlpha$ designs no node of  $\NodesW'$, the part that does not contain $\nodev$.
    \item The implementations of $\nodev$ have one operating point each, and $\auxStrategy$ takes the single operating point of the implementation at $\nodev$.
  \end{enumerate}
  Then the auxiliary strategy $\readMap \mapFollowing \auxStrategy$ of $\cdGameOf{\diagramD_{\NodesW}} \interconnectOf{\EdgesE_{\NodesW, \NodesW'}} \cdGameOf{\diagramD_{\NodesW'}}$ has no spillover for $\dprb$.
\end{lemma}

\seeproof{lem:no-spillover-least-pick}
The assumption concerns only the nodes at which a player could cause spillover.
No spillover asks that a player who changes its actions in one part keep its outcome in the other part.
This outcome consists of the values at the ports of interest of the player at the nodes of the other part.
A player who designs no node of the first part has a single action there, so the assumption asks nothing of this player at the nodes of the other part.
A player who designs a node of the first part keeps the implementations of the nodes of the other part when it changes its actions in the first part.
The assumption makes the value at each of its ports of interest in the other part the entry of the single operating point of the implementation, so the value stays the same.
At every other node, the auxiliary strategy may pick any admitted value.
An auxiliary strategy that takes the single operating point of the implementation can be one on which the players agree, as in \cref{ex:need-actions} in the appendix, or one on which they do not, as payment at cost.
Payment at cost pays each supplier of the \glsuav the price of its catalog although the supplier would accept more.
When every node has one operating point and we pick the auxiliary strategy that takes the single operating point of the implementation at every node, the assumption holds for every interest function, and every player may be interested in ports of both parts.
At a node with several minimal points, such as an adder, the assumption asks that every player who is interested in a port of the node design nodes of the part of the node alone.

In stage~6, payment at cost has no spillover, because the only party that acts in one component and is interested in a port of the other, the software firm, cannot change the total cost by its choice of algorithm.

\begin{example}[UAV, stage 6: payment at cost has no spillover]
  \label{ex:drone-no-spillover}
  Consider the \glsuav of \cref{ex:drone-components} under the customer of stage~6 and payment at cost, the auxiliary strategy $\readMap \mapFollowing \auxStrategyShare{0}$.
  The condition of \cref{def:no-spillover} concerns the players who act in one component and are interested in a port of the other, and the software firm is the only such player.
  The algorithm of the software firm changes the kit power and the envelope and never the kit price, so no deviation of the software firm changes the total cost.
  By this direct check of \cref{def:no-spillover}, the auxiliary strategy $\readMap \mapFollowing \auxStrategyShare{0}$ has no spillover.
\end{example}

The check is direct because the assumption of \cref{lem:no-spillover-least-pick} fails.
The software firm is interested in the total cost of the bid, a node with several minimal points in the other component, so the \glsuav lies outside the sufficient condition of the lemma.
Like payment at cost, the full budget $\auxStrategyShare{1}$ has no spillover in stage~6, because the algorithm of the software firm changes neither the prices of the kits nor the largest total cost that the customer accepts.

The two theorems below fix one auxiliary strategy $\auxStrategyGame$ of the interconnection with no spillover, and each component plays under a restriction of that auxiliary strategy at the actions of the other component.

\begin{theorem}[Equilibria restrict to components]
  \label{equilibria-restrict-components}
  Let $\dprb$ be an environment requirement of $\cdGame = \cdGameOf{1} \interconnectOf{\EdgesE} \cdGameOf{2}$, and let $\auxStrategyGame$ be an auxiliary strategy of $\cdGame$ for $\dprb$ that has no spillover for $\dprb$.
  Let $\actionProfile^\eqlibrium$ be a Nash equilibrium of $\designGameOf{\cdGame}{\dprb}{\auxStrategyGame}$.
  Then, for each $c \in \set{1, 2}$ and every restriction $\auxStrategyGameOf{c}$ of $\auxStrategyGame$ to $\cdGameOf{c}$ at $\actionProfileOf{c'}^\eqlibrium$, the restriction $\actionProfileOf{c}^\eqlibrium$ is a Nash equilibrium of $\designGameOf{\cdGameOf{c}}{\dprbOf{c, \actionProfileOf{c'}^\eqlibrium}}{\auxStrategyGameOf{c}}$.
\end{theorem}

\seeproof{equilibria-restrict-components}
The theorem holds for infeasible equilibria as well, and for every overlap $\PlayersN_1 \setIntersection \PlayersN_2$ of the players.
A deviation of a player in one component alone is a deviation in the interconnection.
The condition of no spillover keeps the outcome of the player in the other component, so a deviation that pays in one component pays in the interconnection.
Without the condition, the deviation may lower the outcome of the player in the other component, and the equilibrium need not restrict.
The condition cannot be dropped, already for one player and two nodes, as \cref{ex:need-spillover-restrict} in the appendix shows.
There, an operator chooses a bus whose better version draws more power at a higher fee, and the operator wants a better bus and a lower fee.
The operator therefore cannot rank the two buses in the whole game, while in the game of the bus alone the better bus gives it a larger outcome.
The auxiliary strategy of \cref{ex:need-spillover-restrict} gives the operator its best outcome, so the condition cannot be dropped also under an auxiliary strategy on which the player agrees.
A restriction exists by part (i) of \cref{prop:aux-strategy-restriction}, so the restriction $\actionProfileOf{c}^\eqlibrium$ is an equilibrium of $\cdGameOf{c}$ under some auxiliary strategy for its induced requirement, in the sense that \cref{def:equilibrium-quantifiers} gives for a diagram.
This auxiliary strategy is built from $\auxStrategyGame$, and the players of the component need not agree on it, as the autonomy of \cref{ex:drone-composition} shows.
The text after \cref{ex:need-actions} in the appendix gives an example in which the player agrees on the restriction.

At an equilibrium of the \glsuav, the team of each component can check its own choices against the requirement that the other component induces, without the rest of the \glsuav.
Take the feasible \glsuav with the small airframe, no margin, standard cells, the LiDAR and the lite algorithm.
Once the platform is chosen, the kit may draw at most the power that the airframe supplies, and it may cost at most what the customer leaves after the airframe and the pack are paid.
These two limits are the specification that the team of the platform passes down to the team of the autonomy.
Neither the software firm nor the sensor maker gains by a change, because the deep algorithm exceeds the limit on the power and the LiDAR already sells at the limit on the price.
The autonomy is therefore at an equilibrium of its own game, under the payments of the whole \glsuav.
\Cref{ex:drone-composition} gives the requirements that the two components induce on each other.

\begin{table}[t]
  \centering
  \caption{Profiles of stage 6 of the delivery \glsuav and of its variant with the sensor of the integrator, in \cref{ex:drone-composition,ex:drone-components-compose,ex:drone-integrator-sensor}, with the total cost in \si{\priceUnit}.
    A mark says whether the action profile is a Nash equilibrium of the \glsuav, and whether its restriction to each component is a Nash equilibrium of the game of that component at its induced requirement.
    In the variant, the action of the integrator is its airframe, its margin and its sensor.}
  \label{tab:drone-composition}
  \footnotesize
  \setlength{\tabcolsep}{3pt}
  \begin{tabular}{@{}llcccc@{}}
    \toprule
    & Action profile & Total cost & UAV & Platform & Autonomy \\
    \midrule
    Stage 6 & small/0, standard, LiDAR, lite & $6$ & yes & yes & yes \\
    & large/0, standard, LiDAR, lite & $8$ & yes & yes & yes \\
    & small/0, dense, camera, lite & $5$ & no & no & yes \\
    \midrule
    Variant & small/0/LiDAR, standard, lite & $6$ & no & yes & yes \\
    & large/0/LiDAR, standard, lite & $8$ & no & yes & yes \\
    \bottomrule
  \end{tabular}
\end{table}

\begin{example}[UAV, stage 6: an equilibrium restricted to the components]
  \label{ex:drone-composition}
  Consider the feasible equilibrium
  \begin{equation*}
    \actionProfile = \tup{\designOption{small}/0, \designOption{standard}, \designOption{lidar}, \designOption{lite}}
  \end{equation*}
  of the \glsuav of \cref{ex:drone-components} under payment at cost.
  At the platform actions $\designOption{small}/0$ and $\designOption{standard}$, the requirement that the customer induces on the autonomy accepts exactly a kit power of at most \SI{20}{\watt} with a kit price of at most \SI{3}{\priceUnit}, at every envelope.
  The small airframe supplies \SI{20}{\watt}, and its payload of \SI{1}{\kilogram} rules out the night tier.
  In the basic tier, the airframe at \SI{2}{\priceUnit} and the pack at \SI{1}{\priceUnit} leave \SI{3}{\priceUnit} for the kit.
  At the autonomy actions $\designOption{lidar}$ and $\designOption{lite}$, the requirement induced on the platform accepts exactly the designs that meet three conditions.
  The avionics power is at least \SI{20}{\watt}, the amount for the kit is at least \SI{3}{\priceUnit}, and the payload and the total cost meet one of the two tiers, since the kit reaches the envelope $\designOption{night}$.
  In the game of the autonomy under its induced requirement, the deep algorithm breaks the limit of \SI{20}{\watt}, and the LiDAR with the lite algorithm gives the sensor maker \SI{3}{\priceUnit}, the most that the requirement accepts.
  The restriction of $\actionProfile$ is therefore an equilibrium of that game, as \cref{equilibria-restrict-components} predicts.
  With the camera, the restriction pays the sensor maker the price of \SI{1}{\priceUnit} of its kit, while the induced requirement accepts a kit price of up to \SI{3}{\priceUnit}.
  The sensor maker, the only player with an outcome in the autonomy, would choose an auxiliary strategy of the autonomy that pays \SI{3}{\priceUnit} for the camera as well.
  The players of the autonomy would therefore not agree on the restriction.
\end{example}

The first row of \cref{tab:drone-composition} records that this action profile and its two restrictions are equilibria.
\Cref{equilibria-restrict-components} applies to the restriction of payment at cost although the players of the autonomy would not agree on it, and its assumption of no spillover holds by \cref{ex:drone-no-spillover}.

The converse needs a condition on the players as well.

\begin{theorem}[Equilibria compose]
  \label{equilibria-compose-components}
  Let $\dprb$ be an environment requirement of $\cdGame = \cdGameOf{1} \interconnectOf{\EdgesE} \cdGameOf{2}$, and let $\auxStrategyGame$ be an auxiliary strategy of $\cdGame$ for $\dprb$ that has no spillover for $\dprb$.
  Assume that every player $\playerAlpha \in \PlayersN_1 \setIntersection \PlayersN_2$ has a single action in one of the two components, that is, $\impSetOf{1, \playerAlpha}$ or $\impSetOf{2, \playerAlpha}$ is a singleton.
  Let $\actionProfile$ be an action profile of $\cdGame$ such that, for each $c \in \set{1, 2}$, the restriction $\actionProfileOf{c}$ is a Nash equilibrium of $\designGameOf{\cdGameOf{c}}{\dprbOf{c, \actionProfileOf{c'}}}{\auxStrategyGameOf{c}}$ for a restriction $\auxStrategyGameOf{c}$ of $\auxStrategyGame$ to $\cdGameOf{c}$ at $\actionProfileOf{c'}$.
  Then $\actionProfile$ is a Nash equilibrium of $\designGameOf{\cdGame}{\dprb}{\auxStrategyGame}$.
\end{theorem}

\seeproof{equilibria-compose-components}
Each assumption excludes one way in which a deviation in the interconnection can pay while no deviation in a single component does.
The assumption on the actions excludes a player who acts in both components, whose joint deviation in the two components can pay although no deviation in one component alone does.
The condition of no spillover excludes a player who acts in one component and gains in the other through the point that the auxiliary player picks.
The gain is absent from the game of the component in which the player acts.
Both assumptions allow a player who acts in one component and is interested in ports of both, as long as its deviations leave its outcome in the other component unchanged.
The two components play under restrictions of the same auxiliary strategy $\auxStrategyGame$.
The theorem does not apply to equilibria that the teams of the components find under auxiliary strategies of their own choice, because these auxiliary strategies need not be restrictions of one auxiliary strategy of the interconnection, as the supplier and the buyer of part (ii) of \cref{prop:aux-strategy-restriction} show.
Neither assumption can be dropped, already for one player and two nodes.
Without the condition of no spillover, equilibria of the components need not compose, as \cref{ex:need-spillover-compose} in the appendix shows.
There, the operator of the bus earns the fee and gains by the better bus, a gain that is absent from the game of the bus alone.
Without the assumption on the actions, equilibria of the components need not compose either, as \cref{ex:need-actions} shows.
There, one player designs a part and the part that supplies it, and only a joint upgrade of the two pays.
The auxiliary strategy of \cref{ex:need-actions} gives the player its best outcome, so the assumption on the actions cannot be dropped also under an auxiliary strategy on which the player agrees.
The auxiliary strategy of \cref{ex:need-spillover-compose} pays the least fee, which the operator would not choose.

When one party acts in both components, each component can be at an equilibrium while the \glsuav is not.
Let the integrator make the sensor itself and still want a high margin alone.
Take the \glsuav with the small airframe, no margin, standard cells, the LiDAR and the lite algorithm, whose total cost is the most that the customer accepts for its payload.
Inside the platform, the integrator cannot raise its margin, because the customer would reject the higher total cost.
Inside the autonomy, it gains nothing by the cheaper camera, because its margin is set in the platform.
The two changes together pay, because the camera lowers the total cost and the integrator can add the difference to its margin.
The equilibria of this variant still restrict to the components, because payment at cost has no spillover.
\Cref{ex:drone-integrator-sensor} gives the action profiles.

\begin{example}[UAV, stage 6: an integrator that acts in both components]
  \label{ex:drone-integrator-sensor}
  Consider the variant in the inset of \cref{fig:drone-components}, under the customer of stage~6 and payment at cost, in which the integrator makes the sensor itself, acts in both components and is interested in its margin alone.
  The auxiliary strategy $\readMap \mapFollowing \auxStrategyShare{0}$ still has no spillover, so each of the $12$ equilibria of the variant restricts to an equilibrium of the game of each component, by \cref{equilibria-restrict-components}.
  The assumption on the actions of \cref{equilibria-compose-components} fails for the integrator, and the composition fails as well.
  At $\tup{\designOption{small}/0/\designOption{lidar}, \allowbreak \designOption{standard}, \allowbreak \designOption{lite}}$, feasible at \SI{6}{\priceUnit}, the restriction to each component is an equilibrium of its game, since no deviation inside one component pays any player.
  The integrator still gains by the joint move to the camera with a margin of $1$ or \SI{2}{\priceUnit}, since the camera costs \SI{2}{\priceUnit} less than the LiDAR and the basic tier still accepts the \glsuav.
  The action profile $\tup{\designOption{large}/0/\designOption{lidar}, \allowbreak \designOption{standard}, \allowbreak \designOption{lite}}$, feasible at \SI{8}{\priceUnit}, fails through the joint moves to the same two actions $\designOption{small}/1/\designOption{camera}$ and $\designOption{small}/2/\designOption{camera}$ of the integrator.
  Three consistent but infeasible action profiles complete the five action profiles whose two restrictions are equilibria and that are no equilibrium of the variant.
\end{example}

With a separate sensor maker, the two feasible \glspluav of the example are equilibria of stage~6, and so are their restrictions, as \cref{tab:drone-composition} shows.
The assumption on the actions of \cref{equilibria-compose-components} thus separates the two versions of stage~6, and \cref{ex:need-actions} in the appendix shows the same need with a single player.

Under both assumptions of \cref{equilibria-compose-components}, the two theorems characterize the equilibria of an interconnection by the equilibria of its components.

\begin{corollary}[Equilibria of an interconnection]
  \label{equilibria-interconnection-characterization}
  Let $\dprb$ be an environment requirement of $\cdGame = \cdGameOf{1} \interconnectOf{\EdgesE} \cdGameOf{2}$, and let $\auxStrategyGame$ be an auxiliary strategy of $\cdGame$ for $\dprb$ that has no spillover for $\dprb$.
  Assume that every player $\playerAlpha \in \PlayersN_1 \setIntersection \PlayersN_2$ has a single action in one of the two components.
  Then an action profile $\actionProfile$ of $\cdGame$ is a Nash equilibrium of $\designGameOf{\cdGame}{\dprb}{\auxStrategyGame}$ if and only if, for each $c \in \set{1, 2}$, the restriction $\actionProfileOf{c}$ is a Nash equilibrium of $\designGameOf{\cdGameOf{c}}{\dprbOf{c, \actionProfileOf{c'}}}{\auxStrategyGameOf{c}}$ for a restriction $\auxStrategyGameOf{c}$ of $\auxStrategyGame$ to $\cdGameOf{c}$ at $\actionProfileOf{c'}$.
\end{corollary}

\begin{proof}
  The direction from the interconnection to its components is \cref{equilibria-restrict-components}, applied to a restriction that part (i) of \cref{prop:aux-strategy-restriction} provides, and the converse is \cref{equilibria-compose-components}.
\end{proof}
The corollary uses one auxiliary strategy $\auxStrategyGame$ for the interconnection and its restrictions for the components, so the teams of the components check their equilibria under auxiliary strategies that they need not have chosen.
In the variant of \cref{ex:need-actions} with a second player, which the text after that example gives, the corollary applies, and both players agree on the auxiliary strategy and on its restrictions.

In stage~6, the checks of the two teams together decide whether the \glsuav is at an equilibrium.
A party could escape these checks in two ways, by changing its actions in both components at once, or by acting in one component and gaining in the other.
Every party designs in one component alone, and the software firm, the only party interested in a port of the other component, cannot change the total cost under payment at cost by its algorithm, as \cref{ex:drone-no-spillover} shows.
The equilibria of the \glsuav are therefore exactly the action profiles at which both components are at an equilibrium, each under the requirement that the other induces.

\begin{example}[UAV, stage 6: equilibria from the components]
  \label{ex:drone-components-compose}
  Consider the \glsuav of \cref{ex:drone-components} under the customer of stage~6 and payment at cost, whose auxiliary strategy $\readMap \mapFollowing \auxStrategyShare{0}$ has no spillover by \cref{ex:drone-no-spillover}.
  Every player acts in one component, so \cref{equilibria-interconnection-characterization} applies.
  The action profiles whose two restrictions are equilibria of the games of the components are exactly the $16$ equilibria of the \glsuav, as the first part of \cref{tab:drone-composition} illustrates.
\end{example}

On one diagram, one auxiliary strategy can have spillover while others have none, such as payment at cost and the full budget in stage~6.
Let the basic tier accept a total cost of \SI{7}{\priceUnit} in place of \SI{6}{\priceUnit}, and let the customer pay the cost plus the margin for the lite algorithm and its full budget for the deep one.
Where the customer accepts both algorithms with a full budget above the cost plus the margin, the software firm raises the total cost in the platform by choosing the deep algorithm in the autonomy, and it gains.
This auxiliary strategy therefore has spillover.
The conclusions of \cref{equilibria-restrict-components,equilibria-compose-components} hold under this auxiliary strategy all the same.
The condition of no spillover is therefore not necessary for them, although it is sufficient for the restriction and, with the assumption on the actions, for the composition.
\Cref{ex:drone-spillover} gives the customer and the total costs.

\begin{example}[UAV, stage 6: an auxiliary strategy with spillover]
  \label{ex:drone-spillover}
  Consider a second variant of stage~6, with a separate sensor maker, under an auxiliary strategy whose share depends on the action profile.
  Let the basic tier of the customer accept a total cost of at most \SI{7}{\priceUnit}.
  Let the auxiliary player take payment at cost plus the margin when the software firm chooses the lite algorithm and the full budget when it chooses the deep one.
  With the large airframe, a margin of $0$, the standard cells and the camera, the lite algorithm gives the total cost \SI{6}{\priceUnit} and the deep algorithm the total cost \SI{7}{\priceUnit}, both on the basic tier.
  The surplus of \SI{1}{\priceUnit} goes to the sensor maker, whose kit at \SI{1}{\priceUnit} is cheaper than the pack at \SI{2}{\priceUnit}.
  The software firm acts in the autonomy and strictly gains in the platform by the deep algorithm, so this auxiliary strategy has spillover.
  Under this customer, payment at cost still has no spillover, because the algorithm of the software firm still changes neither the prices of the kits nor the largest total cost that the customer accepts.
  The equilibria of the variant are those of payment at cost plus the margin under the same customer, every equilibrium restricts to an equilibrium of each component, and every action profile whose two restrictions are equilibria is an equilibrium of the \glsuav.
\end{example}

In other diagrams with spillover, an equilibrium need not restrict to the components, or equilibria of the components need not compose, as \cref{ex:need-spillover-restrict,ex:need-spillover-compose} in the appendix show.
Each of the two theorems therefore fails without the condition of no spillover, unless another condition takes its place.
{}
{}

The theorems then read as follows on a diagram, where the induced requirement is the specification passed down to the designers of a set of nodes.

\begin{corollary}[Equilibria on a set of nodes]
  \label{cor:equilibria-split-nodes}
  Let $\diagramD$, $\NodesW$ and $\NodesW'$ be as in \cref{game-split-nodes}, let $\dprb$ be an environment requirement of $\diagramD$, and let $\auxStrategy$ be an auxiliary strategy of $\diagramD$.
  For an action profile $\actionProfile$ of $\diagramD$, let $\dprbOf{\NodesW, \actionProfileOf{\NodesW'}}$ and $\dprbOf{\NodesW', \actionProfileOf{\NodesW}}$ be the requirements that $\dprb$ induces on $\cdGameOf{\diagramD_{\NodesW}}$ and $\cdGameOf{\diagramD_{\NodesW'}}$ in the interconnection of \cref{game-split-nodes}.
  \begin{enumerate}
    \item A valuation of $\diagramD_{\NodesW}$ lies in $\portValSetOf{\actionProfileOf{\NodesW}, \dprbOf{\NodesW, \actionProfileOf{\NodesW'}}}$ if and only if it consists of the values at the ports of the nodes in $\NodesW$ of a valuation in $\portValSetOf{\actionProfile, \dprb}$.
    Hence the map $\auxStrategyOf{\NodesW}$ that sends each action profile $\actionProfileOf{\NodesW}'$ of $\diagramD_{\NodesW}$ that satisfies $\dprbOf{\NodesW, \actionProfileOf{\NodesW'}}$ to the values of $\auxStrategy(\tup{\actionProfileOf{\NodesW}', \actionProfileOf{\NodesW'}}, \dprb)$ at the ports of the nodes in $\NodesW$ is an auxiliary strategy of $\diagramD_{\NodesW}$ for $\dprbOf{\NodesW, \actionProfileOf{\NodesW'}}$.
    The map $\readMap \mapFollowing \auxStrategyOf{\NodesW}$, with the read map of $\diagramD_{\NodesW}$, is a restriction of $\readMap \mapFollowing \auxStrategy$ to $\cdGameOf{\diagramD_{\NodesW}}$ at $\actionProfileOf{\NodesW'}$.
    \item If $\readMap \mapFollowing \auxStrategy$ has no spillover for $\dprb$, then every Nash equilibrium $\actionProfile^\eqlibrium$ of $\designGameOf{\diagramD}{\dprb}{\auxStrategy}$ restricts to a Nash equilibrium $\actionProfileOf{\NodesW}^\eqlibrium$ of $\designGameOf{\diagramD_{\NodesW}}{\dprbOf{\NodesW, \actionProfileOf{\NodesW'}^\eqlibrium}}{\auxStrategyOf{\NodesW}}$, where $\auxStrategyOf{\NodesW}$ is formed at $\actionProfileOf{\NodesW'}^\eqlibrium$.
    \item If moreover no player designs nodes in both $\NodesW$ and $\NodesW'$, then an action profile $\actionProfile$ is a Nash equilibrium of $\designGameOf{\diagramD}{\dprb}{\auxStrategy}$ if and only if $\actionProfileOf{\NodesW}$ and $\actionProfileOf{\NodesW'}$ are Nash equilibria of $\designGameOf{\diagramD_{\NodesW}}{\dprbOf{\NodesW, \actionProfileOf{\NodesW'}}}{\auxStrategyOf{\NodesW}}$ and $\designGameOf{\diagramD_{\NodesW'}}{\dprbOf{\NodesW', \actionProfileOf{\NodesW}}}{\auxStrategyOf{\NodesW'}}$.
  \end{enumerate}
\end{corollary}

\seeproof{cor:equilibria-split-nodes}
By part (i), the designers of the nodes in $\NodesW$ meet the rest of the diagram through the specification $\dprbOf{\NodesW, \actionProfileOf{\NodesW'}}$ alone, and the auxiliary player of the part picks what the auxiliary player of the whole diagram picks.
By parts (ii) and (iii), an equilibrium of the diagram can be checked on the parts, each against its specification, and the parts are usually much smaller than the diagram.
The analysis of the equilibria is thus modular, as the \glspldp are, under the conditions of \cref{equilibria-restrict-components,equilibria-compose-components}.
The corollary holds for every auxiliary strategy $\auxStrategy$ of the diagram.
The part $\diagramD_{\NodesW}$ then uses the auxiliary strategy $\auxStrategyOf{\NodesW}$, which takes at each action profile the values that $\auxStrategy$ gives the ports of the part.
The designers of the part may prefer another auxiliary strategy, as the autonomy of \cref{ex:drone-composition} shows.
A part that chooses its auxiliary strategy by a rule of its own can pick values other than those that the whole diagram picks, as \cref{prop:pareto-strategy-restriction} in \cref{sec:computation-strategies} shows for one such rule.

\begin{remark}[Several compositions]
  \label{equilibria-nested-interconnections}
  A co-design game built by several interconnections and feedback compositions, such as the co-design game of a diagram in part (ii) of \cref{game-split-nodes}, can be analyzed one composition at a time.
  At each interconnection, \cref{def:induced-environment-requirement,def:aux-strategy-restriction} send the requirement, the actions of one component and the auxiliary strategy to a requirement and an auxiliary strategy of the other component.
  At each feedback composition, \cref{def:induced-environment-requirement} and \cref{feedback-equilibria} send the requirement and the auxiliary strategy to those of the game inside.
  By \cref{equilibria-restrict-components,feedback-equilibria}, a Nash equilibrium of the whole game restricts to a Nash equilibrium of every game of the sequence against its requirement, when each auxiliary strategy that the sequence produces at an interconnection has no spillover.
  When each interconnection also meets the assumption on the actions of \cref{equilibria-compose-components}, the converse holds as well.
\end{remark}

By \cref{induced-environment-requirement-dp}, the environment of each component, which is the requirement that the rest of the system induces on it, is a \glsdp as well, so the analysis of a composition stays in the language of \glspldp.

%% file: figs/interconnection-series.tikz
\definecolor{cdF}{HTML}{0E8005}   %
\definecolor{cdR}{HTML}{B30306}   %
\definecolor{cdI}{HTML}{D6780A}   %
\definecolor{cdK}{HTML}{004D7F}   %
\definecolor{cdD}{HTML}{800080}   %
\providecommand{\cdImpl}[1]{\textcolor{cdI}{#1}}
\providecommand{\cdDtext}[1]{\textcolor{cdD}{#1}}
\providecommand{\cdFtext}[1]{\textcolor{cdF}{#1}}
\providecommand{\cdRtext}[1]{\textcolor{cdR}{#1}}
\providecommand{\cdKtext}[1]{\textcolor{cdK}{#1}}

\tikzset{
  cd/.style={font=\rmfamily, line cap=butt, line join=round, >=Stealth},
  dp/.style={draw, line width=1.1pt, rounded corners=7pt, fill=white, align=center, inner xsep=5pt, inner ysep=4pt},
  dp op/.style={dp, rounded corners=6pt, inner sep=2pt},
  dp container/.style={draw, line width=1.9pt, rounded corners=11pt, inner sep=0pt},
  cmp/.style={circle, draw, line width=0.6pt, fill=white, inner sep=0pt, minimum size=11.5pt, font=\scriptsize},
  cmp v/.style={cmp, rotate=90},
  F/.style={draw=cdF, line width=0.85pt},
  R/.style={draw=cdR, line width=0.85pt, dash pattern=on 0.7pt off 1.3pt},
  F dot/.style={-{Circle[length=4.2pt, width=4.2pt]}},
  R dot/.style={{Circle[length=4.2pt, width=4.2pt]}-},
  Fwire/.style={F, F dot},
  Rwire/.style={R, R dot},
  zoom/.style={draw, line width=0.8pt},
  stem/.style={draw, line width=0.9pt},
  choose/.style={draw, line width=1pt, fill=white, isosceles triangle, isosceles triangle apex angle=100,
                 shape border rotate=-90, inner sep=0pt, align=center, text=cdI},
  observe/.style={draw, line width=1pt, fill=white, rectangle, align=center, inner sep=3pt},
  F label/.style={text=cdF, inner sep=1pt, font=\tiny},
  R label/.style={text=cdR, inner sep=1pt, font=\tiny},
  I label/.style={text=cdI, inner sep=1pt, font=\tiny},
  K label/.style={text=cdK, inner sep=1pt, font=\tiny},
  F big/.style={text=cdF, font=\small\bfseries, inner sep=1pt},
  R big/.style={text=cdR, font=\small\bfseries, inner sep=1pt},
  I big/.style={text=cdI, font=\small, inner sep=1pt},
}

\begin{tikzpicture}[cd, Iwire/.style={draw=cdI, line width=0.85pt}]
  \node[dp container, minimum width=8.4cm, minimum height=4.0cm] (G) at (1.9,-0.1) {};
  \node[K label, font=\small, anchor=south west] at (G.north west) {$\mathsf{realize}(a)$};
  \node[dp, minimum width=2.1cm, minimum height=1.1cm, font=\small] (b1) at (0,0) {$\mathsf{realize}_1(a_1)$};
  \node[dp, minimum width=2.1cm, minimum height=1.1cm, font=\small] (b2) at (4.6,0) {$\mathsf{realize}_2(a_2)$};
  \node[cmp] (n) at (2.3,0) {$\preceq$};
  \node[dp op, minimum width=0.5cm, minimum height=0.5cm, font=\small] (px) at (2.3,1.25) {$\times$};
  \node[dp op, minimum width=0.5cm, minimum height=1.0cm, font=\small] (po) at (-1.7,-1.3) {$\times$};

  \coordinate (iin) at (2.3,2.6);
  \draw[Iwire] (iin) -- (px.north);
  \node[font=\scriptsize, anchor=west] at ($(iin)+(0.05,-0.2)$) {$\prod_{\alpha \in \mathcal{N}} I_\alpha$};
  \draw[Iwire] (px.west) -| (b1.north);
  \node[font=\scriptsize, anchor=south] at (1.0,1.27) {$\prod_{\alpha \in \mathcal{N}_1} I_{1,\alpha}$};
  \draw[Iwire] (px.east) -| (b2.north);
  \node[font=\scriptsize, anchor=south] at (3.6,1.27) {$\prod_{\alpha \in \mathcal{N}_2} I_{2,\alpha}$};

  \coordinate (fin) at (-4.3,0);
  \draw[Fwire] (fin) -- (b1.west);
  \node[font=\scriptsize, anchor=south west] at (fin) {$F_1$};

  \draw[Rwire] (b1.east) -- (n);
  \draw[Fwire] (n) -- (b2.west);
  \node[font=\scriptsize, anchor=south] at ($(n.north)+(0,0.02)$) {$R_1 = F_2$};

  \draw[Rwire] (b2.east) -- ++(1.8,0) coordinate (rout);
  \node[font=\scriptsize, anchor=south east] at (rout) {$R_2$};

  \coordinate (oin) at (-4.3,-2.5);
  \draw[Fwire] (oin) -| (po.south);
  \node[font=\scriptsize, anchor=south west] at (oin) {$\prod_{\alpha \in \mathcal{N}} O_\alpha$};
  \coordinate (o1lev) at (0,-0.95);
  \draw[Fwire] (po.east |- o1lev) -| (b1.south);
  \node[font=\scriptsize, anchor=north] at (-0.42,-0.98) {$\prod_{\alpha \in \mathcal{N}_1} O_{1,\alpha}$};
  \coordinate (o2lev) at (0,-1.65);
  \draw[Fwire] (po.east |- o2lev) -| (b2.south);
  \node[font=\scriptsize, anchor=south] at (2.3,-1.63) {$\prod_{\alpha \in \mathcal{N}_2} O_{2,\alpha}$};
\end{tikzpicture}

%% file: figs/interconnection-parallel.tikz
\definecolor{cdF}{HTML}{0E8005}   %
\definecolor{cdR}{HTML}{B30306}   %
\definecolor{cdI}{HTML}{D6780A}   %
\definecolor{cdK}{HTML}{004D7F}   %
\definecolor{cdD}{HTML}{800080}   %
\providecommand{\cdImpl}[1]{\textcolor{cdI}{#1}}
\providecommand{\cdDtext}[1]{\textcolor{cdD}{#1}}
\providecommand{\cdFtext}[1]{\textcolor{cdF}{#1}}
\providecommand{\cdRtext}[1]{\textcolor{cdR}{#1}}
\providecommand{\cdKtext}[1]{\textcolor{cdK}{#1}}

\tikzset{
  cd/.style={font=\rmfamily, line cap=butt, line join=round, >=Stealth},
  dp/.style={draw, line width=1.1pt, rounded corners=7pt, fill=white, align=center, inner xsep=5pt, inner ysep=4pt},
  dp op/.style={dp, rounded corners=6pt, inner sep=2pt},
  dp container/.style={draw, line width=1.9pt, rounded corners=11pt, inner sep=0pt},
  cmp/.style={circle, draw, line width=0.6pt, fill=white, inner sep=0pt, minimum size=11.5pt, font=\scriptsize},
  cmp v/.style={cmp, rotate=90},
  F/.style={draw=cdF, line width=0.85pt},
  R/.style={draw=cdR, line width=0.85pt, dash pattern=on 0.7pt off 1.3pt},
  F dot/.style={-{Circle[length=4.2pt, width=4.2pt]}},
  R dot/.style={{Circle[length=4.2pt, width=4.2pt]}-},
  Fwire/.style={F, F dot},
  Rwire/.style={R, R dot},
  zoom/.style={draw, line width=0.8pt},
  stem/.style={draw, line width=0.9pt},
  choose/.style={draw, line width=1pt, fill=white, isosceles triangle, isosceles triangle apex angle=100,
                 shape border rotate=-90, inner sep=0pt, align=center, text=cdI},
  observe/.style={draw, line width=1pt, fill=white, rectangle, align=center, inner sep=3pt},
  F label/.style={text=cdF, inner sep=1pt, font=\tiny},
  R label/.style={text=cdR, inner sep=1pt, font=\tiny},
  I label/.style={text=cdI, inner sep=1pt, font=\tiny},
  K label/.style={text=cdK, inner sep=1pt, font=\tiny},
  F big/.style={text=cdF, font=\small\bfseries, inner sep=1pt},
  R big/.style={text=cdR, font=\small\bfseries, inner sep=1pt},
  I big/.style={text=cdI, font=\small, inner sep=1pt},
}

\begin{tikzpicture}[cd, Iwire/.style={draw=cdI, line width=0.85pt}, gap/.style={draw=white, line width=3pt}]
  \node[dp container, minimum width=4.6cm, minimum height=6.3cm] (G) at (-0.15,0.05) {};
  \node[K label, font=\small, anchor=south west] at (G.north west) {$\mathsf{realize}(a)$};
  \node[dp, minimum width=2.1cm, minimum height=1.1cm, font=\small] (b1) at (0,1.3) {$\mathsf{realize}_1(a_1)$};
  \node[dp, minimum width=2.1cm, minimum height=1.1cm, font=\small] (b2) at (0,-1.3) {$\mathsf{realize}_2(a_2)$};
  \node[dp op, minimum width=0.5cm, minimum height=0.5cm, font=\small] (px) at (0,2.75) {$\times$};
  \node[dp op, minimum width=0.5cm, minimum height=0.5cm, font=\small] (po) at (-2.0,-2.6) {$\times$};

  \coordinate (f1) at (-4.4,1.3);
  \draw[Fwire] (f1) -- (b1.west);
  \node[font=\scriptsize, anchor=south west] at (f1) {$F_1$};
  \draw[Rwire] (b1.east) -- ++(1.9,0) coordinate (r1);
  \node[font=\scriptsize, anchor=south east] at (r1) {$R_1$};
  \coordinate (f2) at (-4.4,-1.3);
  \draw[Fwire] (f2) -- (b2.west);
  \node[font=\scriptsize, anchor=south west] at (f2) {$F_2$};
  \draw[Rwire] (b2.east) -- ++(1.9,0) coordinate (r2);
  \node[font=\scriptsize, anchor=south east] at (r2) {$R_2$};

  \coordinate (iin) at (0,4.0);
  \draw[Iwire] (iin) -- (px.north);
  \node[font=\scriptsize, anchor=west] at ($(iin)+(0.05,-0.25)$) {$\prod_{\alpha \in \mathcal{N}} I_\alpha$};
  \draw[Iwire] (px.south) -- (b1.north);
  \node[font=\scriptsize, anchor=west] at (0.05,2.2) {$\prod_{\alpha \in \mathcal{N}_1} I_{1,\alpha}$};
  \coordinate (ilane) at (1.85,0);
  \draw[gap] ($(ilane |- r1)+(0,-0.2)$) -- ($(ilane |- r1)+(0,0.2)$);
  \draw[Iwire] (px.east) -| (ilane) -| (b2.north);
  \node[font=\scriptsize, anchor=south] at (0.9,0.02) {$\prod_{\alpha \in \mathcal{N}_2} I_{2,\alpha}$};

  \coordinate (oin) at (-4.4,-3.5);
  \draw[Fwire] (oin) -| (po.south);
  \node[font=\scriptsize, anchor=south west] at (oin) {$\prod_{\alpha \in \mathcal{N}} O_\alpha$};
  \coordinate (o1lev) at (0,0.3);
  \draw[gap] ($(po.north |- f2)+(0,-0.2)$) -- ($(po.north |- f2)+(0,0.2)$);
  \draw[Fwire] (po.north) |- (b1.south |- o1lev) -- (b1.south);
  \node[font=\scriptsize, anchor=north] at (-1.0,0.25) {$\prod_{\alpha \in \mathcal{N}_1} O_{1,\alpha}$};
  \draw[Fwire] (po.east) -| (b2.south);
  \node[font=\scriptsize, anchor=south] at (-0.85,-2.58) {$\prod_{\alpha \in \mathcal{N}_2} O_{2,\alpha}$};
\end{tikzpicture}

%% file: figs/interconnection-feedback.tikz
\definecolor{cdF}{HTML}{0E8005}   %
\definecolor{cdR}{HTML}{B30306}   %
\definecolor{cdI}{HTML}{D6780A}   %
\definecolor{cdK}{HTML}{004D7F}   %
\definecolor{cdD}{HTML}{800080}   %
\providecommand{\cdImpl}[1]{\textcolor{cdI}{#1}}
\providecommand{\cdDtext}[1]{\textcolor{cdD}{#1}}
\providecommand{\cdFtext}[1]{\textcolor{cdF}{#1}}
\providecommand{\cdRtext}[1]{\textcolor{cdR}{#1}}
\providecommand{\cdKtext}[1]{\textcolor{cdK}{#1}}

\tikzset{
  cd/.style={font=\rmfamily, line cap=butt, line join=round, >=Stealth},
  dp/.style={draw, line width=1.1pt, rounded corners=7pt, fill=white, align=center, inner xsep=5pt, inner ysep=4pt},
  dp op/.style={dp, rounded corners=6pt, inner sep=2pt},
  dp container/.style={draw, line width=1.9pt, rounded corners=11pt, inner sep=0pt},
  cmp/.style={circle, draw, line width=0.6pt, fill=white, inner sep=0pt, minimum size=11.5pt, font=\scriptsize},
  cmp v/.style={cmp, rotate=90},
  F/.style={draw=cdF, line width=0.85pt},
  R/.style={draw=cdR, line width=0.85pt, dash pattern=on 0.7pt off 1.3pt},
  F dot/.style={-{Circle[length=4.2pt, width=4.2pt]}},
  R dot/.style={{Circle[length=4.2pt, width=4.2pt]}-},
  Fwire/.style={F, F dot},
  Rwire/.style={R, R dot},
  zoom/.style={draw, line width=0.8pt},
  stem/.style={draw, line width=0.9pt},
  choose/.style={draw, line width=1pt, fill=white, isosceles triangle, isosceles triangle apex angle=100,
                 shape border rotate=-90, inner sep=0pt, align=center, text=cdI},
  observe/.style={draw, line width=1pt, fill=white, rectangle, align=center, inner sep=3pt},
  F label/.style={text=cdF, inner sep=1pt, font=\tiny},
  R label/.style={text=cdR, inner sep=1pt, font=\tiny},
  I label/.style={text=cdI, inner sep=1pt, font=\tiny},
  K label/.style={text=cdK, inner sep=1pt, font=\tiny},
  F big/.style={text=cdF, font=\small\bfseries, inner sep=1pt},
  R big/.style={text=cdR, font=\small\bfseries, inner sep=1pt},
  I big/.style={text=cdI, font=\small, inner sep=1pt},
}

\begin{tikzpicture}[cd, Iwire/.style={draw=cdI, line width=0.85pt}, gap/.style={draw=white, line width=3pt}]
  \node[dp container, minimum width=4.3cm, minimum height=3.8cm] (G) at (0.05,-0.3) {};
  \node[K label, font=\small, anchor=south west] at (G.north west) {$\mathsf{realize}'(a)$};
  \node[dp, minimum width=2.1cm, minimum height=1.4cm, font=\small] (b) at (0,0) {$\mathsf{realize}(a)$};
  \node[cmp] (n) at (0,-1.75) {$\succeq$};
  \coordinate (high) at (-4.2,0.3);
  \coordinate (low) at (0,-0.3);

  \coordinate (iin) at (0,2.4);
  \draw[Iwire] (iin) -- (b.north);
  \node[font=\scriptsize, anchor=west] at ($(iin)+(0.05,-0.25)$) {$\prod_{\alpha \in \mathcal{N}} I_\alpha$};

  \draw[Fwire] (high) -- (b.west |- high);
  \node[font=\scriptsize, anchor=south west] at (high) {$F$};
  \draw[Rwire] (b.east |- high) -- ++(1.9,0) coordinate (rout);
  \node[font=\scriptsize, anchor=south east] at (rout) {$R$};

  \coordinate (lane) at (-1.65,0);
  \draw[Rwire] (b.east |- low) -- ++(0.75,0) |- (n);
  \draw[Fwire] (n) -| (lane |- low) -- (b.west |- low);
  \node[font=\scriptsize, anchor=south] at (-1.0,-1.73) {$Q$};

  \coordinate (oport) at ($(b.south west)!0.82!(b.south east)$);
  \coordinate (oin) at (-4.2,-2.6);
  \draw[gap] ($(oport |- n)+(-0.12,0)$) -- ($(oport |- n)+(0.12,0)$);
  \draw[Fwire] (oin) -| (oport);
  \node[font=\scriptsize, anchor=south west] at (oin) {$\prod_{\alpha \in \mathcal{N}} O_\alpha$};
\end{tikzpicture}

%% file: figs/drone-components.tikz
\definecolor{cdF}{HTML}{0E8005}%
\definecolor{cdR}{HTML}{B30306}%
\definecolor{cdI}{HTML}{D6780A}%
\definecolor{cdK}{HTML}{004D7F}%
\definecolor{cdD}{HTML}{800080}%
\providecommand{\cdImpl}[1]{\textcolor{cdI}{#1}}%
\providecommand{\cdDtext}[1]{\textcolor{cdD}{#1}}%
\providecommand{\cdFtext}[1]{\textcolor{cdF}{#1}}%
\providecommand{\cdRtext}[1]{\textcolor{cdR}{#1}}%
\providecommand{\cdKtext}[1]{\textcolor{cdK}{#1}}%

\tikzset{%
  cd/.style={font=\rmfamily, line cap=butt, line join=round, >=Stealth},%
  dp/.style={draw, line width=1.1pt, rounded corners=7pt, fill=white, align=center, inner xsep=5pt, inner ysep=4pt},%
  dp op/.style={dp, rounded corners=6pt, inner sep=2pt},%
  dp container/.style={draw, line width=1.9pt, rounded corners=11pt, inner sep=0pt},%
  cmp/.style={circle, draw, line width=0.6pt, fill=white, inner sep=0pt, minimum size=11.5pt, font=\scriptsize},%
  cmp v/.style={cmp, rotate=90},%
  F/.style={draw=cdF, line width=0.85pt},%
  R/.style={draw=cdR, line width=0.85pt, dash pattern=on 0.7pt off 1.3pt},%
  F dot/.style={-{Circle[length=4.2pt, width=4.2pt]}},%
  R dot/.style={{Circle[length=4.2pt, width=4.2pt]}-},%
  Fwire/.style={F, F dot},%
  Rwire/.style={R, R dot},%
  zoom/.style={draw, line width=0.8pt},%
  stem/.style={draw, line width=0.9pt},%
  choose/.style={draw, line width=1pt, fill=white, isosceles triangle, isosceles triangle apex angle=100,%
                 shape border rotate=-90, inner sep=0pt, align=center, text=cdI},%
  observe/.style={draw, line width=1pt, fill=white, rectangle, align=center, inner sep=3pt},%
  F label/.style={text=cdF, inner sep=1pt, font=\tiny},%
  R label/.style={text=cdR, inner sep=1pt, font=\tiny},%
  I label/.style={text=cdI, inner sep=1pt, font=\tiny},%
  K label/.style={text=cdK, inner sep=1pt, font=\tiny},%
  F big/.style={text=cdF, font=\small\bfseries, inner sep=1pt},%
  R big/.style={text=cdR, font=\small\bfseries, inner sep=1pt},%
  I big/.style={text=cdI, font=\small, inner sep=1pt},%
}%

\definecolor{cdPone}{HTML}{77AADD}%
\definecolor{cdPtwo}{HTML}{FFAABB}%
\definecolor{cdPthree}{HTML}{EEDD88}%
\definecolor{cdPfour}{HTML}{44BB99}%
\definecolor{cdPfive}{HTML}{99DDFF}%
\definecolor{cdPsix}{HTML}{BBCC33}%
\definecolor{cdPseven}{HTML}{AAAA00}%
\definecolor{cdPeight}{HTML}{DDDDDD}%
\definecolor{cdFactor}{HTML}{A05A08}%
\definecolor{cdNone}{HTML}{6A6A6A}%
\definecolor{cdMove}{HTML}{3C3C3C}%
\definecolor{cdComp}{HTML}{7A7A7A}%
\definecolor{cdNote}{HTML}{3C3C3C}%
\providecommand{\cdMax}{$\blacktriangle$}%
\providecommand{\cdMin}{$\blacktriangledown$}%
\providecommand{\cdBot}{$\bot$}%
\providecommand{\cdAssumed}{$^{\dagger}$}%
\tikzset{
  player marker/.style={draw=black, line width=0.5pt, inner sep=0pt, font=\scriptsize\bfseries, text=black},
  p1/.style={circle, minimum size=10pt, fill=cdPone},
  p2/.style={rectangle, minimum size=9pt, fill=cdPtwo},
  p3/.style={diamond, minimum size=11.5pt, fill=cdPthree},
  p4/.style={regular polygon, regular polygon sides=6, minimum size=11.5pt, fill=cdPfour},
  p5/.style={regular polygon, regular polygon sides=5, minimum size=12pt, fill=cdPfive},
  p6/.style={star, star points=6, star point ratio=1.55, minimum size=13pt, fill=cdPsix},
  p7/.style={regular polygon, regular polygon sides=5, shape border rotate=180, minimum size=12pt, fill=cdPseven},
  p8/.style={regular polygon, regular polygon sides=8, minimum size=11pt, fill=cdPeight},
  player name/.style={font=\scriptsize, inner sep=1pt, anchor=west},
  owner/.style={player marker},
  factor/.style={text=cdFactor, font=\scriptsize, inner sep=1pt, anchor=west, align=left},
  box name/.style={font=\small, inner sep=1pt, align=center},
  stripe rule/.style={draw=black!45, line width=0.4pt, dash pattern=on 2pt off 1.5pt},  %
  no owner/.style={text=cdNone, font=\scriptsize\itshape, inner sep=1pt},              %
  interest marker/.style={player marker},
  interest glyph/.style={font=\scriptsize, text=black, inner sep=0pt},
  interest none/.style={font=\scriptsize, text=cdNone, inner sep=0pt},
  F name/.style={F label, font=\scriptsize},
  R name/.style={R label, font=\scriptsize},
  req/.style={draw=black, line width=0.5pt, fill=white, rounded corners=1.5pt, inner sep=1.6pt, font=\scriptsize},
  req F/.style={req, text=cdF, anchor=east},
  req R/.style={req, text=cdR, anchor=west},
  move/.style={draw=cdMove, line width=0.6pt, rounded corners=3pt, fill=white, minimum height=0.62cm},
  move title/.style={text=cdMove, font=\scriptsize\bfseries, inner sep=1pt, anchor=west},
  sees/.style={text=cdMove, font=\scriptsize\itshape, inner sep=1pt, anchor=west},  %
  move arrow/.style={draw=cdMove, line width=0.9pt, -{Stealth[length=4pt, width=4pt]}},
  component/.style={draw=cdComp, line width=1.1pt, dash pattern=on 4pt off 2pt, rounded corners=9pt},
  component label/.style={text=cdComp, font=\scriptsize\itshape, fill=white, inner sep=1.5pt},
  note/.style={text=cdNote, font=\scriptsize, inner sep=1pt, align=left},
  box law/.style={font=\scriptsize, inner sep=1pt, align=center},
  req joint/.style={req F, align=center},
  agree rail/.style={draw=black, line width=0.7pt},
  agree dot/.style={circle, fill=black, draw=none, inner sep=0pt, minimum size=3.4pt},
  crossing gap/.style={draw=white, line width=3.4pt},  %
  sketch node/.style={circle, draw=cdMove, fill=white, line width=0.6pt, minimum size=11pt, inner sep=0pt, font=\scriptsize},
  sketch edge/.style={draw=cdMove, line width=0.8pt},
  sketch label/.style={font=\scriptsize, inner sep=1pt, fill=white},
  plot axis/.style={draw=black, line width=0.6pt, -{Stealth[length=4pt, width=4pt]}},
  plot label/.style={font=\scriptsize, inner sep=1pt},
  label leader/.style={draw=black!50, line width=0.4pt},                           %
  feasible set/.style={fill=black!12, draw=none},                                  %
  target line/.style={draw=black!70, line width=0.5pt},                            %
  best response/.style={draw=black, line width=1.5pt},                             %
  cap line/.style={draw=black!55, line width=0.6pt, dash pattern=on 3pt off 2pt},  %
  iterate/.style={circle, draw=black, fill=white, line width=0.5pt, inner sep=0pt, minimum size=4pt},
  iterate step/.style={draw=black!60, line width=0.5pt, -{Stealth[length=3pt, width=3pt]}},
  least point/.style={circle, fill=black, inner sep=0pt, minimum size=6pt},        %
  deviation/.style={draw=black, line width=0.8pt, -{Stealth[length=4.5pt, width=4.5pt]}},  %
}%

\begin{tikzpicture}[cd]
  \coordinate (rimL) at (-3.15,0);
  \coordinate (rimR) at (11.7,0);
  \coordinate (laneMR) at (5.45,0);     %
  \coordinate (laneMB) at (0,-1.95);    %
  \coordinate (laneML) at (-1.4,0);     %
  \coordinate (laneQ) at (-1.85,0);     %
  \coordinate (loopR) at (1.2,0);       %
  \coordinate (loopT) at (0,-3.75);     %
  \coordinate (laneCU) at (2.6,0);      %
  \coordinate (rowC) at (0,-2.75);      %
  \coordinate (laneCD) at (6.2,0);      %
  \coordinate (gap) at (0,-2.75);

  \coordinate (platNW) at (-2.85,2.3);
  \coordinate (platSE) at (11.3,-2.25);
  \coordinate (autNW) at (-2.85,-3.2);
  \coordinate (autSE) at (2.25,-6.45);

  \draw[component] (platNW) rectangle (platSE);
  \node[component label] at ([xshift=17mm]platNW) {component \emph{platform}};
  \draw[component] (autNW) rectangle (autSE);
  \node[component label] at ([xshift=-17mm]autSE) {component \emph{autonomy}};

  \node[move, minimum width=10.2cm] (st1) at (0.8,2.95) {};
  \node[move title] at ([xshift=1.5mm]st1.west) {move 1};
  \node[player marker, p1] (k1) at ([xshift=14mm]st1.west) {1}; \node[player name] at ([xshift=0.6mm]k1.east) {integrator};
  \node[player marker, p2] (k2) at ([xshift=32.5mm]st1.west) {2}; \node[player name] at ([xshift=0.6mm]k2.east) {battery supplier};
  \node[player marker, p3] (k3) at ([xshift=58mm]st1.west) {3}; \node[player name] at ([xshift=0.6mm]k3.east) {sensor maker};
  \node[player marker, p4] (k4) at ([xshift=80.5mm]st1.west) {4}; \node[player name] at ([xshift=0.6mm]k4.east) {software firm};
  \node[move, minimum width=5.5cm] (st2) at (9.15,2.95) {};
  \node[move title] at ([xshift=1.5mm]st2.west) {move 2};
  \node[player marker, p8] (ka) at ([xshift=14mm]st2.west) {a}; \node[player name] (kaN) at ([xshift=0.6mm]ka.east) {auxiliary};
  \node[sees] (sees2) at ([xshift=1.5mm]kaN.east) {sees};
  \node[player marker, p1] at ([xshift=2.6mm]sees2.east) {1};
  \node[player marker, p2] at ([xshift=6.6mm]sees2.east) {2};
  \node[player marker, p3] at ([xshift=10.8mm]sees2.east) {3};
  \node[player marker, p4] at ([xshift=15.2mm]sees2.east) {4};
  \draw[move arrow] (st1.east) -- (st2.west);

  \node[dp, minimum width=2.1cm, minimum height=2.8cm] (A) at (0,0) {};
  \node[box name] at ([yshift=-3.4mm]A.north) {Airframe};
  \node[owner, p1] (A1) at ([xshift=3.6mm, yshift=3.6mm]A.south west) {1};
  \node[factor] at ([xshift=0.8mm]A1.east) {airframe $a$};

  \node[dp, minimum width=1.9cm, minimum height=2.0cm] (B) at (4.15,-0.45) {};
  \node[box name] at ([yshift=-3.4mm]B.north) {Battery};
  \draw[stripe rule] ($(B.north west)!0.36!(B.south west)$) -- ($(B.north east)!0.36!(B.south east)$);
  \draw[stripe rule] ($(B.north west)!0.68!(B.south west)$) -- ($(B.north east)!0.68!(B.south east)$);
  \node[owner, p2] (B2) at ([xshift=3.6mm, yshift=9.6mm]B.south west) {2};
  \node[factor] at ([xshift=0.8mm]B2.east) {cells $b$};
  \node[owner, p8] (Ba) at ([xshift=3.6mm, yshift=3.2mm]B.south west) {a};
  \node[factor] at ([xshift=0.8mm]Ba.east) {pack $\bar E$};

  \node[dp, minimum width=1.9cm, minimum height=3.6cm] (D) at (8.45,-0.2) {};
  \node[box name] (DN) at ([yshift=-3.4mm]D.north) {Bid};
  \node[box law, anchor=north] at ([yshift=-0.8mm]DN.south) {$c \succeq \bar c_1 + \bar c_2$\\$+\, \bar c_3 + \mu$\\$\bar\mu \preceq \mu$};
  \draw[stripe rule] ($(D.north west)!0.55!(D.south west)$) -- ($(D.north east)!0.55!(D.south east)$);
  \draw[stripe rule] ($(D.north west)!0.78!(D.south west)$) -- ($(D.north east)!0.78!(D.south east)$);
  \node[owner, p1] (D1) at ([xshift=3.6mm, yshift=12mm]D.south west) {1};
  \node[factor] at ([xshift=0.8mm]D1.east) {margin $\mu$};
  \node[owner, p8] (Da) at ([xshift=3.6mm, yshift=4mm]D.south west) {a};
  \node[factor] at ([xshift=0.8mm]Da.east) {total cost $c$};

  \node[dp, minimum width=2.3cm, minimum height=1.9cm] (K) at (-0.3,-5.1) {};
  \node[box name] at ([yshift=-3.4mm]K.north) {Perception};
  \draw[stripe rule] ($(K.north west)!0.38!(K.south west)$) -- ($(K.north east)!0.38!(K.south east)$);
  \draw[stripe rule] ($(K.north west)!0.69!(K.south west)$) -- ($(K.north east)!0.69!(K.south east)$);
  \node[owner, p3] (K3) at ([xshift=3.6mm, yshift=8.9mm]K.south west) {3};
  \node[factor] at ([xshift=0.8mm]K3.east) {sensor $s$};
  \node[owner, p4] (K4) at ([xshift=3.6mm, yshift=3.0mm]K.south west) {4};
  \node[factor] at ([xshift=0.8mm]K4.east) {algorithm $g$};

  \coordinate (aP) at ($(A.north west)!0.2!(A.south west)$);
  \draw[Fwire] (aP -| rimL) -- (aP);
  \node[req F] at (aP -| rimL) {$p \succeq \hat p$};
  \node[F name, anchor=north east] at ([xshift=-1.2mm, yshift=-0.8mm]aP) {payload $p$};

  \coordinate (kW) at ($(K.north west)!0.5!(K.south west)$);
  \draw[Fwire] (kW -| rimL) -- (kW);
  \node[req F] at (kW -| rimL) {$w \succeq \hat w$};
  \node[F name, anchor=north east] at ([xshift=-1.2mm, yshift=-0.8mm]kW) {envelope $w$};

  \node[cmp] (nE) at (2.45,-0.02) {$\preceq$};
  \coordinate (aE) at (A.east |- nE);
  \coordinate (bE) at (B.west |- nE);
  \draw[Rwire] (aE) -- (nE.west);
  \draw[Fwire] (nE.east) -- (bE);
  \node[R name, anchor=south west] at ([xshift=1.2mm]aE) {energy $E$};
  \node[F name, anchor=south east] at ([xshift=-1.2mm]bE) {$\bar E$};

  \node[cmp] (nM) at (2.45,0 |- laneMB) {$\succeq$};
  \coordinate (bM) at ($(B.north east)!0.72!(B.south east)$);
  \coordinate (aM) at ($(A.north west)!0.7!(A.south west)$);
  \draw[Rwire] (bM) -- (bM -| laneMR) |- (nM.east);
  \draw[Fwire] (nM.west) -- (nM -| laneML) |- (aM);
  \node[R name, anchor=south west] at ([xshift=2mm]nM.east) {pack mass $m$};
  \node[F name, anchor=south east] at ([xshift=-2mm]nM.west) {battery bay $\bar m$};

  \node[cmp v] (nQ) at (laneQ |- gap) {$\preceq$};
  \coordinate (kQ) at ($(K.north east)!0.25!(K.south east)$);
  \coordinate (aQ) at ($(A.north west)!0.48!(A.south west)$);
  \draw[Rwire] (kQ) -- (kQ -| loopR) |- (loopT -| laneQ) -- (nQ.west);
  \draw[Fwire] (nQ.east) |- (aQ);
  \node[R name, anchor=south] at (-0.3,0 |- loopT) {power $q$};
  \node[F name, anchor=south east] at ([xshift=-1.2mm]aQ) {avionics $\bar q$};

  \coordinate (aC) at ($(A.north east)!0.16!(A.south east)$);
  \node[cmp] (nC1) at (6.8,0 |- aC) {$\preceq$};
  \coordinate (dA) at (D.west |- nC1);
  \draw[Rwire] (aC) -- (nC1.west);
  \draw[Fwire] (nC1.east) -- (dA);
  \node[R name, anchor=south west] at ([xshift=1.2mm]aC) {price $c_1$};
  \node[F name, anchor=south east] at ([xshift=-0.4mm]dA) {$\bar c_1$};

  \coordinate (bC) at ($(B.north east)!0.25!(B.south east)$);
  \node[cmp] (nC2) at (6.8,0 |- bC) {$\preceq$};
  \coordinate (dB) at (D.west |- nC2);
  \draw[Rwire] (bC) -- (nC2.west);
  \draw[Fwire] (nC2.east) -- (dB);
  \node[interest marker, p2] at ([xshift=3.2mm, yshift=2.5mm]bC) {2};
  \node[interest glyph] at ([xshift=6.4mm, yshift=2.5mm]bC) {\cdMax};
  \node[R name, anchor=north west] at ([xshift=1.2mm, yshift=-0.8mm]bC) {price $c_2$};
  \node[F name, anchor=south east] at ([xshift=-0.4mm]dB) {$\bar c_2$};

  \coordinate (kC) at ($(K.north east)!0.78!(K.south east)$);
  \node[cmp] (nC3) at (4.4,0 |- rowC) {$\preceq$};
  \coordinate (dK) at ($(D.north west)!0.7!(D.south west)$);
  \draw[Rwire] (kC) -- (kC -| laneCU) |- (nC3.west);
  \draw[Fwire] (nC3.east) -- (nC3 -| laneCD) |- (dK);
  \node[interest marker, p3] at ([xshift=3.2mm, yshift=2.5mm]kC) {3};
  \node[interest glyph] at ([xshift=6.4mm, yshift=2.5mm]kC) {\cdMax};
  \node[R name, anchor=north west] at ([xshift=1.2mm, yshift=-0.8mm]kC) {price $c_3$};
  \node[F name, anchor=south east] at ([xshift=-0.4mm]dK) {$\bar c_3$};

  \coordinate (dM) at ($(D.north west)!0.5!(D.north east)$);
  \draw[Fwire] ([yshift=5mm]dM) -- (dM);
  \node[interest marker, p1] at ([xshift=-6.2mm, yshift=3mm]dM) {1};
  \node[interest glyph] at ([xshift=-2.8mm, yshift=3mm]dM) {\cdMax};
  \node[F name, anchor=west] at ([xshift=1.2mm, yshift=2.5mm]dM) {margin $\bar\mu$};

  \coordinate (dC) at ($(D.north east)!0.44!(D.south east)$);
  \draw[Rwire] (dC) -- (dC -| rimR);
  \node[req R] at (dC -| rimR) {$c \preceq \hat c$};
  \node[interest marker, p4] at ([xshift=3.2mm, yshift=2.5mm]dC) {4};
  \node[interest glyph] at ([xshift=6.4mm, yshift=2.5mm]dC) {\cdMax};
  \node[R name, anchor=north west] at ([xshift=1.2mm, yshift=-0.8mm]dC) {total cost $c$};

  \node[note, anchor=north west] at (3.0,-3.2) {variant of the perception node};
  \node[dp, minimum width=2.3cm, minimum height=1.9cm] (K2) at (4.3,-5.45) {};
  \node[box name] at ([yshift=-3.4mm]K2.north) {Perception};
  \draw[stripe rule] ($(K2.north west)!0.38!(K2.south west)$) -- ($(K2.north east)!0.38!(K2.south east)$);
  \draw[stripe rule] ($(K2.north west)!0.69!(K2.south west)$) -- ($(K2.north east)!0.69!(K2.south east)$);
  \node[owner, p1] (K21) at ([xshift=3.6mm, yshift=8.9mm]K2.south west) {1};
  \node[factor] at ([xshift=0.8mm]K21.east) {sensor $s$};
  \node[owner, p4] (K24) at ([xshift=3.6mm, yshift=3.0mm]K2.south west) {4};
  \node[factor] at ([xshift=0.8mm]K24.east) {algorithm $g$};

  \node[note, anchor=north west] at (-4.3,-6.75) {player interest markers before \cdMax\ maximize the port\\
    dashed rules: one stripe per pick at a node};
\end{tikzpicture}

%% file: sections/case-study.tex
\section{Numerical case study}
\label{sec:case-study}

In this section, we compute the equilibria of two stages of the running example and discuss what they show.
Stage 4 adds the customer to the \glsuav.
We compare its equilibria with the best design of the resource criterion under payment at cost, the choice of a single designer who pays at cost and minimizes the total cost under the requirement of the customer.
Stage 5 adds the margin of the integrator and the motivations of the players, three choices of what each player wants that \cref{sec:case-study-motivations} lists.
We compute the equilibria of all $81$ games of this stage, one for each profile of motivations.

The case study answers four main questions about the \glsuav.
The first three answers hold under payment at cost, the auxiliary strategy that pays each supplier exactly the price of its part.
First, do the parties build the \glsuav that a single designer would choose?
This \glsuav, the cheapest one, is no equilibrium of stage 4, and it is an equilibrium of $3$ of the $81$ games of stage 5.
From the cheapest \glsuav, every party whose choice can raise the total cost has a way to gain by raising it, unless the party wants what the customer wants.
Second, how do the motivations of the parties change the equilibria and the split of the price that the customer pays?
The motivations decide which of the feasible \glspluav are equilibria, and these equilibria can differ in who receives what the customer pays above the total cost of the cheapest \glsuav.
Third, what does the customer control through the limits of its requirement?
When every party wants a gain of its own, the customer pays exactly its limit, so a lower limit lowers the price.
Whatever the parties want, a lower limit removes no equilibrium at which the project fails, and it can add some.
Fourth, what changes under another auxiliary strategy?
The feasible \glspluav that are equilibria can change, while the equilibria at which the project fails stay the same.
Four further subsections ask where the equilibria sit on the trade-off between what the \glsuav offers and what it costs, why some projects fail although feasible \glspluav exist, whether one co-design query returns equilibria of the \glsuav, and how a node that a solver or a simulator computes enters the game.
\Cref{sec:case-study-dynamics} gathers the case studies on the cost of the enumeration, on the motivations that give the same equilibria and on parties who improve one at a time.
These case studies use results of \cref{sec:computation-further} in the appendix.
\Cref{sec:case-study-lessons} collects what the case study shows.

Each of the nine subsections of \cref{tab:case-study-roadmap} opens with its question, its finding and the reason for it, and then gives the numbers.
The links to other parts of the paper that the numbers do not need come last.
The subsection on nodes computed by solvers and simulators gives no numbers.
\Cref{tab:case-study-roadmap} lists, for each subsection, the stage of the \glsuav and the results of the paper that it uses.

\begin{table}[t]
  \centering
  {}
  \caption{The questions of the case study, the stage of the \glsuav that answers each of them, and the results of the paper that each subsection uses or illustrates.
    The results of the row of \cref{sec:case-study-dynamics}, apart from \cref{lem:profitable-deviations-feasible}, and \cref{prop:enumeration} in the row of \cref{sec:case-study-computed-nodes} stand in the appendix.}
  \label{tab:case-study-roadmap}
  \footnotesize
  \begin{tabular}{@{}>{\raggedright\arraybackslash}p{\dimexpr0.17\linewidth-2\tabcolsep\relax}c>{\raggedright\arraybackslash}p{\dimexpr0.42\linewidth-2\tabcolsep\relax}>{\raggedright\arraybackslash}p{\dimexpr0.3\linewidth-2\tabcolsep\relax}@{}}
    \toprule
    Subsection & Stage & Question & Results \\
    \midrule
    \Cref{sec:case-study-customer} & $4$ & Do the parties build the \glsuav that a single designer would choose? & \cref{lem:least-resource-query,prop:optimal-designs-equilibria,rem:feasible-and-infeasible-equilibria} \\
    \Cref{sec:case-study-motivations} & $5$ & Which \glspluav are equilibria under which motivations, and who is paid? & \cref{thm:optimal-design-equilibrium,thm:shared-criterion-equilibrium,cor:pareto-designs-equilibria} \\
    \Cref{sec:case-study-tradeoffs} & $5$ & Where do the equilibria sit on the trade-off between what the \glsuav offers and what it costs? & \cref{cor:pareto-designs-equilibria,lem:equilibria-best-designs,lem:markup-limit} \\
    \Cref{sec:case-study-coalitions} & $5$ & Why do some projects fail although feasible \glspluav exist? & \cref{rem:feasible-and-infeasible-equilibria,lem:tighter-requirement} \\
    \Cref{sec:case-study-requirement} & $5$ & What does the customer control through its limits? & \cref{lem:tighter-requirement,cor:exact-specification,lem:markup-limit,rem:requirement-prices-equilibria,thm:optimal-design-equilibrium,cor:trade-off-requirement} \\
    \Cref{sec:case-study-strategies} & $4$, $5$ & What changes under another auxiliary strategy? & \cref{ex:drone-bid-spectrum,ex:drone-bid-rules,rem:feasible-and-infeasible-equilibria,lem:markup-limit} \\
    \Cref{sec:case-study-owned-ports} & $5$ & Does one co-design query return equilibria of the \glsuav? & \cref{thm:owned-ports-potential} \\
    \Cref{sec:case-study-dynamics} & $5$ & What does the enumeration cost, which motivations give the same equilibria, and do parties who improve one at a time reach an equilibrium? & \cref{lem:profitable-deviations-feasible}, \cref{prop:enumeration,lem:equivalent-interests,prop:potential-equilibria,thm:ranking-potential,cor:ranking-dynamics} \\
    \Cref{sec:case-study-computed-nodes} & & What if a node comes from a solver or a simulator? & \cref{sec:discussion-computation,prop:enumeration} \\
    \bottomrule
  \end{tabular}\par
  {}
\end{table}

A reader who meets the \glsuav here for the first time needs only the following facts, which \cref{ex:drone-codesign,ex:drone-codesign-customer} state for a single designer and \cref{ex:drone-least-pick,ex:drone-customer} state for the players.
\Cref{tab:case-study-parts} lists the numbers.
Four parties design a delivery \glsuav.
The integrator chooses a small or a large airframe, which carries a payload of $1$ or \SI{2}{\kilogram}, supplies power to the electronics and needs energy.
The battery supplier chooses standard or dense cells, and the pack stores exactly the energy that the airframe needs, at twice the price with dense cells, which weigh half as much.
The sensor maker chooses a camera or a LiDAR, and the software firm chooses a lite or a deep detection algorithm.
The pair of a sensor and an algorithm sets the power that the perception kit draws, which the airframe must supply, and the envelope, the conditions in which the \glsuav can fly.
The envelopes run from $\designOption{day}$, the smallest, through $\designOption{night}$ and $\designOption{rain}$ to $\designOption{all}$, the largest.
A \glsuav that flies at night cannot be ranked against one that flies in the rain.
Under payment at cost, the total cost that the customer pays is the sum of the prices of the airframe, the pack and the kit, to which the integrator adds its margin from stage 5 on.
The customer accepts a \glsuav in either of two tiers.
The basic tier asks for a payload of at least \SI{1}{\kilogram} at a total cost of at most \SI{6}{\priceUnit}.
The night tier asks for a payload of at least \SI{2}{\kilogram} and an envelope of at least $\designOption{night}$ at a total cost of at most \SI{8}{\priceUnit}.
\Cref{sec:case-study-customer} says what the parties want in stage 4, and \cref{sec:case-study-motivations} gives the private, the budget and the mission motivation of stage 5, which the later subsections use.

\begin{table}[t]
  \centering
  {}
  \caption{The parts of the \glsuav and the tiers of the customer, with prices in \si{\priceUnit}.
    Each party chooses one action.
    For a party, the column Provides lists what an action offers, and the last column what it requires and what it costs.
    For the customer, the two columns list what a tier asks of the \glsuav and the largest total cost that it accepts.
    The pack stores exactly the energy that the airframe needs, and the bay bounds the mass of the pack.
    The sensor and the algorithm together form the perception kit, which the airframe must power, and the price of the kit depends on the sensor alone and goes to the sensor maker.}
  \label{tab:case-study-parts}
  \footnotesize
  \begin{tabular}{@{}>{\raggedright\arraybackslash}p{\dimexpr0.17\linewidth-2\tabcolsep\relax}>{\raggedright\arraybackslash}p{\dimexpr0.18\linewidth-2\tabcolsep\relax}>{\raggedright\arraybackslash}p{\dimexpr0.34\linewidth-2\tabcolsep\relax}>{\raggedright\arraybackslash}p{\dimexpr0.29\linewidth-2\tabcolsep\relax}@{}}
    \toprule
    Party & Action & Provides & Requires and costs \\
    \midrule
    Integrator & small airframe & payload \SI{1}{\kilogram}, bay \SI{1.5}{\kilogram}, \SI{20}{\watt} & \SI{200}{\watthour}, \SI{2}{\priceUnit} \\
     & large airframe & payload \SI{2}{\kilogram}, bay \SI{2.5}{\kilogram}, \SI{40}{\watt} & \SI{400}{\watthour}, \SI{3}{\priceUnit} \\
     & margin from stage 5 & & $0$, $1$ or \SI{2}{\priceUnit} added to the total cost \\
    Battery supplier & standard cells & \SI{200}{\watthour\per\kilogram} & \SI{1}{\priceUnit} per \SI{200}{\watthour} \\
     & dense cells & \SI{400}{\watthour\per\kilogram} & \SI{2}{\priceUnit} per \SI{200}{\watthour} \\
    Sensor maker and software firm & camera, lite & envelope $\designOption{day}$ & \SI{10}{\watt}, \SI{1}{\priceUnit} \\
     & camera, deep & envelope $\designOption{rain}$ & \SI{30}{\watt}, \SI{1}{\priceUnit} \\
     & LiDAR, lite & envelope $\designOption{night}$ & \SI{20}{\watt}, \SI{3}{\priceUnit} \\
     & LiDAR, deep & envelope $\designOption{all}$ & \SI{40}{\watt}, \SI{3}{\priceUnit} \\
    \midrule
    Customer & basic tier & payload at least \SI{1}{\kilogram} & total cost at most \SI{6}{\priceUnit} \\
     & night tier & payload at least \SI{2}{\kilogram} and envelope at least $\designOption{night}$ & total cost at most \SI{8}{\priceUnit} \\
    \bottomrule
  \end{tabular}\par
  {}
\end{table}

Every action set is finite, so we enumerate the action profiles as \cref{prop:enumeration} in the appendix describes.
A game of stage 5 has $48$ action profiles, since the integrator has $6$ actions and each of the three other players has $2$.
\Cref{sec:case-study-dynamics} counts the evaluations and the comparisons that the enumeration takes.

An action profile lists the actions of the integrator, the battery supplier, the sensor maker and the software firm, in this order.
From stage 5 on, the action of the integrator is its airframe and its margin in \si{\priceUnit}, as in $\designOption{small}/2$.
Throughout the section, an action profile is feasible when the customer accepts the \glsuav, consistent but infeasible when the parts fit together and the customer refuses the \glsuav, and inconsistent when the parts do not fit together, so that no \glsuav can be built.
An action profile is infeasible when it is consistent but infeasible or inconsistent, and an equilibrium at an infeasible action profile is an infeasible equilibrium.
Of the $48$ action profiles of stage~5, $10$ are feasible, $26$ are consistent but infeasible and $12$ are inconsistent.
A consistent but infeasible action profile costs too much for what it offers, such as a \glsuav of \SI{1}{\kilogram} above \SI{6}{\priceUnit}.
An inconsistent action profile asks a part for more than it gives, such as the deep algorithm on the small airframe, which supplies \SI{20}{\watt}.

The auxiliary player selects the values at the ports that the actions of the parties leave open.
In every game of this section outside \cref{sec:case-study-strategies}, the auxiliary player follows payment at cost, $\auxStrategyShare{0}$ in \cref{ex:drone-least-pick}.
This auxiliary strategy takes the single operating point of the implementation at the airframe and at the perception kit, sizes the pack to store exactly the energy of the airframe, and pays each supplier the price of its part.
At each action profile, payment at cost gives the least total cost and the greatest payload and envelope among the choices of the open values, by the argument of \cref{ex:drone-least-pick}.
Each customer of this section, in both stages and in \cref{sec:case-study-requirement}, accepts a \glsuav whenever it accepts one that offers at most as much and costs at least as much.
Payment at cost therefore meets the requirement at every action profile that the customer accepts, and it takes the least system-level resource there, as defined before \cref{lem:least-resource-query}.
By part (ii) of \cref{lem:least-resource-query}, the best designs of the resource criterion under payment at cost are then the feasible designs that attain the least total cost, and a single designer who minimizes the total cost chooses among these designs.
The suppliers would not agree on payment at cost, because it pays each supplier exactly the price of its part, also where the customer accepts a larger total cost, as \cref{sec:auxiliary-player} discusses.
Holding the auxiliary strategy fixed across the $81$ games isolates the effect of what the parties want.
\Cref{sec:case-study-strategies} compares this auxiliary strategy with the midpoint and the full budget.

Which action profiles a customer accepts, and which infeasible action profiles are equilibria, do not depend on the auxiliary strategy, by \cref{rem:feasible-and-infeasible-equilibria}.
The counts of the feasible action profiles and of the infeasible equilibria in this section therefore hold for every auxiliary strategy.
The revenues, the feasible equilibria, the equivalent motivations, the markups, the owners of the values of interest and the rankings of the parties hold under payment at cost.

\subsection{The customer and the gap to the cheapest design}
\label{sec:case-study-customer}

Stage 4 is the first stage in which the parties must satisfy a customer, and the question is whether they build the \glsuav that a single designer would build.
The integrator wants what the customer wants, a larger payload and envelope at a smaller total cost.
The battery supplier and the sensor maker each want a high price for their part, and the software firm wants a large envelope.
Under payment at cost, the only best design of the resource criterion is the cheapest \glsuav, which a single designer would build from the same parts for the same customer.
None of the three feasible equilibria is this \glsuav.
The cheapest \glsuav costs less than the customer accepts, so each of the two suppliers can raise its revenue alone by a more expensive part.
The limit of the customer still holds the prices down, because it leaves no room for the expensive parts of both suppliers.
A fourth equilibrium is infeasible, although the customer would accept other \glspluav, because each repair needs changes by two parties.

\Cref{fig:drone-map} shows the $16$ action profiles of stage 4, the game of \cref{ex:drone-customer}, with the total cost of each action profile, the equilibria and the deviations.
We look first for the cheapest \glsuav in the figure, then for the thick borders of the equilibria and for the arrows that lead away from the cheapest \glsuav.
Seven action profiles are feasible, five are consistent but infeasible and four are inconsistent.
The four inconsistent action profiles put the deep algorithm, which draws at least \SI{30}{\watt}, on the small airframe, which supplies \SI{20}{\watt}.

Under payment at cost, the cheapest \glsuav is $\tup{\designOption{small}, \designOption{standard}, \designOption{camera}, \designOption{lite}}$ at \SI{4}{\priceUnit}, and every feasible equilibrium costs more.
From the cheapest \glsuav, the battery supplier moves to dense cells, which raise the total cost to \SI{5}{\priceUnit}, and the sensor maker moves to the LiDAR, which raises it to \SI{6}{\priceUnit}.
The battery supplier and the sensor maker maximize their price, an interest against the resource criterion, so the \SI{2}{\priceUnit} between the cheapest \glsuav and the limit of the basic tier becomes revenue that they compete for.
Dense cells and the LiDAR together cost \SI{7}{\priceUnit}, more than the basic tier accepts.
Each supplier therefore takes a share of the \SI{2}{\priceUnit} in one equilibrium, and neither equilibrium gives both suppliers their expensive part.
The customer thus makes the suppliers cooperate on a \glsuav that it accepts, while they compete for its price.
Under the requirement of stage 3, which accepts every design, the same players reach the equilibria $\tup{\designOption{small}, \designOption{dense}, \designOption{lidar}, \designOption{lite}}$ at \SI{7}{\priceUnit} and $\tup{\designOption{large}, \designOption{dense}, \designOption{lidar}, \designOption{deep}}$ at \SI{10}{\priceUnit}, the most expensive parts.
The two suppliers then have no limit to compete against, and each of them takes its expensive part.

The three feasible equilibria give the integrator the outcomes $\tup{1, \designOption{night}, 6}$, $\tup{1, \designOption{day}, 5}$ and $\tup{2, \designOption{all}, 8}$ in its payload, envelope and total cost.
The first \glsuav flies at night for \SI{6}{\priceUnit}, the second flies by day alone for \SI{5}{\priceUnit}, and the third carries \SI{2}{\kilogram} in all conditions for \SI{8}{\priceUnit}.
Each of them is better for the integrator in one value of interest and worse in another than each of the others, so the integrator cannot rank any two of them.
A single designer faces the same trade-off between the payload, the envelope and the total cost.
Outcomes in a \glsposet record the trade-off without weights on the values of interest.
A weighted sum of the three values would rank the \glspluav, but the weights would be a choice that the model does not need, and the envelope has no numerical value to weigh.

The action profile $\tup{\designOption{small}, \designOption{dense}, \designOption{lidar}, \designOption{deep}}$ is an infeasible equilibrium, as \cref{rem:feasible-and-infeasible-equilibria} allows.
The deep algorithm draws more power than the small airframe supplies.
Every deviation of a single player leaves the action profile infeasible.
A move of the integrator to the large airframe gives a total cost of \SI{10}{\priceUnit}, above the limit of each tier.
A move of the software firm to the lite algorithm gives \SI{7}{\priceUnit}, above the limit of the basic tier, with a payload of \SI{1}{\kilogram} that the night tier does not accept.
A move of the battery supplier or of the sensor maker keeps the deep algorithm on the small airframe.

\Cref{ex:drone-cheapest} computes the same deviations from the cheapest \glsuav in \cref{sec:equilibria-optimal-designs}.
The stage illustrates two results of that subsection, as the text after the example says.
Payment at cost takes the least system-level resource at every feasible action profile, so its only best design of the resource criterion is the feasible design that attains the least total cost, as part (ii) of \cref{lem:least-resource-query} states.
If every player minimizes the total cost, the cheapest \glsuav is an equilibrium, as part (i) of \cref{prop:optimal-designs-equilibria} states.
Under payment at cost, the gap between this design and the equilibria of stage 4 therefore comes from the interests of the parties.
Another auxiliary strategy can change the revenues, the profitable deviations and the feasible equilibria, as \cref{sec:case-study-strategies} shows.
The feasible action profiles and the infeasible equilibrium stay the same under every auxiliary strategy, by \cref{rem:feasible-and-infeasible-equilibria}.

\subsection{Motivations and the split of the price}
\label{sec:case-study-motivations}

In stage 5 under payment at cost, we ask how the equilibria change when the parties want other things, and how the parties split the price that the customer pays.
With the private motivation, a party wants a gain of its own, with the budget motivation a large total cost, and with the mission motivation what the customer wants.
The motivations decide which of the feasible \glspluav are equilibria, and the equilibria of one game can split the price in different ways.
For example, when every player has the private motivation, the basic tier has three feasible equilibria at the same total cost, and they differ in who receives what the customer pays above the total cost of the cheapest \glsuav.
A Pareto-optimal design is a best design of the trade-off criterion, a feasible \glsuav that no other feasible \glsuav improves for the customer, in the payload, the envelope and the total cost together.
Such a design is an equilibrium whenever every party who can change its own action at the design and still meet the requirement has the mission motivation.
The integrator, the battery supplier and the sensor maker can each change their own action at the cheapest \glsuav and still meet the requirement.
Each of them gains by such a change under its two other motivations, so the cheapest \glsuav is an equilibrium only when the three of them have the mission motivation.
For each of the two suppliers, the private and the budget motivation give the same equilibria, because a change of its part changes its price and the total cost by the same amount.

Stage 5 is the game of \cref{ex:drone-motivations}.
The integrator adds a margin of $0$, $1$ or \SI{2}{\priceUnit} to the bid, the node of the diagram that sums the prices of the parts into the total cost.
Payment at cost sets the total cost to the three prices plus the margin.
Under the private motivation, the integrator maximizes its margin, the battery supplier and the sensor maker maximize the prices of their parts, and the software firm maximizes the envelope.
Under the budget motivation, a player maximizes the total cost.
Under the mission motivation, a player wants what the customer wants, maximizing the payload and the envelope and minimizing the total cost.
The private motivation models a party that values its own gain, and the budget motivation a party that is paid a share of the contract.
The mission motivation models a party that shares the goal of the customer, such as a team of the company that operates the \glsuav.
The software firm earns nothing from the price of the kit, which goes to the sensor maker, so its private motivation values a large envelope instead.
The $48$ action profiles of stage 5, and which of them the customer accepts, are the same in the $81$ games.
In each of the $81$ games, the only best design of the resource criterion under payment at cost is the cheapest \glsuav without margin, $\tup{\designOption{small}/0, \designOption{standard}, \designOption{camera}, \designOption{lite}}$ at \SI{4}{\priceUnit}, because the best designs of a criterion do not depend on the motivations.
\Cref{fig:case-study-stage5-map} shows the action profiles and the equilibria of two of the games.
A row of the figure fixes the airframe and the margin of the integrator, and a column fixes the cells, the sensor and the algorithm of the three other players.
A deviation of the integrator therefore moves along a column, and a deviation of another player moves along a row.
We first compare the feasible \glspluav that are equilibria in these two games, and then turn to the table that covers all $81$ profiles of motivations.

\begin{figure}[t]
  \centering
  \input{figs/case-study-stage5-map.tikz}
  \caption{Every action profile of stage 5, with the actions of the integrator in the rows and the actions of the battery supplier, the sensor maker and the software firm in the columns.
    A gray cell is a feasible action profile, with its total cost against the limit of its tier in \si{\priceUnit}.
    A white cell is an infeasible action profile, with the total cost of the consistent but infeasible design, or the word inconsistent.
    A thick border marks a Nash equilibrium when every player has the private motivation.
    A black dot marks a feasible Nash equilibrium when every player has the mission motivation.}
  \label{fig:case-study-stage5-map}
\end{figure}

When every player has the private motivation, the game has $15$ equilibria, and $4$ of them are feasible.
On the basic tier, the three feasible equilibria are $\tup{\designOption{small}/0, \allowbreak \designOption{standard}, \allowbreak \designOption{lidar}, \allowbreak \designOption{lite}}$, $\tup{\designOption{small}/1, \allowbreak \designOption{dense}, \allowbreak \designOption{camera}, \allowbreak \designOption{lite}}$ and $\tup{\designOption{small}/2, \allowbreak \designOption{standard}, \allowbreak \designOption{camera}, \allowbreak \designOption{lite}}$.
Each of them costs the customer its limit of \SI{6}{\priceUnit}.
The \SI{2}{\priceUnit} above the cheapest \glsuav go to the sensor maker in the first, to the battery supplier and the integrator in the second, and to the integrator in the third.
No party can take more alone, because a more expensive part or a larger margin pushes the total cost above the limit of the basic tier.
On the night tier, the feasible equilibrium is $\tup{\designOption{large}/0, \designOption{standard}, \designOption{lidar}, \designOption{deep}}$ at \SI{8}{\priceUnit}.
When every player has the mission motivation, the cheapest \glsuav becomes an equilibrium, and the other feasible equilibria cost \SIlist{6;6;8}{\priceUnit}.
Under the interests of stage 4, with the integrator on the mission motivation and the three other players on the private one, the feasible equilibria are those of \cref{fig:drone-map} with the margin $0$.

Whether an action profile is stable for a player, that is, whether the player has no improving deviation from it, depends on the outcomes of that player alone.
These outcomes are the values of interest that the player receives at each feasible action profile and the lowest outcome at each infeasible one.
An action profile is therefore an equilibrium of a game of stage 5 exactly when it is stable for each player under the motivation of that player.
In words, each player checks its own deviations under its own motivation, and an action profile is an equilibrium when the four checks pass.
The $12$ sets of the action profiles that are stable for one player under one motivation thus generate the equilibria of all $81$ games.
\Cref{tab:case-study-stable} gives, for each feasible action profile, the motivations under which the action profile is stable for each player.
The number of games in which a feasible action profile is an equilibrium is the product of the numbers of motivations of its row, and the $81$ games have $306$ feasible equilibria in total.
For instance, the action profile $\tup{\designOption{small}/0, \designOption{dense}, \designOption{camera}, \designOption{lite}}$ is stable for the integrator under one motivation, for the battery supplier under two, and for the sensor maker and the software firm under three each.
The action profile is therefore an equilibrium of $1 \cdot 2 \cdot 3 \cdot 3 = 18$ games.

\begin{table}[t]
  \centering
  \caption{The feasible action profiles of stage 5, with their tier, their total cost and the margin of the integrator in \si{\priceUnit}, and the motivations under which each player has no improving deviation.
    An action profile lists the airframe and the margin in \si{\priceUnit} of the integrator, the cells, the sensor and the algorithm.
    The letters P, B and M stand for the private, the budget and the mission motivation.
    The last column counts the profiles of motivations, among $81$, under which the action profile is a Nash equilibrium.}
  \label{tab:case-study-stable}
  \footnotesize
  \adjustbox{max width=\linewidth}{%
  \begin{tabular}{@{}lcccccccc@{}}
    \toprule
    Action profile & Tier & Total cost & Margin & Integrator & Battery supplier & Sensor maker & Software firm & Games \\
    \midrule
    small/0, standard, camera, lite & basic & $4$ & $0$ & M & M & M & P, B, M & $3$ \\
    small/0, standard, LiDAR, lite & basic & $6$ & $0$ & P, M & P, B, M & P, B, M & P, B, M & $54$ \\
    small/0, dense, camera, lite & basic & $5$ & $0$ & M & P, B & P, B, M & P, B, M & $18$ \\
    small/1, standard, camera, lite & basic & $5$ & $1$ & none & M & P, B, M & P, B, M & $0$ \\
    small/1, dense, camera, lite & basic & $6$ & $1$ & P, B & P, B & P, B, M & P, B, M & $36$ \\
    small/2, standard, camera, lite & basic & $6$ & $2$ & P, B & P, B, M & P, B, M & P, B, M & $54$ \\
    large/0, standard, camera, lite & basic & $6$ & $0$ & B, M & P, B, M & M & B & $6$ \\
    large/0, standard, camera, deep & basic & $6$ & $0$ & P, B, M & P, B, M & M & P, B, M & $27$ \\
    large/0, standard, LiDAR, lite & night & $8$ & $0$ & P, B, M & P, B, M & P, B, M & B & $27$ \\
    large/0, standard, LiDAR, deep & night & $8$ & $0$ & P, B, M & P, B, M & P, B, M & P, B, M & $81$ \\
    \bottomrule
  \end{tabular}}
\end{table}

Two motivations of a player are equivalent when they give the player the same stable action profiles.
The battery supplier and the sensor maker have the same stable action profiles under the private and the budget motivation, because under payment at cost a change of their own part changes the total cost by the same amount as their price.
Every feasible action profile is stable for the software firm under the budget motivation, because its algorithm never changes the total cost.
The mission motivation of the software firm gives the same stable action profiles as its private one, because the algorithm changes the envelope and never the payload or the total cost.
The budget motivation of the software firm is equivalent to neither of its two other motivations, since under them the software firm leaves $\tup{\designOption{large}/0, \designOption{standard}, \designOption{camera}, \designOption{lite}}$ and $\tup{\designOption{large}/0, \designOption{standard}, \designOption{lidar}, \designOption{lite}}$ for the deep algorithm.
The three motivations of the integrator give three different sets of stable action profiles.
For the designer of a contract, moving a party between two equivalent motivations changes no Nash equilibrium.
\Cref{sec:case-study-dynamics} gives the reasons in general and counts the different sets of Nash equilibria of the $81$ games.

The integrator takes a positive margin in some feasible equilibrium exactly when it has the private or the budget motivation.
The cheapest \glsuav and $\tup{\designOption{small}/0, \designOption{dense}, \designOption{camera}, \designOption{lite}}$ at \SI{5}{\priceUnit} are the two feasible action profiles that are equilibria of some game and cost less than the limit of the basic tier.
Both are stable for the integrator under the mission motivation alone, since under the two other motivations a larger margin improves its outcome while the customer still accepts the \glsuav.
The action profile $\tup{\designOption{small}/1, \designOption{standard}, \designOption{camera}, \designOption{lite}}$ is stable for the integrator under none of its motivations, so the action profile is an equilibrium of no game.
Each game has between $2$ and $6$ feasible equilibria.
Of the $81$ games, $8$ have $2$ feasible equilibria, $26$ have $3$, $30$ have $4$, $10$ have $5$ and $7$ have $6$.
The cheapest feasible equilibrium of a game costs \SI{6}{\priceUnit} in $60$ games, \SI{5}{\priceUnit} in $18$ games and \SI{4}{\priceUnit} in the $3$ games of the cheapest \glsuav.
In $60$ games, every feasible equilibrium costs the limit of its tier.

The table shows which feasible equilibria depend on the motivations.
At the limit of the night tier, the \glsuav $\tup{\designOption{large}/0, \designOption{standard}, \designOption{lidar}, \designOption{deep}}$ is an equilibrium of all $81$ games.
The cheapest \glsuav is an equilibrium in $3$ games, those in which the integrator, the battery supplier and the sensor maker all have the mission motivation, whatever the motivation of the software firm.
The three players are those who can change their own action at the cheapest \glsuav and still meet the requirement, so \cref{thm:optimal-design-equilibrium} predicts these $3$ games, as the paragraph after the corollary shows.
The table shows that the condition of the corollary is also necessary here, because each of the three players leaves the cheapest \glsuav under the private and under the budget motivation.

\Cref{cor:pareto-designs-equilibria}, the case of \cref{thm:shared-criterion-equilibrium} for the trade-off criterion, predicts in the same way the games in which the other Pareto-optimal designs are equilibria.
\Cref{sec:case-study-tradeoffs} places these designs on the trade-off.
The four designs that \cref{ex:drone-codesign-query} finds are also the best designs of the trade-off criterion under payment at cost, the Pareto-optimal designs in the sense of the corollary.
This criterion compares the payload, the envelope and the total cost that payment at cost gives the feasible action profiles of stage 5.
The four designs of the query and the best designs of the trade-off criterion agree for three reasons.
Payment at cost gives each action profile the payload and the envelope of its parts and the least total cost.
A margin only raises the total cost.
The customer accepts every \glsuav that offers at least as much as a feasible \glsuav for at most its total cost.
A player with the mission motivation is interested in exactly the exposed ports of stage 5, the payload, the envelope and the total cost.
Each Pareto-optimal design is therefore an equilibrium of every game in which the players who can change their own action at the design and still meet the requirement have this motivation.
For the cheapest \glsuav, the \glsuav of \SI{1}{\kilogram} that flies at night, the \glsuav of \SI{2}{\kilogram} that flies in the rain and the \glsuav of \SI{2}{\kilogram} that flies in all conditions, the corollary predicts $3$, $9$, $9$ and $9$ games.
The four designs are equilibria of $3$, $54$, $27$ and $81$ games.
The condition of the corollary is thus sufficient, and here it is necessary only for the cheapest \glsuav.

The motivations change the feasible equilibria, and \cref{sec:case-study-coalitions} shows that they leave the infeasible ones unchanged.

\subsection{The equilibria on the trade-off of the UAV}
\label{sec:case-study-tradeoffs}

A single designer of the \glsuav faces a trade-off between what the \glsuav offers, its payload and its envelope, and what it costs, its total cost.
We ask where the equilibria of stage 5 sit on this trade-off under payment at cost.
When every player has the mission motivation, the feasible equilibria are exactly the Pareto-optimal designs, so the customer pays the least for what it receives.
No party gains by leaving such a design, and from every other feasible \glsuav some party alone can reach a better one.
When the integrator gains from the price, under the private or the budget motivation, every feasible equilibrium costs all that the customer accepts for what the \glsuav offers.
In most of these equilibria, the reason is that the integrator would raise its margin by one more step if the customer still accepted the \glsuav.

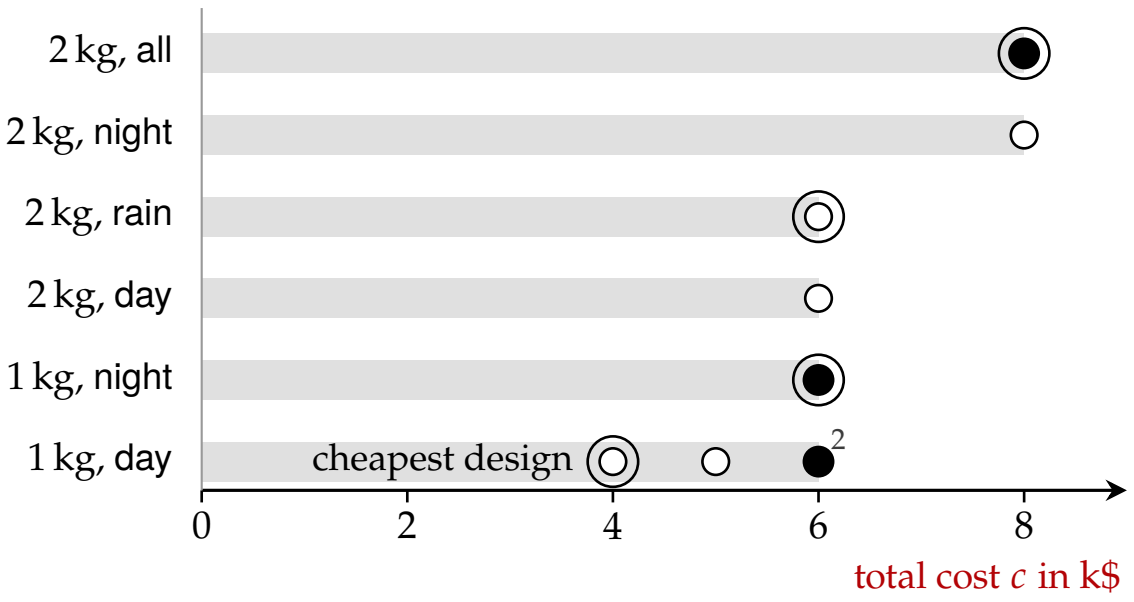
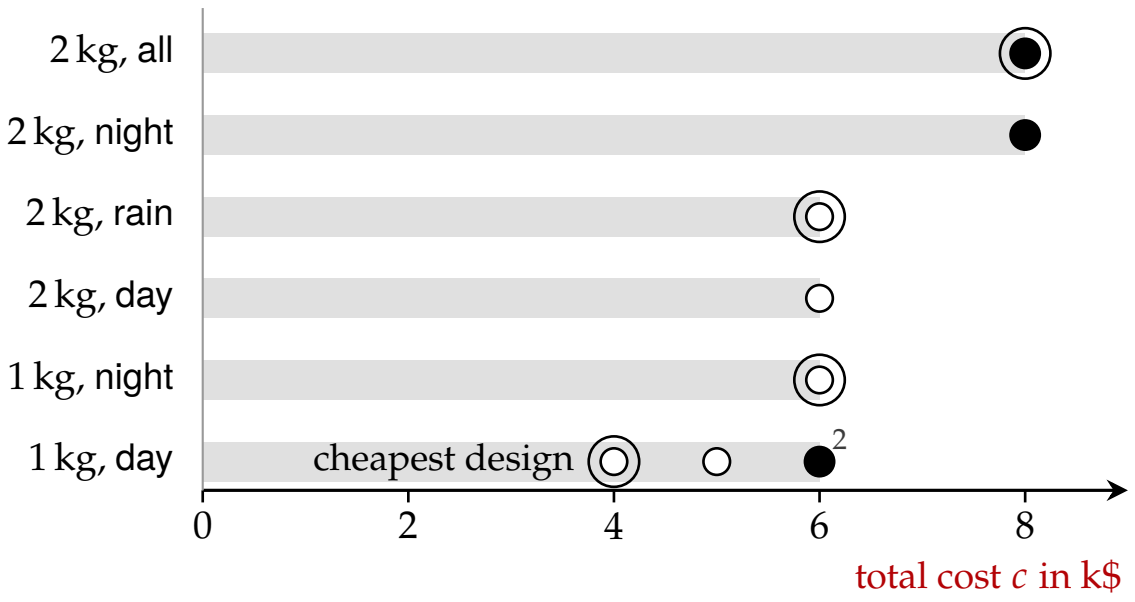
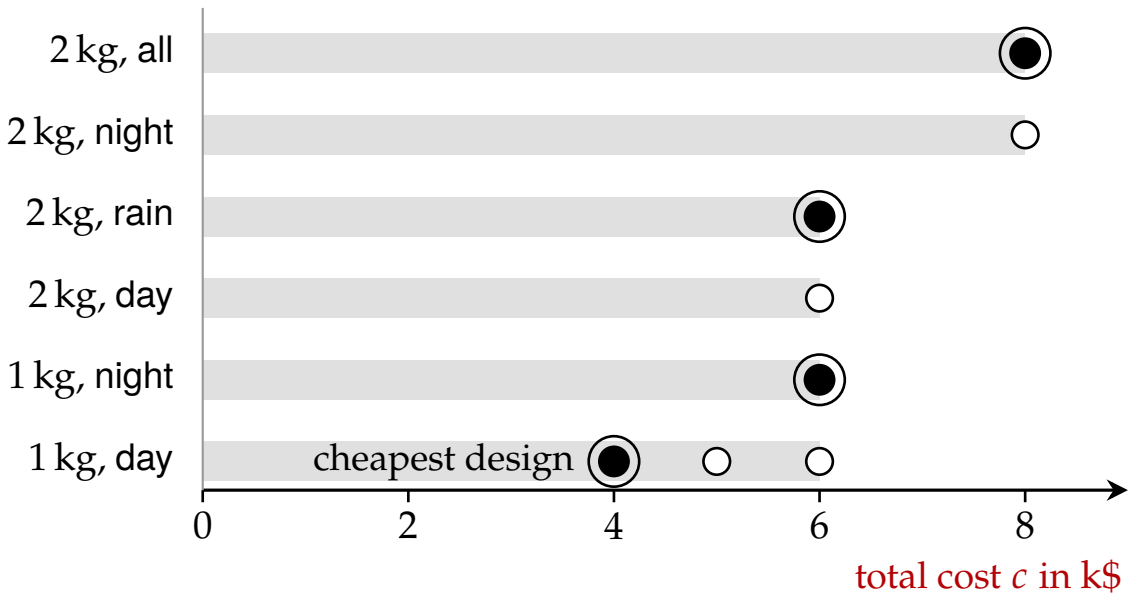
\begin{figure}[t]
  \centering
  \begin{subfigure}[t]{0.49\linewidth}
    \centering
    \input{figs/case-study-tradeoff-private.tikz}
    \caption{Every player has the private motivation.}
    \label{fig:case-study-tradeoff-private}
  \end{subfigure}\hfill
  \begin{subfigure}[t]{0.49\linewidth}
    \centering
    \input{figs/case-study-tradeoff-budget.tikz}
    \caption{Every player has the budget motivation.}
    \label{fig:case-study-tradeoff-budget}
  \end{subfigure}

  \medskip
  \begin{subfigure}[t]{0.49\linewidth}
    \centering
    \input{figs/case-study-tradeoff-stage4.tikz}
    \caption{The interests of stage 4: the integrator has the mission motivation, and the other players the private one.}
    \label{fig:case-study-tradeoff-stage4}
  \end{subfigure}\hfill
  \begin{subfigure}[t]{0.49\linewidth}
    \centering
    \input{figs/case-study-tradeoff-mission.tikz}
    \caption{Every player has the mission motivation.}
    \label{fig:case-study-tradeoff-mission}
  \end{subfigure}
  \caption{The feasible equilibria of four games of stage 5 on the trade-off between what the \glsuav offers and what it costs.
    A row is a payload and an envelope that a feasible design offers, and the horizontal axis is the total cost in \si{\priceUnit}.
    The gray bar of a row spans the total costs that the customer accepts with that payload and envelope.
    A circle marks a total cost at which one or two feasible designs offer the payload and the envelope of the row, and a ring marks one of the four Pareto-optimal designs of \cref{ex:drone-codesign-query}.
    A filled circle marks a total cost at which a design is a feasible Nash equilibrium of the game of the panel.
    The small number beside a filled circle counts the equilibria at that point when there are two.
    No feasible design offers \SI{1}{\kilogram} with the envelope $\designOption{rain}$ or $\designOption{all}$, so these two rows are left out.}
  \label{fig:case-study-tradeoffs}
\end{figure}

\Cref{ex:drone-codesign-query} finds the four Pareto-optimal designs of this trade-off, the designs for which no other design is at least as good in the three values and better in one of them.
They are the cheapest \glsuav at \SI{4}{\priceUnit}, the \glsuav of \SI{1}{\kilogram} that flies at night and the \glsuav of \SI{2}{\kilogram} that flies in the rain, both at \SI{6}{\priceUnit}, and the \glsuav of \SI{2}{\kilogram} that flies in all conditions at \SI{8}{\priceUnit}.
\Cref{fig:case-study-tradeoffs} places the feasible equilibria of four games of stage 5 on this trade-off, so that the figure shows where the motivations move them.

The caption of the figure explains its rows, bars and circles.
The bars end at \SI{8}{\priceUnit} in the two rows of the night tier and at \SI{6}{\priceUnit} in the others.
Two designs may share a point, such as $\tup{\designOption{small}/1, \designOption{dense}, \designOption{camera}, \designOption{lite}}$ and $\tup{\designOption{small}/2, \designOption{standard}, \designOption{camera}, \designOption{lite}}$, which both offer \SI{1}{\kilogram} by day at \SI{6}{\priceUnit}.
We compare the positions of the filled circles with the right ends of the bars, where the customer pays all that it accepts, and with the rings, where no design offers more for less.

When every player has the private motivation, in \cref{fig:case-study-tradeoff-private}, each feasible equilibrium sits at the right end of its bar.
The customer pays its limit, \SI{6}{\priceUnit} for the \glspluav of \SI{1}{\kilogram} and \SI{8}{\priceUnit} for the \glsuav of \SI{2}{\kilogram} that flies in all conditions.
The suppliers raise the prices of their parts, and the integrator its margin, until a further increase would make the \glsuav infeasible.
The limits of the tiers, and not the trade-off, therefore fix the total costs.
The two equilibria that offer \SI{1}{\kilogram} by day offer what the cheapest \glsuav offers at \SI{2}{\priceUnit} more, so they are no Pareto-optimal designs.

\Cref{lem:markup-limit} states in general that at a feasible equilibrium, one more step of a markup that a player strictly prefers would make the environment reject the design, whenever the player can still take that step.
Each step of the margin raises the margin and the total cost by \SI{1}{\priceUnit}, and the integrator gains from the step under the private and under the budget motivation.
In the $54$ games in which the integrator has one of these two motivations, all $210$ feasible equilibria cost the limit of their tier, $6$ or \SI{8}{\priceUnit}, against \SI{4}{\priceUnit} for the cheapest \glsuav.
For the $156$ of them in which the margin is below $2$, the lemma gives the limit directly, because the total costs and the limits of the tiers are whole numbers of \si{\priceUnit}.
A total cost that lies less than \SI{1}{\priceUnit} below the limit therefore equals it.
The other $54$ feasible equilibria have the margin $2$, the largest margin.
In $36$ of them, the battery supplier has the private or the budget motivation, and its move to dense cells is such a step, so the lemma gives the limit again.
In the other $18$, no player has such a step, and the total costs at the limit are an observation on the \glsuav.

When every player has the budget motivation, in \cref{fig:case-study-tradeoff-budget}, the feasible equilibria again sit at the right ends of their bars.
The \glsuav of \SI{1}{\kilogram} that flies at night is no longer an equilibrium, because the integrator raises the total cost from \SIrange{6}{8}{\priceUnit} by the large airframe, which the night tier accepts.
The \glsuav of \SI{2}{\kilogram} that flies at night takes its place.
The software firm now wants a large total cost as well, so it gains nothing by the deep algorithm, which would offer all conditions at the same total cost.
The new equilibrium is therefore no Pareto-optimal design.
Parties who want a large total cost thus move the \glsuav to the tier with the larger limit.

Under the interests of stage 4, in \cref{fig:case-study-tradeoff-stage4}, the integrator wants what the customer wants, and the three other parties keep their private motivation.
The integrator then takes no margin, and the \glsuav with dense cells, which offers \SI{1}{\kilogram} by day at \SI{5}{\priceUnit}, is an equilibrium below the limit of its row.
In this \glsuav, the battery supplier takes \SI{1}{\priceUnit} of the \SI{2}{\priceUnit} that the basic tier leaves above the cheapest \glsuav, and the sensor maker cannot move to the LiDAR, which would raise the total cost to \SI{7}{\priceUnit}.

When every player has the mission motivation, in \cref{fig:case-study-tradeoff-mission}, the filled circles sit exactly on the four rings, and each of them has the least total cost of its row.
All four designs are equilibria by \cref{cor:pareto-designs-equilibria}, and the integrator takes no margin in any of them.
By part (ii) of \cref{lem:equilibria-best-designs}, the four designs are the only feasible equilibria, because one party alone improves each other feasible \glsuav for the trade-off criterion, as \cref{ex:drone-mission-best-designs} shows.
The game has more than one feasible equilibrium, because a party that wants what the customer wants cannot rank two Pareto-optimal designs.
The game does not say which of them the parties build.

In every panel, the \glsuav of \SI{2}{\kilogram} that flies in all conditions at \SI{8}{\priceUnit} is an equilibrium.
From this \glsuav, every move that raises a price or the margin makes the \glsuav infeasible, and no move offers as much at a smaller total cost.

\subsection{Failures of coordination}
\label{sec:case-study-coalitions}

This subsection asks why some projects of stage~5 fail although feasible \glspluav exist.
A failed project stays a failure when its repair needs at least two parties who act together, because a party that changes its action alone still has a failed project and gains nothing.
For instance, a \glsuav with dense cells, the LiDAR and a margin of \SI{2}{\priceUnit} costs more than the customer accepts, and it still does when one of the three is given up.
Which failures stay depends only on the parts, on the customer and on the division of the decisions among the parties.
Neither a contract that changes what the parties want nor another auxiliary strategy therefore removes any of them.

The failures that no party can repair alone, the failures of coordination, are the infeasible equilibria of stage~5, which \cref{tab:case-study-failures} lists.
Under each of the $81$ profiles of motivations, the same $11$ action profiles are infeasible equilibria, $7$ of them consistent but infeasible and $4$ inconsistent.
By \cref{rem:feasible-and-infeasible-equilibria}, an infeasible action profile is an equilibrium exactly when no single player makes it feasible.
Whether a single player makes an action profile feasible depends on the action sets, on what each action provides and requires, on the edges and on the requirement alone.
Each of the $11$ action profiles has dense cells.
The consistent but infeasible ones combine dense cells with the large airframe and a positive margin, or with the small airframe, the margin $2$ and the LiDAR.
A change of the actions available or of the edges, or a looser requirement, can remove infeasible equilibria, while a tighter requirement keeps them all, by part (i) of \cref{lem:tighter-requirement}.
\Cref{sec:coalitions} shows that two parties who change their actions together can repair each of the $11$ failures.

\begin{table}[t]
  \centering
  {}
  \caption{The $11$ infeasible equilibria of stage~5, which are the same in each of the $81$ games.
    An action profile lists the airframe and the margin in \si{\priceUnit} of the integrator, the cells, the sensor and the algorithm.
    The kind is consistent but infeasible when the customer refuses the \glsuav and inconsistent when the parts do not fit together.
    The total cost in \si{\priceUnit} is that of the \glsuav if the customer accepted every design, and an inconsistent action profile has none.}
  \label{tab:case-study-failures}
  \footnotesize
  \begin{tabular}{@{}llc@{}}
    \toprule
    Action profile & Kind & Total cost \\
    \midrule
    large/1, dense, camera, deep & consistent but infeasible & $9$ \\
    large/1, dense, LiDAR, deep & consistent but infeasible & $11$ \\
    large/1, dense, LiDAR, lite & consistent but infeasible & $11$ \\
    large/2, dense, camera, deep & consistent but infeasible & $10$ \\
    large/2, dense, LiDAR, deep & consistent but infeasible & $12$ \\
    large/2, dense, LiDAR, lite & consistent but infeasible & $12$ \\
    small/2, dense, LiDAR, lite & consistent but infeasible & $9$ \\
    small/0, dense, LiDAR, deep & inconsistent & \\
    small/1, dense, LiDAR, deep & inconsistent & \\
    small/2, dense, camera, deep & inconsistent & \\
    small/2, dense, LiDAR, deep & inconsistent & \\
    \bottomrule
  \end{tabular}\par
  {}
\end{table}

\subsection{What the customer controls}
\label{sec:case-study-requirement}

The parties choose the parts, and the customer chooses the limits of its two tiers.
This subsection asks what the limits change under payment at cost, with the motivations of the parties fixed.
When every player has the private motivation, the players raise the total cost of the \glsuav to the limit of its tier under each of the limits that we compare, so a lower limit lowers the price.
A basic tier with a limit of $4$ or \SI{5}{\priceUnit} also makes the cheapest \glsuav an equilibrium of more games, because fewer parties can then change their own action at the cheapest \glsuav and still meet the requirement.
A lower limit keeps every failure that no party can repair alone, because it makes no further \glsuav feasible.
A lower limit can also add such failures, because the \glsuav that a repair leads to may now cost too much.
The customer can also accept only the Pareto-optimal designs.
Every \glsuav that is built is then one of them, whatever the parties want, and the number of failures that no party can repair alone grows.

\Cref{tab:case-study-limits} recomputes stage~5 for basic limits from \SIrange{4}{7}{\priceUnit} and night limits of \SIlist{6;8;9}{\priceUnit}.
The customer of the case study has the limits $6$ and $8$.
We look at three columns, the total costs that parties with the private motivation reach, the games in which the cheapest \glsuav is an equilibrium and the infeasible equilibria, and then at a customer who asks for the trade-off.

\begin{table}[t]
  \centering
  {}
  \caption{Stage~5 under other limits of the basic and the night tier, in \si{\priceUnit}.
    The customer of the case study has the limits $\tup{6, 8}$.
    The night limit $7$ gives the same rows as the night limit $6$ and is left out.
    The column of feasible action profiles counts the action profiles, of the $48$, that the customer accepts.
    The infeasible equilibria are the same in each of the $81$ games.
    The two columns of total costs list those of the feasible equilibria when every player has the private motivation and when every player has the mission motivation.
    The last column counts the games, of the $81$, in which the cheapest \glsuav is an equilibrium.}
  \label{tab:case-study-limits}
  \footnotesize
  \begin{tabular}{@{}cccccc@{}}
    \toprule
    Limits & Feasible & Infeasible & Total costs, & Total costs, & Games with the \\
    (basic, night) & action profiles & equilibria & private & mission & cheapest \glsuav \\
    \midrule
    $\tup{4, 6}$ & $1$ & $39$ & $4$ & $4$ & $81$ \\
    $\tup{4, 8}$ & $3$ & $25$ & $4, 8$ & $4, 8$ & $81$ \\
    $\tup{4, 9}$ & $5$ & $22$ & $4, 9$ & $4, 8$ & $81$ \\
    $\tup{5, 6}$ & $3$ & $30$ & $5, 5$ & $4$ & $9$ \\
    $\tup{5, 8}$ & $5$ & $17$ & $5, 5, 8$ & $4, 8$ & $9$ \\
    $\tup{5, 9}$ & $7$ & $14$ & $5, 5, 9$ & $4, 8$ & $9$ \\
    $\tup{6, 6}$ & $8$ & $17$ & $6, 6, 6, 6$ & $4, 6, 6$ & $3$ \\
    $\tup{6, 8}$ & $10$ & $11$ & $6, 6, 6, 8$ & $4, 6, 6, 8$ & $3$ \\
    $\tup{6, 9}$ & $12$ & $9$ & $6, 6, 9$ & $4, 6, 6, 8$ & $3$ \\
    $\tup{7, 6}$ & $13$ & $8$ & $7, 7, 7, 7$ & $4, 6, 6$ & $3$ \\
    $\tup{7, 8}$ & $15$ & $5$ & $7, 7, 7, 7, 8$ & $4, 6, 6, 8$ & $3$ \\
    $\tup{7, 9}$ & $17$ & $4$ & $7, 7, 7, 9$ & $4, 6, 6, 8$ & $3$ \\
    \bottomrule
  \end{tabular}\par
  {}
\end{table}

First, in every row of the table, each feasible equilibrium of the game in which every player has the private motivation costs exactly the limit of its tier.
The total cost therefore follows the basic limit from \SIrange{4}{7}{\priceUnit}, and the \glsuav of the night tier costs \SI{9}{\priceUnit} when the night limit is \SI{9}{\priceUnit}.
\Cref{lem:markup-limit} explains these total costs at every equilibrium at which a party can still raise the total cost by \SI{1}{\priceUnit}, leave the payload and the envelope unchanged, and strictly gain from the step.
\Cref{rem:requirement-prices-equilibria} bounds the ratio of the total cost of a feasible equilibrium to the \SI{4}{\priceUnit} of the cheapest \glsuav by the limit of the tier of the equilibrium over \SI{4}{\priceUnit}.
With the limits $\tup{6, 8}$, the bound is $6/4$ on the basic tier and $8/4$ on the night tier.
The largest such ratio over the feasible equilibria of a game is its price of anarchy, so the limits of the customer bound this price of anarchy by $8/4$.
Parties with the mission motivation do not respond to the limits, and the total costs of their equilibria stay those of the Pareto-optimal designs that the limits accept.

Second, the cheapest \glsuav is an equilibrium of $3$ games when the basic limit is $6$ or $7$, of $9$ games when it is $5$, and of all $81$ games when it is $4$, whatever the night limit.
\Cref{thm:optimal-design-equilibrium} predicts each of these games, and the table shows no other.
The corollary constrains only the players who can change their own action at the cheapest \glsuav and still meet the requirement.
With the limit $5$, the sensor maker can no longer move to the LiDAR, which would cost \SI{6}{\priceUnit}.
Only the integrator and the battery supplier can therefore change their own action at the cheapest \glsuav and still meet the requirement, and the corollary asks only them to have the mission motivation, in $3^2 = 9$ games.
With the limit $4$, the cheapest \glsuav is an equilibrium of every game, because no player can change its own action there and still meet the requirement.

Third, the infeasible equilibria grow from $4$ with the limits $\tup{7, 9}$ to $39$ with the limits $\tup{4, 6}$.
Lowering a limit never removes an infeasible equilibrium, by part (i) of \cref{lem:tighter-requirement}.
With the limits $\tup{4, 6}$, the cheapest \glsuav is the only design that the customer accepts.
By \cref{cor:exact-specification}, it is then the only feasible equilibrium of each game, and the infeasible equilibria are the $39$ action profiles that differ from it in the actions of two players or more.
The same holds for a customer who asks for at least the payload and the envelope of one of the four Pareto-optimal designs, for at most its total cost.
Each of the four designs is then the only feasible equilibrium of all $81$ games, with $39$ infeasible equilibria.
Among them are the $11$ of the customer of the case study, as part (i) of \cref{lem:tighter-requirement} guarantees, because each of these customers accepts only \glspluav that the customer of the case study accepts.

Fourth, the customer can ask for the trade-off itself.
A co-design query returns the four Pareto-optimal designs of the customer, which carry \SI{1}{\kilogram} by day for \SI{4}{\priceUnit}, \SI{1}{\kilogram} at night for \SI{6}{\priceUnit}, \SI{2}{\kilogram} in the rain for \SI{6}{\priceUnit}, and \SI{2}{\kilogram} in all conditions for \SI{8}{\priceUnit}.
Consider the customer of \cref{cor:trade-off-requirement}, who has one tier for each of these designs, with its payload, its envelope and its total cost as the limits.
Exactly the four designs satisfy this customer, as part (i) of the corollary states.
The \glspluav at \SI{6}{\priceUnit} at night and at \SI{8}{\priceUnit} are equilibria of all $81$ games.
The cheapest \glsuav and the \glsuav that flies in the rain are equilibria of the $27$ games in which the sensor maker has the mission motivation, since under each of the other two motivations the sensor maker leaves each of them for the LiDAR.
Each such move leads to another of the four designs.
Each game thus has two or four feasible equilibria, and the cheapest \glsuav is an equilibrium of $27$ games, against $3$ under the customer of the case study.
Every game has $20$ infeasible equilibria, among them the $11$ of the customer of the case study.

For a single designer, compositional sensitivity analysis describes how a multi-objective co-design problem varies to first order around an operating point~\cite{bonomi2026}.
\Cref{tab:case-study-limits} shows instead how the equilibria of the parties change with the limits of the customer.

\input{sections/case-study-strategies}

\subsection{One query for equilibria of the UAV}
\label{sec:case-study-owned-ports}

This subsection asks, under payment at cost, whether one co-design query over the actions of all the parties returns equilibria of the \glsuav without a check of a deviation.
The second answer of \cref{sec:computation} gives such a query when the action of a single player fixes each value of interest.
In the $81$ games of stage~5, the battery supplier is interested in the total cost or in the price of the pack, and each of these values depends on the actions of several parties, so this answer does not apply.
In a game outside the $81$ in which one party alone fixes each value of interest, a query on these values returns four of the five feasible equilibria.
The query misses the fifth, at which the limit of the customer rules out a further step that a party would prefer.
Each design that the query returns is an equilibrium, because a change of action that a party prefers would improve the values that the party alone fixes and leave the other values of interest unchanged.

\Cref{thm:owned-ports-potential} asks that each value of interest, such as the total cost or the price of the pack, have an owner, a player whose action alone fixes that value among the feasible action profiles.
The total cost of the bid depends on the prices of three players and on the margin, and the price of the pack depends on the airframe and on the cells.
No player therefore owns these values.

With interests in values that have owners, stage~5 falls within \cref{thm:owned-ports-potential}, whose query computes equilibria.
We apply the theorem to a game outside the $81$, under the requirement of the customer.
Let the integrator maximize the payload and its margin and minimize the price of the airframe.
Let the sensor maker maximize the price of the kit and the battery supplier minimize it.
Let the software firm maximize the payload and minimize the margin.
Under payment at cost and among the feasible action profiles, the action of the integrator alone fixes the payload, the price of the airframe and the margin, and the action of the sensor maker alone fixes the price of the kit.
The integrator therefore owns three of these values, and the sensor maker the fourth.
The game has five feasible equilibria and the $11$ infeasible equilibria of \cref{tab:case-study-failures}.
The query on the owned ports returns four feasible \glspluav, and each of them is an equilibrium by part (ii) of \cref{thm:owned-ports-potential}, with no check of a deviation.
They are $\tup{\designOption{small}/2, \designOption{standard}, \designOption{camera}, \designOption{lite}}$, $\tup{\designOption{small}/0, \designOption{standard}, \designOption{lidar}, \designOption{lite}}$, and the large airframe without a margin, with standard cells and the LiDAR, under either algorithm.
The query misses the equilibrium $\tup{\designOption{small}/1, \designOption{dense}, \designOption{camera}, \designOption{lite}}$, because the \glsuav with the margin $2$ and standard cells gives the integrator a larger margin at the same payload, price of the airframe and price of the kit.
At the missed equilibrium, the integrator cannot raise its margin alone, since the dense cells leave no room below the limit of the basic tier.
A query whose objectives are the outcomes of all the players returns all $10$ feasible \glspluav, and five of them are no equilibria.
The owned ports of interest are thus objectives whose query returns only equilibria, and the query finds the equilibria that no feasible design improves for the owners.
\Cref{sec:case-study-dynamics} shows that the rankings of the parties also find the missed equilibrium.
{}

\subsection{Further results on computation in the UAV}
\label{sec:case-study-dynamics}

This subsection asks what the enumeration of the action profiles costs and, under payment at cost, which motivations of a party give the same equilibria.
The parties do not compute the equilibria, so the subsection also asks whether parties who change their actions one at a time, each to an action that it strictly prefers, reach an equilibrium, and which one.
The enumeration evaluates each game once at each action profile and compares two outcomes of one player for each deviation.
Games of the size of stage~5 allow this cost.
Two motivations of a party give the same equilibria when they compare in the same way the feasible \glspluav that differ in the action of that party alone, so many of the $81$ games share their set of Nash equilibria.
Parties who improve one at a time reach an equilibrium in each of the $81$ games of stage~5, because each party orders its own actions in the same way whatever the other parties choose.
The preferences of each party, collected over all the choices of the other parties, therefore never run in a circle.
A project fails only when it starts at a failure that no party can repair alone, because every party gains by a repair and none by a change that leads to a failure.
Which equilibrium the parties reach depends on who moves first.
When every player has the private motivation, the first player to leave the cheapest \glsuav takes at least half of the \SI{2}{\priceUnit} between its total cost and the limit of the basic tier.
A co-design query on these preferences returns exactly the feasible equilibria of each game, without a check of a deviation.
The case studies of this subsection rest on the results of \cref{sec:computation-further} in the appendix.

Each of the $81$ games has the $48$ action profiles of stage~5.
By part (i) of \cref{prop:enumeration}, finding the equilibria of one such game takes $384$ comparisons of two outcomes of one player, and finding those of the $81$ games takes $3888$ evaluations and $31104$ comparisons in total.

\Cref{lem:equivalent-interests} states in general the two reasons that \cref{sec:case-study-motivations} gives for the equivalent motivations.
The algorithm changes neither the payload nor the total cost between two feasible \glspluav, so the interests of the software firm in these two values are idle, by part (ii) of the lemma.
Under the budget motivation, the software firm has the best responses of a player without interests, by part (iii).
By part (i), the equal changes of the price of a part and of the total cost give the battery supplier and the sensor maker the same best responses under the private and the budget motivation.
The integrator, the battery supplier, the sensor maker and the software firm thus have three, two, two and two different sets of stable action profiles under their three motivations, and the $81$ games have only $3 \cdot 2 \cdot 2 \cdot 2 = 24$ different sets of Nash equilibria.
{}

For parties who improve one at a time, the longest improving sequence, in the sense of \cref{cor:ranking-dynamics}, has $3$ deviations in $23$ games, $4$ in $42$ games, $5$ in $12$ games and $6$ in $4$ games.
No sequence returns to an action profile, so the relation that holds from an action profile to every action profile that an improving sequence reaches is irreflexive and transitive.
This relation gives a potential, a map of the action profiles into a \glsposet that every improving deviation strictly increases, as the discussion after \cref{def:potential} shows.
By part (ii) of \cref{prop:potential-equilibria}, every sequence then ends at an equilibrium after finitely many deviations.

In none of the $81$ games does an improving deviation lead to an infeasible action profile, as \cref{lem:profitable-deviations-feasible} states.
In each game, the $11$ infeasible equilibria are the only action profiles from which a sequence ends at a failure, and each of them forms a sequence without a deviation.
From each of the other $37$ action profiles, every sequence ends at a feasible \glsuav.

Consider the improving sequences that start from the cheapest \glsuav, the choice of a single designer.
When every player has the private motivation, the sequences end at the three feasible equilibria of the basic tier, all at \SI{6}{\priceUnit}, after at most two deviations.
If the sensor maker moves first, it moves to the LiDAR and takes the whole \SI{2}{\priceUnit}.
If the battery supplier moves first, it moves to dense cells and takes \SI{1}{\priceUnit}, and the integrator takes the other \SI{1}{\priceUnit} with its margin.
If the integrator moves first, it raises its margin to $1$ or \SI{2}{\priceUnit}.
From the margin $1$, either the integrator raises its margin again to \SI{2}{\priceUnit}, or the battery supplier moves to dense cells and takes the other \SI{1}{\priceUnit}.
When every player has the budget motivation, the sequences end at $\tup{\designOption{small}/1, \designOption{dense}, \designOption{camera}, \designOption{lite}}$ or $\tup{\designOption{small}/2, \designOption{standard}, \designOption{camera}, \designOption{lite}}$ at \SI{6}{\priceUnit}, or at $\tup{\designOption{large}/0, \designOption{standard}, \designOption{lidar}, \designOption{lite}}$ at \SI{8}{\priceUnit}.
Under the interests of stage~4, they end at $\tup{\designOption{small}/0, \designOption{dense}, \designOption{camera}, \designOption{lite}}$ at \SI{5}{\priceUnit} or at $\tup{\designOption{small}/0, \designOption{standard}, \designOption{lidar}, \designOption{lite}}$ at \SI{6}{\priceUnit}.

\Cref{thm:ranking-potential} explains why the sequences end.
The second answer of \cref{sec:computation} does not apply, because in every game the battery supplier is interested in a value that no party owns, the total cost or the price of the pack, as \cref{sec:case-study-owned-ports} shows.
Each party, however, ranks its own actions consistently, in the sense of \cref{def:own-ranking}, under each of its three motivations.
The battery supplier ranks the dense cells above the standard ones under the private and the budget motivation, and below them under the mission motivation.
The sensor maker ranks the LiDAR above the camera under the private and the budget motivation, and prefers neither under the mission motivation.
The software firm ranks the deep algorithm above the lite one under the private and the mission motivation, and prefers neither under the budget motivation.
The integrator ranks its six actions in three different ways under its three motivations, and none of them runs in a circle.
By part (i) of \cref{thm:ranking-potential}, each of the $81$ games therefore has a potential, which orders two feasible \glspluav by the ranking of each party on its own action and which every improving deviation raises.
By part (ii) of \cref{prop:potential-equilibria}, the improving sequences of each game end.
By part (ii) of \cref{thm:ranking-potential}, the feasible \glspluav that are optimal for the rankings are equilibria.
In each of the $81$ games, the action profiles that are optimal for the rankings, which a query on the rankings returns, are exactly the feasible equilibria, $306$ in total.
Since the parties have $6$, $2$, $2$ and $2$ actions, part (i) of \cref{cor:ranking-dynamics} bounds every improving sequence of the $81$ games by $9$ deviations and every one that starts at a feasible \glsuav by $8$.
The longest improving sequence has $6$ deviations, and the longest from a feasible \glsuav has $5$.

In the game outside the $81$ of \cref{sec:case-study-owned-ports}, the equilibrium that the query on the owned ports misses is optimal for the rankings of \cref{thm:ranking-potential}.
The query on the rankings returns all five feasible equilibria of this game, as part (iv) of \cref{thm:ranking-potential} allows.

\Cref{sec:case-study-leader} returns to the order of the moves when the integrator moves first.

\subsection{Nodes computed by solvers and simulators}
\label{sec:case-study-computed-nodes}

This subsection asks how a node enters the game when a solver or a simulator computes its design problem, the pairs of what the node provides and what it requires that each implementation makes feasible.
In the case study, every node is a catalog or a formula.
In practice, the design problem of a node often comes from a solver or a simulator.
Such a node enters the diagram as any other node, because the game needs from each node only its design problem for each implementation.
Only the evaluation of an action profile may become more expensive, because a solver or a simulator may have to run again when a new action profile asks for another point of the node.
The case study computes no such node.

The airframe and the perception kit list one operating point per implementation, that is, one pair of what the part provides and what it requires for each choice of its designers.
The pack follows the energy of the airframe by a linear map, and the bid adds the prices.
The battery node could instead be a model of the pack that a solver sizes for each kind of cells, with the cooling, the wiring and the casing as further variables.
The solver would return the least mass and price of the pack for each required energy.
The perception node could be evaluated in simulation, which returns for each pair of a sensor and an algorithm the conditions in which the detection reaches a required accuracy, and the power that the sensor and the algorithm draw.

Some computations return the whole design problem of each implementation, such as a table of operating points or a monotone map like the pack of \cref{ex:drone-codesign-implementations}.
Such a computation runs once per implementation, and the enumeration of \cref{prop:enumeration} in the appendix reads its result as it reads a catalog.
When the computation returns only the operating point that the edges ask for, such as a simulation that is expensive to repeat, the evaluation of an action profile may need a new run.

Existing methods treat two classes of such nodes.
When the provided values together with the required values form polyhedra over Euclidean posets, the node is a linear design problem.
This class admits exact and scalable computation, its queries reduce exactly to multi-objective linear programs, and its interconnections are again linear design problems~\cite{cai2026}.
When each run of the computation is expensive, as for a perception simulator, the non-dominated trade-offs can be identified online from few runs~\cite{alharbi2026}.
In that approach, optimistic bounds at the node propagate through the tractable remainder of the diagram to optimistic bounds on the feasibility and the resources of the whole system.
\Cref{sec:discussion-computation} returns to nodes that a solver or a simulator computes.

\subsection{What the case study shows}
\label{sec:case-study-lessons}

The case study supports eight observations about the \glsuav.
First, who designs the \glsuav and what each party wants change the \glsuav that is built, since under payment at cost the cheapest \glsuav, the choice of a single designer, is an equilibrium in only $3$ of the $81$ games.
Second, the motivations decide which of the feasible \glspluav are equilibria, and the equilibria of one game can split the price in different ways.
The failures of coordination depend only on the parts, on the customer and on the division of the decisions among the parties, whatever the motivations and the auxiliary strategy.
Third, when the integrator gains from the price, the parties take all that the customer accepts.
The limits of the customer, and not the trade-off, therefore set the price, as in all $210$ feasible equilibria of the $54$ games with a private or budget integrator under payment at cost.
Fourth, under payment at cost, a basic limit of $4$ or \SI{5}{\priceUnit} makes the cheapest \glsuav an equilibrium of more games and, when every player has the private motivation, lowers the price.
Such a limit also adds failures that no party can repair alone, up to $39$ of the $48$ action profiles when the customer accepts a single \glsuav.
Fifth, another auxiliary strategy can change the feasible equilibria, and the $81$ games have $402$ of them in total under the full budget against $306$ under payment at cost.
Sixth, in a game outside the $81$, one party alone fixes each value of interest, and a query on these values returns equilibria of the \glsuav without a check of a deviation.
The query misses one equilibrium, which only the limit of the customer holds in place.
Seventh, the Nash equilibria depend on the interests of a party only through the comparisons between the feasible \glspluav that differ in its own action alone.
Under payment at cost, two of the three motivations are therefore equivalent for each of the two suppliers and for the software firm, and the $81$ games have $24$ different sets of Nash equilibria.
Finally, under payment at cost, parties who improve one at a time always reach an equilibrium, because every party ranks its own actions consistently.
In each game, the feasible \glspluav that are optimal for these rankings are exactly its feasible equilibria.
The last two observations rest on the results of \cref{sec:computation-further} in the appendix, which \cref{sec:case-study-dynamics} applies.

%% file: figs/case-study-stage5-map.tikz
\providecolor{cdNone}{HTML}{6A6A6A}%
\providecolor{cdNote}{HTML}{3C3C3C}%
\tikzset{%
  cd/.style={font=\rmfamily, line cap=butt, line join=round, >=Stealth},%
  note/.style={text=cdNote, font=\scriptsize, inner sep=1pt, align=left},%
  least point/.style={circle, fill=black, inner sep=0pt, minimum size=6pt},%
  cell/.style={draw=black!40, line width=0.4pt, rounded corners=1.5pt, fill=white, inner sep=0pt},%
  cell feasible/.style={cell, fill=black!12},%
  cell equilibrium/.style={draw=black, line width=1.5pt},%
  cell text/.style={font=\scriptsize, inner sep=0pt, text=black},%
  cell text off/.style={cell text, text=cdNone},%
  map head/.style={font=\scriptsize, inner sep=1pt, text=cdNote, align=center},%
}%
\begin{tikzpicture}[cd]
  \node[map head, anchor=base] at (1.600,0.350) {standard\\camera, lite};
  \node[map head, anchor=base] at (3.300,0.350) {standard\\camera, deep};
  \node[map head, anchor=base] at (5.000,0.350) {standard\\LiDAR, lite};
  \node[map head, anchor=base] at (6.700,0.350) {standard\\LiDAR, deep};
  \node[map head, anchor=base] at (8.400,0.350) {dense\\camera, lite};
  \node[map head, anchor=base] at (10.100,0.350) {dense\\camera, deep};
  \node[map head, anchor=base] at (11.800,0.350) {dense\\LiDAR, lite};
  \node[map head, anchor=base] at (13.500,0.350) {dense\\LiDAR, deep};
  \node[map head, anchor=east] at (0.700,-0.400) {small, margin 0};
  \node[cell feasible, minimum width=1.55cm, minimum height=0.78cm] (m00) at (1.600,-0.400) {};
  \node[cell text] at ([yshift=1.5mm]m00.center) {$4 \preceq 6$};
  \node[least point, minimum size=4pt] at ([yshift=-1.9mm]m00.center) {};
  \node[cell, minimum width=1.55cm, minimum height=0.78cm] (m01) at (3.300,-0.400) {};
  \node[cell text off] at ([yshift=1.5mm]m01.center) {inconsistent};
  \node[cell feasible, cell equilibrium, minimum width=1.55cm, minimum height=0.78cm] (m02) at (5.000,-0.400) {};
  \node[cell text] at ([yshift=1.5mm]m02.center) {$6 \preceq 6$};
  \node[least point, minimum size=4pt] at ([yshift=-1.9mm]m02.center) {};
  \node[cell, minimum width=1.55cm, minimum height=0.78cm] (m03) at (6.700,-0.400) {};
  \node[cell text off] at ([yshift=1.5mm]m03.center) {inconsistent};
  \node[cell feasible, minimum width=1.55cm, minimum height=0.78cm] (m04) at (8.400,-0.400) {};
  \node[cell text] at ([yshift=1.5mm]m04.center) {$5 \preceq 6$};
  \node[cell, minimum width=1.55cm, minimum height=0.78cm] (m05) at (10.100,-0.400) {};
  \node[cell text off] at ([yshift=1.5mm]m05.center) {inconsistent};
  \node[cell, minimum width=1.55cm, minimum height=0.78cm] (m06) at (11.800,-0.400) {};
  \node[cell text off] at ([yshift=1.5mm]m06.center) {$7$ rejected};
  \node[cell, cell equilibrium, minimum width=1.55cm, minimum height=0.78cm] (m07) at (13.500,-0.400) {};
  \node[cell text off] at ([yshift=1.5mm]m07.center) {inconsistent};
  \node[map head, anchor=east] at (0.700,-1.320) {small, margin 1};
  \node[cell feasible, minimum width=1.55cm, minimum height=0.78cm] (m10) at (1.600,-1.320) {};
  \node[cell text] at ([yshift=1.5mm]m10.center) {$5 \preceq 6$};
  \node[cell, minimum width=1.55cm, minimum height=0.78cm] (m11) at (3.300,-1.320) {};
  \node[cell text off] at ([yshift=1.5mm]m11.center) {inconsistent};
  \node[cell, minimum width=1.55cm, minimum height=0.78cm] (m12) at (5.000,-1.320) {};
  \node[cell text off] at ([yshift=1.5mm]m12.center) {$7$ rejected};
  \node[cell, minimum width=1.55cm, minimum height=0.78cm] (m13) at (6.700,-1.320) {};
  \node[cell text off] at ([yshift=1.5mm]m13.center) {inconsistent};
  \node[cell feasible, cell equilibrium, minimum width=1.55cm, minimum height=0.78cm] (m14) at (8.400,-1.320) {};
  \node[cell text] at ([yshift=1.5mm]m14.center) {$6 \preceq 6$};
  \node[cell, minimum width=1.55cm, minimum height=0.78cm] (m15) at (10.100,-1.320) {};
  \node[cell text off] at ([yshift=1.5mm]m15.center) {inconsistent};
  \node[cell, minimum width=1.55cm, minimum height=0.78cm] (m16) at (11.800,-1.320) {};
  \node[cell text off] at ([yshift=1.5mm]m16.center) {$8$ rejected};
  \node[cell, cell equilibrium, minimum width=1.55cm, minimum height=0.78cm] (m17) at (13.500,-1.320) {};
  \node[cell text off] at ([yshift=1.5mm]m17.center) {inconsistent};
  \node[map head, anchor=east] at (0.700,-2.240) {small, margin 2};
  \node[cell feasible, cell equilibrium, minimum width=1.55cm, minimum height=0.78cm] (m20) at (1.600,-2.240) {};
  \node[cell text] at ([yshift=1.5mm]m20.center) {$6 \preceq 6$};
  \node[cell, minimum width=1.55cm, minimum height=0.78cm] (m21) at (3.300,-2.240) {};
  \node[cell text off] at ([yshift=1.5mm]m21.center) {inconsistent};
  \node[cell, minimum width=1.55cm, minimum height=0.78cm] (m22) at (5.000,-2.240) {};
  \node[cell text off] at ([yshift=1.5mm]m22.center) {$8$ rejected};
  \node[cell, minimum width=1.55cm, minimum height=0.78cm] (m23) at (6.700,-2.240) {};
  \node[cell text off] at ([yshift=1.5mm]m23.center) {inconsistent};
  \node[cell, minimum width=1.55cm, minimum height=0.78cm] (m24) at (8.400,-2.240) {};
  \node[cell text off] at ([yshift=1.5mm]m24.center) {$7$ rejected};
  \node[cell, cell equilibrium, minimum width=1.55cm, minimum height=0.78cm] (m25) at (10.100,-2.240) {};
  \node[cell text off] at ([yshift=1.5mm]m25.center) {inconsistent};
  \node[cell, cell equilibrium, minimum width=1.55cm, minimum height=0.78cm] (m26) at (11.800,-2.240) {};
  \node[cell text off] at ([yshift=1.5mm]m26.center) {$9$ rejected};
  \node[cell, cell equilibrium, minimum width=1.55cm, minimum height=0.78cm] (m27) at (13.500,-2.240) {};
  \node[cell text off] at ([yshift=1.5mm]m27.center) {inconsistent};
  \node[map head, anchor=east] at (0.700,-3.160) {large, margin 0};
  \node[cell feasible, minimum width=1.55cm, minimum height=0.78cm] (m30) at (1.600,-3.160) {};
  \node[cell text] at ([yshift=1.5mm]m30.center) {$6 \preceq 6$};
  \node[cell feasible, minimum width=1.55cm, minimum height=0.78cm] (m31) at (3.300,-3.160) {};
  \node[cell text] at ([yshift=1.5mm]m31.center) {$6 \preceq 6$};
  \node[least point, minimum size=4pt] at ([yshift=-1.9mm]m31.center) {};
  \node[cell feasible, minimum width=1.55cm, minimum height=0.78cm] (m32) at (5.000,-3.160) {};
  \node[cell text] at ([yshift=1.5mm]m32.center) {$8 \preceq 8$};
  \node[cell feasible, cell equilibrium, minimum width=1.55cm, minimum height=0.78cm] (m33) at (6.700,-3.160) {};
  \node[cell text] at ([yshift=1.5mm]m33.center) {$8 \preceq 8$};
  \node[least point, minimum size=4pt] at ([yshift=-1.9mm]m33.center) {};
  \node[cell, minimum width=1.55cm, minimum height=0.78cm] (m34) at (8.400,-3.160) {};
  \node[cell text off] at ([yshift=1.5mm]m34.center) {$8$ rejected};
  \node[cell, minimum width=1.55cm, minimum height=0.78cm] (m35) at (10.100,-3.160) {};
  \node[cell text off] at ([yshift=1.5mm]m35.center) {$8$ rejected};
  \node[cell, minimum width=1.55cm, minimum height=0.78cm] (m36) at (11.800,-3.160) {};
  \node[cell text off] at ([yshift=1.5mm]m36.center) {$10$ rejected};
  \node[cell, minimum width=1.55cm, minimum height=0.78cm] (m37) at (13.500,-3.160) {};
  \node[cell text off] at ([yshift=1.5mm]m37.center) {$10$ rejected};
  \node[map head, anchor=east] at (0.700,-4.080) {large, margin 1};
  \node[cell, minimum width=1.55cm, minimum height=0.78cm] (m40) at (1.600,-4.080) {};
  \node[cell text off] at ([yshift=1.5mm]m40.center) {$7$ rejected};
  \node[cell, minimum width=1.55cm, minimum height=0.78cm] (m41) at (3.300,-4.080) {};
  \node[cell text off] at ([yshift=1.5mm]m41.center) {$7$ rejected};
  \node[cell, minimum width=1.55cm, minimum height=0.78cm] (m42) at (5.000,-4.080) {};
  \node[cell text off] at ([yshift=1.5mm]m42.center) {$9$ rejected};
  \node[cell, minimum width=1.55cm, minimum height=0.78cm] (m43) at (6.700,-4.080) {};
  \node[cell text off] at ([yshift=1.5mm]m43.center) {$9$ rejected};
  \node[cell, minimum width=1.55cm, minimum height=0.78cm] (m44) at (8.400,-4.080) {};
  \node[cell text off] at ([yshift=1.5mm]m44.center) {$9$ rejected};
  \node[cell, cell equilibrium, minimum width=1.55cm, minimum height=0.78cm] (m45) at (10.100,-4.080) {};
  \node[cell text off] at ([yshift=1.5mm]m45.center) {$9$ rejected};
  \node[cell, cell equilibrium, minimum width=1.55cm, minimum height=0.78cm] (m46) at (11.800,-4.080) {};
  \node[cell text off] at ([yshift=1.5mm]m46.center) {$11$ rejected};
  \node[cell, cell equilibrium, minimum width=1.55cm, minimum height=0.78cm] (m47) at (13.500,-4.080) {};
  \node[cell text off] at ([yshift=1.5mm]m47.center) {$11$ rejected};
  \node[map head, anchor=east] at (0.700,-5.000) {large, margin 2};
  \node[cell, minimum width=1.55cm, minimum height=0.78cm] (m50) at (1.600,-5.000) {};
  \node[cell text off] at ([yshift=1.5mm]m50.center) {$8$ rejected};
  \node[cell, minimum width=1.55cm, minimum height=0.78cm] (m51) at (3.300,-5.000) {};
  \node[cell text off] at ([yshift=1.5mm]m51.center) {$8$ rejected};
  \node[cell, minimum width=1.55cm, minimum height=0.78cm] (m52) at (5.000,-5.000) {};
  \node[cell text off] at ([yshift=1.5mm]m52.center) {$10$ rejected};
  \node[cell, minimum width=1.55cm, minimum height=0.78cm] (m53) at (6.700,-5.000) {};
  \node[cell text off] at ([yshift=1.5mm]m53.center) {$10$ rejected};
  \node[cell, minimum width=1.55cm, minimum height=0.78cm] (m54) at (8.400,-5.000) {};
  \node[cell text off] at ([yshift=1.5mm]m54.center) {$10$ rejected};
  \node[cell, cell equilibrium, minimum width=1.55cm, minimum height=0.78cm] (m55) at (10.100,-5.000) {};
  \node[cell text off] at ([yshift=1.5mm]m55.center) {$10$ rejected};
  \node[cell, cell equilibrium, minimum width=1.55cm, minimum height=0.78cm] (m56) at (11.800,-5.000) {};
  \node[cell text off] at ([yshift=1.5mm]m56.center) {$12$ rejected};
  \node[cell, cell equilibrium, minimum width=1.55cm, minimum height=0.78cm] (m57) at (13.500,-5.000) {};
  \node[cell text off] at ([yshift=1.5mm]m57.center) {$12$ rejected};
\end{tikzpicture}

%% file: figs/case-study-tradeoff-private.tikz
\providecolor{cdR}{HTML}{B30306}%
\providecolor{cdNote}{HTML}{3C3C3C}%
\providecommand{\SI}[2]{$#1$\,#2}%
\providecommand{\si}[1]{#1}%
\providecommand{\kilogram}{kg}%
\providecommand{\priceUnit}{k\$}%
\tikzset{%
  cd/.style={font=\rmfamily, line cap=butt, line join=round, >=Stealth},%
  R name/.style={text=cdR, inner sep=1pt, font=\scriptsize},%
  plot axis/.style={draw=black, line width=0.6pt, -{Stealth[length=4pt, width=4pt]}},%
  plot label/.style={font=\scriptsize, inner sep=1pt},%
  tick/.style={draw=black, line width=0.5pt},%
  accepted bar/.style={fill=black!12, draw=none},%
  iterate/.style={circle, draw=black, fill=white, line width=0.5pt, inner sep=0pt, minimum size=4pt},%
  design/.style={iterate, minimum size=5pt},%
  least point/.style={circle, fill=black, inner sep=0pt, minimum size=6pt},%
  pareto ring/.style={circle, draw=black, line width=0.5pt, fill=none, inner sep=0pt, minimum size=9.5pt},%
  count label/.style={font=\tiny, inner sep=0.5pt, text=cdNote},%
}%
\begin{tikzpicture}[cd]
  \fill[accepted bar] (0.000,-0.130) rectangle (5.440,0.130);
  \node[plot label, anchor=east] at (-0.150,-0.000) {\SI{2}{\kilogram}, $\mathsf{all}$};
  \node[pareto ring] at (5.440,-0.000) {};
  \node[least point] at (5.440,-0.000) {};
  \fill[accepted bar] (0.000,-0.670) rectangle (5.440,-0.410);
  \node[plot label, anchor=east] at (-0.150,-0.540) {\SI{2}{\kilogram}, $\mathsf{night}$};
  \node[design] at (5.440,-0.540) {};
  \fill[accepted bar] (0.000,-1.210) rectangle (4.080,-0.950);
  \node[plot label, anchor=east] at (-0.150,-1.080) {\SI{2}{\kilogram}, $\mathsf{rain}$};
  \node[pareto ring] at (4.080,-1.080) {};
  \node[design] at (4.080,-1.080) {};
  \fill[accepted bar] (0.000,-1.750) rectangle (4.080,-1.490);
  \node[plot label, anchor=east] at (-0.150,-1.620) {\SI{2}{\kilogram}, $\mathsf{day}$};
  \node[design] at (4.080,-1.620) {};
  \fill[accepted bar] (0.000,-2.290) rectangle (4.080,-2.030);
  \node[plot label, anchor=east] at (-0.150,-2.160) {\SI{1}{\kilogram}, $\mathsf{night}$};
  \node[pareto ring] at (4.080,-2.160) {};
  \node[least point] at (4.080,-2.160) {};
  \fill[accepted bar] (0.000,-2.830) rectangle (4.080,-2.570);
  \node[plot label, anchor=east] at (-0.150,-2.700) {\SI{1}{\kilogram}, $\mathsf{day}$};
  \node[pareto ring] at (2.720,-2.700) {};
  \node[design] at (2.720,-2.700) {};
  \node[design] at (3.400,-2.700) {};
  \node[least point] at (4.080,-2.700) {};
  \node[count label, anchor=south west] at (4.140,-2.640) {$2$};
  \draw[plot axis] (0.000,-2.890) -- (6.120,-2.890);
  \draw[tick] (0.000,-2.890) -- (0.000,-2.970);
  \node[plot label, anchor=north] at (0.000,-2.990) {$0$};
  \draw[tick] (1.360,-2.890) -- (1.360,-2.970);
  \node[plot label, anchor=north] at (1.360,-2.990) {$2$};
  \draw[tick] (2.720,-2.890) -- (2.720,-2.970);
  \node[plot label, anchor=north] at (2.720,-2.990) {$4$};
  \draw[tick] (4.080,-2.890) -- (4.080,-2.970);
  \node[plot label, anchor=north] at (4.080,-2.990) {$6$};
  \draw[tick] (5.440,-2.890) -- (5.440,-2.970);
  \node[plot label, anchor=north] at (5.440,-2.990) {$8$};
  \draw[draw=black!40, line width=0.4pt] (0.000,-2.890) -- (0.000,0.300);
  \node[R name, anchor=north east] at (6.120,-3.310) {total cost $c$ in \si{\priceUnit}};
  \node[plot label, anchor=east] at (2.500,-2.700) {cheapest design};
\end{tikzpicture}

%% file: figs/case-study-tradeoff-budget.tikz
\providecolor{cdR}{HTML}{B30306}%
\providecolor{cdNote}{HTML}{3C3C3C}%
\providecommand{\SI}[2]{$#1$\,#2}%
\providecommand{\si}[1]{#1}%
\providecommand{\kilogram}{kg}%
\providecommand{\priceUnit}{k\$}%
\tikzset{%
  cd/.style={font=\rmfamily, line cap=butt, line join=round, >=Stealth},%
  R name/.style={text=cdR, inner sep=1pt, font=\scriptsize},%
  plot axis/.style={draw=black, line width=0.6pt, -{Stealth[length=4pt, width=4pt]}},%
  plot label/.style={font=\scriptsize, inner sep=1pt},%
  tick/.style={draw=black, line width=0.5pt},%
  accepted bar/.style={fill=black!12, draw=none},%
  iterate/.style={circle, draw=black, fill=white, line width=0.5pt, inner sep=0pt, minimum size=4pt},%
  design/.style={iterate, minimum size=5pt},%
  least point/.style={circle, fill=black, inner sep=0pt, minimum size=6pt},%
  pareto ring/.style={circle, draw=black, line width=0.5pt, fill=none, inner sep=0pt, minimum size=9.5pt},%
  count label/.style={font=\tiny, inner sep=0.5pt, text=cdNote},%
}%
\begin{tikzpicture}[cd]
  \fill[accepted bar] (0.000,-0.130) rectangle (5.440,0.130);
  \node[plot label, anchor=east] at (-0.150,-0.000) {\SI{2}{\kilogram}, $\mathsf{all}$};
  \node[pareto ring] at (5.440,-0.000) {};
  \node[least point] at (5.440,-0.000) {};
  \fill[accepted bar] (0.000,-0.670) rectangle (5.440,-0.410);
  \node[plot label, anchor=east] at (-0.150,-0.540) {\SI{2}{\kilogram}, $\mathsf{night}$};
  \node[least point] at (5.440,-0.540) {};
  \fill[accepted bar] (0.000,-1.210) rectangle (4.080,-0.950);
  \node[plot label, anchor=east] at (-0.150,-1.080) {\SI{2}{\kilogram}, $\mathsf{rain}$};
  \node[pareto ring] at (4.080,-1.080) {};
  \node[design] at (4.080,-1.080) {};
  \fill[accepted bar] (0.000,-1.750) rectangle (4.080,-1.490);
  \node[plot label, anchor=east] at (-0.150,-1.620) {\SI{2}{\kilogram}, $\mathsf{day}$};
  \node[design] at (4.080,-1.620) {};
  \fill[accepted bar] (0.000,-2.290) rectangle (4.080,-2.030);
  \node[plot label, anchor=east] at (-0.150,-2.160) {\SI{1}{\kilogram}, $\mathsf{night}$};
  \node[pareto ring] at (4.080,-2.160) {};
  \node[design] at (4.080,-2.160) {};
  \fill[accepted bar] (0.000,-2.830) rectangle (4.080,-2.570);
  \node[plot label, anchor=east] at (-0.150,-2.700) {\SI{1}{\kilogram}, $\mathsf{day}$};
  \node[pareto ring] at (2.720,-2.700) {};
  \node[design] at (2.720,-2.700) {};
  \node[design] at (3.400,-2.700) {};
  \node[least point] at (4.080,-2.700) {};
  \node[count label, anchor=south west] at (4.140,-2.640) {$2$};
  \draw[plot axis] (0.000,-2.890) -- (6.120,-2.890);
  \draw[tick] (0.000,-2.890) -- (0.000,-2.970);
  \node[plot label, anchor=north] at (0.000,-2.990) {$0$};
  \draw[tick] (1.360,-2.890) -- (1.360,-2.970);
  \node[plot label, anchor=north] at (1.360,-2.990) {$2$};
  \draw[tick] (2.720,-2.890) -- (2.720,-2.970);
  \node[plot label, anchor=north] at (2.720,-2.990) {$4$};
  \draw[tick] (4.080,-2.890) -- (4.080,-2.970);
  \node[plot label, anchor=north] at (4.080,-2.990) {$6$};
  \draw[tick] (5.440,-2.890) -- (5.440,-2.970);
  \node[plot label, anchor=north] at (5.440,-2.990) {$8$};
  \draw[draw=black!40, line width=0.4pt] (0.000,-2.890) -- (0.000,0.300);
  \node[R name, anchor=north east] at (6.120,-3.310) {total cost $c$ in \si{\priceUnit}};
  \node[plot label, anchor=east] at (2.500,-2.700) {cheapest design};
\end{tikzpicture}

%% file: figs/case-study-tradeoff-stage4.tikz
\providecolor{cdR}{HTML}{B30306}%
\providecolor{cdNote}{HTML}{3C3C3C}%
\providecommand{\SI}[2]{$#1$\,#2}%
\providecommand{\si}[1]{#1}%
\providecommand{\kilogram}{kg}%
\providecommand{\priceUnit}{k\$}%
\tikzset{%
  cd/.style={font=\rmfamily, line cap=butt, line join=round, >=Stealth},%
  R name/.style={text=cdR, inner sep=1pt, font=\scriptsize},%
  plot axis/.style={draw=black, line width=0.6pt, -{Stealth[length=4pt, width=4pt]}},%
  plot label/.style={font=\scriptsize, inner sep=1pt},%
  tick/.style={draw=black, line width=0.5pt},%
  accepted bar/.style={fill=black!12, draw=none},%
  iterate/.style={circle, draw=black, fill=white, line width=0.5pt, inner sep=0pt, minimum size=4pt},%
  design/.style={iterate, minimum size=5pt},%
  least point/.style={circle, fill=black, inner sep=0pt, minimum size=6pt},%
  pareto ring/.style={circle, draw=black, line width=0.5pt, fill=none, inner sep=0pt, minimum size=9.5pt},%
  count label/.style={font=\tiny, inner sep=0.5pt, text=cdNote},%
}%
\begin{tikzpicture}[cd]
  \fill[accepted bar] (0.000,-0.130) rectangle (5.440,0.130);
  \node[plot label, anchor=east] at (-0.150,-0.000) {\SI{2}{\kilogram}, $\mathsf{all}$};
  \node[pareto ring] at (5.440,-0.000) {};
  \node[least point] at (5.440,-0.000) {};
  \fill[accepted bar] (0.000,-0.670) rectangle (5.440,-0.410);
  \node[plot label, anchor=east] at (-0.150,-0.540) {\SI{2}{\kilogram}, $\mathsf{night}$};
  \node[design] at (5.440,-0.540) {};
  \fill[accepted bar] (0.000,-1.210) rectangle (4.080,-0.950);
  \node[plot label, anchor=east] at (-0.150,-1.080) {\SI{2}{\kilogram}, $\mathsf{rain}$};
  \node[pareto ring] at (4.080,-1.080) {};
  \node[design] at (4.080,-1.080) {};
  \fill[accepted bar] (0.000,-1.750) rectangle (4.080,-1.490);
  \node[plot label, anchor=east] at (-0.150,-1.620) {\SI{2}{\kilogram}, $\mathsf{day}$};
  \node[design] at (4.080,-1.620) {};
  \fill[accepted bar] (0.000,-2.290) rectangle (4.080,-2.030);
  \node[plot label, anchor=east] at (-0.150,-2.160) {\SI{1}{\kilogram}, $\mathsf{night}$};
  \node[pareto ring] at (4.080,-2.160) {};
  \node[least point] at (4.080,-2.160) {};
  \fill[accepted bar] (0.000,-2.830) rectangle (4.080,-2.570);
  \node[plot label, anchor=east] at (-0.150,-2.700) {\SI{1}{\kilogram}, $\mathsf{day}$};
  \node[pareto ring] at (2.720,-2.700) {};
  \node[design] at (2.720,-2.700) {};
  \node[least point] at (3.400,-2.700) {};
  \node[design] at (4.080,-2.700) {};
  \draw[plot axis] (0.000,-2.890) -- (6.120,-2.890);
  \draw[tick] (0.000,-2.890) -- (0.000,-2.970);
  \node[plot label, anchor=north] at (0.000,-2.990) {$0$};
  \draw[tick] (1.360,-2.890) -- (1.360,-2.970);
  \node[plot label, anchor=north] at (1.360,-2.990) {$2$};
  \draw[tick] (2.720,-2.890) -- (2.720,-2.970);
  \node[plot label, anchor=north] at (2.720,-2.990) {$4$};
  \draw[tick] (4.080,-2.890) -- (4.080,-2.970);
  \node[plot label, anchor=north] at (4.080,-2.990) {$6$};
  \draw[tick] (5.440,-2.890) -- (5.440,-2.970);
  \node[plot label, anchor=north] at (5.440,-2.990) {$8$};
  \draw[draw=black!40, line width=0.4pt] (0.000,-2.890) -- (0.000,0.300);
  \node[R name, anchor=north east] at (6.120,-3.310) {total cost $c$ in \si{\priceUnit}};
  \node[plot label, anchor=east] at (2.500,-2.700) {cheapest design};
\end{tikzpicture}

%% file: figs/case-study-tradeoff-mission.tikz
\providecolor{cdR}{HTML}{B30306}%
\providecolor{cdNote}{HTML}{3C3C3C}%
\providecommand{\SI}[2]{$#1$\,#2}%
\providecommand{\si}[1]{#1}%
\providecommand{\kilogram}{kg}%
\providecommand{\priceUnit}{k\$}%
\tikzset{%
  cd/.style={font=\rmfamily, line cap=butt, line join=round, >=Stealth},%
  R name/.style={text=cdR, inner sep=1pt, font=\scriptsize},%
  plot axis/.style={draw=black, line width=0.6pt, -{Stealth[length=4pt, width=4pt]}},%
  plot label/.style={font=\scriptsize, inner sep=1pt},%
  tick/.style={draw=black, line width=0.5pt},%
  accepted bar/.style={fill=black!12, draw=none},%
  iterate/.style={circle, draw=black, fill=white, line width=0.5pt, inner sep=0pt, minimum size=4pt},%
  design/.style={iterate, minimum size=5pt},%
  least point/.style={circle, fill=black, inner sep=0pt, minimum size=6pt},%
  pareto ring/.style={circle, draw=black, line width=0.5pt, fill=none, inner sep=0pt, minimum size=9.5pt},%
  count label/.style={font=\tiny, inner sep=0.5pt, text=cdNote},%
}%
\begin{tikzpicture}[cd]
  \fill[accepted bar] (0.000,-0.130) rectangle (5.440,0.130);
  \node[plot label, anchor=east] at (-0.150,-0.000) {\SI{2}{\kilogram}, $\mathsf{all}$};
  \node[pareto ring] at (5.440,-0.000) {};
  \node[least point] at (5.440,-0.000) {};
  \fill[accepted bar] (0.000,-0.670) rectangle (5.440,-0.410);
  \node[plot label, anchor=east] at (-0.150,-0.540) {\SI{2}{\kilogram}, $\mathsf{night}$};
  \node[design] at (5.440,-0.540) {};
  \fill[accepted bar] (0.000,-1.210) rectangle (4.080,-0.950);
  \node[plot label, anchor=east] at (-0.150,-1.080) {\SI{2}{\kilogram}, $\mathsf{rain}$};
  \node[pareto ring] at (4.080,-1.080) {};
  \node[least point] at (4.080,-1.080) {};
  \fill[accepted bar] (0.000,-1.750) rectangle (4.080,-1.490);
  \node[plot label, anchor=east] at (-0.150,-1.620) {\SI{2}{\kilogram}, $\mathsf{day}$};
  \node[design] at (4.080,-1.620) {};
  \fill[accepted bar] (0.000,-2.290) rectangle (4.080,-2.030);
  \node[plot label, anchor=east] at (-0.150,-2.160) {\SI{1}{\kilogram}, $\mathsf{night}$};
  \node[pareto ring] at (4.080,-2.160) {};
  \node[least point] at (4.080,-2.160) {};
  \fill[accepted bar] (0.000,-2.830) rectangle (4.080,-2.570);
  \node[plot label, anchor=east] at (-0.150,-2.700) {\SI{1}{\kilogram}, $\mathsf{day}$};
  \node[pareto ring] at (2.720,-2.700) {};
  \node[least point] at (2.720,-2.700) {};
  \node[design] at (3.400,-2.700) {};
  \node[design] at (4.080,-2.700) {};
  \draw[plot axis] (0.000,-2.890) -- (6.120,-2.890);
  \draw[tick] (0.000,-2.890) -- (0.000,-2.970);
  \node[plot label, anchor=north] at (0.000,-2.990) {$0$};
  \draw[tick] (1.360,-2.890) -- (1.360,-2.970);
  \node[plot label, anchor=north] at (1.360,-2.990) {$2$};
  \draw[tick] (2.720,-2.890) -- (2.720,-2.970);
  \node[plot label, anchor=north] at (2.720,-2.990) {$4$};
  \draw[tick] (4.080,-2.890) -- (4.080,-2.970);
  \node[plot label, anchor=north] at (4.080,-2.990) {$6$};
  \draw[tick] (5.440,-2.890) -- (5.440,-2.970);
  \node[plot label, anchor=north] at (5.440,-2.990) {$8$};
  \draw[draw=black!40, line width=0.4pt] (0.000,-2.890) -- (0.000,0.300);
  \node[R name, anchor=north east] at (6.120,-3.310) {total cost $c$ in \si{\priceUnit}};
  \node[plot label, anchor=east] at (2.500,-2.700) {cheapest design};
\end{tikzpicture}

%% file: sections/case-study-strategies.tex
\subsection{Other auxiliary strategies}
\label{sec:case-study-strategies}

The games of the previous subsections fix one auxiliary strategy, payment at cost.
The suppliers would not agree on it, because it pays them the least that the customer can pay.
This subsection asks which equilibria of stages 4 and 5 change when the customer pays more than the parts cost and the surplus goes to a supplier.
The \glspluav that the customer accepts and the failures that no party can repair alone stay the same, because they depend only on the parts, on the customer and on the division of the decisions among the parties.
The other equilibria change only through the feasible \glspluav that leave a surplus, those that cost less than the limit of the customer under payment at cost.
The full budget sets the total cost to the largest one that the customer accepts.
Under the full budget, stage 4 loses its feasible equilibrium with dense cells, because the surplus of the cheapest \glsuav goes to the battery supplier, who then earns more with standard cells.
The $81$ games of stage 5 have more feasible equilibria in total, because each feasible \glsuav then costs the limit of its tier, so a move within a tier changes no total cost and fewer moves pay.
When every player has the private motivation, the equilibria of stage 5 are the same under payment at cost and under the full budget, and at the feasible ones the customer pays its limit under both.

We compute stage 4 under the auxiliary strategies $\auxStrategyShare{0}$, $\auxStrategyShare{1/2}$ and $\auxStrategyShare{1}$ of \cref{ex:drone-bid-spectrum}, which are payment at cost, the midpoint and the full budget, and stage 5 under payment at cost and the full budget.
The auxiliary strategy $\auxStrategyShare{\lambda}$ sets the total cost at a feasible action profile to $C + \lambda (B - C)$, where $C$ is the total cost under payment at cost and $B$ the largest total cost that the customer accepts.
The surplus $\lambda (B - C)$ goes to one supplier by the rule of \cref{ex:drone-bid-spectrum}.
We look for the action profiles whose total costs change, and for the equilibria that appear or disappear with them.

Of the $7$ feasible action profiles of stage 4, two alone leave a surplus $B - C$.
The cheapest \glsuav $\tup{\designOption{small}, \allowbreak \designOption{standard}, \allowbreak \designOption{camera}, \allowbreak \designOption{lite}}$ leaves \SI{2}{\priceUnit}, and $\tup{\designOption{small}, \allowbreak \designOption{dense}, \allowbreak \designOption{camera}, \allowbreak \designOption{lite}}$ leaves \SI{1}{\priceUnit}.
At the five other feasible action profiles, the total cost under payment at cost is already the limit of the tier, so the three auxiliary strategies give the same total cost and the same payments.
The surplus at the cheapest \glsuav goes to the battery supplier, because the pack and the kit both cost \SI{1}{\priceUnit}.
The surplus at the \glsuav with dense cells goes to the sensor maker, whose kit at \SI{1}{\priceUnit} costs less than the pack at \SI{2}{\priceUnit}.
The games $\designGameOf{\diagramD}{\dprb}{\auxStrategyShare{0}}$ and $\designGameOf{\diagramD}{\dprb}{\auxStrategyShare{1/2}}$ have the three feasible equilibria of \cref{ex:drone-customer}, with the \glsuav with dense cells at $5$ and at \SI{5.5}{\priceUnit}, respectively.
The full budget removes this \glsuav from the equilibria and keeps $\tup{\designOption{small}, \allowbreak \designOption{standard}, \allowbreak \designOption{lidar}, \allowbreak \designOption{lite}}$ at \SI{6}{\priceUnit} and $\tup{\designOption{large}, \allowbreak \designOption{standard}, \allowbreak \designOption{lidar}, \allowbreak \designOption{deep}}$ at \SI{8}{\priceUnit}.
The \glsuav with dense cells is an equilibrium exactly when $\lambda \leq 1/2$, as \cref{ex:drone-bid-rules} shows.
The infeasible equilibrium $\tup{\designOption{small}, \allowbreak \designOption{dense}, \allowbreak \designOption{lidar}, \allowbreak \designOption{deep}}$ stays under the three auxiliary strategies, by \cref{rem:feasible-and-infeasible-equilibria}.
{}

In stage 5, we compare the two ends of the spectrum, at which the total cost does not depend on how the margin of the integrator and the surplus combine.
Payment at cost sets the total cost to the three prices and the margin, and the full budget sets it to $B$.
The surplus under the full budget is then $B$ minus the prices and the margin.
Each of the $81$ games has the same $10$ feasible action profiles and the same $11$ infeasible equilibria under every auxiliary strategy.
The total costs differ between the two ends at three feasible action profiles alone, those that cost less than the limit of the basic tier under payment at cost.
These action profiles are the cheapest \glsuav $\tup{\designOption{small}/0, \allowbreak \designOption{standard}, \allowbreak \designOption{camera}, \allowbreak \designOption{lite}}$, $\tup{\designOption{small}/0, \allowbreak \designOption{dense}, \allowbreak \designOption{camera}, \allowbreak \designOption{lite}}$ and $\tup{\designOption{small}/1, \allowbreak \designOption{standard}, \allowbreak \designOption{camera}, \allowbreak \designOption{lite}}$.
Under the full budget, every feasible \glsuav costs the limit of its tier, \SI{6}{\priceUnit} on the basic tier and \SI{8}{\priceUnit} on the night tier, whatever the actions of the parties.
A move within a tier then changes no total cost.
A party with the budget motivation, which maximizes the total cost, gains only by a move to the other tier.
A party with the mission motivation compares the \glspluav of a tier by their payload and envelope alone.

The $81$ games have $402$ feasible equilibria in total under the full budget, against $306$ under payment at cost.
The cheapest \glsuav, which costs \SI{6}{\priceUnit} under the full budget, is an equilibrium of $9$ games, against $3$.
Each of the three other Pareto-optimal designs of \cref{ex:drone-codesign-query} is an equilibrium of as many games under the two auxiliary strategies.
The \glsuav of \SI{1}{\kilogram} that flies at night is an equilibrium of $54$ games, the \glsuav of \SI{2}{\kilogram} that flies in the rain of $27$, and the \glsuav of \SI{2}{\kilogram} that flies in all conditions of $81$.
Under each of the two auxiliary strategies, the $81$ games have $24$ different sets of equilibria.
The number of games in which an action profile is an equilibrium changes at the three action profiles whose total costs change and at $\tup{\designOption{small}/1, \allowbreak \designOption{dense}, \allowbreak \designOption{camera}, \allowbreak \designOption{lite}}$ alone.
The \glsuav $\tup{\designOption{small}/0, \allowbreak \designOption{dense}, \allowbreak \designOption{camera}, \allowbreak \designOption{lite}}$ is an equilibrium of $36$ games under the full budget, against $18$, and $\tup{\designOption{small}/1, \allowbreak \designOption{standard}, \allowbreak \designOption{camera}, \allowbreak \designOption{lite}}$ of $27$, against none.
The \glsuav $\tup{\designOption{small}/1, \allowbreak \designOption{dense}, \allowbreak \designOption{camera}, \allowbreak \designOption{lite}}$ costs \SI{6}{\priceUnit} under both auxiliary strategies, and it is an equilibrium of all $81$ games under the full budget, against $36$.
From this \glsuav, the only moves to a feasible \glsuav are the move of the integrator to the margin $0$ and the move of the battery supplier to standard cells.
Under payment at cost, both moves lower the total cost to \SI{5}{\priceUnit}, so the \glsuav is no equilibrium when the integrator or the battery supplier has the mission motivation.
Under the full budget, both moves give a \glsuav of \SI{1}{\kilogram} that flies by day at \SI{6}{\priceUnit}, and the battery supplier receives \SI{2}{\priceUnit} before and after its move.
No party therefore gains from a move, whatever its motivation.

When every player has the private motivation, the game has the same $15$ equilibria under the two auxiliary strategies, $4$ of them feasible.
Its four feasible equilibria already cost the limit of their tier under payment at cost.
There, the parties raise the margin and the prices of their parts until a further step would make the \glsuav infeasible, as \cref{lem:markup-limit} states.
Under the full budget, the auxiliary player sets these total costs to the limit itself.
When every player has the mission motivation, the cheapest \glsuav is no equilibrium under the full budget.
The sensor maker then moves to the LiDAR, which gives a \glsuav of \SI{1}{\kilogram} that flies at night at the same total cost of \SI{6}{\priceUnit}.
The game then has five feasible equilibria, and two of them, $\tup{\designOption{small}/0, \allowbreak \designOption{dense}, \allowbreak \designOption{camera}, \allowbreak \designOption{lite}}$ and $\tup{\designOption{small}/1, \allowbreak \designOption{dense}, \allowbreak \designOption{camera}, \allowbreak \designOption{lite}}$, offer \SI{1}{\kilogram} by day at \SI{6}{\priceUnit}, less than the \glsuav with the LiDAR offers at the same total cost.
Under the full budget, parties who share the goal of the customer thus settle also on \glspluav that are no Pareto-optimal designs, unlike the four equilibria of \cref{fig:case-study-tradeoff-mission} under payment at cost.
Under the interests of stage 4, the full budget replaces $\tup{\designOption{small}/0, \allowbreak \designOption{dense}, \allowbreak \designOption{camera}, \allowbreak \designOption{lite}}$ at \SI{5}{\priceUnit} by the same \glsuav with the margin $1$ at \SI{6}{\priceUnit}, and keeps the two other feasible equilibria.
{}

The comparison depends on the rule that shares the surplus.
Three other rules keep the \glsuav with dense cells among the equilibria of stage 4 under the midpoint and the full budget.
These rules are a tie to the sensor maker, an equal split between the two suppliers, and a surplus that stays at the bid.
Under the full budget, stage 5 has $414$, $411$ and $408$ feasible equilibria under these three rules, respectively, in place of $402$.

The comparison concerns the price, because the parties disagree on the total of the bid.
For a total that no party gains from, such as the emission of \cref{ex:drone-emission}, every party prefers the least total, so the parties agree on the value at the ledger, as \cref{fig:drone-bid-ledger} shows beside the bid.
{}

%% file: sections/conclusion.tex
\section{Conclusion}
\label{sec:conclusion}

In this paper, we introduced co-design games, in which several players design the components of a system that a co-design diagram describes.
The diagram with players and interests, an environment requirement and an auxiliary strategy define a design game, whose Nash equilibria predict the designs on which the players can settle.
The auxiliary strategy fixes the values that the players leave open, and whether the players would agree on it depends on the situation, as the price and the emission of the \glsuav show.
A best design of a criterion need not be an equilibrium, and a feasible equilibrium need not be a best design.
A design whose selected system-level resource is minimal among the attainable ones is an equilibrium when each player who can change its own action there and still meet the requirement minimizes that resource and gains nothing else at the same resource.
Under a given auxiliary strategy, a query on the owned ports returns equilibria, with ownership read under that auxiliary strategy, while the queries for best responses need a property of the auxiliary strategy.
Under an auxiliary strategy without spillover, equilibria restrict to the components of an interconnection, and they compose from equilibria of the components under restrictions of that auxiliary strategy when each shared player has a single action in one component.
On the \glsuav under payment at cost, the cheapest design is an equilibrium in $3$ of the $81$ games of motivations, exactly those to which \cref{thm:optimal-design-equilibrium} applies, and every game has the same $11$ infeasible equilibria.
When the auxiliary strategy passes the full budget of the customer to a supplier, the cheapest design is an equilibrium in $9$ games and the feasible equilibria rise from $306$ to $402$, while the feasible action profiles and the infeasible equilibria stay the same.
The design that a system reaches thus depends on who designs each component, on what the parties want and on the auxiliary strategy that fixes the values that no party chooses.

%% file: sections/discussion.tex
\section{Extensions and discussion}
\label{sec:discussion}

The conclusions of \cref{sec:conclusion} hold for the model of \crefrange{sec:games-from-diagrams}{sec:case-study}, which we call the baseline model.
This section relaxes the four assumptions on which the baseline model rests.
First, the auxiliary strategy is given.
Second, an action profile is an equilibrium when no single player gains by changing its own action.
Third, the players choose their actions at the same time.
Fourth, the environment states one requirement.
The first four subsections drop these assumptions one at a time, in this order, and keep the other three.
Where an extension keeps the first assumption, one auxiliary strategy serves an action profile and every deviation from it, and every terminal action profile of a sequence of moves.
The last subsection collects the questions that the paper leaves open.

\subsection{The auxiliary strategy and notions of equilibrium}
\label{sec:discussion-auxiliary-player}

An auxiliary strategy is plausible for a co-design game when the parties are willing to take part in the game under it, as \cref{sec:auxiliary-player} says.
No criterion that is independent of the situation selects a plausible auxiliary strategy.
At the bid of \cref{ex:drone-bid-spectrum}, the integrator prefers payment at cost and the supplier who receives the surplus prefers the full budget, while every party accepts the least total of emissions in \cref{ex:drone-emission}, as \cref{fig:drone-bid-ledger} shows.
The game $\designGameOf{\diagramD}{\dprb}{\auxStrategy}$ takes the auxiliary strategy as given, and in practice the parties can discuss the auxiliary strategy and agree on it before they act.
This subsection drops the first assumption of the baseline model and asks which action profiles are equilibria under every auxiliary strategy that the parties may agree on, and how the parties settle on one.

Negotiating an auxiliary strategy differs from testing an action profile under several auxiliary strategies.
Negotiating an auxiliary strategy means that the parties settle on one auxiliary strategy before they act, and the game is then the game under that auxiliary strategy.
Testing an action profile keeps the action profile fixed and asks whether it is an equilibrium under each auxiliary strategy of a set, without settling on one.
For a fixed requirement, \cref{def:equilibrium-quantifiers} gives the three notions that such a test decides, namely an equilibrium under a given auxiliary strategy, under some auxiliary strategy and under every auxiliary strategy.
An equilibrium under every auxiliary strategy is an equilibrium under the given auxiliary strategy, and an equilibrium under the given auxiliary strategy is an equilibrium under some auxiliary strategy, namely the given one.
Where a co-design game has a plausible auxiliary strategy, the parties settle on it, and the plausible auxiliary strategy is the given auxiliary strategy of the first notion.
An equilibrium under every auxiliary strategy stays an equilibrium whatever auxiliary strategy the parties settle on.
For an equilibrium under some auxiliary strategy, the auxiliary strategy that makes the action profile an equilibrium need not be plausible for the co-design game, so the parties may reject it.

The action profile $\tup{\designOption{small}, \allowbreak \designOption{dense}, \allowbreak \designOption{camera}, \allowbreak \designOption{lite}}$ of stage 4 in \cref{ex:drone-bid-rules} separates the three notions.
This action profile is an equilibrium under payment at cost and under the midpoint.
The action profile is no equilibrium under the full budget, because the battery supplier then earns \SI{3}{\priceUnit} with standard cells against \SI{2}{\priceUnit} with dense cells.
With payment at cost as the given auxiliary strategy, the action profile is an equilibrium under the given auxiliary strategy and under some auxiliary strategy, and not under every auxiliary strategy.
With the full budget as the given auxiliary strategy, the action profile is an equilibrium under some auxiliary strategy and not under the given auxiliary strategy.

The three notions coincide at the action profiles that violate $\dprb$, by \cref{rem:feasible-and-infeasible-equilibria}.
The notions also coincide at every action profile when every port of interest is determined in the sense of \cref{rem:determined-ports} at every action profile that satisfies $\dprb$, because every auxiliary strategy then gives the players the same outcomes.
The paper does not restrict the ports of interest to the determined ports, because the restriction excludes most system-level ports.
One excluded port is the total cost of the bid in \cref{ex:drone-least-pick}, in which the integrator is interested.
The auxiliary strategies of \cref{ex:drone-bid-spectrum} set this total cost to different values.
The three parts of \cref{prop:aux-strategies-agree} hold for every diagram, without this restriction.

\Cref{lem:hardness} in the appendix shows that deciding whether an equilibrium exists under a given auxiliary strategy is NP-hard, with the auxiliary strategy that its co-design games fix.
The text after the lemma shows that the reduction of its proof gives no hardness under some auxiliary strategy.
The complexity of the decision under some auxiliary strategy and under every auxiliary strategy is open.

The paper has one auxiliary player, which fixes the values of all the ports at once.
An auxiliary player per node would choose the values at its node from only the demand that reaches the node.
The two readings agree in a diagram that is sized by the demand.
In such a diagram and at every action profile that satisfies the requirement, an auxiliary player per node that applies the order of \cref{def:pareto-pick} at its node takes the values of the least pick, which \cref{lem:least-pick-sized} finds one node at a time.
In general, auxiliary strategies chosen for the parts of a system need not combine into an auxiliary strategy of the whole system, as part (ii) of \cref{prop:aux-strategy-restriction} shows for two co-design games in series.
Auxiliary players per node therefore need a condition under which their picks respect the edges between the nodes.
Beyond the diagrams that are sized by the demand, such a condition is open.
Which auxiliary strategy is plausible for a given co-design game, and how the parties settle on an auxiliary strategy when the game has no plausible auxiliary strategy, are open as well.
The design game does not capture how the parties choose an auxiliary strategy.
\Cref{rem:pareto-strategy-choice} explains why including this choice in the game is hard.

\input{sections/extension-coalitions}

\input{sections/extension-order-of-moves}

\subsection{Several environment requirements}
\label{sec:discussion-several-requirements}

This subsection drops the fourth assumption of the baseline model, that the environment states one requirement.
The design game from a diagram in \cref{def:game-from-diagram-and-environment-requirement} has one environment requirement.
A requirement with several tiers, such as the customer of \cref{ex:drone-customer}, is still one requirement, which an action profile satisfies when one of its valuations meets one of the tiers.
An environment can instead state several requirements that a system must meet, each at its own operating point.
An example is a \glsuav that must carry a heavy load by day and a light load at night with the same hardware.

\input{sections/extension-several-requirements}

The game of a family of requirements is open.
In such a game, the auxiliary player picks one valuation for each requirement, because the requirements may call for different operating points of the same implementation.
The auxiliary strategy of \cref{def:aux-strategy} already takes the requirement as an argument, so the auxiliary player can react to each requirement with its own valuation.
The outcome of a player is then a tuple indexed by the requirements, with the values of interest of the valuation picked for each requirement.
The product order of such outcomes is again a \glsposet, so \cref{def:nash-equilibrium} applies without change.
Two choices remain open.
The first is the outcome of an action profile that satisfies some of the requirements and not the others, which can be $\inffeas$ as a whole or $\inffeas$ in the entries of the requirements that the action profile fails.
The second is the relation between the valuations that the auxiliary player picks for the different requirements, which share the implementations of the nodes and may differ in the operating points.
An interconnection then induces one requirement on a component for each requirement of the system, and \cref{equilibria-restrict-components,equilibria-compose-components} would need to be stated for outcomes that are indexed by the requirements.

\subsection{Open directions}
\label{sec:discussion-open-directions}

The questions that the paper leaves open concern the baseline model and its extensions alike.
Each of the following themes states what the paper fixes, what remains open, and, where one exists, the stage of the running example that raises the question.
Beyond these themes, systems of software agents that divide a task among them, such as the agents built on large language models of \cref{sec:intro-related-work}, are a further domain in which the predictions of co-design games could be tested.

\subsubsection{Notions of failure}
\label{sec:discussion-equilibrium-notions}

The paper gives every player the outcome $\inffeas$ at an action profile that violates an edge or the requirement, so a project that misses its requirement by a little fails as much as one that misses it by much.
Two other treatments of a violated edge are possible.
The first ignores the violation and reads the outcomes from the values of the ports as they are.
The second gives an outcome that depends on the size of the violation.
A graded outcome distinguishes a near miss from a failure and may remove infeasible equilibria.
A graded outcome needs a measure of the size of a violation, which a general \glsposet lacks.
A related choice distinguishes the inconsistent action profiles from the consistent but infeasible ones of \cref{sec:game-of-diagram}, which the paper treats alike.
Our work on quantale-enriched co-design offers some tools in this space~\cite{riess2026quantale}.

\subsubsection{Decisions by the environment}
\label{sec:discussion-environment-decisions}

In the paper, a node that no player designs has a single implementation, and the auxiliary player fixes the values of its ports.
The bid of \cref{ex:drone-least-pick} is such a node.
Some components have trade-offs that the environment decides instead, such as the weather in which a \glsuav flies or the limit on the take-off mass that a regulator sets.
One model of such a component gives its choice to the environment as a player, with actions and outcomes of its own.
The customer of \cref{ex:drone-customer} could then choose the tier that it buys.
This choice also decides between the valuations that meet different tiers in \cref{rem:menus-without-least-pick}.
The environment then acts in the game, and its requirement no longer stands outside the game as in \cref{def:game-from-diagram-and-environment-requirement}.
How the requirement of such an environment composes, and whether the induced requirements of \cref{def:induced-environment-requirement} keep their reading as specifications passed down, are open.

\subsubsection{Participation and contracts}
\label{sec:discussion-participation}

A player of the paper cannot refuse to take part.
The outcome $\inffeas$ lies below every other outcome, so a player prefers every design that satisfies the requirement, even a design that costs it the most effort.
After the commitment of the integrator in \cref{sec:case-study-leader}, the other players choose the only answer that satisfies the requirement, although it gives the battery supplier and the sensor maker their lowest prices.
In the principal-agent model of a systems engineer and of subsystem designers of Safarkhani, Bilionis and Panchal~\cite{safarkhaniTheorySystemsEngineering2020}, a designer accepts a contract only when the payment covers the cost of its effort.
In the peer-to-peer sharing of private autonomous vehicles, each individual decides whether to own and to list a vehicle, against an outside option~\cite{li2026own}.
A condition of participation needs an action whose outcome is comparable with the outcomes of the designs and does not depend on the requirement, which the outcome $\inffeas$ below every other outcome excludes.

Which motivations act is a property of the contract.
In stage 5, the contract of \cref{ex:drone-motivations} pays the parts at cost and adds the margin of the integrator.
Under this contract, the battery supplier and the sensor maker have the same stable action profiles under the private and the budget motivation, as \cref{sec:case-study-motivations} shows.
Another contract, such as a fixed price with allowances for the teams, may make other motivations equivalent.
\Cref{lem:equivalent-interests} in the appendix gives a sufficient condition under which two motivations of a player lead to the same Nash equilibria.
A condition that is also necessary, and the motivations that a contract makes equivalent for coalitions and for players who move in turn, are open.

The design of the contract by the integrator or by a manager is a problem of mechanism design~\cite{myersonOptimalAuctionDesign1981,nisanAlgorithmicMechanismDesign2001} on a diagram.
In multi-regional network design, a mechanism of Vickrey--Clarke--Groves type sets the payments of the operators and of a central organization so that the operators cooperate~\cite{he2025vcg}.
Under payment at cost, the cheapest \glsuav of stage 5 is an equilibrium in $3$ of the $81$ games.
When every player has the private motivation, the feasible equilibria of the basic tier cost the customer its limit of \SI{6}{\priceUnit}, against the \SI{4}{\priceUnit} that the cheapest \glsuav costs under payment at cost.
A designer of the contract would choose the nodes that no player designs, such as the bid, and the motivations that the contract rewards, so that the best designs of a criterion of \cref{def:criterion}, such as the cheapest \glsuav for the resource criterion under payment at cost, become equilibria.
A municipality can pay the operators of mobility services so that a target action profile becomes the dominant choice of each operator, which is stronger than an equilibrium~\cite{li2026implementation}.
By \cref{thm:shared-criterion-equilibrium}, a designer of the contract needs to constrain only the interests of the players who can change their own action at a best design of a criterion and still meet the requirement.
In stage 5, at the cheapest \glsuav, these players are the integrator, the battery supplier and the sensor maker.
\Cref{rem:own-resources-not-sufficient,cor:own-resources-one-operating-point} treat the players who minimize the exposed resources of their own nodes.
Beyond one operating point per implementation, it is open under which conditions a best design of the resource criterion is an equilibrium when the players who can change their own action at the design and still meet the requirement minimize only some of the exposed resource ports.
A bound on how much the system-level resource of an equilibrium can exceed a minimal one, in the spirit of the price of anarchy, needs a measure of the distance between two resources, which a general \glsposet lacks.
Even with real costs, the price of anarchy of traffic control changes under rescalings of the costs that keep the equilibria~\cite{shilov2025invariant}.
For a real-valued system-level resource, \cref{rem:requirement-prices-equilibria} gives such a bound.
A bound for resources in a general \glsposet is open.

\subsubsection{Collaboration and information}
\label{sec:discussion-collaboration}

The players of the paper know the diagram, the interests of every player and the auxiliary strategy, and they share no objective beyond what their interests state.
The transparency of the model, in which every player sees the actions and the interests of all the players, is thus an assumption of the paper.
Practical teams also discuss and align their objectives, share data, and form beliefs about the actions and the intentions of the others.
Whether the decisions of a manager on the price and on the split make the private motivations of the teams irrelevant when the teams neither collaborate nor share information is open.
With collaboration alone, the teams and the manager share one objective and the tension between them disappears.
When the shared objective is to minimize the system-level resource, part (i) of \cref{prop:optimal-designs-equilibria} shows that every best design of the resource criterion is an equilibrium, whatever the auxiliary strategy.
A model between the two needs shared objectives that change with the play, and beliefs about the actions of others, as in games with incomplete information.
A second question concerns power.
In the model, the power of a player is its action sets at the nodes.
The modeler may give a player more power than it has in practice, such as a marketing team that chooses the price and the mission of a \glsuav while the manager decides both in practice.
A method that derives the action sets from the decisions that an organization actually delegates is open.

\subsubsection{Competition within one component}
\label{sec:discussion-competition}

Several players who design one node in the paper are complements, such as the sensor maker and the software firm at the perception node of \cref{ex:drone-perception}, whose choices together form the implementation.
Several players can also compete for one component, such as suppliers who bid for the battery, with the component allocated to a single winner.
\Cref{ownership-careness} places no monotonicity condition on the map from actions to implementations, so the node of such a tender fits the definition.
The revenue of a supplier is then its price when it wins and nothing when it loses, and a lower price of a competitor takes the revenue away.
The mirrored port of \cref{def:mirrored-port} bounds a revenue by a resource that the system pays, so it expresses the revenue of the winner and not the loss of the other bidders.
Whether an exclusive allocation can be expressed by monotone \glspldp and interests, or needs outcomes outside them, is open.

\subsubsection{Computation}
\label{sec:discussion-computation}

\Cref{sec:computation} gives cases in which co-design queries return best responses and equilibria, and cases in which the game has a potential.
An adder, a node sized after the players act, or a node that several players design can carry a port of interest that no player owns, such as the total cost of the bid, which the prices of several players set.
\Cref{sec:discussion-auxiliary-player} discusses the complexity of deciding whether an equilibrium exists under some and under every auxiliary strategy.
How to read the rankings of \cref{thm:ranking-potential} in the appendix from the diagram without the comparisons of the enumeration, beyond the owned ports and the maps of part (iii) of that theorem that follow from the catalogs, is open.
A condition for players who do not rank their actions consistently is open as well.

Whether the outcome maps of the two alternatives of \cref{rem:co-design-game-alternatives} give a simpler theory of composition for the diagrams that they express is open.

The results of \cref{sec:restriction-composition-equilibria} reduce the check of an equilibrium to checks on the components, by \cref{equilibria-interconnection-characterization}.
An algorithm that computes the equilibria of a composition from those of its components is open, because the requirement induced on one component depends on the actions of the other.
Such an algorithm also needs the condition of \cref{def:no-spillover}, which asks that a player of both components keep its outcome in one component when it changes its action in the other.
\Cref{lem:no-spillover-least-pick} gives a sufficient condition for an auxiliary strategy that takes the single operating point of the implementation.
The \glsuav of \cref{ex:drone-no-spillover} lies outside that condition.
For payment at cost, part (iii) of \cref{lem:least-pick-sized} still shows from the diagram and the catalogs that the \glsuav has no spillover.
The \glsuav is sized by the demand, and the algorithm changes the kit power and the envelope alone.
The kit power feeds the avionics port of the airframe, which is not demanded, so the least pick outside the perception node, and with it the total cost, stays as it is.
A sufficient condition on the diagram for no spillover that covers the \glsuav is open, even for the diagrams that are sized by the demand.
The interconnection along edges of \cref{def:co-design-game-interconnection-edges} reduces to a feedback of a parallel composition when each port lies on one edge or is exposed, by part (iii) of \cref{lem:interconnection}.
The general case needs co-design games that copy and merge values, such as the order nodes of \cref{rem:order-nodes}, in place of a port with several edges, which \cref{multiple-connections-exposure} allows.
The order nodes keep the outcomes under the auxiliary strategy that copies the value to each added port, by \cref{lem:structural-extension}.
The order nodes keep the Pareto picks at a resource port and can change them at a functionality port, by \cref{rem:order-nodes-games}, so for the Pareto picks this reduction needs a condition on the ports.

When a node comes from a solver or a simulation that returns only the point that the edges ask for, the evaluation of an action profile may need a new run, as \cref{sec:case-study-computed-nodes} explains.
When every player ranks its own actions consistently, the number of the action profiles at which the search of \cref{cor:ranking-dynamics} in the appendix evaluates the game grows at most quadratically with the number of the actions of all the players.
The number of the action profiles grows exponentially with the number of the players who have at least two actions.
In the constructed tender of \cref{ex:tender-scale} in the appendix, with $40$ suppliers, the search evaluates the game at $3364$ of about $3.6 \cdot 10^{24}$ action profiles.
In a diagram that is sized by the demand, the auxiliary strategy of \cref{lem:least-pick-sized} finds the valuation at an action profile one node at a time.
Each evaluation then needs at most one run of each node whose computation returns only the point that the edges ask for.
Computing every equilibrium, or one equilibrium of a game without consistent rankings, with few runs of such a computation is open.

\subsubsection{Uncertainty}
\label{sec:discussion-uncertainty}

In the games of the paper, each implementation realizes one known \glsdp, and the environment states one known requirement.
A \glsdp that a solver or a simulation gives only approximately, as in \cref{sec:discussion-computation}, is not known in this sense.
Co-design under uncertainty represents an uncertain \glsdp by bounds~\cite{censi2017uncertainty}, and distributional co-design represents the uncertainty by distributions~\cite{huangDistributionalUncertaintyAdaptive2026a}.
In a co-design game with such uncertainty, the outcome of a player becomes uncertain as well, and the notion of equilibrium needs an order on uncertain outcomes, such as an order on distributions over a \glsposet.
The auxiliary player then picks a valuation for each realization of the uncertainty, which connects this theme with the adaptive decisions of \cref{sec:discussion-order-of-moves} and with the several requirements of \cref{sec:discussion-several-requirements}.

%% file: sections/extension-coalitions.tex
\subsection{Coalitions}
\label{sec:coalitions}

The baseline model counts the deviations of one player at a time.
This subsection lets groups of players change their actions together and keeps the three other assumptions of the baseline model, one fixed auxiliary strategy, moves at the same time, and one requirement.
The auxiliary strategy is the same at an action profile and at each of its deviations, so a group of players changes its actions and not the auxiliary strategy.
An agreement of the parties on the auxiliary strategy is the subject of \cref{sec:discussion-auxiliary-player}.

A Nash equilibrium counts only the deviations of one player, so an infeasible action profile that no player can repair alone is an equilibrium, even when two players can repair it together.
The infeasible equilibrium $\tup{\designOption{small}, \allowbreak \designOption{dense}, \allowbreak \designOption{lidar}, \allowbreak \designOption{deep}}$ of \cref{ex:drone-customer} is one of them.
If the sensor maker moves to the camera and the software firm to the lite algorithm together, the customer accepts the \glsuav, which costs \SI{5}{\priceUnit} under payment at cost, and both players gain over the outcome $\inffeas$.
The next definition counts the deviations of groups of players, as the strong equilibrium of Aumann~\cite{aumannAcceptablePointsGeneral1959} does.

\begin{definition}[Strong equilibria]
  \label{def:strong-equilibrium}
  Consider a game as in \cref{def:nash-equilibrium}.
  A \emph{coalition} is a nonempty set $\coalitionH \subseteq \PlayersN$ of players.
  An action profile $\actionProfile'$ is a \emph{deviation of $\coalitionH$} from an action profile $\actionProfile$ when $\actionProfile'$ and $\actionProfile$ give the same action to every player outside $\coalitionH$, and the deviation is \emph{profitable} when $\outcomeMapOf{\playerBeta}(\actionProfile) \posetlt \outcomeMapOf{\playerBeta}(\actionProfile')$ for every player $\playerBeta \in \coalitionH$.
  For an integer $k \geq 1$, an action profile $\actionProfile$ is a \emph{$k$-strong equilibrium} when no coalition of at most $k$ players has a profitable deviation from $\actionProfile$, and a \emph{strong equilibrium} when no coalition has a profitable deviation from $\actionProfile$, which for a nonempty $\PlayersN$ means a $\cardOf{\PlayersN}$-strong equilibrium.
\end{definition}

In words, an action profile is a $k$-strong equilibrium when no group of at most $k$ players can change their actions together so that each of them obtains a strictly larger outcome.
The $1$-strong equilibria are the Nash equilibria, and a $k$-strong equilibrium is a $j$-strong equilibrium for every integer $j$ with $1 \leq j \leq k$.

In the design game $\designGameOf{\diagramD}{\dprb}{\auxStrategy}$ from $\diagramD$ under an environment requirement $\dprb$ and an auxiliary strategy $\auxStrategy$, every profitable deviation of a coalition satisfies $\dprb$.
Indeed, a coalition has a member, whose outcome after the deviation is strictly larger than its outcome before.
No outcome lies strictly below $\inffeas$, which lies below every other outcome of the player, so the outcome after the deviation is not $\inffeas$, and the deviation satisfies $\dprb$ by \cref{def:game-from-diagram-and-environment-requirement}.
In other words, a change of actions that pays each member of a group of parties never ends at a failure.
Consider a sequence of action profiles in which each action profile after the first is a profitable deviation of some coalition from the action profile before it.
Every action profile of the sequence after the first then satisfies $\dprb$, and a sequence that ends at an action profile that does not satisfy $\dprb$ consists of that action profile alone.
For coalitions of one player, these facts are \cref{lem:profitable-deviations-feasible}.

At an infeasible action profile, every player has the outcome $\inffeas$, and every member of a coalition ranks every feasible design above this failure.
A deviation of a coalition from an infeasible action profile is therefore profitable exactly when it satisfies $\dprb$, whatever the players want and whatever the auxiliary strategy.
The next definition measures a failure by the number of players who must act together to repair it.

\begin{definition}[Coordination radius]
  \label{def:coordination-radius}
  Let $\dprb$ be an environment requirement of $\diagramD$ that some action profile satisfies.
  For two action profiles $\actionProfile$ and $\actionProfile'$, let $\playerDist(\actionProfile, \actionProfile')$ be the number of the players whose actions differ in the two action profiles.
  The \emph{distance to $\dprb$} of an action profile $\actionProfile$ is the least value of $\playerDist(\actionProfile, \actionProfile')$ over the action profiles $\actionProfile'$ that satisfy $\dprb$.
  The \emph{coordination radius} $\coordRadiusOf{\dprb}$ of $\dprb$ is the largest distance to $\dprb$ of an action profile.
\end{definition}

In words, the distance to $\dprb$ of an action profile is the least number of players who must change their actions to reach a feasible design, and the coordination radius is the largest such number over the action profiles.
The distances are integers between $0$ and the number of the players, so the least and the largest value exist, and an action profile has the distance $0$ exactly when it satisfies $\dprb$.
The next result states, in terms of the distance and of the radius, which infeasible action profiles remain equilibria under the coalitions of a given size.

\begin{lemma}[Coordination radius and infeasible equilibria]
  \label{cor:coordination-radius}
  Let $\dprb$ be an environment requirement of $\diagramD$ that some action profile satisfies, $\auxStrategy$ an auxiliary strategy, and $k \geq 1$ an integer.
  \begin{enumerate}
    \item An action profile that does not satisfy $\dprb$ is a $k$-strong equilibrium of $\designGameOf{\diagramD}{\dprb}{\auxStrategy}$ if and only if its distance to $\dprb$ is larger than $k$.
    \item The game $\designGameOf{\diagramD}{\dprb}{\auxStrategy}$ has an infeasible $k$-strong equilibrium if and only if $k < \coordRadiusOf{\dprb}$.
    In particular, it has an infeasible Nash equilibrium if and only if $\coordRadiusOf{\dprb} \geq 2$.
    \item If $\dprb' \subseteq \dprb$ is an environment requirement that some action profile satisfies, then $\coordRadiusOf{\dprb} \leq \coordRadiusOf{\dprb'}$.
  \end{enumerate}
\end{lemma}

\seeproof{cor:coordination-radius}
In words, by part (i), the coalitions of at most $k$ players remove exactly the infeasible equilibria whose repair needs at most $k$ players.
When some action profile fails, the coordination radius is the largest number of players that the repair of a failure needs, and it is $0$ when no action profile fails.
When $\coordRadiusOf{\dprb} \geq 1$, no failure survives the coalitions of at most $\coordRadiusOf{\dprb}$ players, and for every integer $k$ with $1 \leq k < \coordRadiusOf{\dprb}$, some failure survives the coalitions of at most $k$ players.
In particular, when some action profile satisfies $\dprb$, every strong equilibrium satisfies $\dprb$, because the radius is at most the number of the players.
The distances and the radius depend on the action sets, the \glspldp, the edges and the requirement alone, and neither on the interests of the players nor on the auxiliary strategy.
The failures that survive the coalitions of a given size are therefore the same whatever the players want and whatever the auxiliary strategy, like the infeasible Nash equilibria of \cref{rem:feasible-and-infeasible-equilibria}.
By part (iii), a tighter requirement that some action profile satisfies never lowers the radius.

When exactly one action profile satisfies $\dprb$, the radius $\coordRadiusOf{\dprb}$ is the number of the players with at least two actions.
Indeed, the distance to $\dprb$ of an action profile is then the number of the players whose actions differ in it and in the action profile that satisfies $\dprb$.
This number is at most the number of the players with at least two actions.
The bound is attained by an action profile in which each of these players takes an action other than its action in the action profile that satisfies $\dprb$.
Every environment requirement that some action profile satisfies has at most this radius, since a player with a single action takes the same action in every action profile.

\Cref{tab:case-study-failures} lists the $11$ infeasible equilibria of stage~5 of the \glsuav and the total cost that each of them would have if it were built.
The total costs of the seven consistent but infeasible action profiles, \SIrange{9}{12}{\priceUnit}, exceed the limit of every tier that their payload and envelope meet.
The four inconsistent action profiles put the deep algorithm on the small airframe.
No single move from a failure leads to a \glsuav that the customer accepts.
The integrator and the battery supplier together repair all $11$ failures, by moving to the margin $0$ and to standard cells, and to the large airframe when the deep algorithm needs its power.
Each of the five other pairs of parties repairs between one and three of the failures.
By part (i) of \cref{cor:coordination-radius}, none of the $11$ action profiles is therefore a $2$-strong equilibrium of any of the $81$ games.
Whether an action profile satisfies the requirement depends on no auxiliary strategy, so the failures and the pairs of parties that repair them are the same under every auxiliary strategy.

In stage~5 of the \glsuav, each of the $11$ infeasible equilibria differs from some feasible \glsuav in the actions of exactly two parties, and no action profile differs from every feasible \glsuav in more, so the coordination radius of the customer is $2$.
By \cref{cor:coordination-radius}, coalitions of two parties therefore leave no failure in any of the $81$ games, and no smaller number does.
A lower limit of the customer can ask more parties to act together.
Among the limits of \cref{tab:case-study-limits}, the radius is $3$ with the limits $\tup{4, 8}$, $\tup{4, 9}$, $\tup{5, 6}$ and $\tup{6, 6}$, it is $4$ with the limits $\tup{4, 6}$, and it is $2$ with the other limits.
With the limits $\tup{4, 8}$, the four action profiles with dense cells, the camera, the deep algorithm and a positive margin need three parties, and pairs of parties repair the other $21$ infeasible equilibria.
With the limits $\tup{4, 6}$, the customer accepts the cheapest \glsuav alone, so the radius is $4$, the number of the parties, each of which has at least two actions.
The five action profiles that differ from the cheapest \glsuav in every action need all four parties.
The customer of \cref{cor:trade-off-requirement}, whom exactly the four Pareto-optimal designs satisfy, keeps the radius $2$.

The radius counts the players who must act together.
How the decisions are divided among the players matters as well, since two parties that act as one repair what the two can repair together.
Consider a partition of $\PlayersN$ into nonempty sets, its \emph{groups}, each of which acts as one party.
A co-design diagram with players and interests \emph{merges the players of $\diagramD$} along the partition when it has the \glscdp of $\diagramD$, the groups as its players, and the following action sets and realization maps.
At each node $\nodev$, the action set of a group $\coalitionH$ is $\setproductIndex{\playerAlpha \in \coalitionH} \impSetOf{\nodev, \playerAlpha}$, and the realization maps are those of $\diagramD$ up to this grouping of the actions.
The interest function of such a diagram is arbitrary.
For an environment requirement $\dprb$ of $\diagramD$, a \emph{merged game} along the partition is a design game from such a diagram under $\dprb$ and any auxiliary strategy.
The action of a group is the tuple of the actions of its members, so a merged diagram has the action profiles of $\diagramD$, an action profile gives every node the same implementation in the two diagrams, and the same action profiles satisfy a requirement.
Read in the other direction, $\diagramD$ divides each player of a merged diagram into the members of a group.

Three facts on the infeasible equilibria of the merged games hold for every environment requirement $\dprb$ of $\diagramD$, and their arguments are on \proofpage{coalitions-merged-parties}.
First, an infeasible action profile is a Nash equilibrium of a merged game exactly when no group of its partition has a deviation from it that satisfies $\dprb$, whatever the groups want and whatever the auxiliary strategy.
Merging two parties therefore removes exactly the failures that the two can repair together and adds none.
With a single party, no failure remains when the environment accepts some design, as for the single designer of co-design.
Second, when each group of one partition is a union of groups of another, every infeasible Nash equilibrium of a merged game along the first partition is an infeasible Nash equilibrium of every merged game along the second.
Dividing a party into several thus keeps every failure, and it can add some, as the \glsuav shows below.
Third, for an integer $k \geq 1$ and an auxiliary strategy $\auxStrategy$, an infeasible action profile is a $k$-strong equilibrium of $\designGameOf{\diagramD}{\dprb}{\auxStrategy}$ exactly when it is a Nash equilibrium of every merged game along every partition into groups of at most $k$ players.
The reason is that the coalitions of at most $k$ players are exactly the groups of these partitions.
In words, the failures of coordination depend on how the decisions are divided among the parties, and not on what the parties want.
The feasible equilibria of a merged game depend on what the merged party wants, which the three facts leave free.

In the \glsuav, a contract that lets the integrator and the battery supplier choose the airframe, the margin and the cells together leaves no infeasible equilibrium, whatever the parties want.
By the second fact, every infeasible equilibrium of a game in which the two parties act as one player is one of the $11$ infeasible equilibria of the four parties, and the merged player repairs each of them.

In stage~5, the integrator makes two decisions, the airframe and the margin, and the three other parties make one each, the cells, the sensor and the algorithm.
The five decisions can be divided among one to five parties in $52$ ways.
\Cref{tab:case-study-divisions} counts the failures of some of these divisions, the action profiles that fail and from which no party reaches a feasible \glsuav by changing its own decisions.
By the first fact, these action profiles are the infeasible equilibria of every game of the division, whatever its parties want and whatever the auxiliary strategy.
When five parties make one decision each, $14$ action profiles fail, the $11$ of stage~5 and three that the integrator of stage~5 repairs by changing the airframe and the margin together.
When one party sets the margin and the cells, and three others choose the airframe, the sensor and the algorithm, $6$ action profiles fail, the least number among the ten divisions into four parties, of which stage~5 is one.
Ten divisions leave no failure, and two of them have three parties.
In the first, the integrator also chooses the cells, and in the second, one party sets the margin, the cells and the algorithm, beside a party for the airframe and one for the sensor.
By the second fact, a division never has fewer failures than a coarser one.
The number of the parties does not decide the number of the failures, however, since the divisions into three parties leave between $0$ and $12$ failures and those into four parties between $6$ and $13$.
In the \glsuav, with three or four parties, each division with the fewest failures gives the margin and the cells to one party.
{}

\begin{table}[t]
  \centering
  {}
  \caption{The failures of stage~5 under some divisions of its five decisions among the parties.
    A vertical bar separates the decisions of two parties.
    A failure is an action profile that does not satisfy the requirement of the customer and from which no party reaches a feasible \glsuav by changing its own decisions.}
  \label{tab:case-study-divisions}
  \footnotesize
  \begin{tabular}{@{}lcc@{}}
    \toprule
    Division of the decisions & Parties & Failures \\
    \midrule
    airframe $\mid$ margin $\mid$ cells $\mid$ sensor $\mid$ algorithm & $5$ & $14$ \\
    airframe, margin $\mid$ cells $\mid$ sensor $\mid$ algorithm, as in stage~5 & $4$ & $11$ \\
    airframe $\mid$ margin, cells $\mid$ sensor $\mid$ algorithm & $4$ & $6$ \\
    airframe, margin $\mid$ cells $\mid$ sensor, algorithm & $3$ & $9$ \\
    airframe, margin, cells $\mid$ sensor $\mid$ algorithm & $3$ & $0$ \\
    airframe $\mid$ margin, cells, algorithm $\mid$ sensor & $3$ & $0$ \\
    all five decisions in one party & $1$ & $0$ \\
    \bottomrule
  \end{tabular}\par
  {}
\end{table}

Coalitions also act on the feasible equilibria, and there the interests of the players matter.
An interest that is idle in the sense of \cref{lem:equivalent-interests} in the appendix still enters the outcome of its player, so it can decide whether a coalition gains by a deviation.
Let $\designGameOf{\diagramD}{\dprb}{\auxStrategy}$ have at least one player, let $\interestFunc(\playerAlpha) = \interestFunc(\playerBeta)$ for all players $\playerAlpha$ and $\playerBeta$, so that all the players have the same ports of interest and the same outcome map, and let some action profile satisfy $\dprb$.
The strong equilibria of this game are then exactly the best designs of the shared interest under $\dprb$ and $\auxStrategy$, with the interest read as a criterion as in \cref{def:criterion}.
The best designs are the action profiles that satisfy $\dprb$ and at which the outcome of the players is maximal among their outcomes at the action profiles that satisfy $\dprb$.
A best design exists when every set $\impSetOf{\nodev, \playerAlpha}$ is finite.
The reason is that all the players together reach every action profile, and that a deviation gives every member of a coalition the same outcome.
The argument is on \proofpage{coalitions-shared-interest}.

Assume moreover that every player is interested in exactly the exposed resource ports and minimizes each of them.
The shared interest is then the resource criterion, so the strong equilibria of the game are exactly the best designs of the resource criterion under $\dprb$ and $\auxStrategy$.
This fact sharpens part (i) of \cref{prop:optimal-designs-equilibria}.
Every best design of the resource criterion is a Nash equilibrium of this game by that part, while the game may have Nash equilibria that are not best designs.
The fact holds for every auxiliary strategy.
In the \glsuav under payment at cost, which takes the least system-level resource, the best designs of the resource criterion are the feasible designs that attain the least total cost, by \cref{lem:least-resource-query}.

Without a shared interest, a strong equilibrium need not exist.
In the design game that \cref{lem:universality} builds from the prisoner's dilemma under a requirement that accepts every action profile, every player has at every action profile its outcome in the prisoner's dilemma, by part (iv) of the lemma.
Mutual defection is the only Nash equilibrium of this game, and the two players together gain by mutual cooperation, so the game has no strong equilibrium.

Under payment at cost, each of the $81$ games of stage~5 has a strong equilibrium.
The fact on a shared interest guarantees one only in the two games in which all the players have the budget motivation or all have the mission motivation.
In $24$ games, the coalitions remove some feasible equilibria.
When every player has the private motivation, the four feasible equilibria are strong, and so are the three feasible equilibria under the interests of stage~4.
When every player has the budget motivation, pairs of players remove one of the four feasible equilibria, and larger coalitions remove a second one.
Only $\tup{\designOption{large}/0, \designOption{standard}, \designOption{lidar}, \designOption{lite}}$ and $\tup{\designOption{large}/0, \designOption{standard}, \designOption{lidar}, \designOption{deep}}$ are strong equilibria, the two feasible action profiles of the largest total cost, \SI{8}{\priceUnit}, as the fact on a shared interest predicts.
When every player has the mission motivation, the four players share one interest, so the four Pareto-optimal designs, which are the feasible equilibria of this game by \cref{sec:case-study-tradeoffs}, are also exactly its strong equilibria, by the same fact.
In a game outside the $81$, every player is interested in the total cost alone and minimizes it, and the auxiliary strategy is again payment at cost.
This game has $13$ equilibria, and its only strong equilibrium is the cheapest \glsuav, its only best design of the resource criterion, as the fact on the resource criterion predicts.

Overall, the failures of coordination in the \glsuav come from the parts, the customer and the division of the decisions alone, whatever the parties want and whatever the auxiliary strategy.
Every failure of stage~5 needs two parties to repair it, and the integrator and the battery supplier together can repair all of them.
Some lower limits of the customer raise the number of parties that a repair needs to three or four.
The number of the failures follows the division of the decisions, from none when the integrator also chooses the cells to $14$ when five parties make one decision each.
Four parties of which one sets the margin and the cells leave $6$ failures, against the $11$ of stage~5.
Under payment at cost, the motivations decide only which feasible \glspluav survive the coalitions.

The potentials of \cref{def:potential} rise with every deviation of one player that the player strictly prefers.
A map that rises with every profitable deviation of a coalition, in the sense of \cref{def:strong-equilibrium}, gives strong equilibria in the same way.
The next theorem assumes that every port of interest has an owner, in the sense of \cref{def:owned-ports}, and gives three conditions under each of which some feasible design is then a strong equilibrium.
Under the first condition, the potential $\potentialPsiOf{\dprb}$ of \cref{thm:owned-ports-potential} is such a map.

\begin{theorem}[Strong equilibria under owned ports]
  \label{cor:strong-potential}
  Let $\dprb$ be an environment requirement of $\diagramD$ that some action profile satisfies, let $\auxStrategy$ be an auxiliary strategy, and assume that every set $\impSetOf{\nodev, \playerAlpha}$ is finite.
  Assume that every port in which some player is interested is owned by some player under $\dprb$ and $\auxStrategy$, as in \cref{thm:owned-ports-potential}.
  Each of the following three conditions then implies that some action profile that satisfies $\dprb$ is a strong equilibrium of $\designGameOf{\diagramD}{\dprb}{\auxStrategy}$.
  \begin{enumerate}
    \item Every port in which some player is interested is owned by a player who is interested in it.
    Under this condition, every action profile at which $\potentialPsiOf{\dprb}$ is maximal is a strong equilibrium that satisfies $\dprb$.
    \item The game has two players.
    Under this condition, for each action profile $\actionProfile$ that satisfies $\dprb$, let $\tau(\actionProfile) \defeq \tupWithIndex{\auxStrategy(\actionProfile, \dprb)_{\interestPortsOf{\playerBeta} \setminus \ownedPortsOf{\playerBeta}}}{\playerBeta \in \PlayersN}$ be the tuple of the values of each player at its ports of interest that it does not own, in the product of the \glsplposet $\portPosetOf{\playerBeta, \portp}$.
    Every action profile $\actionProfile$ at which $\potentialPsiOf{\dprb}$ is maximal and such that no action profile $\actionProfile'$ with $\potentialPsiOf{\dprb}(\actionProfile') = \potentialPsiOf{\dprb}(\actionProfile)$ has $\tau(\actionProfile) \posetlt \tau(\actionProfile')$ is then a strong equilibrium that satisfies $\dprb$, and such an action profile exists.
    \item The game has three players, and the action profiles that satisfy $\dprb$ are the action profiles of a product $\setproductIndex{\playerBeta \in \PlayersN} B_{\playerBeta}$ of sets $B_{\playerBeta} \subseteq \impSetOf{\playerBeta}$ of actions.
  \end{enumerate}
\end{theorem}

\seeproof{cor:strong-potential}
In words, when every value of interest has an owner, some feasible design is stable against every coalition
if each of these values has an owner who wants it,
if the game has two players,
or if the game has three players and the feasible designs form a product of sets of actions of the players.

Part (i) lets a player be interested in ports that other players own, as \cref{thm:owned-ports-potential} does, and it lets the players who are interested in a port disagree on its direction.
Part (i) holds because $\potentialPsiOf{\dprb}$ rises with every profitable deviation of a coalition under its condition.
Between two action profiles that satisfy $\dprb$, such a deviation leaves the entries of $\potentialPsiOf{\dprb}$ of the players outside the coalition as they are and lowers no entry of a member.
The deviation also changes the value of a port of interest of a member, and with it the entry of an interested owner of this port.
A profitable deviation from an action profile that does not satisfy $\dprb$ raises $\potentialPsiOf{\dprb}$ above $\inffeas$.
A sequence of profitable deviations of coalitions thus visits each action profile at most once.
A sequence that no such deviation extends ends at a strong equilibrium, as the sequences of part (ii) of \cref{prop:potential-equilibria} end at a Nash equilibrium.
By \cref{thm:owned-ports-query}, the action profiles at which $\potentialPsiOf{\dprb}$ is maximal are the designs that are optimal for the owned ports, so the query on the owned ports returns strong equilibria under the condition of part (i).

The assumption of separable outcomes of \cref{cor:separable-outcomes} in the appendix is a case of the condition of part (i), because each player then owns every port in which it is interested, and $\potentialPsiOf{\dprb}$ is $\potentialPhiOf{\dprb}$.
Part (i) thus strengthens part (ii) of \cref{cor:separable-outcomes} from Nash equilibria to strong equilibria.
Assume the condition of part (i), and let the players who are interested in a port agree on its direction.
The map $\potentialPsiOf{\dprb}$ then lists the value of each port of interest in that direction, once for each of its interested owners and thus at least once.
The action profiles at which $\potentialPsiOf{\dprb}$ is maximal are therefore the best designs of the criterion that gives each port of interest the direction on which its players agree.
The players of part (i) may be interested in different ports, so part (i) is not a case of the fact above on a shared interest.

The \glsuav of \cref{ex:drone-owned-ports} meets the condition of part (i), although the integrator minimizes the price of the pack and the battery supplier maximizes it.
The integrator owns the payload and the price of the airframe, in which it is interested, and the battery supplier owns the price of the pack, which it maximizes.
The potential $\potentialPsiOf{\dprb}$ is maximal at the two Nash equilibria of this game, the small \glsuav and the large \glsuav with the premium pack, so both are strong equilibria.

The conclusion of part (i) needs the interest of the owners.
Let each of two players set a value on the chain $0 \posetlt 1$ that the other player alone maximizes, under a requirement that accepts every design.
Each value has one owner, the player who sets it, and this player is not interested in the value, so the set of the owned ports of interest of each player is empty.
The map $\potentialPsiOf{\dprb}$ is therefore the empty tuple at every action profile and is maximal at $\tup{0, 0}$, from which the two players together gain by the move to $\tup{1, 1}$.
Part (ii) assumes two players in place of the interested owners.
Among the action profiles with the same maximal value of $\potentialPsiOf{\dprb}$, an action profile of part (ii) is one at which the tuple $\tau$ of the values of the players at the ports of interest that they do not own is maximal.
In the game above, this action profile is $\tup{1, 1}$.

Part (iii) covers the games of three players in which the action profiles that satisfy $\dprb$ form a product of sets of actions of the players, as when every action profile admits a valuation and the requirement accepts every design.
In its proof, each player $\playerBeta$ is given an action of its set $B_{\playerBeta}$ such that no action of this set is better.
One action is better than another when it gives strictly larger values at the ports that the player owns.
The values are compared first at the ports in which the player itself is interested, then at those in which the next player in a cycle of the three is interested, and last at those in which the previous player is interested.
In every pair of players, one member then receives from the other values that the other cannot raise while keeping its own values, so the two players together have no profitable deviation.
A joint change of the three actions that leaves every player at least as well off changes no value of interest, so the three players together have no profitable deviation either.

Neither the bound of three players nor the product of the feasible designs can be dropped from part (iii).
Without the product, three players can have three feasible designs that form a cycle, in which two of the three players together gain by each move to the next design.
No feasible design is then stable against every coalition, and no consistent but infeasible design is, because the players together can reach a feasible one.
With four players and every consistent design feasible, let each player name one other player, and let each player want to be named.
Two players of whom neither names the other both gain by naming each other, so a design that is stable against pairs has, in each of the six pairs, a player who names the other, while the four players together name only four others.
\Cref{ex:owned-ports-no-strong-equilibrium} builds the two games.

\begin{example}[Limits of the existence result]
  \label{ex:owned-ports-no-strong-equilibrium}
  In both games of this example, every node has one designer and one operating point per implementation, the diagram has no edges, and we pick the auxiliary strategy that takes the single operating point of the implementation.
  The designer of each node owns its ports, by \cref{cor:owned-ports-diagram}.

  In the first game, each of three players $j$ designs one node with the actions $0$ and $1$.
  The node has a functionality port $u_j$ on the chain $0 \posetlt 1$ and an exposed functionality port $x_j$ on the \glsposet of $0$ and $1$ in which no two distinct elements are comparable.
  Both ports take the action of player $j$.
  The requirement accepts exactly the values $\tup{0, 0, 0}$, $\tup{1, 1, 0}$ and $\tup{0, 1, 1}$ of $\tup{x_1, x_2, x_3}$, so these are the action profiles that satisfy it, and they do not form a product.
  The requirement is an environment requirement, because every set of values of $\tup{x_1, x_2, x_3}$ is an upper set.
  Player $1$ maximizes $u_2$ and $u_3$, player $2$ maximizes $u_1$ and minimizes $u_3$, and player $3$ minimizes $u_1$ and $u_2$.
  Players $1$ and $2$ both gain by the move from $\tup{0, 0, 0}$ to $\tup{1, 1, 0}$, players $1$ and $3$ by the move from $\tup{1, 1, 0}$ to $\tup{0, 1, 1}$, and players $2$ and $3$ by the move from $\tup{0, 1, 1}$ to $\tup{0, 0, 0}$.
  No feasible action profile is therefore a strong equilibrium, and no consistent but infeasible action profile is one, by part (i) of \cref{cor:coordination-radius}, because its distance to the requirement is at most $3$.
  Under a requirement that accepts every design, the strong equilibria of the same players are exactly $\tup{0, 1, 0}$ and $\tup{1, 0, 1}$, and part (iii) of \cref{cor:strong-potential} guarantees that one exists.

  In the second game, each of four players designs one node and names one of the three other players.
  The node of player $j$ has one functionality port $n_{j,i}$ on the chain $0 \posetlt 1$ for each other player $i$, with the value $1$ when $j$ names $i$ and the value $0$ otherwise.
  The environment accepts every design, and each player $i$ maximizes the three ports $n_{j,i}$ at which the other players name it.
  Two players who do not name each other both gain when they name each other.
  A $2$-strong equilibrium would therefore need, in each of the six pairs of players, a player who names the other, while the four players name only four players in total.
  The game has no $2$-strong equilibrium, and each of its $81$ action profiles is a Nash equilibrium, because the action of a player does not change its own outcome.
\end{example}

With outcomes in \glsplposet, a joint deviation must improve the outcome of every member of the coalition, and the members may have to negotiate over outcomes that they cannot rank.
In network design games with real payoffs, the operators of subnetworks agree on a joint investment only when each of them gets at least its payoff at the Nash equilibrium, and they share the gain by the Nash bargaining solution~\cite{heCoinvestmentPayoffSharing,he2025coinvestmentgames}.
Outcomes in a \glsposet have no sum or difference, so a rule of negotiation for the members of a coalition of a co-design game is open.
{}

%% file: sections/extension-order-of-moves.tex
\subsection{The order of moves}
\label{sec:order-of-moves}
{}
The baseline model of \cref{sec:discussion} lets the players of $\designGameOf{\diagramD}{\dprb}{\auxStrategy}$ choose their actions at the same time.
In this subsection, the players choose in turn or in stages, and each player sees the actions chosen before its own, as when an integrator fixes the airframe before the suppliers offer their parts.
The auxiliary player still picks the valuation after all the players, with the same auxiliary strategy $\auxStrategy$ at every action profile that the moves can reach, so the outcomes at an action profile are those of $\designGameOf{\diagramD}{\dprb}{\auxStrategy}$.
The order of moves is then the only change to the game, because an auxiliary strategy that depended on the order in which the actions were chosen would change the outcomes as well.
The subsection first treats the orders of moves in stages, which range from simultaneous moves to a complete order, in which the players move one at a time.
The subsection then treats a leader who moves before all the other players.
After each result, the $81$ games of stage 5 of \cref{sec:case-study-motivations} show what the result gives in the \glsuav, under payment at cost, the rule of \cref{sec:case-study}.

\subsubsection{Moves in stages}

Between simultaneous moves and a complete order lie the orders in which some players move at the same time and others in turn, as when the suppliers offer their parts together after the integrator has fixed the airframe.

\begin{definition}[Moves in stages]
  \label{def:staged-moves}
  Consider a game as in \cref{def:nash-equilibrium}.
  An \emph{order of moves in stages} is a tuple $\tup{\stageOf{1}, \ldots, \stageOf{m}}$ of nonempty disjoint sets of players whose union is $\PlayersN$, in which the players of $\stageOf{k}$ move at stage $k$, at the same time and after they have seen the actions of the earlier stages.
  The order is \emph{complete} when every stage has one player.
  A \emph{history} of length $k$ is a tuple $\historyH$ of one action of each player of $\stageOf{1}, \ldots, \stageOf{k}$.
  An action profile \emph{extends} a history when it gives these players the actions of the history.
  A history of length $m$ is an action profile, and the history of length $0$ is the empty tuple.
  For a history $\historyH$ of length $k - 1$ and a tuple $b$ of one action of each player of $\stageOf{k}$, the history $\tup{\historyH, b}$ of length $k$ extends $\historyH$ by $b$.
  A \emph{plan} of a player of $\stageOf{k}$ is a map from the histories of length $k - 1$ to its actions, and a \emph{profile of plans} $\planProfile$ holds one plan of each player.
  For a history $\historyH$ of length $k$, the action profile $\planPathOf{\planProfile}{\historyH}$ extends $\historyH$ by the actions that the plans of the players of $\stageOf{k + 1}, \ldots, \stageOf{m}$ choose in turn, each at the history formed so far.
  The \emph{path} of $\planProfile$ is the action profile that it reaches from the empty history.
  The profile of plans $\planProfile$ is \emph{subgame perfect} when no stage $k$, history $\historyH$ of length $k - 1$ and tuple $b'$ of one action of each player of $\stageOf{k}$ that differs from the tuple $b$ that the plans choose at $\historyH$ in the action of exactly one player $\playerAlpha \in \stageOf{k}$ satisfy
  \begin{equation*}
    \outcomeMapOf{\playerAlpha}(\planPathOf{\planProfile}{\tup{\historyH, b}}) \posetlt \outcomeMapOf{\playerAlpha}(\planPathOf{\planProfile}{\tup{\historyH, b'}}).
  \end{equation*}
\end{definition}

In words, a plan says what a player does after each choice of the players of the earlier stages.
At every history, also at those that the path does not visit, the players of the next stage play a game among themselves, in which each of them takes the earlier actions as given and foresees the plans of the later stages.
A subgame-perfect profile of plans plays a Nash equilibrium of each such game.
When the order is complete, each player moves alone and sees every earlier action.
For a complete order and finite action sets, a subgame-perfect profile of plans is the pure subgame-perfect equilibrium, in the sense of Selten~\cite{selten1975}, of the game with perfect information in which each player moves once, read with outcomes in \glsplposet.
Each player moves once, so a change of its plan changes the action profile that is reached only through its action at the history at which it moves, and the definition compares these actions.
With a single stage, a plan is an action, and a profile of plans is subgame perfect exactly when it is a Nash equilibrium.

A recursion on the histories, from the action profiles back to the empty history, marks the only histories through which an order of moves in stages can lead to a failure.
For an environment requirement $\dprb$, a history of length $m$ \emph{can fail} when it does not satisfy $\dprb$.
A history $\historyH$ of length $k < m$ can fail when some tuple $b$ of one action of each player of $\stageOf{k + 1}$ is such that the history $\tup{\historyH, b}$ can fail, and so does the history $\tup{\historyH, b'}$ for every tuple $b'$ of one action of each of these players that differs from $b$ in the action of exactly one of them.

\begin{theorem}[Moves in stages and failures]
  \label{thm:staged-moves}
  Let $\dprb$ be an environment requirement of $\diagramD$, $\auxStrategy$ an auxiliary strategy, and $\tup{\stageOf{1}, \ldots, \stageOf{m}}$ an order of moves in stages of $\designGameOf{\diagramD}{\dprb}{\auxStrategy}$.
  \begin{enumerate}
    \item Let $\planProfile$ be a subgame-perfect profile of plans and $\historyH$ a history such that the action profile $\planPathOf{\planProfile}{\historyH}$ does not satisfy $\dprb$.
    Then $\historyH$ can fail.
    In particular, if the path of $\planProfile$ does not satisfy $\dprb$, the empty history can fail.
    \item Let $k \geq 0$ be an integer such that each of the stages $k + 1, \ldots, m$ has one player.
    A history of length at least $k$ can fail if and only if no action profile that satisfies $\dprb$ extends it.
    For every subgame-perfect profile of plans $\planProfile$ and every history $\historyH$ of length at least $k$ that some action profile that satisfies $\dprb$ extends, the action profile $\planPathOf{\planProfile}{\historyH}$ satisfies $\dprb$.
    In particular, if the order is complete and some action profile satisfies $\dprb$, the path of every subgame-perfect profile of plans satisfies $\dprb$.
    \item Assume that every set $\impSetOf{\nodev, \playerAlpha}$ is finite and that each of the stages $2, \ldots, m$ has one player.
    Then some subgame-perfect profile of plans has a path that does not satisfy $\dprb$ if and only if the empty history can fail.
    If $m \geq 1$, the empty history can fail exactly when some tuple $b$ of one action of each player of $\stageOf{1}$ is such that no action profile that satisfies $\dprb$ extends $b$, and none extends a tuple of one action of each of these players that differs from $b$ in the action of exactly one of them.
  \end{enumerate}
\end{theorem}

\seeproof{thm:staged-moves}
In words, a subgame-perfect profile of plans reaches a failure only through histories that can fail.
Whether a history can fail depends on the action sets, the \glspldp, the edges, the requirement and the order of moves alone, and neither on the interests of the players nor on the auxiliary strategy.
At a stage with one player, a history can fail only when every action of that player leads to a history that can fail, so a player who moves alone never takes a failure that it can avoid.
When every later stage also has one player, such a player keeps a feasible design within reach whenever one is within reach, because it ranks every feasible design above the failure and knows that the later players do the same.
At a stage with several players, a failure needs a tuple of actions from which no single player of the stage leaves the histories that can fail, as an infeasible Nash equilibrium needs in the whole game.
With a single stage and a requirement that some action profile satisfies, the empty history can fail exactly when $\coordRadiusOf{\dprb} \geq 2$, as in part (ii) of \cref{cor:coordination-radius}.

By the second claim of part (ii), the players who move in turn after the last stage with several players complete to a feasible design every history that holds the actions of that stage and that some feasible design extends.
In particular, when the players commit one after the other, each sees the earlier commitments, and their plans are subgame perfect, the project succeeds whenever the environment accepts some design.
The last claim of part (ii) holds for every complete order, whatever the players want, and for every auxiliary strategy, such as each auxiliary strategy $\auxStrategyShare{\lambda}$ of the spectrum of \cref{ex:drone-bid-spectrum}.
Under simultaneous moves, a failure survives when its distance to the requirement is at least $2$, and coalitions remove every failure only at the size of the coordination radius, by \cref{cor:coordination-radius}.
A complete order thus removes every such failure without any coalition.

By part (iii), when the action sets are finite and every later stage has one player, the players of the first stage fail exactly as the players of a game with simultaneous moves fail, with the choices of actions of the first stage that the later players can complete to a feasible design in the place of the feasible action profiles.
The actions of the first stage thus lead to no failure when the later players can complete to a feasible design either these actions or some actions that one player of the first stage reaches from them.
When two or more stages have several players, the condition of part (i) is necessary and need not be sufficient.
The game of the later of two such stages at some history can then have no Nash equilibrium, even with finite action sets and real-valued outcomes, so that no subgame-perfect profile of plans exists although the empty history can fail.

If the order is complete and every set $\impSetOf{\nodev, \playerAlpha}$ is finite, a subgame-perfect profile of plans exists, by backward induction.
From the last stage to the first, the player of each stage takes at each history an action whose outcome, under the plans already fixed, is maximal among the outcomes of all its actions.
Such an action exists, because the action set of the player is finite and nonempty, and a finite nonempty subset of a \glsposet has a maximal element.
The path of a subgame-perfect profile of plans need not be a Nash equilibrium of $\designGameOf{\diagramD}{\dprb}{\auxStrategy}$, because a player who moves early may prefer another action once the later actions are fixed.
If $m \geq 1$, then at the path no player of the last stage can obtain a strictly larger outcome by changing its own action while the other players keep theirs, because the condition of \cref{def:staged-moves} at the history of length $m - 1$ that the path extends compares exactly these changes.

When the environment accepts some design and the outcome of each player depends on its own action alone among the designs that it accepts, the path of every subgame-perfect profile of plans of a complete order is a Nash equilibrium of $\designGameOf{\diagramD}{\dprb}{\auxStrategy}$ that satisfies $\dprb$.
In precise terms, the outcomes are separable in the sense of \cref{cor:separable-outcomes} in the appendix.
Separable outcomes give each player $\playerAlpha$ the same outcome at every two action profiles that satisfy $\dprb$ and in which $\playerAlpha$ takes the same action.
A profitable deviation of a player from the path reaches an action profile that satisfies $\dprb$, by \cref{lem:profitable-deviations-feasible}.
The later players then complete the history of the deviation to an action profile that satisfies $\dprb$, by part (ii) of \cref{thm:staged-moves}.
The completed action profile gives the player the outcome of the deviation, because the outcomes are separable.
The player therefore obtains a strictly larger outcome by another action at the history at which it moves, and \cref{def:staged-moves} excludes such a gain for a subgame-perfect profile of plans.
The order of moves thus selects among the feasible Nash equilibria and reaches no other design.
With separable outcomes, the game with simultaneous moves has a potential, by \cref{cor:separable-outcomes}.
The last part of \cref{cor:separable-outcomes} gives conditions on the diagram and on the auxiliary strategy under which the outcomes are separable.
No game of stage~5 has separable outcomes, because the choice of the airframe changes the outcome of the battery supplier under each of its motivations.
For a given complete order, a weaker condition gives the same conclusion.
The condition looks only at the profitable deviations of a player from an action profile that satisfies $\dprb$ to another such action profile.
It asks that every action profile that satisfies $\dprb$ and agrees with the second action profile up to the move of the player in the order give the player a strictly larger outcome than the first.
The completed action profile of the argument above satisfies $\dprb$ and agrees with the deviation up to the move of the player, so it gives the player a strictly larger outcome than the path, and the same contradiction follows.
Separable outcomes meet the weaker condition, because every such action profile gives the player the outcome of the deviation.
{}

The four parties of stage 5 can move one after the other in the $24$ complete orders of \cref{def:staged-moves}.
For each order and each of the $81$ games, we compute the paths of the subgame-perfect profiles of plans, which gives $1944$ sequential games with $5297$ paths in total.
Every path is a \glsuav that the customer accepts, as part (ii) of \cref{thm:staged-moves} states, while each game with simultaneous moves has $11$ infeasible equilibria.
\Cref{tab:case-study-orders} lists the paths when every party has the private motivation.
They are the four feasible equilibria of the game with simultaneous moves, and the order selects among them.
The party that moves first secures what it wants.
The integrator takes the whole \SI{2}{\priceUnit} above the cheapest \glsuav with its margin.
The battery supplier sells a pack for \SI{2}{\priceUnit}, with dense cells in the small \glsuav or with standard cells in the large one, and the sensor maker sells the LiDAR.
The software firm obtains the largest envelope, in the \glsuav of the night tier at \SI{8}{\priceUnit}.
The customer can thus pay \SI{8}{\priceUnit} in $16$ of the $24$ orders, and it pays \SI{6}{\priceUnit} for certain exactly in the other $8$ orders, in which the integrator moves first, or the battery supplier moves first and the integrator second.

\begin{table}[t]
  \centering
  {}
  \caption{The paths of the subgame-perfect profiles of plans of stage~5 when every player has the private motivation, for the $24$ orders of moves, under payment at cost.
    An order lists the players in the order of their moves, with I for the integrator, Ba for the battery supplier, Se for the sensor maker and So for the software firm.
    An action profile lists the airframe and the margin in \si{\priceUnit} of the integrator, the cells, the sensor and the algorithm.
    The last four columns give the total cost, the margin, the price of the pack and the price of the kit in \si{\priceUnit}.
    A group of orders with two paths has both paths in each of its orders.}
  \label{tab:case-study-orders}
  \footnotesize
  \begin{tabular}{@{}llcccc@{}}
    \toprule
    Orders & Path & Total cost & Margin & Pack & Kit \\
    \midrule
    I first, $6$ orders & small/2, standard, camera, lite & $6$ & $2$ & $1$ & $1$ \\
    \midrule
    Ba, then I, $2$ orders & small/1, dense, camera, lite & $6$ & $1$ & $2$ & $1$ \\
    \midrule
    Ba, then Se or So, $4$ orders & small/1, dense, camera, lite & $6$ & $1$ & $2$ & $1$ \\
     & large/0, standard, LiDAR, deep & $8$ & $0$ & $2$ & $3$ \\
    \midrule
    Se I Ba So, Se I So Ba, Se Ba I So & small/0, standard, LiDAR, lite & $6$ & $0$ & $1$ & $3$ \\
     & large/0, standard, LiDAR, deep & $8$ & $0$ & $2$ & $3$ \\
    \midrule
    Se first, the $3$ other orders & large/0, standard, LiDAR, deep & $8$ & $0$ & $2$ & $3$ \\
    \midrule
    So first, $6$ orders & large/0, standard, LiDAR, deep & $8$ & $0$ & $2$ & $3$ \\
    \bottomrule
  \end{tabular}\par
  {}
\end{table}

Across the $81$ games, the order of moves changes the \glsuav as well as the split of its price.
In $535$ of the $1944$ sequential games, some path is no Nash equilibrium of the game with simultaneous moves, because a party that moves early would change its action once the later actions are fixed.
The cheapest \glsuav is a path only in the three games in which it is a Nash equilibrium, in $48$ of their $72$ sequential games.
For fixed motivations, the $24$ orders reach between one and eight different action profiles, and a single action profile in four games.
For a fixed order, the $81$ games reach nine or ten different action profiles.
In the \glsuav, the $81$ games thus reach more action profiles under a fixed order than the $24$ orders reach under fixed motivations.

In stage 5, the four parties have $75$ orders of moves in stages in the sense of \cref{def:staged-moves}, of which $24$ are complete and one is the game with simultaneous moves.
By the recursion of \cref{thm:staged-moves}, the empty history can fail in $7$ of them, and in no other order does a subgame-perfect profile of plans reach a failure, whatever the parties want and whatever the auxiliary strategy.
The $7$ orders are those in which the integrator and the battery supplier move in one stage and the sensor maker or the software firm shares a stage with another party.
When the integrator and the battery supplier move in different stages, or when they move in one stage and the sensor maker and the software firm each move alone, no project fails.
In each of the $81$ games, every order has a subgame-perfect profile of plans, and each of the $7$ orders has one whose path fails, so in the \glsuav the condition of part (i) of \cref{thm:staged-moves} is also sufficient.
The number of the failing paths depends on the order and not on the game.
The number is $11$ under simultaneous moves, $6$ when the sensor maker or the software firm moves alone after the three others, $5$ when the two move in one stage before the integrator and the battery supplier, and $13$ when they move in one stage after them.
The number is $12$ when the sensor maker moves alone before the three others, and $13$ when the software firm does.
An order of moves in stages can thus leave more failing paths than simultaneous moves, because a party that has moved can no longer repair a failure.
{}

\subsubsection{A leader and its followers}
\label{sec:case-study-leader}
{}
The guarantee of the last claim of part (ii) of \cref{thm:staged-moves} needs a complete order.
When one player moves first and the other players then move at the same time, the failures among the other players remain, as the text after \cref{def:commitment-equilibrium} shows.

\begin{definition}[Commitment equilibria]
  \label{def:commitment-equilibrium}
  Consider a game as in \cref{def:nash-equilibrium} and a player $\playerLeader$, the \emph{leader}.
  For an action $\impOf{\playerLeader}$ of the leader, the \emph{game of the followers after $\impOf{\playerLeader}$} has the players $\PlayersN \setminus \set{\playerLeader}$ with their action sets and their outcome \glsplposet, and the outcome map of a follower $\playerBeta$ sends the actions $\actionProfileOf{-\playerLeader}$ of the followers to $\outcomeMapOf{\playerBeta}(\tup{\impOf{\playerLeader}, \actionProfileOf{-\playerLeader}})$.
  An action profile $\actionProfile$ is a \emph{commitment equilibrium} of $\playerLeader$ when $\actionProfileOf{-\playerLeader}$ is a Nash equilibrium of the game of the followers after the action $\impOf{\playerLeader}$ of the leader in $\actionProfile$.
\end{definition}

In words, the leader commits to an action, and the followers then play a Nash equilibrium of the game that the commitment leaves them.
Every Nash equilibrium is a commitment equilibrium of every player, because, when the leader keeps its action of the equilibrium, a follower who deviates in the game of the followers deviates from the equilibrium with the same outcomes.
Each Nash equilibrium thus stays available to the leader as a commitment, so a leader who expects its followers to settle on an equilibrium of its choice loses nothing by moving first.
Such a leader is the leader of a Stackelberg equilibrium~\cite{basarDynamicNoncooperativeGame1999} in its optimistic variant, which \cref{sec:discussion-order-of-moves} discusses.
If every action set is finite, then for every Nash equilibrium $\actionProfile$ there exists a commitment equilibrium $\actionProfile'$ of $\playerLeader$ with $\outcomeMapOf{\playerLeader}(\actionProfile) \posetleq \outcomeMapOf{\playerLeader}(\actionProfile')$ such that no commitment equilibrium of $\playerLeader$ gives $\playerLeader$ a strictly larger outcome than $\actionProfile'$.
The commitment equilibria that give $\playerLeader$ at least the outcome of $\actionProfile$ form a finite set that contains $\actionProfile$, because $\actionProfile$ is a Nash equilibrium and thus a commitment equilibrium of $\playerLeader$.
A member of this set with a maximal outcome for $\playerLeader$ is maximal among all commitment equilibria, by the transitivity of the order.
Such a commitment equilibrium is a \emph{best commitment} of this leader, and the outcomes of the best commitments are maximal and need not be comparable.
In $\designGameOf{\diagramD}{\dprb}{\auxStrategy}$, an action profile that does not satisfy $\dprb$ is a commitment equilibrium of $\playerLeader$ exactly when no player other than $\playerLeader$ can make it satisfy $\dprb$ by changing its own action.
Indeed, as in \cref{rem:feasible-and-infeasible-equilibria}, every follower has the outcome $\inffeas$ at such an action profile, and a deviation of a follower gives it a strictly larger outcome exactly when the action profile after the deviation satisfies $\dprb$.
Every infeasible Nash equilibrium is therefore a commitment equilibrium, and so is every failure that the leader alone could repair and that no follower can repair alone.
After the action of the leader, the followers who move at the same time can thus stay at a failure.
When the leader designs no node outside a set $\NodesW$ and no follower designs a node of $\NodesW$, a commitment fixes $\actionProfileOf{\NodesW}$ and with it the requirement $\dprbOf{\NodesW', \actionProfileOf{\NodesW}}$ that $\dprb$ induces on the diagram on the other nodes $\NodesW' \defeq \NodesV \setminus \NodesW$ in the split of \cref{game-split-nodes}.
\Cref{def:induced-environment-requirement} defines this requirement.
By \cref{satisfaction-splits}, the followers succeed exactly when their actions satisfy that requirement.
A leader of this kind thus chooses the specification that its followers receive.
With a leader in the first stage of an order of moves in stages and all the other players in the second, the path of a subgame-perfect profile of plans is a commitment equilibrium of the leader.
When the empty history can fail for such an order, some subgame-perfect profile of plans has a path that fails.
The leader moves alone, so every history of length one can then fail, and the tuple of actions of the followers that the recursion gives at such a history is an infeasible equilibrium of their game.
Plans that play one such equilibrium after each action of the leader leave the leader the outcome $\inffeas$ whatever it does, so these plans are subgame perfect.
{}

\Cref{sec:case-study-dynamics} shows that the order of the moves decides the split of the price.
In stage 5, let the integrator commit to its airframe and its margin first, with every player on the private motivation, and let the other three players then play the game with that action fixed.
In \cref{fig:case-study-stage5-map}, a commitment selects one row, and the three other players then play the game of that row.
The game of the other players also has infeasible equilibria, such as $\tup{\designOption{dense}, \designOption{lidar}, \designOption{lite}}$ after the commitment $\designOption{small}/2$.
We assume that the other players play an equilibrium of their game that satisfies the requirement whenever one exists, so the action profiles below are commitment equilibria of the integrator in the sense of \cref{def:commitment-equilibrium}.
After the commitment $\designOption{small}/0$, they answer with the LiDAR or with dense cells, and the integrator earns no margin.
After $\designOption{small}/1$, they answer with dense cells, and the integrator earns \SI{1}{\priceUnit}.
After $\designOption{large}/0$, they answer with the night-tier \glsuav with the deep algorithm, and the integrator earns no margin.
After the commitment $\designOption{small}/2$, they answer with $\tup{\designOption{standard}, \designOption{camera}, \designOption{lite}}$, the only equilibrium of their game that satisfies the requirement, and the integrator takes the whole \SI{2}{\priceUnit} above the cheapest \glsuav.
After $\designOption{large}/1$ or $\designOption{large}/2$, no equilibrium of the other players satisfies the requirement.
The best commitment is therefore $\designOption{small}/2$, while under simultaneous moves the \SI{2}{\priceUnit} go to the integrator in one of three feasible equilibria of the basic tier only.
Moving first lets the integrator choose among the splits of the price.
The commitment uses up the budget of the basic tier before the suppliers move, so they can raise no price without losing the customer.
Moving first thus lets the integrator take the whole \SI{2}{\priceUnit} that the basic tier leaves above the cheapest \glsuav.

A commitment of one party leaves the failures of the other parties in place.
After the commitment $\designOption{small}/2$, the game of the three other parties has four infeasible equilibria besides its feasible one, and after $\designOption{small}/0$ and $\designOption{small}/1$ it has one and two.
The $15$ Nash equilibria of the game with simultaneous moves are among the $28$ commitment equilibria of the integrator, because every Nash equilibrium is a commitment equilibrium of every player.
The integrator who expects the answer that is best for it thus loses nothing by moving first.
The assumption that the other parties play an equilibrium that satisfies the requirement is needed, because a failure that no follower can repair alone is a commitment equilibrium of the leader.

The order with the integrator first and the three others in one stage is not among the $7$ orders of moves in stages in which the empty history can fail.
\Cref{def:commitment-equilibrium} puts no condition on the commitment itself.
In a subgame-perfect profile of plans, the integrator instead commits to an action at which no other action gives it a strictly larger outcome.
After the commitment $\designOption{large}/0$, the three others have no infeasible equilibrium, so this commitment leads to a feasible \glsuav, which the integrator prefers to every failure.
{}

Overall, in the \glsuav, a complete order of moves removes every failure of coordination, and moving first alone, with the other parties moving at the same time, keeps every infeasible equilibrium as a commitment equilibrium.
Among the orders of moves in stages, a failure needs the integrator and the battery supplier to move at the same time.
These three findings hold under every auxiliary strategy, by \cref{thm:staged-moves}, by the text after \cref{def:commitment-equilibrium} and by \cref{rem:feasible-and-infeasible-equilibria}, because whether an action profile satisfies the requirement does not depend on the auxiliary strategy.
The other findings on the \glsuav in this subsection, among them the paths of \cref{tab:case-study-orders}, the sufficiency of the condition at the $7$ orders and the counts of the failing paths, are computed under payment at cost.

\subsubsection{Order of moves and adaptive decisions}
\label{sec:discussion-order-of-moves}

Whether the motivations change the design more than the order of moves does is open, in the \glsuav and beyond it, because the counts of the action profiles that the \glsuav reaches range over $24$ orders for fixed motivations and over $81$ games for a fixed order.
A Stackelberg equilibrium~\cite{basarDynamicNoncooperativeGame1999} of the design game from a diagram needs two choices.
First, the followers may have several equilibria after a commitment, so a rule must say which equilibrium the leader expects, such as the optimistic Stackelberg equilibrium, which settles the choice in favor of the leader~\cite{he2026hierarchicalinteractions}.
Second, the outcomes of the leader form a \glsposet, so the best commitments are those with maximal outcomes, and the outcomes of two best commitments need not be comparable.
\Cref{sec:case-study-leader} settles the first choice in favor of the leader, because its best commitments are maximal among all the commitment equilibria of the leader.
Conditions under which an order with a stage of several players has a subgame-perfect profile of plans are open.
The order with a single stage already lacks such an action profile in the game of \cref{prop:co-designed-node}.
The choice among several subgame-perfect paths whose outcomes a player cannot rank is open.
Earlier work of the authors' group models a municipality and mobility service providers as the leader and the followers of a Stackelberg game~\cite{zardiniGameTheoryStudy2021}, and a municipality, mobility operators and travelers as the three levels of a Stackelberg game~\cite{he2026hierarchical}.
Several stages of decisions, in which the players and possibly the environment decide in turn and observe the earlier decisions, lead to the adaptive decision processes of distributional co-design~\cite{huangDistributionalUncertaintyAdaptive2026a}.
A sequence of co-design games, one per stage, with the auxiliary player in the last stage, is a candidate model.

%% file: sections/extension-several-requirements.tex
The next definition says when an implementation meets a requirement, and when one requirement represents several.

\begin{definition}[Meeting and representing requirements]
  \label{def:meets-requirement}
  \label{def:family-requirements-representation}
  Let $\tup{\impSetI, \realize}$ be an \glsmdpi with \glsplposet $\funPosetF$ and $\resPosetR$, and read a \glsdp $\dprb \in \dpOf{\resPosetR}{\funPosetF}$ as a requirement, as in \cref{def:environment-requirement}.
  An implementation $\impi \in \impSetI$ \emph{meets} $\dprb$ if $\realize(\impi)$ holds a functionality and a resource that $\dprb$ accepts together, that is, if some $\tup{\poselxF, \poselxR} \in \realize(\impi)$ has $\tup{\poselxR, \poselxF} \in \dprb$.
  A requirement $\dprb$ \emph{represents} a family $\tupWithIndex{\dprb_k}{k \in \SetK}$ of requirements in $\dpOf{\resPosetR}{\funPosetF}$ if, for every \glsmdpi with \glsplposet $\funPosetF$ and $\resPosetR$, each of its implementations meets $\dprb$ exactly when it meets $\dprb_k$ for every $k \in \SetK$.
\end{definition}
{}

In words, an implementation meets a requirement when the requirement accepts some functionality and resource that are feasible together for the implementation, so a requirement is a free choice among the functionalities and resources that it accepts together.
A family asks an implementation to meet each of its requirements, possibly with a different functionality and resource for each.
A requirement represents the family when every implementation meets the requirement exactly when it meets the whole family.
The next lemma says when one requirement represents a family.

\begin{lemma}[Several requirements]
  \label{lem:several-requirements}
  Let $\funPosetF$ and $\resPosetR$ be \glsplposet, and let $\tupWithIndex{\dprb_k}{k \in \SetK}$ be a family of requirements in $\dpOf{\resPosetR}{\funPosetF}$ indexed by a nonempty set $\SetK$, with the intersection $\dprb_{\SetK} \defeq \intersection \setWithIndex{\dprb_k}{k \in \SetK}$.
  \begin{enumerate}
    \item The only requirement that \emph{might} represent the family is $\dprb_{\SetK}$.
    \item The requirement $\dprb_{\SetK}$ represents the family exactly when some $k_0 \in \SetK$ has $\dprb_{k_0} \subseteq \dprb_k$ for every $k \in \SetK$, and then $\dprb_{\SetK} = \dprb_{k_0}$.
    \item Given a nonempty subset $\subsetAfunF \subseteq \funPosetF$ and $\poselxR \in \resPosetR$, some requirement represents the family $\tupWithIndex{\lowerOf{\poselxR} \setproduct \upperOf{\poselxF}}{\poselxF \in \subsetAfunF}$ exactly when $\subsetAfunF$ has a greatest element.
  \end{enumerate}
\end{lemma}
{}

\seeproof{lem:several-requirements}
In words, one requirement asks an implementation to meet several requirements, each with a functionality and a resource of its own, exactly when one of them is contained in all the others.
In every other case, the intersection does not represent the family.
The intersection asks an implementation for one functionality and one resource that every requirement accepts together.
An implementation that meets $\dprb_{\SetK}$ therefore meets $\dprb_k$ for every $k \in \SetK$, because $\dprb_{\SetK} \subseteq \dprb_k$.
The family asks the same of an implementation with one operating point $\tup{\poselxF, \poselxR}$, which meets $\dprb_k$ for every $k \in \SetK$ exactly when it meets $\dprb_{\SetK}$.
Indeed, every functionality and resource that are feasible together for such an implementation lie above $\tup{\poselxF, \poselxR}$ in $\funPosetF^\op \posetproduct \resPosetR$, so $\tup{\poselxR, \poselxF}$ lies above them in $\resPosetR^\op \posetproduct \funPosetF$.
Each requirement is an upper set of $\resPosetR^\op \posetproduct \funPosetF$, so the implementation meets a requirement exactly when the requirement accepts $\poselxF$ and $\poselxR$.
For every family in which no requirement is contained in all the others, the proof of part (ii) builds an implementation that meets every requirement and misses the intersection.
For resources $\poselxRof{k} \in \resPosetR$ and functionalities $\poselxFof{k} \in \funPosetF$ with $k \in \SetK$, an implementation with the operating points $\tup{\poselxFof{k}, \poselxRof{k}}$ meets each requirement $\lowerOf{\poselxRof{k}} \setproduct \upperOf{\poselxFof{k}}$, while no implementation meets their intersection when it is empty.
Every implementation of a \glsdpi of \cref{def:implementation-prov-req} has one operating point, so the family and the intersection agree on a \glsdpi.
The two can differ on an implementation whose \glsdp is the upper closure of several operating points, such as a kind of cells of the battery in \cref{ex:drone-codesign-implementations}.

At each resource, the query of \cref{mdpi-queries} for a nonempty set of functionalities asks what a family asks, with one requirement for each functionality at that resource.
Let $\tup{\impSetI, \realize}$ be an \glsmdpi with \glsplposet $\funPosetF$ and $\resPosetR$, let $\subsetAfunF \subseteq \funPosetF$ be a nonempty set of functionalities, and let $\poselxR \in \resPosetR$.
An implementation $\impi \in \impSetI$ and the resource $\poselxR$ form an element $\tup{\poselxR, \impi}$ of $\fixopt^{\PortsPOfFun, \PortsPOfRes}_{\tup{\impSetI, \realize}}(\subsetAfunF)$ exactly when $\impi$ meets the requirement $\lowerOf{\poselxR} \setproduct \upperOf{\poselxF}$ for every $\poselxF \in \subsetAfunF$.
Indeed, $\tup{\poselxR, \impi}$ is such an element exactly when $\tup{\poselxF, \poselxR} \in \realize(\impi)$ for every $\poselxF \in \subsetAfunF$, by \cref{mdpi-queries}.
The implementation $\impi$ meets $\lowerOf{\poselxR} \setproduct \upperOf{\poselxF}$ exactly when $\tup{\poselxF, \poselxR} \in \realize(\impi)$, because $\realize(\impi)$ is an upper set.
Some requirement represents this family exactly when the set has a greatest element, by part (iii).
A demand on several pairs of functionality and resource, such as \FI{\SI{90}{\percent}} detection accuracy on \RI{sunny days} and \FI{\SI{80}{\percent}} on \RI{foggy days}, is a query of \cref{mdpi-queries} that fixes both ports at a set of two required values.
The lemma says when one environment requirement represents such a demand.

A customer who wants a \glsuav that carries a large payload on some flights by day and a small payload on other flights at night states two requirements that need not be met in the same flight.
Their intersection asks for more, the large payload at night.
A \glsuav that carries the large payload by day or the small payload at night with the same hardware meets both requirements and misses the intersection.
In the same way, a \glsuav with one kit for the night and another for the rain meets a requirement of flight at night and a requirement of flight in rain, each at every payload and every total cost.
Such a \glsuav misses their intersection, which asks for one envelope that covers both, the envelope $\designOption{all}$.
On stage 0, the large airframe with the LiDAR and the deep algorithm meets this intersection, at \SI{8}{\priceUnit} with standard cells and at \SI{10}{\priceUnit} with dense cells.
Consider instead a \glsposet of envelopes that holds $\designOption{day}$, $\designOption{night}$ and $\designOption{rain}$ alone, with $\designOption{day}$ below the other two and with $\designOption{night}$ and $\designOption{rain}$ incomparable, as for kits of which none covers all conditions.
In this \glsposet, no envelope lies above both $\designOption{night}$ and $\designOption{rain}$, so the intersection is empty and every implementation misses it.
The intersection therefore does not state what such customers want.
\Cref{ex:drone-several-requirements} gives the requirements of the payloads, and compares the designs of stage 0 with a convertible \glsuav that has two operating points.

\begin{example}[UAV, stage 0: several requirements]
  \label{ex:drone-several-requirements}
  The operating point of each of the $12$ designs of \cref{ex:drone-codesign} that admit values at the ports is the payload of its airframe and the envelope of its kit at its least total cost.
  A pack that stores more than the energy of the airframe raises the total cost and leaves the payload and the envelope unchanged.
  Take the requirement $\dprb_1$ of a payload of at least \SI{2}{\kilogram} and the requirement $\dprb_2$ of a payload of at least \SI{1}{\kilogram} in the envelope $\designOption{night}$ or above, each at a total cost of at most \SI{8}{\priceUnit}.
  Their intersection is the night tier of \cref{ex:drone-codesign-customer}, which is not empty.
  Of the $12$ designs, $6$ meet $\dprb_1$ and $4$ meet $\dprb_2$.
  The $2$ designs that meet both are the designs of the night tier, the large airframe with standard cells and the LiDAR with either algorithm, at the total cost \SI{8}{\priceUnit}.
  A convertible \glsuav, which is no design of stage 0, has the two operating points $\tup{\tup{2, \designOption{day}}, 7}$ and $\tup{\tup{1, \designOption{night}}, 7}$, so it carries \SI{2}{\kilogram} by day or \SI{1}{\kilogram} at night with the same hardware, at the total cost \SI{7}{\priceUnit}.
  It meets $\dprb_1$ with the first operating point and $\dprb_2$ with the second, and it misses the intersection, which asks for \SI{2}{\kilogram} at night.

  The query for the two functionalities $\tup{2, \designOption{day}}$ and $\tup{1, \designOption{night}}$ returns the convertible \glsuav at every total cost from \SI{7}{\priceUnit}.
  At each total cost $\poselxR$, this query returns an implementation exactly when the implementation meets the requirements $\lowerOf{\poselxR} \setproduct \upperOf{\tup{2, \designOption{day}}}$ and $\lowerOf{\poselxR} \setproduct \upperOf{\tup{1, \designOption{night}}}$, as the text after \cref{lem:several-requirements} says.
  No requirement represents this family, by part (iii) of \cref{lem:several-requirements}, since the two functionalities are incomparable.
  On stage 0, the same query returns, at each total cost, the same implementations as the query for the one functionality $\tup{2, \designOption{night}}$, with the large airframe and the LiDAR, from the total cost \SI{8}{\priceUnit} with standard cells and from \SI{10}{\priceUnit} with dense cells.

  Finally, the night tier is contained in $\dprb_1$, so the night tier represents the family of $\dprb_1$ and the night tier, by part (ii) of \cref{lem:several-requirements}.
\end{example}
{}

Each of the $12$ designs of stage 0 of the \glsuav that admit values at the ports has one operating point, and the other $4$ meet no requirement.
A family thus asks of each design of stage 0 what its intersection asks, as the text after \cref{lem:several-requirements} says for an implementation with one operating point.

%% file: sections/appendix-structural.tex
\section{Structural design problems}
\label{sec:structural-design-problems}

The structural design problems change how a diagram is drawn and keep the values at its ports.
An order node takes the place of several edges at a port.
The evaluation and the coevaluation design problems give a port that lies on an edge a new port with the other role.
With these changes of role, every query fixes all the functionalities and minimizes all the resources, as \cref{lem:query-reduction} shows.
Each structural design problem adds ports that no player designs and in which no player is interested.
A game on the new diagram therefore also needs values at the added ports, which the auxiliary player of \cref{sec:auxiliary-player} fixes.
This appendix fixes them by the auxiliary strategy that copies the value of the original port, and \cref{lem:structural-extension} shows that this auxiliary strategy keeps the game.
The appendix then compares the order nodes with the Pareto picks of \cref{sec:computation-strategies}.
It ends with the node of the requirement and the mirrored port, which the main text defines with their own fixed auxiliary strategies.

\subsection{Several edges at a port}

A port of a diagram can lie on several edges, and an exposed port can lie on an edge, as \cref{multiple-connections-exposure} allows.

\begin{remark}[Order nodes in place of several edges at a port]
  \label{rem:order-nodes}
  The restriction that ``one port can only be interconnected to at most one other port and can only be exposed when not interconnected'' does \emph{not} impact the generality of the model.
  In co-design, relaxing this restriction serves to make diagrams easier to read.
  To achieve the same model, one can add structural \glsplmdpi with a single implementation.
  For a \glsposet $\posetP$ and $m, n \geq 1$, the \emph{order node} with $m$ functionality ports and $n$ resource ports, all with the \glsposet $\posetP$, has a single implementation, whose \glsdp is
  \begin{equation*}
    \setWithArg{\tup{\tup{\poselx_1, \dots, \poselx_m}, \tup{\posely_1, \dots, \posely_n}}}{\poselx_i \posetleqOf{\posetP} \posely_j \text{ for every } i \in \indexUntil{m} \text{ and } j \in \indexUntil{n}}.
  \end{equation*}
  The order nodes drawn on the wires of \cref{fig:drone-codesign} each have one functionality port and one resource port and take the place of one edge.
  For a resource port and for a functionality port that lie on two edges and are exposed, \cref{fig:order-nodes} draws the diagram with these edges and the diagram in which an order node takes the place of the edges and of the exposure.
  \Cref{rem:order-nodes-games} compares the games of a diagram and of the diagram with an order node at one of its ports.
\end{remark}
{}

In detail, let a resource port $\portq$ with the \glsposet $\posetP$ lie on the edges $\tup{\portq, \portp_1}, \dots, \tup{\portq, \portp_k}$, with $k \geq 1$ or $\portq$ exposed.
The order node at $\portq$ has one functionality port $\bar{\portq}$ and one resource port $\bar{\portp}_j$ for each edge $\tup{\portq, \portp_j}$, and it has one more resource port $\check{\portq}$ when $\portq$ is exposed.
The diagram with the order node replaces the edges $\tup{\portq, \portp_j}$ by the edge $\tup{\portq, \bar{\portq}}$ and the edges $\tup{\bar{\portp}_j, \portp_j}$, and it exposes $\check{\portq}$ in place of $\portq$.
Dually, let a functionality port $\portp$ with the \glsposet $\posetP$ lie on the edges $\tup{\portq_1, \portp}, \dots, \tup{\portq_k, \portp}$, with $k \geq 1$ or $\portp$ exposed.
The order node at $\portp$ has one functionality port $\bar{\portq}_i$ for each edge $\tup{\portq_i, \portp}$, one more functionality port $\check{\portp}$ when $\portp$ is exposed, and one resource port $\bar{\portp}$.
The diagram with the order node replaces the edges $\tup{\portq_i, \portp}$ by the edges $\tup{\portq_i, \bar{\portq}_i}$ and the edge $\tup{\bar{\portp}, \portp}$, and it exposes $\check{\portp}$ in place of $\portp$.
\Cref{fig:order-nodes} draws both cases for two edges.

\subsection{The change of the role of a port}
\label{sec:role-change}

A port that lies on no edge, such as an unconnected exposed port, can change its role between functionality and resource, with the opposite \glsposet, as described in \cref{sec:intro-co-design}.
The node then contains the same \glsdp for each implementation, and all the edges remain the same.
When the port is exposed as a system-level functionality or resource, it stays exposed in the new \glscdp as a resource or functionality, respectively.
The last paragraph of this subsection shows that an environment requirement stays the same under this change.

An edge joins a resource port to a functionality port with the same \glsposet, so a port on an edge cannot change its role alone.
There are two ways to obtain a port with the other role from such a port.
The first way changes the role of the port and of every port joined to it by a path of edges, each taken in either direction, and gives each of these ports the opposite \glsposet.
An edge $\tup{\portq', \portp'}$ between two of these ports becomes the edge $\tup{\portp', \portq'}$, which states the same constraint, because in the \glsposet $\posetP$ of the edge, $\poselxP \posetleqOf{\posetP} \poselyP$ holds exactly when $\poselyP \posetleqOf{\posetP^\op} \poselxP$.
Every node allows the same values at its ports as before, so the values at the ports that respect the nodes and the edges stay the same.
Each exposed port among the changed ports moves between the system-level \glsplposet as above.
The change spreads along circles or paths of edges, and can reach many nodes and exposed ports.
No conflict arises during the change, because each edge has either both of its ports changed or neither.

The second way keeps the port with its role and its edges, and adds a port with the other role and the opposite \glsposet through one of two \glspldp.
For a \glsposet $\posetP$, the sets
\begin{align*}
  \evalDualOf{\posetP} &\defeq \setWithArg{\tup{\tup{\poselxP, \poselxPtilde}, \singletonEl}}{\poselxP, \poselxPtilde \in \posetP,\ \poselxP \posetleqOf{\posetP} \poselxPtilde} \in \dpOf{\posetP \posetproduct \posetP^\op}{\singletonSet}, \\
  \coevalDualOf{\posetP} &\defeq \setWithArg{\tup{\singletonEl, \tup{\poselxP, \poselxPtilde}}}{\poselxP, \poselxPtilde \in \posetP,\ \poselxP \posetleqOf{\posetP} \poselxPtilde} \in \dpOf{\singletonSet}{\posetP^\op \posetproduct \posetP}
\end{align*}
are \glspldp.
The set $\evalDualOf{\posetP}$ must be an upper set of $(\posetP \posetproduct \posetP^\op)^\op \posetproduct \singletonSet$, and the set $\coevalDualOf{\posetP}$ an upper set of $\singletonSet^\op \posetproduct \posetP^\op \posetproduct \posetP$, and both \glsplposet are $\posetP^\op \posetproduct \posetP$ up to the factor $\singletonSet$.
For $\poselxP \posetleqOf{\posetP} \poselxPtilde$ and an element $\tup{\poselxP', \poselxPtilde'}$ above $\tup{\poselxP, \poselxPtilde}$ in $\posetP^\op \posetproduct \posetP$, the chain $\poselxP' \posetleqOf{\posetP} \poselxP \posetleqOf{\posetP} \poselxPtilde \posetleqOf{\posetP} \poselxPtilde'$ gives $\poselxP' \posetleqOf{\posetP} \poselxPtilde'$.
The \glsposet $\singletonSet$ is the product of no \glsplposet, so the ports of $\evalDualOf{\posetP}$ are two functionality ports, and the ports of $\coevalDualOf{\posetP}$ are two resource ports.
In the compact closed category of feasibility relations, whose morphisms between \glsplposet are the \glspldp, $\evalDualOf{\posetP}$ is the counit, or evaluation, and $\coevalDualOf{\posetP}$ is the unit, or coevaluation, of $\posetP$ with the dual $\posetP^\op$~\cite{fong2019}.

\begin{figure}[!t]
  \centering
  \adjustbox{max width=\linewidth}{\input{figs/role-change.tikz}}
  \caption{A port that lies on an edge keeps its role and its edge to $\nodev'$, and an added node gives it a new port with the other role and the opposite \glsposet.
    On the left, for the resource port $\portq$ of $\nodev$ with the \glsposet $\posetP = \resPosetRof{\portq}$, the node $\evalDualOf{\posetP}$ takes an edge from $\portq$ at its first functionality port $\bar{\portq}$.
    The second functionality port $\portq^\op$ of the node, with the \glsposet $\posetP^\op$, takes the values above the value of $\portq$ in $\posetP$.
    On the right, for the functionality port $\portp$ of $\nodev$ with the \glsposet $\posetP = \funPosetFof{\portp}$, the node $\coevalDualOf{\posetP}$ sends an edge from its second resource port $\bar{\portp}$ to $\portp$.
    The first resource port $\portp^\op$ of the node, with the \glsposet $\posetP^\op$, takes the values below the value of $\portp$ in $\posetP$.}
  \label{fig:role-change}
\end{figure}

For a resource port $\portq$ with the \glsposet $\posetP = \resPosetRof{\portq}$, add the node $\evalDualOf{\posetP}$ and an edge from $\portq$ to the first functionality port of the node, which has the \glsposet $\posetP$.
Its second functionality port, with the \glsposet $\posetP^\op$, is the new port.
The values at the ports of the original diagram that respect the nodes and the edges stay the same.
The new port takes exactly the values above the value of $\portq$ in $\posetP$, which are the values below it in the \glsposet $\posetP^\op$ of the new port.
Consequently, the new port, with the \glsposet $\posetP^\op$, can be viewed as the role-switched functionality port of the original resource port.
Exposing or interconnecting with this new port is then equivalent to exposing or interconnecting with the original port with the role switched.
Roles of functionality ports can be changed in the same way with coevaluation \glspldp, as in \cref{fig:role-change}.

An environment requirement stays the same when an exposed port that lies on no edge changes its role, as described at the start of this subsection.
The factor of the port in $\resPosetR^\op \posetproduct \funPosetF$ keeps its \glsposet and moves between $\resPosetR^\op$ and $\funPosetF$, so the requirement accepts the same exposed values, up to the order of the factors.

\subsection{Every query as a query of the fixed functionalities}
\label{sec:query-reduction}

A query of \cref{mdpi-queries} can fix a resource port and optimize a functionality port, while the query $\fixfunminres$ fixes all the functionalities and minimizes all the resources.
Changes of role turn the first into the second.

\begin{lemma}[Every query as a query $\fixfunminres$]
  \label{lem:query-reduction}
  Let $\tup{\impSetI, \realize}$ be an \glsmdpi with the exposed ports of \cref{mdpi-queries}, let $\PortsPFix$ and $\PortsPOpt$ be disjoint sets of exposed ports, and let $\PortsPFree$ be the set of the other exposed ports.
  Change the role of every resource port in $\PortsPFix$ and of every functionality port outside $\PortsPFix$, and give each of these ports the opposite \glsposet.
  \begin{enumerate}
    \item For every implementation $\impi \in \impSetI$, the set $\realize(\impi)$ is also a \glsdp for the new roles.
    The map $\realize$ thus gives an \glsmdpi $\tup{\impSetI, \realize'}$ whose functionality ports are $\PortsPFix$ and whose resource ports are $\PortsPOpt \setUnion \PortsPFree$.
    \item For every set $\subsetA \subseteq \setproductIndex{\portp \in \PortsPFix} \posetOfPort{\portp}$ of required values,
    \begin{equation*}
      \fixopt^{\PortsPFix, \PortsPOpt}_{\tup{\impSetI, \realize}}(\subsetA) = \setWithArg{\tup{\posely, \impi}}{\tup{\tup{\posely, \poselz}, \impi} \in \fixfunminres_{\tup{\impSetI, \realize'}}(\subsetA) \text{ for some } \poselz \in \setproductIndex{\portp \in \PortsPFree} \posetOfPort{\portp}}.
    \end{equation*}
  \end{enumerate}
\end{lemma}

\seeproof{lem:query-reduction}
In words, the query on the right returns values at all the ports that are not fixed, and the projection drops the values of the free ports.
The optima agree as well.
An optimized resource port keeps its order, and an optimized functionality port becomes a resource port with the opposite order.
The order in which the optima of the first query are minimal is therefore the order of the resources $\PortsPOpt$ of $\tup{\impSetI, \realize'}$.
In \cref{ex:drone-codesign-query}, for instance, the query that fixes no port and optimizes the payload, the envelope and the total cost becomes the query that minimizes three resources, the payload and the envelope each with the opposite order.

On a diagram, an exposed port that lies on no edge changes its role directly, as in \cref{sec:role-change}.
An exposed port that lies on an edge first receives the order node of \cref{rem:order-nodes}, and the new exposed port, which lies on no edge, then changes its role.
Without the order node, the values that an action profile admits at the exposed ports need not form a \glsdp.
Let an edge join an exposed resource port $\portq$ to an exposed functionality port $\portp$.
Every admitted valuation $\portVals$ then has $\portVal{\portq} \posetleq \portVal{\portp}$, so no valuation takes a required value of $\portq$ together with a required value of $\portp$ that does not lie above it.
With an order node at each of the two ports, the new exposed ports $\check{\portq}$ and $\check{\portp}$ take every value above $\portVal{\portq}$ and every value below $\portVal{\portp}$.
The exposed values then form the upper closure in $\funPosetF^\op \posetproduct \resPosetR$ of the exposed values of the original diagram.
This closure is a \glsdp for each choice of the implementations, so the lemma applies.
\Cref{def:co-design-game-of-diagram} takes the same upper closure for the co-design game of a diagram.
{}

\subsection{The auxiliary strategy that copies at the added ports}

The constructions of this appendix turn a diagram $\diagramD$ with players and interests into a diagram $\diagramD'$ in one of three ways.
\begin{enumerate}[label=(\alph*)]
  \item An order node takes the place of the edges at one port of $\diagramD$, and of the exposure of the port when it is exposed, as in the first subsection of this appendix.
  \item The ports of a set $S$ change their role and take the opposite \glsplposet, where $S$ holds a port and every port joined to it by a path of edges, each taken in either direction.
  When the port lies on no edge, $S$ holds the port alone.
  Every edge between two ports of $S$ is reversed, and every exposed port of $S$ stays exposed with its new role.
  A player keeps the direction in which it wants the quantity of a port to move, so its interest at each port of $S$ changes from $\max$ to $\min$ and from $\min$ to $\max$.
  \item The node $\evalDualOf{\posetP}$ is added at a resource port $\portq$ with the \glsposet $\posetP$, with the edge from $\portq$ to its first functionality port $\bar{\portq}$.
  Dually, the node $\coevalDualOf{\posetP}$ is added at a functionality port $\portp$ with the \glsposet $\posetP$, with the edge from its second resource port $\bar{\portp}$ to $\portp$.
  When the original port is exposed, the new port $\portq^\op$ or $\portp^\op$ is exposed in place of it.
  Otherwise the new port lies on no edge and is not exposed.
\end{enumerate}
In (a) and (c), every player has a single action at the added node, no player is interested in its ports, and the interests at the other ports stay as in $\diagramD$.
An environment requirement is an upper set of $\resPosetR^\op \posetproduct \funPosetF$.
The proof of the next lemma shows that this \glsposet of $\diagramD'$ is the one of $\diagramD$ up to the name of an exposed port and the order of the factors.
The two diagrams therefore have the same environment requirements.
The next lemma reads an action profile of $\diagramD$ in $\diagramD'$, in (a) and (c) with the single actions at the added node.
The lemma reads an environment requirement of $\diagramD$ as the same requirement of $\diagramD'$.

The \emph{copy} in $\diagramD'$ of a valuation $\portVals$ of $\diagramD$ gives each port of $\diagramD$ its value in $\portVals$.
In (a) and (c), the copy gives each port of the added node the value $\portVal{\portq}$ or $\portVal{\portp}$ of the port at which the node is added.
In (b), the diagram $\diagramD'$ has the ports of $\diagramD$, and a value in $\posetP$ is a value in $\posetP^\op$, so the copy of $\portVals$ is $\portVals$ itself.
For an auxiliary strategy $\auxStrategy$ of $\diagramD$, the auxiliary strategy \emph{that copies} $\auxStrategy$ sends each action profile $\actionProfile$ and environment requirement $\dprb$ with $\portValSetOf{\actionProfile, \dprb} \neq \emptySet$ to the copy of $\auxStrategy(\actionProfile, \dprb)$.

The added ports stand for the same quantity as the port at which the node is added, so the parties agree that they carry its value.
The inequalities of the added node still leave room for other values.
In (a), for instance, the exposed port $\check{\portq}$ of an order node at an exposed resource port $\portq$ can take a value above the value of $\portq$, which charges the environment more resource than the node of $\portq$ requires.
The auxiliary strategy that copies is therefore plausible for this use of the structural design problems.
Adding a structural design problem to a diagram thus also fixes the auxiliary strategy at the added ports, and the parties agree on it.
The next lemma shows that this auxiliary strategy keeps the game.

\begin{lemma}[The auxiliary strategy that copies keeps the game]
  \label{lem:structural-extension}
  Let $\diagramD'$ be obtained from $\diagramD$ by a construction (a), (b) or (c) above, let $\actionProfile$ be an action profile and $\dprb$ an environment requirement, and let $\portValSetOf{\actionProfile, \dprb}'$ denote the valuations of $\diagramD'$ that $\actionProfile$ admits and that meet $\dprb$.
  \begin{enumerate}
    \item The restriction of every valuation of $\portValSetOf{\actionProfile, \dprb}'$ to the ports of $\diagramD$ lies in $\portValSetOf{\actionProfile, \dprb}$, and the copy of every valuation of $\portValSetOf{\actionProfile, \dprb}$ lies in $\portValSetOf{\actionProfile, \dprb}'$.
    In particular, $\portValSetOf{\actionProfile, \dprb}'$ is nonempty if and only if $\portValSetOf{\actionProfile, \dprb}$ is nonempty.
    \item For every auxiliary strategy $\auxStrategy$ of $\diagramD$, the auxiliary strategy $\auxStrategy'$ that copies $\auxStrategy$ is an auxiliary strategy of $\diagramD'$.
    The games $\designGameOf{\diagramD'}{\dprb}{\auxStrategy'}$ and $\designGameOf{\diagramD}{\dprb}{\auxStrategy}$ are equal, up to the single actions at the added node.
    \item For every auxiliary strategy $\auxStrategy'$ of $\diagramD'$, the map $\auxStrategy$ that sends each action profile $\actionProfile$ and environment requirement $\dprb$ with $\portValSetOf{\actionProfile, \dprb} \neq \emptySet$ to the restriction of $\auxStrategy'(\actionProfile, \dprb)$ to the ports of $\diagramD$ is an auxiliary strategy of $\diagramD$.
    The games $\designGameOf{\diagramD'}{\dprb}{\auxStrategy'}$ and $\designGameOf{\diagramD}{\dprb}{\auxStrategy}$ are equal, up to the single actions at the added node.
  \end{enumerate}
\end{lemma}

\seeproof{lem:structural-extension}
In words, the auxiliary strategy that copies gives every player of $\diagramD'$ the outcome that the agreed auxiliary strategy gives it in $\diagramD$.
A structural design problem therefore changes how the diagram is drawn and leaves the game as it is.
Part (iii) says that every auxiliary strategy of $\diagramD'$ gives a game of $\diagramD$, under the auxiliary strategy that it induces on the ports of $\diagramD$.
The induced auxiliary strategy need not be the auxiliary strategy on which the parties agreed for $\diagramD$.
By part (ii), the game of $\diagramD'$ is the game of the agreed auxiliary strategy when the auxiliary strategy at the added ports copies.
\Cref{rem:order-nodes-games} below shows that, at a functionality port, the Pareto picks of $\diagramD'$ can induce an auxiliary strategy that is no Pareto auxiliary strategy of $\diagramD$.
{}

\subsection{Order nodes and the Pareto picks}

From the view of co-design, the order nodes of \cref{rem:order-nodes} keep the values at the ports of a diagram, by part (i) of \cref{lem:structural-extension}, as \cref{fig:order-nodes} shows.
The new exposed port of an order node at an exposed resource port takes exactly the values above the value of that port, and at an exposed functionality port exactly the values below it.
The Pareto picks of \cref{def:pareto-pick}, which the query $\fixfunminres$ picks, also rank the values at the ports of an order node.
The next remark says when the order nodes also keep the Pareto picks, so that the Pareto picks of the diagram with an order node copy.

\begin{remark}[Order nodes and Pareto picks]
  \label{rem:order-nodes-games}
  Let $\diagramD'$ be the diagram in which an order node of \cref{rem:order-nodes} takes the place of the edges at one port of $\diagramD$ that lies on an edge, and of the exposure of that port when it is exposed, as in \cref{fig:order-nodes}.
  Every player has a single action at the order node, and no player is interested in its ports.
  The two diagrams have the same action profiles, up to the single actions, and the same system-level \glsplposet, so they have the same environment requirements.
  For every action profile $\actionProfile$ and every requirement $\dprb$, the restriction to the ports of $\diagramD$ maps the valuations of $\diagramD'$ that $\actionProfile$ admits and that meet $\dprb$ onto $\portValSetOf{\actionProfile, \dprb}$.
  The reason is part (i) of \cref{lem:structural-extension}, since the copy of a valuation of $\portValSetOf{\actionProfile, \dprb}$ restricts to that valuation.
  The order of \cref{def:pareto-pick} on $\diagramD'$ also ranks the values at the ports of the order node.
  Whether the Pareto picks of the two diagrams correspond depends on the port.

  For a resource port $\portq$, exposed or not, the restriction is a bijection from the Pareto picks of $\diagramD'$ at $\tup{\actionProfile, \dprb}$ onto those of $\diagramD$.
  Its inverse is the copy of \cref{lem:structural-extension}, which gives every port of the order node the value $\portVal{\portq}$.
  Every valuation of $\diagramD'$ lies below the valuation that agrees with it on the ports of $\diagramD$ and gives every port of the order node the value $\portVal{\portq}$, and the order of \cref{def:pareto-pick} ranks these extensions as it ranks their restrictions, because $\portq$ is a resource port of $\diagramD$.
  The least pick then exists in one diagram exactly when it exists in the other.
  Every Pareto auxiliary strategy for $\dprb$ of either diagram gives each player the values at its ports of interest that a Pareto auxiliary strategy for $\dprb$ of the other gives.
  The two diagrams thus give the same games in \cref{sec:equilibria}.

  Let a functionality port $\portp$ that is not exposed lie on the edges $\tup{\portq_1, \portp}, \dots, \tup{\portq_k, \portp}$.
  For $\portp$, the same holds when the values $\portVal{\portq_1}, \dots, \portVal{\portq_k}$ have a least upper bound at every valuation of $\portValSetOf{\actionProfile, \dprb}$, as in a totally ordered \glsposet or in a product of totally ordered \glsplposet.
  The resource port of the order node then takes this least upper bound.
  Otherwise that resource port can take several minimal upper bounds, which are incomparable resources.
  The diagram $\diagramD'$ can then have two Pareto picks where $\diagramD$ has a least pick, and one of them restricts to a valuation that is no Pareto pick of $\diagramD$.
  Every Pareto pick of $\diagramD$ still extends to a Pareto pick of $\diagramD'$ when the \glsposet of $\portp$ is finite, so the Pareto auxiliary strategies of $\diagramD'$ give the players the outcomes that those of $\diagramD$ give, and possibly more.

  For an exposed functionality port $\portp$ on the edges $\tup{\portq_1, \portp}, \dots, \tup{\portq_k, \portp}$, the requirement reads the new exposed port, whose value lies below the value at the resource port of the order node.
  The Pareto picks of $\diagramD'$ therefore serve the demand of the requirement at $\portp$ with a minimal value at the resource port of the order node, as \cref{rem:least-pick-demand} describes.
  In $\diagramD$, the requirement only selects the valuations.
  When the requirement trades $\portp$ against another exposed port, the Pareto picks of the two diagrams can therefore differ, as in the following example.
  Let a node with a single implementation and no resource port provide the values $\tup{1, 0}$ or $\tup{0, 1}$ at its exposed functionality ports $\portp$ and $\portp'$, with the \glsposet $\set{0, 1}$ and $0 \posetlt 1$.
  Let $\portp$ lie on an edge from a resource port of another node that takes every value.
  Let the requirement accept $\portVal{\portp} = 1$ or $\portVal{\portp'} = 1$.
  The valuations of $\diagramD$ with the value $0$ at that resource port and the values $\tup{1, 0}$ or $\tup{0, 1}$ at $\tup{\portp, \portp'}$ are both Pareto picks.
  The diagram $\diagramD'$ has the least pick with $\tup{0, 1}$ instead, because the value $1$ at the new exposed port needs the value $1$ at the resource port of the order node.
  The picks of the two diagrams still correspond when the requirement leaves $\portp$ free, or bounds $\portVal{\portp}$ from below by one element of its \glsposet whatever the other exposed values are.
  The correspondence then holds when, in addition, the values $\portVal{\portq_1}, \dots, \portVal{\portq_k}$, together with that element if there is one, have a least upper bound at every valuation of $\portValSetOf{\actionProfile, \dprb}$.

  At a resource port, the Pareto picks of $\diagramD'$ thus copy, and at a functionality port they can restrict to valuations that are no Pareto picks of $\diagramD$.
  By \cref{lem:structural-extension}, an order node keeps every game when its auxiliary strategy copies, whatever the auxiliary strategy of $\diagramD$ is.
  The paper therefore draws a port with several edges, and an exposed port on an edge, as a plain port, and an order node in its place carries the auxiliary strategy that copies.
\end{remark}
{}

\subsection{The node of the requirement and the mirrored port}
\label{sec:structural-added-ports}

The node of the requirement of \cref{def:requirement-node} and the mirrored port of \cref{def:mirrored-port} also add ports to a diagram, and each comes with a fixed auxiliary strategy at its added ports.
The main text defines both, because the queries of \cref{sec:computation} use the node of the requirement, the games of \cref{sec:equilibria} use the mirrored port, and the examples of the \glsuav use both.

The node of the requirement has a single implementation, and no player is interested in its ports.
Its fixed auxiliary strategy gives each port of the node the value of the exposed port of $\diagramD$ on its edge, as the extension in part (i) of \cref{lem:requirement-node} does.
The parties agree on this auxiliary strategy, because each port of the node stands for the same quantity as the exposed port on its edge, and the node only states what the environment accepts.
Under this auxiliary strategy and the requirement of $\diagramWithRequirementOf{\dprb}$ that accepts every functionality and resource, the diagram with the requirement as a node gives the game of $\diagramD$ under $\dprb$, by part (iii) of \cref{lem:requirement-node}.

The mirrored port adds to the node of a port one more port with the other role, whose value is bounded by the value of the original port.
Its fixed auxiliary strategy gives the mirrored port the value of the original port, as part (ii) of \cref{prop:mirrored-port} does.
The parties agree on this auxiliary strategy, because the two ports carry one amount, such as the price that the system pays for a part and the revenue of its supplier.
The inequality of the mirror would let another auxiliary strategy give the supplier a revenue below its price.
An auxiliary strategy that is chosen on the mirrored diagram, such as an optimization over all its ports, can also change the values at the other ports, so it reoptimizes the diagram.
At a mirrored resource port, the Pareto picks of the mirrored diagram copy and restrict to the Pareto picks of $\diagramD$, by \cref{prop:mirrored-port-pareto}.
At a mirrored functionality port, they can differ from the Pareto picks of $\diagramD$, by \cref{rem:mirrored-functionality-least-pick}.
{}

%% file: figs/role-change.tikz
\definecolor{cdF}{HTML}{0E8005}%
\definecolor{cdR}{HTML}{B30306}%
\definecolor{cdI}{HTML}{D6780A}%
\definecolor{cdK}{HTML}{004D7F}%
\definecolor{cdD}{HTML}{800080}%
\providecommand{\cdImpl}[1]{\textcolor{cdI}{#1}}%
\providecommand{\cdDtext}[1]{\textcolor{cdD}{#1}}%
\providecommand{\cdFtext}[1]{\textcolor{cdF}{#1}}%
\providecommand{\cdRtext}[1]{\textcolor{cdR}{#1}}%
\providecommand{\cdKtext}[1]{\textcolor{cdK}{#1}}%

\tikzset{%
  cd/.style={font=\rmfamily, line cap=butt, line join=round, >=Stealth},%
  dp/.style={draw, line width=1.1pt, rounded corners=7pt, fill=white, align=center, inner xsep=5pt, inner ysep=4pt},%
  dp op/.style={dp, rounded corners=6pt, inner sep=2pt},%
  dp container/.style={draw, line width=1.9pt, rounded corners=11pt, inner sep=0pt},%
  cmp/.style={circle, draw, line width=0.6pt, fill=white, inner sep=0pt, minimum size=11.5pt, font=\scriptsize},%
  cmp v/.style={cmp, rotate=90},%
  F/.style={draw=cdF, line width=0.85pt},%
  R/.style={draw=cdR, line width=0.85pt, dash pattern=on 0.7pt off 1.3pt},%
  F dot/.style={-{Circle[length=4.2pt, width=4.2pt]}},%
  R dot/.style={{Circle[length=4.2pt, width=4.2pt]}-},%
  Fwire/.style={F, F dot},%
  Rwire/.style={R, R dot},%
  zoom/.style={draw, line width=0.8pt},%
  stem/.style={draw, line width=0.9pt},%
  choose/.style={draw, line width=1pt, fill=white, isosceles triangle, isosceles triangle apex angle=100,%
                 shape border rotate=-90, inner sep=0pt, align=center, text=cdI},%
  observe/.style={draw, line width=1pt, fill=white, rectangle, align=center, inner sep=3pt},%
  F label/.style={text=cdF, inner sep=1pt, font=\tiny},%
  R label/.style={text=cdR, inner sep=1pt, font=\tiny},%
  I label/.style={text=cdI, inner sep=1pt, font=\tiny},%
  K label/.style={text=cdK, inner sep=1pt, font=\tiny},%
  F big/.style={text=cdF, font=\small\bfseries, inner sep=1pt},%
  R big/.style={text=cdR, font=\small\bfseries, inner sep=1pt},%
  I big/.style={text=cdI, font=\small, inner sep=1pt},%
}%

\definecolor{cdPone}{HTML}{77AADD}%
\definecolor{cdPtwo}{HTML}{FFAABB}%
\definecolor{cdPthree}{HTML}{EEDD88}%
\definecolor{cdPfour}{HTML}{44BB99}%
\definecolor{cdPfive}{HTML}{99DDFF}%
\definecolor{cdPsix}{HTML}{BBCC33}%
\definecolor{cdPseven}{HTML}{AAAA00}%
\definecolor{cdPeight}{HTML}{DDDDDD}%
\definecolor{cdFactor}{HTML}{A05A08}%
\definecolor{cdNone}{HTML}{6A6A6A}%
\definecolor{cdMove}{HTML}{3C3C3C}%
\definecolor{cdComp}{HTML}{7A7A7A}%
\definecolor{cdNote}{HTML}{3C3C3C}%
\providecommand{\cdMax}{$\blacktriangle$}%
\providecommand{\cdMin}{$\blacktriangledown$}%
\providecommand{\cdBot}{$\bot$}%
\providecommand{\cdAssumed}{$^{\dagger}$}%
\tikzset{
  player marker/.style={draw=black, line width=0.5pt, inner sep=0pt, font=\scriptsize\bfseries, text=black},
  p1/.style={circle, minimum size=10pt, fill=cdPone},
  p2/.style={rectangle, minimum size=9pt, fill=cdPtwo},
  p3/.style={diamond, minimum size=11.5pt, fill=cdPthree},
  p4/.style={regular polygon, regular polygon sides=6, minimum size=11.5pt, fill=cdPfour},
  p5/.style={regular polygon, regular polygon sides=5, minimum size=12pt, fill=cdPfive},
  p6/.style={star, star points=6, star point ratio=1.55, minimum size=13pt, fill=cdPsix},
  p7/.style={regular polygon, regular polygon sides=5, shape border rotate=180, minimum size=12pt, fill=cdPseven},
  p8/.style={regular polygon, regular polygon sides=8, minimum size=11pt, fill=cdPeight},
  player name/.style={font=\scriptsize, inner sep=1pt, anchor=west},
  owner/.style={player marker},
  factor/.style={text=cdFactor, font=\scriptsize, inner sep=1pt, anchor=west, align=left},
  box name/.style={font=\small, inner sep=1pt, align=center},
  stripe rule/.style={draw=black!45, line width=0.4pt, dash pattern=on 2pt off 1.5pt},  %
  no owner/.style={text=cdNone, font=\scriptsize\itshape, inner sep=1pt},              %
  interest marker/.style={player marker},
  interest glyph/.style={font=\scriptsize, text=black, inner sep=0pt},
  interest none/.style={font=\scriptsize, text=cdNone, inner sep=0pt},
  F name/.style={F label, font=\scriptsize},
  R name/.style={R label, font=\scriptsize},
  req/.style={draw=black, line width=0.5pt, fill=white, rounded corners=1.5pt, inner sep=1.6pt, font=\scriptsize},
  req F/.style={req, text=cdF, anchor=east},
  req R/.style={req, text=cdR, anchor=west},
  move/.style={draw=cdMove, line width=0.6pt, rounded corners=3pt, fill=white, minimum height=0.62cm},
  move title/.style={text=cdMove, font=\scriptsize\bfseries, inner sep=1pt, anchor=west},
  sees/.style={text=cdMove, font=\scriptsize\itshape, inner sep=1pt, anchor=west},  %
  move arrow/.style={draw=cdMove, line width=0.9pt, -{Stealth[length=4pt, width=4pt]}},
  component/.style={draw=cdComp, line width=1.1pt, dash pattern=on 4pt off 2pt, rounded corners=9pt},
  component label/.style={text=cdComp, font=\scriptsize\itshape, fill=white, inner sep=1.5pt},
  note/.style={text=cdNote, font=\scriptsize, inner sep=1pt, align=left},
  box law/.style={font=\scriptsize, inner sep=1pt, align=center},
  req joint/.style={req F, align=center},
  agree rail/.style={draw=black, line width=0.7pt},
  agree dot/.style={circle, fill=black, draw=none, inner sep=0pt, minimum size=3.4pt},
  crossing gap/.style={draw=white, line width=3.4pt},  %
  sketch node/.style={circle, draw=cdMove, fill=white, line width=0.6pt, minimum size=11pt, inner sep=0pt, font=\scriptsize},
  sketch edge/.style={draw=cdMove, line width=0.8pt},
  sketch label/.style={font=\scriptsize, inner sep=1pt, fill=white},
  plot axis/.style={draw=black, line width=0.6pt, -{Stealth[length=4pt, width=4pt]}},
  plot label/.style={font=\scriptsize, inner sep=1pt},
  label leader/.style={draw=black!50, line width=0.4pt},                           %
  feasible set/.style={fill=black!12, draw=none},                                  %
  target line/.style={draw=black!70, line width=0.5pt},                            %
  best response/.style={draw=black, line width=1.5pt},                             %
  cap line/.style={draw=black!55, line width=0.6pt, dash pattern=on 3pt off 2pt},  %
  iterate/.style={circle, draw=black, fill=white, line width=0.5pt, inner sep=0pt, minimum size=4pt},
  iterate step/.style={draw=black!60, line width=0.5pt, -{Stealth[length=3pt, width=3pt]}},
  least point/.style={circle, fill=black, inner sep=0pt, minimum size=6pt},        %
  deviation/.style={draw=black, line width=0.8pt, -{Stealth[length=4.5pt, width=4.5pt]}},  %
}%

\begin{tikzpicture}[cd]
  \node[dp, minimum width=1.7cm, minimum height=1.3cm] (Vl) at (0,0) {};
  \node[box name] at ([yshift=-3.4mm]Vl.north) {Node $v$};
  \node[dp, minimum width=1.7cm, minimum height=1.3cm] (Wl) at (4.6,0) {};
  \node[box name] at ([yshift=-3.4mm]Wl.north) {Node $v'$};
  \node[dp, minimum width=1.7cm, minimum height=1.3cm] (E) at (4.6,-1.9) {};
  \node[box name] (EN) at ([yshift=-3.4mm]E.north) {$\mathsf{eval}_P$};
  \node[box law, anchor=north] at ([yshift=-1.4mm]EN.south) {$\bar q \preceq_P q^{\mathrm{op}}$};
  \coordinate (laneQ) at (1.15,0);
  \coordinate (cmpL) at (2.3,0);       %

  \coordinate (qL) at (Vl.east);
  \node[cmp] (nP) at (cmpL) {$\preceq$};
  \coordinate (pL) at (Wl.west |- nP);
  \draw[Rwire] (qL) -- (nP.west);
  \draw[Fwire] (nP.east) -- (pL);
  \node[R name, anchor=south west] at ([xshift=1.2mm, yshift=0.6mm]qL) {$q \in P$};
  \node[F name, anchor=south east] at ([xshift=-1.2mm, yshift=0.6mm]pL) {$p \in P$};

  \coordinate (bqL) at ($(E.north west)!0.27!(E.south west)$);
  \node[cmp] (nB) at (cmpL |- bqL) {$\preceq$};
  \draw[Rwire] (qL) -- (laneQ |- qL) |- (nB.west);
  \draw[Fwire] (nB.east) -- (bqL);
  \node[F name, anchor=south east] at ([xshift=-1.2mm, yshift=0.6mm]bqL) {$\bar q \in P$};

  \coordinate (tqL) at ($(E.north west)!0.73!(E.south west)$);
  \draw[Fwire] ([xshift=-23mm]tqL) -- (tqL);
  \node[F name, anchor=east] at ([xshift=-23.6mm]tqL) {new port $q^{\mathrm{op}} \in P^{\mathrm{op}}$};

  \node[dp, minimum width=1.7cm, minimum height=1.3cm] (Wr) at (8.6,-1.9) {};
  \node[box name] at ([yshift=-3.4mm]Wr.north) {Node $v'$};
  \node[dp, minimum width=1.7cm, minimum height=1.3cm] (Vr) at (13.2,-1.9) {};
  \node[box name] at ([yshift=-3.4mm]Vr.north) {Node $v$};
  \node[dp, minimum width=1.7cm, minimum height=1.3cm] (C) at (8.6,0) {};
  \node[box name] (CN) at ([yshift=-3.4mm]C.north) {$\mathsf{coeval}_P$};
  \node[box law, anchor=north] at ([yshift=-1.4mm]CN.south) {$p^{\mathrm{op}} \preceq_P \bar p$};
  \coordinate (laneP) at (12.05,0);
  \coordinate (cmpR) at (10.9,0);      %

  \coordinate (qR) at (Wr.east);
  \node[cmp] (nQ) at (cmpR |- qR) {$\preceq$};
  \coordinate (pR) at (Vr.west |- nQ);
  \draw[Rwire] (qR) -- (nQ.west);
  \draw[Fwire] (nQ.east) -- (pR);
  \node[R name, anchor=south west] at ([xshift=1.2mm, yshift=0.6mm]qR) {$q \in P$};
  \node[F name, anchor=north east] at ([xshift=-1.2mm, yshift=-0.8mm]pR) {$p \in P$};

  \coordinate (bpR) at ($(C.north east)!0.73!(C.south east)$);
  \node[cmp] (nC) at (cmpR |- bpR) {$\preceq$};
  \draw[Rwire] (bpR) -- (nC.west);
  \draw[Fwire] (nC.east) -| (laneP |- pR) -- (pR);
  \node[R name, anchor=south west] at ([xshift=1.2mm, yshift=0.6mm]bpR) {$\bar p \in P$};

  \coordinate (tpR) at ($(C.north east)!0.27!(C.south east)$);
  \draw[Rwire] (tpR) -- ([xshift=23mm]tpR);
  \node[R name, anchor=west] at ([xshift=23.6mm]tpR) {new port $p^{\mathrm{op}} \in P^{\mathrm{op}}$};
\end{tikzpicture}

%% file: sections/appendix-strategies.tex
\section{Auxiliary strategies of the methods of computation}
\label{sec:computation-strategies}

The main text states every result for a given auxiliary strategy, and a result that needs more assumes a property of the auxiliary strategy, such as taking the least system-level resource.
This appendix says which auxiliary strategy each method of computation picks.
It also holds the statements that are strongly related to the Pareto picks and to the least pick, the auxiliary strategies that the method built on the query $\fixfunminres$ picks when the query is posed at all the ports.

\subsection{Methods that evaluate an auxiliary strategy and methods that construct one}

The methods of computation of the paper are of two kinds.
A method of the first kind evaluates a given auxiliary strategy.
It receives the auxiliary strategy together with the diagram and the requirement, and it reads the valuation that the auxiliary strategy takes at each action profile that it visits.
The enumeration of \cref{prop:enumeration}, the test of \cref{lem:strategy-class-test} under some and under every auxiliary strategy of a class, the improving deviations of \cref{cor:ranking-dynamics}, and the restrictions and compositions of equilibria of \cref{sec:restriction-composition-equilibria} are of this kind.
They apply to every auxiliary strategy, whether or not it is plausible for the co-design game.
A method of the second kind constructs an auxiliary strategy.
It chooses the valuation at each action profile as a part of an optimization, so its result is the game of the auxiliary strategy that it picks.
A query over the action profiles, as in \cref{rem:optimal-designs-query}, returns the attainable system-level resources of each action profile and chooses no valuation.
Where these resources have a least element, an auxiliary strategy that takes the least system-level resource as defined before \cref{lem:least-resource-query} selects it.
By \cref{rem:optimal-designs-query} and part (i) of \cref{lem:least-resource-query}, the implementations of the optima of the query are the action profiles whose selected resource under such an auxiliary strategy is minimal, and part (ii) of the lemma shows that they are the best designs of the resource criterion under this auxiliary strategy.
The method built on the query $\fixfunminres$ posed at all the ports picks a Pareto pick, as the next subsection shows, and the construction of \cref{lem:least-pick-sized} picks the least pick one node at a time.
The auxiliary strategy that such a method picks need not be plausible for the co-design game, as the suppliers of the \glsuav show in \cref{sec:auxiliary-player}.
The result of the method is then the co-design game of the situation only when the parties agree on that auxiliary strategy.

The enumeration of \cref{prop:enumeration} evaluates the game of one auxiliary strategy.
An action profile can also be tested under all the auxiliary strategies of a class at once, without enumerating them, when the class lets the auxiliary strategy choose its valuation at each action profile independently of its choices at the other action profiles.

\begin{lemma}[Testing an action profile under a class of auxiliary strategies]
  \label{lem:strategy-class-test}
  Let $\dprb$ be an environment requirement of $\diagramD$, and let a nonempty set $\strategyClassSetOf{\actionProfile} \subseteq \portValSetOf{\actionProfile, \dprb}$ of valuations be given for every action profile $\actionProfile$ that satisfies $\dprb$.
  Say that an auxiliary strategy $\auxStrategy$ \emph{chooses from these sets} when $\auxStrategy(\actionProfile, \dprb) \in \strategyClassSetOf{\actionProfile}$ for every action profile $\actionProfile$ that satisfies $\dprb$.
  Let $\actionProfile = \tupWithIndex{\impOf{\playerBeta}}{\playerBeta \in \PlayersN}$ satisfy $\dprb$.
  For a player $\playerAlpha$, a valuation $\portVals \in \strategyClassSetOf{\actionProfile}$, and an action profile $\actionProfile' = \tup{\impOf{\playerAlpha}', \actionProfileOf{-\playerAlpha}}$ with $\impOf{\playerAlpha}' \neq \impOf{\playerAlpha}$ that satisfies $\dprb$, say that a valuation $\portVals' \in \strategyClassSetOf{\actionProfile'}$ \emph{improves on $\portVals$ for $\playerAlpha$} when $\portVal{\interestPortsOf{\playerAlpha}} \posetlt \portVal{\interestPortsOf{\playerAlpha}}'$ in $\outcomeSpaceOf{\playerAlpha}$.
  \begin{enumerate}
    \item The action profile $\actionProfile$ is a Nash equilibrium of $\designGameOf{\diagramD}{\dprb}{\auxStrategy}$ for some auxiliary strategy $\auxStrategy$ that chooses from these sets if and only if there exists $\portVals \in \strategyClassSetOf{\actionProfile}$ such that, for every such player $\playerAlpha$ and action profile $\actionProfile'$, some valuation of $\strategyClassSetOf{\actionProfile'}$ does not improve on $\portVals$ for $\playerAlpha$.
    \item The action profile $\actionProfile$ is a Nash equilibrium of $\designGameOf{\diagramD}{\dprb}{\auxStrategy}$ for every auxiliary strategy $\auxStrategy$ that chooses from these sets if and only if, for every $\portVals \in \strategyClassSetOf{\actionProfile}$ and every such player $\playerAlpha$ and action profile $\actionProfile'$, no valuation of $\strategyClassSetOf{\actionProfile'}$ improves on $\portVals$ for $\playerAlpha$.
  \end{enumerate}
\end{lemma}

\seeproof{lem:strategy-class-test}
In words, the lemma compares the valuations of the set at the action profile with the valuations of the sets at the action profiles that a single player reaches from it, and it never lists the auxiliary strategies.
With finite sets, the auxiliary strategies that choose from them, counted by their valuations at the action profiles that satisfy $\dprb$, are as many as the product of the numbers of the elements of the sets.
This product grows exponentially with the number of the action profiles at which the set has several elements.
With $\strategyClassSetOf{\actionProfile} = \portValSetOf{\actionProfile, \dprb}$ at every action profile, the auxiliary strategies that choose from the sets are all the auxiliary strategies, and the Pareto auxiliary strategies of \cref{def:pareto-strategy} below form a class of this kind when a Pareto pick exists at every action profile that satisfies $\dprb$.
The auxiliary strategies $\auxStrategyShare{\lambda}$ of \cref{ex:drone-bid-spectrum}, which share one $\lambda$ across all the action profiles, form no class of this kind, because the share that such an auxiliary strategy takes at one action profile fixes the share at every other action profile.
An action profile that does not satisfy $\dprb$ is an equilibrium under every auxiliary strategy or under none, because by \cref{rem:feasible-and-infeasible-equilibria} it is an equilibrium exactly when no player makes it satisfy $\dprb$ alone.
The auxiliary strategy of part (i) takes the chosen valuation at $\actionProfile$ and, at each action profile that a single player reaches from $\actionProfile$, a valuation that gives this player no strict gain.
The auxiliary strategy is built for the action profile, and it need not be plausible, as the auxiliary strategy after \cref{lem:hardness} that makes every action profile of its co-design games an equilibrium shows.

The three notions of \cref{def:equilibrium-quantifiers} differ in the cost of testing an action profile $\actionProfile$ that satisfies $\dprb$.
Each test compares $\actionProfile$ with the action profiles that a single player reaches from $\actionProfile$ and that satisfy $\dprb$, because a deviation to an action profile that violates $\dprb$ gives the deviating player the outcome $\inffeas$.
Under a given auxiliary strategy, the test compares the outcome of the deviating player at each such action profile with its outcome at $\actionProfile$, so it needs one comparison per action profile.
Each such action profile arises from one player and one action of that player, so an auxiliary strategy can choose its valuation at each of these action profiles independently of the others.
Under some and under every auxiliary strategy, \cref{lem:strategy-class-test} with $\strategyClassSetOf{\actionProfile'} = \portValSetOf{\actionProfile', \dprb}$ for every action profile $\actionProfile'$ therefore gives the two tests as comparisons of valuations.
When the sets of valuations are finite, each of these two tests needs at most $\cardOf{\portValSetOf{\actionProfile, \dprb}} \cdot \sum_{\actionProfile'} \cardOf{\portValSetOf{\actionProfile', \dprb}}$ comparisons, where the sum runs over the action profiles $\actionProfile'$ that a single player reaches from $\actionProfile$ and that satisfy $\dprb$.
The test under some auxiliary strategy stops at the first valuation of $\portValSetOf{\actionProfile, \dprb}$ that passes.
When $\actionProfile$ passes the test under every auxiliary strategy, this test has compared each valuation of $\portValSetOf{\actionProfile, \dprb}$ with every valuation of $\portValSetOf{\actionProfile', \dprb}$ for every action profile $\actionProfile'$ of the sum.
Each action profile that passes the test under some auxiliary strategy has an auxiliary strategy of its own, so these action profiles are the equilibria of one game only when one auxiliary strategy serves them all.
A family of auxiliary strategies with one parameter for all the action profiles, such as the auxiliary strategies $\auxStrategyShare{\lambda}$, ties the valuations at all the action profiles together.
A test under some member of such a family therefore looks for one value of the parameter that serves $\actionProfile$ and every deviation from it at once, as the threshold $\lambda \leq 1/2$ of \cref{ex:drone-bid-rules} shows.
An equilibrium under some member is an equilibrium under some auxiliary strategy.
{}

\subsection{Pareto picks and the query at all the ports}

An auxiliary strategy must select one valuation, and an interest in every port in the direction of the query does not select one.
Under that interest, two minimal points of a \glsdp are incomparable, because the point that provides more also requires more.
The next definition compares the resources first and keeps the valuations that no other valuation improves.

\begin{definition}[Pareto picks]
  \label{def:pareto-pick}
  Let $\actionProfile$ be an action profile and $\dprb$ an environment requirement with $\portValSetOf{\actionProfile, \dprb} \neq \emptySet$.
  For two valuations $\portVals$ and $\portVals'$ of $\portValSetOf{\actionProfile, \dprb}$, the valuation $\portVals'$ is \emph{strictly better} than $\portVals$, written $\portVals \valuationLt \portVals'$, when one of the following holds:
  \begin{itemize}[nosep]
    \item $\portVal{\PortsPOfResAll}' \posetlt \portVal{\PortsPOfResAll}$;
    \item $\portVal{\PortsPOfResAll}' = \portVal{\PortsPOfResAll}$ and $\portVal{\PortsPOfFunAll} \posetlt \portVal{\PortsPOfFunAll}'$,
  \end{itemize}
  where $\poselx \posetlt \posely$ means that $\poselx \posetleq \posely$ and $\poselx \neq \posely$.
  We write $\portVals \valuationLeq \portVals'$, and say that $\portVals$ \emph{lies below} $\portVals'$, when $\portVals \valuationLt \portVals'$ or $\portVals = \portVals'$.
  A \emph{Pareto pick} at $\tup{\actionProfile, \dprb}$ is a valuation $\portVals \in \portValSetOf{\actionProfile, \dprb}$ such that no valuation of $\portValSetOf{\actionProfile, \dprb}$ is strictly better than $\portVals$.
  The Pareto picks at $\tup{\actionProfile, \dprb}$ form the set $\paretoPicksOf{\actionProfile, \dprb}$.
\end{definition}

In words, a valuation is strictly better than another when it requires at most as much at every resource port and less at one of them.
When the two valuations require the same at every resource port, the better one provides at least as much at every functionality port and more at one of them.
The order compares the resources of all the ports together, the internal ones included, and the functionalities only between valuations with the same resources.
A Pareto pick is a valuation that no other valuation of the same action profile and requirement improves in this order.
Equivalently, a valuation $\portVals \in \portValSetOf{\actionProfile, \dprb}$ is a Pareto pick exactly when its resources $\portVal{\PortsPOfResAll}$ are minimal among the resources of the valuations of $\portValSetOf{\actionProfile, \dprb}$, and its functionalities $\portVal{\PortsPOfFunAll}$ are maximal among the functionalities of the valuations of $\portValSetOf{\actionProfile, \dprb}$ with the resources $\portVal{\PortsPOfResAll}$.

A method built on the query $\fixfunminres$ of \cref{mdpi-queries}, posed at all the ports at once, computes a Pareto pick in two steps.
At a fixed action profile $\actionProfile$ and requirement $\dprb$, the first step takes a minimal element of the tuples $\portVal{\PortsPOfResAll}$ of the resources of all the ports, over the valuations $\portVals \in \portValSetOf{\actionProfile, \dprb}$.
The second step takes a maximal element of the tuples $\portVal{\PortsPOfFunAll}$ of the functionalities of all the ports, over the valuations of $\portValSetOf{\actionProfile, \dprb}$ with the resources of the first step.
The second step is the query of \cref{mdpi-queries} that fixes the resource ports and optimizes the functionality ports.
Every port is a resource port or a functionality port, so the resources of the first step and the functionalities of the second step determine one valuation.
This valuation is a Pareto pick, because a strictly better valuation would have smaller resources, against the first step, or the same resources and larger functionalities, against the second step.
Conversely, every Pareto pick is the result of the two steps for some choice in each step, by the characterization above.
Each step needs a minimal or a maximal element, which \cref{lem:pareto-pick-existence} below provides under its assumptions.
The first step can have several minimal tuples of resources, which are incomparable, and the second step can have several maximal tuples of functionalities for one choice in the first step.
The method settles such ties by a fixed rule, such as an order of the candidates.
Every rule gives a Pareto auxiliary strategy in the sense of \cref{def:pareto-strategy} below, because an auxiliary strategy chooses its valuation at each action profile and environment requirement independently of its other choices.
The two steps compare the resources first and the functionalities second, which is the order of \cref{def:pareto-pick}.
An auxiliary player that takes a Pareto pick thus acts as a designer who minimizes the resources of the diagram once the players have acted.
\Cref{sec:strategies-orders} names other orders that a method can use.

A Pareto pick asks for minimal resources and maximal functionalities, and the next remark treats the special case in which the resources have a least element and the functionalities with these resources a greatest one.

\begin{remark}[The least pick]
  \label{rem:least-pick}
  Let $\actionProfile$ be an action profile and $\dprb$ an environment requirement with $\portValSetOf{\actionProfile, \dprb} \neq \emptySet$.
  The \emph{least pick} at $\tup{\actionProfile, \dprb}$ is the valuation $\portVals^\star \in \portValSetOf{\actionProfile, \dprb}$ such that $\portVals \valuationLeq \portVals^\star$ for every $\portVals \in \portValSetOf{\actionProfile, \dprb}$, when such a valuation exists, and we write $\auxStrategyLeast(\actionProfile, \dprb)$ for it.
  A valuation $\portVals^\star \in \portValSetOf{\actionProfile, \dprb}$ is the least pick exactly when it has the following two properties, because the order of \cref{def:pareto-pick} compares the resources first and the functionalities only between valuations with the same resources, and every port is a resource port or a functionality port:
  \begin{itemize}[nosep]
    \item $\portVal{\PortsPOfResAll}^\star \posetleq \portVal{\PortsPOfResAll}$ for every $\portVals \in \portValSetOf{\actionProfile, \dprb}$;
    \item $\portVal{\PortsPOfFunAll} \posetleq \portVal{\PortsPOfFunAll}^\star$ for every $\portVals \in \portValSetOf{\actionProfile, \dprb}$ with $\portVal{\PortsPOfResAll} = \portVal{\PortsPOfResAll}^\star$.
  \end{itemize}
  The least pick thus has the least resources at all the resource ports and the greatest functionalities among the valuations with these resources.
  The name of the least pick refers to its resources.
  The two properties determine the values at all the ports, so the least pick is unique when it exists.
  The least pick is then the only Pareto pick at $\tup{\actionProfile, \dprb}$, because the two properties exclude a strictly better valuation, which would have smaller resources or the same resources and greater functionalities, and every other valuation lies strictly below the least pick.
  Conversely, when every valuation of $\portValSetOf{\actionProfile, \dprb}$ lies below a Pareto pick and the Pareto pick at $\tup{\actionProfile, \dprb}$ is unique, every valuation lies below this Pareto pick, which is therefore the least pick.
  The results that need a least element assume that the least pick exists, and \cref{lem:least-pick-dpi,lem:least-pick-sized} below give cases in which it exists.
\end{remark}

An auxiliary strategy that takes a Pareto pick wherever it is defined models an auxiliary player who leaves no improvement unused.

\begin{definition}[Pareto auxiliary strategies]
  \label{def:pareto-strategy}
  Let $\dprb$ be an environment requirement of $\diagramD$.
  An auxiliary strategy $\auxStrategy$ is a \emph{Pareto auxiliary strategy for $\dprb$} when $\auxStrategy(\actionProfile, \dprb) \in \paretoPicksOf{\actionProfile, \dprb}$ for every action profile $\actionProfile$ with $\portValSetOf{\actionProfile, \dprb} \neq \emptySet$.
  A \emph{Pareto auxiliary strategy} is an auxiliary strategy that is a Pareto auxiliary strategy for every environment requirement.
\end{definition}

An auxiliary strategy chooses its valuation at each action profile and environment requirement independently of its other choices, so a Pareto auxiliary strategy for $\dprb$ exists exactly when a Pareto pick exists at every action profile that satisfies $\dprb$.
The game of \cref{sec:equilibria} depends on an auxiliary strategy only through its valuations at the requirement $\dprb$ and the action profiles that satisfy $\dprb$, so the paper counts two Pareto auxiliary strategies for $\dprb$ as one when they take the same valuation at every action profile that satisfies $\dprb$.
When the least pick exists at every such action profile, every Pareto auxiliary strategy for $\dprb$ takes the least pick there, by \cref{rem:least-pick}.
When the least pick exists at every action profile $\actionProfile$ and environment requirement $\dprb$ with $\portValSetOf{\actionProfile, \dprb} \neq \emptySet$, the map $\auxStrategyLeast$ is an auxiliary strategy, and it is the only Pareto auxiliary strategy.
An action profile is an equilibrium under some Pareto auxiliary strategy for $\dprb$, or under every Pareto auxiliary strategy for $\dprb$, in the sense of \cref{def:equilibrium-quantifiers} with the auxiliary strategies restricted to the Pareto auxiliary strategies for $\dprb$.
When a Pareto pick exists at every action profile that satisfies $\dprb$, a Pareto auxiliary strategy for $\dprb$ chooses one of the Pareto picks at each such action profile, independently of the other action profiles.
The test of \cref{lem:strategy-class-test} therefore decides both notions one action profile at a time.

\subsection{Existence of Pareto picks and the catalogs}

The next result gives conditions under which Pareto picks exist.

\begin{lemma}[Existence of Pareto picks]
  \label{lem:pareto-pick-existence}
  Let $\actionProfile$ be an action profile and $\dprb$ an environment requirement with $\portValSetOf{\actionProfile, \dprb} \neq \emptySet$.
  \begin{enumerate}
    \item Assume that a finite set $T \subseteq \portValSetOf{\actionProfile, \dprb}$ has, for every valuation $\portVals \in \portValSetOf{\actionProfile, \dprb}$, an element $\portVals'$ with $\portVals \valuationLeq \portVals'$.
    Then a Pareto pick exists at $\tup{\actionProfile, \dprb}$, every Pareto pick lies in $T$, and every valuation of $\portValSetOf{\actionProfile, \dprb}$ lies below a Pareto pick.
    \item Assume that, for every node $\nodev \in \NodesV$, the \glsdp $\realize_\nodev(\impOf{\nodev})$ is the upper closure of a finite set $S_\nodev$ of points.
    Then the valuations of $\portValSetOf{\actionProfile, \dprb}$ that give the ports of each node $\nodev$ the values of a point of $S_\nodev$ form a set $T$ as in part (i).
  \end{enumerate}
\end{lemma}

\seeproof{lem:pareto-pick-existence}
The proof of part (i) uses only that $\valuationLeq$ is a partial order on $\portValSetOf{\actionProfile, \dprb}$, so part (i) holds for every partial order on these valuations, with its maximal elements in place of the Pareto picks.
Part (ii) covers every diagram whose implementations have finitely many operating points, such as the catalogs of the \glsuav in \cref{sec:games-from-diagrams}.
Part (i) also covers nodes with infinitely many minimal points, such as the battery of stage 3, whose pack can store any energy.
At every action profile of stage 3, every valuation lies below the least pick that \cref{lem:least-pick-sized} below constructs, so the set $T$ that holds this least pick alone meets the assumption of part (i).
A Pareto pick need not exist when a realization has no minimal elements.
Let a node with one implementation realize the resources $\realelx > 1$ of the example after \cref{antichains} at a resource port that lies on no edge and is not exposed.
Lowering that resource gives a strictly better valuation, so no valuation of an action profile is a Pareto pick, and no Pareto auxiliary strategy exists for a requirement that the action profile satisfies.
The game of such a requirement then uses an auxiliary strategy of \cref{def:aux-strategy} that is not a Pareto auxiliary strategy, which the main text allows.

\begin{remark}[Pareto picks serve the demand]
  \label{rem:least-pick-demand}
  A Pareto pick leaves at each edge and at the requirement as much slack as the other values of the valuation allow.
  Let $\portVals$ be a Pareto pick at $\tup{\actionProfile, \dprb}$.
  No valuation of $\portValSetOf{\actionProfile, \dprb}$ has a smaller value than $\portVals$ at one resource port and the values of $\portVals$ at the other resource ports.
  No valuation of $\portValSetOf{\actionProfile, \dprb}$ has a larger value than $\portVals$ at one functionality port, the values of $\portVals$ at the other functionality ports and the resources of $\portVals$.
  The value at the resource end of an edge is thus as low, and the value at its functionality end as high, as the other values of the valuation allow, and the same holds at the exposed ports against the requirement.
  Consequently, a player who is interested in a resource port in the direction of more resource, or in a functionality port in the direction of less functionality, can receive under every Pareto auxiliary strategy a worse outcome than under another auxiliary strategy at the same action profile.

\end{remark}

The battery supplier of \cref{ex:drone-least-pick} maximizes its price, a resource.
At the cheapest \glsuav, it receives less under payment at cost than under the full budget.
Payment at cost is the only Pareto auxiliary strategy for the customer of stage 4.

When every implementation of every node has one operating point, the catalog of a node lists the operating points of its implementations.
The Pareto pick is then unique and takes the values that the catalogs list, as the next lemma shows.

\begin{lemma}[Pareto pick with one operating point]
  \label{lem:least-pick-dpi}
  Assume that every node of $\diagramD$ has one operating point per implementation, that is, there are maps $\prov_\nodev$ and $\req_\nodev$ as in \cref{def:implementation-prov-req} with
  \begin{equation*}
    \realize_\nodev(\impi) = \upperOf{\tup{\prov_\nodev(\impi), \req_\nodev(\impi)}}
  \end{equation*}
  for every $\nodev \in \NodesV$ and every $\impi \in \impSetOf{\nodev}$.
  Then the Pareto pick at every action profile $\actionProfile$ and environment requirement $\dprb$ with $\portValSetOf{\actionProfile, \dprb} \neq \emptySet$ is unique, and it gives each functionality port $\tup{\nodev, k}$ the value $\projOf{k}(\prov_\nodev(\impOf{\nodev}))$ and each resource port $\tup{\nodev, l}$ the value $\projOf{l}(\req_\nodev(\impOf{\nodev}))$.
  This Pareto pick is the least pick at $\tup{\actionProfile, \dprb}$.
\end{lemma}

\seeproof{lem:least-pick-dpi}
By the lemma, the auxiliary strategy that takes the single operating point of the implementation at every node takes the least pick.
Under the assumption of \cref{lem:least-pick-dpi}, the map $\auxStrategyLeast$ is the only Pareto auxiliary strategy.
The least pick then does not depend on the requirement, and every port takes the value that the catalog of its node lists.
A Pareto auxiliary strategy then matters only through whether a valuation exists, and so does the auxiliary strategy that takes the single operating point of the implementation at every node.
The Pareto picks go beyond the catalog at a node whose implementation realizes a \glsdp with several minimal points.
An adder provides amounts $\bar c_1, \dots, \bar c_k$ and requires a total $c \posetgeq \bar c_1 + \dots + \bar c_k$.
When edges connect the prices $c_1, \dots, c_k$ of nodes with one operating point per implementation to these amounts, the least pick pays exactly the prices and sets the total to $c_1 + \dots + c_k$.
A sum of prices thereby becomes a port of the diagram, so the requirement and the interest of a player can bound or rank it.
Stage 3 of the \glsuav adds such an adder and a battery whose pack the least pick sizes.

\subsection{Other orders}
\label{sec:strategies-orders}

The order of \cref{def:pareto-pick} compares the resources of all the ports first and the functionalities second.
A Pareto pick minimizes the resources of all the ports together, the internal ones included, so it serves the demand that the edges and the requirement bring, as \cref{rem:least-pick-demand} states.
A method of computation that takes the minimal or the maximal valuations of some order returns action profiles that are equilibria under specific auxiliary strategies, namely the auxiliary strategies that take these valuations.
Another order selects other auxiliary strategies.

An auxiliary strategy $\auxStrategyShare{\lambda}$ of the spectrum of \cref{ex:drone-bid-spectrum} pays the surplus through the price of a supplier and through its amount at the bid.
At an action profile of stage 4 with a surplus and for $\lambda > 0$, its valuation is no Pareto pick of \cref{def:pareto-pick}.
The only Pareto pick at the action profile is the valuation of payment at cost, by \cref{lem:least-pick-sized}, and the valuation of $\auxStrategyShare{\lambda}$ has a larger total cost.
The auxiliary strategies of the spectrum are thus auxiliary strategies of \cref{def:aux-strategy} that the order of \cref{def:pareto-pick} does not produce, which is one reason why the main text allows every auxiliary strategy.

One alternative takes the Pareto optimality in the product order of all the ports, in which a valuation is better when each of its functionalities is at least as large and each of its resources at most as large.
A second alternative takes the least system-level resource first, then the greatest system-level functionality, and only then the least internal resources.
A third alternative minimizes only the resource ports that lie on an edge to a node with several minimal points.
The second and the third alternative change \cref{lem:least-pick-query,prop:mirrored-port-pareto}.
{}
The exposed functionalities of the \glsuav come from nodes with one operating point per implementation, so the \glsuav without the blend does not tell the order of the paper apart from the second and the third alternative.
{}

\subsection{Several Pareto picks and the blend}

\begin{remark}[Menus with several Pareto picks]
  \label{rem:menus-without-least-pick}
  The least pick need not exist, and an action profile and an environment requirement can then have several Pareto picks.
  First, an implementation may offer two operating points that serve the same demand at incomparable resources.
  Second, a requirement with several tiers may accept two valuations of one action profile whose resources are incomparable, each meeting another tier.
  In either case, both valuations can be Pareto picks, and the value of a port in which a player is interested depends on the Pareto pick that the auxiliary strategy takes.
  \Cref{sec:auxiliary-player} says how the parties choose the auxiliary strategy.
\end{remark}

The blend of \cref{ex:drone-blend} is an example of the first case.
With every consistent design feasible, each of the six action profiles with the blend has three Pareto picks.
\Cref{ex:drone-blend-pareto-strategies} counts the Pareto auxiliary strategies of the requirement that accepts every design and their four sets of equilibria.
The count concerns the order of \cref{def:pareto-pick}.
At one action profile, the battery supplier earns \SI{4}{\priceUnit} under the Pareto auxiliary strategy that takes the lightest blend and \SI{2}{\priceUnit} under the one that takes the cheapest blend.
The share of dense cells is thus a choice that no player makes, although it decides the outcome of a player.
The paper leaves this choice to the parties, who agree on an auxiliary strategy before the players act, as \cref{sec:auxiliary-player} describes.
The Pareto pick is unique in a diagram that is sized by the demand, by \cref{lem:least-pick-sized}.
Conditions under which it is unique in other diagrams, such as those with a node that offers several minimal resources for one demand, are future work.
Giving the share to the battery supplier as one more action removes the menu from the node.
A general rule that says which choices of a menu belong to which player is open.
A requirement with several tiers raises the same question at the system level, where the choice of the tier may belong to the environment, as \cref{sec:discussion-environment-decisions} discusses.

\subsection{Diagrams sized by the demand}

The construction of this subsection is a method that constructs an auxiliary strategy.
It computes one valuation at each action profile, one node at a time, from the implementation of the node and the demand that the edges bring to it, and this valuation is the least pick.
With no demanded port at any node, the construction takes the single operating point of the implementation at every node, which is the case of \cref{lem:least-pick-dpi}.
The pack and the bid of the \glsuav show the construction.
The battery stores exactly the energy that the airframe demands, and the bid pays exactly the prices, which is payment at cost in \cref{ex:drone-least-pick}.
An action profile can admit many valuations, and the construction determines one of them, which need not be plausible for the co-design game, as the spectrum of \cref{ex:drone-bid-spectrum} shows.
The tender of \cref{ex:tender-scale} has its least pick by this construction, and part (iii) of \cref{lem:least-pick-sized} gives the check of no spillover in stage 6 of the \glsuav.

The adder and the battery of stage 3 share a structure under which, with catalogs at the other nodes and the conditions of the next definition, the least pick exists and is found one node at a time.
Each of their implementations has a least resource for every functionality that the edges demand of it, and a larger demand needs a strictly larger resource.

\begin{definition}[Diagrams sized by the demand]
  \label{def:sized-diagram}
  A node $\nodev$ of $\diagramD$ is \emph{sized by the demand} at a set $\demandedOf{\nodev} \subseteq \setWithArg{\tup{\nodev, k}}{k \in \indexUntil{n_\nodev}}$ of its functionality ports, its \emph{demanded ports}, when every implementation $\impi \in \impSetOf{\nodev}$ has a tuple $g_\nodev(\impi)$ of values of the other functionality ports of $\nodev$, a lower set $L_\nodev(\impi)$ of the product of the \glsplposet of the demanded ports, and a map $h_{\nodev, \impi} \colon L_\nodev(\impi) \mapArr \resPosetRof{\nodev}$ with the following two properties.
  First, $\realize_\nodev(\impi)$ is the set of the pairs of a functionality and a resource $\tup{\poselxF, \poselxR} \in \funPosetFof{\nodev} \setproduct \resPosetRof{\nodev}$ whose tuple $d$ of values at the demanded ports lies in $L_\nodev(\impi)$, whose values at the other functionality ports are at most those of $g_\nodev(\impi)$, and whose resource satisfies $h_{\nodev, \impi}(d) \posetleq \poselxR$.
  Second, $h_{\nodev, \impi}$ is strictly monotone, that is, $d \posetleq d'$ in $L_\nodev(\impi)$ implies $h_{\nodev, \impi}(d) \posetleq h_{\nodev, \impi}(d')$, with equality only when $d = d'$.
  The diagram $\diagramD$ is \emph{sized by the demand} when every node is sized by the demand at some set of demanded ports, every demanded port ends exactly one edge and is not exposed, and the nodes can be listed so that every edge that ends at a demanded port of a node starts at a node listed earlier.
\end{definition}

In words, an implementation of such a node provides its other functionalities as a catalog does, serves every demand of $L_\nodev(\impi)$ at its demanded ports, and requires at least the resource $h_{\nodev, \impi}(d)$ for the demand $d$.
The set $\realize_\nodev(\impi)$ is a \glsdp, because $L_\nodev(\impi)$ is a lower set and $h_{\nodev, \impi}$ is monotone.
A node whose implementations have one operating point each is sized by the demand at the empty set of ports, with the tuple $g_\nodev(\impi) = \prov_\nodev(\impi)$, the lower set that holds the empty tuple, and the map that sends the empty tuple to $\req_\nodev(\impi)$.
The adder is sized by the demand at its amounts, with the sum as its map, and the battery of stage 3 at the energy of its pack, with the mass and the price of the pack that stores exactly that energy.
A node that offers several minimal resources for one demand is not sized by the demand.
The list of the nodes excludes a loop whose edges all end at demanded ports.
The list allows a loop through a port that is not demanded, such as the loop of the energy and the pack mass of the \glsuav, which closes at the bay of the airframe, a value of a catalog.

\begin{lemma}[Least pick of a diagram sized by the demand]
  \label{lem:least-pick-sized}
  Let $\diagramD$ be sized by the demand, and let $\actionProfile$ be an action profile and $\dprb$ an environment requirement with $\portValSetOf{\actionProfile, \dprb} \neq \emptySet$.
  Let $\portVals^\star$ be the valuation that is defined node by node, in the order of the list of \cref{def:sized-diagram}, as follows.
  At a node $\nodev$ with the implementation $\impOf{\nodev}$, each demanded port takes the value of $\portVals^\star$ at the resource port at which its edge starts, the other functionality ports take the values of $g_\nodev(\impOf{\nodev})$, and the resource ports take the values of $h_{\nodev, \impOf{\nodev}}(d)$, where $d$ is the tuple of the values at the demanded ports.
  \begin{enumerate}
    \item The valuation $\portVals^\star$ is well defined, it is the least pick at $\tup{\actionProfile, \dprb}$, and it is the only Pareto pick there.
    \item The valuation $\portVals^\star$ is the least pick at $\tup{\actionProfile, \dprb'}$ for every environment requirement $\dprb'$ with $\portValSetOf{\actionProfile, \dprb'} \neq \emptySet$.
    \item Let $\actionProfile'$ be an action profile with $\portValSetOf{\actionProfile', \dprb} \neq \emptySet$ that gives every node outside a set $U$ of nodes the implementation that $\actionProfile$ gives it.
    Let $T$ be the least set of nodes outside $U$ such that a node outside $U$ belongs to $T$ whenever one of its demanded ports ends an edge that starts at a resource port of a node of $U$ at which the least picks of $\actionProfile$ and $\actionProfile'$ differ, or at a resource port of a node of $T$.
    Then the least picks of $\actionProfile$ and $\actionProfile'$ agree at every port of every node outside $U \cup T$.
  \end{enumerate}
\end{lemma}

\seeproof{lem:least-pick-sized}
In words, the auxiliary player of such a diagram takes the functionalities that the catalogs list, gives each demanded port exactly the demand that its edge brings, and takes the least resource that serves this demand, as when it pays exactly the prices and sizes the pack to the airframe.
By part (i), the least pick exists at every action profile $\actionProfile$ and environment requirement $\dprb$ with $\portValSetOf{\actionProfile, \dprb} \neq \emptySet$, so the map $\auxStrategyLeast$ is an auxiliary strategy and the only Pareto auxiliary strategy.
The pick is found one node at a time, from the implementation of the node and the demand that reaches it.
By part (ii), the pick of an action profile is the same under every requirement that one of its admitted valuations meets.
By part (iii), a change of the implementations of some nodes moves the pick at another node only through a chain of edges into demanded ports that starts at a resource port of a changed node at which the pick changes.
The condition of the lemma is sufficient for the least pick and not necessary.
A node that is sized by the demand and has no functionality port has one least resource at each implementation.
The node of \cref{rem:pareto-picks-query} below has no functionality port, and its \glsdp at the implementation $\designOption{s}$ is the upper closure of two incomparable resources, so it is not sized by the demand.
Under the requirement that accepts every price up to $1$, its least pick at $\designOption{s}$ exists and takes the price $1$ and the load $1$.
{}

\subsection{The query and the attained resources}

For an action profile $\actionProfile$ that satisfies $\dprb$, the set $\setOfResources{\actionProfile, \dprb}$ holds the attainable system-level resources of $\actionProfile$.
The system-level resource of the valuation that an auxiliary strategy takes at $\tup{\actionProfile, \dprb}$ is the selected one.
The next lemma says when each minimal attainable resource is selected by some Pareto pick and when the least pick selects it.

\begin{lemma}[Pareto picks, the least pick and the query]
  \label{lem:least-pick-query}
  \label{lem:pareto-pick-query}
  Let $\actionProfile$ satisfy $\dprb$.
  \begin{enumerate}
    \item Assume that the least pick exists at $\tup{\actionProfile, \dprb}$.
    Then $\auxStrategyLeast(\actionProfile, \dprb)_{\PortsPOfRes}$ is the least element of $\setOfResources{\actionProfile, \dprb}$.
    Moreover, $\setOfResources{\actionProfile, \dprb} \setIntersection \Min \setOfResources{\dprb} \neq \emptySet$ if and only if $\auxStrategyLeast(\actionProfile, \dprb)_{\PortsPOfRes} \in \Min \setOfResources{\dprb}$.
    \item Assume that every valuation of $\portValSetOf{\actionProfile, \dprb}$ lies below a Pareto pick, as under \cref{lem:pareto-pick-existence}.
    Then every element of $\setOfResources{\actionProfile, \dprb}$ lies above the system-level resource $\portVal{\PortsPOfRes}$ of a Pareto pick $\portVals$ at $\tup{\actionProfile, \dprb}$, and every minimal element of $\setOfResources{\actionProfile, \dprb}$ is the system-level resource of a Pareto pick.
    Moreover, $\setOfResources{\actionProfile, \dprb} \setIntersection \Min \setOfResources{\dprb} \neq \emptySet$ if and only if some Pareto pick $\portVals$ at $\tup{\actionProfile, \dprb}$ has $\portVal{\PortsPOfRes} \in \Min \setOfResources{\dprb}$.
  \end{enumerate}
\end{lemma}
{}

\seeproof{lem:least-pick-query}
By part (i), the least pick selects the least attainable resource, which is then the only minimal one, and an auxiliary strategy that takes the least pick at $\actionProfile$ takes the least system-level resource there.
The second sentence of part (i) is then the case of part (i) of \cref{lem:least-resource-query} for such an auxiliary strategy.
By part (ii), each minimal attainable resource is selected by some Pareto pick.
Part (ii) speaks of some Pareto pick, and the Pareto pick that an auxiliary strategy takes may select a resource that is not minimal, as \cref{rem:pareto-picks-query} below shows.

A Pareto pick minimizes the resources of all the ports together, so it can trade a larger system-level resource for a smaller internal one.
Let one implementation of a node run either at a low price with an internal load or at a high price without the load.
Neither operating point is better in both the price and the load, so both are Pareto picks when the requirement accepts every design, and a Pareto auxiliary strategy may then take the high price.
A player who minimizes the price then prefers a second implementation whose price lies between the two, although the first implementation attains the lowest price, so the first is the only implementation of the optimum of the query.
The equilibrium under this Pareto auxiliary strategy, which is also its only best design of the resource criterion, is therefore not the first implementation.
Under the Pareto auxiliary strategy that takes the low price, the equilibrium, the best design and the first implementation agree.
\Cref{rem:pareto-picks-query} gives the values.

\begin{remark}[A Pareto pick off the query]
  \label{rem:pareto-picks-query}
  Consider a node with no functionality port, the resource ports of an exposed price and of an internal load on no edge, and one implementation $\designOption{s}$ whose \glsdp is the upper closure of the two operating points $\tup{1, 1}$ and $\tup{2, 0}$ of the price and the load.
  Under the requirement that accepts every design, the two operating points give the two Pareto picks, and the least pick does not exist.
  The Pareto pick with the price $2$ has a system-level resource above the least element $1$ of $\setOfResources{\actionProfile, \dprb}$, so the conclusion of part (i) of \cref{lem:least-pick-query} fails for this Pareto pick.
  Let a player design the node and minimize the price, with a second implementation $\designOption{t}$ whose one operating point is $\tup{1.5, 0}$.
  The optimum of the query is the price $1$, which $\designOption{s}$ alone attains, while the game of the Pareto auxiliary strategy that takes the price $2$ at $\designOption{s}$ has $\designOption{t}$ as its only Nash equilibrium and as its only best design of the resource criterion.
  The other Pareto auxiliary strategy, which takes the price $1$ at $\designOption{s}$, takes the least system-level resource, and its only best design is $\designOption{s}$, as \cref{lem:least-resource-query} states.
\end{remark}

The results of \cref{sec:equilibria-optimal-designs} compare the equilibria with the best designs, which read the valuation that the auxiliary strategy selects, and \cref{lem:least-resource-query} needs an auxiliary strategy that takes the least system-level resource to relate the best designs of the resource criterion to the action profiles that attain a minimal element of $\setOfResources{\dprb}$.
\Cref{thm:optimal-design-equilibrium} assumes that the selected resource at its design is minimal among the attainable ones.
Part (ii) of \cref{lem:pareto-pick-query} states what holds for the Pareto picks.

\subsection{Results of the main text that use the order}

The statements of this subsection come from \crefrange{sec:games-from-diagrams}{sec:co-design-games-composition}, in this order, and each holds for the Pareto picks or for the least pick.
The main text keeps in their place the versions for an auxiliary strategy that takes the least system-level resource, or for every auxiliary strategy.
On the mirrored ports, \cref{prop:mirrored-port-pareto} says that mirroring a resource port keeps the Pareto picks, and \cref{rem:mirrored-functionality-least-pick} shows that mirroring a functionality port can change them.
On the restrictions, \cref{lem:pareto-pick-catalog} says that a Pareto pick takes the single operating point of the implementation at every node that has one, and \cref{prop:pareto-strategy-restriction} says when the restriction of a Pareto auxiliary strategy to a part of a diagram is a Pareto auxiliary strategy of the part.
\Cref{rem:order-nodes-games} of \cref{sec:structural-design-problems} compares the Pareto picks of a diagram with those of the diagram with an order node.

\input{sections/appendix-strategies-from-games}

\begin{remark}[Pareto picks at a mirrored functionality]
  \label{rem:mirrored-functionality-least-pick}
  \Cref{prop:mirrored-port-pareto} is stated for resource ports alone.
  For a mirrored functionality port $\portp$, the mirrored port $\mirrorPortOf{\portp}$ is a resource, so a Pareto pick of $\diagramD'$ lowers the value of $\mirrorPortOf{\portp}$, and with it the value of $\portp$, together with the other resources.
  The least pick of $\diagramD'$, when it exists, takes the least value of the resource $\mirrorPortOf{\portp}$, so it gives $\portp$ the least value that a valuation of $\portValSetOf{\actionProfile, \dprb}$ gives $\portp$.
  The least pick of $\diagramD$ gives $\portp$ the greatest value that the least resources support instead.
  The Pareto picks of the two diagrams can therefore differ.
  The extension of a Pareto auxiliary strategy of $\diagramD$ that part (ii) of \cref{prop:mirrored-port} gives is then the auxiliary strategy that keeps the game of $\diagramD$.
\end{remark}

\input{sections/appendix-strategies-from-equilibria}
\input{sections/appendix-strategies-from-computation}

\input{sections/appendix-strategies-from-composition}

%% file: sections/appendix-strategies-from-games.tex
The next paragraphs hold the parts of the examples and of the results of \cref{sec:games-from-diagrams} that speak of the Pareto picks and of the least pick.
In stage 3 of \cref{ex:drone-least-pick}, every valuation of an action profile lies below the valuation of payment at cost in the order of \cref{def:pareto-pick}.
The reason is that a pack that stores more weighs more and costs more, and larger amounts require a larger total cost.
This valuation is therefore the least pick, and by \cref{rem:least-pick} it is the only Pareto pick.
The diagram of stage 3 is sized by the demand in the sense of \cref{def:sized-diagram}, with the energy of the pack and the three amounts of the bid as its demanded ports, so \cref{lem:least-pick-sized} gives the same valuation.
The payload and the envelope, the exposed functionalities of the \glsuav, come from the airframe and the perception node, which have one operating point per implementation as in \cref{ex:drone-players,ex:drone-perception}.
Every valuation of an action profile therefore provides at most the payload and the envelope of the valuation of payment at cost.

The blend of \cref{ex:drone-blend} has no least pick.
The battery supplier offers three packs for one energy, and a lighter pack costs more, so no pack is best in both the mass and the price.
When every consistent design is feasible, each action profile with the blend that admits a valuation therefore has three Pareto picks, and a Pareto auxiliary strategy chooses one of them at each such action profile, independently of the other action profiles.
The outcome of the battery supplier and the equilibria depend on this choice, which no player makes, because the lightest blend pays the battery supplier as much as dense cells and every other blend pays it less.
Under the customer of stage 4, the limits on the total cost leave this choice at one action profile alone, and the equilibria no longer depend on it.
\Cref{ex:drone-blend-pareto-strategies} counts the Pareto auxiliary strategies and their sets of equilibria.

\begin{example}[UAV, stage 3: the Pareto picks of the blend]
  \label{ex:drone-blend-pareto-strategies}
  Take the diagram of \cref{ex:drone-blend}, in which the battery offers the blend with three shares of dense cells.
  The argument of \cref{ex:drone-least-pick} applies to each share, so every valuation of an action profile with the blend lies below one of the three valuations that take the pack of exactly the energy $E$ in one share.
  By \cref{lem:pareto-pick-existence}, the Pareto picks are among these three valuations.
  With every consistent design feasible, each of the six action profiles with the blend that admit a valuation has all three as Pareto picks, and no least pick.
  A Pareto auxiliary strategy for this requirement thus chooses one of three packs at each of the six action profiles, which gives $3^6 = 729$ Pareto auxiliary strategies.
  The two auxiliary strategies of \cref{ex:drone-blend}, which take the lightest and the cheapest blend at every such action profile, are two of them.
  Over the $729$ Pareto auxiliary strategies, each of the action profiles $\tup{\designOption{small}, \allowbreak \designOption{blend}, \allowbreak \designOption{lidar}, \allowbreak \designOption{lite}}$ and $\tup{\designOption{large}, \allowbreak \designOption{blend}, \allowbreak \designOption{lidar}, \allowbreak \designOption{deep}}$ is an equilibrium exactly when the auxiliary strategy takes the lightest blend at that action profile.
  The Pareto auxiliary strategies therefore give four sets of equilibria.
  Under the customer of \cref{ex:drone-customer}, only $\tup{\designOption{small}, \allowbreak \designOption{blend}, \allowbreak \designOption{camera}, \allowbreak \designOption{lite}}$ keeps three Pareto picks, because the customer rejects the more expensive blends at the five other action profiles.
  The three Pareto auxiliary strategies for the customer give the same six equilibria.
\end{example}
{}

The battery with the blend offers several minimal resources for one demand, so the diagram of \cref{ex:drone-blend} is not sized by the demand in the sense of \cref{def:sized-diagram}, and \cref{lem:least-pick-sized} does not apply to it.

The choice among the Pareto auxiliary strategies disappears in the cases that the next remark lists.

\begin{remark}[Choosing a Pareto auxiliary strategy]
  \label{rem:choosing-pareto-strategy}
  When the parties restrict themselves to the Pareto auxiliary strategies, the choice among them is part of the model, as the interests of the players are.
  The games of \cref{sec:equilibria} depend on this choice, as the blend of \cref{ex:drone-blend} shows.
  The choice disappears when the Pareto pick is unique at every action profile that satisfies the requirement.
  The pick is unique whenever the least pick exists, by \cref{rem:least-pick}, and in particular when every node has one operating point per implementation, by \cref{lem:least-pick-dpi}.
  When every valuation lies below a Pareto pick, as under \cref{lem:pareto-pick-existence}, the pick is unique exactly when the least pick exists, by the same remark.
  \Cref{lem:least-pick-sized} extends the case of \cref{lem:least-pick-dpi} to the diagrams that are sized by the demand.
  General conditions under which the least pick exists remain open, among them conditions for nodes that offer several minimal resources for one demand.
  When the pick is not unique, the model leaves the choice among the Pareto auxiliary strategies to the parties, who agree on one Pareto auxiliary strategy before the players act.
  For instance, the parties can agree on an optimization algorithm that returns one Pareto pick at each action profile, such as the rule of \cref{ex:drone-blend} that takes the lightest pack.
\end{remark}
{}

A mirrored resource port of \cref{def:mirrored-port} also keeps the Pareto picks, as the next result shows.

\begin{theorem}[A mirrored resource port keeps the Pareto picks]
  \label{prop:mirrored-port-pareto}
  Let $\diagramD'$ mirror a resource port $\portq$ of $\diagramD$, and let $\portValSetOf{\actionProfile, \dprb}'$ denote the valuations of $\diagramD'$ that $\actionProfile$ admits and that meet $\dprb$.
  For every action profile $\actionProfile$ and environment requirement $\dprb$ with $\portValSetOf{\actionProfile, \dprb} \neq \emptySet$, the Pareto picks of $\diagramD'$ at $\tup{\actionProfile, \dprb}$ are the valuations that extend a Pareto pick $\portVals$ of $\diagramD$ at $\tup{\actionProfile, \dprb}$ by the value $\portVal{\portq}$ at $\mirrorPortOf{\portq}$.
  In particular, the least pick of $\diagramD'$ exists at $\tup{\actionProfile, \dprb}$ if and only if the least pick of $\diagramD$ does, and the least pick of $\diagramD'$ then extends $\auxStrategyLeast(\actionProfile, \dprb)$ by the value $\auxStrategyLeast(\actionProfile, \dprb)_{\portq}$ at $\mirrorPortOf{\portq}$.
\end{theorem}

\seeproof{prop:mirrored-port-pareto}
\Cref{prop:mirrored-port-pareto} shows that an auxiliary strategy $\auxStrategy$ of $\diagramD$ is a Pareto auxiliary strategy for a requirement $\dprb$ exactly when its extension $\auxStrategy'$ of part (ii) of \cref{prop:mirrored-port} is a Pareto auxiliary strategy for $\dprb$ of $\diagramD'$.
Every Pareto auxiliary strategy for $\dprb$ of $\diagramD'$ agrees with such an extension at the requirement $\dprb$ and every action profile that satisfies $\dprb$.
{}

%% file: sections/appendix-strategies-from-equilibria.tex
The results of \cref{sec:equilibria} hold for a given auxiliary strategy, and each names the property of the auxiliary strategy that its proof uses.
The paragraphs below read them under the Pareto auxiliary strategies of \cref{def:pareto-strategy}.

A Pareto auxiliary strategy for $\dprb$ chooses a Pareto pick at each action profile that satisfies $\dprb$, so a diagram and a requirement give one game for each such choice.
When the least pick exists at every action profile that satisfies $\dprb$, we write $\designGameOf{\diagramD}{\dprb}{\auxStrategyLeast}$ for the game of every auxiliary strategy that takes the least pick at these action profiles, even when the least pick fails to exist for another requirement.
These auxiliary strategies give one game, by the paragraph on the auxiliary strategy in \cref{sec:game-of-diagram}, and this game is the game of every Pareto auxiliary strategy for $\dprb$, by \cref{rem:least-pick}.
A statement that holds for every Pareto auxiliary strategy for $\dprb$ holds for each of these games, and so for the Pareto auxiliary strategy on which the parties agree, as \cref{rem:choosing-pareto-strategy} describes.
A statement on $\designGameOf{\diagramD}{\dprb}{\auxStrategyLeast}$ assumes that the least pick exists, and with it that the game does not depend on the choice among the Pareto auxiliary strategies.

The least pick has the least value at every resource port, by \cref{rem:least-pick}, so it takes the least system-level resource as defined before \cref{lem:least-resource-query}.
When the least pick exists at every action profile that satisfies $\dprb$, every result of \cref{sec:equilibria} that assumes an auxiliary strategy which takes the least system-level resource for $\dprb$ therefore holds for every Pareto auxiliary strategy for $\dprb$.
These results are \cref{lem:least-resource-query}, which then gives the second sentence of part (i) of \cref{lem:least-pick-query}, \cref{thm:optimal-design-equilibrium} at every best design of the resource criterion, \cref{prop:equilibria-not-optimal}, \cref{rem:own-resources-not-sufficient} and \cref{rem:requirement-prices-equilibria}.
In the two diagrams of \cref{prop:equilibria-not-optimal}, the least pick exists at every action profile that satisfies $\dprb$, so both parts hold for every Pareto auxiliary strategy for $\dprb$.
When the least pick does not exist, a Pareto auxiliary strategy can take a system-level resource that is not the least one, and its best designs of the resource criterion can then differ from the implementations of the optima of the query, as \cref{rem:pareto-picks-query} shows.
Under the assumption of \cref{lem:least-pick-dpi}, the least pick takes the single operating point of the implementation at every node, so \cref{cor:own-resources-one-operating-point} holds for the only Pareto auxiliary strategy, and the auxiliary strategy of the proof of \cref{lem:universality} is this Pareto auxiliary strategy.

In the \glsuav, payment at cost gives the outcomes of the least pick at every action profile of stage 4.
The equilibria of each of the $81$ games of stage 5 under payment at cost are those under the least pick.
The games of the \glsuav under payment at cost in \cref{sec:equilibria} are therefore the games of every Pareto auxiliary strategy.

For a mirrored resource port, \cref{prop:mirrored-port-pareto} shows that the Pareto auxiliary strategies for $\dprb$ of the two diagrams correspond as in the paragraph on the mirrored port in \cref{sec:game-of-diagram}.
The two diagrams therefore give the same games under their Pareto auxiliary strategies, and in particular under their least picks.

The assumption of part (ii) of \cref{lem:tighter-requirement} holds for the games $\designGameOf{\diagramD}{\dprb}{\auxStrategyLeast}$ and $\designGameOf{\diagramD}{\dprb'}{\auxStrategyLeast}$ when the least pick exists at every action profile that satisfies $\dprb$ and meets $\dprb'$ at every action profile that satisfies $\dprb'$.
The last condition holds when every exposed functionality port lies at a node whose implementations have one operating point each.
For the first claim, let $\actionProfile$ satisfy $\dprb'$, and let $\portVals^\star$ be the least pick at $\tup{\actionProfile, \dprb}$, which meets $\dprb'$ by assumption.
Then $\portVals^\star \in \portValSetOf{\actionProfile, \dprb'}$, and every valuation of $\portValSetOf{\actionProfile, \dprb'} \subseteq \portValSetOf{\actionProfile, \dprb}$ lies below $\portVals^\star$, so $\portVals^\star$ is the least pick at $\tup{\actionProfile, \dprb'}$.
For the second claim, \cref{lem:pareto-pick-catalog} gives each exposed functionality port of $\portVals^\star$ the value of the catalog, which is at least the value of every valuation that $\actionProfile$ admits.
The least pick also has the least value at every resource port, by \cref{rem:least-pick}.
Some valuation of $\portValSetOf{\actionProfile, \dprb}$ meets $\dprb'$, because $\actionProfile$ satisfies $\dprb'$, and $\portVals^\star$ provides at least as much and requires at most as much at the exposed ports, so $\portVals^\star$ meets $\dprb'$, which is an upper set of $\resPosetR^\op \posetproduct \funPosetF$.

Assume that the least pick exists at every action profile that satisfies $\dprb$ and has the property that \cref{cor:trade-off-requirement} asks of the auxiliary strategy.
The game of part (ii) of the corollary is then $\designGameOf{\diagramD}{\dprbPareto}{\auxStrategyLeast}$, by the first claim above.
The condition of that claim on $\dprbPareto$ holds by part (i) of the corollary.

Under the least pick, property (iii) of \cref{lem:markup-limit} holds when $\portVals^{+}$ is the least pick at $\tup{\actionProfile^{+}, \resPosetR \setproduct \funPosetF}$, the least pick when the environment accepts every design.
If $\portVals^{+}$ meets $\dprb$, every valuation of $\portValSetOf{\actionProfile^{+}, \dprb}$ lies in $\portValSetOf{\actionProfile^{+}, \resPosetR \setproduct \funPosetF}$ and so lies below $\portVals^{+}$, which is therefore the least pick at $\tup{\actionProfile^{+}, \dprb}$ and gives $\playerAlpha$ the values of $\portVals^{+}$.
{}

%% file: sections/appendix-strategies-from-computation.tex
The statements and the remarks below are strongly related to the Pareto picks and to the least pick.
The results of \cref{sec:computation} and of \cref{sec:computation-further} assume properties of a given auxiliary strategy, such as taking the least system-level resource, and the paragraphs below say what these results give for the Pareto auxiliary strategies.

Every Pareto pick gives every port of a node whose implementations have one operating point each the value of the single operating point of its implementation, by \cref{lem:pareto-pick-catalog}.
Every Pareto auxiliary strategy for $\dprb$ therefore takes the single operating point of the implementation at every node whose implementations have one operating point each.
Hence \cref{prop:local-queries}, the last part of \cref{cor:separable-outcomes}, \cref{cor:owned-ports-diagram} and \cref{rem:owned-ports-diagram-query} hold for every Pareto auxiliary strategy for $\dprb$, and the game of \cref{prop:co-designed-node} has no Nash equilibrium under any Pareto auxiliary strategy for its requirement.
When every node of $\diagramD$ has one operating point per implementation, the least pick at an action profile $\actionProfile$ that satisfies $\dprb$ takes the single operating point of the implementation at every node and is the only Pareto pick, by \cref{lem:least-pick-dpi}.
The Pareto auxiliary strategies for $\dprb$ then all take the single operating point of the implementation at every node, so the enumeration of \cref{prop:enumeration} evaluates the one game $\designGameOf{\diagramD}{\dprb}{\auxStrategyLeast}$ of all the Pareto auxiliary strategies for $\dprb$.

The least pick takes the least system-level resource, by part (i) of \cref{lem:least-pick-query}.
Part (i) of \cref{prop:best-response-query} for the player of case (b) of its part (ii) and the second paragraph of \cref{rem:optimal-designs-query} therefore hold for the game $\designGameOf{\diagramD}{\dprb}{\auxStrategyLeast}$ whenever the least pick exists at every action profile that satisfies $\dprb$.
Without a least pick, the conclusions of these two statements can fail for a Pareto auxiliary strategy already with one player.
In \cref{rem:pareto-picks-query}, under the Pareto auxiliary strategy that takes the price $2$ at $\designOption{s}$, the only best response of the player is $\designOption{t}$.
The query of the second paragraph of \cref{rem:optimal-designs-query} returns the minimal resource $1$ together with $\designOption{s}$, the action profile that attains the least price among those that the player reaches.
The query and the Pareto picks are related at each action profile.
For an action profile $\actionProfile$ and $\dprb = \resPosetR \setproduct \upperOf{\poselxF}$, the minimal resources that the query of \cref{rem:optimal-designs-query} returns together with $\actionProfile$ form the antichain $\Min \setOfResources{\actionProfile, \dprb}$, the minimal system-level resources of the \glscdp whose nodes have the implementations that $\actionProfile$ chooses.
When every valuation of $\portValSetOf{\actionProfile, \dprb}$ lies below a Pareto pick, each element of this antichain is the system-level resource of a Pareto pick at $\tup{\actionProfile, \dprb}$, by part (ii) of \cref{lem:pareto-pick-query}.
The Pareto pick that an auxiliary strategy takes can have a system-level resource outside the antichain, as the Pareto pick with the price $2$ at $\designOption{s}$ shows.
When the least pick exists at $\tup{\actionProfile, \dprb}$, the antichain has the single element $\auxStrategyLeast(\actionProfile, \dprb)_{\PortsPOfRes}$, by part (i) of \cref{lem:least-pick-query}, and every Pareto auxiliary strategy for $\dprb$ takes the least pick.

The least pick gives each resource port the least value that a valuation of $\portValSetOf{\actionProfile, \dprb}$ gives it, by the first property of \cref{rem:least-pick}.
It is a Pareto pick, so it gives each port of a node whose implementations have one operating point each the value of the catalog, by \cref{lem:pareto-pick-catalog}.
Let a player have an interest with the query at each of its ports of interest, and let its functionality ports of interest lie at nodes with one operating point per implementation.
Case (a) of part (ii) of \cref{prop:best-response-query} therefore applies to the least pick at every action profile that satisfies $\dprb$, for such a player.
In words, the least pick gives such a player the best values at its ports of interest that the action profile and the requirement allow, and part (i) of the theorem applies to $\designGameOf{\diagramD}{\dprb}{\auxStrategyLeast}$.
The diagram $\diagramWithRequirementOf{\dprb}$ of the query after \cref{prop:best-response-query} is not played as a game of its own, because its Pareto picks also order the values at the ports of the node of the requirement.
Consider, for instance, the requirement $\resPosetR \setproduct \upperOf{\poselxF}$ of the query with $\resPosetR = \RealsNonNeg$.
The functionality port of the node that receives the exposed resource can then take every value above it.
Under its requirement $\resPosetR' \setproduct \funPosetF'$, the diagram $\diagramWithRequirementOf{\dprb}$ therefore has no Pareto pick at an action profile that satisfies $\dprb$, because a larger value at that port gives a strictly better valuation.
The least pick of $\diagramD$ may still exist there.

In stage~4, every auxiliary strategy that takes the least total cost pays each supplier its price at cost, as payment at cost $\auxStrategyShare{0}$ of \cref{ex:drone-least-pick} does.
A query that minimizes the total cost therefore computes with the payments of payment at cost, and its answers need not be best responses under another auxiliary strategy of the spectrum.
At $\tup{\designOption{small}, \designOption{dense}, \designOption{camera}, \designOption{lite}}$, the battery supplier earns \SI{2}{\priceUnit} under every auxiliary strategy of the spectrum.
After its move to the standard cells, it earns \SI{1}{\priceUnit} under payment at cost and \SI{3}{\priceUnit} under the full budget $\auxStrategyShare{1}$, which gives it the surplus of the cheapest \glsuav.
The dense cells are thus its best response to the other actions of this action profile under payment at cost, and not under the full budget.
A query that minimizes the total cost therefore answers the game of payment at cost, which the supplier who receives the surplus would reject, in place of the game of the full budget.

A player with an interest against the query lies outside case (a) of part (ii) of \cref{prop:best-response-query}, and the mirrored port of \cref{def:mirrored-port} does not bring it inside.
The port that mirrors a resource port lies at a node whose implementations trade the mirrored value against the resource.
The least pick gives that port the least value of the resource, while a valuation that meets $\dprb$ may give it more.
The port that mirrors a functionality port is a resource port.
By \cref{rem:mirrored-functionality-least-pick}, the least pick of the mirrored diagram can give this port another value than the extension of $\auxStrategyLeast(\actionProfile, \dprb)$ that part (ii) of \cref{prop:mirrored-port} gives.
The game of the least pick of the mirrored diagram can therefore differ from the game of $\diagramD$.

When the implementations have finitely many operating points, an action profile can have several Pareto picks, and the next lemma finds them.

\begin{lemma}[The Pareto picks of an action profile]
  \label{lem:pareto-pick-enumeration}
  Let $\actionProfile$ satisfy $\dprb$, and assume that, for every node $\nodev \in \NodesV$, the \glsdp $\realize_\nodev(\impOf{\nodev})$ is the upper closure of a finite set $S_\nodev$ of points.
  Let $T$ be the set of the valuations of $\portValSetOf{\actionProfile, \dprb}$ that give the ports of each node $\nodev$ the values of a point of $S_\nodev$.
  Then $T$ has at most $\prod_{\nodev \in \NodesV} \cardOf{S_\nodev}$ elements, and the Pareto picks at $\tup{\actionProfile, \dprb}$ are the valuations $\portVals \in T$ such that no valuation $\portVals' \in T$ satisfies $\portVals \valuationLt \portVals'$.
\end{lemma}

\seeproof{lem:pareto-pick-enumeration}
By the lemma, the Pareto picks at an action profile are found among the valuations that take one operating point per node, with at most $\cardOf{T} (\cardOf{T} - 1)$ comparisons in the order of \cref{def:pareto-pick}.
Assume that a Pareto pick exists at every action profile that satisfies $\dprb$.
The Pareto auxiliary strategies for $\dprb$ are then the auxiliary strategies that choose from the sets $\strategyClassSetOf{\actionProfile} \defeq \paretoPicksOf{\actionProfile, \dprb}$, in the sense of \cref{lem:strategy-class-test}.
A Pareto auxiliary strategy for $\dprb$ chooses one Pareto pick at each action profile that satisfies $\dprb$, so the number of Pareto auxiliary strategies for $\dprb$ is the product of the numbers of Pareto picks at these action profiles.
This number grows exponentially with the number of action profiles that have several Pareto picks.
The test of \cref{lem:strategy-class-test}, which the text after \cref{def:pareto-strategy} applies to the Pareto auxiliary strategies, avoids this enumeration, because it compares the Pareto picks at the action profile with those at the action profiles that a single player reaches from it.
In \cref{ex:drone-blend-pareto-strategies}, the Pareto auxiliary strategies of the blend give four sets of equilibria.
Two action profiles are equilibria under every Pareto auxiliary strategy, and two action profiles with the blend are equilibria under some Pareto auxiliary strategies alone.
\Cref{lem:strategy-class-test} finds the same action profiles from the three Pareto picks at each of the six action profiles with the blend.

On the co-design games of the proof of \cref{lem:hardness}, the auxiliary strategy of the lemma takes the least pick.
Indeed, the valuations that an action profile admits have the same values at every resource port, and the valuation that the auxiliary strategy takes has the greatest functionalities among them, so it is the least pick, by \cref{rem:least-pick}.
The least pick is then the only Pareto pick at every action profile.
Deciding whether the game $\designGameOf{\diagramD}{\dprb}{\auxStrategyLeast}$ has a Nash equilibrium is therefore NP-hard on the co-design games in which the least pick exists at every action profile that satisfies $\dprb$, and so is deciding whether some action profile is an equilibrium under some Pareto auxiliary strategy for $\dprb$.
Over all the auxiliary strategies, the same question has the answer yes on these games, as the text after \cref{lem:hardness} shows.

%% file: sections/appendix-strategies-from-composition.tex
The next results come from \cref{sec:co-design-games-composition}, and their subject is the Pareto picks of \cref{def:pareto-pick}.
\Cref{sec:co-design-games-composition} uses none of them.
The order of \cref{def:pareto-pick} compares the values at the internal ports, which a co-design game hides, so the paper defines the Pareto auxiliary strategies for diagrams alone.
The next result shows which auxiliary strategies of the co-design game of a diagram come from the Pareto auxiliary strategies of the diagram.

\begin{lemma}[Pareto auxiliary strategies on the co-design game of a diagram]
  \label{prop:aux-strategies-agree-pareto}
  Let $\diagramD$ be a co-design diagram with players and interests, $\cdGameOf{\diagramD}$ its co-design game, and $\dprb$ an environment requirement.
  For every Pareto auxiliary strategy $\auxStrategy$ for $\dprb$ of $\diagramD$, the point $\readOf{\auxStrategy(\actionProfile, \dprb)}$ lies in $\setWithArg{\readOf{\portVals}}{\portVals \in \paretoPicksOf{\actionProfile, \dprb}}$ at every action profile $\actionProfile$ that satisfies $\dprb$.
  Conversely, let $\auxStrategyGame$ be an auxiliary strategy of $\cdGameOf{\diagramD}$ with $\auxStrategyGame(\actionProfile, \dprb) \in \setWithArg{\readOf{\portVals}}{\portVals \in \paretoPicksOf{\actionProfile, \dprb}}$ at every action profile $\actionProfile$ that satisfies $\dprb$.
  Then there exists a Pareto auxiliary strategy $\auxStrategy$ for $\dprb$ of $\diagramD$ with $\auxStrategyGame(\actionProfile, \dprb) = \readOf{\auxStrategy(\actionProfile, \dprb)}$ at every such action profile, and $\designGameOf{\cdGameOf{\diagramD}}{\dprb}{\auxStrategyGame} = \designGameOf{\diagramD}{\dprb}{\auxStrategy}$.
\end{lemma}

\seeproof{prop:aux-strategies-agree-pareto}
By part (i) of \cref{prop:aux-strategies-agree}, every Pareto auxiliary strategy $\auxStrategy$ for $\dprb$ of a diagram gives the auxiliary strategy $\readMap \mapFollowing \auxStrategy$ of its co-design game, with the same game $\designGameOf{\diagramD}{\dprb}{\auxStrategy}$, and so does the least pick when it exists at every action profile that satisfies $\dprb$.
Two Pareto auxiliary strategies that differ only at ports that the co-design game hides give one auxiliary strategy of the co-design game, as any two auxiliary strategies of a diagram do after \cref{prop:aux-strategies-agree}.
The lemma says how the Pareto auxiliary strategies of a diagram appear among the auxiliary strategies of its co-design game.
The games of the Pareto auxiliary strategies for $\dprb$ of $\diagramD$ are the games of the auxiliary strategies of $\cdGameOf{\diagramD}$ that pick, at every action profile that satisfies $\dprb$, the read of a Pareto pick.
The reads of the Pareto picks depend on the internal ports, which $\cdGameOf{\diagramD}$ hides, so two diagrams with the same co-design game can have different Pareto auxiliary strategies.
Consider the node of \cref{rem:pareto-picks-query} with its implementation $\designOption{s}$ alone, whose operating points $\tup{1, 1}$ and $\tup{2, 0}$ give the exposed price and the internal load, and a node with the exposed price alone and the one operating point $1$.
In both diagrams, a player with a single action minimizes the price, and the requirement accepts every design.
The two diagrams have the same co-design game, whose realization consists of the points whose resource and outcome are each at least $1$ as numbers, as the check on \proofpage{same-co-design-game} shows.
The first diagram has the two Pareto picks of \cref{rem:pareto-picks-query}, whose reads give the prices $1$ and $2$, and the second diagram has one Pareto pick, at the price $1$.
The auxiliary strategy of the co-design game that picks the price $2$ therefore comes from a Pareto auxiliary strategy of the first diagram and from no Pareto auxiliary strategy of the second.
Hence no property of a point that the co-design game and the requirement define marks exactly the reads of the Pareto picks of every diagram.

The next lemma shows that every Pareto pick has the property that \cref{lem:no-spillover-least-pick} assumes of an auxiliary strategy at the nodes with one operating point.

\begin{lemma}[Pareto picks take the single operating point]
  \label{lem:pareto-pick-catalog}
  Let $\diagramD$ be a co-design diagram with players and interests, and let $\dprb$ be an environment requirement of $\diagramD$.
  At every action profile $\actionProfile$ that satisfies $\dprb$, every Pareto pick at $\tup{\actionProfile, \dprb}$ gives every port of a node whose implementations have one operating point each, as in \cref{lem:least-pick-dpi}, the value of the single operating point of its implementation.
\end{lemma}

\seeproof{lem:pareto-pick-catalog}
The lemma needs no least pick, because lowering the resources of such a node to the catalog keeps a valuation admitted, and so does raising its functionalities to the catalog.
A Pareto pick therefore takes the values of the catalog at such a node, since otherwise one of the two changes would give a strictly better valuation.
Every Pareto auxiliary strategy for $\dprb$ therefore takes the single operating point of the implementation at every node whose implementations have one operating point each.
Hence \cref{lem:no-spillover-least-pick} applies to every Pareto auxiliary strategy for $\dprb$ whose diagram meets the assumption of the lemma on the operating points.
When the least pick exists at every action profile that satisfies $\dprb$, every Pareto auxiliary strategy for $\dprb$ takes it, and \cref{lem:no-spillover-least-pick} gives no spillover for $\dprb$ of $\readMap \mapFollowing \auxStrategyLeast$ whenever the diagram meets the assumption of the lemma on the operating points.

In each of \cref{ex:need-spillover-restrict,ex:need-spillover-compose,ex:need-actions}, the auxiliary strategy takes the least pick at every action profile that satisfies $\dprb$.
In the first two, its valuation has the least resources and, among the valuations with these resources, the greatest functionalities.
In \cref{ex:need-actions}, every node has one operating point, so the valuation that takes the single operating point of every implementation is the least pick by \cref{lem:least-pick-dpi}.
The least pick is the only Pareto pick there, by \cref{rem:least-pick}, so every Pareto auxiliary strategy for $\dprb$ picks the points of that auxiliary strategy for $\dprb$.
The three examples therefore show the same failures for every Pareto auxiliary strategy for $\dprb$.
In stage~6 of the \glsuav, the least pick exists at every action profile that satisfies the customer, by the argument of \cref{ex:drone-least-pick}, and payment at cost plus the margin takes it.
The least pick is the only Pareto pick there, by \cref{rem:least-pick}, so the claims of \cref{ex:drone-co-design-game,ex:drone-composition,ex:drone-no-spillover,ex:drone-components-compose,ex:drone-integrator-sensor} on payment at cost hold for every Pareto auxiliary strategy for the customer.

\Cref{cor:equilibria-split-nodes} holds in particular for every Pareto auxiliary strategy $\auxStrategy$ for $\dprb$.
The part $\diagramD_{\NodesW}$ then uses the auxiliary strategy $\auxStrategyOf{\NodesW}$, which takes at each action profile the values that the Pareto pick of $\auxStrategy$ for the whole diagram gives the ports of the part.
The next result says whether $\auxStrategyOf{\NodesW}$ is a Pareto auxiliary strategy of the part.

\begin{lemma}[Restrictions of Pareto auxiliary strategies]
  \label{prop:pareto-strategy-restriction}
  Let $\diagramD$, $\NodesW$ and $\NodesW'$ be as in \cref{game-split-nodes}, let $\dprb$ be an environment requirement of $\diagramD$, and let $\actionProfile$ be an action profile of $\diagramD$.
  For an auxiliary strategy $\auxStrategy$ of $\diagramD$, let $\auxStrategyOf{\NodesW}$ be the auxiliary strategy of $\diagramD_{\NodesW}$ for $\dprbOf{\NodesW, \actionProfileOf{\NodesW'}}$ of part (i) of \cref{cor:equilibria-split-nodes}.
  \begin{enumerate}
    \item Assume that the least pick of $\diagramD$ exists at every action profile that satisfies $\dprb$, and let $\auxStrategy$ be a Pareto auxiliary strategy for $\dprb$.
    Then, at every action profile $\actionProfileOf{\NodesW}'$ of $\diagramD_{\NodesW}$ that satisfies $\dprbOf{\NodesW, \actionProfileOf{\NodesW'}}$, the valuation $\auxStrategyOf{\NodesW}(\actionProfileOf{\NodesW}', \dprbOf{\NodesW, \actionProfileOf{\NodesW'}})$ is a Pareto pick of $\diagramD_{\NodesW}$, and it is the least pick of $\diagramD_{\NodesW}$ whenever that least pick exists.
    \item There exist a diagram $\diagramD$ with two nodes, the split at $\NodesW = \set{\nodev_1}$, the environment requirement $\dprb$ that accepts every design, and a Pareto auxiliary strategy $\auxStrategy$ for $\dprb$, such that the valuation that $\auxStrategyOf{\NodesW}$ takes at the only action profile is no Pareto pick of $\diagramD_{\NodesW}$ at that action profile and the induced requirement.
    \item There exist a diagram $\diagramD$ with two nodes, the split at $\NodesW = \set{\nodev_1}$, and an environment requirement $\dprb$, such that the least pick of $\diagramD$ exists at the only action profile, which satisfies $\dprb$, and the least pick of $\diagramD_{\NodesW}$ at that action profile and the induced requirement does not exist.
  \end{enumerate}
\end{lemma}

\seeproof{prop:pareto-strategy-restriction}
By part (i), when the least pick of the diagram exists at every action profile that satisfies $\dprb$, each part uses a Pareto auxiliary strategy for the specification that it receives.
In the \glsuav of stage 6, the platform and the autonomy do so.
By part (iii), the Pareto pick of the part can still be one of several, and the whole diagram chooses it.
By part (ii), without the least pick, a part can use a valuation that a Pareto pick of the part improves.
In the diagram of the proof, the Pareto pick of the whole diagram raises the resource of the first node and lowers a resource of the second node.
The specification passed down to the first node accepts the cheaper valuation, because the second node could meet it with its other operating point.

%% file: sections/appendix-computation-further.tex
\section{Further results on computation}
\label{sec:computation-further}

This appendix holds the results on computing equilibria that \cref{sec:computation} cites outside its two answers, with the text that explains them.
Throughout, $\diagramD$ is a co-design diagram with players and interests, $\dprb$ an environment requirement and $\auxStrategy$ an auxiliary strategy, as in \cref{sec:computation}.
\Cref{sec:computation-hardness} shows that deciding whether an equilibrium exists is NP-hard, and \cref{sec:enumeration} drops the interests that play no role in the best responses and counts the cost of the enumeration of the action profiles.
\Cref{sec:computation-outcome-potential} gives the equilibria of a game with a potential and treats the outcomes of all the players as a potential.
\Cref{sec:computation-rankings} gives the potential from the rankings of own actions and the bound that it puts on the improving deviations.
The proofs are in \cref{sec:proofs-computation}.
{}

\subsection{Deciding whether an equilibrium exists}
\label{sec:computation-hardness}

Deciding whether the game of a given auxiliary strategy has a Nash equilibrium is hard in general, already for an auxiliary strategy that the construction of the co-design game fixes, as the next lemma shows.

\begin{lemma}[Deciding whether an equilibrium exists is hard]
  \label{lem:hardness}
  Consider the pairs of a co-design diagram with players and interests and an environment requirement $\dprb$ of it in which every set $\impSetOf{\nodev, \playerAlpha}$ is finite, every port has a finite \glsposet, and the \glsdp of every implementation is the upper closure of a finite set of points that is listed.
  Among these diagrams with their requirements, consider those in which, at every action profile $\actionProfile$ that satisfies $\dprb$, exactly one valuation of $\portValSetOf{\actionProfile, \dprb}$ gives the ports of each node the values of a listed point of its implementation.
  Let $\auxStrategy$ be an auxiliary strategy that takes this valuation at every action profile that satisfies $\dprb$.
  The encoding of such a diagram and requirement lists the elements and the order of the \glsposet of every port, the edges, the exposed ports, the actions of every player at every node, the listed points of every implementation, the interest function and the minimal elements of $\dprb$.
  Deciding whether the game $\designGameOf{\diagramD}{\dprb}{\auxStrategy}$ of such a diagram and requirement has a Nash equilibrium is NP-hard.
  The problem stays NP-hard for the diagrams and requirements in which every node has one designer, every player designs one node, every action profile satisfies $\dprb$, and the number of the actions of a player and the number of the listed points of an implementation are bounded by constants.
\end{lemma}

\seeproof{lem:hardness}
In words, deciding whether such a game has a Nash equilibrium is at least as hard as every problem in NP, already when every node has one designer and every action profile satisfies $\dprb$.
For the diagrams and requirements of the last statement, every action profile satisfies $\dprb$, so deciding whether a feasible Nash equilibrium exists is NP-hard as well.

In a graphical game, the payoff of each player depends on the actions of a few neighbors.
Deciding whether a game in graphical normal form has a pure Nash equilibrium is NP-hard, also when every player has at most three neighbors and the number of actions is fixed~\cite[Theorem~3.1]{gottlob2005pure}.
The proof of the lemma writes such a game as a diagram with one node per player, whose implementations list one point for each choice of the neighbors.
\Cref{lem:universality} does not give this result, because its diagram has one implementation for each action profile, so its size grows exponentially with the number of the players.
The nodes of the proof have several operating points per implementation, and each player is interested in a port of its own node whose value depends on the actions of its neighbors.
The diagrams of \cref{prop:local-queries} exclude both features.
In these diagrams, each player computes from its own nodes alone a set of actions, and the feasible equilibria are exactly the action profiles of actions from these sets that satisfy $\dprb$.
\Cref{cor:ranking-dynamics} in \cref{sec:computation-rankings} returns to the existence of an equilibrium for players who rank their own actions consistently.

The lemma does not compare the problem under a given auxiliary strategy with the problem under a class of auxiliary strategies.
In the co-design games of its proof, every action profile is a Nash equilibrium under some auxiliary strategy, by \cref{lem:strategy-class-test}.
Indeed, an auxiliary strategy may give each player who deviates from the action profile the least payoff of the table of that player, a value that every action profile admits at the port of that payoff.
The question whether some auxiliary strategy makes a given action profile an equilibrium therefore has the answer yes on these games.
The reduction thus gives no hardness for this question.
The test after \cref{lem:strategy-class-test} needs a number of comparisons that is polynomial in the numbers of the valuations, and the complexity of the question in the size of the encoding of the games of \cref{lem:hardness} is left open here.
{}

\subsection{Equivalent interests and the enumeration of the action profiles}
\label{sec:enumeration}

The best responses of a player, and with them the Nash equilibria, read the interests of the player only through the comparisons between the action profiles that differ in its own action.
Two interest functions that agree in these comparisons therefore give the same Nash equilibria.
An interest in a value that the action of the player does not move among the feasible designs plays no role in the equilibria, as the next lemma states.

\begin{lemma}[Equivalent interests]
  \label{lem:equivalent-interests}
  Let $\dprb$ be an environment requirement of $\diagramD$ and $\auxStrategy$ an auxiliary strategy.
  Let $\diagramD'$ differ from $\diagramD$ only in the interests of one player $\playerAlpha$, with the interest function $\interestFunc'$, and let $\outcomeMapOf{\playerAlpha}$ and $\outcomeMapOf{\playerAlpha}'$ be the outcome maps of $\playerAlpha$ in $\designGameOf{\diagramD}{\dprb}{\auxStrategy}$ and in $\designGameOf{\diagramD'}{\dprb}{\auxStrategy}$.
  \begin{enumerate}
    \item Assume that every two action profiles $\actionProfile$ and $\actionProfile'$ that satisfy $\dprb$ and differ only in the action of $\playerAlpha$ have $\outcomeMapOf{\playerAlpha}(\actionProfile) \posetlt \outcomeMapOf{\playerAlpha}(\actionProfile')$ if and only if $\outcomeMapOf{\playerAlpha}'(\actionProfile) \posetlt \outcomeMapOf{\playerAlpha}'(\actionProfile')$.
    Then $\playerAlpha$ has the same best responses to every $\actionProfileOf{-\playerAlpha}$ in the two games, and the two games have the same Nash equilibria.
    \item Let $J \subseteq \interestPortsOf{\playerAlpha}$ be a set of ports such that every two action profiles that satisfy $\dprb$ and differ only in the action of $\playerAlpha$ give every port of $J$ the same value under $\auxStrategy$.
    If $\interestFunc'(\playerAlpha)(\portp) = \nointerest$ for every $\portp \in J$ and $\interestFunc'(\playerAlpha)$ agrees with $\interestFunc(\playerAlpha)$ at every other port, the assumption of part (i) holds.
    \item If the set $J = \interestPortsOf{\playerAlpha}$ meets the assumption of part (ii), then, for every choice of actions $\actionProfileOf{-\playerAlpha}$ of the other players, the best responses of $\playerAlpha$ to $\actionProfileOf{-\playerAlpha}$ in $\designGameOf{\diagramD}{\dprb}{\auxStrategy}$ are its actions $\impOf{\playerAlpha}$ such that $\tup{\impOf{\playerAlpha}, \actionProfileOf{-\playerAlpha}}$ satisfies $\dprb$, when such an action exists, and all its actions otherwise.
  \end{enumerate}
\end{lemma}

\seeproof{lem:equivalent-interests}
In words, an interest in a value that the action of the player does not move among the feasible designs is idle.
Removing it changes neither a best response of the player nor a Nash equilibrium.
By part (iii), the best responses of a player all of whose interests are idle are the actions with which the environment accepts the design, when the player has such an action, as for a player without interests.

Under the auxiliary strategy that takes the single operating point of the implementation at a set of nodes, the assumption of part (ii) holds for every port of a node of this set at which $\playerAlpha$ has a single action.
Indeed, the auxiliary strategy gives such a port the value that the catalog lists for the implementation of its node, and a deviation of $\playerAlpha$ leaves that implementation unchanged.
Two action profiles that differ only in the action of a player $\playerAlpha$ give every other player the same action.
A port that another player owns, in the sense of \cref{def:owned-ports}, therefore meets the assumption of part (ii), and an interest of $\playerAlpha$ in it plays no role in the best responses of $\playerAlpha$.

Part (i) also covers interests in two values that move together.
Suppose that the total cost that the auxiliary player selects at every feasible design is the price of the part of a supplier plus prices that a change of the part leaves unchanged.
Then a change of the part changes the total cost and the price by the same amount.
A supplier who maximizes the total cost then has the best responses of a supplier who maximizes its own price, and \cref{sec:case-study-motivations} finds this pattern in the \glsuav.
The lemma concerns the deviations of one player, and \cref{sec:coalitions,sec:order-of-moves} return to the deviations of several players and to players who move in turn.

When the action sets are finite, the equilibria of the design game from a diagram are found by evaluating the game at every action profile.
Part (ii) of the next lemma uses the valuation $\catalogValsOf{\actionProfile}$ defined before \cref{prop:local-queries}, which gives the ports of each node the single operating point of its implementation under $\actionProfile$.

\begin{lemma}[Enumeration]
  \label{prop:enumeration}
  \begin{enumerate}
    \item Assume that every set $\impSetOf{\nodev, \playerAlpha}$ of $\diagramD$ is finite.
    The number of action profiles is
    \begin{equation*}
      \prod_{\playerAlpha \in \PlayersN} \cardOf{\impSetOf{\playerAlpha}} = \prod_{\nodev \in \NodesV} \cardOf{\impSetOf{\nodev}}.
    \end{equation*}
    Given complete lists of the players and their actions without repetitions, computable outcome maps and decidable strict comparisons, we find the Nash equilibria of $\designGameOf{\diagramD}{\dprb}{\auxStrategy}$ by evaluating all players' outcomes jointly once per action profile and then performing
    \begin{equation*}
      \prod_{\playerAlpha \in \PlayersN} \cardOf{\impSetOf{\playerAlpha}} \cdot \sum_{\playerAlpha \in \PlayersN} \left(\cardOf{\impSetOf{\playerAlpha}} - 1\right)
    \end{equation*}
    directed tests for strict improvement, one for each unilateral change of action at each action profile.
    \item Assume that every node of $\diagramD$ has one operating point per implementation.
    An action profile $\actionProfile$ satisfies $\dprb$ if and only if $\catalogValsOf{\actionProfile}$ respects every edge and meets $\dprb$.
  \end{enumerate}
\end{lemma}

\seeproof{prop:enumeration}
In words, part (i) counts the cost of the enumeration in evaluations of the game, one at each action profile, and in comparisons of two outcomes, one for each deviation of one player at each action profile.
A comparison of two outcomes of $\playerAlpha$ tests the order at each port of $\interestPortsOf{\playerAlpha}$.
By part (ii) of \cref{lem:equivalent-interests}, the ports of interest whose values no deviation of $\playerAlpha$ moves can be dropped before the enumeration, and the Nash equilibria stay the same.
The action profiles are as many as the implementations of the whole diagram, which an exhaustive solution of the co-design query visits as well, and the game adds the comparisons of the deviations.
The number of action profiles grows exponentially with the number of nodes, and the number of actions of a player grows exponentially with the number of nodes that it designs, since $\impSetOf{\playerAlpha}$ is the product of the sets $\impSetOf{\nodev, \playerAlpha}$.
The enumeration therefore suits small games, such as those of \cref{sec:case-study}, and \cref{sec:computation} gives cases in which the structure of the diagram saves work.

By part (ii), when every node of a diagram has one operating point per implementation, whether an action profile satisfies $\dprb$ is decided from the catalogs.
The decision takes one test of the order at the two ends of each edge and one test of whether $\dprb$ accepts the system-level functionality and resource.
The auxiliary strategy that takes the single operating point of the implementation at every node then takes the valuation $\catalogValsOf{\actionProfile}$ at every action profile $\actionProfile$ that satisfies $\dprb$.

The enumeration serves three purposes.
First, it computes every Nash equilibrium, feasible or infeasible, of the game of any given auxiliary strategy whose valuations it can compute.
The auxiliary strategy may lack the properties that the queries of \cref{sec:queries-best-response} need, such as taking the least system-level resource.
The enumeration therefore also computes under a plausible auxiliary strategy outside the reach of these queries, such as an auxiliary strategy that shares a surplus at the bid when the parties agree on one.
Second, it computes the equilibria of the $81$ games of stage~5 in \cref{sec:case-study-motivations}.
Third, its two counts are the cost against which the queries of \cref{sec:computation} and the improving deviations of \cref{sec:computation-rankings} are compared.
The enumeration plays no role in \cref{lem:hardness}, whose proof uses a reduction from graphical games.
{}

\subsection{Equilibria from a potential and the outcomes as a potential}
\label{sec:computation-outcome-potential}

The next lemma states the two properties of a potential that \cref{sec:potential} gives after \cref{def:potential}.

\begin{lemma}[Equilibria from a potential]
  \label{prop:potential-equilibria}
  Let $\potentialPhi$ be a potential of a game.
  \begin{enumerate}
    \item Every action profile $\actionProfile$ at which $\potentialPhi$ is maximal, that is, such that no action profile $\actionProfile'$ satisfies $\potentialPhi(\actionProfile) \posetlt \potentialPhi(\actionProfile')$, is a Nash equilibrium.
    \item Assume that every action set is finite and nonempty.
    Consider a sequence of action profiles in which each action profile follows from the one before by a deviation that the deviating player strictly prefers.
    The action profiles of such a sequence are distinct, so the sequence has at most as many action profiles as the game.
    A sequence that no such deviation extends ends at a Nash equilibrium, and the game has a Nash equilibrium.
  \end{enumerate}
\end{lemma}

\seeproof{prop:potential-equilibria}
In words, no player gains from a deviation at an action profile where the potential is maximal.
Players who deviate one at a time, each to an action that it strictly prefers, reach an equilibrium after finitely many deviations, as in the finite improvement property of~\cite{monderer1996}.
In the design game from a diagram, \cref{lem:profitable-deviations-feasible} adds that such a sequence stays among the action profiles that satisfy $\dprb$ from its second action profile on.
A design game with a potential, finite action sets and an action profile that satisfies $\dprb$ therefore has a feasible Nash equilibrium, the end of a sequence that starts at that action profile.

The map $\potentialPhiOf{\dprb}$ of \cref{sec:potential} sends each action profile that satisfies $\dprb$ to the outcomes of all the players.
When some action profile satisfies $\dprb$, the action profiles at which $\potentialPhiOf{\dprb}$ is maximal are the action profiles that satisfy $\dprb$ and at which the outcomes of all the players are Pareto-optimal among the action profiles that satisfy $\dprb$.
Finding such an action profile is a multi-objective query over the actions of all the players, whose objectives are the ports of interest of the players.
The next theorem says when $\potentialPhiOf{\dprb}$ is a potential.

\begin{theorem}[Outcomes as a potential]
  \label{prop:outcome-potential}
  The map $\potentialPhiOf{\dprb}$ is a potential of $\designGameOf{\diagramD}{\dprb}{\auxStrategy}$ if and only if the following holds for every two action profiles $\actionProfile$ and $\actionProfile' = \tup{\impOf{\playerAlpha}', \actionProfileOf{-\playerAlpha}}$ that satisfy $\dprb$: if $\outcomeMapOf{\playerAlpha, \dprb, \auxStrategy}(\actionProfile) \posetlt \outcomeMapOf{\playerAlpha, \dprb, \auxStrategy}(\actionProfile')$, then $\outcomeMapOf{\playerBeta, \dprb, \auxStrategy}(\actionProfile) \posetleq \outcomeMapOf{\playerBeta, \dprb, \auxStrategy}(\actionProfile')$ for every player $\playerBeta \neq \playerAlpha$.
\end{theorem}

\seeproof{prop:outcome-potential}
In words, the outcomes of all the players form a potential exactly when no deviation that a player strictly prefers leaves another player with an outcome that is smaller than or incomparable with its outcome before the deviation.
The condition holds when the outcome of each player depends on its own action alone.
An interest that is idle in the sense of \cref{lem:equivalent-interests} still enters the condition, because a deviation of another player can move its value.

\begin{corollary}[Separable outcomes]
  \label{cor:separable-outcomes}
  Assume that, for every player $\playerAlpha$, every two action profiles that satisfy $\dprb$ and in which $\playerAlpha$ takes the same action give $\playerAlpha$ the same outcome in $\designGameOf{\diagramD}{\dprb}{\auxStrategy}$.
  \begin{enumerate}
    \item The map $\potentialPhiOf{\dprb}$ is a potential of $\designGameOf{\diagramD}{\dprb}{\auxStrategy}$.
    \item If every set $\impSetOf{\nodev, \playerAlpha}$ is finite and some action profile satisfies $\dprb$, then every action profile at which $\potentialPhiOf{\dprb}$ is maximal satisfies $\dprb$ and is a Nash equilibrium, and such an action profile exists.
  \end{enumerate}
  Assume now that every node of $\diagramD$ has one operating point per implementation, and that every port in which a player $\playerAlpha$ is interested lies at a node at which every other player has a single action.
  Then the assumption of separable outcomes holds for every auxiliary strategy $\auxStrategy$ that takes the single operating point of the implementation at every node.
\end{corollary}

\seeproof{cor:separable-outcomes}
In words, when the outcome of each player depends on its own action alone among the feasible designs, the outcomes of all the players form a potential.
With finite action sets and a feasible design, an action profile at which this potential is maximal exists, and every such action profile is a feasible Nash equilibrium.

Under the assumptions of \cref{prop:local-queries}, every port in which a player is interested lies at a node that it designs alone, so \cref{cor:separable-outcomes} applies.
When the action sets are also finite, the game then has an equilibrium that satisfies $\dprb$ whenever some action profile satisfies $\dprb$, and the local optima of \cref{prop:local-queries} combine into at least one such equilibrium.
The second condition at the end of \cref{cor:separable-outcomes} excludes every player who is interested in a port of a node that another player designs, such as the integrator of \cref{ex:drone-players}, who minimizes the price $c_2$ of the pack.

\Cref{thm:owned-ports-potential} contains parts (i) and (ii) of the corollary, because under separable outcomes each player owns every port in which it is interested, and $\potentialPsiOf{\dprb}$ is $\potentialPhiOf{\dprb}$.
Under the assumptions of the last part of the corollary, \cref{cor:owned-ports-diagram} shows that each player owns every port in which it is interested, which gives the separable outcomes of that part.
\Cref{cor:owned-ports-diagram} weakens two of these assumptions, since it allows nodes with several operating points as long as no player is interested in their ports, and it lets a player be interested in ports of nodes that other players design.
The battery of \cref{ex:drone-least-pick} lies outside \cref{cor:owned-ports-diagram}, because it has several operating points and its supplier is interested in its price $c_2$.
{}

\subsection{Rankings of own actions}
\label{sec:computation-rankings}

The potential of the owned ports asks that the action of one player fix each value of interest.
The total cost of a bid, which adds the prices of several players, has no such owner, and neither has the price of a pack that the auxiliary player sizes to the airframe.
A weaker condition asks only that each player order its own actions in the same way whatever the other players choose.
The players of the \glsuav meet this condition in the game of stage~4 and, under payment at cost, in the $81$ games of stage~5.

\begin{definition}[Rankings of own actions]
  \label{def:own-ranking}
  Let $\dprb$ be an environment requirement of $\diagramD$ and $\auxStrategy$ an auxiliary strategy.
  For two actions $\impOf{\playerAlpha}$ and $\impOf{\playerAlpha}'$ of a player $\playerAlpha$, write $\impOf{\playerAlpha} \rankRelOf{\playerAlpha} \impOf{\playerAlpha}'$ when some actions $\actionProfileOf{-\playerAlpha}$ of the other players are such that the action profiles $\tup{\impOf{\playerAlpha}, \actionProfileOf{-\playerAlpha}}$ and $\tup{\impOf{\playerAlpha}', \actionProfileOf{-\playerAlpha}}$ satisfy $\dprb$ and
  \begin{equation*}
    \outcomeMapOf{\playerAlpha, \dprb, \auxStrategy}(\tup{\impOf{\playerAlpha}, \actionProfileOf{-\playerAlpha}}) \posetlt \outcomeMapOf{\playerAlpha, \dprb, \auxStrategy}(\tup{\impOf{\playerAlpha}', \actionProfileOf{-\playerAlpha}}).
  \end{equation*}
  The player $\playerAlpha$ \emph{ranks its actions consistently} under $\dprb$ and $\auxStrategy$ when no sequence $\impOf{\playerAlpha}^0 \rankRelOf{\playerAlpha} \impOf{\playerAlpha}^1 \rankRelOf{\playerAlpha} \cdots \rankRelOf{\playerAlpha} \impOf{\playerAlpha}^k$ of its actions with $k \geq 1$ has $\impOf{\playerAlpha}^k = \impOf{\playerAlpha}^0$.
  The \emph{ranking} of $\playerAlpha$ is then the relation $\rankLeqOf{\playerAlpha}$ on $\impSetOf{\playerAlpha}$ with $\impOf{\playerAlpha} \rankLeqOf{\playerAlpha} \impOf{\playerAlpha}'$ when $\impOf{\playerAlpha} = \impOf{\playerAlpha}'$ or some such sequence leads from $\impOf{\playerAlpha}$ to $\impOf{\playerAlpha}'$.
\end{definition}

In words, $\impOf{\playerAlpha} \rankRelOf{\playerAlpha} \impOf{\playerAlpha}'$ says that, for some choice of the other players, the environment accepts both designs and the player strictly prefers the second.
The player ranks its actions consistently when these preferences, collected over all the choices of the other players, never run in a circle.
The ranking is then a partial order on the actions of the player.
The ranking is reflexive and transitive by its definition, and two different actions that each lead to the other would close a circle.
The relation $\rankRelOf{\playerAlpha}$ compares two actions only where the environment accepts both designs, so it reads the requirement as well as the interests.
A player whose action never changes its own outcome between two feasible designs has no two actions $\impOf{\playerAlpha}$ and $\impOf{\playerAlpha}'$ with $\impOf{\playerAlpha} \rankRelOf{\playerAlpha} \impOf{\playerAlpha}'$, and its ranking is the equality of actions.

\begin{theorem}[A potential from the rankings of own actions]
  \label{thm:ranking-potential}
  \label{cor:ranking-certificates}
  Let $\dprb$ be an environment requirement of $\diagramD$ and $\auxStrategy$ an auxiliary strategy.
  When every player ranks its actions consistently under $\dprb$ and $\auxStrategy$, let $\potentialThetaOf{\dprb}$ send each action profile that satisfies $\dprb$ to itself, as an element of the product $\posetproductIndex{\playerAlpha \in \PlayersN} \tup{\impSetOf{\playerAlpha}, \rankLeqOf{\playerAlpha}}$ of the rankings, and every other action profile to $\inffeas$, which lies below every element of the product.
  Call an action profile $\actionProfile = \tupWithIndex{\impOf{\playerAlpha}}{\playerAlpha \in \PlayersN}$ that satisfies $\dprb$ \emph{optimal for the rankings} when no other action profile $\actionProfile' = \tupWithIndex{\impOf{\playerAlpha}'}{\playerAlpha \in \PlayersN}$ that satisfies $\dprb$ has $\impOf{\playerAlpha} \rankLeqOf{\playerAlpha} \impOf{\playerAlpha}'$ for every player $\playerAlpha$.
  \begin{enumerate}
    \item If every player ranks its actions consistently under $\dprb$ and $\auxStrategy$, the map $\potentialThetaOf{\dprb}$ is a potential of $\designGameOf{\diagramD}{\dprb}{\auxStrategy}$.
    \item Under the assumption of part (i), every action profile that is optimal for the rankings is a Nash equilibrium of $\designGameOf{\diagramD}{\dprb}{\auxStrategy}$.
    If every set $\impSetOf{\nodev, \playerAlpha}$ is finite and some action profile satisfies $\dprb$, such an action profile exists, and the action profiles that are optimal for the rankings are exactly the action profiles at which $\potentialThetaOf{\dprb}$ is maximal.
    \item Let each player $\playerAlpha$ have a map $\varphi_{\playerAlpha}$ from $\impSetOf{\playerAlpha}$ to a \glsposet $\posetQ_{\playerAlpha}$ with $\varphi_{\playerAlpha}(\impOf{\playerAlpha}) \posetlt \varphi_{\playerAlpha}(\impOf{\playerAlpha}')$ whenever $\impOf{\playerAlpha} \rankRelOf{\playerAlpha} \impOf{\playerAlpha}'$.
    Then every player ranks its actions consistently, and every action profile $\actionProfile = \tupWithIndex{\impOf{\playerAlpha}}{\playerAlpha \in \PlayersN}$ that satisfies $\dprb$ at which the values $\tupWithIndex{\varphi_{\playerAlpha}(\impOf{\playerAlpha})}{\playerAlpha \in \PlayersN}$ of these maps are together maximal among the action profiles that satisfy $\dprb$ is optimal for the rankings, hence a Nash equilibrium of $\designGameOf{\diagramD}{\dprb}{\auxStrategy}$.
    \item Under the assumption of \cref{thm:owned-ports-potential}, every player ranks its actions consistently, and every action profile that is optimal for the owned ports, as defined before \cref{thm:owned-ports-potential}, is optimal for the rankings.
  \end{enumerate}
\end{theorem}

\seeproof{thm:ranking-potential}
In words, when every player ranks its own actions consistently, a feasible design is a Nash equilibrium whenever no other feasible design gives every player an action that it ranks at least as high.
Finding these designs is again a multi-objective query over the actions of all the players, among the feasible designs.
Its objectives are the actions themselves, each ordered by the ranking of its player, and the query checks no deviation once the rankings are known.
By part (ii) of \cref{prop:potential-equilibria}, players who deviate one at a time, each to an action that it strictly prefers, then reach an equilibrium after finitely many deviations, when the action sets are finite.

The assumption bears on one player at a time, and it does not ask who fixes a value.
A player can be interested in a value that the actions of several players set, as long as some map of its own actions into a \glsposet, such as the price of the part that it chooses, rises with every change of its own action between two feasible designs that it strictly prefers, whatever the other players choose.
Parts (iii) and (iv) give two sufficient conditions for the assumption, such a map for each player and the owned ports of \cref{thm:owned-ports-potential}.
By part (iii), such a map shows that its player ranks its actions consistently.
The query can take the values of these maps as its objectives.
Conversely, when a player ranks its actions consistently, the identity map into its ranking is such a map.
Part (iv) shows that the rankings extend the owned ports.
The query on the rankings returns every equilibrium that the query on the owned ports returns, and it can return more, as \cref{sec:case-study-dynamics} shows on the \glsuav.

A few comments on the theorem are in order.
First, the assumption of part (i) is sufficient and not necessary for a potential.
A player who prefers one of its actions against one action of another player, and its other action against the other, does not rank its actions consistently.
The game still has a potential when no other player has a preference.
The assumption cannot simply be dropped either, as \cref{prop:co-designed-node} shows.
Second, the theorem does not by itself save the enumeration.
Finding the relations $\rankRelOf{\playerAlpha}$ from the outcomes takes the comparisons that the enumeration of \cref{prop:enumeration} makes.
The theorem saves them when the rankings follow from the diagram, through the owned ports of \cref{cor:owned-ports-diagram} or through maps as in part (iii) whose property follows from the catalogs, as for the two suppliers of \cref{ex:drone-rankings} below.
Third, the action profiles that are optimal for the rankings are some of the feasible equilibria, and in general not all of them.
An equilibrium can lie below another feasible design in the rankings.
The reason is either that the requirement or an edge blocks every deviation that a player prefers, or that a player ranks an action above its own through a preference that holds only against other actions of the other players.
The infeasible equilibria are not among them either, and the enumeration of \cref{prop:enumeration} remains the method that finds every equilibrium.

The rankings can give the equilibria of a game in which some values of interest have no owner, such as the price of the pack and the total cost in stage~4 of the \glsuav under payment at cost.
In this game, each player still orders its own actions in the same way whatever the other players choose.
The two suppliers each rank their more expensive option higher, the software firm ranks the algorithm with the larger envelope higher, and the integrator prefers neither airframe, because the large one carries more and costs more.
The rankings therefore compare only \glspluav with the same airframe.
Three of the $7$ feasible \glspluav are optimal for the rankings, since no other feasible \glsuav ranks above them, and these three are exactly the feasible Nash equilibria of the game.

\begin{example}[UAV, stage 4: rankings of own actions]
  \label{ex:drone-rankings}
  In the game of \cref{ex:drone-customer} under payment at cost, no player owns the price $c_2$ of the pack, which depends on the cells and, through the size of the pack, on the airframe.
  No player owns the total cost $c$ either.
  The battery supplier maximizes $c_2$ and the integrator minimizes $c$, so \cref{thm:owned-ports-potential} does not apply.
  Every player ranks its actions consistently.
  A pack of dense cells costs twice as much as a pack of standard cells on either airframe, so the battery supplier prefers the dense cells wherever the customer accepts both \glspluav, and never the standard ones.
  In the same way, the sensor maker prefers the LiDAR to the camera, and the software firm prefers the deep algorithm to the lite one.
  The integrator prefers neither airframe, because the large one carries more and costs more.
  The price of the cells per \SI{200}{\watthour} and the price of the sensor are maps as in part (iii) of \cref{thm:ranking-potential} for the two suppliers.
  An action profile that the customer accepts is thus optimal for the rankings when no other feasible \glsuav has the same airframe and has cells, a sensor and an algorithm that their players each rank at least as high.
  Of the $7$ feasible \glspluav, the cheapest \glsuav is not optimal, since the customer accepts the same \glsuav with the LiDAR, and neither are the three \glspluav with the large airframe that lack the LiDAR or the deep algorithm, since the customer accepts the large \glsuav with both.
  The three other feasible \glspluav are optimal for the rankings, and they are the three feasible Nash equilibria of \cref{ex:drone-customer}.
\end{example}

The rankings depend on the auxiliary strategy.
Every player still ranks its actions consistently under the midpoint and under the full budget of \cref{ex:drone-bid-spectrum}.
Under the midpoint, the battery supplier prefers neither kind of cells, because both give it \SI{2}{\priceUnit} at $\tup{\designOption{small}, \cdot, \designOption{camera}, \designOption{lite}}$, and the action profiles that are optimal for the rankings are still the three feasible equilibria.
Under the full budget, the battery supplier ranks the standard cells above the dense ones.
The integrator ranks the large airframe above the small one, because the two \glspluav with the standard cells, the camera and the lite algorithm both cost \SI{6}{\priceUnit} and the large one carries \SI{2}{\kilogram}.
The \glsuav $\tup{\designOption{large}, \allowbreak \designOption{standard}, \allowbreak \designOption{lidar}, \allowbreak \designOption{deep}}$ is then the only action profile that is optimal for the rankings, and $\tup{\designOption{small}, \allowbreak \designOption{standard}, \allowbreak \designOption{lidar}, \allowbreak \designOption{lite}}$ is a feasible equilibrium that lies below it in every ranking.
The last sentence of the example therefore holds under payment at cost and under the midpoint, and it fails under the full budget.

The rankings also bound the number of the deviations of players who improve one at a time by the number of their actions, whatever the number of the action profiles.

\begin{corollary}[Improving deviations under consistent rankings]
  \label{cor:ranking-dynamics}
  Let $\dprb$ be an environment requirement of $\diagramD$ and $\auxStrategy$ an auxiliary strategy, let every set $\impSetOf{\nodev, \playerAlpha}$ be finite, and let $\deviationBound \defeq \sum_{\playerAlpha \in \PlayersN} (\cardOf{\impSetOf{\playerAlpha}} - 1)$.
  Call a sequence of action profiles \emph{improving} when each action profile after the first is a deviation of one player from the action profile before it that gives this player a strictly larger outcome.
  \begin{enumerate}
    \item If every player ranks its actions consistently under $\dprb$ and $\auxStrategy$, every improving sequence has at most $\deviationBound + 1$ deviations, and at most $\deviationBound$ when its first action profile satisfies $\dprb$.
    \item Under the assumption of part (i), consider a search that starts at any action profile and, as long as some player has a deviation from the current action profile that gives it a strictly larger outcome, moves to such a deviation.
    Assume that the search evaluates the game only at its first action profile and at action profiles that differ from an action profile that it visits in the action of exactly one player.
    Then the search ends at a Nash equilibrium of $\designGameOf{\diagramD}{\dprb}{\auxStrategy}$ after it has evaluated the game at no more than $(\deviationBound + 1)^2$ distinct action profiles.
    The equilibrium satisfies $\dprb$ when the first action profile does.
    \item Every player ranks its actions consistently under $\dprb$ and $\auxStrategy$ if and only if $\designGameOf{\diagramD}{\dprb}{\auxStrategy}$ has a potential that sends each action profile $\tupWithIndex{\impOf{\playerAlpha}}{\playerAlpha \in \PlayersN}$ that satisfies $\dprb$ to $\tupWithIndex{\varphi_{\playerAlpha}(\impOf{\playerAlpha})}{\playerAlpha \in \PlayersN}$, for maps $\varphi_{\playerAlpha}$ from $\impSetOf{\playerAlpha}$ to \glsplposet $\posetQ_{\playerAlpha}$, and every other action profile to an element $\inffeas$ that lies below every element of the product of these \glsplposet.
  \end{enumerate}
\end{corollary}

\seeproof{cor:ranking-dynamics}
In words, when every player ranks its own actions consistently, the players reach an equilibrium after at most as many deviations as they have actions.
A search for an equilibrium then evaluates the game at no more than $(\deviationBound + 1)^2$ action profiles, which is at most the square of the number of the actions when the game has a player.
The number of the action profiles is the product of the numbers of the actions of the players, which grows exponentially with the number of the players who have at least two actions.
Each evaluation decides whether an action profile satisfies $\dprb$ and, when it does, computes the valuation that the auxiliary strategy takes there.
\Cref{sec:discussion-computation} discusses the runs that an evaluation needs when a solver or a simulation gives the \glspldp of the nodes.

The search may start at any action profile, and it ends at a feasible design when it starts at one.
When the environment accepts some design, a co-design query over the actions of all the players finds such a first action profile, at a cost that the bound does not count.

The corollary does not contradict \cref{lem:hardness}.
Every co-design game in which every player ranks its actions consistently has an equilibrium, so the question of \cref{lem:hardness} has the answer yes on these games.
With a player who ranks its actions inconsistently, the search need not end, as on the game of \cref{prop:co-designed-node}, which has no Nash equilibrium.
By part (i), an improving sequence with more than $\deviationBound + 1$ deviations proves that some player ranks its actions inconsistently.
By part (iii), the assumption holds exactly when the game has a potential that sends each action profile that satisfies $\dprb$ to a tuple whose entry for each player depends on the action of that player alone, and every other action profile to an element below every element of the product of the \glsplposet of the entries.

An improving sequence is a sequence of one game $\designGameOf{\diagramD}{\dprb}{\auxStrategy}$, and the bound and the potential do not hold for a sequence that evaluates its steps under different auxiliary strategies.
Consider the battery supplier of stage~4 at $\tup{\designOption{small}, \cdot, \designOption{camera}, \designOption{lite}}$.
Its move from the standard to the dense cells raises its revenue from \SIrange{1}{2}{\priceUnit} under payment at cost, and the move back raises it from \SIrange{2}{3}{\priceUnit} under the full budget.
A sequence that alternates the two auxiliary strategies therefore returns to its first action profile after two steps and never ends, while under each auxiliary strategy alone the battery supplier makes one improving move and stops.

The search of part (ii) of \cref{cor:ranking-dynamics} can find an equilibrium of a game that has far more action profiles than the search evaluates, as in a constructed family of tenders.
An integrator chooses the size of a system, and each supplier chooses the grade of its part, whose price grows with the grade and with the size.
The customer accepts a larger total cost for a larger system.
No player sets a price alone, but the integrator always prefers a larger size and each supplier a higher grade, so each deviation of a search from a feasible design moves one player up its own ranking.
The number of the deviations therefore grows at most linearly with the number of the suppliers, and the number of the evaluated action profiles at most quadratically, while the number of the action profiles of the game grows exponentially.
With $40$ suppliers, the search that the example describes ends at a feasible Nash equilibrium after it has evaluated the game at $3364$ of about $3.6 \cdot 10^{24}$ action profiles.

\begin{example}[A family of tenders with many suppliers]
  \label{ex:tender-scale}
  An integrator chooses the size $s \in \set{1, 2, 3}$ of a system, which is its payload and which each of $n \geq 1$ suppliers must serve.
  Supplier $j$ chooses one of four grades $g_j \in \set{0, 1, 2, 3}$ of its part, whose price is $(1 + g_j) s$, and a bid adds the $n$ prices to the total cost.
  The customer accepts a payload of at least $1$ at a total cost of at most $2n$, a payload of at least $2$ at a total cost of at most $5n$, and a payload of at least $3$ at a total cost of at most $9n$.
  The integrator maximizes the payload, and each supplier maximizes its price.
  The auxiliary player sizes each part to the size $s$ and pays each supplier the price of its part, so that the total cost is the sum of the $n$ prices.
  No player owns a price, which depends on the grade and on the size, so \cref{thm:owned-ports-potential} does not apply.
  Every player ranks its actions consistently, the integrator by the size and, for $n \geq 2$, each supplier by the grade, and $\deviationBound = 3n + 2$.
  With one supplier, the customer accepts no design with the grade $3$, so the ranking of the supplier does not compare this grade with the others.
  The game has $3 \cdot 4^n$ action profiles.
  Consider the search of part (ii) of \cref{cor:ranking-dynamics} that starts at the action profile of the smallest size and the lowest grades.
  At each action profile, the search tries the deviations of the integrator and then those of the suppliers in their order, with the actions of each player in increasing order, and moves to the first deviation that gives its player a strictly larger outcome.
  For $n = 10$, it reaches a feasible Nash equilibrium after $22$ deviations and evaluations of the game at $244$ distinct action profiles, of about $3.1 \cdot 10^{6}$ action profiles.
  For $n = 20$, it takes $42$ deviations and evaluations at $884$ distinct action profiles, of about $3.3 \cdot 10^{12}$, and for $n = 40$, it takes $82$ deviations and evaluations at $3364$ distinct action profiles, of about $3.6 \cdot 10^{24}$.
  In each case, the integrator ends at the largest size, and the suppliers take all that the customer accepts, with the total cost at $9n$.
  For $n = 4$, the enumeration of the $768$ action profiles confirms that the action profile reached is one of the $31$ feasible Nash equilibria.
\end{example}

\Cref{sec:case-study-dynamics} applies \cref{cor:ranking-dynamics} to the $81$ games of stage~5 of the \glsuav, and \cref{sec:discussion-computation} uses the tender to discuss nodes that a solver or a simulation computes.
{}

%% file: sections/appendix-proofs.tex
\section{Proofs}
\label{sec:proofs}

\InputIfFileExists{sections/proofs/diagram-games}{}{}
\InputIfFileExists{sections/proofs/equilibria}{}{}
\InputIfFileExists{sections/proofs/computation}{}{}
\InputIfFileExists{sections/proofs/co-design-games}{}{}
\InputIfFileExists{sections/proofs/composition}{}{}
\InputIfFileExists{sections/proofs/extension-coalitions}{}{}
\InputIfFileExists{sections/proofs/extension-order-of-moves}{}{}

\InputIfFileExists{sections/proofs/extension-several-requirements}{}{}
\InputIfFileExists{sections/proofs/structural}{}{}
\InputIfFileExists{sections/proofs/strategies}{}{}
\InputIfFileExists{sections/proofs/strategies-from-games}{}{}
\InputIfFileExists{sections/proofs/strategies-from-equilibria}{}{}
\InputIfFileExists{sections/proofs/strategies-from-computation}{}{}
\InputIfFileExists{sections/proofs/strategies-from-composition}{}{}

%% file: sections/proofs/diagram-games.tex
\subsection{Proofs of the results on games from diagrams}
\label{sec:proofs-diagram-games}

This subsection proves the results of \cref{sec:games-from-diagrams}.
Throughout, $\diagramD$ is a co-design diagram with players and interests as in \cref{ownership-careness}.
Each realization $\realize_\nodev(\impi)$ is an upper set of $\funPosetFof{\nodev}^\op \posetproduct \resPosetRof{\nodev}$, and each environment requirement $\dprb$ is an upper set of $\resPosetR^\op \posetproduct \funPosetF$, so that a functionality and a resource that $\dprb$ accepts stay accepted when the resource decreases and the functionality increases.

\begin{proof}[\cref{prop:mirrored-port}]\prooflabel{prop:mirrored-port}
  We prove the lemma for a resource port $\portq = \tup{\nodev, l}$, and we then point out the changes for a functionality port.

  The diagram $\diagramD'$ is a co-design diagram with players and interests.
  Let $\tup{\tup{\poselxF, \posely}, \poselxR} \in \realize_\nodev'(\impi)$, and let $\poselxF' \posetleq \poselxF$, $\posely' \posetleq \posely$ and $\poselxR \posetleq \poselxR'$.
  Then $\tup{\poselxF', \poselxR'} \in \realize_\nodev(\impi)$, because $\realize_\nodev(\impi)$ is an upper set, and $\posely' \posetleq \posely \posetleq \projOf{l}(\poselxR) \posetleq \projOf{l}(\poselxR')$, so $\tup{\tup{\poselxF', \posely'}, \poselxR'} \in \realize_\nodev'(\impi)$.
  Hence $\realize_\nodev'(\impi)$ is a \glsdp.
  The mirrored port is not exposed, so the system-level \glsplposet and the environment requirements of $\diagramD'$ are those of $\diagramD$.

  A valuation of $\diagramD'$ is a pair $\tup{\portVals, \posely}$ of a valuation $\portVals$ of $\diagramD$ and a value $\posely \in \resPosetRof{\portq}$ at $\mirrorPortOf{\portq}$.
  The node condition at $\nodev$ holds for $\tup{\portVals, \posely}$ exactly when it holds for $\portVals$ in $\diagramD$ and $\posely \posetleq \portVal{\portq}$.
  The node conditions at the other nodes, the edges and the requirement do not involve $\mirrorPortOf{\portq}$, since $\mirrorPortOf{\portq}$ lies on no edge and is not exposed.
  Hence
  \begin{equation*}
    \portValSetOf{\actionProfile, \dprb}' = \setWithArg{\tup{\portVals, \posely}}{\portVals \in \portValSetOf{\actionProfile, \dprb} \text{ and } \posely \posetleq \portVal{\portq}}.
  \end{equation*}

  Part (i) follows, because $\portVals \in \portValSetOf{\actionProfile, \dprb}$ gives $\tup{\portVals, \portVal{\portq}} \in \portValSetOf{\actionProfile, \dprb}'$, and every element of $\portValSetOf{\actionProfile, \dprb}'$ has its first entry in $\portValSetOf{\actionProfile, \dprb}$.

  For part (ii), the valuation $\auxStrategy'(\actionProfile, \dprb) = \tup{\auxStrategy(\actionProfile, \dprb), \auxStrategy(\actionProfile, \dprb)_{\portq}}$ lies in $\portValSetOf{\actionProfile, \dprb}'$ by the characterization above, and by part (i) the map $\auxStrategy'$ is defined at exactly the action profiles and requirements at which an auxiliary strategy of $\diagramD'$ must be defined.
  A player $\playerAlpha$ who does not maximize $\portq$ has the same ports of interest and the same outcome \glsposet in the two diagrams, and $\auxStrategy'(\actionProfile, \dprb)$ agrees with $\auxStrategy(\actionProfile, \dprb)$ at these ports.
  In $\diagramD'$, a player $\playerAlpha$ who maximizes $\portq$ is interested in $\mirrorPortOf{\portq}$ in place of $\portq$, with the same interest.
  The port $\mirrorPortOf{\portq}$ carries the \glsposet $\resPosetRof{\portq}$ of $\portq$, so $\portPosetOf{\playerAlpha, \mirrorPortOf{\portq}} = \portPosetOf{\playerAlpha, \portq}$, and the outcome \glsposet of $\playerAlpha$ in $\diagramD'$ is the one in $\diagramD$ with $\mirrorPortOf{\portq}$ in place of $\portq$.
  The value of $\auxStrategy'(\actionProfile, \dprb)$ at $\mirrorPortOf{\portq}$ is the value of $\auxStrategy(\actionProfile, \dprb)$ at $\portq$, and the two valuations agree at the other ports.

  For a functionality port $\portp = \tup{\nodev, k}$, the same steps apply with the inequalities at the mirrored port reversed.
  Let $\tup{\poselxF, \tup{\poselxR, \posely}} \in \realize_\nodev'(\impi)$, and let $\poselxF' \posetleq \poselxF$, $\poselxR \posetleq \poselxR'$ and $\posely \posetleq \posely'$.
  Then $\tup{\poselxF', \poselxR'} \in \realize_\nodev(\impi)$ and $\projOf{k}(\poselxF') \posetleq \projOf{k}(\poselxF) \posetleq \posely \posetleq \posely'$, so $\realize_\nodev'(\impi)$ is a \glsdp.
  The valuations of $\diagramD'$ that $\actionProfile$ admits and that meet $\dprb$ are the valuations $\tup{\portVals, \posely}$ with $\portVals \in \portValSetOf{\actionProfile, \dprb}$ and $\portVal{\portp} \posetleq \posely$, and parts (i) and (ii) follow as above with $\posely = \portVal{\portp}$.
  The players who minimize $\portp$ take the place of the players who maximize $\portq$, and each of them has $\portPosetOf{\playerAlpha, \mirrorPortOf{\portp}} = \resPosetRof{\mirrorPortOf{\portp}}^\op = \funPosetFof{\portp}^\op = \portPosetOf{\playerAlpha, \portp}$.
\end{proof}

%% file: sections/proofs/equilibria.tex
\subsection{Proofs of the results on design games and their equilibria}

\begin{proof}[\cref{lem:profitable-deviations-feasible}]\prooflabel{lem:profitable-deviations-feasible}
  Let $\actionProfile'$ be a profitable deviation of a player $\playerBeta$ from $\actionProfile$.
  Then $\outcomeMapOf{\playerBeta, \dprb, \auxStrategy}(\actionProfile) \posetlt \outcomeMapOf{\playerBeta, \dprb, \auxStrategy}(\actionProfile')$.
  The outcome $\inffeas$ lies below every outcome of $\playerBeta$, so no outcome lies strictly below $\inffeas$, and $\outcomeMapOf{\playerBeta, \dprb, \auxStrategy}(\actionProfile') \neq \inffeas$.
  By \cref{def:game-from-diagram-and-environment-requirement}, the action profile $\actionProfile'$ then satisfies $\dprb$.
  In a sequence of profitable deviations, every action profile after the first is a profitable deviation from the action profile before it, so it satisfies $\dprb$.
  A sequence that ends at an action profile that does not satisfy $\dprb$ therefore has no action profile after the first.
\end{proof}
{}

\begin{proof}[\cref{lem:universality}]\prooflabel{lem:universality}
  Let $\diagramD_{\sharedSetK}$ have one node $\nodev$, no edges and every port exposed.
  The node $\nodev$ has one functionality port $\portp_{\playerAlpha}$ with the \glsposet $\outcomeSpaceOf{\playerAlpha}$ for each player $\playerAlpha$ and one resource port $\portq_{\sharedSetK}$ with the \glsposet $\set{0, 1}$ ordered by $0 \posetlt 1$, so $\funPosetF = \posetproductIndex{\playerAlpha \in \PlayersN} \outcomeSpaceOf{\playerAlpha}$ and $\resPosetR = \set{0, 1}$.
  Each player $\playerAlpha$ has the actions $\impSetOf{\nodev, \playerAlpha} \defeq \actionSpaceAOf{\playerAlpha}$ at $\nodev$, a nonempty set as \cref{ownership-careness} asks, so the implementations of $\nodev$ are the action profiles.
  The action set $\impSetOf{\playerAlpha}$ of $\playerAlpha$ is the product of $\impSetOf{\nodev, \playerAlpha}$ over the single node $\nodev$, which we identify with $\actionSpaceAOf{\playerAlpha}$, as we identify a tuple with one entry with that entry.
  The implementation $\actionProfile$ realizes the upper closure of the single operating point that provides $\tupWithIndex{\outcomeMapOf{\playerAlpha}(\actionProfile)}{\playerAlpha \in \PlayersN}$ and requires $0$ at $\portq_{\sharedSetK}$ when $\actionProfile \in \sharedSetK$ and $1$ otherwise, so $\nodev$ has one operating point per implementation.
  Each player $\playerAlpha$ is interested in $\portp_{\playerAlpha}$ alone and maximizes it, so its outcome \glsposet is the product of $\portPosetOf{\playerAlpha, \portp_{\playerAlpha}} = \outcomeSpaceOf{\playerAlpha}$ over the single port $\portp_{\playerAlpha}$, which we identify with $\outcomeSpaceOf{\playerAlpha}$ in the same way.
  No player is interested in $\portq_{\sharedSetK}$.
  Let $\dprb_{\sharedSetK}$ accept a functionality and a resource exactly when the value at $\portq_{\sharedSetK}$ is $0$.
  The set $\dprb_{\sharedSetK}$ is an upper set of $\resPosetR^\op \posetproduct \funPosetF$, because $0$ is the least element of $\set{0, 1}$, so it is an environment requirement.

  At every action profile $\actionProfile$, let $\catalogValsOf{\actionProfile}$ be the valuation that takes the single operating point of $\actionProfile$; it gives each port $\portp_{\playerAlpha}$ the value $\outcomeMapOf{\playerAlpha}(\actionProfile)$ and the port $\portq_{\sharedSetK}$ the value that the operating point of $\actionProfile$ requires.
  Let $\auxStrategy$ send each action profile $\actionProfile$ and each environment requirement $\dprb$ with $\portValSetOf{\actionProfile, \dprb} \neq \emptySet$ to $\catalogValsOf{\actionProfile}$, so that $\auxStrategy$ is the auxiliary strategy that takes the single operating point of the implementation, which \cref{sec:equilibria-optimal-designs} shows to be an auxiliary strategy.
  Part (i) holds by the construction.

  For part (ii), a valuation that $\actionProfile$ admits has a value at $\portq_{\sharedSetK}$ at least the requirement of the operating point, and the valuation $\catalogValsOf{\actionProfile}$ is admitted, so some valuation meets $\dprb_{\sharedSetK}$ exactly when $\actionProfile \in \sharedSetK$.
  For $\actionProfile \in \sharedSetK$, the auxiliary strategy selects $\catalogValsOf{\actionProfile}$, and the outcome of $\playerAlpha$ is $\outcomeMapOf{\playerAlpha}(\actionProfile)$.

  For part (iii), an action profile $\actionProfile \in \sharedSetK$ is a Nash equilibrium exactly when no player strictly gains by a deviation that stays in $\sharedSetK$, because a deviation outside $\sharedSetK$ gives the outcome $\inffeas$.
  The last condition is the definition of a generalized Nash equilibrium with the shared constraint $\sharedSetK$.
  The statement on the infeasible equilibria is \cref{rem:feasible-and-infeasible-equilibria}, since the action profiles that do not satisfy $\dprb_{\sharedSetK}$ are those outside $\sharedSetK$.

  For part (iv), every action profile satisfies $\dprb_{\sharedSetK}$ when $\sharedSetK$ holds every action profile, and the outcome of $\playerAlpha$ at $\actionProfile$ is $\outcomeMapOf{\playerAlpha}(\actionProfile)$ by part (ii).
  The outcome $\inffeas$ occurs at no action profile, and the order of $\outcomeSpaceOf{\playerAlpha} \setsum \set{\inffeas}$ restricts to the order of $\outcomeSpaceOf{\playerAlpha}$.
  A player therefore strictly prefers a deviation in one game exactly when it does in the other, and the two games have the same Nash equilibria.
\end{proof}
{}

\begin{proof}[\cref{lem:least-resource-query}]\prooflabel{lem:least-resource-query}
  For part (i), write $\poselxR^\star \defeq \auxStrategy(\actionProfile, \dprb)_{\PortsPOfRes}$.
  The valuation $\auxStrategy(\actionProfile, \dprb)$ lies in $\portValSetOf{\actionProfile, \dprb}$, so $\poselxR^\star \in \setOfResources{\actionProfile, \dprb}$.
  The auxiliary strategy takes the least system-level resource at $\tup{\actionProfile, \dprb}$, so $\poselxR^\star \posetleq \portVal{\PortsPOfRes}$ for every $\portVals \in \portValSetOf{\actionProfile, \dprb}$, and $\poselxR^\star$ is the least element of $\setOfResources{\actionProfile, \dprb}$.
  If $\poselxR^\star \in \Min \setOfResources{\dprb}$, then $\poselxR^\star$ lies in $\setOfResources{\actionProfile, \dprb} \setIntersection \Min \setOfResources{\dprb}$, which is therefore nonempty.
  Conversely, let $\poselxR \in \setOfResources{\actionProfile, \dprb} \setIntersection \Min \setOfResources{\dprb}$.
  The least element gives $\poselxR^\star \posetleq \poselxR$, and $\poselxR^\star \in \setOfResources{\actionProfile, \dprb} \subseteq \setOfResources{\dprb}$, so the minimality of $\poselxR$ gives $\poselxR^\star = \poselxR$, and $\poselxR^\star \in \Min \setOfResources{\dprb}$.

  For part (ii), the resource criterion has the ports $\PortsPOfRes$ and the \glsposet $\portPosetOf{\PortsPOfRes} = \resPosetR^\op$, so an action profile $\actionProfile'$ that satisfies $\dprb$ improves an action profile $\actionProfile$ that satisfies $\dprb$ for it exactly when $\auxStrategy(\actionProfile', \dprb)_{\PortsPOfRes}$ lies strictly below $\auxStrategy(\actionProfile, \dprb)_{\PortsPOfRes}$ in $\resPosetR$.
  Let $\actionProfile$ be an action profile with $\setOfResources{\actionProfile, \dprb} \setIntersection \Min \setOfResources{\dprb} \neq \emptySet$.
  Then $\setOfResources{\actionProfile, \dprb}$ is nonempty, so $\actionProfile$ satisfies $\dprb$, and $\auxStrategy(\actionProfile, \dprb)_{\PortsPOfRes} \in \Min \setOfResources{\dprb}$ by part (i).
  An action profile $\actionProfile'$ that satisfies $\dprb$ has $\auxStrategy(\actionProfile', \dprb)_{\PortsPOfRes} \in \setOfResources{\dprb}$, which does not lie strictly below this minimal element, so $\actionProfile$ is a best design of the resource criterion.
  Conversely, let $\actionProfile$ be a best design of the resource criterion, and let $\poselxR \in \setOfResources{\dprb}$ satisfy $\poselxR \posetleq \auxStrategy(\actionProfile, \dprb)_{\PortsPOfRes}$.
  Some action profile $\actionProfile'$ has $\poselxR \in \setOfResources{\actionProfile', \dprb}$, so $\actionProfile'$ satisfies $\dprb$, and part (i) at $\actionProfile'$ gives $\auxStrategy(\actionProfile', \dprb)_{\PortsPOfRes} \posetleq \poselxR \posetleq \auxStrategy(\actionProfile, \dprb)_{\PortsPOfRes}$.
  The action profile $\actionProfile'$ does not improve the best design $\actionProfile$, so $\auxStrategy(\actionProfile', \dprb)_{\PortsPOfRes} = \auxStrategy(\actionProfile, \dprb)_{\PortsPOfRes}$, and $\poselxR = \auxStrategy(\actionProfile, \dprb)_{\PortsPOfRes}$ by antisymmetry.
  Since $\auxStrategy(\actionProfile, \dprb)_{\PortsPOfRes} \in \setOfResources{\actionProfile, \dprb} \subseteq \setOfResources{\dprb}$, it is a minimal element of $\setOfResources{\dprb}$ that lies in $\setOfResources{\actionProfile, \dprb}$, so $\setOfResources{\actionProfile, \dprb} \setIntersection \Min \setOfResources{\dprb} \neq \emptySet$.
\end{proof}

\begin{proof}[\cref{thm:shared-criterion-equilibrium}]\prooflabel{thm:shared-criterion-equilibrium}
  Suppose by way of contradiction that a player $\playerAlpha$ has an action $\impOf{\playerAlpha}'$ such that the action profile $\actionProfile' \defeq \tup{\impOf{\playerAlpha}', \actionProfileOf{-\playerAlpha}}$ gives $\playerAlpha$ a strictly larger outcome than $\actionProfile$ in $\designGameOf{\diagramD}{\dprb}{\auxStrategy}$.
  The action $\impOf{\playerAlpha}'$ differs from $\impOf{\playerAlpha}$, because the same action gives the same outcome.
  The outcome of $\playerAlpha$ at $\actionProfile$ lies in $\outcomeSpaceOf{\playerAlpha}$, and $\inffeas$ lies below it, so the outcome at $\actionProfile'$ is not $\inffeas$, and $\actionProfile'$ satisfies $\dprb$.
  Hence $\playerAlpha$ has an action $\impOf{\playerAlpha}' \neq \impOf{\playerAlpha}$ such that $\tup{\impOf{\playerAlpha}', \actionProfileOf{-\playerAlpha}}$ satisfies $\dprb$, so it has the properties (i) and (ii).

  At an action profile that satisfies $\dprb$, the outcome of $\playerAlpha$ is the tuple of the values of the picked valuation at the ports of $\interestPortsOf{\playerAlpha}$, compared port by port in the \glsplposet $\portPosetOf{\playerAlpha, \portp}$.
  By property (i), the set $\interestPortsOf{\playerAlpha}$ is the disjoint union of $\criterionPorts$ and $\interestPortsOf{\playerAlpha} \setminus \criterionPorts$, and $\portPosetOf{\playerAlpha, \portq} = \portPosetOf{\criterionPorts, \portq}$ for every $\portq \in \criterionPorts$.
  The strictly larger outcome at $\actionProfile'$ therefore gives three facts.
  First, $\auxStrategy(\actionProfile, \dprb)_{\criterionPorts} \posetleq \auxStrategy(\actionProfile', \dprb)_{\criterionPorts}$ in $\portPosetOf{\criterionPorts}$.
  Second, $\auxStrategy(\actionProfile, \dprb)_{\interestPortsOf{\playerAlpha} \setminus \criterionPorts} \posetleq \auxStrategy(\actionProfile', \dprb)_{\interestPortsOf{\playerAlpha} \setminus \criterionPorts}$.
  Third, the two outcomes differ at some port of $\interestPortsOf{\playerAlpha}$.

  The action profile $\actionProfile'$ satisfies $\dprb$ and $\actionProfile$ is a best design of $\criterionFunc$, so the first inequality is not strict, and $\auxStrategy(\actionProfile', \dprb)_{\criterionPorts} = \auxStrategy(\actionProfile, \dprb)_{\criterionPorts}$.
  The two outcomes thus differ at a port of $\interestPortsOf{\playerAlpha} \setminus \criterionPorts$, and the second inequality is strict.
  This contradicts property (ii) at the action profile $\actionProfile'$.
  Hence no player has an action that gives it a strictly larger outcome, and $\actionProfile$ is a Nash equilibrium of $\designGameOf{\diagramD}{\dprb}{\auxStrategy}$.
\end{proof}

\begin{proof}[\cref{thm:optimal-design-equilibrium}]\prooflabel{thm:optimal-design-equilibrium}
  We apply \cref{thm:shared-criterion-equilibrium} to the resource criterion, whose ports are $\criterionPorts = \PortsPOfRes$ with $\criterionFunc(\portq) = \min$ for every $\portq \in \PortsPOfRes$, so that $\portPosetOf{\criterionPorts} = \posetproductIndex{\portq \in \PortsPOfRes} \resPosetRof{\portq}^\op = \resPosetR^\op$.
  An action profile $\actionProfile'$ that satisfies $\dprb$ has $\auxStrategy(\actionProfile', \dprb)_{\PortsPOfRes} \in \setOfResources{\actionProfile', \dprb} \subseteq \setOfResources{\dprb}$.
  A strict inequality $\auxStrategy(\actionProfile, \dprb)_{\criterionPorts} \posetlt \auxStrategy(\actionProfile', \dprb)_{\criterionPorts}$ in $\resPosetR^\op$ would put $\auxStrategy(\actionProfile', \dprb)_{\PortsPOfRes}$ strictly below $\auxStrategy(\actionProfile, \dprb)_{\PortsPOfRes}$ in $\resPosetR$, which the minimality of $\auxStrategy(\actionProfile, \dprb)_{\PortsPOfRes}$ in $\setOfResources{\dprb}$ excludes.
  The action profile $\actionProfile$ is therefore a best design of the resource criterion under $\dprb$ and $\auxStrategy$.

  Let $\playerAlpha$ be a player with an action $\impOf{\playerAlpha}' \neq \impOf{\playerAlpha}$ such that $\tup{\impOf{\playerAlpha}', \actionProfileOf{-\playerAlpha}}$ satisfies $\dprb$.
  Property (i) of the corollary says that $\criterionPorts \subseteq \interestPortsOf{\playerAlpha}$ and $\interestFunc(\playerAlpha)(\portq) = \criterionFunc(\portq)$ for every $\portq \in \criterionPorts$, which is property (i) of the theorem.
  The set $\interestPortsOf{\playerAlpha} \setminus \criterionPorts$ is $\otherInterestPortsOf{\playerAlpha}$, so property (ii) of the corollary is property (ii) of the theorem.
  By \cref{thm:shared-criterion-equilibrium}, $\actionProfile$ is a Nash equilibrium of $\designGameOf{\diagramD}{\dprb}{\auxStrategy}$.
  The proof of the theorem uses property (ii) only at the action profile that $\playerAlpha$ reaches from $\actionProfile$ by changing its own action, and so does this proof.
\end{proof}
{}

\begin{proof}[\cref{cor:pareto-designs-equilibria}]\prooflabel{cor:pareto-designs-equilibria}
  The trade-off criterion has the ports $\criterionPorts = \PortsPOfFun \setsum \PortsPOfRes$, with $\criterionFunc(\portq) = \max$ for $\portq \in \PortsPOfFun$ and $\criterionFunc(\portq) = \min$ for $\portq \in \PortsPOfRes$.
  In $\portPosetOf{\criterionPorts}$, the inequality $\auxStrategy(\actionProfile, \dprb)_{\criterionPorts} \posetlt \auxStrategy(\actionProfile', \dprb)_{\criterionPorts}$ says that $\auxStrategy(\actionProfile', \dprb)$ provides at least as much at every exposed functionality port, requires at most as much at every exposed resource port, and differs from $\auxStrategy(\actionProfile, \dprb)$ at an exposed port.
  A Pareto-optimal design of $\dprb$ under $\auxStrategy$ is thus a best design of the trade-off criterion, which is what \cref{thm:shared-criterion-equilibrium} asks of $\actionProfile$.
  Every player with an action $\impOf{\playerAlpha}' \neq \impOf{\playerAlpha}$ such that $\tup{\impOf{\playerAlpha}', \actionProfileOf{-\playerAlpha}}$ satisfies $\dprb$ has $\interestPortsOf{\playerAlpha} = \criterionPorts$ with the directions of $\criterionFunc$, so it has property (i), and property (ii) holds because $\interestPortsOf{\playerAlpha} \setminus \criterionPorts$ is empty.
  By \cref{thm:shared-criterion-equilibrium}, the design is a Nash equilibrium.
\end{proof}
{}

\begin{proof}[\cref{cor:own-resources-one-operating-point}]\prooflabel{cor:own-resources-one-operating-point}
  Let $\diagramD'$ differ from $\diagramD$ in the interest function alone, so that each player $\playerAlpha$ of the assumption also minimizes every exposed resource port of the nodes that it does not design, and every other player keeps its interests.
  The admitted valuations, the auxiliary strategies and the best designs of the resource criterion do not depend on the interests, so $\auxStrategy$ is an auxiliary strategy of $\diagramD'$, and $\actionProfile$ is a best design of the resource criterion under $\dprb$ and $\auxStrategy$ in $\diagramD'$ as well.
  In $\diagramD'$, each player $\playerAlpha$ of the assumption is interested in exactly the exposed resource ports and minimizes each of them, so it has property (i) of \cref{thm:shared-criterion-equilibrium} for the resource criterion, and property (ii) holds because $\interestPortsOf{\playerAlpha} \setminus \PortsPOfRes$ is empty.
  The players with an action $\impOf{\playerAlpha}' \neq \impOf{\playerAlpha}$ such that $\tup{\impOf{\playerAlpha}', \actionProfileOf{-\playerAlpha}}$ satisfies $\dprb$ are the same in the two diagrams, and each of them is a player of the assumption, so $\actionProfile$ is a Nash equilibrium of $\designGameOf{\diagramD'}{\dprb}{\auxStrategy}$ by \cref{thm:shared-criterion-equilibrium}.

  The two games have the same Nash equilibrium $\actionProfile$, because each player strictly prefers the same deviations from $\actionProfile$ in both.
  A player outside the assumption reaches from $\actionProfile$ only action profiles that do not satisfy $\dprb$, which give it the outcome $\inffeas$ in both games.
  Let $\playerAlpha$ be a player of the assumption, and let $\actionProfile' \defeq \tup{\impOf{\playerAlpha}', \actionProfileOf{-\playerAlpha}}$ satisfy $\dprb$.
  The action profiles $\actionProfile$ and $\actionProfile'$ give the same implementation to every node that $\playerAlpha$ does not design, so the valuations that $\auxStrategy$ selects at the two action profiles agree at the ports of these nodes, which are the ports that $\diagramD'$ adds to the ports of interest of $\playerAlpha$.
  The outcome of $\playerAlpha$ thus rises strictly from $\actionProfile$ to $\actionProfile'$ in $\diagramD'$ exactly when it does in $\diagramD$, and a deviation to an action profile that does not satisfy $\dprb$ gives $\playerAlpha$ the outcome $\inffeas$ in both games.
  Hence $\actionProfile$ is a Nash equilibrium of $\designGameOf{\diagramD}{\dprb}{\auxStrategy}$.
\end{proof}

\begin{proof}[\cref{lem:equilibria-best-designs}]\prooflabel{lem:equilibria-best-designs}
  Let $\playerAlpha$ be a player who has $\criterionFunc$ as its interest.
  Then $\interestPortsOf{\playerAlpha} = \criterionPorts$ and $\portPosetOf{\playerAlpha, \portq} = \portPosetOf{\criterionPorts, \portq}$ for every $\portq \in \criterionPorts$, so the outcome of $\playerAlpha$ at an action profile $\actionProfile'$ that satisfies $\dprb$ is $\auxStrategy(\actionProfile', \dprb)_{\criterionPorts}$, compared in $\portPosetOf{\criterionPorts}$.
  Let $\actionProfile' \defeq \tup{\impOf{\playerAlpha}', \actionProfileOf{-\playerAlpha}}$ for an action $\impOf{\playerAlpha}'$ of $\playerAlpha$.
  If $\actionProfile'$ does not satisfy $\dprb$, it gives $\playerAlpha$ the outcome $\inffeas$, which lies below the outcome of $\playerAlpha$ at $\actionProfile$, because $\actionProfile$ satisfies $\dprb$.
  If $\actionProfile'$ satisfies $\dprb$, it gives $\playerAlpha$ a strictly larger outcome than $\actionProfile$ exactly when it improves $\actionProfile$ for $\criterionFunc$ under $\auxStrategy$.
  Hence $\playerAlpha$ has a profitable deviation from $\actionProfile$ if and only if $\playerAlpha$ improves $\actionProfile$ for $\criterionFunc$ under $\auxStrategy$.

  For part (i), the player who improves $\actionProfile$ has a profitable deviation from $\actionProfile$ by the first paragraph, so $\actionProfile$ is not a Nash equilibrium.

  For part (ii), every player has $\criterionFunc$ as its interest, so by the first paragraph a player has a profitable deviation from $\actionProfile$ exactly when it improves $\actionProfile$, and $\actionProfile$ is a Nash equilibrium exactly when no player improves it.
  If $\actionProfile$ is a best design, no action profile that satisfies $\dprb$ improves it, so no player improves it, and $\actionProfile$ is a Nash equilibrium.
\end{proof}
{}

\begin{proof}[\cref{prop:optimal-designs-equilibria}]\prooflabel{prop:optimal-designs-equilibria}
  A player $\playerAlpha$ with $\interestPortsOf{\playerAlpha} = \PortsPOfRes$ that minimizes each port of $\PortsPOfRes$ has the outcome \glsposet $\outcomeSpaceOf{\playerAlpha} = \posetproductIndex{\portq \in \PortsPOfRes} \resPosetRof{\portq}^\op = \resPosetR^\op$, and its outcome at an action profile $\actionProfile$ that satisfies $\dprb$ is $\auxStrategy(\actionProfile, \dprb)_{\PortsPOfRes}$.
  For two action profiles $\actionProfile$ and $\actionProfile'$ that satisfy $\dprb$, the outcome of such a player is therefore strictly larger at $\actionProfile'$ than at $\actionProfile$ exactly when $\actionProfile'$ improves $\actionProfile$ for the resource criterion under $\auxStrategy$.

  For part (i), let $\actionProfile$ be a best design of the resource criterion under $\dprb$ and $\auxStrategy$, and suppose by way of contradiction that a player $\playerAlpha$ has a profitable deviation $\actionProfile'$ from $\actionProfile$.
  By \cref{lem:profitable-deviations-feasible}, $\actionProfile'$ satisfies $\dprb$, so $\actionProfile'$ improves $\actionProfile$ for the resource criterion under $\auxStrategy$ by the first paragraph, which contradicts that $\actionProfile$ is a best design.
  Hence $\actionProfile$ is a Nash equilibrium.

  For part (ii), every player other than $\playerBeta$ has a single action, so any two action profiles differ at most in the action of $\playerBeta$, $\playerBeta$ reaches every action profile by changing its own action, and no other player has a profitable deviation.
  An action profile that does not satisfy $\dprb$ is no Nash equilibrium, because $\playerBeta$ can change its action to an action profile that satisfies $\dprb$, which exists by assumption, and its outcome then rises from $\inffeas$ to an element of $\outcomeSpaceOf{\playerBeta}$.
  An action profile $\actionProfile$ that satisfies $\dprb$ is therefore a Nash equilibrium exactly when $\playerBeta$ has no profitable deviation from it.
  By \cref{lem:profitable-deviations-feasible} and the first paragraph, this holds exactly when no action profile that satisfies $\dprb$ improves $\actionProfile$ for the resource criterion under $\auxStrategy$, that is, when $\actionProfile$ is a best design of the resource criterion under $\dprb$ and $\auxStrategy$.
\end{proof}

\begin{proof}[\cref{prop:equilibria-not-optimal}]\prooflabel{prop:equilibria-not-optimal}
  Both diagrams contain an adder $\nodev_{+}$ that no player designs.
  The adder has the functionality ports $\bar c_1$ and $\bar c_2$ and the resource port $c$, each with the \glsposet $\RealsNonNeg$, one implementation, and the realization
  \begin{equation*}
    \realize_{\nodev_{+}} \defeq \setWithArg{\tup{\tup{\bar c_1, \bar c_2}, c}}{c \posetgeq \bar c_1 + \bar c_2},
  \end{equation*}
  which is an upper set of $(\RealsNonNeg \posetproduct \RealsNonNeg)^\op \posetproduct \RealsNonNeg$.
  In both diagrams, the only exposed port is the resource $c$, so $\resPosetR = \RealsNonNeg$ and $\funPosetF$ is the one-point \glsposet, and the requirement $\dprb \defeq \resPosetR \setproduct \funPosetF$ accepts every functionality and resource.
  Each player has a single action at every node that it does not design.

  For part (i), let $K = \set{\designOption{k}_1, \designOption{k}_2}$ be the \glsposet of two interface standards in which $\designOption{k}_1$ and $\designOption{k}_2$ are incomparable.
  The player $\playerAlpha$ designs a node $\nodev_1$ with the actions $\designOption{k}_1$ and $\designOption{k}_2$.
  The node $\nodev_1$ has no functionality port and the resource ports $\kappa \in K$ and $c_1 \in \RealsNonNeg$, with $\realize_{\nodev_1}(\designOption{k}_j) \defeq \upperOf{\tup{\tup{}, \tup{\designOption{k}_j, j}}}$ for $j \in \set{1, 2}$.
  The player $\playerBeta$ designs a node $\nodev_2$ with the same actions, the functionality port $\bar\kappa \in K$ and the resource port $c_2 \in \RealsNonNeg$, with $\realize_{\nodev_2}(\designOption{k}_j) \defeq \upperOf{\tup{\designOption{k}_j, j}}$.
  The edges are $\kappa \posetleq \bar\kappa$, $c_1 \posetleq \bar c_1$ and $c_2 \posetleq \bar c_2$.
  Both players are interested in the exposed resource $c$ alone and minimize it.
  At an action profile $\tup{\designOption{k}_i, \designOption{k}_j}$ with $i \neq j$, every admitted valuation would satisfy $\kappa = \designOption{k}_i$ and $\bar\kappa = \designOption{k}_j$, because the upper closure of $\designOption{k}_i$ in $K$ is $\set{\designOption{k}_i}$, and the edge $\kappa \posetleq \bar\kappa$ fails, so the action profile admits no valuation.
  At the action profile $\tup{\designOption{k}_j, \designOption{k}_j}$, every admitted valuation has $\kappa = \bar\kappa = \designOption{k}_j$, $c_1 \posetgeq j$, $c_2 \posetgeq j$ and $c \posetgeq \bar c_1 + \bar c_2 \posetgeq c_1 + c_2 \posetgeq 2j$.
  The valuation with $c_1 = c_2 = \bar c_1 = \bar c_2 = j$ and $c = 2j$ attains all these bounds at once, so its total $2j$ is the least element of $\setOfResources{\tup{\designOption{k}_j, \designOption{k}_j}, \dprb}$, and the two valuations with $j = 1$ and $j = 2$ meet $\dprb$, so an auxiliary strategy that takes the least system-level resource for $\dprb$ exists.
  Let $\auxStrategy$ be such an auxiliary strategy.
  It selects the total $2$ at $\tup{\designOption{k}_1, \designOption{k}_1}$ and the total $4$ at $\tup{\designOption{k}_2, \designOption{k}_2}$, so $\tup{\designOption{k}_1, \designOption{k}_1}$ improves $\tup{\designOption{k}_2, \designOption{k}_2}$ for the resource criterion under $\auxStrategy$.
  At $\tup{\designOption{k}_2, \designOption{k}_2}$, each player has an outcome in $\RealsNonNeg^\op$, and a change of either action leads to an action profile that admits no valuation, with the outcome $\inffeas$, under every auxiliary strategy.
  Hence $\tup{\designOption{k}_2, \designOption{k}_2}$ is a Nash equilibrium of $\designGameOf{\diagramD}{\dprb}{\auxStrategy}$ and not a best design of the resource criterion under $\dprb$ and $\auxStrategy$.

  For part (ii), the player $\playerAlpha$ is the only player.
  The player designs a node $\nodev_1$ with the actions $\designOption{s}$ and $\designOption{t}$, no functionality port, and the resource ports $c_1$ and $w$ in $\RealsNonNeg$, with
  \begin{gather*}
    \realize_{\nodev_1}(\designOption{s}) \defeq \upperOf{\tup{\tup{}, \tup{1, 2}}}
    \quad \text{and} \\
    \realize_{\nodev_1}(\designOption{t}) \defeq \upperOf{\tup{\tup{}, \tup{2, 1}}}.
  \end{gather*}
  The action $\designOption{s}$ is the cheaper part, which needs twice the power $w$ of the part $\designOption{t}$.
  A node $\nodev_2$ that no player designs supplies the power.
  The node $\nodev_2$ has the functionality port $\bar w$, the resource port $c_2$, both in $\RealsNonNeg$, one implementation, and the realization $\realize_{\nodev_2} \defeq \setWithArg{\tup{\bar w, c_2}}{c_2 \posetgeq 2 \bar w}$.
  The edges are $w \posetleq \bar w$, $c_1 \posetleq \bar c_1$ and $c_2 \posetleq \bar c_2$.
  The player $\playerAlpha$ is interested in the price $c_1$ of its part alone and minimizes it, which is an interest with the query.
  At the action profile $\designOption{s}$, every admitted valuation has $c_1 \posetgeq 1$, $w \posetgeq 2$, $c_2 \posetgeq 2 \bar w \posetgeq 2 w \posetgeq 4$ and $c \posetgeq \bar c_1 + \bar c_2 \posetgeq c_1 + c_2 \posetgeq 5$.
  The valuation with $c_1 = \bar c_1 = 1$, $w = \bar w = 2$, $c_2 = \bar c_2 = 4$ and $c = 5$ attains these bounds, so the total $5$ is the least element of $\setOfResources{\designOption{s}, \dprb}$.
  An admitted valuation with $c = 5$ has $c_1 + c_2 \posetleq \bar c_1 + \bar c_2 \posetleq 5$ and $c_2 \posetgeq 4$, so it has $c_1 = 1$.
  In the same way, every admitted valuation at $\designOption{t}$ has $c_1 \posetgeq 2$, $w \posetgeq 1$, $c_2 \posetgeq 2$ and $c \posetgeq 4$, the valuation with $c_1 = \bar c_1 = 2$, $w = \bar w = 1$, $c_2 = \bar c_2 = 2$ and $c = 4$ attains these bounds, and an admitted valuation with $c = 4$ has $c_1 = 2$.
  The totals $5$ and $4$ are the least elements of $\setOfResources{\designOption{s}, \dprb}$ and $\setOfResources{\designOption{t}, \dprb}$.
  An auxiliary strategy that takes the least system-level resource for $\dprb$ exists, because the two valuations above are admitted and meet $\dprb$.
  Let $\auxStrategy$ be such an auxiliary strategy.
  It selects the total $5$ at $\designOption{s}$ and the total $4$ at $\designOption{t}$, so the only best design of the resource criterion under $\dprb$ and $\auxStrategy$ is $\designOption{t}$, and the outcome of $\playerAlpha$, which is $c_1$ in $\RealsNonNeg^\op$, is $1$ at $\designOption{s}$ and $2$ at $\designOption{t}$.
  The change from $\designOption{t}$ to $\designOption{s}$ gives $\playerAlpha$ a strictly larger outcome, so $\designOption{t}$ is not a Nash equilibrium, while the change from $\designOption{s}$ to $\designOption{t}$ gives a smaller one, so $\designOption{s}$ is the only Nash equilibrium.
  Hence the only Nash equilibrium is not a best design of the resource criterion, and the only best design of the resource criterion is not a Nash equilibrium.
  In both diagrams, every player has an interest with the query at each of its ports of interest.
\end{proof}

\begin{proof}[\cref{lem:opposing-player}]\prooflabel{lem:opposing-player}
  The player $\playerAlpha$ opposes $\criterionFunc$, so $\interestPortsOf{\playerAlpha} = \criterionPorts$ and $\portPosetOf{\playerAlpha, \portq}$ is the opposite of $\portPosetOf{\criterionPorts, \portq}$ for every $\portq \in \criterionPorts$.
  The outcome of $\playerAlpha$ at an action profile that satisfies $\dprb$ is therefore its selected values at $\criterionPorts$, compared in the opposite of $\portPosetOf{\criterionPorts}$.
  The action profile $\actionProfile'$ satisfies $\dprb$ and $\actionProfile$ is a best design, so $\actionProfile'$ does not improve $\actionProfile$ for $\criterionFunc$, that is, $\auxStrategy(\actionProfile, \dprb)_{\criterionPorts} \posetlt \auxStrategy(\actionProfile', \dprb)_{\criterionPorts}$ fails in $\portPosetOf{\criterionPorts}$.
  The two values are comparable and different, so $\auxStrategy(\actionProfile', \dprb)_{\criterionPorts} \posetlt \auxStrategy(\actionProfile, \dprb)_{\criterionPorts}$ in $\portPosetOf{\criterionPorts}$, and the outcome of $\playerAlpha$ at $\actionProfile'$ is strictly larger than at $\actionProfile$.
  Hence $\actionProfile'$ is a profitable deviation of $\playerAlpha$ from $\actionProfile$, and $\actionProfile$ is not a Nash equilibrium.
\end{proof}
{}

\begin{proof}[\cref{lem:tighter-requirement}]\prooflabel{lem:tighter-requirement}
  Since $\dprb' \subseteq \dprb$, every valuation that meets $\dprb'$ meets $\dprb$, so $\portValSetOf{\actionProfile, \dprb'} \subseteq \portValSetOf{\actionProfile, \dprb}$ for every action profile $\actionProfile$, and an action profile that satisfies $\dprb'$ satisfies $\dprb$.

  For part (i), let $\actionProfile$ be an infeasible Nash equilibrium of $\designGameOf{\diagramD}{\dprb}{\auxStrategy}$.
  The action profile $\actionProfile$ does not satisfy $\dprb$, so it does not satisfy $\dprb'$.
  By \cref{rem:feasible-and-infeasible-equilibria}, no player can make $\actionProfile$ satisfy $\dprb$ by changing its own action, so no player can make it satisfy $\dprb'$, and $\actionProfile$ is an infeasible Nash equilibrium of $\designGameOf{\diagramD}{\dprb'}{\auxStrategy'}$ by the same remark.

  For part (ii), let $\actionProfile$ be a Nash equilibrium of $\designGameOf{\diagramD}{\dprb}{\auxStrategy}$ that satisfies $\dprb'$.
  By the assumption on the auxiliary strategies, every player has the same outcome at $\actionProfile$ in the two games.
  Let $\playerAlpha$ be a player and $\actionProfile' \defeq \tup{\impOf{\playerAlpha}', \actionProfileOf{-\playerAlpha}}$ a deviation.
  If $\actionProfile'$ satisfies $\dprb'$, it satisfies $\dprb$, and $\playerAlpha$ has the same outcome at $\actionProfile'$ in the two games, which is not strictly larger than its outcome at $\actionProfile$ because $\actionProfile$ is a Nash equilibrium of $\designGameOf{\diagramD}{\dprb}{\auxStrategy}$.
  If $\actionProfile'$ does not satisfy $\dprb'$, the outcome of $\playerAlpha$ at $\actionProfile'$ in $\designGameOf{\diagramD}{\dprb'}{\auxStrategy'}$ is $\inffeas$, which is not strictly larger than its outcome at $\actionProfile$.
  Hence $\actionProfile$ is a Nash equilibrium of $\designGameOf{\diagramD}{\dprb'}{\auxStrategy'}$.
\end{proof}

\begin{proof}[\cref{cor:exact-specification}]\prooflabel{cor:exact-specification}
  A feasible Nash equilibrium satisfies $\dprb$, so it is $\actionProfile$.
  A deviation of one player from $\actionProfile$ leads to an action profile that does not satisfy $\dprb$, where the player has the outcome $\inffeas$, which is not strictly larger than its outcome at $\actionProfile$.
  Hence $\actionProfile$ is a Nash equilibrium.
  An action profile $\actionProfile' \neq \actionProfile$ does not satisfy $\dprb$, and by \cref{rem:feasible-and-infeasible-equilibria} it is a Nash equilibrium exactly when no player reaches $\actionProfile$ by changing its own action.
  A single player reaches $\actionProfile$ exactly when $\actionProfile'$ differs from $\actionProfile$ in the action of that player alone.
  Hence the infeasible Nash equilibria are the action profiles that differ from $\actionProfile$ in the actions of at least two players.
  With finite action sets, the action profiles that differ from $\actionProfile$ in the action of exactly one player $\playerAlpha$ are $\cardOf{\impSetOf{\playerAlpha}} - 1$ for each player, which gives the count after the corollary.
\end{proof}

\begin{proof}[\cref{cor:trade-off-requirement}]\prooflabel{cor:trade-off-requirement}
  Write $\tup{\poselxR(\actionProfile), \poselxF(\actionProfile)} \defeq \tup{\auxStrategy(\actionProfile, \dprb)_{\PortsPOfRes}, \auxStrategy(\actionProfile, \dprb)_{\PortsPOfFun}}$ for the exposed values of the pick at an action profile $\actionProfile$ that satisfies $\dprb$, and call an action profile a Pareto-optimal design when it is a Pareto-optimal design of $\dprb$ under $\auxStrategy$.

  For part (i), the set $\dprbPareto$ is a union of sets of the form $\setWithArg{\tup{\poselxR, \poselxF}}{\poselxR \posetleq \poselxR(\actionProfile^\circ) \text{ and } \poselxF(\actionProfile^\circ) \posetleq \poselxF}$, each of which is an upper set of $\resPosetR^\op \posetproduct \funPosetF$, so $\dprbPareto$ is an upper set of $\resPosetR^\op \posetproduct \funPosetF$, that is, an environment requirement.
  Each of these sets is the upper closure of the exposed values $\tup{\poselxR(\actionProfile^\circ), \poselxF(\actionProfile^\circ)}$ of the pick at $\actionProfile^\circ$, which lie in $\dprb$ because the pick meets $\dprb$, so $\dprbPareto \subseteq \dprb$.
  Let $\actionProfile$ be a Pareto-optimal design.
  The valuation $\auxStrategy(\actionProfile, \dprb)$ lies in $\portValSetOf{\actionProfile}$, and its exposed values $\tup{\poselxR(\actionProfile), \poselxF(\actionProfile)}$ lie in $\dprbPareto$, so $\actionProfile$ satisfies $\dprbPareto$.
  Conversely, let $\actionProfile$ satisfy $\dprbPareto$, with a valuation $\portVals \in \portValSetOf{\actionProfile}$ and a Pareto-optimal design $\actionProfile^\circ$ such that $\portVal{\PortsPOfRes} \posetleq \poselxR(\actionProfile^\circ)$ and $\poselxF(\actionProfile^\circ) \posetleq \portVal{\PortsPOfFun}$.
  The valuation $\portVals$ meets $\dprb$, because $\dprbPareto \subseteq \dprb$, so $\actionProfile$ satisfies $\dprb$, and the assumption on $\auxStrategy$ gives $\poselxR(\actionProfile) \posetleq \portVal{\PortsPOfRes} \posetleq \poselxR(\actionProfile^\circ)$ and $\poselxF(\actionProfile^\circ) \posetleq \portVal{\PortsPOfFun} \posetleq \poselxF(\actionProfile)$.
  The pick at $\actionProfile$ thus provides at least as much at every exposed functionality port and requires at most as much at every exposed resource port as the pick at $\actionProfile^\circ$.
  Since $\actionProfile^\circ$ is a Pareto-optimal design, the two picks agree at every exposed port.
  An action profile that improved the pick at $\actionProfile$ in the sense of \cref{cor:pareto-designs-equilibria} would then improve the pick at $\actionProfile^\circ$, so $\actionProfile$ is a Pareto-optimal design.

  For part (ii), let $\actionProfile$ satisfy $\dprbPareto$.
  By part (i), $\actionProfile$ is a Pareto-optimal design, so the exposed values of $\auxStrategy(\actionProfile, \dprb)$ lie in $\dprbPareto$, and $\auxStrategy(\actionProfile, \dprb) \in \portValSetOf{\actionProfile, \dprbPareto}$.
  The map that takes $\auxStrategy(\actionProfile, \dprb)$ at these action profiles for the requirement $\dprbPareto$, and the valuations of $\auxStrategy$ at every other action profile and requirement, is therefore an auxiliary strategy $\auxStrategy'$ as stated.
  A feasible Nash equilibrium of $\designGameOf{\diagramD}{\dprbPareto}{\auxStrategy'}$ satisfies $\dprbPareto$, so it is a Pareto-optimal design by part (i).
  The last claim is part (ii) of \cref{lem:tighter-requirement} for $\dprbPareto \subseteq \dprb$, since a Pareto-optimal design satisfies $\dprbPareto$.
\end{proof}

\begin{proof}[\cref{lem:markup-limit}]\prooflabel{lem:markup-limit}
  Suppose by way of contradiction that $\dprb$ accepts the exposed values of $\portVals^{+}$.
  Then $\portVals^{+} \in \portValSetOf{\actionProfile^{+}, \dprb}$, so $\actionProfile^{+}$ satisfies $\dprb$.
  The outcome of $\playerAlpha$ at $\actionProfile^{+}$ in $\designGameOf{\diagramD}{\dprb}{\auxStrategy}$ is $\auxStrategy(\actionProfile^{+}, \dprb)_{\interestPortsOf{\playerAlpha}}$, and its outcome at $\actionProfile$ is $\portVal{\interestPortsOf{\playerAlpha}}$.
  Properties (ii) and (iii) give $\portVal{\interestPortsOf{\playerAlpha}} \posetlt \portVal{\interestPortsOf{\playerAlpha}}^{+} \posetleq \auxStrategy(\actionProfile^{+}, \dprb)_{\interestPortsOf{\playerAlpha}}$ in $\outcomeSpaceOf{\playerAlpha}$.
  The outcome at $\actionProfile^{+}$ therefore lies above the outcome at $\actionProfile$, and it differs from it, because equality would put $\portVal{\interestPortsOf{\playerAlpha}}^{+}$ both strictly above and below $\portVal{\interestPortsOf{\playerAlpha}}$.
  This contradicts that $\actionProfile$ is a Nash equilibrium.

  For the bound, let $T$ be the set of the values $t$ of the statement.
  The set $T$ is a lower set of the \glsposet of $\portq$, because $\dprb$ is an upper set of $\resPosetR^\op \posetproduct \funPosetF$ and a smaller value of the resource $\portq$ is larger in $\resPosetR^\op$.
  The equilibrium $\actionProfile$ satisfies $\dprb$, so $\portVals$ meets $\dprb$, and $\portVal{\portq} \in T$, which gives $\portVal{\portq} \leq \bar{t}$.
  By property (i), the exposed values of $\portVals^{+}$ are those of $\portVals$ with $\portVal{\portq} + \markupDelta$ in place of $\portVal{\portq}$, and $\dprb$ rejects them by the first claim, so $\portVal{\portq} + \markupDelta \notin T$.
  If $\portVal{\portq} + \markupDelta \leq \bar{t}$, then $\portVal{\portq} + \markupDelta \in T$, because $\bar{t} \in T$ and $T$ is a lower set.
  Hence $\portVal{\portq} + \markupDelta > \bar{t}$ in the total order of $\portq$, that is, $\bar{t} - \markupDelta < \portVal{\portq}$.
\end{proof}
{}

%% file: sections/proofs/computation.tex
\subsection{Proofs of the results on computing equilibria}
\label{sec:proofs-computation}

This subsection proves the results of \cref{sec:computation} and of \cref{sec:computation-further}, and \cref{lem:strategy-class-test}.
Throughout, $\diagramD$ is a co-design diagram with players and interests, and we write $\outcomeMapOf{\playerAlpha}$ for the outcome map of a player $\playerAlpha$ in the game at hand.
For an action profile $\actionProfile$, a player $\playerAlpha$ and an action $\impOf{\playerAlpha}'$, the action profile $\tup{\impOf{\playerAlpha}', \actionProfileOf{-\playerAlpha}}$ is the deviation of $\playerAlpha$ to $\impOf{\playerAlpha}'$.
The outcome of a player is $\inffeas$ exactly at the action profiles that do not satisfy the requirement, and $\inffeas$ lies below every other outcome.
Hence every deviation that a player strictly prefers ends at an action profile that satisfies the requirement.

\begin{proof}[\cref{lem:equivalent-interests}]\prooflabel{lem:equivalent-interests}
  The two diagrams have the same nodes, edges, action sets and realization maps, so an action profile admits the same valuations in both, the same action profiles satisfy $\dprb$, and $\auxStrategy$ is an auxiliary strategy of both.
  For part (i), let $\actionProfile$ and $\actionProfile'$ differ only in the action of $\playerAlpha$.
  We show that $\outcomeMapOf{\playerAlpha}(\actionProfile) \posetlt \outcomeMapOf{\playerAlpha}(\actionProfile')$ if and only if $\outcomeMapOf{\playerAlpha}'(\actionProfile) \posetlt \outcomeMapOf{\playerAlpha}'(\actionProfile')$.
  If both action profiles satisfy $\dprb$, this is the assumption.
  If $\actionProfile'$ does not satisfy $\dprb$, both outcomes at $\actionProfile'$ are $\inffeas$, the least outcome, and neither inequality holds.
  If $\actionProfile'$ satisfies $\dprb$ and $\actionProfile$ does not, both outcomes at $\actionProfile$ are $\inffeas$ and both outcomes at $\actionProfile'$ lie strictly above it, so both inequalities hold.
  By \cref{def:best-responses}, the best responses of $\playerAlpha$ are therefore the same in the two games.
  Every other player has the same outcome map in the two games, so by \cref{def:nash-equilibrium} the two games have the same Nash equilibria.

  For part (ii), let $\actionProfile$ and $\actionProfile'$ satisfy $\dprb$ and differ only in the action of $\playerAlpha$, and let $\portVals \defeq \auxStrategy(\actionProfile, \dprb)$ and $\portVals' \defeq \auxStrategy(\actionProfile', \dprb)$.
  The outcome \glsposet of $\playerAlpha$ in $\diagramD$ is the product of the \glsplposet $\portPosetOf{\playerAlpha, \portp}$ of the ports $\portp \in \interestPortsOf{\playerAlpha}$, and in $\diagramD'$ it is the product of the same \glsplposet over the ports of $\interestPortsOf{\playerAlpha} \setminus J$.
  The valuations $\portVals$ and $\portVals'$ agree at the ports of $J$, so $\portVal{\interestPortsOf{\playerAlpha}} \posetlt \portVal{\interestPortsOf{\playerAlpha}}'$ holds in the first product if and only if $\portVal{\interestPortsOf{\playerAlpha} \setminus J} \posetlt \portVal{\interestPortsOf{\playerAlpha} \setminus J}'$ holds in the second.

  For part (iii), two action profiles that satisfy $\dprb$ and differ only in the action of $\playerAlpha$ give $\playerAlpha$ the same outcome.
  An action of $\playerAlpha$ whose action profile satisfies $\dprb$ is thus a best response, and an action whose action profile does not satisfy $\dprb$ is one exactly when no action of $\playerAlpha$ gives an action profile that satisfies $\dprb$.
\end{proof}
{}

\begin{proof}[\cref{prop:enumeration}]\prooflabel{prop:enumeration}
  For part (i), the action set of a player $\playerAlpha$ is $\impSetOf{\playerAlpha} = \setproductIndex{\nodev \in \NodesV} \impSetOf{\nodev, \playerAlpha}$, and the implementations of a node $\nodev$ form the set $\impSetOf{\nodev} = \setproductIndex{\playerAlpha \in \PlayersN} \impSetOf{\nodev, \playerAlpha}$.
  Both products range over all the pairs of a node and a player, so
  \begin{equation*}
    \prod_{\playerAlpha \in \PlayersN} \cardOf{\impSetOf{\playerAlpha}}
    = \prod_{\playerAlpha \in \PlayersN} \prod_{\nodev \in \NodesV} \cardOf{\impSetOf{\nodev, \playerAlpha}}
    = \prod_{\nodev \in \NodesV} \cardOf{\impSetOf{\nodev}}.
  \end{equation*}
  At each action profile $\actionProfile$, the enumeration stores the tuple of all players' outcomes from one evaluation. If $\portValSetOf{\actionProfile, \dprb}$ is empty, every entry is $\inffeas$. Otherwise it reads all entries from $\auxStrategy(\actionProfile, \dprb)$.
  For each action profile $\actionProfile$, each player $\playerAlpha$ and each action $\impOf{\playerAlpha}' \neq \impOf{\playerAlpha}$, it then tests whether $\outcomeMapOf{\playerAlpha}(\actionProfile) \posetlt \outcomeMapOf{\playerAlpha}(\tup{\impOf{\playerAlpha}', \actionProfileOf{-\playerAlpha}})$.
  The action $\impOf{\playerAlpha}$ itself gives the outcome $\outcomeMapOf{\playerAlpha}(\actionProfile)$, which is not strictly larger than itself.
  By \cref{def:nash-equilibrium}, the action profile $\actionProfile$ is therefore a Nash equilibrium exactly when none of its comparisons finds a strictly larger outcome.
  Each action profile has $\sum_{\playerAlpha \in \PlayersN} (\cardOf{\impSetOf{\playerAlpha}} - 1)$ comparisons, which gives the count of part (i).

  For part (ii), let $\actionProfile$ be an action profile.
  At each node $\nodev$, the valuation $\catalogValsOf{\actionProfile}$ gives the ports of $\nodev$ the operating point $\tup{\prov_\nodev(\impOf{\nodev}), \allowbreak \req_\nodev(\impOf{\nodev})}$, which lies in $\realize_\nodev(\impOf{\nodev})$.
  If $\catalogValsOf{\actionProfile}$ respects every edge and meets $\dprb$, then $\catalogValsOf{\actionProfile} \in \portValSetOf{\actionProfile, \dprb}$ by \cref{def:admitted-valuations}, so $\actionProfile$ satisfies $\dprb$.
  Conversely, if $\actionProfile$ satisfies $\dprb$, then $\portValSetOf{\actionProfile, \dprb}$ is nonempty, and $\catalogValsOf{\actionProfile} \in \portValSetOf{\actionProfile, \dprb}$, because lowering the resources and raising the functionalities of an admitted valuation to the operating point of a node keeps every edge and the requirement.
  Hence $\catalogValsOf{\actionProfile}$ respects every edge and meets $\dprb$.
\end{proof}

\begin{proof}[\cref{lem:strategy-class-test}]\prooflabel{lem:strategy-class-test}
  Let $\mathcal{M}$ denote the set of the pairs $\tup{\playerAlpha, \actionProfile'}$ of a player $\playerAlpha$ and an action profile $\actionProfile' = \tup{\impOf{\playerAlpha}', \actionProfileOf{-\playerAlpha}}$ with $\impOf{\playerAlpha}' \neq \impOf{\playerAlpha}$ that satisfies $\dprb$.
  The action profiles $\actionProfile'$ of two different elements of $\mathcal{M}$ are different, and each differs from $\actionProfile$.
  Indeed, when the two elements have the same player, their action profiles differ in the action of that player.
  When the two elements have different players $\playerAlpha$ and $\playerBeta$, their action profiles differ in the action of $\playerAlpha$, which is $\impOf{\playerAlpha}' \neq \impOf{\playerAlpha}$ in the first and $\impOf{\playerAlpha}$ in the second.
  An auxiliary strategy chooses its valuation at each pair of an action profile and a requirement on its own, and the set $\strategyClassSetOf{\actionProfile''}$ is nonempty at every action profile $\actionProfile''$ that satisfies $\dprb$.
  Hence, for every $\portVals \in \strategyClassSetOf{\actionProfile}$ and every choice of a valuation $\portVals^{\playerAlpha, \actionProfile'} \in \strategyClassSetOf{\actionProfile'}$ for each player $\playerAlpha$ and action profile $\actionProfile'$ with $\tup{\playerAlpha, \actionProfile'} \in \mathcal{M}$, some auxiliary strategy $\auxStrategy$ that chooses from the sets takes $\portVals$ at $\actionProfile$ and $\portVals^{\playerAlpha, \actionProfile'}$ at each $\actionProfile'$.
  Such an auxiliary strategy takes a valuation of $\strategyClassSetOf{\actionProfile''}$ at each other action profile $\actionProfile''$ that satisfies $\dprb$, and any valuation of $\portValSetOf{\actionProfile'', \dprb'}$ at an action profile $\actionProfile''$ and a requirement $\dprb' \neq \dprb$ with $\portValSetOf{\actionProfile'', \dprb'} \neq \emptySet$.

  Let $\auxStrategy$ be an auxiliary strategy that chooses from the sets.
  The action profile $\actionProfile$ satisfies $\dprb$, so the outcome of a player $\playerAlpha$ at $\actionProfile$ is $\auxStrategy(\actionProfile, \dprb)_{\interestPortsOf{\playerAlpha}}$.
  A deviation of $\playerAlpha$ to an action profile that does not satisfy $\dprb$ gives it the outcome $\inffeas$, which is not strictly larger.
  A deviation to an action profile $\actionProfile'$ with $\tup{\playerAlpha, \actionProfile'} \in \mathcal{M}$ gives it the outcome $\auxStrategy(\actionProfile', \dprb)_{\interestPortsOf{\playerAlpha}}$, which is strictly larger exactly when $\auxStrategy(\actionProfile', \dprb)$ improves on $\auxStrategy(\actionProfile, \dprb)$ for $\playerAlpha$.
  Hence $\actionProfile$ is a Nash equilibrium of $\designGameOf{\diagramD}{\dprb}{\auxStrategy}$ if and only if, for every player $\playerAlpha$ and action profile $\actionProfile'$ with $\tup{\playerAlpha, \actionProfile'} \in \mathcal{M}$, the valuation $\auxStrategy(\actionProfile', \dprb)$ does not improve on $\auxStrategy(\actionProfile, \dprb)$ for $\playerAlpha$.

  For part (i), let $\actionProfile$ be a Nash equilibrium of $\designGameOf{\diagramD}{\dprb}{\auxStrategy}$ for an auxiliary strategy $\auxStrategy$ that chooses from the sets.
  The valuation $\portVals \defeq \auxStrategy(\actionProfile, \dprb)$ and, for each player $\playerAlpha$ and action profile $\actionProfile'$ with $\tup{\playerAlpha, \actionProfile'} \in \mathcal{M}$, the valuation $\auxStrategy(\actionProfile', \dprb) \in \strategyClassSetOf{\actionProfile'}$, which does not improve on $\portVals$ for $\playerAlpha$, have the stated property.
  Conversely, let $\portVals \in \strategyClassSetOf{\actionProfile}$ have the property, and choose for each player $\playerAlpha$ and action profile $\actionProfile'$ with $\tup{\playerAlpha, \actionProfile'} \in \mathcal{M}$ a valuation $\portVals^{\playerAlpha, \actionProfile'} \in \strategyClassSetOf{\actionProfile'}$ that does not improve on $\portVals$ for $\playerAlpha$.
  An auxiliary strategy that chooses from the sets and takes these valuations exists, and $\actionProfile$ is a Nash equilibrium of its game.

  For part (ii), assume first that no valuation of $\strategyClassSetOf{\actionProfile'}$ with $\tup{\playerAlpha, \actionProfile'} \in \mathcal{M}$ improves on any valuation of $\strategyClassSetOf{\actionProfile}$ for $\playerAlpha$.
  Then every auxiliary strategy $\auxStrategy$ that chooses from the sets takes valuations of these sets at $\actionProfile$ and at each $\actionProfile'$, so $\actionProfile$ is a Nash equilibrium of $\designGameOf{\diagramD}{\dprb}{\auxStrategy}$.
  Conversely, assume that a player $\playerAlpha$ and an action profile $\actionProfile'$ with $\tup{\playerAlpha, \actionProfile'} \in \mathcal{M}$, a valuation $\portVals \in \strategyClassSetOf{\actionProfile}$ and a valuation $\portVals' \in \strategyClassSetOf{\actionProfile'}$ are such that $\portVals'$ improves on $\portVals$ for $\playerAlpha$.
  An auxiliary strategy that chooses from the sets and takes $\portVals$ at $\actionProfile$ and $\portVals'$ at $\actionProfile'$ exists, and in its game the deviation of $\playerAlpha$ from $\actionProfile$ to $\actionProfile'$ gives $\playerAlpha$ a strictly larger outcome, so $\actionProfile$ is not a Nash equilibrium of that game.
\end{proof}
{}

\begin{proof}[\cref{lem:hardness}]\prooflabel{lem:hardness}
  A game in graphical normal form has finitely many players, and each player $i$ has a finite action set $A_i$, a set $N(i)$ of other players, its neighbors, and a payoff $\pi_i(b_i, \tupWithIndex{b_j}{j \in N(i)})$ in the real numbers, listed in a table over its own action and the actions of its neighbors.
  Deciding whether such a game has a pure Nash equilibrium is NP-hard, also when every player has at most three neighbors and the number of the actions of a player is bounded~\cite[Theorem~3.1]{gottlob2005pure}.
  A player with a single action never deviates, so we fix its action in the tables of the players who have it as a neighbor and remove it.
  An action profile of the given game is then a Nash equilibrium exactly when its restriction to the remaining players is a Nash equilibrium of the reduced game, and the removal adds no neighbor and no action and leaves every remaining player with at least two actions.
  When every player has a single action, the given game has its one action profile as a Nash equilibrium, and we take as the reduced game the game of one player with two actions and the same payoff at both, which has a Nash equilibrium as well.
  For the reduced game, we build, in time polynomial in the size of the tables, a diagram whose game has the same Nash equilibria.

  The diagram has one node $\nodev_i$ for each player $i$, with the actions $\impSetOf{\nodev_i, i} \defeq A_i$ of $i$ and a single action $\impSetOf{\nodev_i, k}$ of every other player $k$, so that $i$ alone designs $\nodev_i$, and the implementations of $\nodev_i$ and the actions of $i$ are $A_i$, up to the identification of a product with singleton factors.
  The node $\nodev_i$ has one resource port $\ell_{i, j}$ for each neighbor $j \in N(i)$, with the \glsposet $A_j$ in the discrete order, in which two elements are comparable only when they are equal.
  It has one functionality port $m_{i, k}$ for each player $k$ with $i \in N(k)$, with the \glsposet $A_i$ in the discrete order, and one functionality port $w_i$, whose \glsposet is the finite set of the payoffs in the table of $i$ with the order of the real numbers.
  The implementation $b_i \in A_i$ realizes the upper closure of the points that give every port $m_{i, k}$ the value $b_i$, the ports $\ell_{i, j}$ any values $\tupWithIndex{b_j}{j \in N(i)}$, and the port $w_i$ the value $\pi_i(b_i, \tupWithIndex{b_j}{j \in N(i)})$, one point for each row of the table of $i$ with the action $b_i$.
  The edges are $\tup{\ell_{i, j}, m_{j, i}}$ for $j \in N(i)$, each between a resource port and a functionality port with the \glsposet $A_j$.
  No port is exposed, so $\funPosetF$ and $\resPosetR$ have one element each, and the requirement $\dprb \defeq \resPosetR \setproduct \funPosetF$ has one element and accepts every functionality and resource.
  Player $i$ maximizes $w_i$ and is interested in no other port.

  Let $b = \tupWithIndex{b_i}{i}$ be an action profile.
  In the discrete order, the upper closure keeps the values of the ports $m_{i, k}$ and $\ell_{i, j}$ of each listed point and lowers only the value of $w_i$.
  A valuation that $b$ admits therefore gives each port $m_{i, k}$ the value $b_i$, each port $\ell_{i, j}$ the value $b_j$, by its edge, and each port $w_i$ a value that is at most $\pi_i(b_i, \tupWithIndex{b_j}{j \in N(i)})$.
  Such valuations exist, so every action profile satisfies $\dprb$.
  A listed point of $b_i$ that gives each port $\ell_{i, j}$ the value $b_j$ is the point of the row of the table of $i$ with the actions $b_i$ and $\tupWithIndex{b_j}{j \in N(i)}$.
  Exactly one of these valuations therefore gives the ports of each node the values of a listed point, the one with the value $\pi_i(b_i, \tupWithIndex{b_j}{j \in N(i)})$ at each $w_i$.
  The instance therefore belongs to the class of the lemma, and the auxiliary strategy $\auxStrategy$ takes this valuation at $b$.
  The outcome of player $i$ in $\designGameOf{\diagramD}{\dprb}{\auxStrategy}$ at $b$ is thus its payoff in the reduced game, and the two games have the same Nash equilibria.
  The diagram has one listed point for each row of each table, and $\dprb$ has one element, so the instance has a size polynomial in the size of the tables.
  Every player has at least two actions, so it designs its node alone.
  An implementation of $\nodev_i$ lists one point for each choice of actions of the at most three neighbors of $i$, so at most $c^3$ points when every player has at most $c$ actions.
  The instance therefore meets the conditions of the last statement of the lemma.
\end{proof}
{}

\begin{proof}[\cref{lem:requirement-node}]\prooflabel{lem:requirement-node}
  The diagram $\diagramWithRequirementOf{\dprb}$ is a co-design diagram with players and interests.
  The node $\requirementNodeOf{\dprb}$ has the functionality \glsposet $\resPosetR$ and the resource \glsposet $\funPosetF$, and $\dprb$ is an upper set of $\resPosetR^\op \posetproduct \funPosetF$, so $\dprb$ is a \glsdp of the node, and the single implementation of the node induces it.
  Each additional edge joins a resource port and a functionality port with the same \glsposet, as \cref{def:cdp} asks.
  The action set of a player in $\diagramWithRequirementOf{\dprb}$ is its action set in $\diagramD$ together with a single action, so $\actionProfile$ is an action profile of both diagrams.

  A valuation $\portVals'$ of $\diagramWithRequirementOf{\dprb}$ consists of its restriction $\portVals$, a valuation of $\diagramD$, and of its values at the ports of $\requirementNodeOf{\dprb}$.
  Write $\hat\poselxR \in \resPosetR$ for the tuple of its values at the ports $\requirementPortOf{\portq}$ with $\portq \in \PortsPOfRes$, and $\hat\poselxF \in \funPosetF$ for the tuple of its values at the ports $\requirementPortOf{\portp}$ with $\portp \in \PortsPOfFun$.
  The node conditions at the nodes of $\diagramD$ and the edges of $\diagramD$ involve the ports of $\diagramD$ alone.
  The node condition at $\requirementNodeOf{\dprb}$ says that $\tup{\hat\poselxR, \hat\poselxF} \in \dprb$.
  The additional edges say, port by port, that $\portVal{\PortsPOfRes} \posetleq \hat\poselxR$ in $\resPosetR$ and $\hat\poselxF \posetleq \portVal{\PortsPOfFun}$ in $\funPosetF$.
  Hence $\portVals' \in \portValSetOf{\actionProfile}'$ exactly when $\portVals \in \portValSetOf{\actionProfile}$, $\tup{\hat\poselxR, \hat\poselxF} \in \dprb$, $\portVal{\PortsPOfRes} \posetleq \hat\poselxR$ and $\hat\poselxF \posetleq \portVal{\PortsPOfFun}$.

  For part (i), let $\portVals' \in \portValSetOf{\actionProfile}'$, with the restriction $\portVals$.
  Then $\portVals \in \portValSetOf{\actionProfile}$.
  The two inequalities say that $\tup{\hat\poselxR, \hat\poselxF} \posetleq \tup{\portVal{\PortsPOfRes}, \portVal{\PortsPOfFun}}$ in $\resPosetR^\op \posetproduct \funPosetF$.
  Since $\tup{\hat\poselxR, \hat\poselxF} \in \dprb$ and $\dprb$ is an upper set of $\resPosetR^\op \posetproduct \funPosetF$, we have $\tup{\portVal{\PortsPOfRes}, \portVal{\PortsPOfFun}} \in \dprb$, and $\portVals$ meets $\dprb$.
  Hence $\portVals \in \portValSetOf{\actionProfile, \dprb}$.
  Conversely, let $\portVals \in \portValSetOf{\actionProfile, \dprb}$, and let $\portVals'$ extend it by $\hat\poselxR \defeq \portVal{\PortsPOfRes}$ and $\hat\poselxF \defeq \portVal{\PortsPOfFun}$, the values of part (i).
  Then $\portVals \in \portValSetOf{\actionProfile}$, the values $\tup{\hat\poselxR, \hat\poselxF} = \tup{\portVal{\PortsPOfRes}, \portVal{\PortsPOfFun}}$ at the ports of $\requirementNodeOf{\dprb}$ lie in $\dprb$ because $\portVals$ meets $\dprb$, and the two inequalities hold with equality.
  Hence $\portVals' \in \portValSetOf{\actionProfile}'$, and its restriction is $\portVals$.

  For part (ii), part (i) shows that the restrictions of the valuations of $\portValSetOf{\actionProfile}'$ are exactly the valuations of $\portValSetOf{\actionProfile, \dprb}$.
  Hence $\portValSetOf{\actionProfile}'$ is nonempty exactly when $\portValSetOf{\actionProfile, \dprb}$ is, which is the definition of an action profile that satisfies $\dprb$.
  For a set $J$ of ports of $\diagramD$, the subtuple on $J$ of a valuation $\portVals'$ of $\diagramWithRequirementOf{\dprb}$ is the subtuple on $J$ of its restriction, so the two sets of subtuples are equal.

  For part (iii), the requirement $\resPosetR' \setproduct \funPosetF'$ accepts every functionality and resource, so every valuation of $\portValSetOf{\actionProfile}'$ meets it.
  At an action profile $\actionProfile$ that satisfies $\dprb$, the extension of $\auxStrategy(\actionProfile, \dprb)$ of part (i) therefore lies in $\portValSetOf{\actionProfile}'$ and meets $\resPosetR' \setproduct \funPosetF'$.
  A map that takes this extension at every such action profile and the requirement $\resPosetR' \setproduct \funPosetF'$, and an admitted valuation that meets the requirement at every other action profile and requirement at which an auxiliary strategy of $\diagramWithRequirementOf{\dprb}$ must be defined, is an auxiliary strategy $\auxStrategy'$ as stated.
  Let $\auxStrategy'$ be such an auxiliary strategy.
  The two diagrams have the same players, the same action sets up to the single action at $\requirementNodeOf{\dprb}$, and the same ports of interest, because no player is interested in a port of $\requirementNodeOf{\dprb}$.
  The two games therefore have the same outcome \glsplposet.
  By part (ii), an action profile admits a valuation of $\diagramWithRequirementOf{\dprb}$, which then meets $\resPosetR' \setproduct \funPosetF'$, exactly when it satisfies $\dprb$ in $\diagramD$.
  At an action profile that does not satisfy $\dprb$, both outcome maps therefore give every player the outcome $\inffeas$.
  At an action profile $\actionProfile$ that satisfies $\dprb$, the valuation $\auxStrategy'(\actionProfile, \resPosetR' \setproduct \funPosetF')$ restricts to $\auxStrategy(\actionProfile, \dprb)$ on the ports of $\diagramD$, which hold the ports of interest of every player, so both outcome maps give each player $\playerAlpha$ the outcome $\auxStrategy(\actionProfile, \dprb)_{\interestPortsOf{\playerAlpha}}$.
  Hence the two games are equal.
\end{proof}
{}

\begin{proof}[\cref{prop:best-response-query}]\prooflabel{prop:best-response-query}\prooflabel{cor:best-response-interest-ports}
  For an action profile $\actionProfile$ that satisfies $\dprb$, write $\portVals^\star(\actionProfile) \defeq \auxStrategy(\actionProfile, \dprb)$ and $y^\star(\actionProfile) \defeq \portVals^\star(\actionProfile)_{\interestPortsOf{\playerAlpha}}$, which is the outcome of $\playerAlpha$ at $\actionProfile$ in $\designGameOf{\diagramD}{\dprb}{\auxStrategy}$.

  For part (i), write $\mathcal{L} \defeq \lineProfilesOf{\actionProfileOf{-\playerAlpha}}$ and $S \defeq \bigcup_{\actionProfile' \in \mathcal{L}} \interestValuesOf{\playerAlpha}(\actionProfile', \dprb)$.
  Two outcomes of $\playerAlpha$ at action profiles that satisfy $\dprb$ are compared in $\outcomeSpaceOf{\playerAlpha}$, and every other outcome is $\inffeas$, which lies below them.
  We first show that an action profile $\actionProfile \in \mathcal{L}$ belongs to $\optDesignsOf{\dprb, \playerAlpha}(\mathcal{L})$ if and only if $\actionProfile$ satisfies $\dprb$ and $y^\star(\actionProfile) \in \Max S$.
  If $\actionProfile$ satisfies $\dprb$ and $y^\star(\actionProfile) \in \Max S$, then $y^\star(\actionProfile) \in \interestValuesOf{\playerAlpha}(\actionProfile, \dprb) \setIntersection \Max S$.
  Conversely, let $y \in \interestValuesOf{\playerAlpha}(\actionProfile, \dprb) \setIntersection \Max S$.
  Then $\interestValuesOf{\playerAlpha}(\actionProfile, \dprb)$ is nonempty, so $\actionProfile$ satisfies $\dprb$.
  The assumption of part (i) gives $y \posetleq y^\star(\actionProfile)$, and $y^\star(\actionProfile) \in S$, so the maximality of $y$ in $S$ gives $y^\star(\actionProfile) = y \in \Max S$.

  Assume first that no action profile of $\mathcal{L}$ satisfies $\dprb$.
  Every action profile of $\mathcal{L}$ then gives $\playerAlpha$ the outcome $\inffeas$, so no action of $\playerAlpha$ gives a strictly larger outcome than another, and every action is a best response.
  Assume next that some action profile $\actionProfile^\circ \in \mathcal{L}$ satisfies $\dprb$.
  Let $\impOf{\playerAlpha}$ be a best response, and let $\actionProfile \defeq \tup{\impOf{\playerAlpha}, \actionProfileOf{-\playerAlpha}}$.
  If $\actionProfile$ did not satisfy $\dprb$, the deviation of $\playerAlpha$ to its action in $\actionProfile^\circ$ would raise its outcome from $\inffeas$ to an element of $\outcomeSpaceOf{\playerAlpha}$, so $\actionProfile$ satisfies $\dprb$.
  Suppose by way of contradiction that $y^\star(\actionProfile) \notin \Max S$.
  Then some $y \in S$ satisfies $y^\star(\actionProfile) \posetlt y$, and $y \in \interestValuesOf{\playerAlpha}(\actionProfile', \dprb)$ for an action profile $\actionProfile' \in \mathcal{L}$, which therefore satisfies $\dprb$.
  The assumption of part (i) gives $y \posetleq y^\star(\actionProfile')$, so $y^\star(\actionProfile) \posetleq y^\star(\actionProfile')$, and the two differ, since equality would give $y^\star(\actionProfile) \posetleq y \posetleq y^\star(\actionProfile)$ and then $y = y^\star(\actionProfile)$ by antisymmetry.
  Hence $y^\star(\actionProfile) \posetlt y^\star(\actionProfile')$, and the deviation of $\playerAlpha$ to its action in $\actionProfile'$ gives it a strictly larger outcome, which contradicts the best response.
  Hence $y^\star(\actionProfile) \in \Max S$, and $\actionProfile \in \optDesignsOf{\dprb, \playerAlpha}(\mathcal{L})$ by the first step.
  Conversely, let $\actionProfile = \tup{\impOf{\playerAlpha}, \actionProfileOf{-\playerAlpha}} \in \optDesignsOf{\dprb, \playerAlpha}(\mathcal{L})$, so that $\actionProfile$ satisfies $\dprb$ and $y^\star(\actionProfile) \in \Max S$ by the first step.
  Suppose by way of contradiction that an action profile $\actionProfile' \in \mathcal{L}$ gives $\playerAlpha$ a strictly larger outcome than $\actionProfile$.
  Then $\actionProfile'$ satisfies $\dprb$, and $y^\star(\actionProfile) \posetlt y^\star(\actionProfile')$ with $y^\star(\actionProfile') \in S$, which contradicts the maximality of $y^\star(\actionProfile)$ in $S$.
  Hence $\impOf{\playerAlpha}$ is a best response.

  For case (a) of part (ii), let $\actionProfile$ satisfy $\dprb$.
  The valuation $\portVals^\star(\actionProfile)$ lies in $\portValSetOf{\actionProfile, \dprb}$, so $y^\star(\actionProfile) \in \interestValuesOf{\playerAlpha}(\actionProfile, \dprb)$.
  Let $\portVals \in \portValSetOf{\actionProfile, \dprb}$, and let $\portp \in \interestPortsOf{\playerAlpha}$.
  The order of $\outcomeSpaceOf{\playerAlpha}$ is the product of the orders $\portPosetOf{\playerAlpha, \portp}$, so it suffices to show that $\portVal{\portp} \posetleq \portVal{\portp}^\star(\actionProfile)$ in $\portPosetOf{\playerAlpha, \portp}$ for each such port.
  If $\portp$ is a resource port, then $\playerAlpha$ minimizes it, so $\portPosetOf{\playerAlpha, \portp}$ is the opposite of the \glsposet of $\portp$.
  By the assumption on the resource ports of interest, $\portVal{\portp}^\star(\actionProfile) \posetleq \portVal{\portp}$ in the \glsposet of $\portp$, which is $\portVal{\portp} \posetleq \portVal{\portp}^\star(\actionProfile)$ in $\portPosetOf{\playerAlpha, \portp}$.
  If $\portp = \tup{\nodev, k}$ is a functionality port, then $\playerAlpha$ maximizes it, so $\portPosetOf{\playerAlpha, \portp}$ is the \glsposet of $\portp$, and the implementations of $\nodev$ have one operating point each, with $\realize_\nodev(\impOf{\nodev}) = \upperOf{\tup{\prov_\nodev(\impOf{\nodev}), \req_\nodev(\impOf{\nodev})}}$.
  The auxiliary strategy $\auxStrategy$ takes the single operating point of the implementation at $\nodev$ at $\tup{\actionProfile, \dprb}$, so $\portVals^\star(\actionProfile)$ gives $\portp$ the value $\projOf{k}(\prov_\nodev(\impOf{\nodev}))$.
  The values $\portVal{\nodev}$ at the ports of $\nodev$ form an element of $\realize_\nodev(\impOf{\nodev})$, an upper closure in $\funPosetFof{\nodev}^\op \posetproduct \resPosetRof{\nodev}$, so the functionalities among them are at most $\prov_\nodev(\impOf{\nodev})$, and $\portVal{\portp} \posetleq \projOf{k}(\prov_\nodev(\impOf{\nodev})) = \portVal{\portp}^\star(\actionProfile)$.
  Hence $\portVal{\interestPortsOf{\playerAlpha}} \posetleq y^\star(\actionProfile)$ in $\outcomeSpaceOf{\playerAlpha}$, and $y^\star(\actionProfile)$ is the greatest element of $\interestValuesOf{\playerAlpha}(\actionProfile, \dprb)$.

  In case (b) of part (ii), $\auxStrategy(\actionProfile, \dprb)_{\PortsPOfRes} \posetleq \portVal{\PortsPOfRes}$ for every $\portVals \in \portValSetOf{\actionProfile, \dprb}$, and the order of $\resPosetR$ is the product of the orders of the exposed resource ports, so $\auxStrategy(\actionProfile, \dprb)$ gives each of them the least value that a valuation of $\portValSetOf{\actionProfile, \dprb}$ gives it.
  These ports are the ports of interest of $\playerAlpha$, and $\playerAlpha$ minimizes each of them, so it has an interest with the query at each of them, and case (a) applies with no functionality port of interest.

  For the second paragraph of \cref{rem:optimal-designs-query}, write $\mathcal{L} \defeq \lineProfilesOf{\actionProfileOf{-\playerAlpha}}$ and $S \defeq \bigcup_{\actionProfile' \in \mathcal{L}} \setOfResources{\actionProfile', \dprb}$.
  A valuation $\portVals$ meets $\dprb = \resPosetR \setproduct \upperOf{\poselxF}$ exactly when $\poselxF \posetleq \portVal{\PortsPOfFun}$.
  Let
  \begin{equation*}
    \SetM \defeq \fixopt^{\PortsPOfFun, \PortsPOfRes}_{\tup{\impSetOf{\playerAlpha}, \realize_{\actionProfileOf{-\playerAlpha}}}}(\set{\poselxF})
  \end{equation*}
  be the set that the query returns.
  The upper closure of \cref{rem:optimal-designs-query} is taken in $\funPosetF^\op \posetproduct \resPosetR$, so for every action $\impOf{\playerAlpha}$ and every resource $\poselxR \in \resPosetR$,
  \begin{equation*}
    \tup{\poselxR, \impOf{\playerAlpha}} \in \SetM
    \iff \tup{\poselxF, \poselxR} \in \realize_{\actionProfileOf{-\playerAlpha}}(\impOf{\playerAlpha})
    \iff \poselxR \in \upperClosure{\setOfResources{\tup{\impOf{\playerAlpha}, \actionProfileOf{-\playerAlpha}}, \dprb}}.
  \end{equation*}
  The second equivalence holds because both sides say that some valuation $\portVals \in \portValSetOf{\tup{\impOf{\playerAlpha}, \actionProfileOf{-\playerAlpha}}}$ satisfies $\poselxF \posetleq \portVal{\PortsPOfFun}$ and $\portVal{\PortsPOfRes} \posetleq \poselxR$.
  The resources that the query returns therefore form the set $\upperClosure{S}$.
  The minimal elements of $\upperClosure{S}$ are those of $S$.
  Indeed, an element $\poselxR \in \Min \upperClosure{S}$ lies above some $\poselyR \in S \subseteq \upperClosure{S}$, so $\poselxR = \poselyR \in S$, and $\poselxR$ is minimal in the subset $S$ as well.
  An element $\poselxR \in \Min S$ lies in $\upperClosure{S}$, and every $\poselyR \in \upperClosure{S}$ with $\poselyR \posetleq \poselxR$ lies above some $\poselzR \in S$ with $\poselzR \posetleq \poselxR$, so $\poselzR = \poselxR$ and then $\poselyR = \poselxR$ by antisymmetry.
  For this player, $\interestValuesOf{\playerAlpha}(\actionProfile', \dprb) = \setOfResources{\actionProfile', \dprb}$ for every action profile $\actionProfile'$, ordered in $\resPosetR^\op$, so an action profile $\actionProfile \in \mathcal{L}$ lies in $\optDesignsOf{\dprb, \playerAlpha}(\mathcal{L})$ exactly when $\setOfResources{\actionProfile, \dprb} \setIntersection \Min S \neq \emptySet$, since a maximal element of a subset of $\resPosetR^\op$ is a minimal element of the subset in $\resPosetR$.
  Now let the query return $\tup{\poselxR, \impOf{\playerAlpha}}$ with $\poselxR \in \Min S$.
  Then $\poselxR$ lies above some $\poselyR \in \setOfResources{\tup{\impOf{\playerAlpha}, \actionProfileOf{-\playerAlpha}}, \dprb} \subseteq S$, and the minimality gives $\poselyR = \poselxR$, so $\tup{\impOf{\playerAlpha}, \actionProfileOf{-\playerAlpha}} \in \optDesignsOf{\dprb, \playerAlpha}(\mathcal{L})$.
  Conversely, for an element $\poselxR \in \setOfResources{\tup{\impOf{\playerAlpha}, \actionProfileOf{-\playerAlpha}}, \dprb} \setIntersection \Min S$, the query returns $\tup{\poselxR, \impOf{\playerAlpha}}$, with $\poselxR$ minimal among the returned resources.
  The actions of the remark are therefore the actions $\impOf{\playerAlpha}$ with $\tup{\impOf{\playerAlpha}, \actionProfileOf{-\playerAlpha}} \in \optDesignsOf{\dprb, \playerAlpha}(\mathcal{L})$.
  The auxiliary strategy takes the least system-level resource at every action profile of $\mathcal{L}$ that satisfies $\dprb$, so by case (b) of part (ii) and by part (i), these actions are the best responses.
\end{proof}
{}

\begin{proof}[\cref{prop:local-queries}]\prooflabel{prop:local-queries}
  By part (ii) of \cref{prop:enumeration}, an action profile $\actionProfile$ satisfies $\dprb$ exactly when $\catalogValsOf{\actionProfile}$ respects every edge and meets $\dprb$.
  The auxiliary strategy $\auxStrategy$ takes the single operating point of the implementation at every node, so $\auxStrategy(\actionProfile, \dprb) = \catalogValsOf{\actionProfile}$ at such an action profile, and the outcome of a player $\playerAlpha$ is then $\catalogValsOf{\actionProfile}_{\interestPortsOf{\playerAlpha}}$.
  Let $\actionProfile$ satisfy $\dprb$, let $\playerAlpha$ be a player and $\impOf{\playerAlpha}'$ an action, and let $\actionProfile' \defeq \tup{\impOf{\playerAlpha}', \actionProfileOf{-\playerAlpha}}$.
  At a node $\nodev$ outside $\NodesVOf{\playerAlpha}$, the player $\playerAlpha$ has a single action, so the action profiles $\actionProfile$ and $\actionProfile'$ give $\nodev$ the same implementation, and $\catalogValsOf{\actionProfile'}$ agrees with $\catalogValsOf{\actionProfile}$ at the ports of $\nodev$.

  Assume first that $\impOf{\playerBeta} \in \localOptimaOf{\playerBeta}$ for every player $\playerBeta$.
  Suppose by way of contradiction that the deviation of $\playerAlpha$ to $\impOf{\playerAlpha}'$ gives it a strictly larger outcome.
  Then $\actionProfile'$ satisfies $\dprb$, so $\catalogValsOf{\actionProfile'}$ respects every edge, in particular every edge that connects two ports of nodes of $\NodesVOf{\playerAlpha}$.
  The outcomes give $\catalogValsOf{\actionProfile}_{\interestPortsOf{\playerAlpha}} \posetlt \catalogValsOf{\actionProfile'}_{\interestPortsOf{\playerAlpha}}$ in $\outcomeSpaceOf{\playerAlpha}$, which contradicts $\impOf{\playerAlpha} \in \localOptimaOf{\playerAlpha}$.
  Hence $\actionProfile$ is a Nash equilibrium.

  Assume next that $\actionProfile$ is a Nash equilibrium, and fix a player $\playerAlpha$.
  The valuation $\catalogValsOf{\actionProfile}$ respects every edge, in particular every edge that connects two ports of nodes of $\NodesVOf{\playerAlpha}$.
  Suppose by way of contradiction that $\catalogValsOf{\actionProfile'}$ respects every edge that connects two ports of nodes of $\NodesVOf{\playerAlpha}$ and that $\catalogValsOf{\actionProfile}_{\interestPortsOf{\playerAlpha}} \posetlt \catalogValsOf{\actionProfile'}_{\interestPortsOf{\playerAlpha}}$ in $\outcomeSpaceOf{\playerAlpha}$.
  The player $\playerAlpha$ has an interest with the query at every port of $\boundaryPortsOf{\NodesVOf{\playerAlpha}}$, and the order of $\outcomeSpaceOf{\playerAlpha}$ is the product order.
  Hence $\catalogValsOf{\actionProfile'}_{\portq} \posetleq \catalogValsOf{\actionProfile}_{\portq}$ at every resource port $\portq$ and $\catalogValsOf{\actionProfile}_{\portp} \posetleq \catalogValsOf{\actionProfile'}_{\portp}$ at every functionality port $\portp$ of $\boundaryPortsOf{\NodesVOf{\playerAlpha}}$.
  We show that $\catalogValsOf{\actionProfile'}$ respects every edge $\tup{\portq, \portp} \in \EdgesE$, by the place of its two ends.
  \begin{itemize}
    \item If both ends are ports of nodes of $\NodesVOf{\playerAlpha}$, the edge holds by assumption.
    \item If neither end is a port of a node of $\NodesVOf{\playerAlpha}$, the valuation $\catalogValsOf{\actionProfile'}$ agrees with $\catalogValsOf{\actionProfile}$ at both ends, and $\catalogValsOf{\actionProfile}$ respects the edge.
    \item If $\portq$ is a port of a node of $\NodesVOf{\playerAlpha}$ and $\portp$ is not, then $\portq \in \boundaryPortsOf{\NodesVOf{\playerAlpha}}$, and $\catalogValsOf{\actionProfile'}_{\portq} \posetleq \catalogValsOf{\actionProfile}_{\portq} \posetleq \catalogValsOf{\actionProfile}_{\portp} = \catalogValsOf{\actionProfile'}_{\portp}$.
    \item If $\portp$ is a port of a node of $\NodesVOf{\playerAlpha}$ and $\portq$ is not, then $\portp \in \boundaryPortsOf{\NodesVOf{\playerAlpha}}$, and $\catalogValsOf{\actionProfile'}_{\portq} = \catalogValsOf{\actionProfile}_{\portq} \posetleq \catalogValsOf{\actionProfile}_{\portp} \posetleq \catalogValsOf{\actionProfile'}_{\portp}$.
  \end{itemize}
  An exposed port of a node of $\NodesVOf{\playerAlpha}$ lies in $\boundaryPortsOf{\NodesVOf{\playerAlpha}}$, and an exposed port of another node keeps its value.
  Hence $\catalogValsOf{\actionProfile'}_{\PortsPOfRes} \posetleq \catalogValsOf{\actionProfile}_{\PortsPOfRes}$ and $\catalogValsOf{\actionProfile}_{\PortsPOfFun} \posetleq \catalogValsOf{\actionProfile'}_{\PortsPOfFun}$.
  The requirement $\dprb$ is an upper set of $\resPosetR^\op \posetproduct \funPosetF$ and contains the exposed values $\tup{\catalogValsOf{\actionProfile}_{\PortsPOfRes}, \catalogValsOf{\actionProfile}_{\PortsPOfFun}}$ of $\catalogValsOf{\actionProfile}$, so it contains the exposed values $\tup{\catalogValsOf{\actionProfile'}_{\PortsPOfRes}, \catalogValsOf{\actionProfile'}_{\PortsPOfFun}}$ of $\catalogValsOf{\actionProfile'}$, and $\catalogValsOf{\actionProfile'}$ meets $\dprb$.
  By part (ii) of \cref{prop:enumeration}, the action profile $\actionProfile'$ satisfies $\dprb$, and the outcome of $\playerAlpha$ rises from $\catalogValsOf{\actionProfile}_{\interestPortsOf{\playerAlpha}}$ to $\catalogValsOf{\actionProfile'}_{\interestPortsOf{\playerAlpha}}$, which contradicts the equilibrium.
  Hence $\impOf{\playerAlpha} \in \localOptimaOf{\playerAlpha}$.
\end{proof}

\begin{proof}[\cref{prop:potential-equilibria}]\prooflabel{prop:potential-equilibria}
  For part (i), let $\actionProfile$ be an action profile that is not a Nash equilibrium.
  Some player $\playerAlpha$ then has an action $\impOf{\playerAlpha}'$ whose deviation gives it a strictly larger outcome, so $\potentialPhi(\actionProfile) \posetlt \potentialPhi(\tup{\impOf{\playerAlpha}', \actionProfileOf{-\playerAlpha}})$, and $\potentialPhi$ is not maximal at $\actionProfile$.

  For part (ii), let $\actionProfile^0, \actionProfile^1, \dots$ be such a sequence.
  The potential gives $\potentialPhi(\actionProfile^k) \posetlt \potentialPhi(\actionProfile^{k+1})$ for every $k$.
  The relation $\posetlt$ is transitive.
  Indeed, $\poselx \posetlt \posely \posetlt \poselz$ gives $\poselx \posetleq \poselz$, and $\poselx = \poselz$ would give $\poselx \posetleq \posely \posetleq \poselx$, so $\poselx = \posely$ by antisymmetry, against $\poselx \neq \posely$.
  Hence $\potentialPhi(\actionProfile^j) \posetlt \potentialPhi(\actionProfile^k)$ for all $j < k$, so $\potentialPhi(\actionProfile^j) \neq \potentialPhi(\actionProfile^k)$ and $\actionProfile^j \neq \actionProfile^k$.
  The action profiles of the sequence are distinct, and the action sets are finite, so the sequence has at most as many action profiles as the game.
  If no deviation extends a sequence, its last action profile is a Nash equilibrium by \cref{def:nash-equilibrium}.
  The action sets are nonempty, so a sequence starts at some action profile, and extending it while a deviation exists ends after finitely many deviations at a Nash equilibrium.
\end{proof}

\begin{proof}[\cref{prop:outcome-potential}]\prooflabel{prop:outcome-potential}
  Let $\actionProfile$ be an action profile, $\playerAlpha$ a player and $\impOf{\playerAlpha}'$ an action such that $\actionProfile' \defeq \tup{\impOf{\playerAlpha}', \actionProfileOf{-\playerAlpha}}$ gives $\playerAlpha$ a strictly larger outcome than $\actionProfile$.
  The outcome of $\playerAlpha$ at $\actionProfile'$ is then not $\inffeas$, so $\actionProfile'$ satisfies $\dprb$, and $\potentialPhiOf{\dprb}(\actionProfile')$ lies in the product $\posetproductIndex{\playerBeta \in \PlayersN} \outcomeSpaceOf{\playerBeta}$.

  Assume the condition of the theorem.
  If $\actionProfile$ does not satisfy $\dprb$, then $\potentialPhiOf{\dprb}(\actionProfile) = \inffeas \posetlt \potentialPhiOf{\dprb}(\actionProfile')$.
  If $\actionProfile$ satisfies $\dprb$, the condition gives $\outcomeMapOf{\playerBeta}(\actionProfile) \posetleq \outcomeMapOf{\playerBeta}(\actionProfile')$ for every player $\playerBeta \neq \playerAlpha$, and $\outcomeMapOf{\playerAlpha}(\actionProfile) \posetlt \outcomeMapOf{\playerAlpha}(\actionProfile')$.
  In the product order, $\potentialPhiOf{\dprb}(\actionProfile) \posetleq \potentialPhiOf{\dprb}(\actionProfile')$, and the two values differ in the outcome of $\playerAlpha$, so $\potentialPhiOf{\dprb}(\actionProfile) \posetlt \potentialPhiOf{\dprb}(\actionProfile')$.
  Hence $\potentialPhiOf{\dprb}$ is a potential.

  Conversely, assume that $\potentialPhiOf{\dprb}$ is a potential, and let $\actionProfile$ satisfy $\dprb$ as well.
  Then $\potentialPhiOf{\dprb}(\actionProfile) \posetlt \potentialPhiOf{\dprb}(\actionProfile')$, and both values lie in the product, so the product order gives $\outcomeMapOf{\playerBeta}(\actionProfile) \posetleq \outcomeMapOf{\playerBeta}(\actionProfile')$ for every player $\playerBeta$.
\end{proof}

\begin{proof}[\cref{cor:separable-outcomes}]\prooflabel{cor:separable-outcomes}
  For part (i), let $\actionProfile$ and $\actionProfile' = \tup{\impOf{\playerAlpha}', \actionProfileOf{-\playerAlpha}}$ satisfy $\dprb$.
  Every player $\playerBeta \neq \playerAlpha$ takes the same action in $\actionProfile$ and in $\actionProfile'$, so the assumption gives $\outcomeMapOf{\playerBeta}(\actionProfile) = \outcomeMapOf{\playerBeta}(\actionProfile')$.
  The condition of \cref{prop:outcome-potential} holds, and $\potentialPhiOf{\dprb}$ is a potential.

  For part (ii), the action profiles are finitely many, so the values of $\potentialPhiOf{\dprb}$ form a finite nonempty subset of a \glsposet, which has a maximal element $\potentialPhiOf{\dprb}(\actionProfile)$.
  The potential $\potentialPhiOf{\dprb}$ is then maximal at $\actionProfile$.
  Let $\actionProfile$ be any action profile at which $\potentialPhiOf{\dprb}$ is maximal.
  An action profile $\actionProfile^\circ$ that satisfies $\dprb$ has $\inffeas \posetlt \potentialPhiOf{\dprb}(\actionProfile^\circ)$, so $\potentialPhiOf{\dprb}(\actionProfile) \neq \inffeas$, and $\actionProfile$ satisfies $\dprb$.
  By part (i) of \cref{prop:potential-equilibria}, $\actionProfile$ is a Nash equilibrium.

  For the last sentence, let every node have one operating point per implementation, let $\auxStrategy$ take the single operating point of the implementation at every node, and let $\actionProfile$ satisfy $\dprb$.
  Then $\auxStrategy(\actionProfile, \dprb) = \catalogValsOf{\actionProfile}$, and the outcome of $\playerAlpha$ in $\designGameOf{\diagramD}{\dprb}{\auxStrategy}$ is $\catalogValsOf{\actionProfile}_{\interestPortsOf{\playerAlpha}}$.
  A port $\portp \in \interestPortsOf{\playerAlpha}$ lies at a node $\nodev$ at which every other player $\playerBeta$ has a single action, so the implementation $\tupWithIndex{\projOf{\nodev}(\impOf{\playerBeta})}{\playerBeta \in \PlayersN}$ of $\nodev$ depends on $\actionProfile$ only through $\impOf{\playerAlpha}$, and so does $\catalogValsOf{\actionProfile}_{\portp}$.
\end{proof}

\begin{proof}[\cref{thm:owned-ports-potential}]\prooflabel{thm:owned-ports-potential}\prooflabel{thm:owned-ports-query}
  For part (i), let $\actionProfile$ be an action profile, $\playerAlpha$ a player and $\impOf{\playerAlpha}'$ an action such that $\actionProfile' \defeq \tup{\impOf{\playerAlpha}', \actionProfileOf{-\playerAlpha}}$ gives $\playerAlpha$ a strictly larger outcome than $\actionProfile$.
  The outcome $\inffeas$ lies below every other outcome, so the outcome at $\actionProfile'$ is not $\inffeas$, and $\actionProfile'$ satisfies $\dprb$.
  If $\actionProfile$ does not satisfy $\dprb$, then $\potentialPsiOf{\dprb}(\actionProfile) = \inffeas \posetlt \potentialPsiOf{\dprb}(\actionProfile')$.

  Let $\actionProfile$ satisfy $\dprb$.
  Consider first a player $\playerBeta \neq \playerAlpha$.
  The action profiles $\actionProfile$ and $\actionProfile'$ give $\playerBeta$ the same action, and $\playerBeta$ owns every port of $\ownedPortsOf{\playerBeta}$, so the entries of $\playerBeta$ in $\potentialPsiOf{\dprb}(\actionProfile)$ and $\potentialPsiOf{\dprb}(\actionProfile')$ are equal.
  Consider now the player $\playerAlpha$ and a port $\portp \in \interestPortsOf{\playerAlpha} \setminus \ownedPortsOf{\playerAlpha}$.
  By assumption, some player $\playerGamma$ owns $\portp$, and $\playerGamma \neq \playerAlpha$ because $\playerAlpha$ does not own $\portp$.
  The two action profiles give $\playerGamma$ the same action, so they give $\portp$ the same value.

  The outcome of $\playerAlpha$ at an action profile that satisfies $\dprb$ is the tuple of the values at the ports of $\interestPortsOf{\playerAlpha}$, ordered port by port in the \glsplposet $\portPosetOf{\playerAlpha, \portp}$.
  The strictly larger outcome at $\actionProfile'$ is at least as large at every port and differs at some port.
  The two outcomes agree at the ports outside $\ownedPortsOf{\playerAlpha}$, so they differ at a port of $\ownedPortsOf{\playerAlpha}$, and the entry of $\playerAlpha$ in $\potentialPsiOf{\dprb}(\actionProfile)$ lies strictly below its entry in $\potentialPsiOf{\dprb}(\actionProfile')$.
  With the entries of the other players equal, $\potentialPsiOf{\dprb}(\actionProfile) \posetlt \potentialPsiOf{\dprb}(\actionProfile')$.
  Hence $\potentialPsiOf{\dprb}$ is a potential.

  For part (ii), every action set $\impSetOf{\playerAlpha} = \setproductIndex{\nodev \in \NodesV} \impSetOf{\nodev, \playerAlpha}$ is finite, so the game has finitely many action profiles, and the values of $\potentialPsiOf{\dprb}$ at them have a maximal element.
  The potential $\potentialPsiOf{\dprb}$ is maximal at an action profile with this value.
  An action profile that does not satisfy $\dprb$ has the value $\inffeas$, which lies strictly below the value of an action profile that satisfies $\dprb$.
  Since such an action profile exists, every action profile at which $\potentialPsiOf{\dprb}$ is maximal satisfies $\dprb$.
  By part (i) of \cref{prop:potential-equilibria} and part (i) of this theorem, it is a Nash equilibrium.

  Next, let $\actionProfile$ and $\actionProfile'$ satisfy $\dprb$.
  The entry of $\potentialPsiOf{\dprb}$ at a player $\playerBeta$ and a port $\portp \in \ownedPortsOf{\playerBeta}$ lies in the \glsposet of $\portp$ when $\playerBeta$ maximizes $\portp$, and in its opposite when $\playerBeta$ minimizes $\portp$.
  Hence $\potentialPsiOf{\dprb}(\actionProfile) \posetleq \potentialPsiOf{\dprb}(\actionProfile')$ if and only if $\ownedProv(\actionProfile) \posetleq \ownedProv(\actionProfile')$ and $\ownedReq(\actionProfile') \posetleq \ownedReq(\actionProfile)$, that is, if and only if the operating point of $\actionProfile'$ lies below the one of $\actionProfile$ in $\ownedFunPoset^\op \posetproduct \ownedResPoset$, and the two values of $\potentialPsiOf{\dprb}$ are equal exactly when the two operating points are.
  An action profile that satisfies $\dprb$ is therefore optimal for the owned ports exactly when no action profile that satisfies $\dprb$ has a strictly larger value of $\potentialPsiOf{\dprb}$.
  Every action profile that does not satisfy $\dprb$ has the value $\inffeas$, which lies strictly below the value of an action profile that satisfies $\dprb$, so these action profiles are the action profiles at which $\potentialPsiOf{\dprb}$ is maximal.
  The first paragraph of this part gives the rest.

  For part (iii), the action profiles with the operating point of $\actionProfile$ are finitely many and satisfy $\dprb$, so $\actionProfile^\star$ exists and satisfies $\dprb$.
  It has the operating point of $\actionProfile$, so it is optimal for the owned ports, and it is a Nash equilibrium by part (ii).
  Let $\actionProfile''$ be an action profile with $\potentialPhiOf{\dprb}(\actionProfile^\star) \posetlt \potentialPhiOf{\dprb}(\actionProfile'')$.
  Then $\actionProfile''$ satisfies $\dprb$, and the outcome of every player at $\actionProfile''$ equals its outcome at $\actionProfile^\star$ or lies above it.
  The owned ports of interest of a player are among its ports of interest, so $\potentialPsiOf{\dprb}(\actionProfile^\star) \posetleq \potentialPsiOf{\dprb}(\actionProfile'')$.
  The two values are equal, because $\potentialPsiOf{\dprb}$ is maximal at $\actionProfile^\star$ by part (ii), so $\actionProfile''$ has the operating point of $\actionProfile$.
  This contradicts the choice of $\actionProfile^\star$, so $\potentialPhiOf{\dprb}$ is maximal at $\actionProfile^\star$ among all the action profiles.
  The action profile $\actionProfile^\star$ satisfies $\dprb$, so the outcomes of all the players at $\actionProfile^\star$ are Pareto-optimal among the action profiles that satisfy $\dprb$.

  For the last sentence of part (iii), let $w$ be a maximal value of $\potentialPsiOf{\dprb}$, and let $\actionProfile$ have $\potentialPsiOf{\dprb}(\actionProfile) = w$.
  By part (ii), $\actionProfile$ satisfies $\dprb$.
  The action profiles $\actionProfile''$ that satisfy $\dprb$ and have $\potentialPhiOf{\dprb}(\actionProfile) \posetleq \potentialPhiOf{\dprb}(\actionProfile'')$ form a finite set $Z$ that contains $\actionProfile$.
  Let $\actionProfile^{\star} \in Z$ have a value of $\potentialPhiOf{\dprb}$ that is maximal among the values at the action profiles of $Z$.
  Then $\potentialPhiOf{\dprb}$ is maximal at $\actionProfile^{\star}$.
  Indeed, an action profile $\actionProfile''$ with $\potentialPhiOf{\dprb}(\actionProfile^{\star}) \posetlt \potentialPhiOf{\dprb}(\actionProfile'')$ satisfies $\dprb$, because its value is not $\inffeas$, and it lies in $Z$, which contradicts the choice of $\actionProfile^{\star}$.
  For every player $\playerBeta$, the outcome of $\playerBeta$ at $\actionProfile^{\star}$ is at least its outcome at $\actionProfile$.
  The entry of $\playerBeta$ in $\potentialPsiOf{\dprb}$ is the restriction of its outcome to the ports of $\ownedPortsOf{\playerBeta}$, and the order of the outcomes is port by port, so $w = \potentialPsiOf{\dprb}(\actionProfile) \posetleq \potentialPsiOf{\dprb}(\actionProfile^{\star})$.
  Since $w$ is maximal, $\potentialPsiOf{\dprb}(\actionProfile^{\star}) = w$.
  Then $\potentialPsiOf{\dprb}$ is maximal at $\actionProfile^{\star}$, and $\actionProfile^{\star}$ is a Nash equilibrium by part (ii).
  Finally, $\actionProfile^{\star}$ lies in $Z$, so it satisfies $\dprb$, and no action profile that satisfies $\dprb$ gives all the players outcomes that together lie strictly above their outcomes at $\actionProfile^{\star}$, because $\potentialPhiOf{\dprb}$ is maximal at $\actionProfile^{\star}$.

  For \cref{rem:owned-ports-diagram-query}, the exposed ports of $\diagramWithRequirementOf{\dprb}$ are the ports of $J$, so the exposed values of a valuation of $\diagramWithRequirementOf{\dprb}$ are its values at the ports of $J$.
  Let $\actionProfile$ satisfy $\dprb$.
  By part (ii) of \cref{lem:requirement-node}, each valuation that $\actionProfile$ admits in $\diagramWithRequirementOf{\dprb}$ has the exposed values $\portVal{J}$ of some valuation $\portVals \in \portValSetOf{\actionProfile, \dprb}$, and conversely the values $\portVal{J}$ of every valuation $\portVals \in \portValSetOf{\actionProfile, \dprb}$ are the exposed values of a valuation that $\actionProfile$ admits in $\diagramWithRequirementOf{\dprb}$.
  Let $\portp \in J$ be a port of a node $\nodev$.
  The implementation of $\nodev$ in $\actionProfile$ has one operating point, so its \glsdp is the upper closure of that point, and every valuation $\portVals \in \portValSetOf{\actionProfile}$ gives $\portp$ at most the value of the point when $\portp$ is a functionality port and at least that value when $\portp$ is a resource port.
  The auxiliary strategy $\auxStrategy$ takes the single operating point of the implementation at $\nodev$ at $\tup{\actionProfile, \dprb}$, so the valuation $\auxStrategy(\actionProfile, \dprb)$ gives $\portp$ the value of the point.
  Its values at the ports of $J$ therefore form the system-level functionality and resource that are least, in $\funPosetF'^\op \posetproduct \resPosetR'$, among those of the valuations that $\actionProfile$ admits in $\diagramWithRequirementOf{\dprb}$.

  Every player $\playerBeta$ has an interest with the query at each port of $\ownedPortsOf{\playerBeta}$, so the factors of $\ownedFunPoset$ are the \glsplposet of the functionality ports of $J$ and the factors of $\ownedResPoset$ those of the resource ports of $J$, each repeated once for each player who owns the port and is interested in it.
  Two action profiles that satisfy $\dprb$ are thus ordered by their operating points in $\ownedFunPoset^\op \posetproduct \ownedResPoset$ as by the values at $J$ of their picked valuations in $\funPosetF'^\op \posetproduct \resPosetR'$.
  Let $M \subseteq \funPosetF'^\op \posetproduct \resPosetR'$ be the set that holds, for each valuation that an action profile admits in $\diagramWithRequirementOf{\dprb}$, its system-level functionality and resource as one element.
  An action profile that admits a valuation in $\diagramWithRequirementOf{\dprb}$ satisfies $\dprb$, by part (ii) of \cref{lem:requirement-node}.
  Each element of $M$ then holds the exposed values of a valuation of an action profile that satisfies $\dprb$, so it lies above the values at $J$ of the picked valuation of that action profile, by the first claim, and these values form an element of $M$.
  An action profile $\actionProfile$ that satisfies $\dprb$ is therefore optimal for the owned ports exactly when the values at $J$ of its picked valuation form a minimal element of $M$.
  If the exposed values of a valuation that $\actionProfile$ admits form a minimal element of $M$, this element lies above the values at $J$ of the picked valuation, hence equals them.
  Conversely, if the values at $J$ of the picked valuation form a minimal element of $M$, they are the exposed values of a valuation that $\actionProfile$ admits in $\diagramWithRequirementOf{\dprb}$.
  An action profile that does not satisfy $\dprb$ is not optimal for the owned ports, and by part (ii) of \cref{lem:requirement-node} it admits no valuation in $\diagramWithRequirementOf{\dprb}$, so both sides of the equivalence fail for it.
\end{proof}

\begin{proof}[\cref{cor:owned-ports-diagram}]\prooflabel{cor:owned-ports-diagram}
  Let $\portp$ be a port in which some player is interested, at a node $\nodev$.
  At an action profile $\actionProfile$ that satisfies $\dprb$, the implementation of $\nodev$ is $\tupWithIndex{\projOf{\nodev}(\impOf{\playerBeta})}{\playerBeta \in \PlayersN}$, and it has one operating point.
  The auxiliary strategy $\auxStrategy$ takes the single operating point of the implementation at $\nodev$ at $\tup{\actionProfile, \dprb}$, so it gives $\portp$ the value of this operating point.
  Every player other than the one with several actions at $\nodev$ has a single action there, so the implementation of $\nodev$, and with it the value of $\portp$, depends on the action profile only through the action of that player.
  When no player has several actions at $\nodev$, the value is the same at every action profile that satisfies $\dprb$.
  Hence the stated players own $\portp$, and \cref{thm:owned-ports-potential} applies.
\end{proof}
{}

\begin{proof}[\cref{thm:ranking-potential}]\prooflabel{thm:ranking-potential}\prooflabel{cor:ranking-certificates}
  The relation $\rankLeqOf{\playerAlpha}$ is reflexive and transitive by \cref{def:own-ranking}.
  If $\impOf{\playerAlpha} \rankLeqOf{\playerAlpha} \impOf{\playerAlpha}'$ and $\impOf{\playerAlpha}' \rankLeqOf{\playerAlpha} \impOf{\playerAlpha}$ for two different actions, the two sequences form a sequence from $\impOf{\playerAlpha}$ to itself, which a player who ranks its actions consistently excludes.
  Each ranking is therefore a partial order, and the product of the rankings is a \glsposet.

  For part (i), let $\actionProfile$ be an action profile and $\actionProfile' = \tup{\impOf{\playerAlpha}', \actionProfileOf{-\playerAlpha}}$ a deviation of a player $\playerAlpha$ that gives $\playerAlpha$ a strictly larger outcome.
  Then $\actionProfile'$ satisfies $\dprb$, by \cref{lem:profitable-deviations-feasible}.
  If $\actionProfile$ does not satisfy $\dprb$, then $\potentialThetaOf{\dprb}(\actionProfile) = \inffeas$ lies strictly below $\potentialThetaOf{\dprb}(\actionProfile')$.
  If $\actionProfile$ satisfies $\dprb$, then $\impOf{\playerAlpha} \rankRelOf{\playerAlpha} \impOf{\playerAlpha}'$ by \cref{def:own-ranking}, with the actions $\actionProfileOf{-\playerAlpha}$ of the other players, and the two actions differ because the two outcomes do.
  The two action profiles agree in the actions of the other players, so $\potentialThetaOf{\dprb}(\actionProfile) \posetlt \potentialThetaOf{\dprb}(\actionProfile')$ in the product of the rankings.

  For part (ii), let $\actionProfile$ be optimal for the rankings.
  No action profile that satisfies $\dprb$ has a value of $\potentialThetaOf{\dprb}$ strictly above $\potentialThetaOf{\dprb}(\actionProfile)$, and every other action profile has the value $\inffeas$, so $\potentialThetaOf{\dprb}$ is maximal at $\actionProfile$, and $\actionProfile$ is a Nash equilibrium by part (i) of \cref{prop:potential-equilibria}.
  If the action sets are finite and some action profile satisfies $\dprb$, the action profiles that satisfy $\dprb$ are finitely many and at least one, so one of them is maximal among them in the product of the rankings, and it is optimal for the rankings.
  An action profile that does not satisfy $\dprb$ then has the value $\inffeas$, which lies strictly below the value of an action profile that satisfies $\dprb$, so the action profiles at which $\potentialThetaOf{\dprb}$ is maximal are the action profiles that are optimal for the rankings.

  For part (iii), a sequence $\impOf{\playerAlpha}^0 \rankRelOf{\playerAlpha} \cdots \rankRelOf{\playerAlpha} \impOf{\playerAlpha}^k$ with $k \geq 1$ gives $\varphi_{\playerAlpha}(\impOf{\playerAlpha}^0) \posetlt \varphi_{\playerAlpha}(\impOf{\playerAlpha}^k)$, so $\impOf{\playerAlpha}^k \neq \impOf{\playerAlpha}^0$, and the player ranks its actions consistently.
  The same inequality shows that $\impOf{\playerAlpha} \rankLeqOf{\playerAlpha} \impOf{\playerAlpha}'$ implies $\varphi_{\playerAlpha}(\impOf{\playerAlpha}) \posetleq \varphi_{\playerAlpha}(\impOf{\playerAlpha}')$, strictly when the two actions differ.
  Let $\actionProfile$ satisfy $\dprb$, and let another action profile $\actionProfile'$ that satisfies $\dprb$ have $\impOf{\playerAlpha} \rankLeqOf{\playerAlpha} \impOf{\playerAlpha}'$ for every player $\playerAlpha$.
  Then the tuple of the values $\varphi_{\playerAlpha}(\impOf{\playerAlpha}')$ lies strictly above the tuple of the values $\varphi_{\playerAlpha}(\impOf{\playerAlpha})$, so the values of the maps are not together maximal at $\actionProfile$.
  An action profile at which the values of the maps are together maximal is therefore optimal for the rankings, and it is a Nash equilibrium by part (ii).

  For part (iv), let $\impOf{\playerAlpha} \rankRelOf{\playerAlpha} \impOf{\playerAlpha}'$, with action profiles $\actionProfile = \tup{\impOf{\playerAlpha}, \actionProfileOf{-\playerAlpha}}$ and $\actionProfile' = \tup{\impOf{\playerAlpha}', \actionProfileOf{-\playerAlpha}}$ that satisfy $\dprb$.
  A port of interest of $\playerAlpha$ that $\playerAlpha$ does not own is owned by another player, who takes the same action in the two action profiles, so its value is the same in both, by \cref{def:owned-ports}.
  The outcome of $\playerAlpha$ is strictly larger at $\actionProfile'$, so the entry of $\playerAlpha$ in $\potentialPsiOf{\dprb}$ is strictly larger at $\actionProfile'$ than at $\actionProfile$.
  By \cref{def:owned-ports}, this entry depends on the action of $\playerAlpha$ alone among the action profiles that satisfy $\dprb$.
  Along a sequence $\impOf{\playerAlpha}^0 \rankRelOf{\playerAlpha} \cdots \rankRelOf{\playerAlpha} \impOf{\playerAlpha}^k$ with $k \geq 1$, each action lies in an action profile that satisfies $\dprb$, and the entry strictly increases, so $\impOf{\playerAlpha}^k \neq \impOf{\playerAlpha}^0$.
  Every player thus ranks its actions consistently, and for two different actions with $\impOf{\playerAlpha} \rankLeqOf{\playerAlpha} \impOf{\playerAlpha}'$, the entry of $\playerAlpha$ at the action profiles with $\impOf{\playerAlpha}'$ that satisfy $\dprb$ lies strictly above its entry at those with $\impOf{\playerAlpha}$.
  Let $\actionProfile$ be optimal for the owned ports, and let another action profile $\actionProfile'$ that satisfies $\dprb$ have $\impOf{\playerAlpha} \rankLeqOf{\playerAlpha} \impOf{\playerAlpha}'$ for every player $\playerAlpha$.
  Then every entry of $\potentialPsiOf{\dprb}(\actionProfile')$ equals the entry of $\potentialPsiOf{\dprb}(\actionProfile)$ or lies above it, and the entry of a player whose actions differ lies strictly above it.
  The operating point of $\actionProfile'$ in the \glsdpi of the owned ports therefore lies strictly below the one of $\actionProfile$, which contradicts that $\actionProfile$ is optimal for the owned ports.
  Hence $\actionProfile$ is optimal for the rankings.
\end{proof}
{}

\begin{proof}[\cref{cor:ranking-dynamics}]\prooflabel{cor:ranking-dynamics}
  For part (i), consider an improving sequence.
  By \cref{lem:profitable-deviations-feasible}, every action profile after the first satisfies $\dprb$.
  Let two consecutive action profiles satisfy $\dprb$, and let the second be a deviation of a player $\playerAlpha$ from the action $\impOf{\playerAlpha}$ to the action $\impOf{\playerAlpha}'$.
  Then $\impOf{\playerAlpha} \rankRelOf{\playerAlpha} \impOf{\playerAlpha}'$ by \cref{def:own-ranking}, so the two actions differ and $\impOf{\playerAlpha} \rankLeqOf{\playerAlpha} \impOf{\playerAlpha}'$, and the other players keep their actions.
  The actions that $\playerAlpha$ takes along the action profiles that satisfy $\dprb$ thus form a chain of its ranking, a partial order by the proof of \cref{thm:ranking-potential}, that rises strictly at each such deviation of $\playerAlpha$, so $\playerAlpha$ makes at most $\cardOf{\impSetOf{\playerAlpha}} - 1$ of them.
  The sequence therefore has at most $\deviationBound$ deviations between action profiles that satisfy $\dprb$, and at most one more, from a first action profile that does not satisfy $\dprb$.

  For part (ii), the search follows an improving sequence, which has at most $\deviationBound + 1$ deviations by part (i).
  It ends at an action profile from which no deviation gives its player a strictly larger outcome, that is, at a Nash equilibrium.
  To find its moves, the search evaluates the game at the first action profile and at the deviations of one player from the action profiles that it visits.
  The search visits at most $\deviationBound + 2$ action profiles, and an action profile has $\deviationBound$ deviations of a single player, so the search evaluates the game at no more than $1 + (\deviationBound + 2) \deviationBound = (\deviationBound + 1)^2$ distinct action profiles.
  If the first action profile satisfies $\dprb$, so does every action profile of the sequence, by \cref{lem:profitable-deviations-feasible}.

  For part (iii), if every player ranks its actions consistently, the potential $\potentialThetaOf{\dprb}$ of \cref{thm:ranking-potential} has the stated form, with the identity maps into the rankings.
  Conversely, let a potential of this form exist, and let $\impOf{\playerAlpha} \rankRelOf{\playerAlpha} \impOf{\playerAlpha}'$, with action profiles $\tup{\impOf{\playerAlpha}, \actionProfileOf{-\playerAlpha}}$ and $\tup{\impOf{\playerAlpha}', \actionProfileOf{-\playerAlpha}}$ that satisfy $\dprb$.
  The second action profile gives $\playerAlpha$ a strictly larger outcome, so the potential is strictly larger at it, by \cref{def:potential}.
  The two values of the potential agree in the entry of every player other than $\playerAlpha$, so $\varphi_{\playerAlpha}(\impOf{\playerAlpha}) \posetlt \varphi_{\playerAlpha}(\impOf{\playerAlpha}')$.
  By part (iii) of \cref{thm:ranking-potential}, every player then ranks its actions consistently.
\end{proof}
{}

\begin{proof}[\cref{prop:co-designed-node}]\prooflabel{prop:co-designed-node}
  The diagram has one node $\nodev$, two players $\playerAlpha$ and $\playerBeta$, an empty set of edges and an empty set of exposed ports, so $\funPosetF$ and $\resPosetR$ are one-point \glsplposet, and the requirement $\dprb \defeq \resPosetR \setproduct \funPosetF$ accepts their single functionality and single resource.
  The node $\nodev$ has the functionality port $e$ and the resource port $c$, both with the \glsposet $\RealsNonNeg$.
  The player $\playerAlpha$ has the actions $\designOption{s}_1$ and $\designOption{s}_2$ at $\nodev$, and the player $\playerBeta$ has the actions $\designOption{g}_1$ and $\designOption{g}_2$.
  The realization map has one operating point per implementation,
  \begin{equation*}
    \realize_\nodev(\tup{\designOption{s}_j, \designOption{g}_k}) \defeq
    \begin{cases}
      \upperOf{\tup{1, 1}} & \text{if } j = k,\\
      \upperOf{\tup{0, 0}} & \text{if } j \neq k,
    \end{cases}
  \end{equation*}
  for $j, k \in \set{1, 2}$, where each operating point lists the value of $e$ and then the value of $c$.
  The player $\playerAlpha$ is interested in $e$ alone and maximizes it, and the player $\playerBeta$ is interested in $c$ alone and minimizes it.
  The port $e$ is a functionality and $c$ is a resource, so both players have interests with the query.

  The set of edges is empty and $\dprb$ accepts every functionality and resource, so the valuation $\catalogValsOf{\actionProfile}$ of every action profile respects every edge and meets $\dprb$, and every action profile satisfies $\dprb$ by part (ii) of \cref{prop:enumeration}.
  The auxiliary strategy $\auxStrategy$ takes the single operating point of the implementation at $\nodev$, so it takes $\catalogValsOf{\actionProfile}$ at every action profile $\actionProfile$.
  At an action profile $\tup{\designOption{s}_j, \designOption{g}_j}$, the valuation $\catalogValsOf{\actionProfile}$ gives $e = 1$ and $c = 1$, so $\playerAlpha$ has the outcome $1$ in $\RealsNonNeg$ and $\playerBeta$ the outcome $1$ in $\RealsNonNeg^\op$.
  At an action profile $\tup{\designOption{s}_j, \designOption{g}_k}$ with $j \neq k$, both players have the outcome $0$.
  At an action profile with $j = k$, the deviation of $\playerBeta$ to the other algorithm lowers $c$ from $1$ to $0$, which $\playerBeta$ strictly prefers.
  At an action profile with $j \neq k$, the deviation of $\playerAlpha$ to the sensor $\designOption{s}_k$ raises $e$ from $0$ to $1$, which $\playerAlpha$ strictly prefers.
  Hence no action profile is a Nash equilibrium.

  The map $\potentialPhiOf{\dprb}$ takes the value $\tup{1, 1}$ at the two action profiles with $j = k$ and the value $\tup{0, 0}$ at the other two, in $\RealsNonNeg \posetproduct \RealsNonNeg^\op$.
  The relation $\tup{1, 1} \posetleq \tup{0, 0}$ fails at the first entry, and $\tup{0, 0} \posetleq \tup{1, 1}$ fails at the second, since $0 \posetleq 1$ in $\RealsNonNeg^\op$ means $1 \leq 0$.
  The two values are therefore incomparable, no value of $\potentialPhiOf{\dprb}$ lies strictly above another, and $\potentialPhiOf{\dprb}$ is maximal at every action profile.
\end{proof}

%% file: sections/proofs/co-design-games.tex
\subsection{Proofs of the results on co-design games}
\label{sec:proofs-co-design-games}

This subsection proves the results of \cref{sec:co-design-game-of-diagram} and \cref{prop:aux-strategies-agree}.
Throughout, $\diagramD$ is a co-design diagram with players and interests, $\cdGameOf{\diagramD} = \tup{\PlayersN, \tupWithIndex{\impSetOf{\playerAlpha}}{\playerAlpha \in \PlayersN}, \realize}$ is its co-design game, and $\dprb \in \dpOf{\resPosetR}{\funPosetF}$ is an environment requirement.

\begin{proof}[\cref{lem:co-design-game-of-diagram}]\prooflabel{lem:co-design-game-of-diagram}
  For part (i), the set $\realize(\actionProfile)$ is an upper closure in $\left(\funPosetF \posetproduct \posetproductIndex{\playerAlpha \in \PlayersN} \outcomeSpaceOf{\playerAlpha}\right)^\op \posetproduct \resPosetR$, and an upper closure is an upper set by \cref{upper-sets}.
  Hence $\realize(\actionProfile)$ lies in $\dpOf{\funPosetF \posetproduct \posetproductIndex{\playerAlpha \in \PlayersN} \outcomeSpaceOf{\playerAlpha}}{\resPosetR}$.

  For part (ii), suppose first that $\portVals \in \portValSetOf{\actionProfile, \dprb}$.
  Then $\readOf{\portVals} = \tup{\tup{\portVal{\PortsPOfFun}, \tupWithIndex{\portVal{\interestPortsOf{\playerAlpha}}}{\playerAlpha \in \PlayersN}}, \portVal{\PortsPOfRes}}$ lies in $\realize(\actionProfile)$, and $\tup{\portVal{\PortsPOfRes}, \portVal{\PortsPOfFun}} \in \dprb$, so $\actionProfile$ satisfies $\dprb$ in $\cdGameOf{\diagramD}$.
  Conversely, suppose that $\tup{\tup{\poselxF, \outcomeProfile}, \poselxR} \in \realize(\actionProfile)$ and $\tup{\poselxR, \poselxF} \in \dprb$.
  By \cref{def:co-design-game-of-diagram}, some $\portVals \in \portValSetOf{\actionProfile}$ satisfies $\poselxF \posetleq \portVal{\PortsPOfFun}$ and $\portVal{\PortsPOfRes} \posetleq \poselxR$.
  Since $\dprb$ is an upper set of $\resPosetR^\op \posetproduct \funPosetF$, we have $\tup{\portVal{\PortsPOfRes}, \portVal{\PortsPOfFun}} \in \dprb$, so $\portVals \in \portValSetOf{\actionProfile, \dprb}$.
\end{proof}

\begin{proof}[\cref{prop:aux-strategies-agree}]\prooflabel{prop:aux-strategies-agree}
  By part (ii) of \cref{lem:co-design-game-of-diagram}, an auxiliary strategy of $\diagramD$ and an auxiliary strategy of $\cdGameOf{\diagramD}$ are both defined at exactly the action profiles $\actionProfile$ and environment requirements $\dprb$ with $\portValSetOf{\actionProfile, \dprb} \neq \emptySet$.

  For part (i), let $\portVals \defeq \auxStrategy(\actionProfile, \dprb) \in \portValSetOf{\actionProfile, \dprb}$ at such an action profile and requirement.
  The point $\readOf{\portVals}$ lies in $\realize(\actionProfile)$, because $\portVals \in \portValSetOf{\actionProfile}$, and its functionality $\portVal{\PortsPOfFun}$ and resource $\portVal{\PortsPOfRes}$ satisfy $\tup{\portVal{\PortsPOfRes}, \portVal{\PortsPOfFun}} \in \dprb$, because $\portVals$ meets $\dprb$.
  Hence $\readMap \mapFollowing \auxStrategy$ is an auxiliary strategy of $\cdGameOf{\diagramD}$.
  The games $\designGameOf{\diagramD}{\dprb}{\auxStrategy}$ and $\designGameOf{\cdGameOf{\diagramD}}{\dprb}{\readMap \mapFollowing \auxStrategy}$ have the players $\PlayersN$, the action sets $\impSetOf{\playerAlpha}$ and the outcome \glsplposet $\outcomeSpaceOf{\playerAlpha} \setsum \set{\inffeas}$.
  At an action profile $\actionProfile$ with $\portValSetOf{\actionProfile, \dprb} \neq \emptySet$, the outcome of $\playerAlpha$ in the second game is the entry of $\readOf{\auxStrategy(\actionProfile, \dprb)}$ for $\playerAlpha$, which is $\auxStrategy(\actionProfile, \dprb)_{\interestPortsOf{\playerAlpha}}$, the outcome of $\playerAlpha$ in the first game.
  At every other action profile, both outcomes are $\inffeas$, by part (ii) of \cref{lem:co-design-game-of-diagram}.
  The two games are therefore equal, and they have the same Nash equilibria, because \cref{def:nash-equilibrium} depends on the game alone.

  For part (ii), if $\auxStrategyGame = \readMap \mapFollowing \auxStrategy$, then $\auxStrategyGame(\actionProfile, \dprb) = \readOf{\auxStrategy(\actionProfile, \dprb)}$ with $\auxStrategy(\actionProfile, \dprb) \in \portValSetOf{\actionProfile, \dprb}$.
  Conversely, if $\auxStrategyGame(\actionProfile, \dprb)$ is the read of a valuation of $\portValSetOf{\actionProfile, \dprb}$ at every action profile and requirement at which $\auxStrategyGame$ is defined, choose such a valuation as $\auxStrategy(\actionProfile, \dprb)$ at each such action profile and requirement.
  The map $\auxStrategy$ is defined at the action profiles $\actionProfile$ and requirements $\dprb$ with $\portValSetOf{\actionProfile, \dprb} \neq \emptySet$, so it is an auxiliary strategy of $\diagramD$, and $\readMap \mapFollowing \auxStrategy = \auxStrategyGame$.

  For part (iii), let $\auxStrategyGame(\actionProfile, \dprb) = \tup{\tup{\poselxF, \outcomeProfile}, \poselxR}$ at an action profile and a requirement at which $\auxStrategyGame$ is defined, so that $\tup{\poselxR, \poselxF} \in \dprb$.
  By \cref{def:co-design-game-of-diagram}, some $\portVals \in \portValSetOf{\actionProfile}$ satisfies $\poselxF \posetleq \portVal{\PortsPOfFun}$, $\outcomeProfileOf{\playerAlpha} \posetleq \portVal{\interestPortsOf{\playerAlpha}}$ in $\outcomeSpaceOf{\playerAlpha}$ for every player $\playerAlpha$, and $\portVal{\PortsPOfRes} \posetleq \poselxR$.
  Since $\dprb$ is an upper set of $\resPosetR^\op \posetproduct \funPosetF$, the valuation $\portVals$ meets $\dprb$, so $\portVals \in \portValSetOf{\actionProfile, \dprb}$.
  Choose such a valuation as $\auxStrategy(\actionProfile, \dprb)$ at each such action profile and requirement.
  At an action profile that satisfies $\dprb$, the outcome of $\playerAlpha$ under $\auxStrategyGame$ is $\outcomeProfileOf{\playerAlpha}$, which is at most its outcome $\auxStrategy(\actionProfile, \dprb)_{\interestPortsOf{\playerAlpha}}$ under $\auxStrategy$.
  At every other action profile, both outcomes are $\inffeas$.
\end{proof}

%% file: sections/proofs/composition.tex
\subsection{Proofs of the results on compositions and examples that drop their conditions}
\label{sec:proofs-composition}

This subsection proves \cref{lem:interconnection} and the results of \cref{sec:co-design-game-diagram-interconnection,sec:restriction-composition-equilibria}, and its last examples show that neither condition of \cref{equilibria-restrict-components,equilibria-compose-components} can be dropped.
The realization of a co-design game at an action profile is an upper set of $(\funPosetF \posetproduct \posetproductIndex{\playerAlpha \in \PlayersN} \outcomeSpaceOf{\playerAlpha})^\op \posetproduct \resPosetR$, so a point stays in it when its functionality and its outcomes decrease and its resource increases.
An environment requirement $\dprb$ is an upper set of $\resPosetR^\op \posetproduct \funPosetF$, so a functionality and a resource that $\dprb$ accepts stay accepted when the resource decreases and the functionality increases.
For an interconnection $\cdGameOf{1} \interconnectOf{\EdgesE} \cdGameOf{2}$, a port valuation $\portVals$ of the two components and an outcome profile $\outcomeProfileOf{c}$ of $\cdGameOf{c}$ give the point $\tup{\tup{\portVal{\PortsPOfFunOf{c}}, \outcomeProfileOf{c}}, \portVal{\PortsPOfResOf{c}}}$ of $\cdGameOf{c}$, which we call the point of $\cdGameOf{c}$ of $\portVals$ and $\outcomeProfileOf{c}$.

\begin{proof}[\cref{lem:interconnection}]\prooflabel{lem:interconnection}
  For part (i), let $\tup{\tup{\poselxF, \outcomeProfile}, \poselxR}$ be a point of the realization of a composition at $\actionProfile$, and let $\poselxF' \posetleq \poselxF$, $\outcomeProfile' \posetleq \outcomeProfile$ and $\poselxR \posetleq \poselxR'$.
  Then $\outcomeProfile'_c \posetleq \outcomeProfileOf{c}$ for $c \in \set{1, 2}$, because the outcome \glsposet of a player of both components is the product of its outcome \glsplposet in the two games.
  For the interconnection, a witness $\portVals$ of the point satisfies $\poselxF' \posetleq \poselxF \posetleq \portVal{\PortsPOfFun}$ and $\portVal{\PortsPOfRes} \posetleq \poselxR \posetleq \poselxR'$, and the point of $\cdGameOf{c}$ of $\portVals$ and $\outcomeProfile'_c$ lies in $\realize_c(\actionProfileOf{c})$, because $\outcomeProfile'_c \posetleq \outcomeProfileOf{c}$.
  Hence $\portVals$ is a witness of $\tup{\tup{\poselxF', \outcomeProfile'}, \poselxR'}$.
  For the series composition, the value $\poselxRof{1}$ of the definition serves for the new point as well, because $\tup{\tup{\poselxF', \outcomeProfile'_1}, \poselxRof{1}} \in \realize_1(\actionProfileOf{1})$ and $\tup{\tup{\poselxRof{1}, \outcomeProfile'_2}, \poselxR'} \in \realize_2(\actionProfileOf{2})$.
  For the parallel composition, each of the two points decreases in its functionality and its outcomes and increases in its resource.
  For the feedback composition, the value $\poselxQ$ of the definition serves for the new point, because $\tup{\tup{\tup{\poselxF', \poselxQ}, \outcomeProfile'}, \tup{\poselxR', \poselxQ}} \in \realize(\actionProfile)$.

  For part (ii), consider the series composition first.
  Let $\tup{\tup{\poselxF, \outcomeProfile}, \poselxR}$ be a point of $\cdGameOf{1} \mthen \cdGameOf{2}$ at $\actionProfile$, with the value $\poselxRof{1} \in \resPosetRof{1}$ of the definition.
  The port valuation $\portVals$ with $\portVal{\portp_1} = \poselxF$, $\portVal{\portq_1} = \portVal{\portp_2} = \poselxRof{1}$ and $\portVal{\portq_2} = \poselxR$ is a witness of the point in the interconnection.
  Conversely, let $\portVals$ be a witness of a point $\tup{\tup{\poselxF, \outcomeProfile}, \poselxR}$ of the interconnection.
  Then $\tup{\tup{\poselxF, \outcomeProfileOf{1}}, \portVal{\portq_1}} \in \realize_1(\actionProfileOf{1})$, because $\poselxF \posetleq \portVal{\portp_1}$, and $\tup{\tup{\portVal{\portq_1}, \outcomeProfileOf{2}}, \poselxR} \in \realize_2(\actionProfileOf{2})$, because $\portVal{\portq_1} \posetleq \portVal{\portp_2}$ and $\portVal{\portq_2} \posetleq \poselxR$.
  The point therefore lies in the realization of the series composition, with $\poselxRof{1} = \portVal{\portq_1}$.
  For the parallel composition, a point $\tup{\tup{\tup{\poselxFof{1}, \poselxFof{2}}, \outcomeProfile}, \tup{\poselxRof{1}, \poselxRof{2}}}$ has the witness $\portVals$ with $\portVal{\portp_c} = \poselxFof{c}$ and $\portVal{\portq_c} = \poselxRof{c}$.
  Conversely, a witness $\portVals$ of such a point of the interconnection gives $\tup{\tup{\poselxFof{c}, \outcomeProfileOf{c}}, \poselxRof{c}} \in \realize_c(\actionProfileOf{c})$, because $\poselxFof{c} \posetleq \portVal{\portp_c}$ and $\portVal{\portq_c} \posetleq \poselxRof{c}$.

  For part (iii), let $\PortsPEdgeRes$ and $\PortsPEdgeFun$ be the sets of the resource ports and of the functionality ports that lie on an edge.
  By the assumption, each of these ports lies on exactly one edge, so the edges match $\PortsPEdgeRes$ with $\PortsPEdgeFun$ one to one.
  The functionality ports of the two components are the disjoint union of $\PortsPOfFun$ and $\PortsPEdgeFun$, and their resource ports are the disjoint union of $\PortsPOfRes$ and $\PortsPEdgeRes$.
  Up to the order of the ports, the parallel composition therefore has the functionality $\funPosetF \posetproduct \posetQ$ and the resource $\resPosetR \posetproduct \posetQ$, where the entry of $\posetQ$ for an edge $\tup{\portq, \portp}$ is the value at $\portp$ in the functionality and the value at $\portq$ in the resource.
  The feedback of the parallel composition realizes at $\actionProfile$ the points $\tup{\tup{\poselxF, \outcomeProfile}, \poselxR}$ for which some port valuation $\portVals$ has its points of $\cdGameOf{1}$ and $\cdGameOf{2}$ in $\realize_1(\actionProfileOf{1})$ and $\realize_2(\actionProfileOf{2})$, and satisfies $\portVal{\PortsPOfFun} = \poselxF$, $\portVal{\PortsPOfRes} = \poselxR$ and $\portVal{\portq} = \portVal{\portp}$ for every edge $\tup{\portq, \portp} \in \EdgesE$.
  Such a valuation is a witness of the point in the interconnection.
  Conversely, let $\portVals$ be a witness of a point $\tup{\tup{\poselxF, \outcomeProfile}, \poselxR}$ of the interconnection.
  Let $\portVals'$ agree with $\portVals$ except that $\portVal{\PortsPOfFun}' = \poselxF$, $\portVal{\PortsPOfRes}' = \poselxR$, and $\portVal{\portp}' = \portVal{\portq}$ for every edge $\tup{\portq, \portp} \in \EdgesE$.
  Each port changes at most once, because no port is both exposed and on an edge, and the ports of $\PortsPEdgeRes$ keep their values.
  The new values are at most the old ones at the functionality ports and at least the old ones at the resource ports, so the points of $\cdGameOf{1}$ and $\cdGameOf{2}$ of $\portVals'$ lie in $\realize_1(\actionProfileOf{1})$ and $\realize_2(\actionProfileOf{2})$.
  Since $\portVal{\portq}' = \portVal{\portq} = \portVal{\portp}'$ for every edge, the valuation $\portVals'$ shows that the point lies in the realization of the feedback composition.
\end{proof}

\begin{proof}[\cref{game-split-nodes}]\prooflabel{game-split-nodes}
  For part (i), write $\realize$ for the realization map of $\cdGameOf{\diagramD}$, $\realize_{\NodesW}$ and $\realize_{\NodesW'}$ for those of $\cdGameOf{\diagramD_{\NodesW}}$ and $\cdGameOf{\diagramD_{\NodesW'}}$, and $\realizeInterconnect$ for that of the interconnection.
  Write $\PortsPOf{\NodesW}$ and $\PortsPOf{\NodesW'}$ for the sets of the ports of the nodes in $\NodesW$ and in $\NodesW'$.
  The two co-design games have the players $\PlayersN$, the functionality $\funPosetF$ and the resource $\resPosetR$.
  Their action sets and outcome \glsplposet agree under the identification of the statement, because the ports of interest of a player $\playerAlpha$ in $\diagramD_{\NodesW}$ and in $\diagramD_{\NodesW'}$ are those of $\interestPortsOf{\playerAlpha} \setIntersection \PortsPOf{\NodesW}$ and of $\interestPortsOf{\playerAlpha} \setIntersection \PortsPOf{\NodesW'}$.
  Each edge of $\EdgesE_{\NodesW, \NodesW'}$ joins two ports that \cref{game-on-nodes} exposes, and each exposed port of $\diagramD$ is exposed in $\diagramD_{\NodesW}$ or in $\diagramD_{\NodesW'}$, so the interconnection is defined.
  It remains to show that $\realize(\actionProfile) = \realizeInterconnect(\actionProfile)$ for every action profile $\actionProfile$.

  Let $\tup{\tup{\poselxF, \outcomeProfile}, \poselxR} \in \realize(\actionProfile)$.
  By \cref{def:co-design-game-of-diagram}, some $\portVals \in \portValSetOf{\actionProfile}$ satisfies $\poselxF \posetleq \portVal{\PortsPOfFun}$, $\outcomeProfileOf{\playerAlpha} \posetleq \portVal{\interestPortsOf{\playerAlpha}}$ for every player $\playerAlpha$, and $\portVal{\PortsPOfRes} \posetleq \poselxR$.
  The values $\posely$ and $\poselz$ of $\portVals$ at $\PortsPOf{\NodesW}$ and at $\PortsPOf{\NodesW'}$ are valuations of $\diagramD_{\NodesW}$ and of $\diagramD_{\NodesW'}$ that $\actionProfileOf{\NodesW}$ and $\actionProfileOf{\NodesW'}$ admit, because the node conditions and the edges inside $\NodesW$ and inside $\NodesW'$ hold at $\portVals$.
  The point of $\cdGameOf{\diagramD_{\NodesW}}$ determined by $\portVals$ and $\outcomeProfileOf{\NodesW}$ agrees with $\readOf{\posely}$ at the exposed ports, and $\projOf{\NodesW}(\outcomeProfileOf{\playerAlpha}) \posetleq \portVal{\interestPortsOf{\playerAlpha} \setIntersection \PortsPOf{\NodesW}}$ for every player $\playerAlpha$.
  Since the realization order reverses the outcome order, the point lies weakly above $\readOf{\posely}$ and thus in $\realize_{\NodesW}(\actionProfileOf{\NodesW})$. The same holds for $\NodesW'$.
  The edges of $\EdgesE_{\NodesW, \NodesW'}$ hold at $\portVals$, and $\poselxF \posetleq \portVal{\PortsPOfFun}$ and $\portVal{\PortsPOfRes} \posetleq \poselxR$, so the values of $\portVals$ at the exposed ports of $\diagramD_{\NodesW}$ and of $\diagramD_{\NodesW'}$ form a witness of the point, which therefore lies in $\realizeInterconnect(\actionProfile)$.

  Conversely, let $\portVals$ be a witness of a point $\tup{\tup{\poselxF, \outcomeProfile}, \poselxR} \in \realizeInterconnect(\actionProfile)$.
  The point of $\cdGameOf{\diagramD_{\NodesW}}$ of $\portVals$ and $\outcomeProfileOf{\NodesW}$ lies in $\realize_{\NodesW}(\actionProfileOf{\NodesW})$, so by \cref{def:co-design-game-of-diagram} some valuation $\posely$ of $\diagramD_{\NodesW}$ that $\actionProfileOf{\NodesW}$ admits lies above $\portVals$ at the exposed functionality ports of $\diagramD_{\NodesW}$, below $\portVals$ at its exposed resource ports, and satisfies $\projOf{\NodesW}(\outcomeProfileOf{\playerAlpha}) \posetleq \posely_{\interestPortsOf{\playerAlpha} \setIntersection \PortsPOf{\NodesW}}$ for every player $\playerAlpha$.
  Likewise, some valuation $\poselz$ of $\diagramD_{\NodesW'}$ that $\actionProfileOf{\NodesW'}$ admits satisfies the same conditions for $\NodesW'$.
  Let $\portVals'$ be the valuation of $\diagramD$ that agrees with $\posely$ on $\PortsPOf{\NodesW}$ and with $\poselz$ on $\PortsPOf{\NodesW'}$.
  The node conditions and the edges inside $\NodesW$ and inside $\NodesW'$ hold at $\portVals'$.
  For an edge $\tup{\portq, \portp} \in \EdgesE_{\NodesW, \NodesW'}$ with $\portq \in \PortsPOf{\NodesW}$, the two ports are exposed in their diagrams, so $\posely_{\portq} \posetleq \portVal{\portq} \posetleq \portVal{\portp} \posetleq \poselz_{\portp}$, and the same holds with $\NodesW$ and $\NodesW'$ exchanged.
  Hence $\portVals' \in \portValSetOf{\actionProfile}$.
  Each exposed port of $\diagramD$ is exposed in its diagram, so $\poselxF \posetleq \portVal{\PortsPOfFun} \posetleq \portVal{\PortsPOfFun}'$ and $\portVal{\PortsPOfRes}' \posetleq \portVal{\PortsPOfRes} \posetleq \poselxR$.
  Together with $\outcomeProfileOf{\playerAlpha} \posetleq \portVal{\interestPortsOf{\playerAlpha}}'$ for every player $\playerAlpha$, these inequalities give $\tup{\tup{\poselxF, \outcomeProfile}, \poselxR} \in \realize(\actionProfile)$.

  For part (ii), the case $k = 1$ holds because $\NodesW_1 = \set{\nodev_1}$.
  For $k \geq 2$, apply part (i) to the diagram $\diagramD_{\NodesW_k}$ and its set of nodes $\NodesW_{k-1}$, whose complement is $\set{\nodev_k}$.
  The diagram on $\NodesW_{k-1}$ of $\diagramD_{\NodesW_k}$ is $\diagramD_{\NodesW_{k-1}}$.
  Both have the nodes, the edges, the players and the interest function of $\diagramD$ restricted to $\NodesW_{k-1}$.
  A port of a node in $\NodesW_{k-1}$ is exposed in the first diagram when it is exposed in $\diagramD$, lies on an edge to a node outside $\NodesW_k$, or lies on an edge to $\nodev_k$, which is when it is exposed in $\diagramD_{\NodesW_{k-1}}$.
  In the same way, the diagram on $\set{\nodev_k}$ of $\diagramD_{\NodesW_k}$ is $\diagramD_{\nodev_k}$.
  The edges of $\diagramD_{\NodesW_k}$ between $\NodesW_{k-1}$ and $\nodev_k$ are those of $\diagramD$, and the exposed ports of $\diagramD_{\NodesW_k}$ are those that the interconnection exposes.
  Finally, $\diagramD_{\NodesW_n} = \diagramD$, because $\NodesW_n = \NodesV$ and no port lies on an edge to a node outside $\NodesV$.

  For the claim of the text after \cref{game-split-nodes} that the interconnections of part (ii) meet the assumption of part (iii) of \cref{lem:interconnection}, assume that every port of $\diagramD$ lies on at most one edge and no port lies on an edge and is exposed.
  The ports of $\cdGameOf{\diagramD_{\NodesW_{k-1}}}$ and of $\cdGameOf{\diagramD_{\nodev_k}}$ are the ports that are exposed in the two diagrams.
  If such a port lies on an edge of $\EdgesE_{\NodesW_{k-1}, \set{\nodev_k}}$, that edge is its only edge and the port is not exposed in $\diagramD$, so it is not exposed in $\diagramD_{\NodesW_k}$, and the interconnection does not expose it.
  If it lies on no such edge, it is exposed in $\diagramD$ or lies on an edge to a node outside $\NodesW_k$, so it is exposed in $\diagramD_{\NodesW_k}$, and the interconnection exposes it.
  Part (iii) of \cref{lem:interconnection} therefore applies at every step.
\end{proof}

\begin{proof}[\cref{induced-environment-requirement-dp}]\prooflabel{induced-environment-requirement-dp}
  Let $\tup{\portVal{\PortsPOfResOf{c}}, \portVal{\PortsPOfFunOf{c}}} \in \dprbOf{c, \actionProfileOf{c'}}$ for a port valuation $\portVals$ that satisfies the three conditions of \cref{def:induced-environment-requirement}, and let $\poselxRof{c} \posetleq \portVal{\PortsPOfResOf{c}}$ and $\portVal{\PortsPOfFunOf{c}} \posetleq \poselxFof{c}$.
  Let $\portVals'$ agree with $\portVals$ except that $\portVal{\PortsPOfResOf{c}}' = \poselxRof{c}$ and $\portVal{\PortsPOfFunOf{c}}' = \poselxFof{c}$.
  The first condition holds for $\portVals'$, because $\portVals'$ agrees with $\portVals$ at the ports of $\cdGameOf{c'}$.
  Every edge joins a port of $\cdGameOf{c}$ and a port of $\cdGameOf{c'}$.
  For an edge $\tup{\portq, \portp}$ from a resource port of $\cdGameOf{c}$, $\portVal{\portq}' \posetleq \portVal{\portq} \posetleq \portVal{\portp} = \portVal{\portp}'$, and for an edge to a functionality port of $\cdGameOf{c}$, $\portVal{\portq}' = \portVal{\portq} \posetleq \portVal{\portp} \posetleq \portVal{\portp}'$.
  The values of $\portVals'$ at the exposed resource ports are at most those of $\portVals$, and its values at the exposed functionality ports are at least those of $\portVals$, so $\tup{\portVal{\PortsPOfRes}', \portVal{\PortsPOfFun}'} \in \dprb$.
  Hence $\tup{\poselxRof{c}, \poselxFof{c}} \in \dprbOf{c, \actionProfileOf{c'}}$, and $\dprbOf{c, \actionProfileOf{c'}}$ is an upper set of $\resPosetRof{c}^\op \posetproduct \funPosetFof{c}$.

  For the feedback, let $\tup{\tup{\poselxR, \poselxQ}, \tup{\poselxF, \poselxQ'}} \in \dprbOf{\posetQ}$, and let $\poselxR' \posetleq \poselxR$, $\posely \posetleq \poselxQ$, $\poselxF \posetleq \poselxF'$ and $\poselxQ' \posetleq \posely'$.
  Then $\tup{\poselxR', \poselxF'} \in \dprb$, and $\posely \posetleq \poselxQ \posetleq \poselxQ' \posetleq \posely'$, so $\tup{\tup{\poselxR', \posely}, \tup{\poselxF', \posely'}} \in \dprbOf{\posetQ}$.
\end{proof}

\begin{proof}[\cref{satisfaction-splits}]\prooflabel{satisfaction-splits}
  Suppose first that $\actionProfile$ satisfies $\dprb$, so that some point $\tup{\tup{\poselxF, \outcomeProfile}, \poselxR} \in \realize(\actionProfile)$ has $\tup{\poselxR, \poselxF} \in \dprb$.
  A witness $\portVals$ of the point satisfies $\poselxF \posetleq \portVal{\PortsPOfFun}$ and $\portVal{\PortsPOfRes} \posetleq \poselxR$, so $\tup{\portVal{\PortsPOfRes}, \portVal{\PortsPOfFun}} \in \dprb$.
  The valuation $\portVals$ with the outcome profile $\outcomeProfileOf{c'}$ therefore satisfies the three conditions of \cref{def:induced-environment-requirement}, so $\dprbOf{c, \actionProfileOf{c'}}$ accepts $\tup{\portVal{\PortsPOfResOf{c}}, \portVal{\PortsPOfFunOf{c}}}$.
  The point of $\cdGameOf{c}$ of $\portVals$ and $\outcomeProfileOf{c}$ lies in $\realize_c(\actionProfileOf{c})$, so $\actionProfileOf{c}$ satisfies $\dprbOf{c, \actionProfileOf{c'}}$.

  Conversely, suppose that some point $\tup{\tup{\poselxFof{c}, \outcomeProfileOf{c}}, \poselxRof{c}} \in \realize_c(\actionProfileOf{c})$ has $\tup{\poselxRof{c}, \poselxFof{c}} \in \dprbOf{c, \actionProfileOf{c'}}$.
  Some port valuation $\portVals$ with $\portVal{\PortsPOfResOf{c}} = \poselxRof{c}$ and $\portVal{\PortsPOfFunOf{c}} = \poselxFof{c}$ then satisfies the three conditions of \cref{def:induced-environment-requirement} with an outcome profile $\outcomeProfileOf{c'}$.
  Let $\outcomeProfile$ be the outcome profile of the interconnection whose restrictions are $\outcomeProfileOf{c}$ and $\outcomeProfileOf{c'}$.
  The valuation $\portVals$ is a witness of $\tup{\tup{\portVal{\PortsPOfFun}, \outcomeProfile}, \portVal{\PortsPOfRes}}$, and $\dprb$ accepts $\tup{\portVal{\PortsPOfRes}, \portVal{\PortsPOfFun}}$, so $\actionProfile$ satisfies $\dprb$.

  For the feedback, suppose first that $\actionProfile$ satisfies $\dprb$ in $\traceOf{\cdGame}$.
  Then some point $\tup{\tup{\poselxF, \outcomeProfile}, \poselxR}$ of the realization of $\traceOf{\cdGame}$ at $\actionProfile$ has $\tup{\poselxR, \poselxF} \in \dprb$, and some $\poselxQ \in \posetQ$ has $\tup{\tup{\tup{\poselxF, \poselxQ}, \outcomeProfile}, \tup{\poselxR, \poselxQ}} \in \realize(\actionProfile)$.
  Since $\tup{\tup{\poselxR, \poselxQ}, \tup{\poselxF, \poselxQ}} \in \dprbOf{\posetQ}$, the action profile $\actionProfile$ satisfies $\dprbOf{\posetQ}$ in $\cdGame$.
  Conversely, suppose that $\tup{\tup{\tup{\poselxF, \poselxQ'}, \outcomeProfile}, \tup{\poselxR, \poselxQ}} \in \realize(\actionProfile)$ and $\tup{\tup{\poselxR, \poselxQ}, \tup{\poselxF, \poselxQ'}} \in \dprbOf{\posetQ}$, so that $\tup{\poselxR, \poselxF} \in \dprb$ and $\poselxQ \posetleq \poselxQ'$.
  Then $\tup{\tup{\tup{\poselxF, \poselxQ}, \outcomeProfile}, \tup{\poselxR, \poselxQ}} \in \realize(\actionProfile)$, because the functionality decreases.
  Hence $\tup{\tup{\poselxF, \outcomeProfile}, \poselxR}$ lies in the realization of $\traceOf{\cdGame}$ at $\actionProfile$, and $\actionProfile$ satisfies $\dprb$ in $\traceOf{\cdGame}$.
\end{proof}

\begin{proof}[\cref{prop:aux-strategy-restriction}]\prooflabel{prop:aux-strategy-restriction}
  For part (i), let $\actionProfileOf{c}$ satisfy $\dprbOf{c, \actionProfileOf{c'}}$.
  By \cref{satisfaction-splits}, the action profile $\actionProfile \defeq \tup{\actionProfileOf{c}, \actionProfileOf{c'}}$ satisfies $\dprb$, so the point $\auxStrategyGame(\actionProfile, \dprb) = \tup{\tup{\poselxF, \outcomeProfile}, \poselxR}$ is defined, and it has a witness $\portVals$.
  The point of $\cdGameOf{c}$ of $\portVals$ and $\outcomeProfileOf{c}$ lies in $\realize_c(\actionProfileOf{c})$.
  The valuation $\portVals$ satisfies the three conditions of \cref{def:induced-environment-requirement} with the outcome profile $\outcomeProfileOf{c'}$, the last one because $\portVal{\PortsPOfRes} \posetleq \poselxR$, $\poselxF \posetleq \portVal{\PortsPOfFun}$ and $\tup{\poselxR, \poselxF} \in \dprb$.
  Hence $\dprbOf{c, \actionProfileOf{c'}}$ accepts this point of $\cdGameOf{c}$, whose outcome profile is $\outcomeProfileOf{c}$.
  Choosing such a point at each action profile that satisfies $\dprbOf{c, \actionProfileOf{c'}}$ gives a restriction of $\auxStrategyGame$ to $\cdGameOf{c}$ at $\actionProfileOf{c'}$.
  Every restriction $\auxStrategyGameOf{c}$ gives a game with the players $\PlayersN_c$, the action sets $\impSetOf{c, \playerAlpha}$ and the outcome \glsplposet $\outcomeSpaceOf{c, \playerAlpha} \setsum \set{\inffeas}$.
  Its outcome map gives a player $\playerAlpha \in \PlayersN_c$ the entry for $\playerAlpha$ of $\outcomeProfileOf{c}$, which is $\projOf{c}(\outcomeProfileOf{\playerAlpha})$, at an action profile that satisfies $\dprbOf{c, \actionProfileOf{c'}}$, and $\inffeas$ at every other action profile.
  \Cref{def:aux-strategy-restriction} fixes these outcomes, so all the restrictions give the same game.

  For part (ii), let $\cdGameOf{1}$ have the player $\playerAlpha$ with one action, the one-point functionality \glsposet, the resource \glsposet $\set{0, 1}$ ordered as numbers, and the outcome \glsposet $\outcomeSpaceOf{1, \playerAlpha} = \set{0, 1}$.
  Its realization is the set of the points whose outcome $\outcomeProfileOf{\playerAlpha}$ and resource $\posely$ satisfy $\outcomeProfileOf{\playerAlpha} \leq \posely$, so the supplier $\playerAlpha$ receives at most the price $\posely$ that $\cdGameOf{1}$ requires.
  Let $\cdGameOf{2}$ have the player $\playerBeta$ with one action, the functionality \glsposet $\set{0, 1}$, the one-point resource \glsposet, and the outcome \glsposet $\outcomeSpaceOf{2, \playerBeta} = \set{0, 1}^\op$, in which a lower price is better.
  Its realization is the set of the points whose functionality $\poselz$ and outcome $\outcomeProfileOf{\playerBeta}$ satisfy $\poselz \leq \outcomeProfileOf{\playerBeta}$ as numbers, so the buyer $\playerBeta$ pays at least the price $\poselz$ that $\cdGameOf{2}$ provides.
  Both sets are upper sets, because lowering $\outcomeProfileOf{\playerAlpha}$ or raising $\posely$ keeps the first inequality, and lowering $\poselz$ or lowering $\outcomeProfileOf{\playerBeta}$ in $\set{0, 1}^\op$ keeps the second.
  The series composition has one-point functionality and resource \glsplposet, and let $\dprb$ accept the one functionality and the one resource.
  By part (ii) of \cref{lem:interconnection}, the series composition is an interconnection with one edge, so \cref{def:induced-environment-requirement,def:aux-strategy-restriction} apply to it.
  A point of the series composition with the outcomes $\outcomeProfileOf{\playerAlpha}$ and $\outcomeProfileOf{\playerBeta}$ needs some $\posely$ with $\outcomeProfileOf{\playerAlpha} \leq \posely \leq \outcomeProfileOf{\playerBeta}$, so every auxiliary strategy of the series composition gives outcomes with $\outcomeProfileOf{\playerAlpha} \leq \outcomeProfileOf{\playerBeta}$.
  The requirement $\dprbOf{1, \actionProfileOf{2}}$ accepts every price $\posely$, because $\cdGameOf{2}$ provides $\poselz = 1$ with $\outcomeProfileOf{\playerBeta} = 1$.
  The requirement $\dprbOf{2, \actionProfileOf{1}}$ accepts every price $\poselz$, because $\cdGameOf{1}$ requires $\posely = 0$ with $\outcomeProfileOf{\playerAlpha} = 0$.
  Let $\auxStrategyGameOf{1}$ pick the point of $\cdGameOf{1}$ with $\outcomeProfileOf{\playerAlpha} = \posely = 1$, and let $\auxStrategyGameOf{2}$ pick the point of $\cdGameOf{2}$ with $\poselz = \outcomeProfileOf{\playerBeta} = 0$.
  An auxiliary strategy of the series composition with these two restrictions would give $\outcomeProfileOf{\playerAlpha} = 1$ and $\outcomeProfileOf{\playerBeta} = 0$, which violates $\outcomeProfileOf{\playerAlpha} \leq \outcomeProfileOf{\playerBeta}$.
\end{proof}

\begin{proof}[\cref{feedback-equilibria}]\prooflabel{feedback-equilibria}
  By \cref{satisfaction-splits}, an action profile satisfies $\dprb$ in $\traceOf{\cdGame}$ exactly when it satisfies $\dprbOf{\posetQ}$ in $\cdGame$, so the maps of both parts are defined at the same action profiles.

  For part (i), let $\actionProfile$ satisfy $\dprbOf{\posetQ}$ and $\auxStrategyGame(\actionProfile, \dprb) = \tup{\tup{\poselxF, \outcomeProfile}, \poselxR}$.
  This point lies in the realization of $\traceOf{\cdGame}$, so some $\poselxQ$ has $\tup{\tup{\tup{\poselxF, \poselxQ}, \outcomeProfile}, \tup{\poselxR, \poselxQ}} \in \realize(\actionProfile)$, and $\dprbOf{\posetQ}$ accepts the functionality $\tup{\poselxF, \poselxQ}$ and the resource $\tup{\poselxR, \poselxQ}$, because $\tup{\poselxR, \poselxF} \in \dprb$.
  Hence $\auxStrategyGame'$ is an auxiliary strategy for $\dprbOf{\posetQ}$.
  For part (ii), let $\actionProfile$ satisfy $\dprb$ in $\traceOf{\cdGame}$ and $\auxStrategyGame'(\actionProfile, \dprbOf{\posetQ}) = \tup{\tup{\tup{\poselxF, \poselxQ'}, \outcomeProfile}, \tup{\poselxR, \poselxQ}}$.
  Since $\dprbOf{\posetQ}$ accepts this point, $\tup{\poselxR, \poselxF} \in \dprb$ and $\poselxQ \posetleq \poselxQ'$.
  Lowering the functionality gives $\tup{\tup{\tup{\poselxF, \poselxQ}, \outcomeProfile}, \tup{\poselxR, \poselxQ}} \in \realize(\actionProfile)$, so $\tup{\tup{\poselxF, \outcomeProfile}, \poselxR}$ lies in the realization of $\traceOf{\cdGame}$, and $\dprb$ accepts it.
  Hence $\auxStrategyGame$ is an auxiliary strategy for $\dprb$.

  In both parts, the two games have the players, the action sets and the outcome \glsplposet of $\cdGame$.
  At an action profile that satisfies the requirements, the points of the two auxiliary strategies carry the same outcome profile $\outcomeProfile$, and at every other action profile both games give every player $\inffeas$.
  The two games are therefore equal, and they have the same Nash equilibria, because \cref{def:nash-equilibrium} depends on the game alone.
\end{proof}

The two theorems rest on one comparison.
Let $\auxStrategyGame$ be an auxiliary strategy of $\cdGame = \cdGameOf{1} \interconnectOf{\EdgesE} \cdGameOf{2}$ for $\dprb$, let $\actionProfile$ and $\actionProfile'$ be action profiles of $\cdGame$ with $\actionProfileOf{c'}' = \actionProfileOf{c'}$, and let $\auxStrategyGameOf{c}$ be a restriction of $\auxStrategyGame$ to $\cdGameOf{c}$ at $\actionProfileOf{c'}$.
By \cref{satisfaction-splits}, $\actionProfile$ satisfies $\dprb$ exactly when $\actionProfileOf{c}$ satisfies $\dprbOf{c, \actionProfileOf{c'}}$, and the same holds for $\actionProfile'$.
Write $\outcomeMapOf{\playerAlpha}$ for the outcome maps of $\designGameOf{\cdGame}{\dprb}{\auxStrategyGame}$ and $\outcomeMapOf{c, \playerAlpha}$ for those of $\designGameOf{\cdGameOf{c}}{\dprbOf{c, \actionProfileOf{c'}}}{\auxStrategyGameOf{c}}$.
By part (i) of \cref{prop:aux-strategy-restriction}, $\outcomeMapOf{c, \playerAlpha}(\actionProfileOf{c}) = \projOf{c}(\outcomeMapOf{\playerAlpha}(\actionProfile))$ for a player $\playerAlpha \in \PlayersN_c$ when $\actionProfile$ satisfies $\dprb$, and the same holds for $\actionProfile'$.

\begin{proof}[\cref{equilibria-restrict-components}]\prooflabel{equilibria-restrict-components}
  Fix $c \in \set{1, 2}$, and suppose that a player $\playerAlpha \in \PlayersN_c$ has an action $\impOf{\playerAlpha}' \in \impSetOf{c, \playerAlpha}$ whose action profile $\actionProfileOf{c}'$, obtained from $\actionProfileOf{c}^\eqlibrium$ by replacing the action of $\playerAlpha$, satisfies $\outcomeMapOf{c, \playerAlpha}(\actionProfileOf{c}^\eqlibrium) \posetlt \outcomeMapOf{c, \playerAlpha}(\actionProfileOf{c}')$.
  Let $\actionProfile'$ be the action profile of $\cdGame$ obtained from $\actionProfile^\eqlibrium$ by replacing the entry of the action of $\playerAlpha$ for $\cdGameOf{c}$ with $\impOf{\playerAlpha}'$.
  Its restrictions are $\actionProfileOf{c}'$ and $\actionProfileOf{c'}^\eqlibrium$, and it differs from $\actionProfile^\eqlibrium$ in the action of $\playerAlpha$ alone.
  The outcome $\outcomeMapOf{c, \playerAlpha}(\actionProfileOf{c}')$ lies strictly above another outcome, so it is not $\inffeas$, and $\actionProfile'$ satisfies $\dprb$ by the comparison above.

  If $\actionProfile^\eqlibrium$ does not satisfy $\dprb$, then $\outcomeMapOf{\playerAlpha}(\actionProfile^\eqlibrium) = \inffeas \posetlt \outcomeMapOf{\playerAlpha}(\actionProfile')$.
  If $\actionProfile^\eqlibrium$ satisfies $\dprb$, then $\projOf{c}(\outcomeMapOf{\playerAlpha}(\actionProfile^\eqlibrium)) \posetlt \projOf{c}(\outcomeMapOf{\playerAlpha}(\actionProfile'))$ by the comparison above.
  For $\playerAlpha \in \PlayersN_c \setminus \PlayersN_{c'}$, the map $\projOf{c}$ is the identity, so $\outcomeMapOf{\playerAlpha}(\actionProfile^\eqlibrium) \posetlt \outcomeMapOf{\playerAlpha}(\actionProfile')$.
  For $\playerAlpha \in \PlayersN_1 \setIntersection \PlayersN_2$, the action profiles $\actionProfile^\eqlibrium$ and $\actionProfile'$ satisfy $\dprb$ and differ only in the entry of the action of $\playerAlpha$ for $\cdGameOf{c}$, so the entries for $\cdGameOf{c'}$ of the two outcomes are equal, because $\auxStrategyGame$ has no spillover.
  The product order then gives $\outcomeMapOf{\playerAlpha}(\actionProfile^\eqlibrium) \posetlt \outcomeMapOf{\playerAlpha}(\actionProfile')$.
  In every case, the deviation to $\actionProfile'$ gives $\playerAlpha$ a strictly larger outcome in $\designGameOf{\cdGame}{\dprb}{\auxStrategyGame}$, which contradicts the equilibrium $\actionProfile^\eqlibrium$.
\end{proof}

\begin{proof}[\cref{equilibria-compose-components}]\prooflabel{equilibria-compose-components}
  Suppose that a player $\playerAlpha \in \PlayersN$ has an action $\impOf{\playerAlpha}' \in \impSetOf{\playerAlpha}$ whose action profile $\actionProfile'$, obtained from $\actionProfile$ by replacing the action of $\playerAlpha$, satisfies $\outcomeMapOf{\playerAlpha}(\actionProfile) \posetlt \outcomeMapOf{\playerAlpha}(\actionProfile')$.
  The player changes its action for one game alone.
  For $\playerAlpha \in \PlayersN_c \setminus \PlayersN_{c'}$, the player acts in $\cdGameOf{c}$ alone.
  For $\playerAlpha \in \PlayersN_1 \setIntersection \PlayersN_2$, the assumption gives a component in which $\playerAlpha$ has a single action, and we call it $\cdGameOf{c'}$, so that $\projOf{c'}(\impOf{\playerAlpha}') = \projOf{c'}(\impOf{\playerAlpha})$.
  In both cases, $\actionProfileOf{c'}' = \actionProfileOf{c'}$, and $\actionProfileOf{c}'$ differs from $\actionProfileOf{c}$ in the action of $\playerAlpha$ alone.
  The outcome $\outcomeMapOf{\playerAlpha}(\actionProfile')$ lies strictly above another outcome, so it is not $\inffeas$, and $\actionProfile'$ satisfies $\dprb$, so $\actionProfileOf{c}'$ satisfies $\dprbOf{c, \actionProfileOf{c'}}$ by the comparison above.

  If $\actionProfile$ does not satisfy $\dprb$, then $\actionProfileOf{c}$ does not satisfy $\dprbOf{c, \actionProfileOf{c'}}$, and $\outcomeMapOf{c, \playerAlpha}(\actionProfileOf{c}) = \inffeas \posetlt \outcomeMapOf{c, \playerAlpha}(\actionProfileOf{c}')$.
  If $\actionProfile$ satisfies $\dprb$, consider the two cases.
  For $\playerAlpha \in \PlayersN_c \setminus \PlayersN_{c'}$, the map $\projOf{c}$ is the identity, and the comparison above gives $\outcomeMapOf{c, \playerAlpha}(\actionProfileOf{c}) \posetlt \outcomeMapOf{c, \playerAlpha}(\actionProfileOf{c}')$.
  For $\playerAlpha \in \PlayersN_1 \setIntersection \PlayersN_2$, the action profiles $\actionProfile$ and $\actionProfile'$ satisfy $\dprb$ and differ only in the entry of the action of $\playerAlpha$ for $\cdGameOf{c}$, so the entries for $\cdGameOf{c'}$ of the two outcomes are equal, because $\auxStrategyGame$ has no spillover.
  The strict inequality between the two outcomes then holds for their entries for $\cdGameOf{c}$, and the comparison above gives $\outcomeMapOf{c, \playerAlpha}(\actionProfileOf{c}) \posetlt \outcomeMapOf{c, \playerAlpha}(\actionProfileOf{c}')$.
  In every case, the deviation to $\actionProfileOf{c}'$ gives $\playerAlpha$ a strictly larger outcome in $\designGameOf{\cdGameOf{c}}{\dprbOf{c, \actionProfileOf{c'}}}{\auxStrategyGameOf{c}}$, which contradicts the equilibrium $\actionProfileOf{c}$.
\end{proof}

\begin{proof}[\cref{lem:no-spillover-least-pick}]\prooflabel{lem:no-spillover-least-pick}
  Every player $\playerAlpha$ is a player of both components of the interconnection.
  Let $c$ be one of the two parts, $c'$ the other, and let $\actionProfile$ and $\actionProfile'$ satisfy $\dprb$ and differ only in the actions of $\playerAlpha$ at the nodes of $c$.
  If $\playerAlpha$ designs no node of $c$, then $\actionProfile = \actionProfile'$.
  Otherwise, the outcome of $\playerAlpha$ for $\cdGameOf{\diagramD_{c'}}$ at $\readOf{\auxStrategy(\actionProfile, \dprb)}$ is the tuple of the values of $\auxStrategy(\actionProfile, \dprb)$ at the ports of the nodes of $c'$ in which $\playerAlpha$ is interested, by \cref{game-split-nodes}.
  Each such port belongs to a node $\nodev$ of $c'$, and $\playerAlpha$ designs a node of $c$, the part that does not contain $\nodev$.
  By the assumption, the implementations of $\nodev$ have one operating point each and $\auxStrategy$ takes the single operating point of the implementation at $\nodev$, so the value of the port is the value of this operating point at the implementation of $\nodev$ that the action profile gives.
  The action profiles $\actionProfile$ and $\actionProfile'$ give the nodes of $c'$ the same implementations, so the outcomes of $\playerAlpha$ for $\cdGameOf{\diagramD_{c'}}$ at the two action profiles are equal.
\end{proof}

\begin{proof}[\cref{cor:equilibria-split-nodes}]\prooflabel{cor:equilibria-split-nodes}
  Write $\dprbOf{\NodesW} \defeq \dprbOf{\NodesW, \actionProfileOf{\NodesW'}}$, and $\realize_{\NodesW'}$ for the realization map of $\cdGameOf{\diagramD_{\NodesW'}}$.
  For the first claim of part (i), let $\posely$ be a valuation of $\diagramD_{\NodesW}$ that $\actionProfileOf{\NodesW}$ admits and that meets $\dprbOf{\NodesW}$.
  By \cref{def:induced-environment-requirement}, some port valuation $\portVals$ of the exposed ports of $\diagramD_{\NodesW}$ and $\diagramD_{\NodesW'}$ agrees with $\posely$ at the exposed ports of $\diagramD_{\NodesW}$, has its point of $\cdGameOf{\diagramD_{\NodesW'}}$ in $\realize_{\NodesW'}(\actionProfileOf{\NodesW'})$ for some outcome profile, respects the edges between $\NodesW$ and $\NodesW'$, and has $\tup{\portVal{\PortsPOfRes}, \portVal{\PortsPOfFun}} \in \dprb$.
  By \cref{def:co-design-game-of-diagram}, some valuation $\poselz$ of $\diagramD_{\NodesW'}$ that $\actionProfileOf{\NodesW'}$ admits lies above $\portVals$ at the exposed functionality ports of $\diagramD_{\NodesW'}$ and below $\portVals$ at its exposed resource ports.
  As in the proof of \cref{game-split-nodes}, the valuation of $\diagramD$ that agrees with $\posely$ and with $\poselz$ lies in $\portValSetOf{\actionProfile}$.
  Its values at the exposed ports of $\diagramD$ in $\NodesW$ are those of $\portVals$, its values at the exposed functionality ports in $\NodesW'$ are at least those of $\portVals$, and its values at the exposed resource ports in $\NodesW'$ are at most those of $\portVals$, so it meets $\dprb$.
  Conversely, let $\portVals \in \portValSetOf{\actionProfile, \dprb}$, with values $\posely$ and $\poselz$ at the ports of the nodes in $\NodesW$ and in $\NodesW'$.
  The node conditions and the edges inside $\NodesW$ and inside $\NodesW'$ hold at $\portVals$, so $\posely$ and $\poselz$ are valuations of $\diagramD_{\NodesW}$ and of $\diagramD_{\NodesW'}$ that $\actionProfileOf{\NodesW}$ and $\actionProfileOf{\NodesW'}$ admit.
  The point of $\cdGameOf{\diagramD_{\NodesW'}}$ that reads $\poselz$ therefore lies in $\realize_{\NodesW'}(\actionProfileOf{\NodesW'})$, the edges between $\NodesW$ and $\NodesW'$ hold at $\portVals$, and $\portVals$ meets $\dprb$.
  The values of $\portVals$ at the exposed ports of the two diagrams therefore satisfy the three conditions of \cref{def:induced-environment-requirement}, so $\posely$ meets $\dprbOf{\NodesW}$.

  For the second claim of part (i), let $\actionProfileOf{\NodesW}'$ satisfy $\dprbOf{\NodesW}$ in $\cdGameOf{\diagramD_{\NodesW}}$.
  By \cref{satisfaction-splits}, part (i) of \cref{game-split-nodes} and part (ii) of \cref{lem:co-design-game-of-diagram}, the action profile $\tup{\actionProfileOf{\NodesW}', \actionProfileOf{\NodesW'}}$ admits a valuation that meets $\dprb$, so $\auxStrategy$ is defined there.
  By the first claim, with $\actionProfileOf{\NodesW}'$ in place of $\actionProfileOf{\NodesW}$, the values of $\auxStrategy(\tup{\actionProfileOf{\NodesW}', \actionProfileOf{\NodesW'}}, \dprb)$ at the ports of the nodes in $\NodesW$ form a valuation in $\portValSetOf{\actionProfileOf{\NodesW}', \dprbOf{\NodesW}}$, so $\auxStrategyOf{\NodesW}$ is an auxiliary strategy for $\dprbOf{\NodesW}$.
  The read of this valuation in $\diagramD_{\NodesW}$ lies in the realization of $\cdGameOf{\diagramD_{\NodesW}}$ at $\actionProfileOf{\NodesW}'$, and $\dprbOf{\NodesW}$ accepts it, because the valuation meets $\dprbOf{\NodesW}$.
  Its outcome profile is the restriction to $\cdGameOf{\diagramD_{\NodesW}}$ of the outcome profile of $\readOf{\auxStrategy(\tup{\actionProfileOf{\NodesW}', \actionProfileOf{\NodesW'}}, \dprb)}$, because the outcome of a player in $\diagramD_{\NodesW}$ consists of the values at its ports of interest at the nodes in $\NodesW$, which form the entry for $\cdGameOf{\diagramD_{\NodesW}}$ of its outcome in $\diagramD$ under the identification of part (i) of \cref{game-split-nodes}.
  Hence $\readMap \mapFollowing \auxStrategyOf{\NodesW}$ is a restriction of $\readMap \mapFollowing \auxStrategy$ to $\cdGameOf{\diagramD_{\NodesW}}$ at $\actionProfileOf{\NodesW'}$.

  The proof of part (i) of \cref{prop:aux-strategies-agree} uses an auxiliary strategy at the requirement at hand alone, so it applies to $\diagramD_{\NodesW}$ and the auxiliary strategy $\auxStrategyOf{\NodesW}$ for $\dprbOf{\NodesW}$, and gives $\designGameOf{\diagramD_{\NodesW}}{\dprbOf{\NodesW}}{\auxStrategyOf{\NodesW}} = \designGameOf{\cdGameOf{\diagramD_{\NodesW}}}{\dprbOf{\NodesW}}{\readMap \mapFollowing \auxStrategyOf{\NodesW}}$.
  By part (i) of \cref{game-split-nodes} and part (i) of \cref{prop:aux-strategies-agree}, $\designGameOf{\diagramD}{\dprb}{\auxStrategy}$ is the game of the interconnection under $\readMap \mapFollowing \auxStrategy$.
  Part (ii) then follows from \cref{equilibria-restrict-components}.
  For part (iii), a player has a single action in each part in which it designs no node, since its action set there is a product of singletons.
  By assumption, this holds in at least one part for every player, and in both parts for a player who designs no node.
  Part (iii) therefore follows from \cref{equilibria-interconnection-characterization}, applied to $\NodesW$ and to $\NodesW'$.
\end{proof}

\Cref{ex:need-spillover-restrict,ex:need-spillover-compose,ex:need-actions} below show that no condition of \cref{equilibria-restrict-components,equilibria-compose-components} can be dropped, each with one player and two nodes.
In each of them, a diagram $\diagramD$ has the nodes $\nodev_1$ and $\nodev_2$ and the player $\playerAlpha$.
An edge joins a resource port of $\nodev_1$ to a functionality port of $\nodev_2$, both with the \glsposet $\set{0, 1}$ ordered as numbers, and no port is exposed.
The system-level functionality and resource are then the one-point \glsposet of the empty tuple, and $\dprb$ accepts the one functionality and the one resource, so an action profile satisfies $\dprb$ exactly when it admits a valuation.
Every other \glsposet below is $\set{0, 1}$ ordered as numbers.
The diagram splits at $\NodesW = \set{\nodev_1}$ as in part (i) of \cref{game-split-nodes}, and the interconnection has the auxiliary strategy $\readMap \mapFollowing \auxStrategy$ for the auxiliary strategy $\auxStrategy$ of $\diagramD$ that each example gives.
By \cref{satisfaction-splits}, part (i) of \cref{game-split-nodes} and part (ii) of \cref{lem:co-design-game-of-diagram}, an action profile of one part satisfies its induced requirement exactly when, together with the action profile of the other part, it admits a valuation.
By part (i) of \cref{prop:aux-strategy-restriction}, the outcome of $\playerAlpha$ in the game of a part at such an action profile consists of the values that $\auxStrategy$ gives the ports of interest of $\playerAlpha$ in that part.
In each example, the auxiliary strategy $\auxStrategy$ is fixed at the action profiles with the requirement $\dprb$, and at an action profile with another requirement it takes any valuation that meets that requirement, because the games below use $\auxStrategy$ at $\dprb$ alone.

The first two examples share one diagram, in which an operator $\playerAlpha$ chooses a bus that draws power from a charger that no player designs, and the auxiliary strategy takes the least fee that the drawn power allows.
The better bus draws more power at a higher fee, so a change of the bus changes the fee, and the auxiliary strategy has spillover when the operator is interested in the fee.

\begin{example}[The bus and the charger]
  \label{ex:bus-charger}
  The node $\nodev_1$ is the bus, which $\playerAlpha$ designs with the actions $\impi \in \set{0, 1}$.
  It provides the quality $g$ and requires the power $\posely$, and its implementation $\impi$ has the one operating point $\tup{\impi, \impi}$, so $g \leq \impi \leq \posely$.
  The node $\nodev_2$ is the charger.
  It provides the power $\poselz$, requires the fee $\varphi$, and realizes the \glsdp of the powers $\poselz$ and the fees $\varphi$ with $\poselz \leq \varphi$, whose two minimal points $\tup{0, 0}$ and $\tup{1, 1}$ are incomparable.
  The edge is $\posely \leq \poselz$, so every action profile admits a valuation, such as $\posely = \poselz = \varphi = 1$.
  At the action profile $\impi$, every admitted valuation has $\posely \geq \impi$ and $\varphi \geq \poselz \geq \posely \geq \impi$, and the valuation with $g = \posely = \poselz = \varphi = \impi$ is admitted.
  Let $\auxStrategy$ take this valuation at the action profile $\impi$, which has the least power $\posely$ and the least fee $\varphi$ that the action profile admits and the greatest quality $g$.
  The game of $\nodev_1$ has the two action profiles $0$ and $1$, which both satisfy its induced requirement, and the game of $\nodev_2$ has one action profile, at which $\playerAlpha$ has its single action.
\end{example}

An operator who wants a better bus and a lower fee cannot rank the two buses in the whole game, because the better bus draws more power at a higher fee.
In the game of the bus alone, the fee is no outcome of the operator, and the better bus gives it a larger outcome.
An equilibrium of the whole game with the worse bus therefore restricts to no equilibrium of the game of the bus.
The auxiliary strategy gives the operator its best outcome at every action profile, so the operator agrees on it, and the condition of no spillover cannot be dropped also under an auxiliary strategy on which the player agrees.

\begin{example}[Spillover breaks the restriction of an equilibrium]
  \label{ex:need-spillover-restrict}
  In the diagram of \cref{ex:bus-charger}, let $\playerAlpha$ maximize the quality and minimize the fee, so that its outcome \glsposet is $\set{0, 1} \posetproduct \set{0, 1}^\op$.
  Its outcomes are $\tup{0, 0}$ at the action profile $0$ and $\tup{1, 1}$ at the action profile $1$, which are incomparable, so both action profiles are Nash equilibria of $\designGameOf{\diagramD}{\dprb}{\auxStrategy}$.
  In the game of $\nodev_1$, the outcome of $\playerAlpha$ is the quality, $0$ at the action profile $0$ and $1$ at the action profile $1$, so the restriction of the equilibrium $0$ is no Nash equilibrium.
\end{example}

An operator who earns the fee and is interested in the fee alone gains by the better bus, which raises the fee.
The gain is absent from the game of the bus alone, in which the operator is interested in no port.
The worse bus is then an equilibrium of each component and no equilibrium of the whole game.
The auxiliary strategy pays the least fee, which this operator would not choose.

\begin{example}[Spillover breaks the composition of equilibria]
  \label{ex:need-spillover-compose}
  In the diagram of \cref{ex:bus-charger}, let $\playerAlpha$ maximize the fee alone, an interest against the query, so that its outcome \glsposet is $\set{0, 1}$.
  Its outcomes are $0$ at the action profile $0$ and $1$ at the action profile $1$, so the action profile $0$ is no Nash equilibrium of $\designGameOf{\diagramD}{\dprb}{\auxStrategy}$.
  In the game of $\nodev_1$, the player is interested in no port, so both action profiles give it the one outcome of the one-point \glsposet, and the action profile $0$ is a Nash equilibrium.
  In the game of $\nodev_2$, the player has a single action, so the one action profile is a Nash equilibrium.
\end{example}

When one player designs a part and the part that supplies it, an upgrade of the part alone is infeasible and an upgrade of the supplier alone gains nothing, so only a joint upgrade of the two pays.
The action profile without upgrades is then an equilibrium of each component and no equilibrium of the whole game, although the auxiliary strategy has no spillover.
The auxiliary strategy gives the player its best outcome, so the assumption on the actions cannot be dropped also under an auxiliary strategy on which the player agrees.

\begin{example}[A joint deviation breaks the composition of equilibria]
  \label{ex:need-actions}
  The node $\nodev_1$ is a product that provides the quality $g$ and requires the capacity $\posely$, with the actions $\impi_1 \in \set{0, 1}$ and the one operating point $\tup{\impi_1, \impi_1}$, so $g \leq \impi_1 \leq \posely$.
  The node $\nodev_2$ is a supplier that provides the capacity $\poselz$, with no resource port, the actions $\impi_2 \in \set{0, 1}$ and the one operating point $\impi_2$, so $\poselz \leq \impi_2$.
  The player $\playerAlpha$ designs both nodes and maximizes the quality.
  With the edge $\posely \leq \poselz$, the action profile $\tup{\impi_1, \impi_2}$ admits a valuation exactly when $\impi_1 \leq \impi_2$.
  At such an action profile, the valuation that takes the single operating point of each implementation, with $g = \posely = \impi_1$ and $\poselz = \impi_2$, is admitted, and $\auxStrategy$ takes it.
  The auxiliary strategy $\auxStrategy$ takes the single operating point of the implementation at both nodes and gives the quality $\impi_1$, so by \cref{lem:no-spillover-least-pick} it has no spillover.
  At the action profile $\tup{0, 0}$, the outcome of $\playerAlpha$ is $0$, and the deviation to $\tup{1, 1}$ gives it $1$, so $\tup{0, 0}$ is no Nash equilibrium of $\designGameOf{\diagramD}{\dprb}{\auxStrategy}$.
  In the game of $\nodev_1$ at the supplier $\impi_2 = 0$, the action profile $\impi_1 = 1$ admits no valuation, so it gives $\inffeas$, and the action profile $\impi_1 = 0$ is a Nash equilibrium.
  In the game of $\nodev_2$ at the product $\impi_1 = 0$, the player is interested in no port, and both action profiles admit a valuation, so the action profile $\impi_2 = 0$ is a Nash equilibrium.
\end{example}

The auxiliary strategy of \cref{ex:need-actions} has no spillover, so every equilibrium of its diagram restricts to equilibria of the two components by \cref{equilibria-restrict-components}, under an auxiliary strategy on which the player agrees.
Let a second player, who is interested in no port, design the supplier.
The same auxiliary strategy then has no spillover, every player acts in one component, and both players agree on the auxiliary strategy and on its restrictions, so \cref{equilibria-compose-components,equilibria-interconnection-characterization} apply as well.

%% file: sections/proofs/extension-coalitions.tex
\subsection{Proofs of the results on coalitions}

\begin{proof}[\cref{cor:coordination-radius}]\prooflabel{cor:coordination-radius}
  For part (i), let $\actionProfile$ not satisfy $\dprb$, so that every player has the outcome $\inffeas$ at $\actionProfile$, by \cref{def:game-from-diagram-and-environment-requirement}.
  Let $\actionProfile'$ be a deviation of a coalition $\coalitionH$ from $\actionProfile$.
  If $\actionProfile'$ satisfies $\dprb$, every member $\playerBeta$ of $\coalitionH$ has an outcome in its \glsposet $\outcomeSpaceOf{\playerBeta}$, which lies strictly above $\inffeas$, so the deviation is profitable.
  If $\actionProfile'$ does not satisfy $\dprb$, every member keeps the outcome $\inffeas$, so the deviation is not profitable.
  Hence $\actionProfile$ is a $k$-strong equilibrium exactly when no coalition of at most $k$ players has a deviation from $\actionProfile$ to an action profile that satisfies $\dprb$.
  An action profile $\actionProfile'$ that satisfies $\dprb$ differs from $\actionProfile$, and it is a deviation from $\actionProfile$ of the coalition of the $\playerDist(\actionProfile, \actionProfile')$ players whose actions differ.
  A deviation of a coalition of at most $k$ players differs from $\actionProfile$ in the actions of at most $k$ players.
  Hence some coalition of at most $k$ players has a deviation from $\actionProfile$ to an action profile that satisfies $\dprb$ if and only if the distance to $\dprb$ of $\actionProfile$ is at most $k$, which gives the claim.

  For part (ii), an action profile whose distance to $\dprb$ is larger than $k \geq 1$ does not satisfy $\dprb$.
  By part (i), the game has an infeasible $k$-strong equilibrium if and only if some action profile has a distance to $\dprb$ larger than $k$, that is, if and only if $k < \coordRadiusOf{\dprb}$.
  The case $k = 1$ gives the infeasible Nash equilibria.

  For part (iii), a valuation that meets $\dprb'$ meets $\dprb$, so every action profile that satisfies $\dprb'$ satisfies $\dprb$.
  The distance to $\dprb$ of an action profile is therefore at most its distance to $\dprb'$, and so are the largest distances.
\end{proof}

\begin{proof}[The three facts of \cref{sec:coalitions} on merged and divided parties]\prooflabel{coalitions-merged-parties}
  Let a diagram merge the players of $\diagramD$ along a partition $\playerPartition$ of $\PlayersN$ into nonempty sets.
  The deviations of a player $\coalitionH$ of the merged diagram from an action profile are exactly the deviations of the group $\coalitionH$ in $\diagramD$, the action profiles that keep the actions of the players outside $\coalitionH$, and the same action profiles satisfy $\dprb$ in the two diagrams.
  By \cref{rem:feasible-and-infeasible-equilibria}, an action profile that does not satisfy $\dprb$ is a Nash equilibrium of a design game from the merged diagram under $\dprb$ exactly when no player of the merged diagram has a deviation from it to an action profile that satisfies $\dprb$.
  The players of the merged diagram are the groups of $\playerPartition$, which gives the first fact.

  For the second fact, let each group of a partition $\playerPartition'$ be a union of groups of $\playerPartition$.
  Every group of $\playerPartition$ then lies in a group of $\playerPartition'$, so a deviation of a group of $\playerPartition$ is a deviation of a group of $\playerPartition'$.
  An action profile from which no group of $\playerPartition'$ has a deviation to an action profile that satisfies $\dprb$ is thus one from which no group of $\playerPartition$ has one, and the first fact gives the claim.

  For the third fact, let $\actionProfile$ not satisfy $\dprb$.
  Every player has the outcome $\inffeas$ at $\actionProfile$, so a deviation of a coalition from $\actionProfile$ is profitable exactly when it satisfies $\dprb$, as in the proof of part (i) of \cref{cor:coordination-radius}.
  Hence $\actionProfile$ is a $k$-strong equilibrium of $\designGameOf{\diagramD}{\dprb}{\auxStrategy}$ if and only if no coalition of at most $k$ players has a deviation from $\actionProfile$ to an action profile that satisfies $\dprb$.
  If this holds, no group of a partition into groups of at most $k$ players has such a deviation, so $\actionProfile$ is a Nash equilibrium of every merged game along such a partition, by the first fact.
  Conversely, let $\actionProfile$ be a Nash equilibrium of every such merged game, and let $\coalitionH$ be a coalition of at most $k$ players.
  The partition into $\coalitionH$ and the sets of one player outside $\coalitionH$ has groups of at most $k$ players, since $k \geq 1$.
  Some diagram merges the players of $\diagramD$ along this partition, since a diagram that merges the players may have any interest function.
  The auxiliary strategy $\auxStrategy$ is an auxiliary strategy of this diagram up to the grouping of the actions, because the two diagrams have the same action profiles and the same valuations.
  The action profile $\actionProfile$ is a Nash equilibrium of the design game from this diagram under $\dprb$ and $\auxStrategy$, so $\coalitionH$ has no deviation from $\actionProfile$ to an action profile that satisfies $\dprb$, by the first fact.
\end{proof}

\begin{proof}[The fact of \cref{sec:coalitions} on a shared interest]\prooflabel{coalitions-shared-interest}
  All the players have the same outcome map, which we write $\outcomeMapOf{}$.
  Read as a criterion as in \cref{def:criterion}, the shared interest has the ports of interest of the players as its ports and their \glsposet of outcomes as its \glsposet.
  For two action profiles $\actionProfile$ and $\actionProfile'$ that satisfy $\dprb$, the action profile $\actionProfile'$ therefore improves $\actionProfile$ for the shared interest under $\auxStrategy$ exactly when $\outcomeMapOf{}(\actionProfile) \posetlt \outcomeMapOf{}(\actionProfile')$.
  The best designs of the shared interest are thus the action profiles $\actionProfile$ that satisfy $\dprb$ such that no action profile $\actionProfile'$ that satisfies $\dprb$ has $\outcomeMapOf{}(\actionProfile) \posetlt \outcomeMapOf{}(\actionProfile')$.

  Let $\actionProfile$ be a best design of the shared interest.
  Suppose by way of contradiction that a coalition has a profitable deviation $\actionProfile'$ from $\actionProfile$.
  Each of its members, of which a coalition has at least one, then has the outcome $\outcomeMapOf{}(\actionProfile')$ with $\outcomeMapOf{}(\actionProfile) \posetlt \outcomeMapOf{}(\actionProfile')$.
  This outcome is not $\inffeas$, because no outcome lies strictly below $\inffeas$, so $\actionProfile'$ satisfies $\dprb$ and improves $\actionProfile$, which contradicts that $\actionProfile$ is a best design.
  Hence $\actionProfile$ is a strong equilibrium.

  Conversely, let $\actionProfile$ be a strong equilibrium.
  The game has a player, so $\PlayersN$ is a coalition, and every action profile is a deviation of $\PlayersN$ from $\actionProfile$.
  Some action profile satisfies $\dprb$ and gives every player an outcome that lies strictly above $\inffeas$, so $\actionProfile$ satisfies $\dprb$, because this action profile would otherwise be a profitable deviation of $\PlayersN$.
  An action profile $\actionProfile'$ that satisfies $\dprb$ with $\outcomeMapOf{}(\actionProfile) \posetlt \outcomeMapOf{}(\actionProfile')$ would be a profitable deviation of $\PlayersN$ as well, so no such action profile exists, and $\actionProfile$ is a best design.

  When every set $\impSetOf{\nodev, \playerAlpha}$ is finite, the action profiles that satisfy $\dprb$ form a finite nonempty set, and an action profile among them whose outcome is maximal among their outcomes is a best design.
\end{proof}
{}

\begin{proof}[\cref{cor:strong-potential}]\prooflabel{cor:strong-potential}
  The three parts use three facts on a profitable deviation $\actionProfile'$ of a coalition $\coalitionH$ from an action profile $\actionProfile$, as in \cref{def:strong-equilibrium}.
  First, the action profile $\actionProfile'$ satisfies $\dprb$.
  Indeed, a coalition is nonempty, and a member $\playerBeta$ of $\coalitionH$ has $\outcomeMapOf{\playerBeta, \dprb, \auxStrategy}(\actionProfile) \posetlt \outcomeMapOf{\playerBeta, \dprb, \auxStrategy}(\actionProfile')$.
  The outcome $\inffeas$ lies below every outcome of $\playerBeta$, by \cref{def:game-from-diagram-and-environment-requirement}, so no outcome lies strictly below $\inffeas$, and $\outcomeMapOf{\playerBeta, \dprb, \auxStrategy}(\actionProfile') \neq \inffeas$.
  By the same definition, $\actionProfile'$ then satisfies $\dprb$.
  Second, assume that $\actionProfile$ satisfies $\dprb$ as well, and let $\playerBeta$ be a member of $\coalitionH$.
  The value of every port $\portp \in \interestPortsOf{\playerBeta}$ at $\actionProfile'$ then equals its value at $\actionProfile$ or lies above it in $\portPosetOf{\playerBeta, \portp}$, and the value of some port of $\interestPortsOf{\playerBeta}$ differs in the two action profiles.
  Indeed, the outcome of $\playerBeta$ at an action profile that satisfies $\dprb$ is the tuple of the values at the ports of $\interestPortsOf{\playerBeta}$, ordered port by port in the \glsplposet $\portPosetOf{\playerBeta, \portp}$.
  This tuple is strictly larger at $\actionProfile'$ than at $\actionProfile$, because the deviation is profitable.
  Third, under the same assumption, every port that a player outside $\coalitionH$ owns has the same value in the two action profiles, by \cref{def:owned-ports}, because this player takes the same action in both.

  The map $\potentialPsiOf{\dprb}$ is maximal at some action profile, and every action profile at which it is maximal satisfies $\dprb$.
  Indeed, the action profiles are finitely many, because every action set $\impSetOf{\playerAlpha} = \setproductIndex{\nodev \in \NodesV} \impSetOf{\nodev, \playerAlpha}$ is finite, and some action profile satisfies $\dprb$.
  The values of $\potentialPsiOf{\dprb}$ at the action profiles that satisfy $\dprb$ thus form a finite nonempty subset of a \glsposet, which has a maximal element $w$.
  An action profile that does not satisfy $\dprb$ has the value $\inffeas$, which lies strictly below the value of every action profile that satisfies $\dprb$.
  Hence no action profile has a value strictly above $w$, so $\potentialPsiOf{\dprb}$ is maximal at every action profile with the value $w$.
  Every action profile at which $\potentialPsiOf{\dprb}$ is maximal therefore satisfies $\dprb$, because the value $\inffeas$ lies strictly below $w$.

  For part (i), let $\potentialPsiOf{\dprb}$ be maximal at $\actionProfile$, so that $\actionProfile$ satisfies $\dprb$, and suppose by way of contradiction that a coalition $\coalitionH$ has a profitable deviation $\actionProfile'$ from $\actionProfile$.
  The action profile $\actionProfile'$ satisfies $\dprb$ as well, by the first fact.
  The value of $\potentialPsiOf{\dprb}$ at an action profile that satisfies $\dprb$ has one entry for each player $\playerBeta$ and each port $\portp \in \ownedPortsOf{\playerBeta}$, the value of $\portp$ in the \glsposet $\portPosetOf{\playerBeta, \portp}$.
  The entry of a player $\playerBeta$ outside $\coalitionH$ and a port $\portp \in \ownedPortsOf{\playerBeta}$ is the same at $\actionProfile$ and at $\actionProfile'$, by the third fact, because $\playerBeta$ owns $\portp$.
  The entry of a member $\playerBeta$ of $\coalitionH$ and a port $\portp \in \ownedPortsOf{\playerBeta}$ at $\actionProfile'$ equals the entry at $\actionProfile$ or lies above it, by the second fact, because $\portp \in \interestPortsOf{\playerBeta}$.
  Hence $\potentialPsiOf{\dprb}(\actionProfile) \posetleq \potentialPsiOf{\dprb}(\actionProfile')$.
  The two values differ.
  Indeed, by the second fact, some port $\portp$ in which a member of $\coalitionH$ is interested has different values at $\actionProfile$ and at $\actionProfile'$.
  By the condition of part (i), some player $\playerGamma$ owns $\portp$ and is interested in it, so $\portp \in \ownedPortsOf{\playerGamma}$, and the entry of $\playerGamma$ and $\portp$ differs in $\potentialPsiOf{\dprb}(\actionProfile)$ and $\potentialPsiOf{\dprb}(\actionProfile')$.
  Hence $\potentialPsiOf{\dprb}(\actionProfile) \posetlt \potentialPsiOf{\dprb}(\actionProfile')$, which contradicts that $\potentialPsiOf{\dprb}$ is maximal at $\actionProfile$.
  No coalition therefore has a profitable deviation from $\actionProfile$, so $\actionProfile$ is a strong equilibrium that satisfies $\dprb$, and such an action profile exists, because $\potentialPsiOf{\dprb}$ is maximal at some action profile, as shown above.

  For part (ii), let $\tau$ be the map of the statement.
  An action profile as in the statement exists.
  Indeed, let $w$ be a maximal value of $\potentialPsiOf{\dprb}$, which exists as shown above.
  The action profiles with the value $w$ are finitely many and at least one, and each of them satisfies $\dprb$, so some action profile $\actionProfile$ among them has a tuple $\tau(\actionProfile)$ that is maximal among their tuples.
  Then $\potentialPsiOf{\dprb}$ is maximal at $\actionProfile$, and no action profile $\actionProfile'$ with $\potentialPsiOf{\dprb}(\actionProfile') = \potentialPsiOf{\dprb}(\actionProfile)$ has $\tau(\actionProfile) \posetlt \tau(\actionProfile')$.

  Let now $\actionProfile$ be any action profile as in the statement of part (ii).
  The action profile $\actionProfile$ satisfies $\dprb$, because $\potentialPsiOf{\dprb}$ is maximal at it, as shown above.
  Suppose by way of contradiction that a coalition $\coalitionH$ has a profitable deviation $\actionProfile'$ from $\actionProfile$.
  The action profile $\actionProfile'$ satisfies $\dprb$ as well, by the first fact.
  If $\coalitionH$ has one player, then $\potentialPsiOf{\dprb}(\actionProfile) \posetlt \potentialPsiOf{\dprb}(\actionProfile')$, because $\potentialPsiOf{\dprb}$ is a potential by part (i) of \cref{thm:owned-ports-potential}, which contradicts that $\potentialPsiOf{\dprb}$ is maximal at $\actionProfile$.
  Otherwise $\coalitionH$ consists of both players.
  By the second fact, the value of every port of interest of each player at $\actionProfile'$ then equals its value at $\actionProfile$ or lies above it in the order of that player, so $\potentialPsiOf{\dprb}(\actionProfile) \posetleq \potentialPsiOf{\dprb}(\actionProfile')$ and $\tau(\actionProfile) \posetleq \tau(\actionProfile')$.
  The two values of $\potentialPsiOf{\dprb}$ are equal, because $\potentialPsiOf{\dprb}$ is maximal at $\actionProfile$.
  The values at the owned ports of interest of each player are thus the same in the two action profiles.
  By the second fact, each player $\playerBeta$ has a port of $\interestPortsOf{\playerBeta}$ whose value differs in the two action profiles, and this port lies outside $\ownedPortsOf{\playerBeta}$, so $\tau(\actionProfile) \neq \tau(\actionProfile')$.
  Hence $\tau(\actionProfile) \posetlt \tau(\actionProfile')$ with $\potentialPsiOf{\dprb}(\actionProfile') = \potentialPsiOf{\dprb}(\actionProfile)$, which contradicts the assumption on $\actionProfile$.
  No coalition therefore has a profitable deviation from $\actionProfile$.

  For part (iii), let the players be $1$, $2$ and $3$, and write $j + 1$ for the player after $j$ and $j - 1$ for the player before $j$ in the cycle of the three.
  Choose, for each port $\portp$ in which a player is interested, one player $o(\portp)$ who owns it.
  The action profiles that satisfy $\dprb$ are those of $\setproductIndex{\playerBeta \in \PlayersN} B_{\playerBeta}$, by the condition of part (iii), and some action profile satisfies $\dprb$, so every set $B_j$ is nonempty.
  Each action of $B_j$ therefore lies in such an action profile, and by \cref{def:owned-ports} the value of a port $\portp$ with $o(\portp) = j$ at such an action profile depends on the action of $j$ alone.
  For players $i$ and $j$, equal or not, and an action $b \in B_j$, let $g_{i,j}(b)$ be the tuple of these values at the ports $\portp \in \interestPortsOf{i}$ with $o(\portp) = j$, in the product of the \glsplposet $\portPosetOf{i, \portp}$.
  The outcome of a player $i$ at an action profile $\actionProfile = \tup{\impOf{1}, \impOf{2}, \impOf{3}}$ of the product is then the tuple of $g_{i,1}(\impOf{1})$, $g_{i,2}(\impOf{2})$ and $g_{i,3}(\impOf{3})$, up to the order of the ports.
  For two actions $b$ and $b'$ of $B_j$, say that $b'$ is better than $b$ when $g_{j,j}(b) \posetlt g_{j,j}(b')$, or $g_{j,j}(b) = g_{j,j}(b')$ and $g_{j+1,j}(b) \posetlt g_{j+1,j}(b')$, or $g_{j,j}(b) = g_{j,j}(b')$, $g_{j+1,j}(b) = g_{j+1,j}(b')$ and $g_{j-1,j}(b) \posetlt g_{j-1,j}(b')$.
  This relation is irreflexive and transitive, and $B_j$ is finite and nonempty, so some action $\impOf{j} \in B_j$ has no better action in $B_j$.
  Let $\actionProfile$ be the action profile of these three actions, which satisfies $\dprb$.

  Suppose by way of contradiction that a coalition $\coalitionH$ has a profitable deviation $\actionProfile' = \tup{\impOf{1}', \impOf{2}', \impOf{3}'}$ from $\actionProfile$.
  By the first fact, $\actionProfile'$ satisfies $\dprb$, so $\impOf{j}' \in B_j$ for every player $j$.
  For every member $i$ of $\coalitionH$ and every player $j$, we have $g_{i,j}(\impOf{j}) \posetleq g_{i,j}(\impOf{j}')$, and for every member $i$ the inequality is strict for some $j$, by the second fact.
  Such a player $j$ belongs to $\coalitionH$, because the other players keep their actions.
  For a member $j$, the case $i = j$ gives $g_{j,j}(\impOf{j}) \posetleq g_{j,j}(\impOf{j}')$, hence $g_{j,j}(\impOf{j}) = g_{j,j}(\impOf{j}')$, since $\impOf{j}'$ is not better than $\impOf{j}$.
  If $\coalitionH$ has one player $j$, the outcome of $j$ is therefore the same in the two action profiles, a contradiction.
  If $\coalitionH$ has two players, they are $j$ and $j + 1$ for some $j$.
  Then $g_{j+1,j}(\impOf{j}) \posetleq g_{j+1,j}(\impOf{j}')$ and $g_{j,j}(\impOf{j}) = g_{j,j}(\impOf{j}')$ give $g_{j+1,j}(\impOf{j}) = g_{j+1,j}(\impOf{j}')$, since $\impOf{j}'$ is not better than $\impOf{j}$.
  The member $j + 1$ has $g_{j+1,j+1}(\impOf{j+1}) = g_{j+1,j+1}(\impOf{j+1}')$ by the equality above, and the player $j - 1$ keeps its action.
  The three entries of the outcome of $j + 1$ are therefore the same in the two action profiles, a contradiction.
  If $\coalitionH$ consists of the three players, the same argument gives $g_{j+1,j}(\impOf{j}) = g_{j+1,j}(\impOf{j}')$ for every $j$, and then $g_{j-1,j}(\impOf{j}) \posetleq g_{j-1,j}(\impOf{j}')$ gives $g_{j-1,j}(\impOf{j}) = g_{j-1,j}(\impOf{j}')$, since $\impOf{j}'$ is not better than $\impOf{j}$.
  Every outcome is then the same in the two action profiles, a contradiction.
  Hence no coalition has a profitable deviation from $\actionProfile$, and $\actionProfile$ is a strong equilibrium that satisfies $\dprb$.
\end{proof}
{}

%% file: sections/proofs/extension-order-of-moves.tex
\subsection{Proof of the result on the order of moves}

\begin{proof}[\cref{thm:staged-moves}]\prooflabel{thm:staged-moves}
  For part (i), we use induction on $m - k$, where $k$ is the length of $\historyH$.
  If $k = m$, the history is the action profile $\planPathOf{\planProfile}{\historyH}$, which does not satisfy $\dprb$, so it can fail.
  Let $k < m$, and let $b$ be the tuple of the actions that the plans of the players of $\stageOf{k + 1}$ choose at $\historyH$.
  Then $\planPathOf{\planProfile}{\tup{\historyH, b}} = \planPathOf{\planProfile}{\historyH}$ does not satisfy $\dprb$, so $\tup{\historyH, b}$ can fail, by the induction hypothesis.
  Let $b'$ differ from $b$ in the action of exactly one player $\playerAlpha \in \stageOf{k + 1}$.
  The outcome of $\playerAlpha$ at $\planPathOf{\planProfile}{\tup{\historyH, b}}$ is $\inffeas$, which lies strictly below its outcome at every action profile that satisfies $\dprb$.
  The profile of plans is subgame perfect, so $\planPathOf{\planProfile}{\tup{\historyH, b'}}$ does not satisfy $\dprb$, and $\tup{\historyH, b'}$ can fail, by the induction hypothesis.
  Hence $\historyH$ can fail.

  For the first claim of part (ii), we use induction on $m - l$, where $l \geq k$ is the length of a history $\historyH$.
  For $l = m$, the claim is the definition.
  Let $l < m$, so that $\stageOf{l + 1}$ has one player.
  Two different actions of this player differ in the action of exactly one player of the stage, and its action set is nonempty, so $\historyH$ can fail if and only if $\tup{\historyH, b}$ can fail for every action $b$ of this player.
  By the induction hypothesis, this holds if and only if no action profile that satisfies $\dprb$ extends a history $\tup{\historyH, b}$, that is, if and only if no action profile that satisfies $\dprb$ extends $\historyH$.

  For the second claim of part (ii), let $\planProfile$ be a subgame-perfect profile of plans and $\historyH$ a history of length at least $k$ that some action profile that satisfies $\dprb$ extends.
  If $\planPathOf{\planProfile}{\historyH}$ did not satisfy $\dprb$, the history $\historyH$ could fail by part (i), and then no action profile that satisfies $\dprb$ would extend $\historyH$, by the first claim.
  Hence $\planPathOf{\planProfile}{\historyH}$ satisfies $\dprb$.
  A complete order has one player in each of the stages $1, \ldots, m$, and every action profile extends the empty history, so the last claim is the case $k = 0$ with the empty history, at which $\planPathOf{\planProfile}{\historyH}$ is the path of $\planProfile$.

  For part (iii), if the path of a subgame-perfect profile of plans does not satisfy $\dprb$, the empty history can fail, by part (i).
  If $m = 0$, the empty profile of plans is subgame perfect and its path is the empty history, which can fail exactly when it does not satisfy $\dprb$.
  Now let $m \geq 1$.
  By the first claim of part (ii) with $k = 1$, a history of length $1$ can fail if and only if no action profile that satisfies $\dprb$ extends it, so the empty history can fail exactly when some tuple $b$ of one action of each player of $\stageOf{1}$ is as in the last sentence of part (iii).
  Conversely, let $b$ be as in that sentence.
  Define the plans of the players of the stages $m, m - 1, \ldots, 2$ in this order.
  At a history $\historyH$ of length $l - 1$, let the player $\playerAlpha$ of $\stageOf{l}$ take an action $\impOf{\playerAlpha}$ such that no action $\impOf{\playerAlpha}'$ gives it a strictly larger outcome at the action profile that the plans already defined reach from $\tup{\historyH, \impOf{\playerAlpha}'}$ than at the action profile that they reach from $\tup{\historyH, \impOf{\playerAlpha}}$.
  Such an action exists because the action set is finite and nonempty.
  Let the players of $\stageOf{1}$ take the actions of $b$.
  The path of this profile of plans extends $b$, so it does not satisfy $\dprb$.
  A player of $\stageOf{1}$ who changes its action leads to a history that no action profile that satisfies $\dprb$ extends, hence to the outcome $\inffeas$, which is not strictly larger than its outcome at the path.
  The profile of plans is therefore subgame perfect.

  The rest of the proof gives the details of three claims that the text of \cref{sec:order-of-moves} proves in a few sentences each.
  The claims are the existence of a subgame-perfect profile of plans for a complete order, the Nash equilibrium at the path under separable outcomes or under the weaker condition, and the best commitment of a leader.

  For the existence, let the order be complete and every set $\impSetOf{\nodev, \playerAlpha}$ finite.
  If $m = 0$, the empty profile of plans is subgame perfect.
  Let $m \geq 1$.
  The action set of each player is finite and nonempty, as a product of finitely many such sets.
  We define the plans from the last stage to the first.
  Let $l \leq m$, and assume that the plans of the players of $\stageOf{l + 1}, \ldots, \stageOf{m}$ are defined, which is no assumption for $l = m$.
  For a history $\historyH$ of length $l - 1$ and an action $\impOf{\playerAlpha}'$ of the player $\playerAlpha$ of $\stageOf{l}$, these plans define the action profile $\planPathOf{\planProfile}{\tup{\historyH, \impOf{\playerAlpha}'}}$.
  The outcomes of $\playerAlpha$ at these action profiles, over its actions, form a finite nonempty subset of its outcome \glsposet, which has a maximal element, and the plan of $\playerAlpha$ takes at $\historyH$ an action whose outcome is maximal.
  Then $\planPathOf{\planProfile}{\historyH}$ is the action profile of that action, and no action of $\playerAlpha$ gives a strictly larger outcome.
  In a complete order, the condition of \cref{def:staged-moves} at a history compares exactly the actions of the player of the next stage, so the profile of plans so defined is subgame perfect.

  For the Nash equilibrium at the path, let the order be complete, and let some action profile satisfy $\dprb$.
  Let $\planProfile$ be a subgame-perfect profile of plans with the path $\actionProfile$, which satisfies $\dprb$ by the last claim of part (ii).
  Assume that the player $\playerAlpha$ of a stage $\stageOf{l}$ has an action $\impOf{\playerAlpha}'$ such that the action profile $\actionProfile' \defeq \tup{\impOf{\playerAlpha}', \actionProfileOf{-\playerAlpha}}$ gives it a strictly larger outcome than $\actionProfile$.
  Then $\actionProfile'$ satisfies $\dprb$, by \cref{lem:profitable-deviations-feasible}.
  Let $\historyH$ be the history of length $l - 1$ that $\actionProfile$ extends, so that $\planPathOf{\planProfile}{\historyH} = \actionProfile$.
  The action profile $\actionProfile'$ extends the history $\tup{\historyH, \impOf{\playerAlpha}'}$, so the action profile $\actionProfile'' \defeq \planPathOf{\planProfile}{\tup{\historyH, \impOf{\playerAlpha}'}}$ satisfies $\dprb$, by the second claim of part (ii) with $k = 0$.
  The action profile $\actionProfile''$ agrees with $\actionProfile'$ up to the move of $\playerAlpha$.
  Under the weaker condition, $\playerAlpha$ therefore has a strictly larger outcome at $\actionProfile''$ than at $\actionProfile$.
  With separable outcomes, $\playerAlpha$ takes the action $\impOf{\playerAlpha}'$ in $\actionProfile''$ and in $\actionProfile'$, so it has the same outcome in both, and again a strictly larger outcome at $\actionProfile''$ than at $\actionProfile$.
  In both cases, $\outcomeMapOf{\playerAlpha}(\planPathOf{\planProfile}{\historyH}) \posetlt \outcomeMapOf{\playerAlpha}(\planPathOf{\planProfile}{\tup{\historyH, \impOf{\playerAlpha}'}})$, which contradicts that $\planProfile$ is subgame perfect.
  Hence $\actionProfile$ is a Nash equilibrium that satisfies $\dprb$.

  For the best commitment, let every action set be finite, let $\actionProfile$ be a Nash equilibrium, and let $\playerLeader$ be a player.
  The commitment equilibria $\actionProfile''$ of $\playerLeader$ with $\outcomeMapOf{\playerLeader}(\actionProfile) \posetleq \outcomeMapOf{\playerLeader}(\actionProfile'')$ are finitely many, and $\actionProfile$ is one of them, because every Nash equilibrium is a commitment equilibrium of every player.
  Let $\actionProfile'$ be one of them whose outcome for $\playerLeader$ is maximal among theirs.
  A commitment equilibrium that gave $\playerLeader$ a strictly larger outcome than $\actionProfile'$ would be one of them as well, by the transitivity of the order, which contradicts the choice of $\actionProfile'$.
\end{proof}
{}

%% file: sections/proofs/extension-several-requirements.tex
\subsection{Proof of the result on several environment requirements}
\label{sec:proofs-preliminaries}

This subsection proves the result of \cref{sec:discussion-several-requirements}.
Throughout, $\funPosetF$ and $\resPosetR$ are \glsplposet, the \glsdp of each implementation of an \glsmdpi with these \glsplposet is an upper set of $\funPosetF^\op \posetproduct \resPosetR$, and each requirement is an upper set of $\resPosetR^\op \posetproduct \funPosetF$.
Let $\poselxF$ and $\poselyF$ be functionalities, and let $\poselxR$ and $\poselyR$ be resources.
Then $\tup{\poselyF, \poselyR}$ lies above $\tup{\poselxF, \poselxR}$ in $\funPosetF^\op \posetproduct \resPosetR$ exactly when $\poselyF \posetleq \poselxF$ and $\poselxR \posetleq \poselyR$, and then $\tup{\poselxR, \poselxF}$ lies above $\tup{\poselyR, \poselyF}$ in $\resPosetR^\op \posetproduct \funPosetF$.

\begin{proof}[\cref{lem:several-requirements}]\prooflabel{lem:several-requirements}
  We first show a fact for an implementation $\impi$ of an \glsmdpi $\tup{\impSetI, \realize}$ with \glsplposet $\funPosetF$ and $\resPosetR$ and for a resource $\poselxR \in \resPosetR$ and a functionality $\poselxF \in \funPosetF$.
  For a resource $\poselyR$ and a functionality $\poselyF$, we have $\tup{\poselyR, \poselyF} \in \lowerOf{\poselxR} \setproduct \upperOf{\poselxF}$ exactly when $\poselyR \posetleq \poselxR$ and $\poselxF \posetleq \poselyF$, that is, exactly when $\tup{\poselyR, \poselyF}$ lies above $\tup{\poselxR, \poselxF}$ in $\resPosetR^\op \posetproduct \funPosetF$.
  The set $\lowerOf{\poselxR} \setproduct \upperOf{\poselxF}$ is therefore the upper closure of $\tup{\poselxR, \poselxF}$ in $\resPosetR^\op \posetproduct \funPosetF$, and it is a requirement.

  The fact is that, when $\realize(\impi)$ is the upper closure $\upperOf{\tup{\poselxF, \poselxR}}$, $\impi$ meets a requirement $\dprb$ exactly when $\tup{\poselxR, \poselxF} \in \dprb$.
  Every $\tup{\poselyF, \poselyR} \in \realize(\impi)$ lies above $\tup{\poselxF, \poselxR}$ in $\funPosetF^\op \posetproduct \resPosetR$, so $\tup{\poselxR, \poselxF}$ lies above $\tup{\poselyR, \poselyF}$ in $\resPosetR^\op \posetproduct \funPosetF$.
  If $\dprb$ accepts such a functionality $\poselyF$ and resource $\poselyR$, that is, if $\tup{\poselyR, \poselyF} \in \dprb$, then $\tup{\poselxR, \poselxF} \in \dprb$, because $\dprb$ is an upper set.
  Conversely, when $\tup{\poselxR, \poselxF} \in \dprb$, the requirement $\dprb$ accepts $\poselxF$ and $\poselxR$, and $\tup{\poselxF, \poselxR} \in \realize(\impi)$.

  For part (i), let $\dprb$ represent the family, and let $\tup{\poselxR, \poselxF} \in \resPosetR \setproduct \funPosetF$.
  The upper closure $\upperOf{\tup{\poselxF, \poselxR}}$ is an upper set of $\funPosetF^\op \posetproduct \resPosetR$, so the \glsmdpi with one implementation $\impi$ and $\realize(\impi) \defeq \upperOf{\tup{\poselxF, \poselxR}}$ is defined.
  By the fact, $\impi$ meets $\dprb$ exactly when $\tup{\poselxR, \poselxF} \in \dprb$, and $\impi$ meets $\dprb_k$ for every $k \in \SetK$ exactly when $\tup{\poselxR, \poselxF} \in \dprb_{\SetK}$.
  Since $\dprb$ represents the family, $\tup{\poselxR, \poselxF} \in \dprb$ exactly when $\tup{\poselxR, \poselxF} \in \dprb_{\SetK}$.
  The resource $\poselxR$ and the functionality $\poselxF$ were arbitrary, so $\dprb = \dprb_{\SetK}$.

  For part (ii), let $k_0 \in \SetK$ have $\dprb_{k_0} \subseteq \dprb_k$ for every $k \in \SetK$.
  Then $\dprb_{k_0} \subseteq \dprb_{\SetK}$, and $\dprb_{\SetK} \subseteq \dprb_{k_0}$ because $k_0 \in \SetK$, so $\dprb_{\SetK} = \dprb_{k_0}$.
  An implementation that meets $\dprb_k$ for every $k \in \SetK$ meets $\dprb_{k_0} = \dprb_{\SetK}$, and an implementation that meets $\dprb_{\SetK}$ meets $\dprb_k$ for every $k \in \SetK$, because $\dprb_{\SetK} \subseteq \dprb_k$, so $\dprb_{\SetK}$ represents the family.

  Conversely, assume that no $k_0 \in \SetK$ has $\dprb_{k_0} \subseteq \dprb_k$ for every $k \in \SetK$.
  Then $\dprb_k \not\subseteq \dprb_{\SetK}$ for every $k \in \SetK$, because $\dprb_k \subseteq \dprb_{\SetK}$ would give $\dprb_k \subseteq \dprb_j$ for every $j \in \SetK$, contrary to the assumption.
  Let $D$ be the set of all $\tup{\poselyF, \poselyR} \in \funPosetF \setproduct \resPosetR$ with $\tup{\poselyR, \poselyF} \notin \dprb_{\SetK}$.
  The set $D$ is an upper set of $\funPosetF^\op \posetproduct \resPosetR$.
  Indeed, let $\tup{\poselyF, \poselyR} \in D$, and let $\tup{\poselzF, \poselzR}$ lie above it in $\funPosetF^\op \posetproduct \resPosetR$.
  Then $\tup{\poselyR, \poselyF}$ lies above $\tup{\poselzR, \poselzF}$ in $\resPosetR^\op \posetproduct \funPosetF$, and $\tup{\poselzR, \poselzF} \in \dprb_{\SetK}$ would give $\tup{\poselyR, \poselyF} \in \dprb_{\SetK}$, because $\dprb_{\SetK}$ is an upper set, so $\tup{\poselzF, \poselzR} \in D$.
  Take the \glsmdpi with one implementation $\impi$ and $\realize(\impi) \defeq D$.
  For each $k \in \SetK$, some resource $\poselyR$ and functionality $\poselyF$ satisfy $\tup{\poselyR, \poselyF} \in \dprb_k$ and $\tup{\poselyR, \poselyF} \notin \dprb_{\SetK}$.
  Then $\tup{\poselyF, \poselyR} \in D$, and $\dprb_k$ accepts $\poselyF$ and $\poselyR$, so $\impi$ meets $\dprb_k$.
  By the definition of $D$, the requirement $\dprb_{\SetK}$ accepts no functionality $\poselyF$ and resource $\poselyR$ with $\tup{\poselyF, \poselyR} \in D$, so $\impi$ does not meet $\dprb_{\SetK}$, and $\dprb_{\SetK}$ does not represent the family.

  For part (iii), a requirement that represents a family equals the intersection of the family, by part (i).
  Some requirement thus represents a family exactly when one requirement of the family is contained in all the others, by part (ii).
  The family $\tupWithIndex{\lowerOf{\poselxR} \setproduct \upperOf{\poselxF}}{\poselxF \in \subsetAfunF}$ is indexed by the nonempty set $\subsetAfunF$.
  For $\poselxF, \poselyF \in \funPosetF$, the inclusion $\lowerOf{\poselxR} \setproduct \upperOf{\poselyF} \subseteq \lowerOf{\poselxR} \setproduct \upperOf{\poselxF}$ holds exactly when $\poselxF \posetleq \poselyF$.
  Indeed, the first set holds $\tup{\poselxR, \poselyF}$, which lies in the second set only when $\poselxF \posetleq \poselyF$, and when $\poselxF \posetleq \poselyF$, every functionality above $\poselyF$ lies above $\poselxF$.
  The requirement of an element $\poselyF \in \subsetAfunF$ is thus contained in the requirements of all the elements of $\subsetAfunF$ exactly when $\poselxF \posetleq \poselyF$ for every $\poselxF \in \subsetAfunF$, that is, when $\poselyF$ is the greatest element of $\subsetAfunF$, which proves part (iii).

  The rest of the proof gives the details of the two claims that the text after the lemma proves in a sentence each, on an implementation with one operating point and on the query for a set of functionalities.
  For the first claim, let $\realize(\impi)$ be the upper closure $\upperOf{\tup{\poselxF, \poselxR}}$ for a functionality $\poselxF$ and a resource $\poselxR$, and let $\impi$ meet $\dprb_k$ for every $k \in \SetK$.
  By the fact, $\tup{\poselxR, \poselxF} \in \dprb_k$ for every $k \in \SetK$, so $\tup{\poselxR, \poselxF} \in \dprb_{\SetK}$, and $\impi$ meets $\dprb_{\SetK}$ by the fact again.

  For the second claim, let $\impi$ be an implementation of an \glsmdpi $\tup{\impSetI, \realize}$ with \glsplposet $\funPosetF$ and $\resPosetR$, let $\poselxR \in \resPosetR$, let $\subsetAfunF \subseteq \funPosetF$ be nonempty, and first let $\poselxF \in \funPosetF$.
  The implementation $\impi$ meets $\lowerOf{\poselxR} \setproduct \upperOf{\poselxF}$ exactly when $\tup{\poselxF, \poselxR} \in \realize(\impi)$.
  If $\tup{\poselyF, \poselyR} \in \realize(\impi)$ for a functionality $\poselyF$ and a resource $\poselyR$ with $\poselyR \posetleq \poselxR$ and $\poselxF \posetleq \poselyF$, then $\tup{\poselxF, \poselxR}$ lies above $\tup{\poselyF, \poselyR}$ in $\funPosetF^\op \posetproduct \resPosetR$, so $\tup{\poselxF, \poselxR} \in \realize(\impi)$, because $\realize(\impi)$ is an upper set.
  Conversely, when $\tup{\poselxF, \poselxR} \in \realize(\impi)$, the requirement accepts $\poselxF$ and $\poselxR$ themselves.
  By \cref{mdpi-queries}, with the functionality ports $\PortsPOfFun$ as the fixed ports, the resource ports $\PortsPOfRes$ as the optimized ports and no other exposed port, $\tup{\poselxR, \impi} \in \fixopt^{\PortsPOfFun, \PortsPOfRes}_{\tup{\impSetI, \realize}}(\subsetAfunF)$ exactly when $\tup{\poselxF, \poselxR} \in \realize(\impi)$ for every $\poselxF \in \subsetAfunF$.
  By the previous step, this holds exactly when $\impi$ meets $\lowerOf{\poselxR} \setproduct \upperOf{\poselxF}$ for every $\poselxF \in \subsetAfunF$.
\end{proof}
{}

%% file: sections/proofs/structural.tex
\subsection{Proofs of the results on structural design problems}

This subsection proves the results of \cref{sec:structural-design-problems}.

\begin{proof}[\cref{lem:query-reduction}]\prooflabel{lem:query-reduction}
  For part (i), a functionality port with the \glsposet $\posetP$ has the factor $\posetP^\op$ in $\funPosetF^\op \posetproduct \resPosetR$, and a resource port with the \glsposet $\posetP$ has the factor $\posetP$.
  A resource port with the \glsposet $\posetP$ that becomes a functionality port with the \glsposet $\posetP^\op$ has the factor $(\posetP^\op)^\op = \posetP$ after the change, as before.
  A functionality port with the \glsposet $\posetP$ that becomes a resource port with the \glsposet $\posetP^\op$ has the factor $\posetP^\op$ after the change, as before.
  The \glsposet $\funPosetF^\op \posetproduct \resPosetR$ therefore stays the same up to the order of the factors, and $\realize(\impi)$ is an upper set of it before and after the change.
  After the change, every port of $\PortsPFix$ is a functionality port and every other exposed port is a resource port.

  For part (ii), let $\posely \in \setproductIndex{\portp \in \PortsPOpt} \posetOfPort{\portp}$ and $\impi \in \impSetI$.
  By the definition of $\fixfunminres$ and part (i), $\tup{\tup{\posely, \poselz}, \impi} \in \fixfunminres_{\tup{\impSetI, \realize'}}(\subsetA)$ holds exactly when $\tup{\poselx, \posely, \poselz} \in \realize(\impi)$ for every $\poselx \in \subsetA$.
  By \cref{mdpi-queries}, some $\poselz \in \setproductIndex{\portp \in \PortsPFree} \posetOfPort{\portp}$ satisfies this condition exactly when $\tup{\posely, \impi} \in \fixopt^{\PortsPFix, \PortsPOpt}_{\tup{\impSetI, \realize}}(\subsetA)$.
\end{proof}

For the next proof, $\diagramD$ is a co-design diagram with players and interests as in \cref{ownership-careness}, and $\diagramD'$ is obtained from $\diagramD$ by a construction (a), (b) or (c) of \cref{sec:structural-design-problems}.
Each environment requirement $\dprb$ is an upper set of $\resPosetR^\op \posetproduct \funPosetF$, so that a functionality and a resource that $\dprb$ accepts stay accepted when the resource decreases and the functionality increases.

\begin{proof}[\cref{lem:structural-extension}]\prooflabel{lem:structural-extension}
  We first show that $\diagramD'$ is a co-design diagram with players and interests that has the environment requirements and the outcome \glsplposet of $\diagramD$.
  In (a), the added node is the order node of \cref{rem:order-nodes}.
  Its \glsdp is an upper set of $(\posetP^m)^\op \posetproduct \posetP^n$, because $\poselx_i \posetleqOf{\posetP} \posely_j$ gives $\poselx'_i \posetleqOf{\posetP} \poselx_i \posetleqOf{\posetP} \posely_j \posetleqOf{\posetP} \posely'_j$ whenever $\poselx'_i \posetleqOf{\posetP} \poselx_i$ and $\posely_j \posetleqOf{\posetP} \posely'_j$.
  In (c), the text before \cref{fig:role-change} shows that $\evalDualOf{\posetP}$ and $\coevalDualOf{\posetP}$ are \glspldp.
  In both cases, the single implementation of the added node induces its \glsdp, and every player has a single action at the node.
  Each added edge at the original port $\portq$ or $\portp$ joins two ports with the \glsposet $\posetP$ by the construction.
  In (a), each added edge $\tup{\bar{\portp}_j, \portp_j}$ or $\tup{\portq_i, \bar{\portq}_i}$ joins two ports with the \glsposet $\posetP$ as well, because the edge $\tup{\portq, \portp_j}$ or $\tup{\portq_i, \portp}$ of $\diagramD$ joins two ports with the same \glsposet.
  In (b), every node allows the same values at its ports as in $\diagramD$, read with the opposite \glsposet at each port of $S$, as \cref{sec:intro-co-design} shows, and every reversed edge joins two ports with the opposite \glsposet of the edge.

  In (a), the new exposed port has the role and the \glsposet of the original port.
  In (b) and (c), a port with the \glsposet $\posetP^\op$ and the other role takes the place of an exposed port with the \glsposet $\posetP$, or the exposed port itself changes in this way.
  The factor of $\resPosetR^\op \posetproduct \funPosetF$ at an exposed resource port with the \glsposet $\posetP$ is $\posetP^\op$, and so is the factor at an exposed functionality port with the \glsposet $\posetP^\op$.
  The factor of $\resPosetR^\op \posetproduct \funPosetF$ at the exposed port therefore stays the same in all three constructions.
  Hence the \glsposet $\resPosetR^\op \posetproduct \funPosetF$ of $\diagramD'$ is the one of $\diagramD$ up to the name of the exposed port and the order of the factors, and the two diagrams have the same environment requirements.
  In (a) and (c), every player has the same ports of interest with the same interests in the two diagrams, so it has the same outcome \glsposet.
  In (b), a player $\playerAlpha$ with $\interestFunc(\playerAlpha)(\portp) = \max$ at a port $\portp \in S$ with the \glsposet $\posetP$ has $\portPosetOf{\playerAlpha, \portp} = \posetP$ in $\diagramD$.
  In $\diagramD'$, the player minimizes $\portp$, whose \glsposet is $\posetP^\op$, so $\portPosetOf{\playerAlpha, \portp} = (\posetP^\op)^\op = \posetP$ again.
  The same holds for a player who minimizes a port of $S$, so every player has the same outcome \glsposet in (b) as well.

  For part (i), let $\portVals' \in \portValSetOf{\actionProfile, \dprb}'$, and let $\portVals$ be its restriction to the ports of $\diagramD$.
  The node conditions at the nodes of $\diagramD$ hold for $\portVals$, because in (a) and (c) these nodes are unchanged, and in (b) each of them allows the same values at its ports in the two diagrams.
  Every edge of $\diagramD$ that the construction keeps holds for $\portVals$, and in (c) the construction keeps every edge of $\diagramD$.
  In (b), a reversed edge $\tup{\portp', \portq'}$ of $\diagramD'$ states $\portVal{\portp'} \posetleqOf{\posetP^\op} \portVal{\portq'}$, which is the edge $\tup{\portq', \portp'}$ of $\diagramD$.
  In (a) at a resource port $\portq$, the edge $\tup{\portq, \bar{\portq}}$, the order node and the edge $\tup{\bar{\portp}_j, \portp_j}$ give $\portVal{\portq}' \posetleqOf{\posetP} \portVal{\bar{\portq}}' \posetleqOf{\posetP} \portVal{\bar{\portp}_j}' \posetleqOf{\posetP} \portVal{\portp_j}'$, which is the edge $\tup{\portq, \portp_j}$ of $\diagramD$.
  In (a) at a functionality port $\portp$, the same steps give $\portVal{\portq_i}' \posetleqOf{\posetP} \portVal{\bar{\portq}_i}' \posetleqOf{\posetP} \portVal{\bar{\portp}}' \posetleqOf{\posetP} \portVal{\portp}'$, which is the edge $\tup{\portq_i, \portp}$ of $\diagramD$.
  Hence $\portVals \in \portValSetOf{\actionProfile}$.
  The exposed values of $\portVals'$ and of $\portVals$ agree at every factor of $\resPosetR^\op \posetproduct \funPosetF$, apart from the factor of the new exposed port in (a) and (c).
  At that factor, $\portVals'$ has the value of the new port and $\portVals$ the value of the original port, and the first lies below the second in the \glsposet of the factor:
  \begin{itemize}[nosep]
    \item in (a) at an exposed resource port $\portq$, the factor is $\posetP^\op$, and the edge $\tup{\portq, \bar{\portq}}$ and the order node give $\portVal{\portq}' \posetleqOf{\posetP} \portVal{\bar{\portq}}' \posetleqOf{\posetP} \portVal{\check{\portq}}'$, so $\portVal{\check{\portq}}' \posetleqOf{\posetP^\op} \portVal{\portq}$;
    \item in (a) at an exposed functionality port $\portp$, the factor is $\posetP$, and the order node and the edge $\tup{\bar{\portp}, \portp}$ give $\portVal{\check{\portp}}' \posetleqOf{\posetP} \portVal{\bar{\portp}}' \posetleqOf{\posetP} \portVal{\portp}' = \portVal{\portp}$;
    \item in (c) at an exposed resource port $\portq$, the factor is $\posetP^\op$, and the edge $\tup{\portq, \bar{\portq}}$ and the node $\evalDualOf{\posetP}$ give $\portVal{\portq}' \posetleqOf{\posetP} \portVal{\bar{\portq}}' \posetleqOf{\posetP} \portVal{\portq^\op}'$, so $\portVal{\portq^\op}' \posetleqOf{\posetP^\op} \portVal{\portq}$;
    \item in (c) at an exposed functionality port $\portp$, the factor is $\posetP$, and the node $\coevalDualOf{\posetP}$ and the edge $\tup{\bar{\portp}, \portp}$ give $\portVal{\portp^\op}' \posetleqOf{\posetP} \portVal{\bar{\portp}}' \posetleqOf{\posetP} \portVal{\portp}' = \portVal{\portp}$.
  \end{itemize}
  The exposed values of $\portVals'$ thus lie below those of $\portVals$ in $\resPosetR^\op \posetproduct \funPosetF$.
  The first lie in $\dprb$, because $\portVals'$ meets $\dprb$, and $\dprb$ is an upper set, so $\portVals$ meets $\dprb$.
  Hence $\portVals \in \portValSetOf{\actionProfile, \dprb}$.

  Conversely, let $\portVals \in \portValSetOf{\actionProfile, \dprb}$, and let $\portVals'$ be its copy.
  In (b), $\portVals' = \portVals$, and the steps above show that each node condition, each edge and the requirement hold for $\portVals'$ in $\diagramD'$ exactly when they hold for $\portVals$ in $\diagramD$.
  In (a) and (c), $\portVals'$ agrees with $\portVals$ at the ports of $\diagramD$, so the node conditions at the nodes of $\diagramD$ and the edges that the construction keeps hold for $\portVals'$.
  Every port of the added node carries the same value.
  The order node asks each functionality value to lie below each resource value, and $\evalDualOf{\posetP}$ and $\coevalDualOf{\posetP}$ ask the value of one port to lie below the value of the other, so the node condition at the added node holds.
  The added edges $\tup{\portq, \bar{\portq}}$ and $\tup{\bar{\portp}, \portp}$ join two ports with the same value.
  In (a), the edge $\tup{\bar{\portp}_j, \portp_j}$ states $\portVal{\portq} \posetleqOf{\posetP} \portVal{\portp_j}$, which is the edge $\tup{\portq, \portp_j}$ of $\diagramD$, and the edge $\tup{\portq_i, \bar{\portq}_i}$ states $\portVal{\portq_i} \posetleqOf{\posetP} \portVal{\portp}$, which is the edge $\tup{\portq_i, \portp}$ of $\diagramD$.
  The new exposed port carries the value of the original port, so the exposed values of $\portVals'$ are those of $\portVals$, and $\portVals'$ meets $\dprb$.
  Hence $\portVals' \in \portValSetOf{\actionProfile, \dprb}'$.
  The two inclusions show that $\portValSetOf{\actionProfile, \dprb}'$ is nonempty exactly when $\portValSetOf{\actionProfile, \dprb}$ is.

  For part (ii), part (i) shows that $\auxStrategy'(\actionProfile, \dprb)$, the copy of $\auxStrategy(\actionProfile, \dprb)$, lies in $\portValSetOf{\actionProfile, \dprb}'$.
  By the last statement of part (i), the map $\auxStrategy'$ is defined at exactly the action profiles and requirements at which an auxiliary strategy of $\diagramD'$ must be defined, so $\auxStrategy'$ is an auxiliary strategy of $\diagramD'$.
  The two games have the same players.
  The action set of a player in $\diagramD'$ is its action set in $\diagramD$, together with the single action at the added node in (a) and (c).
  The two games therefore have the same action profiles, up to these single actions.
  Every player has the same outcome \glsposet in the two games, as shown above.
  By part (i), an action profile satisfies $\dprb$ in $\diagramD'$ exactly when it satisfies $\dprb$ in $\diagramD$, and an action profile that does not satisfy $\dprb$ gives every player the outcome $\inffeas$ in both games.
  At an action profile $\actionProfile$ that satisfies $\dprb$, the outcome of a player $\playerAlpha$ in $\diagramD'$ is the tuple of the values of $\auxStrategy'(\actionProfile, \dprb)$ at the ports of interest of $\playerAlpha$.
  The ports of interest of $\playerAlpha$ are ports of $\diagramD$, at which $\auxStrategy'(\actionProfile, \dprb)$ agrees with $\auxStrategy(\actionProfile, \dprb)$, so the outcome maps of the two games agree.

  For part (iii), part (i) shows that the restriction of $\auxStrategy'(\actionProfile, \dprb)$ lies in $\portValSetOf{\actionProfile, \dprb}$, and the map $\auxStrategy$ is defined at exactly the action profiles and requirements at which an auxiliary strategy of $\diagramD$ must be defined.
  The ports of interest of every player are ports of $\diagramD$, at which $\auxStrategy'(\actionProfile, \dprb)$ agrees with its restriction $\auxStrategy(\actionProfile, \dprb)$.
  The two games are therefore equal, by the steps of part (ii).
\end{proof}
{}

%% file: sections/proofs/strategies.tex
\subsection{Proofs of the results on the auxiliary strategies of the methods of computation}

\begin{proof}[\cref{lem:pareto-pick-existence}]\prooflabel{lem:pareto-pick-existence}
  We first show that the relation $\valuationLt$ is irreflexive and transitive on $\portValSetOf{\actionProfile, \dprb}$, so that $\valuationLeq$ is a partial order.
  Irreflexivity holds because both cases of \cref{def:pareto-pick} ask for a difference.
  Let $\portVals \valuationLt \portVals' \valuationLt \portVals''$.
  Both steps give $\portVal{\PortsPOfResAll}' \posetleq \portVal{\PortsPOfResAll}$ and $\portVal{\PortsPOfResAll}'' \posetleq \portVal{\PortsPOfResAll}'$, so $\portVal{\PortsPOfResAll}'' \posetleq \portVal{\PortsPOfResAll}$.
  If one of the two steps lowers the resources strictly, then $\portVal{\PortsPOfResAll}'' \neq \portVal{\PortsPOfResAll}$, since equality would give $\portVal{\PortsPOfResAll} = \portVal{\PortsPOfResAll}'' \posetleq \portVal{\PortsPOfResAll}' \posetleq \portVal{\PortsPOfResAll}$, so that both steps would keep the resources.
  Then $\portVals \valuationLt \portVals''$ by the first case.
  Otherwise both steps keep the resources and raise the functionalities strictly, and $\portVal{\PortsPOfFunAll} \posetleq \portVal{\PortsPOfFunAll}' \posetleq \portVal{\PortsPOfFunAll}''$ with $\portVal{\PortsPOfFunAll} \neq \portVal{\PortsPOfFunAll}''$ by the antisymmetry of the order, so $\portVals \valuationLt \portVals''$ by the second case.

  For part (i), the set $T$ is nonempty, because $\portValSetOf{\actionProfile, \dprb}$ is nonempty and each of its valuations lies below an element of $T$.
  The finite \glsposet $\tup{T, \valuationLeq}$ has, for each element, a maximal element above it.
  Let $\portVals'$ be maximal in $T$, and suppose that $\portVals' \valuationLt \portVals$ for some $\portVals \in \portValSetOf{\actionProfile, \dprb}$.
  Some $\portVals'' \in T$ satisfies $\portVals \valuationLeq \portVals''$, so $\portVals' \valuationLt \portVals''$ by transitivity, which contradicts the maximality of $\portVals'$ in $T$.
  Hence every maximal element of $T$ is a Pareto pick, and a Pareto pick exists.
  Every Pareto pick $\portVals$ lies below some $\portVals'' \in T$, and $\portVals \valuationLt \portVals''$ is excluded, so $\portVals = \portVals'' \in T$.
  Every valuation $\portVals$ lies below some $\portVals'' \in T$, which lies below a maximal element of $T$, so $\portVals$ lies below a Pareto pick.

  For part (ii), the set $T$ has at most $\prod_{\nodev \in \NodesV} \cardOf{S_\nodev}$ elements, one for each choice of a point of $S_\nodev$ at each node $\nodev$, because every port belongs to exactly one node.
  Let $\portVals \in \portValSetOf{\actionProfile, \dprb}$.
  At each node $\nodev$, the values $\portVal{\nodev}$ at the ports of $\nodev$ lie in $\realize_\nodev(\impOf{\nodev}) = \upperClosure{S_\nodev}$, so some point $s_\nodev \in S_\nodev$ lies below $\portVal{\nodev}$ in $\funPosetFof{\nodev}^\op \posetproduct \resPosetRof{\nodev}$.
  Let $\portVals'$ be the valuation that gives the ports of each node $\nodev$ the values of $s_\nodev$.
  At each node, the resources of $s_\nodev$ are at most those of $\portVal{\nodev}$ and its functionalities at least those of $\portVal{\nodev}$, so $\portVal{\PortsPOfResAll}' \posetleq \portVal{\PortsPOfResAll}$ and $\portVal{\PortsPOfFunAll} \posetleq \portVal{\PortsPOfFunAll}'$.
  The valuation $\portVals'$ lies in $\portValSetOf{\actionProfile, \dprb}$.
  Its values at each node form the point $s_\nodev$ of $\realize_\nodev(\impOf{\nodev})$.
  For each edge $\tup{\portq, \portp} \in \EdgesE$, the edge condition of $\portVals$ gives $\portVal{\portq}' \posetleq \portVal{\portq} \posetleq \portVal{\portp} \posetleq \portVal{\portp}'$.
  We have $\tup{\portVal{\PortsPOfRes}', \portVal{\PortsPOfFun}'} \in \dprb$, because $\tup{\portVal{\PortsPOfRes}, \portVal{\PortsPOfFun}} \in \dprb$ and $\dprb$ is an upper set of $\resPosetR^\op \posetproduct \funPosetF$.
  Hence $\portVals' \in T$.
  If $\portVal{\PortsPOfResAll}' \neq \portVal{\PortsPOfResAll}$, then $\portVals \valuationLt \portVals'$ by the first case of \cref{def:pareto-pick}.
  Otherwise, either $\portVal{\PortsPOfFunAll}' \neq \portVal{\PortsPOfFunAll}$ and $\portVals \valuationLt \portVals'$ by the second case, or $\portVals' = \portVals$.
  In each case $\portVals \valuationLeq \portVals'$.
\end{proof}

\begin{proof}[\cref{lem:least-pick-dpi}]\prooflabel{lem:least-pick-dpi}
  Let $\portValSetOf{\actionProfile, \dprb} \neq \emptySet$, and let $\portVals^\star$ give the ports of each node the single operating point of its implementation under $\actionProfile$.
  Every valuation of $\portValSetOf{\actionProfile, \dprb}$ requires at least and provides at most this operating point at each node, and lowering the resources and raising the functionalities of an admitted valuation to the operating point of a node keeps every edge and the requirement, so the valuation $\portVals^\star$ lies in $\portValSetOf{\actionProfile, \dprb}$, its resources are below those of every valuation of $\portValSetOf{\actionProfile, \dprb}$, and its functionalities are above those of every valuation of $\portValSetOf{\actionProfile, \dprb}$.
  The valuation $\portVals^\star$ therefore has both properties of \cref{rem:least-pick}, so it is the least pick at $\tup{\actionProfile, \dprb}$, and it is the only Pareto pick at $\tup{\actionProfile, \dprb}$ by the same remark.
\end{proof}
{}

\begin{proof}[\cref{lem:least-pick-sized}]\prooflabel{lem:least-pick-sized}
  Write $\nodev_1, \ldots, \nodev_n$ for the list of the nodes, and $g_j$, $L_j$ and $h_j$ for the tuple of values at the functionality ports that are not demanded, the lower set and the map of $\nodev_j$ at its implementation in $\actionProfile$.
  For a valuation $\portVals$, write $d_j(\portVals)$ for the tuple of its values at the demanded ports of $\nodev_j$.
  Fix a valuation $\portVals \in \portValSetOf{\actionProfile, \dprb}$.

  We show by induction on $j$ that $\portVals^\star$ is well defined at the ports of $\nodev_j$, that its values there lie in $\realize_{\nodev_j}(\impOf{\nodev_j})$, that $d_j(\portVals^\star) \posetleq d_j(\portVals)$, and that its values at the resource ports of $\nodev_j$ are at most those of $\portVals$.
  A demanded port $\portp$ of $\nodev_j$ ends one edge $\tup{\portq, \portp}$, which starts at a node listed before $\nodev_j$.
  Hence $\portVal{\portp}^\star = \portVal{\portq}^\star$ is defined, and $\portVal{\portq}^\star \posetleq \portVal{\portq} \posetleq \portVal{\portp}$ by the induction hypothesis and the edge condition of $\portVals$, so $d_j(\portVals^\star) \posetleq d_j(\portVals)$.
  The values of $\portVals$ at $\nodev_j$ lie in $\realize_{\nodev_j}(\impOf{\nodev_j})$, so $d_j(\portVals)$ lies in $L_j$ and $h_j(d_j(\portVals))$ is at most the resource of $\portVals$ at $\nodev_j$.
  Since $L_j$ is a lower set, $d_j(\portVals^\star)$ lies in $L_j$, and $h_j(d_j(\portVals^\star))$ is defined.
  The values of $\portVals^\star$ at $\nodev_j$ are $d_j(\portVals^\star)$, $g_j$ and $h_j(d_j(\portVals^\star))$, which together lie in $\realize_{\nodev_j}(\impOf{\nodev_j})$.
  Since $h_j$ is monotone, $h_j(d_j(\portVals^\star)) \posetleq h_j(d_j(\portVals))$, which is at most the resource of $\portVals$ at $\nodev_j$.

  We next show that $\portVals^\star \in \portValSetOf{\actionProfile, \dprb}$.
  Let $\tup{\portq, \portp}$ be an edge.
  If $\portp$ is a demanded port, then $\portVal{\portq}^\star = \portVal{\portp}^\star$ by the definition of $\portVals^\star$.
  Otherwise $\portVal{\portp}^\star$ is one of the functionality values $g$ of its node and bounds $\portVal{\portp}$ from above, so $\portVal{\portq}^\star \posetleq \portVal{\portq} \posetleq \portVal{\portp} \posetleq \portVal{\portp}^\star$.
  No exposed functionality port is demanded, so $\portVal{\PortsPOfFun} \posetleq \portVal{\PortsPOfFun}^\star$ for the same reason, and $\portVal{\PortsPOfRes}^\star \posetleq \portVal{\PortsPOfRes}$ by the first step.
  The requirement $\dprb$ is an upper set of $\resPosetR^\op \posetproduct \funPosetF$ and accepts the exposed values of $\portVals$, so it accepts those of $\portVals^\star$.

  The valuation $\portVals$ was arbitrary, so the first step gives the first property of \cref{rem:least-pick}.
  For the second property, let $\portVals \in \portValSetOf{\actionProfile, \dprb}$ have the values of $\portVals^\star$ at all the resource ports.
  Its values at the functionality ports that are not demanded are at most those of $\portVals^\star$, as above.
  At a node $\nodev_j$, each demanded port $\portp$ with the edge $\tup{\portq, \portp}$ has $\portVal{\portp}^\star = \portVal{\portq}^\star = \portVal{\portq} \posetleq \portVal{\portp}$, so $d_j(\portVals^\star) \posetleq d_j(\portVals)$.
  The resource of $\portVals$ at $\nodev_j$ is $h_j(d_j(\portVals^\star))$, and it is at least $h_j(d_j(\portVals))$, so $h_j(d_j(\portVals)) \posetleq h_j(d_j(\portVals^\star))$.
  The map $h_j$ is monotone, so the two values are equal, and it is strictly monotone, so $d_j(\portVals) = d_j(\portVals^\star)$.
  The values of $\portVals$ at all the functionality ports are therefore at most those of $\portVals^\star$, which is the second property.
  Hence $\portVals^\star$ is the least pick at $\tup{\actionProfile, \dprb}$, and it is the only Pareto pick there, by \cref{rem:least-pick}.
  This proves part (i).
  The definition of $\portVals^\star$ does not use the requirement, which gives part (ii).

  For part (iii), let $\portVals^\star$ and $\portVals'$ be the least picks of $\actionProfile$ and $\actionProfile'$, which part (i) defines node by node.
  We show by induction along the list that they agree at the ports of every node $\nodev$ outside $U \cup T$.
  Such a node has the same implementation in the two action profiles, hence the same functionality values $g$, lower set $L$ and map $h$.
  A demanded port of $\nodev$ ends an edge that starts at a resource port $\portq$ of a node listed earlier.
  That node does not belong to $T$, because $\nodev \notin T$.
  If it belongs to $U$, the two picks agree at $\portq$, again because $\nodev \notin T$.
  If it lies outside $U \cup T$, the two picks agree at $\portq$ by the induction hypothesis.
  The two picks thus agree at the demanded ports of $\nodev$.
  They agree at its other functionality ports, where both take the values $g$, and at its resource ports, where both take the value of $h$ at the same demand.
\end{proof}
{}

\begin{proof}[\cref{lem:least-pick-query}]\prooflabel{lem:least-pick-query}\prooflabel{lem:pareto-pick-query}
  For part (i), let $\portVals^\star \defeq \auxStrategyLeast(\actionProfile, \dprb)$.
  By the first property of the least pick in \cref{rem:least-pick}, $\portVal{\portq}^\star \posetleq \portVal{\portq}$ for every resource port $\portq$ and every $\portVals \in \portValSetOf{\actionProfile, \dprb}$, in particular for every $\portq \in \PortsPOfRes$.
  Hence $\portVal{\PortsPOfRes}^\star$ is below every element of $\setOfResources{\actionProfile, \dprb}$, and it lies in $\setOfResources{\actionProfile, \dprb}$ because $\portVals^\star \in \portValSetOf{\actionProfile, \dprb}$, so it is the least element of $\setOfResources{\actionProfile, \dprb}$.

  If $\portVal{\PortsPOfRes}^\star \in \Min \setOfResources{\dprb}$, then $\portVal{\PortsPOfRes}^\star \in \setOfResources{\actionProfile, \dprb} \setIntersection \Min \setOfResources{\dprb}$, which is therefore nonempty.
  Conversely, let $\poselxR \in \setOfResources{\actionProfile, \dprb} \setIntersection \Min \setOfResources{\dprb}$.
  The least element gives $\portVal{\PortsPOfRes}^\star \posetleq \poselxR$, and $\portVal{\PortsPOfRes}^\star \in \setOfResources{\dprb}$, so the minimality of $\poselxR$ in $\setOfResources{\dprb}$ gives $\portVal{\PortsPOfRes}^\star = \poselxR \in \Min \setOfResources{\dprb}$.

  For part (ii), let $\poselxR \in \setOfResources{\actionProfile, \dprb}$, and let $\portVals \in \portValSetOf{\actionProfile, \dprb}$ have $\portVal{\PortsPOfRes} = \poselxR$.
  By assumption, a Pareto pick $\portVals'$ satisfies $\portVals \valuationLeq \portVals'$.
  In each case of $\valuationLeq$, the resources satisfy $\portVal{\PortsPOfResAll}' \posetleq \portVal{\PortsPOfResAll}$, so $\portVal{\PortsPOfRes}' \posetleq \poselxR$.
  Hence every element of $\setOfResources{\actionProfile, \dprb}$ lies above the system-level resource of a Pareto pick.
  If $\poselxR$ is minimal in $\setOfResources{\actionProfile, \dprb}$, then $\portVal{\PortsPOfRes}' \in \setOfResources{\actionProfile, \dprb}$ gives $\portVal{\PortsPOfRes}' = \poselxR$.

  If a Pareto pick $\portVals$ has $\portVal{\PortsPOfRes} \in \Min \setOfResources{\dprb}$, then $\portVal{\PortsPOfRes} \in \setOfResources{\actionProfile, \dprb} \setIntersection \Min \setOfResources{\dprb}$, which is therefore nonempty.
  Conversely, let $\poselxR \in \setOfResources{\actionProfile, \dprb} \setIntersection \Min \setOfResources{\dprb}$.
  Since $\setOfResources{\actionProfile, \dprb} \subseteq \setOfResources{\dprb}$, the resource $\poselxR$ is minimal in $\setOfResources{\actionProfile, \dprb}$, so by the first paragraph of part (ii) it is the system-level resource of a Pareto pick.
\end{proof}
{}

%% file: sections/proofs/strategies-from-games.tex
\begin{proof}[\cref{prop:mirrored-port-pareto}]\prooflabel{prop:mirrored-port-pareto}
  The proof of \cref{prop:mirrored-port} shows that the valuations of $\diagramD'$ that $\actionProfile$ admits and that meet $\dprb$ form the set
  \begin{equation*}
    \portValSetOf{\actionProfile, \dprb}' = \setWithArg{\tup{\portVals, \posely}}{\portVals \in \portValSetOf{\actionProfile, \dprb} \text{ and } \posely \posetleq \portVal{\portq}}.
  \end{equation*}

  The resource ports of $\diagramD'$ are those of $\diagramD$.
  A valuation $\tup{\portVals, \posely}$ of $\diagramD'$ therefore has the resources $\portVal{\PortsPOfResAll}$, and its functionalities are $\portVal{\PortsPOfFunAll}$ together with the value $\posely$ at $\mirrorPortOf{\portq}$.
  We first show that a valuation $\tup{\portVals, \posely} \in \portValSetOf{\actionProfile, \dprb}'$ is a Pareto pick of $\diagramD'$ if and only if $\portVals$ is a Pareto pick of $\diagramD$ and $\posely = \portVal{\portq}$.
  Let $\portVals$ be a Pareto pick of $\diagramD$, and suppose that $\tup{\portVals, \portVal{\portq}} \valuationLt \tup{\hat\portVals, \hat\posely}$ in $\diagramD'$.
  If $\hat\portVals_{\PortsPOfResAll} \posetlt \portVal{\PortsPOfResAll}$, then $\portVals \valuationLt \hat\portVals$ in $\diagramD$, which is excluded.
  Otherwise $\hat\portVals_{\PortsPOfResAll} = \portVal{\PortsPOfResAll}$, so $\hat\portVals_{\portq} = \portVal{\portq}$, and the functionalities satisfy $\portVal{\PortsPOfFunAll} \posetleq \hat\portVals_{\PortsPOfFunAll}$ and $\portVal{\portq} \posetleq \hat\posely \posetleq \hat\portVals_{\portq} = \portVal{\portq}$.
  Hence $\hat\posely = \portVal{\portq}$, the functionalities $\portVal{\PortsPOfFunAll}$ and $\hat\portVals_{\PortsPOfFunAll}$ differ, and $\portVals \valuationLt \hat\portVals$ in $\diagramD$, which is excluded as well.
  Conversely, let $\tup{\portVals, \posely}$ be a Pareto pick of $\diagramD'$.
  The valuation $\tup{\portVals, \portVal{\portq}}$ lies in $\portValSetOf{\actionProfile, \dprb}'$ and has the same resources, and $\posely \posetleq \portVal{\portq}$, so $\posely = \portVal{\portq}$, since otherwise $\tup{\portVals, \posely} \valuationLt \tup{\portVals, \portVal{\portq}}$.
  If some $\hat\portVals \in \portValSetOf{\actionProfile, \dprb}$ satisfied $\portVals \valuationLt \hat\portVals$, then $\tup{\portVals, \portVal{\portq}} \valuationLt \tup{\hat\portVals, \hat\portVals_{\portq}}$ in $\diagramD'$.
  In the first case of \cref{def:pareto-pick} the resources decide, and in the second case $\hat\portVals_{\portq} = \portVal{\portq}$, so the functionalities rise strictly in $\diagramD'$ as in $\diagramD$.
  Hence $\portVals$ is a Pareto pick of $\diagramD$.

  For the least pick, by this characterization, with $\posely = \portVal{\portq}$, the resources of the valuations of $\portValSetOf{\actionProfile, \dprb}'$ are the resources of the valuations of $\portValSetOf{\actionProfile, \dprb}$.
  One set of resources has a least element exactly when the other has, and the least elements $\poselxR^\star$ agree.
  The functionalities of the valuations of $\portValSetOf{\actionProfile, \dprb}'$ with the resources $\poselxR^\star$ form the set $S \setproduct \lowerOf{\projOf{\portq}(\poselxR^\star)}$, where $S$ is the set of the functionalities of the valuations of $\portValSetOf{\actionProfile, \dprb}$ with the resources $\poselxR^\star$.
  The set $\lowerOf{\projOf{\portq}(\poselxR^\star)}$ has the greatest element $\projOf{\portq}(\poselxR^\star)$, so the product has a greatest element exactly when $S$ has one, and the greatest element is then the greatest element of $S$ extended by $\projOf{\portq}(\poselxR^\star)$.
  The least pick of $\diagramD'$ therefore exists exactly when the least pick of $\diagramD$ does, and it extends $\auxStrategyLeast(\actionProfile, \dprb)$ by the value $\auxStrategyLeast(\actionProfile, \dprb)_{\portq}$ at $\mirrorPortOf{\portq}$.
\end{proof}
{}

%% file: sections/proofs/strategies-from-computation.tex
\begin{proof}[\cref{lem:pareto-pick-enumeration}]\prooflabel{lem:pareto-pick-enumeration}
  Every valuation of $T$ is given by the choice of one point of $S_\nodev$ for each node $\nodev$, because every port is a port of exactly one node.
  Hence $T$ has at most $\prod_{\nodev \in \NodesV} \cardOf{S_\nodev}$ elements.
  By part (ii) of \cref{lem:pareto-pick-existence}, every valuation of $\portValSetOf{\actionProfile, \dprb}$ lies below an element of $T$, and by part (i) of the same lemma, every Pareto pick lies in $T$.
  A Pareto pick $\portVals \in T$ has no strictly better valuation in $\portValSetOf{\actionProfile, \dprb}$, and in particular none in the subset $T$.
  Conversely, let $\portVals \in T$ be such that no valuation of $T$ is strictly better than $\portVals$, and suppose that some $\portVals' \in \portValSetOf{\actionProfile, \dprb}$ satisfies $\portVals \valuationLt \portVals'$.
  Some $\portVals'' \in T$ satisfies $\portVals' \valuationLeq \portVals''$.
  If $\portVals' = \portVals''$, then $\portVals \valuationLt \portVals''$.
  Otherwise $\portVals \valuationLt \portVals' \valuationLt \portVals''$, and $\portVals \valuationLt \portVals''$ by the transitivity of $\valuationLt$, which the proof of \cref{lem:pareto-pick-existence} shows.
  In both cases a valuation of $T$ is strictly better than $\portVals$, a contradiction, so $\portVals$ is a Pareto pick.
\end{proof}

%% file: sections/proofs/strategies-from-composition.tex
\begin{proof}[\cref{prop:aux-strategies-agree-pareto}]\prooflabel{prop:aux-strategies-agree-pareto}
  Let $\auxStrategy$ be a Pareto auxiliary strategy for $\dprb$, and let $\actionProfile$ satisfy $\dprb$.
  By \cref{def:pareto-strategy}, $\auxStrategy(\actionProfile, \dprb) \in \paretoPicksOf{\actionProfile, \dprb}$, so its read lies in the set of the reads of the Pareto picks.
  Conversely, let $\auxStrategyGame$ pick the read of a Pareto pick at every action profile that satisfies $\dprb$.
  At each such action profile $\actionProfile$, choose a Pareto pick $\portVals \in \paretoPicksOf{\actionProfile, \dprb}$ with $\readOf{\portVals} = \auxStrategyGame(\actionProfile, \dprb)$ as $\auxStrategy(\actionProfile, \dprb)$.
  At every action profile $\actionProfile$ and environment requirement $\dprb' \neq \dprb$ with $\portValSetOf{\actionProfile, \dprb'} \neq \emptySet$, choose any valuation of $\portValSetOf{\actionProfile, \dprb'}$ as $\auxStrategy(\actionProfile, \dprb')$.
  The map $\auxStrategy$ is then an auxiliary strategy of $\diagramD$, and it is a Pareto auxiliary strategy for $\dprb$.
  By part (ii) of \cref{lem:co-design-game-of-diagram}, the auxiliary strategies $\auxStrategyGame$ and $\readMap \mapFollowing \auxStrategy$ are defined at the same action profiles for $\dprb$, and they pick the same points there.
  The game of \cref{def:game-from-co-design-game-and-environment-requirement} depends on an auxiliary strategy only through its points for the requirement at hand, so $\designGameOf{\cdGameOf{\diagramD}}{\dprb}{\auxStrategyGame} = \designGameOf{\cdGameOf{\diagramD}}{\dprb}{\readMap \mapFollowing \auxStrategy}$.
  Part (i) of \cref{prop:aux-strategies-agree} gives $\designGameOf{\cdGameOf{\diagramD}}{\dprb}{\readMap \mapFollowing \auxStrategy} = \designGameOf{\diagramD}{\dprb}{\auxStrategy}$.
\end{proof}

The example after \cref{prop:aux-strategies-agree-pareto} uses two diagrams with the same co-design game.\prooflabel{same-co-design-game}
In the first diagram, the valuations of the one action profile are the pairs of a price $c$ and a load $\ell$ with $\tup{1, 1} \posetleq \tup{c, \ell}$ or $\tup{2, 0} \posetleq \tup{c, \ell}$.
The read of such a valuation is the point with the outcome $c$ and the resource $c$.
The outcome \glsposet of the player is $\RealsNonNeg^\op$, so a point with the outcome $o$ and the resource $r$ lies in the realization when some valuation has $c \leq o$ and $c \leq r$ as numbers.
The prices of the valuations are the numbers of at least $1$, so the realization consists of the points with $1 \leq o$ and $1 \leq r$.
In the second diagram, the prices of the valuations are the numbers of at least $1$ as well, so the realization is the same.
The second diagram has one resource port, so its only Pareto pick takes the price $1$.
The first diagram has the two Pareto picks of \cref{rem:pareto-picks-query}, with the prices $1$ and $2$.

\begin{proof}[\cref{lem:pareto-pick-catalog}]\prooflabel{lem:pareto-pick-catalog}
  Let $\actionProfile$ satisfy $\dprb$, let $\portVals^\star \in \paretoPicksOf{\actionProfile, \dprb}$ be a Pareto pick, and let $\nodev$ be a node with $\realize_\nodev(\impOf{\nodev}) = \upperOf{\tup{\prov_\nodev(\impOf{\nodev}), \req_\nodev(\impOf{\nodev})}}$.
  The node condition gives values of $\portVals^\star$ at most $\prov_\nodev(\impOf{\nodev})$ at the functionality ports of $\nodev$ and at least $\req_\nodev(\impOf{\nodev})$ at its resource ports.
  Let $\portVals'$ agree with $\portVals^\star$ except at the resource ports of $\nodev$, where it takes the values of $\req_\nodev(\impOf{\nodev})$.
  The node condition at $\nodev$ holds for $\portVals'$, and an edge $\tup{\portq, \portp}$ from a resource port $\portq$ of $\nodev$ holds, because $\portVal{\portq}' \posetleq \portVal{\portq}^\star \posetleq \portVal{\portp}^\star$.
  The system-level resource of $\portVals'$ is at most that of $\portVals^\star$, so $\portVals'$ meets $\dprb$, and $\portVals' \in \portValSetOf{\actionProfile, \dprb}$.
  The resources satisfy $\portVal{\PortsPOfResAll}' \posetleq \portVal{\PortsPOfResAll}^\star$, so they are equal, since otherwise $\portVals^\star \valuationLt \portVals'$ by the first case of \cref{def:pareto-pick}.
  Hence the values of $\portVals^\star$ at the resource ports of $\nodev$ are those of $\req_\nodev(\impOf{\nodev})$.
  Let $\portVals''$ agree with $\portVals^\star$ except at the functionality ports of $\nodev$, where it takes the values of $\prov_\nodev(\impOf{\nodev})$.
  The node condition at $\nodev$ holds for $\portVals''$, and an edge $\tup{\portq, \portp}$ to a functionality port $\portp$ of $\nodev$ holds, because $\portVal{\portq}^\star \posetleq \portVal{\portp}^\star \posetleq \portVal{\portp}''$.
  The system-level functionality of $\portVals''$ is at least that of $\portVals^\star$, so $\portVals'' \in \portValSetOf{\actionProfile, \dprb}$, with the resources of $\portVals^\star$.
  The functionalities satisfy $\portVal{\PortsPOfFunAll}^\star \posetleq \portVal{\PortsPOfFunAll}''$, so they are equal, since otherwise $\portVals^\star \valuationLt \portVals''$ by the second case of \cref{def:pareto-pick}.
  Hence the values of $\portVals^\star$ at the functionality ports of $\nodev$ are those of $\prov_\nodev(\impOf{\nodev})$.
\end{proof}

\begin{proof}[\cref{prop:pareto-strategy-restriction}]\prooflabel{prop:pareto-strategy-restriction}
  Write $\dprbOf{\NodesW} \defeq \dprbOf{\NodesW, \actionProfileOf{\NodesW'}}$.
  In $\diagramD_{\NodesW}$, the order of \cref{def:pareto-pick} compares the values at the ports of the nodes in $\NodesW$.

  For part (i), let $\actionProfileOf{\NodesW}'$ satisfy $\dprbOf{\NodesW}$, and let $\actionProfile' \defeq \tup{\actionProfileOf{\NodesW}', \actionProfileOf{\NodesW'}}$.
  As in the proof of part (i) of \cref{cor:equilibria-split-nodes}, the action profile $\actionProfile'$ satisfies $\dprb$.
  By assumption, the least pick $\portVals^\star$ of $\diagramD$ at $\tup{\actionProfile', \dprb}$ exists, and $\auxStrategy(\actionProfile', \dprb) = \portVals^\star$ by \cref{rem:least-pick}.
  Let $\posely^\star$ and $\poselz^\star$ be the values of $\portVals^\star$ at the ports of the nodes in $\NodesW$ and in $\NodesW'$, so that $\auxStrategyOf{\NodesW}(\actionProfileOf{\NodesW}', \dprbOf{\NodesW}) = \posely^\star$.
  The action profiles $\actionProfile$ and $\actionProfile'$ agree on $\NodesW'$, so part (i) of \cref{cor:equilibria-split-nodes}, applied to $\actionProfile'$, says that the valuations of $\portValSetOf{\actionProfileOf{\NodesW}', \dprbOf{\NodesW}}$ are the values at the ports of the nodes in $\NodesW$ of the valuations of $\portValSetOf{\actionProfile', \dprb}$.
  In particular, $\posely^\star \in \portValSetOf{\actionProfileOf{\NodesW}', \dprbOf{\NodesW}}$.
  Suppose that some $\posely \in \portValSetOf{\actionProfileOf{\NodesW}', \dprbOf{\NodesW}}$ is strictly better than $\posely^\star$ in $\diagramD_{\NodesW}$, and let $\portVals \in \portValSetOf{\actionProfile', \dprb}$ have the values $\posely$ at the ports of the nodes in $\NodesW$.
  The first property of the least pick gives $\portVal{\PortsPOfResAll}^\star \posetleq \portVal{\PortsPOfResAll}$, so the resources of $\posely^\star$ are at most those of $\posely$, and the first case of \cref{def:pareto-pick} fails for $\posely$ by the antisymmetry of the order.
  Hence $\posely$ and $\posely^\star$ have the same resources, and the functionalities of $\posely$ are at least those of $\posely^\star$ and differ from them.
  Let $\portVals'$ be the valuation of $\diagramD$ that agrees with $\posely$ on the ports of the nodes in $\NodesW$ and with $\poselz^\star$ on the ports of the nodes in $\NodesW'$.
  The node conditions hold at $\portVals'$, because they hold at $\portVals$ for the nodes in $\NodesW$ and at $\portVals^\star$ for the nodes in $\NodesW'$, and so do the edges inside $\NodesW$ and inside $\NodesW'$.
  For an edge $\tup{\portq, \portp}$ from a resource port $\portq$ of a node in $\NodesW$ to a node in $\NodesW'$, the equal resources give $\portVal{\portq}' = \portVal{\portq}^\star \posetleq \portVal{\portp}^\star = \portVal{\portp}'$.
  For an edge $\tup{\portq, \portp}$ from a resource port $\portq$ of a node in $\NodesW'$ to a node in $\NodesW$, the first property of the least pick gives $\portVal{\portq}' = \portVal{\portq}^\star \posetleq \portVal{\portq} \posetleq \portVal{\portp} = \portVal{\portp}'$.
  Hence $\portVals' \in \portValSetOf{\actionProfile'}$.
  The valuation $\portVals'$ has the resources of $\portVals^\star$ at every port, and functionalities at least those of $\portVals^\star$, so $\dprb$ accepts $\tup{\portVal{\PortsPOfRes}', \portVal{\PortsPOfFun}'}$ because it accepts the exposed values of $\portVals^\star$.
  Hence $\portVals' \in \portValSetOf{\actionProfile', \dprb}$, and $\portVals^\star \valuationLt \portVals'$ by the second case of \cref{def:pareto-pick}, because the functionalities of $\portVals'$ and $\portVals^\star$ differ at the ports of the nodes in $\NodesW$.
  This contradicts \cref{rem:least-pick}, by which the least pick $\portVals^\star$ is a Pareto pick, so $\posely^\star$ is a Pareto pick of $\diagramD_{\NodesW}$.
  When the least pick of $\diagramD_{\NodesW}$ at $\tup{\actionProfileOf{\NodesW}', \dprbOf{\NodesW}}$ exists, it is the only Pareto pick there by the same remark, so it is $\posely^\star$.

  For parts (ii) and (iii), every port has the \glsposet $\RealsNonNeg$, each node has one implementation, and the one player has a single action at each node and is interested in no port.
  By part (i) of \cref{cor:equilibria-split-nodes}, the valuations of $\diagramD_{\NodesW}$ that meet the induced requirement at the only action profile are the values at the ports of $\nodev_1$ of the valuations of $\diagramD$ that meet $\dprb$.

  For part (ii), the node $\nodev_1$ provides $p$ and requires $r$, with the realization of all values $p$ and $r$ with $p \leq r$.
  The node $\nodev_2$ has no functionality port and requires $q$ and $s$, with the realization of all values $q$ and $s$ with $1 \leq q$ or $1 \leq s$.
  The edge is $q \posetleq p$, no port is exposed, and $\dprb$ accepts the one functionality and the one resource of the one-point \glsplposet.
  The valuations of $\diagramD$ are the values $p$, $q$, $r$ and $s$ with $q \leq p \leq r$ and with $1 \leq q$ or $1 \leq s$.
  The valuation $\portVals^{1}$ with $p = r = q = 1$ and $s = 0$ is a Pareto pick.
  A valuation with resources $\tup{r, q, s}$ at most $\tup{1, 1, 0}$ has $s = 0$, so $q = 1$ and $r = 1$, and its functionality $p$ is at most $r = 1$, so no valuation is strictly better than $\portVals^{1}$.
  The auxiliary strategy $\auxStrategy$ that takes $\portVals^{1}$ at the only action profile is therefore a Pareto auxiliary strategy for $\dprb$.
  The port $p$ lies on the edge between the two nodes, so $\diagramD_{\NodesW}$ exposes $p$ and hides $r$.
  Any values $p$ and $r$ with $p \leq r$ extend by $q = 0$ and $s = 1$ to a valuation of $\diagramD$, so the valuations of $\diagramD_{\NodesW}$ that meet the induced requirement are the values $p$ and $r$ with $p \leq r$.
  The valuation that $\auxStrategyOf{\NodesW}$ takes has $p = r = 1$, and the valuation with $p = r = 0$ is strictly better, because it requires less at $r$.

  For part (iii), the node $\nodev_1$ provides $f_1$ and $g$ and requires $r_1$, with the realization of all values $f_1$, $g$ and $r_1$ with $1 \leq r_1$ and $f_1 + g \leq r_1$.
  The node $\nodev_2$ provides $f_2$ and requires $r_2$, with the realization of all values $f_2$ and $r_2$ with $f_2 \leq r_2$.
  There is no edge, the exposed ports are $f_1$ and $f_2$, and $\dprb$ accepts the values $f_1$ and $f_2$ with $1 \leq f_1$ or $1 \leq f_2$.
  Every valuation of $\diagramD$ that meets $\dprb$ has $1 \leq r_1$ and $0 \leq r_2$, and the valuation with $f_1 = r_1 = 1$ and $g = f_2 = r_2 = 0$ meets $\dprb$.
  The least resources are therefore $r_1 = 1$ and $r_2 = 0$.
  A valuation with these resources has $f_2 = 0$, so $1 \leq f_1$ and $f_1 + g \leq 1$, which leaves $f_1 = 1$ and $g = 0$, and that valuation is the least pick.
  Any values $f_1$, $g$ and $r_1$ in the realization of $\nodev_1$ extend by $f_2 = r_2 = 1$ to a valuation that meets $\dprb$, so the valuations of $\diagramD_{\NodesW}$ that meet the induced requirement are all the values $f_1$, $g$ and $r_1$ in the realization of $\nodev_1$.
  Their least resource is $r_1 = 1$, and the functionalities $\tup{f_1, g}$ with this resource are those with $f_1 + g \leq 1$, among which $\tup{1, 0}$ and $\tup{0, 1}$ are maximal and incomparable.
  The least pick of $\diagramD_{\NodesW}$ therefore does not exist.
\end{proof}